\documentclass[aps,prb,twocolumn,showpacs,final,a4paper,superscriptaddress]{revtex4-2}

\usepackage{float}
\usepackage[dvips,final]{graphicx}
\usepackage{dcolumn}%
\usepackage{bm}%
\usepackage{textcomp}
\usepackage{amsmath,amssymb,amsfonts}
\usepackage{dsfont}%
\usepackage{color}
\usepackage{microtype}
\usepackage{hyperref}
\hypersetup{colorlinks,linkcolor={blue},citecolor={blue},urlcolor={blue}}

\makeatletter
\newcommand{\ie}{\emph{i.e.}\@ifnextchar.{\!\@gobble}{}}
\makeatother

\newcommand*{\bwz}{%
  \zeta
}

\begin{document}

\title{Ladder Resummations and Time-Linear Green's Functions for Two-Body Loss and Gain in Open Quantum Systems}

\author{Thomas Blommel}
\affiliation{Department of Chemistry, University of California, Santa Barbara, California, USA}
\affiliation{Materials Department, University of California, Santa Barbara, California, USA}

\author{Vojtech Vlcek}
\affiliation{Department of Chemistry, University of California, Santa Barbara, California, USA}
\affiliation{Materials Department, University of California, Santa Barbara, California, USA}

\date{\today}%
\begin{abstract}
Two-body loss and gain generate strong correlations in open quantum systems, from ultracold gases in the quantum Zeno regime to dissipative impurities. We develop ladder resummations of the two-body loss and gain vertex in diagrammatic Lindblad perturbation theory on the Keldysh contour. The particle--particle $T$-matrix plus exchange (TPPX) resums repeated pair scattering, and a modified $GW$ approximation (m$GW$) resums particle--hole chains. The dynamically screened ladder (DSL) combines both and closes the hierarchy of reduced density matrices by neglecting connected three-particle correlations. For all three schemes we derive equations of motion that scale linearly with the propagation time. The G1--G2 scheme propagates the equal-time two-particle correlator, and the real-time Dyson expansion gives the retarded and lesser Green's functions. From these we obtain spectral functions and the retarded self-energy, both during the dynamics and in the steady state. We benchmark all schemes against the exact Lindblad dynamics of spin-$\tfrac12$ fermions with on-site pair loss on a single site, a $2\times2$ plaquette, and an impurity coupled to a non-Markovian bath. The DSL is exact on a single site and conserves the total spin. It reproduces the quantum Zeno crossover of the loss and the frequency dependence of the impurity self-energy.

\end{abstract}

\maketitle

\section{Introduction}
\label{sec:intro}
Two-body loss is ubiquitous in ultracold gases, where inelastic collisions, chemical reactions or photoassociation remove atoms and molecules in pairs~\cite{Ospelkaus2010,Ni2010,Yan2013,Tomita2017,Tomita2019}. Strong loss suppresses itself: in this continuous quantum Zeno regime the lifetime of the gas grows with the loss rate, and the remaining particles become effectively hard-core and strongly correlated~\cite{MisraSudarshan1977,Syassen2008,GarciaRipoll2009,Zhu2014,Rosso2023}. For spinful fermions the loss conserves the total spin, so it stabilizes dark, entangled steady states~\cite{FossFeig2012,Sponselee2018} and can reverse the sign of magnetic correlations~\cite{Honda2023}. Local loss has also been introduced into mesoscopic transport channels~\cite{Corman2019,HuangQPC2023,Froml2019,Visuri2022}, including pairwise loss in a superfluid junction~\cite{Huang2025}. More generally, engineered dissipation prepares entangled states and many-body phases that unitary dynamics cannot reach~\cite{Poyatos1996,Diehl2008,Kraus2008,Verstraete2009}, with nonequilibrium universality classes of their own~\cite{Sieberer_2016,sieberer2023}, and baths that break detailed balance stabilize nonthermal steady states~\cite{Lange2018,Ulcakar2025}, even superconductivity above the equilibrium critical temperature~\cite{Lunkin2026}. Pair loss is a resource or a limitation also outside atomic physics: in superconducting circuits, engineered two-photon loss of a microwave resonator stabilizes bosonic cat qubits~\cite{Mirrahimi2014,Leghtas2015,Lescanne2020,Putterman2025}, whereas in semiconductors exciton--exciton annihilation is an efficient nonlinear decay channel that limits the exciton density~\cite{Kumar2014,Mouri2014,Sun2014}. In all these settings the loss does more than remove particles: it is a source of correlations.

For a Markovian bath, these dynamics are described, in principle exactly, by the Lindblad master equation, the most general generator of a Markovian evolution of the density matrix~\cite{Lindblad1976,GKS1976,BreuerPetruccione2002}. Its many-body solution, however, is hard~\cite{Daley2014,Weimer2021,Fazio2025}: the density matrix lives in a space whose dimension is the square of the Hilbert-space dimension. Numerically exact quantum trajectories~\cite{Dalibard1992,Plenio1998} and tensor networks~\cite{Verstraete2004,Zwolak2004} are limited by system size or entanglement. For two-body loss, exact solutions exist for two particles~\cite{Marche2024} and for integrable one-dimensional models~\cite{Nakagawa2021,Yamamoto2022}, and the strong-loss limit leads to effective non-Hermitian, kinetic and hydrodynamic descriptions~\cite{GarciaRipoll2009,Rosso2022,Rosso2023,Bouchoule2020}, including rate equations for time-dependent generalized Gibbs ensembles~\cite{Lange2018,Rossini2021}. Keldysh field theory provides a systematic language for Lindbladians~\cite{Sieberer_2016,sieberer2023,Kamenev_2011,Thompson2023}, but diagrammatic treatments of two-body loss have so far stopped at the lowest self-consistent order~\cite{Kakimoto2025} or at rate and kinetic equations~\cite{Huang2023,Gerbino2025}. 

Pair loss also generates strong correlations in quantum impurities. Strong pair loss on a noninteracting level coupled to a Fermi sea turns it into an infinite-$U$ Anderson impurity whose Kondo resonance competes with the residual loss~\cite{stefanini_dissipative_2024,qu_variational_2024}. This regime has been treated with the non-crossing approximation~\cite{stefanini_dissipative_2024,Vanhoecke2026}, variational trajectories~\cite{qu_variational_2024}, and a near-exact influence-matrix method~\cite{sonner_semigroup_2025}, each covering part of the crossover from weak to strong loss. Beyond steady states, there is growing interest in driving such systems and in manipulating the states that the dissipation itself creates, which requires transient dynamics and spectra on the same footing.

For closed systems, nonequilibrium Green's functions (NEGF)~\cite{Kadanoff1962Book,Baym1961,Keldysh1965,Danielewicz1984,SvL2013,BalzerBook} treat transient dynamics and spectra on the same footing. They scale polynomially with system size, respect conservation laws, and improve systematically through Feynman diagrams, up to the $T$-matrix and $GW$ ladders needed for strong correlations and dynamical screening~\cite{Hedin1965,Schlunzen2020}. The Kadanoff--Baym equations (KBE) scale cubically with the propagation time, which is prohibitive for steady states reached only after long times. The generalized Kadanoff--Baym ansatz (GKBA)~\cite{GKBA_original,TGW,latini_charge_2014} reduces the scaling to quadratic, and the G1--G2 scheme~\cite{G1_G2,Joost2020} to linear, by propagating the one-particle density matrix together with the equal-time two-particle correlator, also for the dynamically screened ladder (DSL)~\cite{Joost2022DSL}, which has no self-energy of its own. Equal-time schemes do not give spectra, and after the GKBA the spectral function is only of mean-field quality~\cite{PavlyukhTuovinen2025}. The real-time Dyson expansion (RTDE)~\cite{Reeves2024,Reeves_JCTC2025,Blommel2026RTDE} restores the correlated retarded Green's function $G^R(t,t')$ at time-linear cost, so far for second-Born and $GW$ self-energies~\cite{Schroedter2026RTDE}. It was shown that this machinery carries over to Lindblad dynamics~\cite{Stefanucci2024}: the Lindblad equation maps exactly onto a contour-ordered evolution under an open-system Hamiltonian, so that the KBE and diagrammatic perturbation theory hold for many-body jump operators; earlier perturbative work had treated correlated gain and loss in photonic systems~\cite{MullerStace2017}. The interaction lines generated by many-body jump operators and the corresponding diagrammatic perturbation theory were introduced in Ref.~\cite{Blommel2026}, and the approach also gives excitonic spectra of open systems~\cite{Zhang2026}. Two-body loss and gain enter as an interaction line that is instantaneous in real time but couples the forward and backward branches of the contour. Reference~\cite{Kakimoto2025} identified the particle--particle bubble insertion of this line but discarded it as a renormalization of the bath.

The DSL closes the hierarchy of reduced density matrices by neglecting the connected three-particle correlation, $C_3 = 0$. This truncation has a long history in time-dependent density-matrix theory of nuclei~\cite{WangCassing1985,Tohyama2020}, in the cluster expansion of semiconductor optics~\cite{Kira2006PQE,KiraKoch2011}, and in quantum kinetic theory~\cite{Bonitz2016}; for Lindblad master equations it is the second-order cumulant expansion of quantum optics~\cite{Kramer2015,Plankensteiner2022}, and time-dependent two-particle reduced-density-matrix theory goes beyond it with approximate reconstructions of $C_3$~\cite{Lackner2015,Lackner2017,Donsa2023}. Such closures can violate the positivity of the reduced density matrices and become unstable~\cite{Akbari2012,Joost2022DSL}, truncated cumulant expansions diverge where higher-order correlations matter, also at higher truncation order~\cite{Young2018,SanchezBarquilla2020,FowlerWright2023}, and purification restores stability in many cases~\cite{Mazziotti2002,Lackner2015,Lackner2017,Joost2022DSL,Pescoller2025}. Two-time versions give response functions of closed systems~\cite{TohyamaGong1989,Tohyama2020,SchuckTohyama2016PRB}, spectra of Lindblad spin and bosonic models through the quantum regression theorem~\cite{Plankensteiner2022,Kirton2018}, and Green's functions in impurity physics~\cite{Zubarev1960,Hubbard1963,Meir1993}. The RTDE of Sec.~\ref{sec:DSL} is the dissipative counterpart of these closures for two-body loss and gain, derived from the open-system Hamiltonian.

What is missing is a systematically improvable many-body theory of the few-body correlators that resums the correlations generated by the loss. It should apply equally to transient, driven and steady-state dynamics and give access to spectral properties. In this work, we develop such a theory for two-body loss and gain with NEGF, and we show that it captures the strong correlations that the two-body coupling to the bath generates, in both the dynamics and the spectra. We derive three ladder resummations of the two-body loss and gain vertex, (i) the particle--particle $T$-matrix plus exchange (TPPX), which sums repeated pair scattering, (ii) a modified $GW$ approximation (m$GW$), which sums particle--hole chains and is the dissipative analogue of the Coulomb $GW$ approximation, and (iii) the DSL, in which the rungs of both ladders act on a single two-particle correlator. Their resummed vertices inherit the branch-crossing structure of the dissipative interaction line, which is where they differ from their closed-system counterparts. For all three we derive equations of motion that scale linearly with the propagation time: G1--G2 equations for the equal-time two-particle correlator, and RTDE equations, beyond the second-Born and $GW$ forms available for Coulomb interactions~\cite{Reeves2024,Schroedter2026RTDE}, that give the retarded and lesser Green's functions, the spectral function and the retarded self-energy, during the dynamics and in the steady state. We benchmark all schemes against exact Lindblad dynamics on a single site, where the DSL is exact, on a $2\times2$ plaquette with local pair loss, and on an impurity with pair loss coupled to a small bath of Lindblad pseudomodes~\cite{tamascelli_nonperturbative_2018,huang_coupled_2026}. The DSL is the most accurate of the schemes: it reproduces the quantum Zeno crossover of the loss and the frequency dependence of the impurity self-energy.

In Sec.~\ref{sec:framework} we map the Lindblad dynamics onto the Keldysh contour. In Sec.~\ref{sec:FRules} we formulate the diagrammatic perturbation theory, the mean-field (MF) approximation (Sec.~\ref{sec:MF}) and the time-linear schemes (Sec.~\ref{sec:GKBA}). In Secs.~\ref{sec:PP}, \ref{sec:PH} and~\ref{sec:DSL} we derive TPPX, m$GW$ and the DSL, and in Sec.~\ref{sec:results} we present the benchmarks.

\section{Theoretical Framework}\label{sec:framework}

The Lindblad equation is the standard equation of motion for Markovian open quantum systems~\cite{Lindblad1976}%
, and it is used to describe a wide range of phenomena in dissipative quantum dynamics. It has been shown~\cite{Stefanucci2024,Blommel2026} that it is possible to extend the NEGF formalism, and all of the theoretical machinery that comes with it, to directly describe Lindblad dynamics  in terms of reduced quantities, the few-body correlators.
This is achieved by mapping the non-unitary density matrix evolution onto the Keldysh contour.

In the following subsections, we will establish the building blocks of this theory. We begin by mapping the dynamics to a contour-dependent open-system Hamiltonian. With this Hamiltonian defined, we introduce the relevant contour Green's functions and derive the real-time Lindblad--Kadanoff--Baym equations (LKBE). In Sec.~\ref{sec:FRules}, we establish the Feynman rules for our diagrammatic expansion and evaluate the baseline mean-field theory, providing the necessary groundwork for the higher-order ladder resummations, which we will show capture strongly correlated spectral features.

\subsection{Lindblad Dynamics on the Keldysh Contour}
The starting point of our formalism is the Lindblad master equation for the many-body density matrix $\hat{\rho}$ (we set $\hbar = 1$),
\begin{equation}
\frac{d\hat{\rho}}{dt} = -i[\hat{H}, \hat{\rho}]_{-} + 2\hat{L}_{\gamma}\hat{\rho}\hat{L}^{\dagger}_{\gamma} - \hat{L}^{\dagger}_{\gamma}\hat{L}_{\gamma}\hat{\rho} - \hat{\rho}\hat{L}^{\dagger}_{\gamma}\hat{L}_{\gamma}, \label{eq:LIND}
\end{equation}
where $\hat{H}$ is the Hamiltonian of the closed system and $\hat{L}_{\gamma}$ are the jump operators encoding the system-bath coupling, where $\gamma$ is the bath index accounting for the possibility of multiple sources or sinks, summed over in Eq.~\eqref{eq:LIND}. Here and throughout, repeated bath index and spin-orbital indices are summed over.
While the master equation naturally describes non-unitary time evolution, solving it directly for interacting many-body systems is difficult: the density matrix lives in a space whose dimension is the square of the Hilbert-space dimension, which itself grows exponentially with the number of spin-orbitals. Direct integration is therefore restricted to a few sites, and quantum trajectories and tensor networks are limited by system size or entanglement (Sec.~\ref{sec:intro}).
To circumvent this, we will map the Lindblad dynamics onto an effective open-system Hamiltonian defined on the Keldysh contour $\mathcal{C} = \{0, \infty\} \cup \{\infty, 0\}$. Like the Hamiltonians used in nonequilibrium dynamical mean-field theory~\cite{Canovi2014} and for full counting statistics~\cite{Levitov1996,Esposito2009}, this effective Hamiltonian will be contour-dependent.

The system-bath coupling in Eq.~\eqref{eq:LIND} can be decomposed into distinct one-body and two-body processes based on the number of field operators, $\hat{d}^{\dagger}_n$ ($\hat{d}_n$), that create (annihilate) a particle in spin-orbital $n$ within each jump operator $\hat{L}_\gamma$. \emph{One-body} jump operators describe the incoherent insertion or removal of a single particle via loss into or gain from a Markovian bath. \emph{Two-body} jump operators instead describe the correlated insertion or removal of a pair of particles, as arises for example in two-body loss from inelastic collisions or pair-creation-type gain processes. Table~\ref{tab:jump_operators} summarizes the standard forms of these one-body and two-body jump operators in terms of their coefficients, $a^\gamma_n(t)$, $b^\gamma_n(t)$, $a^\gamma_{mn}(t)$, and $b^\gamma_{mn}(t)$, whose lower indices
label the spin-orbitals acted upon by the corresponding field operators. We also fix the exchange symmetry of the two-body jump operators: $a^\gamma_{mn} = \xi a^\gamma_{nm}$ ($b^\gamma_{mn} = \xi b^\gamma_{nm}$) which is enforced by particle statistics, with $\xi = +1$ for bosons and $\xi = -1$ for fermions. The two-body tensors of Table~\ref{tab:jump_operators} inherit it in each index pair,

\begin{equation}
\vee_{iklj} = \xi\vee_{kilj} = \xi\vee_{ikjl} = \vee_{kijl},
\label{eq:veeexch}
\end{equation}
and likewise for $\wedge$.

\begin{table}[htpb]
\centering
\caption{Summary of one-body and two-body jump operators and their corresponding real-time rate matrices and interaction tensors.}
\label{tab:jump_operators}
\begin{tabular}{lll}
\hline\hline
Jump Process & Operator $\hat{L}_\gamma(t)$ & Real-Time Tensor \\
\hline
One-Body Loss & $a^\gamma_n(t) \hat{d}_n$ & $\ell^>_{mn}(t) = a_m^{\gamma*}(t)a_n^\gamma(t)$ \\
One-Body Gain & $b^{\gamma*}_n(t) \hat{d}_n^\dagger$ & $\ell^<_{mn}(t) = b_m^{\gamma*}(t)b_n^\gamma(t)$ \\
Two-Body Loss & $a^\gamma_{mn}(t) \hat{d}_m\hat{d}_n$ & ${\vee}_{iklj}(t) = 2a_{ki}^{\gamma*}(t)a_{lj}^\gamma(t)$ \\
Two-Body Gain & $b^{\gamma*}_{nm}(t) \hat{d}_m^\dagger\hat{d}_n^\dagger$ & ${\wedge}_{iklj}(t) = 2b_{ki}^{\gamma*}(t)b_{lj}^\gamma(t)$ \\
\hline\hline
\end{tabular}
\end{table}

Crucially, the dissipator in Eq.~\eqref{eq:LIND} enters only through the bilinear combinations of jump operators $\hat{L}_\gamma\hat{\rho}\hat{L}_\gamma^\dagger$ and $\hat{L}_\gamma^\dagger\hat{L}_\gamma$, that is, the jump operators always appear in pairs. This observation already anticipates the structure of the effective contour Hamiltonian we derive below: one-body jump operators, being linear in the system field operators, generate quadratic contributions when paired, which will lead to a non-Hermitian renormalization of the quadratic Hamiltonian. Two-body jump operators, being quadratic in the field operators, generate quartic terms which we will show can be interpreted as additional two-body interactions in the open-system Hamiltonian. Table~\ref{tab:jump_operators} also lists, for each jump process, the associated ``real-time tensor,'' a bilinear (one-body) or quadrilinear (two-body) contraction of the $a^\gamma$, $b^\gamma$ coefficients over the bath index $\gamma$. As we show next, these are precisely the objects that dress the contour Hamiltonian, appearing as effective rate matrices and interaction tensors that will play a central role in the diagrammatic theory developed in later sections.

Direct calculation shows that the Lindblad equation, Eq.~\eqref{eq:LIND}, is exactly equivalent to the contour-ordered evolution generated by the open-system Hamiltonian $\hat H(z)$ on the Keldysh contour~\cite{Stefanucci2024}
\begin{align}
\hat{H}(z) &= \left[ h_{{\rm eff},mn}(z) - is(z)V_{mn}(t) \right] \hat{d}_m^\dagger(z^+)\hat{d}_n(z) \nonumber \\
&\quad - 2i \ell_{mn}(\bwz) \hat{d}_m^\dagger(z^+)\hat{d}_n(\bwz) \nonumber \\
&\quad + \frac{1}{2}\int_\mathcal{C} d\bar{z}\, \big[{\vee}_{iklj}(z, \bar{z}) + {\wedge}_{iklj}(z, \bar{z})\big] \nonumber \\
&\quad\quad \times \hat{d}^{\dagger}_{i}(z^{+})\hat{d}^{\dagger}_{k}(z^{+})\hat{d}_{l}(\bar{z})\hat{d}_{j}(\bar{z}). \label{eq:OSH_total}
\end{align}
Here $z$ denotes a contour-time argument, with $z = t_+$ ($z = t_-$) placing the argument at real time $t$ on the backward (forward) branch.  We use the symbol $\bwz$ for the contour point at the same real time as $z$ but on the opposite leg of the contour i.e.~$\bwz = t_\mp$ for $z = t_\pm$.  The superscript $z^+$ is an infinitesimal forward contour shift enforcing proper contour ordering. $s(z) = \theta_-(z) - \theta_+(z)$ and $\theta_\pm(z)$ are the contour step and Heaviside functions: $\theta_-(z)$ ($\theta_+(z)$) equals $1$ for $z$ on the forward (backward) branch and $0$ otherwise, so that $s(z) = +1$ on the forward and $-1$ on the backward branch.

The first two lines contain the quadratic sector of the open-system Hamiltonian. The modified single-particle Hamiltonian matrix
\begin{equation}
h_{{\rm eff},mn}(z) \equiv h_{mn}(t) - is(z)[\ell^>_{mn}(t) + \xi\ell^<_{mn}(t)]
\end{equation}
dresses the bare Hermitian matrix of the system $h_{mn}(t)$ with an anti-Hermitian, branch-dependent term built from the one-body loss and gain rates of Table~\ref{tab:jump_operators}; this is the non-Hermitian effective Hamiltonian of the quantum-jump/no-click trajectory picture~\cite{Dalibard1992,Plenio1998,Daley2014}. The second line is an inter-branch term, coupling $z$ to $\bwz$ through the one-body jump matrix
\begin{equation}
\ell_{mn}(z) \equiv \theta_-(z)\ell^>_{mn}(t) - \xi\theta_+(z)\ell^<_{mn}(t),
\end{equation}
which encodes the ``recycling'' term $2\hat{L}_\gamma\hat{\rho}\hat{L}_\gamma^\dagger$ of the dissipator. Because this term sandwiches $\hat{\rho}$ between $\hat{L}_\gamma$ and $\hat{L}_\gamma^\dagger$, it cannot be expressed as an operator acting on a single branch of the contour, necessitating the explicit inter-branch coupling that $h_{{\rm eff},mn}(z)$ alone does not capture.  Finally, $V_{mn}(t) = 2{\wedge}_{mjnj}(t)$, with the repeated spin-orbital index $j$ summed over, is a one-body shift generated by normal-ordering the field operators from the two-body gain operators.
  As we show in Sec.~\ref{sec:MF}, the one-body shift $V_{mn}$ cancels against the mean-field self-energy of the two-body gain, Eq.~\eqref{eq:Vcancel}, and appears in no equation of motion.  Normal ordering the one-body and two-body gain operators also produces the scalar term $-is(z)[\ell^<_{mm}(t) + \xi\wedge_{mnmn}(t)]$, which commutes with all field operators and is non-zero when integrated over the contour; we drop this term as for all averaged quantities it is cancelled by the vacuum-bubble diagrams in the partition function $Z$ (see the Supplemental Material of Ref.~\cite{Blommel2026}).

The last two lines of Eq.~\eqref{eq:OSH_total} contain the quartic sector, encoding two-body loss and gain through the two-contour-argument tensors
\begin{align}
\vee_{iklj}(z, \bar{z}) &= \vee_{iklj}(t)\left[ - is(z)\delta(z, \bar{z}) - 2i\theta_{+}(z)\delta(\bwz, \bar{z}) \right]\label{eq:vee}, \\
\wedge_{iklj}(z, \bar{z}) &= \wedge_{iklj}(t)\left[ - is(z)\delta(z, \bar{z}) + 2i\theta_{-}(z)\delta(\bwz, \bar{z}) \right]\label{eq:wedge}.
\end{align}
Each tensor splits into two distinct pieces, mirroring the split already seen in the one-body sector. The first term in each bracket, proportional to $\delta(z, \bar{z})$, is diagonal on the contour: it connects operators evaluated on the same branch, exactly as an ordinary Hermitian two-body interaction would, and is weighted by the branch sign $s(z)$ in direct analogy to $h_{{\rm eff},mn}(z)$. The second term, proportional to $\delta(\bwz, \bar{z})$, connects $z$ to its opposite-branch partner $\bwz$, serving as the two-body counterpart to the inter-branch coupling $\ell_{mn}(\bwz)$ in the quadratic sector. It similarly originates from the Lindblad recycling term $2\hat{L}_\gamma\hat{\rho}\hat{L}_\gamma^\dagger$. Despite this contour non-locality, both delta functions enforce strict locality in real time $t$; the two-body jump processes therefore remain instantaneous and memoryless in real time, exactly as required of a Markovian dissipator.

\subsection{Contour Green's Functions and the LKBE}
Having constructed the open-system Hamiltonian $\hat{H}(z)$ of Eq.~\eqref{eq:OSH_total}, we now turn to the central object this Hamiltonian allows us to compute: the single-particle nonequilibrium Green's function. Defined on the Keldysh contour as $G_{ij}(z, z') = -i\langle\mathcal{T}_\mathcal{C}\hat{d}_i(z)\hat{d}_j^\dagger(z')\rangle$, where the contour-ordering operator $\mathcal{T}_\mathcal{C}$ arranges the operators by the position of their arguments along the contour.
The Green's function contains all the information necessary to evaluate single-particle observables, and its equation of motion derived directly from $\hat{H}(z)$ will be our main computational tool for the remainder of this work. For brevity, spin-orbital indices are omitted in the following expressions, with all products implicitly understood as matrix multiplication over these internal degrees of freedom.
By projecting the contour arguments onto the real-time axis, we obtain the standard real-time components. The lesser and greater Green's functions are defined by how their time arguments lie on the contour branches,
\begin{align}
G^<(t,t') &= G(t_-,t'_+), \\
G^>(t,t') &= G(t_+,t'_-),
\end{align}
and describe the physical particle and hole propagation, respectively. From these, one constructs the retarded and advanced components,
\begin{align}
G^\text{R}(t,t') &= \theta(t - t') \left[ G^>(t,t') - G^<(t,t') \right], \\
G^\text{A}(t,t') &= -\theta(t' - t) \left[ G^>(t,t') - G^<(t,t') \right],
\end{align}
where $\theta(t - t')$ is the real-time Heaviside step function, equal to $1$ for $t > t'$ and zero otherwise.

The Lindblad evolution preserves Hermiticity, so that the Green's function obeys the contour-reflection symmetry

\begin{equation}
G(z,z') = -G^\dagger(\bwz',\bwz).
\label{eq:Greflectsymm}
\end{equation}
It also preserves the trace of $\hat{\rho}$. Operators on the forward (backward) branch act on $\hat{\rho}$ from the left (right), so in a contour-ordered average all evolution after the latest real time of any operator cancels between the two branches, and, by the cyclic property of the trace, the operator at that latest time can be placed on either branch. For the Green's function this gives the Keldysh symmetry,

\begin{equation}
    \begin{aligned}
        G(z,z') &= G(\bwz,z') \quad \text{for}\quad t>t',\\
        G(z,z') &= G(z,\bwz') \quad \text{for}\quad t<t',
    \end{aligned}\label{eq:KeldyshSymm}
\end{equation}
that is, $G$ does not depend on the branch of its later argument; the two lines are mapped onto each other by Eq.~\eqref{eq:Greflectsymm}. In components, with the time-ordered and anti-time-ordered functions $G^\mathrm{T}(t,t') \equiv G(t_-,t'_-)$ and $G^{\bar{\mathrm{T}}}(t,t') \equiv G(t_+,t'_+)$, Eq.~\eqref{eq:KeldyshSymm} is equivalent to

\begin{align}
G^\mathrm{T} &= G^< + G^R = G^> + G^A, \label{eq:GTrel}\\
G^{\bar{\mathrm{T}}} &= G^> - G^R = G^< - G^A, \label{eq:GTbarrel}
\end{align}
for $t\neq t'$. These relations are standard for closed systems; here they follow from the trace preservation of the Lindblad evolution. The other two-time functions of this work have the same symmetry, which we state for each where it is used.

The dynamics of $G$ follow from an equation of motion built directly from $\hat{H}(z)$. Were $\hat{H}(z)$ purely quadratic, this equation would close exactly on the single-particle level~\cite{Prosen2008,Barthel2022}, as it does for a non-interacting Hermitian Hamiltonian. The quartic terms generated by two-body loss and gain, however, couple $G$ to the two-particle Green's function, which in turn couples to the three-particle Green's function, and so on, in the Martin--Schwinger hierarchy~\cite{MartinSchwinger1959,SvL2013}.

\subsubsection{Mean-field and correlation self-energies}
\label{sec:MF}

To obtain a closed equation for $G$ alone, the Martin--Schwinger hierarchy must be truncated. We first write its lowest member, the equation of motion of $G$. Since every term of $\hat{H}(z)$ in Eq.~\eqref{eq:OSH_total} has its creation operators at $z^+$, the derivative of $\hat{d}_i(z)$ along the contour is its commutator with $\hat{H}(z)$~\cite{SvL2013}. The first two lines contribute $[h_{\rm eff}(z) - is(z)V(t)]_{ij}\hat{d}_j(z)$ and $-2i\ell_{ij}(\bwz)\hat{d}_j(\bwz)$. In the quartic sector, the commutator with the two creation operators gives two terms, which are equal by the exchange symmetry of Eq.~\eqref{eq:veeexch}. The result is
\begin{equation}
\begin{aligned}
&\Big[i\frac{d}{dz} - h_{\rm eff}(z) + is(z)V(t)\Big]_{ij}G_{jn}(z,z')\\
&\quad + 2i\ell_{ij}(\bwz)G_{jn}(\bwz,z') = \delta_{in}\delta(z,z')\\
&\quad\quad + i\int_\mathcal{C}d\bar{z}\,[\vee+\wedge]_{iklj}(z,\bar{z})\,G_{2,ljkn}(\bar{z},\bar{z},z^+,z'),
\end{aligned}
\label{eq:EOMG2}
\end{equation}
with the two-particle Green's function
\begin{equation}
\begin{aligned}
G_{2,slab}(z_1,z_2,\bar{z}_2,\bar{z}_1) &= (-i)^2\big\langle\mathcal{T}_\mathcal{C}\,\hat{d}_s(z_1)\hat{d}_l(z_2)\\
&\qquad\times\hat{d}^\dagger_a(\bar{z}_2)\hat{d}^\dagger_b(\bar{z}_1)\big\rangle,
\end{aligned}
\label{eq:G2def}
\end{equation}
with operators at equal contour arguments ordered as written. The last term of Eq.~\eqref{eq:EOMG2} defines the full self-energy $\Sigma_{\rm tot}$ through
\begin{equation}
\begin{aligned}
&\int_\mathcal{C}d\bar{z}\,\Sigma_{{\rm tot},ij}(z,\bar{z})G_{jn}(\bar{z},z')\\
&\quad\equiv i\int_\mathcal{C}d\bar{z}\,[\vee+\wedge]_{iklj}(z,\bar{z})\,G_{2,ljkn}(\bar{z},\bar{z},z^+,z').
\end{aligned}
\label{eq:Sigmatotdef}
\end{equation}

We split the two-particle Green's function into its Hartree--Fock part, the (anti)symmetrized product of two Green's functions, and a connected remainder $G^{\rm c}_2$,
\begin{equation}
\begin{aligned}
G_{2,slab}(z_1,z_2,\bar{z}_2,\bar{z}_1) &= G_{sb}(z_1,\bar{z}_1)G_{la}(z_2,\bar{z}_2)\\
&\quad + \xi\,G_{sa}(z_1,\bar{z}_2)G_{lb}(z_2,\bar{z}_1)\\
&\quad + G^{\rm c}_{2,slab}(z_1,z_2,\bar{z}_2,\bar{z}_1).
\end{aligned}
\label{eq:G2HF}
\end{equation}
The remainder vanishes when $\hat{H}(z)$ is quadratic and the initial state is Gaussian; at equal times it is the two-particle cumulant of Sec.~\ref{sec:DSLclosure}. Inserted into Eq.~\eqref{eq:Sigmatotdef}, the two products of Eq.~\eqref{eq:G2HF} give $G_{ln}(\bar{z},z')G_{jk}(\bar{z},z^+) + \xi G_{lk}(\bar{z},z^+)G_{jn}(\bar{z},z')$, the dissipative Hartree and Fock terms; they define the mean-field self-energy $\Sigma^{\rm MF}_{ij}(z,\bar{z}) = 2\xi i[\vee+\wedge]_{iklj}(z,\bar{z})G_{lk}(\bar{z},z^+)$. The connected remainder defines the correlation self-energy $\Sigma$,
\begin{equation}
\begin{aligned}
&\int_\mathcal{C}d\bar{z}\,\Sigma_{ij}(z,\bar{z})G_{jn}(\bar{z},z')\\
&\quad\equiv i\int_\mathcal{C}d\bar{z}\,[\vee+\wedge]_{iklj}(z,\bar{z})\,G^{\rm c}_{2,ljkn}(\bar{z},\bar{z},z^+,z'),
\end{aligned}
\label{eq:Sigmacorrdef}
\end{equation}
an object non-local in time that packages the effect of all higher-order correlations back into the single-particle equation of motion. The full self-energy is
\begin{equation}
\Sigma_{\rm tot}(z,z') = \Sigma^{\rm MF}(z,z') + \Sigma(z,z'),
\label{eq:Sigmasplit}
\end{equation}
and from here on $\Sigma$ without a superscript denotes the correlation self-energy. Since $\Sigma$ has no part local in real time, its retarded component is $\Sigma^R(t,t') = \theta(t-t')[\Sigma^>(t,t') - \Sigma^<(t,t')]$, with no singular term. Its diagrammatic expansion in the loss and gain tensors $\vee$ and $\wedge$ is developed in Sec.~\ref{sec:FRules}, where $\Sigma^{\rm MF}$ is the sum of the first-order diagrams and $\Sigma$ the sum of all diagrams beyond first order.

The Hartree--Fock term is local in real time, because the delta functions of Eqs.~\eqref{eq:vee} and~\eqref{eq:wedge} remove the integral over $\bar{z}$: for any function $f$ on the contour,
\begin{equation}
\begin{aligned}
\int_\mathcal{C}d\bar{z}\,[\vee+\wedge](z,\bar{z})f(\bar{z}) &= -is(z)[\vee+\wedge](t)f(z)\\
&\quad - 2i[\vee\theta_+(z) - \wedge\theta_-(z)](t)f(\bwz).
\end{aligned}
\label{eq:Xint}
\end{equation}
The inter-branch part of the loss thus acts when the creation operator is on the backward branch and that of the gain when it is on the forward branch; these are the two orderings of the recycling term $2\hat{L}_\gamma\hat{\rho}\hat{L}^\dagger_\gamma$, with forward-branch operators to the left and backward-branch operators to the right of $\hat{\rho}$. With $f(\bar{z}) = 2\xi i\,G_{lk}(\bar{z},z^+)G_{jn}(\bar{z},z')$, Eq.~\eqref{eq:Xint} gives the Hartree--Fock term of the equation of motion,
\begin{equation}
\begin{aligned}
    &\int_\mathcal{C} d\bar{z}\,\Sigma^\mathrm{MF}_{ij}(z,\bar{z})G_{jn}(\bar{z},z') \\
    &= 2\xi[\vee+\wedge]_{iklj}(t)s(z)G_{lk}(z,z^+)G_{jn}(z,z') \\
    &\quad+ 4\xi[\vee\theta_+(z)-\wedge\theta_-(z)]_{iklj}(t)G_{lk}(\bwz,z^+)G_{jn}(\bwz,z').
\end{aligned}
\label{eq:SigmaMFint}
\end{equation}
Its first term connects operators on the same branch, and its second term couples the two branches.

The equal-time Green's functions in Eq.~\eqref{eq:SigmaMFint} are density matrices. We write them using the greater and lesser density matrices $\rho^\gtrless_{ij}(t) \equiv \xi iG_{ij}^\gtrless(t,t)$; the lesser one is the one-particle reduced density matrix (1RDM), $\rho\equiv\rho^<$, and the greater one is $\rho^> = \xi(\mathds{1}+\xi\rho)$, where $\mathds{1}+\xi\rho$ is the hole density matrix $\mathds{1}-\rho$ for fermions and the Bose-enhancement factor $\mathds{1}+\rho$ for bosons. By Eq.~\eqref{eq:KeldyshSymm}, $G(z,z^+) = -i\xi\rho^<(t)$ on either branch, while $G(\bwz,z^+)$ is $-i\xi\rho^<(t)$ for $z$ on the backward branch and $-i\xi\rho^>(t)$ for $z$ on the forward branch. In the inter-branch term, which carries the recycling part of the dissipator, the loss tensor is therefore contracted with $\rho^<$ and the gain tensor with $\rho^>$. These contractions define the mean-field rates

\begin{gather}
    \begin{aligned}
        \ell^{<,\mathrm{MF}}_{ij}(t) &= \ell^<_{ij}(t) + 2\xi{\wedge}_{iklj}(t)\rho^>_{lk}(t),\\
        \ell^{>,\mathrm{MF}}_{ij}(t) &= \ell^>_{ij}(t) + 2{\vee}_{iklj}(t)\rho^<_{lk}(t),
    \end{aligned}
    \label{eq:MFrates}
\end{gather}
the one-body rates of Table~\ref{tab:jump_operators} renormalized by the two-body loss and gain. Like $\ell^\gtrless$, they are Hermitian, so the mean field renormalizes particle lifetimes and not single-particle energy levels. The mean-field part of the gain rate, $\ell^{<,\rm MF}-\ell^<$, is proportional to $\mathds{1}+\xi\rho$: for fermions the insertion of particle pairs is blocked by occupied states, and for bosons it is enhanced by them. The mean-field part of the loss rate, $\ell^{>,\rm MF}-\ell^>$, is proportional to the particle density matrix, since two-body extraction scales with the number of particles present. Replacing $\ell^\gtrless$ by $\ell^{\gtrless,\rm MF}$ in $h_{\rm eff}$ and $\ell$ gives

\begin{align}
h^{\rm MF}_{\rm eff}(z) &\equiv h(t) - is(z)[\ell^{>,\rm MF}(t) + \xi\ell^{<,\rm MF}(t)], \label{eq:heffMF}\\
\ell^{\rm MF}(z) &\equiv \theta_-(z)\ell^{>,\rm MF}(t) - \xi\theta_+(z)\ell^{<,\rm MF}(t). \label{eq:ellMF}
\end{align}
In terms of these, the Hartree--Fock term, Eq.~\eqref{eq:SigmaMFint}, is simply

\begin{equation}
\begin{aligned}
&\int_\mathcal{C}d\bar{z}\,\Sigma^{\rm MF}(z,\bar{z})G(\bar{z},z')\\
&\quad= \big[h^{\rm MF}_{\rm eff}(z) - h_{\rm eff}(z) + is(z)V(t)\big]G(z,z')\\
&\quad\quad- 2i\big[\ell^{\rm MF}(\bwz) - \ell(\bwz)\big]G(\bwz,z').
\end{aligned}
\label{eq:Vcancel}
\end{equation}
The mean field thus replaces $h_{\rm eff}$ and $\ell$ by their mean-field counterparts.

\subsubsection{Equations of motion}
\label{sec:EOM}
Starting from Eq.~\eqref{eq:EOMG2} and moving its mean-field part, Eq.~\eqref{eq:Vcancel}, to the left-hand side, we obtain the equations of motion on the contour
\begin{align}
\begin{split}
&\left[ i\frac{d}{dz} - h^{\rm MF}_{\rm eff}(z) \right] G(z, z') + 2i\ell^{\rm MF}(\bwz)G(\bwz, z') \\ &\quad\quad= \delta(z, z') + \int_\mathcal{C} d\bar{z}\, \Sigma(z, \bar{z}) G(\bar{z}, z'),\label{eq:KBEcontZ}
\end{split}\\
\begin{split}
&G(z, z') \left[ -i\frac{\overleftarrow{d}}{dz'} - h^{\rm MF}_{\rm eff}(z') \right] - 2iG(z, \bwz')\ell^{\rm MF}(z') \\ &\quad\quad= \delta(z, z') + \int_\mathcal{C} d\bar{z}\, G(z, \bar{z}) \Sigma(\bar{z}, z'),\label{eq:KBEcontZp}
\end{split}
\end{align}
for the first and second time arguments, respectively. The second follows from the first by Hermitian conjugation: the correlation self-energy obeys the contour-reflection symmetry of Eq.~\eqref{eq:Greflectsymm}, $\Sigma(z,z') = -\Sigma^\dagger(\bwz',\bwz)$, the effective Hamiltonian matrix obeys $[h^{\rm MF}_{\rm eff}(z)]^\dagger = h^{\rm MF}_{\rm eff}(\bwz)$, and the inter-branch matrix is Hermitian, $[\ell^{\rm MF}(z)]^\dagger = \ell^{\rm MF}(z)$.

The real-time equations of motion for the Keldysh components follow from projecting the contour equations onto the forward and backward branches via Langreth's rules~\cite{Langreth1976,SvL2013}, which apply here because $G$ and $\Sigma$ have the Keldysh symmetry of Eq.~\eqref{eq:KeldyshSymm}. The only subtlety lies in the inter-branch term containing $\ell$, since $\bwz$ places an argument on the branch opposite to $z$. When projecting onto $G^\lessgtr$, the argument $\bwz$ produces the branch-diagonal functions $G^\mathrm{T}$ and $G^{\bar{\mathrm{T}}}$, which we eliminate with Eqs.~\eqref{eq:GTrel} and~\eqref{eq:GTbarrel}.

Using these relations, and defining the convolution $\cdot$ to include both the matrix product over orbital indices and integration over real-time arguments, the contour equations yield the LKBE for the lesser and greater components~\cite{Stefanucci2024},
\begin{align}
\begin{split}
&\left[i\frac{d}{dt} - h^{\rm MF}_o(t)\right] G^<(t, t')\\
&\quad + \xi 2i\ell^{<,\rm MF}(t)G^A(t, t') \\
&\quad\quad= \left[\Sigma^< \cdot G^A + \Sigma^R \cdot G^<\right](t, t'),
\end{split}\label{eq:KBElesser} \\
\begin{split}
&G^>(t, t') \left[ -i\frac{\overleftarrow{d}}{dt'} - h^{{\rm MF}\dagger}_o(t') \right]\\
&\quad + 2iG^{\mathrm{R}}(t, t')\ell^{>,\rm MF}(t') \\
&\quad\quad= [G^> \cdot \Sigma^{\mathrm{A}} + G^{\mathrm{R}} \cdot \Sigma^>](t, t'),
\end{split}
\end{align}

where we have defined the single-particle open-system Hamiltonian matrix
\begin{equation}
h_o(t) \equiv h(t) - i[\ell^>(t) - \xi\ell^<(t)],
\label{eq:ho}
\end{equation}
and its mean-field counterpart, in which the one-body rates are replaced by the mean-field rates of Eq.~\eqref{eq:MFrates},

\begin{equation}
h^{\rm MF}_o(t) \equiv h(t) - i[\ell^{>,\rm MF}(t) - \xi\ell^{<,\rm MF}(t)].
\label{eq:hoMF}
\end{equation}
which governs the coherent, non-unitary evolution of the system.  It is easily verified that the matrices $\ell^{>,\rm MF}$ and $\ell^{<,\rm MF}$ are Hermitian, meaning that they contribute solely as a renormalization of particle lifetimes in the non-interacting theory.

As a first application of the LKBE, we can extract the dynamics of the 1RDM by setting $t = t'$ in the lesser equation above. Differentiating and using the equal-time limit, one obtains a nonlinear Lyapunov equation,
\begin{equation}
\begin{split}
\frac{d}{dt}\rho(t) ={}& -ih^{\rm MF}_o(t)\rho(t) + i\rho(t)h^{{\rm MF}\dagger}_o(t)\\
&+ 2\ell^{<,\rm MF}(t) - \xi[I(t) + I^\dagger(t)],
\end{split}
\label{eq:KBErho}
\end{equation}
where the history integral $I(t)$ is the greater projection of the equal-time self-energy convolution,
\begin{equation}
I(t) = \int_\mathcal{C} dz' G(t_+, z') \Sigma(z', t_-).\label{eq:KBErhoI}
\end{equation}
The first three terms of the Lyapunov equation describe the coherent and dissipative one-body evolution, including the mean field, already encoded in $h^{\rm MF}_o(t)$ and $\ell^{<,\rm MF}(t)$; all correlation
effects arising from two-body loss and gain are funneled entirely into the history integral $I(t)$. Capturing this term accurately requires the diagrammatic machinery developed in the remainder of this work.

\section{Lindblad Diagrammatic Perturbation Theory}
\label{sec:FRules}
In the previous section, we established that the exact dynamics of the single-particle Green's function, governed by the LKBE, depend on the mean-field self-energy $\Sigma^{\rm MF}$ and the correlation self-energy $\Sigma(z, z')$, which together encapsulate the effects generated by the quartic two-body loss and gain terms in the open-system Hamiltonian $\hat{H}(z)$.  In this section, we will demonstrate how both can be computed
 perturbatively in powers of the interaction coefficients $\vee$ and $\wedge$.  This perturbation theory will be represented diagrammatically, and we will introduce the relevant Feynman rules for systematically converting the diagrams into expressions involving the interaction and Green's functions.

The two-time contour representations of the loss and gain interaction tensors appearing in the open-system Hamiltonian are given in Eqs.~\eqref{eq:vee} and~\eqref{eq:wedge}.  To make contact with the standard diagrammatic machinery, it is advantageous to combine the loss and gain interaction tensors into a single unified object (where we drop the orbital indices on either side of an equation when they are the same)
\begin{equation}
\mathcal{X}(z, \bar{z}) = {\vee}(z, \bar{z}) + {\wedge}(z, \bar{z}).
\end{equation}
We refer to this as the particle flow line, as it represents particles flowing into and out of the system. This contrasts with the particle fluctuation line $\mathcal{V}$, introduced in Ref.~\cite{Blommel2026}, which arises from particle--hole dissipation and Coulomb terms and preserves particle number. Since in this manuscript, we restrict our attention to two-body loss and gain, $\mathcal{X}$ is the sole dissipative interaction line entering the diagrammatic expansion.

A key structural feature of $\mathcal{X}$, which is central to the efficient evaluation of diagrams, is that it admits the following compact decomposition in terms of functions of a single contour argument,
\begin{align}
\mathcal{X}(\bar{z}, z) &= \mathcal{X}^{F}(z)\delta(\bar{z}, z) + \bar{\mathcal{X}}^{B}(z)\delta(\bar{z}, \zeta) \label{eq:Xdecomp1}\\
&= \mathcal{X}^{F}(\bar{z})\delta(\bar{z}, z) + \mathcal{X}^{B}(\bar{z})\delta(\bar{\zeta}, z), \label{eq:Xdecomp2}
\end{align}
where the superscripts $F$ and $B$ denote forward and backward functions of the single contour argument, and we introduce the shorthand $\bar{\mathcal{X}}^{B}(z) \equiv -\mathcal{X}^{B}(\zeta)$. The explicit forms of these constituent functions, defined separately on the forward ($-$) and backward ($+$) branches of the contour, are
\begin{equation}
\mathcal{X}^{F}(z) = \begin{cases} -i\left[{\wedge}(t) + {\vee}(t)\right] & \text{on } - \\ i\left[{\wedge}(t) + {\vee}(t)\right] & \text{on } + \end{cases}\label{eq:XF}
\end{equation}
\begin{equation}
\mathcal{X}^{B}(z) = \begin{cases} 2i{\wedge}(t) & \text{on } - \\ -2i{\vee}(t) & \text{on } + \end{cases}.\label{eq:XB}
\end{equation}
A particularly useful property of these functions is that the sum of the forward and either backward function is independent of the branch,
\begin{align}
\mathcal{X}^{F}(z) + \mathcal{X}^{B}(z) &= i{\wedge}(t) - i{\vee}(t), \label{eq:XFBsum}\\
\mathcal{X}^{F}(z) + \bar{\mathcal{X}}^{B}(z) &= -i{\wedge}(t) + i{\vee}(t).\label{eq:XFBbarsum}
\end{align}
This branch independence of the summed functions is a key identity that underlies the Keldysh symmetry of the resulting self-energies and ensures that the Langreth rules~\cite{Langreth1976}, and thus the structure of the Lindblad--Kadanoff--Baym equations, are preserved in the dissipative setting.

The four-index quantities satisfy a number of important symmetry relations.
All tensors $\vee$, $\wedge$, $\mathcal{X}$, $\mathcal{X}^F$, and $\mathcal{X}^B$
share the index transposition (anti)symmetry
\begin{align}
{\mathcal{X}}_{iklj} &= \xi{\mathcal{X}}_{kilj} = \xi{\mathcal{X}}_{ikjl} = {\mathcal{X}}_{kijl},
\label{eq:Xtranssymm}
\end{align}
which follows directly from the (anti)symmetry of the bosonic (fermionic) two-body gain and loss coefficients, as in Eq.~\eqref{eq:veeexch}. The conjugation relations, however,
differ between the real-time tensors and their contour-promoted counterparts. The real-time
tensors $\vee$ and $\wedge$ satisfy
\begin{align}
{\vee}^*_{iklj} &= \vee_{jlki}, \qquad {\wedge}^*_{iklj} = \wedge_{jlki},
\end{align}
and are positive semidefinite, as each is constructed as outer products of the jump-operator coefficients. Upon
promotion to the Keldysh contour, the imaginary prefactors introduced in Eqs.~\eqref{eq:XF} and~\eqref{eq:XB} modify this relation, and the contour-dependent objects
$\mathcal{X}$, $\mathcal{X}^F$, and $\mathcal{X}^B$ instead satisfy
\begin{align}
    {\mathcal{X}}^*_{iklj} &= -\mathcal{X}_{jlki}.
\end{align}
Finally, at the level of the contour arguments, the full two-argument flow line satisfies
\begin{align}
\mathcal{X}_{iklj}(\bar{z}, z) &= -\mathcal{X}_{ljik}^*(\zeta, \bar{\zeta}),
\label{eq:XreflectSymm}
\end{align}
which encodes the branch-exchange symmetry of the interaction line on the Keldysh contour.
As we show in Sec.~\ref{sec:PP}, this symmetry is inherited by the particle--particle $T$-matrix, Eq.~\eqref{eq:TreflectSymm}.

\begin{figure}
    \centering
    \centerline{\includegraphics[width=0.8\textwidth]{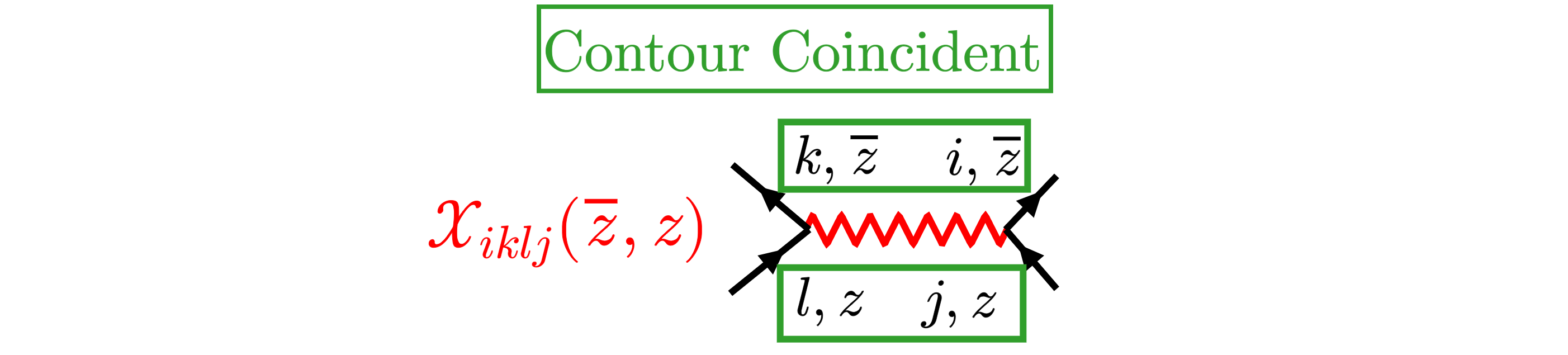}}
    \caption{The particle flow line $\mathcal{X}_{iklj}(\bar{z}, z)$ and its contour coincidence structure. The indices $i$ and $k$, associated with the outgoing Green's function lines, share the contour argument $\bar{z}$, while the indices $l$ and $j$, associated with the incoming lines, share the contour argument $z$. This pairing of indices at a common contour argument defines the contour coincidence structure of the flow line.}
    \label{fig:CC}
\end{figure}

At this point, it is possible to derive a perturbation theory in powers of $\mathcal{X}$ which can be represented diagrammatically.  The Feynman rules for translating diagrams into analytical expressions mirror the standard rules for the Coulomb interaction~\cite{SvL2013}.  For the fully-dressed case, where the lines represent self-consistent, interacting Green's functions, the rules are:
\begin{quote}
    \textbf{(FR1):} Draw all connected, one-particle irreducible, topologically inequivalent diagrams which are $G$-skeletons (no self-energy insertions).  If the interaction line is also dressed, only include $W$-skeleton diagrams (no polarization insertions).
\end{quote}
\begin{quote}
    \textbf{(FR2):} If the diagram has $n$ interaction lines and $l$ loops, then the prefactor is $i^n\xi^l$.  For polarization diagrams, the prefactor is $i^{n+1}\xi^l$.
\end{quote}
\begin{quote}
    \textbf{(FR3):} Integrate over all internal vertices of the diagram.
\end{quote}

Applying these standard rules to diagrams built from $\mathcal{X}$ yields expressions containing internal integrals over at least one of the two contour arguments of $\mathcal{X}$. In standard Coulomb diagrams, these contour integrals are trivial because the interaction is instantaneous, $v^{\text{Coul}}_{iklj}(z,\bar{z})=v^{\text{Coul}}_{iklj}(t)\delta(z,\bar{z})$. However, as shown in Eqs.~\eqref{eq:Xdecomp1} and~\eqref{eq:Xdecomp2}, the integrals over $\mathcal{X}$ are complicated by delta functions involving both $\zeta$ and $\bar{\zeta}$. Furthermore, integration over a $\zeta$ variable introduces additional sign changes, e.g., $\int d\bar{z} \delta(z,\bar{z})=-\int d\bar{z}\delta(z,\bar{\zeta})$, which arise from the directionality of the contour integral.

To avoid the explicit evaluation of these integrals over the contour delta functions, we introduce specialized Lindblad--Feynman rules. These rules bypass the two-contour object $\mathcal{X}(\bar{z},z)$ entirely, allowing diagrams to be translated directly into expressions containing only the single-contour components $\mathcal{X}^F$ and $\mathcal{X}^B$. To formulate these rules, we first define the concept of contour coincidence. This refers to pairs of field operators that share the same contour argument at a given vertex of the interaction line, a property arising from the contour structure of the operators in the open-system Hamiltonian,~Eq.~\eqref{eq:OSH_total}. An illustration of contour coincidence for the particle flow line is provided in Fig.~\ref{fig:CC}. Contour coincidence is not specific to the particle flow line: the particle fluctuation line $\mathcal{V}$ of Ref.~\cite{Blommel2026}, which describes particle-number-conserving fluctuations, also pairs two field operators, one creation and one annihilation operator, at a common contour argument at each vertex, and the rules below carry over to it.
 With this defined, the Feynman rules for Lindblad diagrams are as follows:
\begin{quote}
\textbf{(L-FR1):} The contour argument of a Green's function associated with the vertex of an interaction line that is contour coincident with an external leg is always forward, $z$. The contour arguments associated with the other two legs are $z$ ($\zeta$) for the forward (backward) term of the interaction line.
\end{quote}
\begin{quote}
\textbf{(L-FR2):} The backward term of the interaction line uses the function $\mathcal{X}^{B}_{iklj}(z)$ if the first index, $i$, is contour coincident with an external leg; otherwise it uses $\bar{\mathcal{X}}^{B}_{iklj}(z)$.
\end{quote}

Together, these modified rules eliminate the need to perform explicit contour integrals over internal vertices, replacing them with simple prescriptions for obtaining Keldysh components immediately. This renders the construction of self-energies from arbitrary combinations of loss and gain lines both systematic and compact. In the sections that follow, we apply this framework to derive the self-energies corresponding to ladder resummations in both the particle--particle and particle--hole channels, using $\mathcal{X}$ as the fundamental interaction line throughout.

\subsection{Mean-Field Theory}
\label{sec:MFdiag}
\begin{figure}[t!]
\includegraphics[trim=15cm 0cm 15cm 0cm, clip, width=\linewidth]{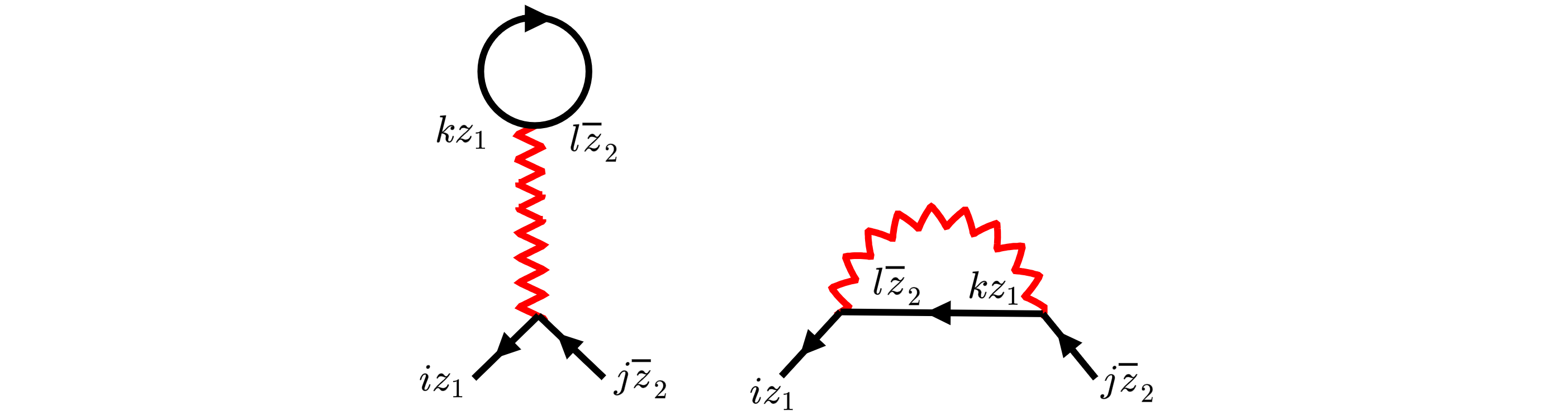}
\caption{First-order Hartree (left) and Fock (right) Feynman diagrams contributing to the contour self-energy. Jagged red lines denote the two-body interaction tensor, and solid black lines denote the single-particle Green's functions.}
\label{fig:MF}
\end{figure}
The first-order Hartree and Fock diagrams of Fig.~\ref{fig:MF} are the mean-field self-energy of Sec.~\ref{sec:MF}. The Feynman rules turn them into

\begin{gather}
\begin{aligned}
    \Sigma^\mathrm{MF}_{ij}(z_1,\bar{z}_2) &= [\xi i\mathcal{X}_{iklj}(z_1,\bar{z}_2)+i\mathcal{X}_{ikjl}(z_1,\bar{z}_2)]G_{lk}(\bar{z}_2,z_1^+)\\
    &= 2\xi i\mathcal{X}_{iklj}(z_1,\bar{z}_2)G_{lk}(\bar{z}_2,z_1^+),
\end{aligned}
\label{eq:SigmaMF}
\end{gather}
where in the second line we have used the transposition (anti)symmetry of the interaction tensor, Eq.~\eqref{eq:Xtranssymm}. Inserting the decomposition of Eq.~\eqref{eq:Xdecomp2} and integrating over $\bar{z}_2$ gives Eq.~\eqref{eq:SigmaMFint}, from which Sec.~\ref{sec:MF} obtained the mean-field rates, Eq.~\eqref{eq:MFrates}. All diagrams beyond first order belong to the correlation self-energy $\Sigma$, the subject of the following sections.

\subsection{GKBA and Time-Linear Equations of Motion}
\label{sec:GKBA}
Once a self-energy approximation is chosen, the LKBE determine $G$ without further approximation, but their numerical solution requires storing the Green's function on the full two-time plane and evaluating collision integrals that reach back to the initial time. The computational cost consequently grows cubically with the final propagation time~\cite{Blommel2024}, placing the long-time regime, which is often the regime of greatest physical interest in dissipative systems, out of practical reach. Two reformulations of the KBE have proven highly successful in overcoming this bottleneck: the G1--G2 scheme~\cite{G1_G2, Accelerating_GKBA} and the RTDE~\cite{Reeves2024}. Both are time-linear approximations to the KBE built upon the GKBA~\cite{GKBA_original}.
The GKBA reconstructs an approximation, $\tilde{G}$, of the two-time Keldysh components from time-local information,
\begin{equation}
    \tilde{G}^{\lessgtr}(t,t') = \xi \left[ G^{R,\mathrm{MF}}(t,t')\rho^\lessgtr(t') - \rho^\lessgtr(t)G^{A,\mathrm{MF}}(t,t') \right].
\end{equation}
Additionally, $G^{R,\mathrm{MF}}$ and $G^{A,\mathrm{MF}}$ are the retarded and advanced Green's functions of the mean-field theory. These are generated by the single-particle open-system Hamiltonian matrix $h_o(t)$, with the dissipation matrices $\ell^\lessgtr(t)$ replaced by the mean-field rates $\ell^{\lessgtr,\mathrm{MF}}(t)$, i.e.\ by $h^{\mathrm{MF}}_o(t)$ of Eq.~\eqref{eq:hoMF}, the matrix that propagates $G^R$ in Eq.~\eqref{eq:KBEGR} below.
 Throughout, a tilde marks an object evaluated with the GKBA Green's function $\tilde G$ instead of the fully self-consistent $G$, such as the correlators $\tilde{\mathcal{G}}$ and $\tilde{\mathcal{F}}$ below; the same object without a tilde is its self-consistent counterpart.

The two schemes target complementary regions of the two-time plane. The G1--G2 scheme yields the dynamics of the 1RDM $\rho(t)$, \ie\ of the time diagonal, while the RTDE propagates either the retarded Green's function $G^R(t,t')$ or the lesser Green's function $G^<(t,t')$ in its first time argument, providing time-off-diagonal, and therefore spectral, information. Because both scale only linearly with the final propagation time, these methods enable the study of long-time phenomena, and benchmarks have shown that they can even yield improved accuracy compared to the fully self-consistent KBE~\cite{GKBA_KBE_bench}. In Secs.~\ref{sec:PP} and~\ref{sec:PH} we study TPPX and m$GW$, respectively, and derive the G1--G2 and RTDE equations of motion for each; numerical results for both are presented in Sec.~\ref{sec:results}. Here we provide an overview of the mechanism by which the GKBA produces time-linear equations of motion, so that the structure of those derivations is clear from the outset.

\subsubsection{\texorpdfstring{G1--G2 equations}{G1--G2 equations}}
Consider first the equation of motion for the 1RDM, Eq.~\eqref{eq:KBErho}, and its history integral, Eq.~\eqref{eq:KBErhoI}. The self-energy is a functional of the Green's function, $\Sigma[G](t,t')$, and the history integral is in turn a functional of both, $I[\Sigma[G],G](t)$. For the fully self-consistent $G$, this nested dependence admits no simplification: evaluating $I(t)$ requires the complete two-time history of the Green's function, which is precisely the origin of the cubic scaling noted above. The GKBA breaks this impasse. Evaluating both arguments of the history integral with the GKBA Green's function, $I[\Sigma[G],G](t) \rightarrow I[\Sigma[\tilde{G}],\tilde{G}](t)$, and exploiting the locality of the interaction tensor $\mathcal{X}$ in real time, the entire memory of the collision integral can be absorbed into an auxiliary one-time quantity $\tilde{\mathcal{G}}(t)$ obeying an ordinary differential equation,
\begin{gather}
    \begin{aligned}
    I(t) &\approx \mathcal{X}(t)\tilde{\mathcal{G}}(t),\\
    \partial_t \tilde{\mathcal{G}}(t) &= g\left(t,\mathcal{X}(t),\tilde{\mathcal{G}}(t),\rho(t),h^{\mathrm{MF}}_o(t)\right).
    \end{aligned}
\end{gather}

The quantity $\tilde{\mathcal{G}}(t)$ is a four-index object playing the role of a correlated two-particle fluctuation: it accumulates the memory that was previously stored in the explicit time convolution. The underlying Lindblad dynamics is time local. A dependence on earlier times appears in the history integral only because the equation of motion is written for $\rho$ alone, and $\tilde{\mathcal{G}}(t)$ removes it again by carrying the required two-particle information forward in time.  We have suppressed its indices in the expressions above, as the exact contraction structure depends on the self-energy approximation used. Here $\tilde{\mathcal{G}}$ stands generically for the correlator of each approximation ($\tilde{\mathcal{G}}^{pp}$ and $\tilde{\mathcal{G}}^{W}$ in Secs.~\ref{sec:PP} and~\ref{sec:PH}). The essential point is that the function $g$ involves only sums and products of its time-local arguments; no history integrals appear anywhere in the closed system of equations for $\rho(t)$ and $\tilde{\mathcal{G}}(t)$. Each time step therefore carries a fixed computational cost, and the equations of motion scale linearly with the final propagation time.

\subsubsection{\texorpdfstring{RTDE equations}{RTDE equations}}
The RTDE equations are obtained by an analogous procedure applied away from the time diagonal: rather than the 1RDM, one propagates a two-time Green's function in its first time $t$ at fixed $t' < t$. Both the retarded and the lesser Green's function can be propagated in this way. For the retarded Green's function the EOM is
\begin{align}
    &\left[i\frac{d}{dt} - h^{\rm MF}_o(t)\right] G^R(t, t') = I^R(t, t'),\label{eq:KBEGR}
\end{align}
which follows from the EOMs for the lesser and greater components, with the retarded history integral
\begin{equation}
I^R(t,t') = \int_{t'}^t d\bar{t}\, \Sigma^R(t,\bar{t})G^R(\bar{t},t').\label{eq:KBERI}
\end{equation}
For the lesser Green's function the EOM is the lesser LKBE, Eq.~\eqref{eq:KBElesser}. For $t > t'$ its term $\xi 2i\ell^{<,\rm MF}(t)G^A(t,t')$ vanishes%
, so that the left-hand side is that of Eq.~\eqref{eq:KBEGR} with $G^R \to G^<$. Its right-hand side, the lesser history integral $I^<(t,t')$ can be written as
\begin{equation}
\begin{aligned}
I^<(t,t') &= \int_{t'}^{t} d\bar{t}\, \Sigma^R(t,\bar{t})\,G^<(\bar{t},t')\\
&\quad + \int_0^{t'} d\bar{t}\, \big[\Sigma^>(t,\bar{t})\,G^<(\bar{t},t')\\
&\qquad\qquad - \Sigma^<(t,\bar{t})\,G^>(\bar{t},t')\big].
\end{aligned}
\label{eq:KBELI}
\end{equation}
The first term is the retarded history integral, Eq.~\eqref{eq:KBERI}, with the same replacement from the LHS of the EOM $G^R\to G^<$. The second term integrates only over times before $t'$, and depends on $t$ solely through the first argument of the self-energy.  Since the second integral runs only to $t'<t$, it only contributes to the EOM as an initial condition at $t=t'$ for the four-index correlator.
This statement is proven in the derivations in the Supplemental Material (SM)~\cite{SM}\nocite{Kutzelnigg1999,Kutzelnigg1997,Evangelista2022,vanLeeuwen2012} for each approximation.

As in the G1--G2 approach, we evaluate the self-energy in the history integrals using the GKBA, $I[\Sigma[G],G](t,t')\rightarrow I[\Sigma[\tilde{G}],G](t,t')$. It turns out that this approximation also allows us to obtain an equation of motion that absorbs the memory of the collision integral into an auxiliary quantity obeying a time-local equation of motion,
\begin{gather}
    \begin{aligned}
    I(t,t') &\approx \mathcal{X}(t)\tilde{\mathcal{F}}(t,t'),\\
    \partial_t \tilde{\mathcal{F}}(t,t') &= f\big(t,\mathcal{X}(t),\tilde{\mathcal{G}}(t),\tilde{\mathcal{F}}(t,t'),\\
    &\qquad\quad G^{R/<}(t,t'),\rho(t),h^{\mathrm{MF}}_o(t)\big),
    \end{aligned}
    \label{eq:RTDEschematic}
\end{gather}
where the function $f$ once again involves only sums and products of its arguments, and $\tilde{\mathcal{F}}$, like $\tilde{\mathcal{G}}$, stands generically for the correlator of each approximation. The two time arguments distinguish the RTDE history integral $I(t,t')$ and correlator $\tilde{\mathcal{F}}(t,t')$ from their equal-time G1--G2 counterparts $I(t)$ and $\tilde{\mathcal{G}}(t)$.

Equation~\eqref{eq:RTDEschematic} holds for both components: $I(t,t')$ is the right-hand side of Eq.~\eqref{eq:KBEGR} for the retarded and of Eq.~\eqref{eq:KBElesser} for the lesser Green's function, and $\tilde{\mathcal{F}}(t,t')$ is the corresponding retarded or lesser correlator.  We will see that the function $f$ is the same for both components; they differ in the Green's function that appears in the respective argument list, $G^R$ or $G^<$, and in their initial conditions, which we give for each approximation below. For each fixed $t'$, the propagation in $t$ is free of history integrals and scales linearly with the propagation time, granting efficient access to the spectral features of the dissipative system. In the following sections, we derive the exact index contraction structures and the functions $g$ and $f$ for both the particle--particle $T$-matrix and m$GW$ approximations.

\section{$T$-matrix in the $pp$ Channel}
\label{sec:PP}
\begin{figure}
    \centering
    \includegraphics[width=\linewidth]{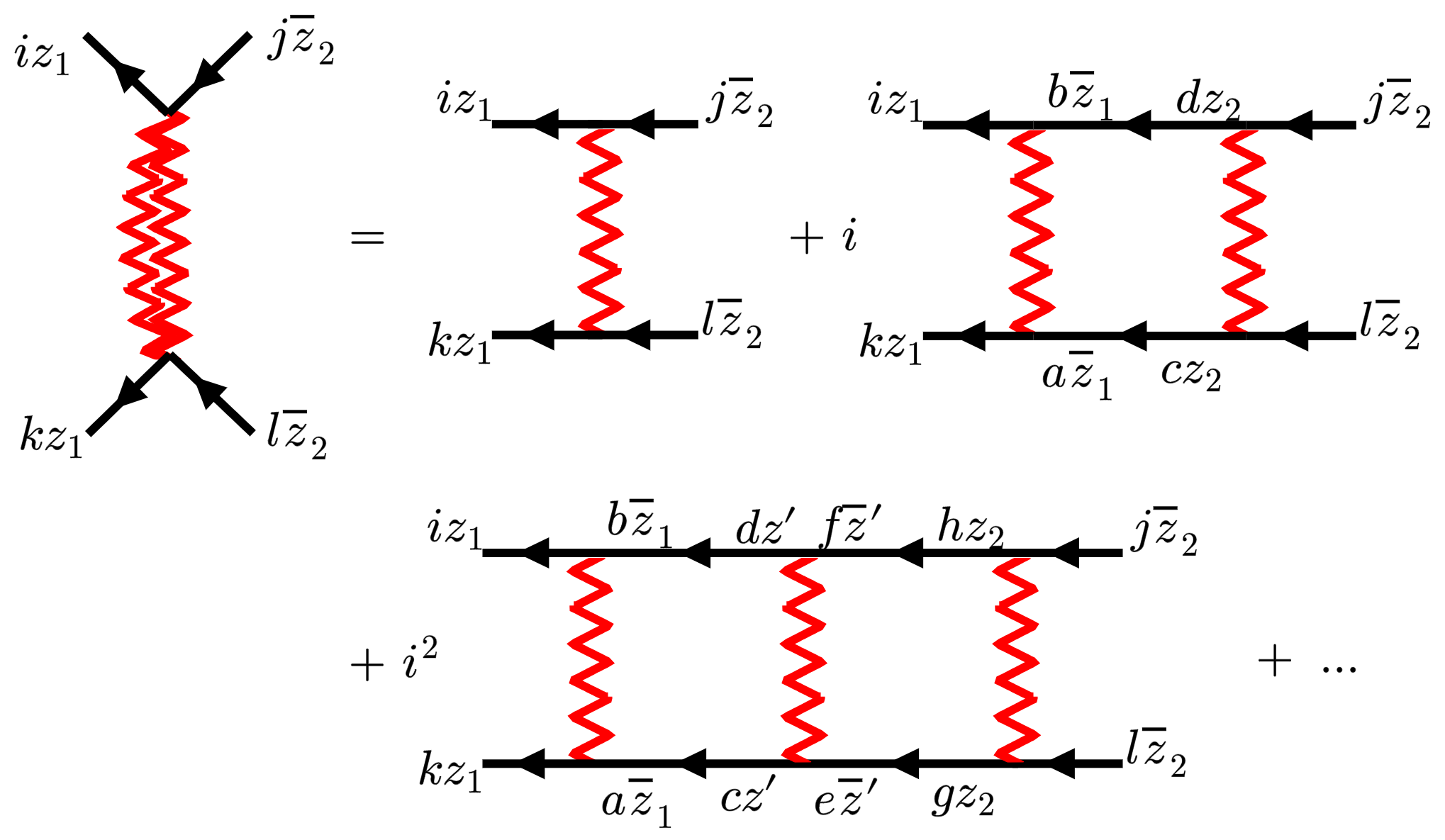}
    \caption{First three terms in the infinite $pp$ ladder resummation of the interaction tensor $\mathcal{X}$.  We depict the fully resummed interaction tensor with two jagged lines.}
    \label{fig:TPP}
\end{figure}
With the interaction line $\mathcal{X}$ and the Lindblad--Feynman rules established, we now turn to the evaluation of infinite-order diagrammatic series.  In this section we resum the ladder diagrams in the $pp$ channel of the $T$-matrix. This channel describes the repeated interactions of a propagating particle pair before they are ultimately lost to, or after they are gained from, the Markovian bath. The infinite ladder resummation for the $T$-matrix in this channel is depicted in Fig.~\ref{fig:TPP}. Truncating it to the first row of Fig.~\ref{fig:TPP}, the terms with one and two interaction lines, gives the first- and second-order diagrams.  This is the mean field of Sec.~\ref{sec:MF} and the second-Born (2B) approximation.

The diagrams of Fig.~\ref{fig:TPP} are open four-point (ladder) functions rather than self-energy diagrams, and the rules (FR1)--(FR3) apply to them with one modification to the prefactor counting: an open ladder with $n$ interaction lines carries the prefactor $i^{n-1}$. These are the explicit factors $1,\, i,\, i^{2}, \dots$ displayed in Figs.~\ref{fig:TPP}~and~\ref{fig:W}.  The correct factors of $i$ appearing in a self-energy diagram are then recovered when including a factor of $i^n$ where $n$ is now the number of resummed $T$-matrix interaction lines, exactly as is the case in (FR2) for bare interaction lines.  This bookkeeping exactly coincides with the standard $T$-matrix convention for the Coulomb interaction~\cite{SvL2013}.

To make this diagrammatic expansion mathematically concrete, consider the explicit integral expression for the third-order term in the $T$-matrix expansion (the bottom diagram in Fig.~\ref{fig:TPP}), with Einstein summation of repeated indices,
\begin{align}
T_{iklj}^{3\rm rd}(z_1,\bar{z}_2) &= \int d\bar{z}_1 dz'\,d\bar{z}'\,dz_2 \mathcal{X}_{ikab}(z_1, \bar{z}_1) L_{abdc}(\bar{z}_1, z')\nonumber\\ &\mathcal{X}_{dcef}(z', \bar{z}') L_{efhg}(\bar{z}', z_2) \mathcal{X}_{hglj}(z_2, \bar{z}_2).
\label{eq:T3rd}
\end{align}
Here, we have introduced the particle--particle bubble $L$, which characterizes the independent propagation of two particles between interaction vertices:
\begin{equation}
L_{slab}(z, z') = i G_{sb}(z, z') G_{la}(z, z').
\label{eq:L=GG}
\end{equation}
The first index pair, $(s,l)$, belongs to the two Green's functions at $z$, the second, $(a,b)$, to the two at $z'$.
Due to the underlying properties of the nonequilibrium Green's functions, this bubble obeys important contour reflection and double-transpose symmetries:\begin{align}
    L_{slab}(z,z') &= -L^*_{absl}(\bwz',\bwz)\\
    L_{slab}(z,z') &= L_{lsba}(z,z'),
\end{align}
the first of which follows from the contour reflection symmetry of the Green's function, Eq.~\eqref{eq:Greflectsymm}.  Because the $T$-matrix represents an effective, fully resummed two-body interaction, it naturally inherits the exchange (anti)symmetries of the bare interaction line, Eq.~\eqref{eq:Xtranssymm}:
\begin{equation}
T_{iklj}(z, z') = \xi T_{kilj}(z, z') = \xi T_{ikjl}(z, z') = T_{kijl}(z, z')
\end{equation}
as well as the contour reflection symmetry of the bare interaction, Eq.~\eqref{eq:XreflectSymm}
\begin{align}
T_{iklj}(\bar{z}, z) &= -T_{ljik}^*(\zeta, \bar{\zeta}).
\label{eq:TreflectSymm}
\end{align}

\subsection{Recursive Equations}
While evaluating the series order-by-order is formally exact, it is computationally intractable for infinite sums. Instead, we can exploit the iterative structure of the ladder diagrams to construct a closed-form recursive relation. By grouping all terms in the series starting from the left-most interaction vertex, we can factor out the final bare interaction line $\mathcal{X}$. This allows us to express the fully dressed $T$-matrix as the product of an effective inverse screening function, $\varepsilon^{-1}$, and the bare interaction:
\begin{equation}
\begin{aligned}
T_{iklj}(z_1, \bar{z}_2) &= \left[\delta_{ia}\delta_{kb}\delta(z_1,z_2)+\varepsilon^{-1}_{ikab}(z_1, z_2)\right]\\
&\quad\times\mathcal{X}_{ablj}(z_2, \bar{z}_2)\\
&= \mathcal{X}_{iklj}(z_1, \bar{z}_2) + T^c_{iklj}(z_1, \bar{z}_2)
\end{aligned}
\end{equation}
where the first term in the brackets gives us the bare interaction, and the second term gives us the ``correlated'' part of the $T$-matrix, which we will denote as $T^c_{iklj}(z_1,\bar{z}_2)$.
The object $\varepsilon^{-1}_{ikab}(z_1, z_2)$ acts as a vertex correction for the $pp$ channel. It captures all repeated scattering events and is defined through the following self-consistent Bethe--Salpeter-like equation:
\begin{equation}
\begin{aligned}
\varepsilon^{-1}_{ikab}(z_1, z_2) &= \mathcal{X}_{ikdc}(z_1, \bar{z}_1) L_{dcab}(\bar{z}_1, z_2) \\
&\quad + \varepsilon^{-1}_{ikef}(z_1, z') \mathcal{X}_{efdc}(z', \bar{z}') L_{dcab}(\bar{z}', z_2),
\label{eq:epsinv_recursive}
\end{aligned}
\end{equation}
where we adopt the convention that all internal contour arguments are implicitly integrated over.

Alternatively, one could arrive at an equivalent recursive structure by summing the ladder diagrams from the opposite side, instead grouping the sequence of bubbles and interactions leading up to the final vertex:
\begin{equation}
\begin{aligned}
\varepsilon^{-1}_{ikab}(z_1, z_2) &= \mathcal{X}_{ikdc}(z_1, \bar{z}_1) L_{dcab}(\bar{z}_1, z_2)\\
&\quad + \mathcal{X}_{ikef}(z_1, \bar{z}_1) L_{efdc}(\bar{z}_1, z') \varepsilon^{-1}_{dcab}(z', z_2).
\end{aligned}
\label{eq:epsinv_recursive_right}%
\end{equation}
The two recursions together show that $\varepsilon^{-1}$ has the exchange (anti)symmetries of the bare interaction. In Eq.~\eqref{eq:epsinv_recursive_right}, both terms begin with $\mathcal{X}_{ik\cdot\cdot}$, so exchanging $i$ and $k$ gives the factor $\xi$ of Eq.~\eqref{eq:Xtranssymm}. In Eq.~\eqref{eq:epsinv_recursive}, both terms end with $L_{dcab}$; by the double-transpose symmetry of $L$, exchanging $a$ and $b$ is equivalent to exchanging $d$ and $c$, which gives the factor $\xi$ of the preceding interaction line. Hence $\varepsilon^{-1}$ obeys the same exchange relations as the bare interaction:
\begin{equation}
\begin{aligned}
        \varepsilon^{-1}_{ikab}(z_1, z_2) &= \xi \varepsilon^{-1}_{kiab}(z_1, z_2) = \xi \varepsilon^{-1}_{ikba}(z_1, z_2)\\
&= \varepsilon^{-1}_{kiba}(z_1, z_2).
\end{aligned}
\end{equation}
Furthermore, examining the left-grouped recursive equation reveals that $\varepsilon^{-1}$ inherits the Keldysh branch structure of the particle--particle bubble $L$. Specifically, for the second contour argument, we obtain the Keldysh symmetry
\begin{equation}
    \varepsilon^{-1}_{ikab}(z_1, z_2)|_{t_1<t_2} = \varepsilon^{-1}_{ikab}(z_1, \zeta_2)|_{t_1<t_2}.
    \label{eq:epsinvKeldysh2}
\end{equation}

The correlation self-energy can be evaluated by replacing the interaction lines in Fig.~\ref{fig:MF} with the double-lined interaction depicted in Fig.~\ref{fig:TPP}.  The inclusion of both the Hartree and Fock diagrams into the self-energy~\cite{SvL2013} gives the TPPX approximation.  Converting the diagrams into an expression gives us the correlated self-energy, the mean-field terms already having been evaluated in Sec.~\ref{sec:MF}
\begin{equation}
    \Sigma_{ij}(z_1,\bar{z}_2) = 2\xi iT^c_{iklj}(z_1,\bar{z}_2)G_{lk}(\bar{z}_2,z_1).
\label{eq:SigmaTPPX}
\end{equation}

\subsection{G1--G2 Equations of Motion}
Inserting the correlated self-energy into the expression for the history integral Eq.~\eqref{eq:KBErhoI} appearing in the density matrix EOM we can obtain
\begin{equation}
    I_{sj}(t) = 2\left[\mathcal{X}^F+\bar{\mathcal{X}}^B\right]_{ablj}(t)\mathcal{G}^{pp}_{slab}(t),
    \label{eq:TPPI}
\end{equation}
where the two-particle correlation function $\mathcal{G}^{pp}$ is defined as
\begin{equation}
    \mathcal{G}^{pp}_{slab}(t)=\int_{\mathcal{C}} dz' L_{slki}(t_+,z') \varepsilon^{-1}_{kiab}(z',t_-).
\end{equation}
This correlator has the (anti)symmetries and the conjugation relation
\begin{equation}
    \begin{gathered}
        \mathcal{G}^{pp}_{slab}(t) = \xi\mathcal{G}^{pp}_{lsab}(t) = \xi\mathcal{G}^{pp}_{slba}(t) = \mathcal{G}^{pp}_{lsba}(t)\\
        \mathcal{G}^{pp}_{slab}(t) = -\mathcal{G}^{pp*}_{absl}(t).
    \end{gathered}
    \label{eq:TPPG2Symm}
\end{equation}
The derivation of the time derivative of $\mathcal{G}^{pp}$ using the GKBA for the Green's function can be found in the SM.

With the GKBA, $\mathcal{G}^{pp}$ becomes the approximate correlator $\tilde{\mathcal{G}}^{pp}$, marked by a tilde as in Sec.~\ref{sec:GKBA}. Here we simply give the result that
\begin{equation}
    \begin{aligned}
        \partial_t\tilde{\mathcal{G}}^{pp}_{slab}(t) &=-ih^{\mathrm{MF}}_{o,sx} \tilde{\mathcal{G}}^{pp}_{xlab} -i h^{\mathrm{MF}}_{o,lx} \tilde{\mathcal{G}}^{pp}_{sxab}\\
            &\quad+i\tilde{\mathcal{G}}^{pp}_{slxb}h^{\mathrm{MF}\dagger}_{o,xa} + i\tilde{\mathcal{G}}^{pp}_{slax}h^{\mathrm{MF}\dagger}_{o,xb}\\
            &\quad+ i\mathfrak{L}_{slki}{\vee}_{kicd}\mathfrak{L}^{<}_{cdab} + i\mathfrak{L}^<_{slki}{\vee}_{kicd}\mathfrak{L}_{cdab}\\
            &\quad- i\mathfrak{L}_{slki}{\wedge}_{kicd}\mathfrak{L}^{>}_{cdab} - i\mathfrak{L}^>_{slki}{\wedge}_{kicd}\mathfrak{L}_{cdab}\\
            &\quad+\mathfrak{h}^{pp}_{slef} \tilde{\mathcal{G}}^{pp}_{efab}+\tilde{\mathcal{G}}^{pp}_{slef}\mathfrak{h}^{pp\dagger}_{efab}\\
            \mathfrak{L}^\gtrless_{slab} & = \rho_{sb}^\gtrless\rho_{la}^\gtrless\\
            \mathfrak{L}_{slab} & = \mathfrak{L}^>_{slab}-\mathfrak{L}^<_{slab}\\
            \mathfrak{h}^{pp}_{slab}&=\mathfrak{L}_{slki}[{{\wedge}}-{{\vee}}]_{kiab},
    \end{aligned}
    \label{eq:TPPG2EOM}
\end{equation}  
where we have removed the time argument of all matrices and tensors on the RHS, as they all are evaluated at the same time, $t$. Here $A^\dagger_{slab} \equiv A^*_{absl}$ denotes the adjoint in pair space, \ie\ complex conjugation combined with the exchange of the two index pairs. With it, every term on the RHS has the contraction structure of the recursion, Eq.~\eqref{eq:epsinv_recursive}.  The two terms containing $\mathfrak{h}^{pp}$ take the Lyapunov form $\mathfrak{h}^{pp}\tilde{\mathcal{G}}^{pp} + \tilde{\mathcal{G}}^{pp}\mathfrak{h}^{pp\dagger}$, in which the kernel $\mathfrak{h}^{pp}$ acts on the first index pair of $\tilde{\mathcal{G}}^{pp}$ and its adjoint $\mathfrak{h}^{pp\dagger} = [{\wedge}-{\vee}]\mathfrak{L}$ on the second. The kernel is not self-adjoint, $\mathfrak{h}^{pp\dagger} \neq \mathfrak{h}^{pp}$, but the pair tensors and the interaction vertices are, $\mathfrak{L}^{\gtrless\dagger} = \mathfrak{L}^{\gtrless}$, ${\vee}^\dagger = {\vee}$ and ${\wedge}^\dagger = {\wedge}$. The RHS involves only sums and products of quantities at the single time $t$; no integral over earlier times appears. Each time step therefore costs the same number of operations, independent of $t$, and the cost of propagating to a final time grows linearly with that time.

The terms containing $\mathfrak{h}^{pp}$ of Eq.~\eqref{eq:TPPG2EOM} have a simple diagrammatic meaning. The kernel $\mathfrak{h}^{pp}_{slab} = \mathfrak{L}_{slki}[{\wedge}-{\vee}]_{kiab}$ is an interaction line with two equal-time Green's-function lines, $\rho_{si}$ and $\rho_{lk}$, attached to its two outgoing legs. Acting on $\tilde{\mathcal{G}}^{pp}$, it attaches one further interaction line and two Green's-function lines to the pair $(s,l)$; we call this a rung, and its adjoint partner attaches a rung to the pair $(a,b)$. The source terms, which carry one interaction line, generate the second-order diagrams of the history integral after the correlator is contracted with $\mathcal{X}$ as in Eq.~\eqref{eq:TPPI}. Applying the rung repeatedly builds the ladder of Fig.~\ref{fig:TPP} one interaction line at a time. The rungs are the only terms that extend the ladder; setting $\mathfrak{h}^{pp} = 0$ therefore generates no diagrams beyond second order, and Eq.~\eqref{eq:TPPG2EOM} reduces to the G1--G2 equation of the 2B approximation.

\subsection{RTDE Equations of Motion}
Just as for the G1--G2 equations, to derive the RTDE equations we write the history integrals of Sec.~\ref{sec:GKBA}, Eqs.~\eqref{eq:KBERI} and~\eqref{eq:KBELI}, exactly in terms of a two-time correlation function. Inserting $T^c = \varepsilon^{-1}\mathcal{X}$ into Eq.~\eqref{eq:SigmaTPPX} leaves the later time, $t$, in the first argument of the self-energy, whereas the Keldysh symmetry, Eq.~\eqref{eq:epsinvKeldysh2}, requires the later time to be in the second argument. We therefore use the contour reflection symmetry of the self-energy, Eq.~\eqref{eq:Greflectsymm}, and obtain
\begin{equation}
    I_{sj}(t,t') = 2 \left[ \mathcal{X}^F + \bar{\mathcal{X}}^B \right]_{lsab}(t)\, \mathcal{F}^{pp}_{ablj}(t, t'),
    \label{eq:TPPIR}
\end{equation}
where we have defined
\begin{equation}
\begin{aligned}
\mathcal{F}^{pp}_{ablj}(t, t') &= i \int_{t'}^{t} d\bar{t}\, \Lambda^{pp,R}_{abli}(t,\bar t)\, G_{ij}^{R/<}(\bar{t}, t')\\
&\quad + i \int_{0}^{t'} d\bar{t}\, \big[\Lambda^{pp,>}_{abli}(t,\bar t)\, G^<_{ij}(\bar t,t')\\
&\qquad\qquad\qquad - \Lambda^{pp,<}_{abli}(t,\bar t)\, G^>_{ij}(\bar t,t')\big],
\end{aligned}
\label{eq:TPPFdef}
\end{equation}
where $\Lambda^{pp,\gtrless}$ and $\Lambda^{pp,R}$ are the Keldysh components of the contour function
\begin{equation}
\Lambda^{pp}_{abli}(z,\bar z) \equiv \big[\varepsilon^{-1}_{kiab}(\bar{\zeta},z)\big]^*\, G_{kl}(\bar{z},z)
\label{eq:TPPLambda}
\end{equation}
(see SM for further details). Here and below the superscript $R/<$ denotes $G^R$ for the retarded and $G^<$ for the lesser Green's function. The second integral of Eq.~\eqref{eq:TPPFdef} is present only for the lesser function. The function $\mathcal{F}^{pp}$ has noticeably less symmetry than $\mathcal{G}^{pp}$, because one of its Green's functions is evaluated at $t'$ instead of $t$. It retains, however, the transposition (anti)symmetry in its first two indices, $\mathcal{F}^{pp}_{ablj} = \xi \mathcal{F}^{pp}_{balj}$.

We proceed by taking the derivative with respect to $t$ of $\mathcal{F}^{pp}$ and inserting the GKBA into the Green's functions that appear in $\Lambda^{pp}$. After a tedious but rather straightforward derivation, which we present in full in the SM, we arrive at a linear-scaling EOM,
\begin{equation}
    \begin{aligned}
        \partial_t\tilde{\mathcal{F}}^{pp}_{ablj}(t,t') &= -i h^{\mathrm{MF}}_{o,ax} \tilde{\mathcal{F}}^{pp}_{xblj} -i h^{\mathrm{MF}}_{o,bx} \tilde{\mathcal{F}}^{pp}_{axlj}\\
            &\quad+ i \tilde{\mathcal{F}}^{pp}_{abxj} h^{\mathrm{MF}\dagger}_{o,xl}\\
            &\quad+ \Big\{ \mathfrak{L}^<_{abdc}{\vee}_{dcli} - \mathfrak{L}^>_{abdc}{\wedge}_{dcli}\\
            &\qquad+ \xi\,\mathfrak{L}_{abdc}\big[{\vee}_{dcki}\rho^<_{kl} - {\wedge}_{dcki}\rho^>_{kl}\big]\Big\}\, G^{R/<}_{ij}\\
            &\quad+ \mathcal{Z}^{pp,F}_{ablj} + \mathcal{Z}^{pp,G}_{ablj},\\
            \mathcal{Z}^{pp,F}_{ablj} &= \mathfrak{h}^{pp}_{abcd}\tilde{\mathcal{F}}^{pp}_{cdlj},\\
            \mathcal{Z}^{pp,G}_{ablj} &= - i\,\tilde{\mathcal{G}}^{pp}_{abef}[{\wedge}-{\vee}]_{efli}\, G^{R/<}_{ij},
    \end{aligned}
    \label{eq:TPPRTDEEOM}
\end{equation}  
where we again drop the time arguments on the RHS, as all quantities are functions of $t$ except $\tilde{\mathcal{F}}^{pp}$ and $G^{R/<}$, which are functions of $(t,t')$. Every term has the contraction structure of the recursion, Eq.~\eqref{eq:epsinv_recursive}, with $G^{R/<}_{ij}$ attached to the last index. The term $\mathcal{Z}^{pp,F}$ is the rung acting on $\tilde{\mathcal{F}}^{pp}$, and $\mathcal{Z}^{pp,G}$ couples $\tilde{\mathcal{F}}^{pp}$ to the equal-time correlator $\tilde{\mathcal{G}}^{pp}$. The 2B approximation is obtained by setting $\mathcal{Z}^{pp,F} = \mathcal{Z}^{pp,G} = 0$. The coupled equations for $G^{R/<}$ and $\tilde{\mathcal{F}}^{pp}$ are the same for both components, which differ only in their initial conditions, retarded (first line) and lesser (second line),
\begin{equation}
\begin{aligned}
G^R(t'^+,t') &= -i, & \tilde{\mathcal{F}}^{pp}(t',t') &= 0,\\
G^<(t',t') &= -i\xi\rho(t'), & \tilde{\mathcal{F}}^{pp}_{ablj}(t',t') &= -\xi\tilde{\mathcal{G}}^{pp}_{ablj}(t').
\end{aligned}
\label{eq:TPPRTDEIC}
\end{equation}
The lesser initial condition of $\tilde{\mathcal{F}}^{pp}$ comes from the second integral of Eq.~\eqref{eq:TPPFdef} at $t = t'$, with its Green's functions taken at the GKBA level, as in the G1--G2 scheme. In the 2B approximation the lesser initial condition keeps its form, with $\tilde{\mathcal{G}}^{pp}$ the 2B correlator, even though $\mathcal{Z}^{pp,G}$ is absent. To close the equations, we must integrate $\tilde{\mathcal{G}}^{pp}$ and $\rho$ alongside $\tilde{\mathcal{F}}^{pp}$ and $G^{R/<}$.

\section{\texorpdfstring{\NoCaseChange{MODIFIED $GW$}}{Modified GW}}
\label{sec:PH}
\begin{figure}
    \centering
    \centerline{\includegraphics[width=\linewidth]{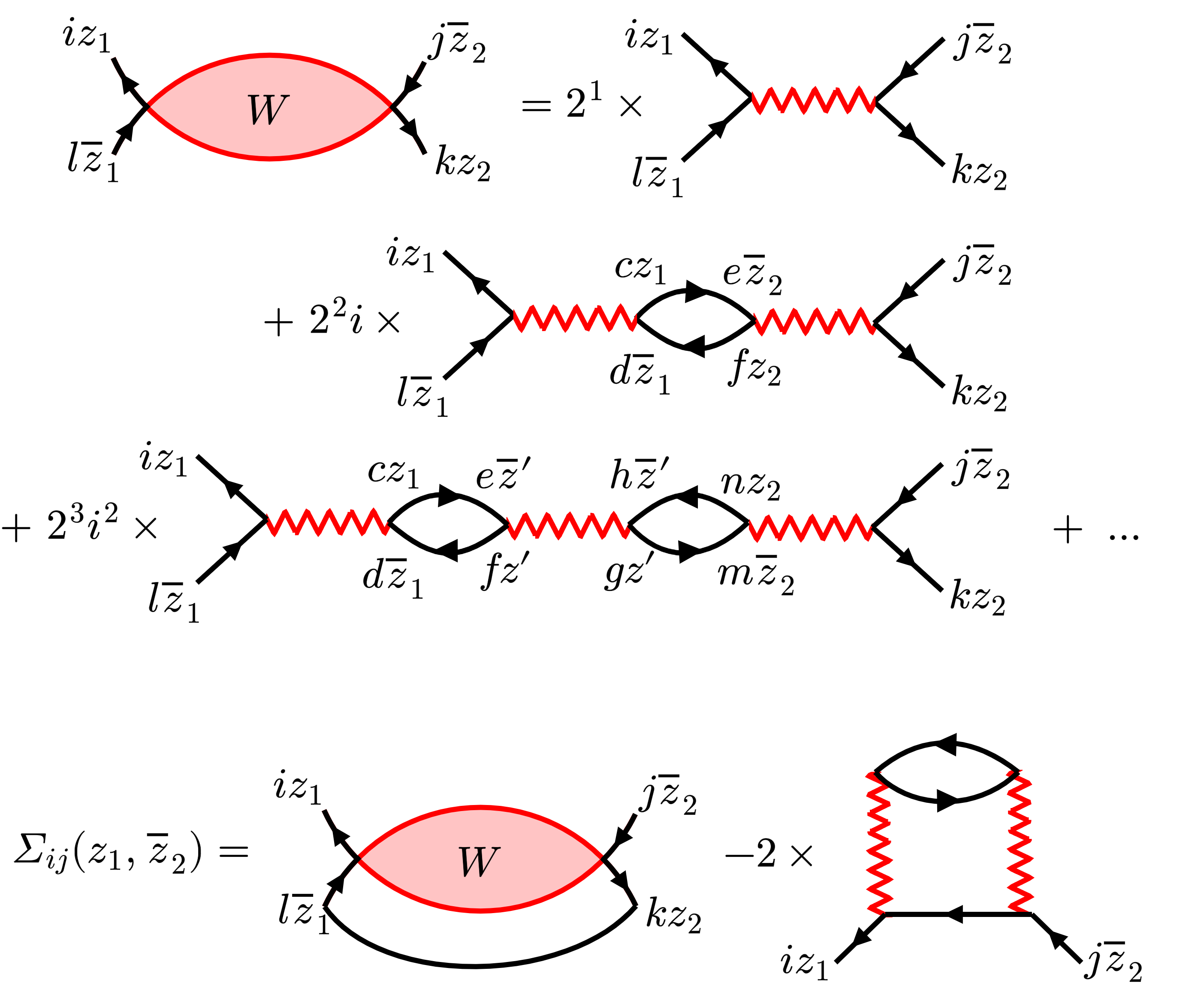}}
    \caption{Top three rows: the modified screened interaction $W_{ikjl}(z_1,z_2,\bar{z}_2,\bar{z}_1)$ (shaded blob) and the first terms of its chain expansion, Eq.~\eqref{eq:PHWrec}. The chain with $n$ interaction lines carries the factor $2^n$, which counts its $2^n$ equal-valued re-pairings (SM, Sec.~3), together with the open-chain prefactor $i^{n-1}$. Bottom row: the self-energy, Eq.~\eqref{eq:PHSigmaFull}, the single closure of $W$ minus twice the direct second-order diagram. The direct and exchange second-order diagrams are equal in value, so the subtracted term equals $\Sigma^{\rm 2B}$.}
    \label{fig:W}
\end{figure}

Besides the particle--particle ladder, a two-body interaction supports resummations in the particle--hole channel. In the $GW$ approximation the screened interaction $W$ dresses the bare interaction with a chain of polarization bubbles, and the particle--hole $T$-matrix $T^{ph}$ resums the repeated scattering of a particle--hole pair. These are distinct approximations for a general interaction, but for the interaction line $\mathcal{X}$ they coincide because $\mathcal{X}$ is (anti)symmetric in each of its index pairs, Eq.~\eqref{eq:Xtranssymm}. Every interaction line of a particle--hole chain can therefore be drawn either as a bubble-chain vertex, as in Fig.~\ref{fig:W}, or as a particle--hole ladder rung, which gives $2^n$ equal-valued diagrams at order $n$ (see SM). We therefore introduce the modified $GW$ approximation, which attaches the factor $2^n$ to every polarization chain with $n$ interaction lines and so sums all such equivalent diagrams. Closing the chain with a Green's function gives the self-energy (bottom row of Fig.~\ref{fig:W}). For $n \ge 3$ the $2^n$ closures are different self-energy diagrams, whereas at second order the four closures are the direct and the exchange diagram, each obtained twice. The m$GW$ self-energy therefore subtracts the second-order self-energy $\Sigma^{\rm 2B}$ once, Eq.~\eqref{eq:PHSigmaFull}, in order to remove the double counting. This correction is familiar from the fluctuation-exchange approximation (FLEX), discussed below Eq.~\eqref{eq:PHSigmaFull}.

\subsection{\texorpdfstring{The Modified Screened Interaction and the m$GW$ Self-Energy}{The Modified Screened Interaction and the mGW Self-Energy}}
Read off from the diagrams of Fig.~\ref{fig:W} with the Feynman rules, we see that the screened interaction $W_{ikjl}(z_1, z_2, \bar{z}_2, \bar{z}_1)$ carries four contour arguments, as do the polarization bubbles of the random-phase approximation (RPA), each a product of two Green's functions, defined as
\begin{equation}
    P_{slab}(\bar{z}_1, \bar{z}_2, z_2, z_1) = \xi i\, G_{sa}(\bar{z}_1, z_2)\, G_{lb}(\bar{z}_2, z_1).
    \label{eq:PHbubble}
\end{equation}
It can easily be verified that each polarization chain in the expansion shown in Fig.~\ref{fig:W} can be generated by the recursion
\begin{equation}
    \begin{aligned}
        W_{ikjl}(z_1, z_2, \bar{z}_2, \bar{z}_1) ={}& 2\mathcal{X}_{ikjl}(z_1,\bar{z}_1)\,\delta(z_1,z_2)\,\delta(\bar{z}_1,\bar{z}_2)\\
        {}+{}& 2\mathcal{X}_{icdl}(z_1,\bar{z}_1)\, P_{defc}(\bar{z}_1, \bar{z}', z', z_1)\\
        &\quad\times W_{fkje}(z', z_2, \bar{z}_2, \bar{z}'),
    \end{aligned}
    \label{eq:PHWrec}
\end{equation}
with internal arguments integrated.  Note here the structure of the spin-orbital indices: each tensor hands its index pair $(2,3)$ to positions $(4,1)$ of its right neighbor, while positions $(1,4)$ of the first tensor and $(2,3)$ of the last carry the external indices.  An equivalent left-grouped recursion, which splits the bare vertex off the opposite end, is given in the SM.  Splitting off the bare term defines the correlated part of the screened interaction, $W^{c} \equiv W - 2\mathcal{X}\delta\delta$, which by Eq.~\eqref{eq:PHWrec} is the pure chain term $W^c = 2\mathcal{X}PW$.

The self-energy of the m$GW$ approximation is shown in the bottom row of Fig.~\ref{fig:W}: a single closure of the full screened interaction, minus the second-order self-energy,
\begin{equation}
\begin{aligned}
    [\Sigma^{\rm MF} + \Sigma]_{ij}(z_1,\bar{z}_2) ={}& i\, W_{ikjl}(z_1, z_2, \bar{z}_2, \bar{z}_1)\, G_{lk}(\bar{z}_1, z_2)\\
    &- \Sigma^{\rm 2B}_{ij}(z_1,\bar{z}_2),
\end{aligned}
\label{eq:PHSigmaFull}
\end{equation}
again with internal arguments integrated. This closure recovers the mean field of Sec.~\ref{sec:MF} exactly. Inserting the bare term of Eq.~\eqref{eq:PHWrec} collapses the deltas and gives $i\,2\mathcal{X}_{ikjl}G_{lk} = 2\xi i\,\mathcal{X}_{iklj}G_{lk} = \Sigma^{\rm MF}_{ij}$, the \emph{full} mean-field self-energy of Sec.~\ref{sec:MF}: the factor $2$ on the interaction line contains both the Fock and the Hartree diagram.
At second order, however, this closure counts the second-order diagrams twice, which is why we must subtract $\Sigma^{\rm 2B}$, the second-order (direct plus exchange) self-energy as shown in Fig.~\ref{fig:W}.

The subtraction of $\Sigma^{\rm 2B}$ is the familiar double-counting correction of multi-channel approximations. In FLEX~\cite{Bickers1989}, written in NEGF form in Ref.~\cite{Joost2022DSL}, the self-energy is the sum of the particle--particle $T$-matrix, the particle--hole $T$-matrix and the $GW$ self-energies minus twice the second-order self-energy. Each of the three contains the second-order diagram, which is therefore counted three times and subtracted twice. For the interaction line $\mathcal{X}$, m$GW$ by construction contains both the $GW$ and the particle--hole $T$-matrix diagrams. At second order these are the same diagrams, so m$GW$ counts them twice and subtracts $\Sigma^{\rm 2B}$ once, Eq.~\eqref{eq:PHSigmaFull}, exactly as FLEX does for its two particle--hole terms.

\subsection{Contour Structure of the Screened Interaction}
The above expressions for the screened interaction contain $W$ and $P$ which are both functions of four contour arguments.  This contrasts with the particle--particle $T$-matrix expansion that contains quantities which only depend on two contour arguments, for example Eq.~\eqref{eq:T3rd}.  The four contour arguments of $W$ and $P$ originate in the contour-coincidence structure of the vertex (Fig.~\ref{fig:CC}): the two outgoing legs of $\mathcal{X}$ share one contour argument and the two incoming legs the other.  The four arguments are, however, far from independent, and in this section we demonstrate that $W$ and $P$ reduce to two-argument functions.

The necessary observation is that the interaction $\mathcal{X}(z,\bar{z})$ is instantaneous in real-time, therefore each of the pairs, $(z_1,\bar{z}_1)$, $(z_2,\bar{z}_2)$, and $(z',\bar{z}')$, in Eq.~\eqref{eq:PHWrec} is evaluated at a single real time, $t_1$, $t_2$ and $t'$, respectively.  Furthermore, the interaction line contains both a forward and a backward delta function, see Eq.~\eqref{eq:Xdecomp1}, meaning that a paired partner can either sit at the same contour point as its pair member or at the mirror image on the opposite branch, $\bar{z}_1 \in \{z_1, \bwz_1\}$ for example. A four-argument function of this type is therefore a two-argument contour function; the two extra arguments carry only one discrete bit of information each, recording whether the partner is \emph{aligned} (at the same contour point as its pair member) or \emph{mirrored} (at the mirror point).

To promote these bits to indices, we first define the \emph{partner functions}
\begin{equation}
    p_1(z) \equiv z, \qquad p_2(z) \equiv \bwz,
    \label{eq:PHpartner}
\end{equation}
which return the aligned ($\alpha = 1$) and mirrored ($\alpha = 2$) partner of a contour point $z$. In terms of these, the two single-argument decompositions of the bare interaction, Eqs.~\eqref{eq:Xdecomp2} and~\eqref{eq:Xdecomp1}, take the compact forms
\begin{align}
    \mathcal{X}(\bar{z}, z) &= \sum_{\alpha} \mathbf{x}_{\alpha}(\bar{z})\,\delta\big(z, p_\alpha(\bar{z})\big),
    \label{eq:PHxvec}\\
    \mathcal{X}(\bar{z}, z) &= \sum_{\alpha} \mathbf{x}^{(2)}_{\alpha}(z)\,\delta\big(\bar{z}, p_\alpha(z)\big),
    \label{eq:PHx2vec}
\end{align}  
respectively, with $\mathbf{x} = \big(\mathcal{X}^F,\, \mathcal{X}^B\big)^T$ and $\mathbf{x}^{(2)} = \big(\mathcal{X}^F,\, \bar{\mathcal{X}}^B\big)^T$. In this language, the familiar interaction line is a two-component \emph{vector} over the alignment index, and the only difference between the two presentations is which member of the argument pair, $\bar{z}$ or $z$, is kept as the vector's argument, the delta function setting the other argument equal to its aligned or mirrored partner.

We now insert this vector representation into the recursion, Eq.~\eqref{eq:PHWrec}. The argument $\bar{z}_1$ enters only through the leading vertex $\mathcal{X}(z_1,\bar{z}_1)$, which sets it equal to the partner function, $\bar{z}_1 = p_\alpha(z_1)$, and supplies the coefficient $\mathbf{x}_\alpha(z_1)$; iterating the recursion, the final vertex likewise sets $\bar{z}_2 = p_\beta(z_2)$. The screened interaction is therefore encoded as a $2\times2$ matrix-valued two-argument contour function,
\begin{equation}
    \begin{aligned}
    W_{ikjl}(&z_1,z_2,\bar{z}_2,\bar{z}_1) \\ &= \sum_{\alpha\beta} \mathbf{W}_{\alpha\beta,ikjl}(z_1,z_2)\, \delta\big(\bar{z}_1, p_\alpha(z_1)\big)\, \delta\big(\bar{z}_2, p_\beta(z_2)\big).
    \end{aligned}
    \label{eq:PHWmat}
\end{equation}
The polarization bubble connecting two vertices is similarly evaluated precisely at these partner points, $p_\alpha(z_1)$ and $p_\beta(z_2)$, which promotes it to a matrix as well,
\begin{equation}
    \mathbf{\Pi}_{\alpha\beta,slab}(z_1,z_2) \equiv P_{slab}\big(p_\alpha(z_1),\, p_\beta(z_2),\, z_2,\, z_1\big).
    \label{eq:PHPi}
\end{equation}

The payoff of introducing these matrix and vector quantities is that the chains of Fig.~\ref{fig:W} collapse into matrix products over the alignment indices.
With $\hat{\mathbf{x}} \equiv \mathrm{diag}(\mathbf{x})$, the recursion Eq.~\eqref{eq:PHWrec} can be written
\begin{equation}
    \mathbf{W} = 2\hat{\mathbf{x}}\delta + 2\hat{\mathbf{x}}\mathbf{\Pi}\mathbf{W},
    \label{eq:Wmatrixrecursion}
\end{equation}
where we suppress the contour, spin-orbital, and alignment indices.  Iterating this equation and collecting everything beyond the bare term defines, in exact analogy with the $pp$ channel, the matrix-valued effective inverse screening function,
\begin{equation}
    \boldsymbol{\varepsilon}^{-1} = 2\hat{\mathbf{x}}\,\mathbf{\Pi} + 2\hat{\mathbf{x}}\,\mathbf{\Pi}\,\boldsymbol{\varepsilon}^{-1} = 2\hat{\mathbf{x}}\,\mathbf{\Pi} + 2\boldsymbol{\varepsilon}^{-1}\,\hat{\mathbf{x}}\,\mathbf{\Pi}.
    \label{eq:PHepsinv}
\end{equation}
In terms of $\boldsymbol{\varepsilon}^{-1}$, we have that the matrix-valued screened interaction obeys
\begin{equation}
    \mathbf{W} = 2\hat{\mathbf{x}}\delta + 2\boldsymbol{\varepsilon}^{-1}\,\hat{\mathbf{x}}, \qquad \mathbf{W}\,\mathbf{\Pi} = \boldsymbol{\varepsilon}^{-1},
    \label{eq:PHWofeps}
\end{equation}
the exact m$GW$ analog of the $pp$ recursion, Eq.~\eqref{eq:epsinv_recursive}.

Finally, we can rewrite the correlated part of the self-energy, Eq.~\eqref{eq:PHSigmaFull}, in terms of the matrix quantities
\begin{equation}
    \begin{aligned}
        \Sigma&_{ij}(z_1,\bar{z}_2)|_{\bar{t}_2>t_1}\\ &= 2i \sum_{\alpha\beta} \big[\boldsymbol{\varepsilon}^{-1}\hat{\mathbf{x}}^{(2)}\big]_{\alpha\beta,ikjl}(z_1,\bar{z}_2)\\ &\qquad\times G_{lk}\big(p_\alpha(z_1), p_\beta(\bar{z}_2)\big) - \Sigma^{\rm 2B}_{ij}(z_1,\bar{z}_2).
        \label{eq:PHSigmaCollapse}
    \end{aligned}
\end{equation}
This expression is only valid for real-time arguments $\bar{t}_2>t_1$, which does not lead to a loss of generality as the self-energy obeys the contour reflection symmetry, Eq.~\eqref{eq:Greflectsymm}.

\subsection{G1--G2 Equations of Motion}
Inserting the self-energy, Eq.~\eqref{eq:PHSigmaCollapse}, into the history integral appearing in the EOM for the density matrix, Eq.~\eqref{eq:KBErhoI}, we find that it can be written as the contraction of the interaction tensor with a four-index correlator
\begin{equation}
    \begin{aligned}
    I_{sj}(t) &= 2\, \big[\mathcal{X}^F + \bar{\mathcal{X}}^B\big]_{ablj}(t)\;\Big[\mathcal{G}^{W}_{slab}(t) - \tfrac12\,\mathcal{G}^{W,2\rm nd}_{slab}(t)\Big],\\
    \mathcal{G}^{W}_{slab}(t) &= \sum_\alpha \int_{\mathcal{C}} dz'\; \mathbf{\Pi}_{\bullet\alpha,skib}(t_-, z')\;\boldsymbol{\varepsilon}^{-1}_{\alpha\bullet,ilak}(z', t_-).
    \end{aligned}
    \label{eq:PHI}
\end{equation}
Here, $\bullet$ denotes that the object it is attached to is independent of the respective index. Both indices marked $\bullet$ belong to the external time $t$: they select whether the partner of $t_-$ is $t_-$ itself or its mirror point $t_+$. Because $t$ is the latest time in the history integral, the Keldysh symmetry, Eq.~\eqref{eq:KeldyshSymm}, gives the same value for both choices (SM, Sec.~5). The counterterm $\mathcal{G}^{W,2\rm nd}$ is the second-order part of $\mathcal{G}^{W}$, obtained by truncating $\boldsymbol{\varepsilon}^{-1}$ to its first term $2\hat{\mathbf{x}}\mathbf{\Pi}$; the term $-\tfrac12\mathcal{G}^{W,2\rm nd}$ arises from the history integral involving $-\Sigma^{\rm 2B}$. We have that the correlator possesses the double-transpose symmetry and the conjugation relation
\begin{equation}
\begin{gathered}
    \mathcal{G}^{W}_{slab}(t) = \mathcal{G}^{W}_{lsba}(t),\\
    \mathcal{G}^{W*}_{slab}(t) = -\,\mathcal{G}^{W}_{bals}(t).
\end{gathered}
    \label{eq:PHGsym}
\end{equation}
Note that this quantity has less symmetry than the corresponding correlator for the particle--particle $T$-matrix, Eq.~\eqref{eq:TPPG2Symm}, as it lacks the single-transpose (anti)symmetries.

Just as for the particle--particle $T$-matrix, the correlator can be shown to obey a linear-scaling EOM using the GKBA.  This EOM will contain the particle--hole pair density tensors
\begin{equation}
    \mathfrak{P}^{\mu\nu}_{slab} \equiv \rho^{\mu}_{sa}\,\rho^{\nu}_{lb}, \qquad
    \mathfrak{P}^{\gtrless} \equiv \mathfrak{P}^{\gtrless\lessgtr},
    \label{eq:PHPfrak}
\end{equation}
with $\mu,\nu \in \{>,<\}$, as well as the particle--hole rung
\begin{equation}
    \mathfrak{h}^{W}_{slab} = {\wedge}_{ilak}\big[\rho^>_{si}\,\delta_{kb} + \delta_{si}\,\rho^>_{kb}\big] - {\vee}_{ilak}\big[\rho^<_{si}\,\delta_{kb} + \delta_{si}\,\rho^<_{kb}\big],
    \label{eq:PHhW}
\end{equation}
which are the analogues of $\mathfrak{L}$ and $\mathfrak{h}^{pp}$ in the particle--particle channel.  With these objects defined, the EOM reads
\begin{equation}
    \begin{aligned}
        \partial_t \tilde{\mathcal{G}}^{W}_{slab}(t) &= -i\, h^{\mathrm{MF}}_{o,sx}\, \tilde{\mathcal{G}}^{W}_{xlab} - i\, h^{\mathrm{MF}}_{o,lx}\, \tilde{\mathcal{G}}^{W}_{sxab}\\
        &\quad+ i\, \tilde{\mathcal{G}}^{W}_{slxb}\, h^{\mathrm{MF}\dagger}_{o,xa} + i\, \tilde{\mathcal{G}}^{W}_{slax}\, h^{\mathrm{MF}\dagger}_{o,xb}\\
        &\quad+ 2\Big\{ i\,\big[{\wedge}+{\vee}\big]_{icdk} \big[ \mathfrak{P}^{>}_{skib}\,\mathfrak{P}^{<}_{dlac}\\
        &\qquad+ \mathfrak{P}^{<}_{skib}\,\mathfrak{P}^{>}_{dlac} \big] \\
        &\qquad- 2i\,{\wedge}_{icdk}\; \mathfrak{P}^{>>}_{skib}\,\mathfrak{P}^{>>}_{dlac}\\
        &\qquad- 2i\,{\vee}_{icdk}\; \mathfrak{P}^{<<}_{skib}\,\mathfrak{P}^{<<}_{dlac} \Big\}\\
        &\quad+ 2\mathfrak{h}^{W}_{scdb}\, \tilde{\mathcal{G}}^{W}_{dlac}\\
        &\quad+ 2\tilde{\mathcal{G}}^{W}_{scdb}\, \mathfrak{h}^{W\dagger}_{dlac},
    \end{aligned}
    \label{eq:PHG1G2}
\end{equation}
where $\mathfrak{h}^{W\dagger}_{dlac} \equiv \mathfrak{h}^{W*}_{acdl}$ is the pair-space adjoint introduced below Eq.~\eqref{eq:TPPG2EOM}. Every term on the RHS obeys the four-index contraction structure of the chain, Eq.~\eqref{eq:PHWrec}. The source is exactly twice the particle--particle source of Eq.~\eqref{eq:TPPG2EOM}. This factor $2$ comes from the double counting of the second-order diagrams discussed at the beginning of this section. The counterterm $-\tfrac12\mathcal{G}^{W,2\rm nd}$ in the history integral, Eq.~\eqref{eq:PHI}, cures it, so that the second-order part of the m$GW$ history integral equals the 2B history integral.  The counterterm $\tilde{\mathcal{G}}^{W,2\rm nd}$ obeys Eq.~\eqref{eq:PHG1G2} without the two $\mathfrak{h}^W$ terms, which arise from the resummation not present in the 2B approximation.

The kernel $\mathfrak{h}^W$ is the particle--hole rung, in exact correspondence with $\mathfrak{h}^{pp}$: it is again an interaction line with two Green's-function lines attached. Writing $\delta_{kb} = \xi(\rho^> - \rho^<)_{kb}$, each term of Eq.~\eqref{eq:PHhW} carries two density matrices. The two rungs differ only in how these lines connect to the interaction line: in $\mathfrak{h}^{pp}$ they attach to its two outgoing legs, a particle pair, whereas in $\mathfrak{h}^W$ they attach to one outgoing and one incoming leg, a particle--hole pair. Repeating the $ph$ rung therefore builds the chain of Fig.~\ref{fig:W}, in the same way as the $pp$ rung builds the ladder of Fig.~\ref{fig:TPP}.

\subsection{RTDE Equations of Motion}
The RTDE for m$GW$ follows the same steps as for TPPX, now with the m$GW$ self-energy, Eq.~\eqref{eq:PHSigmaCollapse}, in the history integrals, Eqs.~\eqref{eq:KBERI} and~\eqref{eq:KBELI}. Equation~\eqref{eq:PHSigmaCollapse} holds with the later time in the second argument, whereas the history integrals require it in the first. We therefore again use the contour reflection symmetry of the self-energy, Eq.~\eqref{eq:Greflectsymm}, to place the later time in the second argument. For $\bar{t}<t$, the $\boldsymbol{\varepsilon}^{-1}_{\alpha\beta}(\bar{z},z)$ appearing in the self-energy, Eq.~\eqref{eq:PHSigmaCollapse}, is independent of both its column index (the alignment index $\beta$ of its second argument, which selects the partner point $p_\beta(z)$, cf.\ Eq.~\eqref{eq:PHWmat}) and the branch of $z$, the matrix analog of Eq.~\eqref{eq:epsinvKeldysh2}. The sum over $\beta$ in Eq.~\eqref{eq:PHSigmaCollapse} therefore acts only on $\mathbf{x}^{(2)}$ and produces the branch-independent sum of Eq.~\eqref{eq:XFBbarsum}. We obtain
\begin{equation}
\begin{aligned}
    I_{sj}(t,t') ={}& 2\xi\big[ \mathcal{X}^F + \bar{\mathcal{X}}^B \big]_{lsab}(t)\\ &\times\Big[\mathcal{F}^{W}_{abjl}(t, t') - \tfrac12\,\mathcal{F}^{W,2\rm nd}_{abjl}(t, t')\Big],
\end{aligned}
    \label{eq:PHIR}
\end{equation}
where we have defined
\begin{equation}
\begin{aligned}
\mathcal{F}^{W}_{abjl}(t, t') &= i \int_{t'}^{t} d\bar{t}\, \Lambda^{W,R}_{abli}(t,\bar t)\, G_{ij}^{R/<}(\bar{t}, t')\\
&\quad + i \int_{0}^{t'} d\bar{t}\, \big[\Lambda^{W,>}_{abli}(t,\bar t)\, G^<_{ij}(\bar t,t')\\
&\qquad\qquad\qquad - \Lambda^{W,<}_{abli}(t,\bar t)\, G^>_{ij}(\bar t,t')\big],
\end{aligned}
\label{eq:PHFW}
\end{equation}
where $\Lambda^{W,\gtrless}$ and $\Lambda^{W,R}$ are the Keldysh components of the contour function
\begin{equation}
\Lambda^W_{abli}(z,\bar z) \equiv \sum_\alpha \big[\boldsymbol{\varepsilon}^{-1}_{\alpha\bullet,ilak}(\bar{\zeta},z)\big]^*\, G_{bk}\big(z,p_\alpha(\bar{z})\big).
\label{eq:PHLambda}
\end{equation}
As for TPPX, the second integral of Eq.~\eqref{eq:PHFW} is present only for the lesser function. The counterterm $\mathcal{F}^{W,2\rm nd}$ is the same function with $\boldsymbol{\varepsilon}^{-1}$ truncated to its first term $2\hat{\mathbf{x}}\mathbf{\Pi}$.

Taking the derivative with respect to $t$ and inserting the GKBA into the Green's functions appearing in $\Lambda^W$, the derivation in the SM yields
\begin{equation}
    \begin{aligned}
        \partial_t\tilde{\mathcal{F}}^{W}_{abjl}(t,t') &= -i\, h^{\mathrm{MF}}_{o,ax}\, \tilde{\mathcal{F}}^{W}_{xbjl} - i\, h^{\mathrm{MF}}_{o,bx}\, \tilde{\mathcal{F}}^{W}_{axjl}\\
        &\quad+ i\, \tilde{\mathcal{F}}^{W}_{abjx}\, h^{\mathrm{MF}\dagger}_{o,xl}\\
        &\quad+ \Big\{ 2\Big[\big(\mathfrak{P}^{>}_{aefl}\,\rho^>_{bk} + \mathfrak{P}^{<}_{aefl}\,\rho^<_{bk}\big)\big[{\wedge}+{\vee}\big]_{fkie}\\
        &\qquad- 2\mathfrak{P}^{>>}_{aefl}\,{\wedge}_{fkie}\,\rho^>_{bk}\\
        &\qquad- 2\mathfrak{P}^{<<}_{aefl}\,{\vee}_{fkie}\,\rho^<_{bk}\Big]\Big\}\, G^{R/<}_{ij}\\
        &\quad+ \mathcal{Z}^{W,F}_{abjl} + \mathcal{Z}^{W,G}_{abjl},\\
        \mathcal{Z}^{W,F}_{abjl} &= 2\mathfrak{h}^{W}_{acdl}\,\tilde{\mathcal{F}}^{W}_{dbjc},\\
        \mathcal{Z}^{W,G}_{abjl} &= 2i\,\tilde{\mathcal{G}}^{W}_{aefl}\,\big[{\vee}-{\wedge}\big]_{fbie}\, G^{R/<}_{ij},
    \end{aligned}
    \label{eq:PHRTDE}
\end{equation}
where all quantities are evaluated at time $t$ except $\tilde{\mathcal{F}}^W$ and $G^{R/<}$, which carry $(t,t')$. Every term has the contraction structure of the chain, Eq.~\eqref{eq:PHWrec}. Just as in the G1--G2 case, the second-order counterterm $\tilde{\mathcal{F}}^{W,2\rm nd}$ obeys Eq.~\eqref{eq:PHRTDE} with $\mathcal{Z}^{W,F} = \mathcal{Z}^{W,G} = 0$, where, as for TPPX, $\mathcal{Z}^{W,F}$ is the rung acting on $\tilde{\mathcal{F}}^W$ and $\mathcal{Z}^{W,G}$ the coupling to $\tilde{\mathcal{G}}^W$. The initial conditions are, for the retarded (first line) and lesser (second line) functions,
\begin{equation}
\begin{aligned}
G^R(t'^+,t') &= -i, & \tilde{\mathcal{F}}^{W}(t',t') &= 0,\\
G^<(t',t') &= -i\xi\rho(t'), & \tilde{\mathcal{F}}^{W}_{abjl}(t',t') &= -\xi\tilde{\mathcal{G}}^{W}_{abjl}(t'),
\end{aligned}
\label{eq:PHRTDEIC}
\end{equation}
and the counterterm $\tilde{\mathcal{F}}^{W,2\rm nd}$ obeys the same initial conditions with $\tilde{\mathcal{G}}^{W}\to\tilde{\mathcal{G}}^{W,2\rm nd}$. As for TPPX, the lesser initial conditions come from the second integral of Eq.~\eqref{eq:PHFW} at $t = t'$, with its Green's functions taken at the GKBA level. To close the equations, the G1--G2 equations for $\rho(t)$, $\tilde{\mathcal{G}}^W(t)$ and $\tilde{\mathcal{G}}^{W,2\rm nd}(t)$ must be integrated alongside $G^{R/<}(t,t')$, $\tilde{\mathcal{F}}^W(t,t')$ and $\tilde{\mathcal{F}}^{W,2\rm nd}(t,t')$.

\section{Dynamically Screened Ladder}
\label{sec:DSL}

The ladder of Sec.~\ref{sec:PP} resums the repeated scattering of a particle pair and the modified screened interaction of Sec.~\ref{sec:PH} the particle--hole chain; each defines its own correlator and self-energy. Combining these resummations within one self-energy is the aim of the fluctuation-exchange approximation~\cite{Bickers1989} and of the parquet equations~\cite{Bickers2004,Rohringer2018}.  A different route avoids the self-energy altogether and works with the hierarchy of equations of motion for the $n$-particle reduced density matrices, which it closes by an approximation for the correlated cumulants. The hierarchy arises because the equation for $\rho$ involves the two-particle density matrix, whose equation involves the three-particle density matrix, and so on. In the time-dependent two-particle reduced-density-matrix (TD2RDM) method~\cite{Lackner2015,Lackner2017,Donsa2023}, the three-particle density matrix is written as its disconnected parts plus the connected three-particle cumulant $C_3$, and the hierarchy is closed by an approximation for $C_3$. The simplest closure sets $C_3 = 0$~\cite{WangCassing1985,Tohyama2020,Akbari2012,Joost2022DSL}. For closed systems, Joost \emph{et al.}~\cite{Joost2022DSL} showed that this closure can be written as a G1--G2 scheme, the dynamically screened ladder (DSL), in which the particle--particle and particle--hole rungs act on a single two-particle correlator, but which is not the closure of any self-energy.

In this section we extend the DSL to Lindblad dynamics with two-body loss and gain, for both statistics, together with its RTDE. We derive the equations of motion from the open-system Hamiltonian, Eq.~\eqref{eq:OSH_total}. This is equivalent to working with the Lindblad equation, but it expresses every term through the forward and backward vertices $\mathcal{X}^F$ and $\mathcal{X}^B$, as in Secs.~\ref{sec:PP} and~\ref{sec:PH}. As a result, although the DSL has no self-energy, its equations are built from the same pieces as the TPPX and m$GW$ equations: the mean-field drifts, the source terms, and the  rungs $\mathfrak{h}^{pp}$ and $\mathfrak{h}^W$ now acting on a single correlator.  Both kernels act on the same correlator and may follow one another in any order, which neither TPPX nor m$GW$ allows; Sec.~\ref{sec:DSLrelation} discusses the correlations that DSL captures which are missed by both TPPX and m$GW$ alone.

\subsection{Cumulant Closure of the Lindblad Hierarchy}\label{sec:DSLclosure}
The two-particle density matrix splits into its Hartree--Fock factorization and the connected two-particle cumulant $C_2$,
\begin{equation}
    \rho_{2,slab} = \big\langle \hat{d}^\dagger_a\hat{d}^\dagger_b\hat{d}_l\hat{d}_s\big\rangle = \rho_{sa}\rho_{lb} + \xi\,\rho_{la}\rho_{sb} + C_{2,slab},
    \label{eq:DSLcum}
\end{equation}
with $\rho_{sa} = \langle\hat{d}^\dagger_a\hat{d}_s\rangle$.  When Eq.~\eqref{eq:DSLcum} is inserted into the exact equation of motion for $\rho$ generated by the open-system Hamiltonian [Eq.~\eqref{eq:OSH_total}], its first two terms reproduce the mean-field rates of Sec.~\ref{sec:MF}. Correlations beyond mean field enter only through $C_2$. Matching these correlation terms to the history integrals in Eq.~\eqref{eq:KBErho} yields the exact two-particle correlator $\mathcal{G}$,
\begin{equation}
    C_{2,slab}(t) = 2i\xi\,\mathcal{G}_{slab}(t),
    \label{eq:DSLC2}
\end{equation}
so that the correlated part of the history integral takes the same form as in TPPX,
\begin{equation}
    I_{sj}(t) = 2\left[\mathcal{X}^F + \bar{\mathcal{X}}^B\right]_{ablj}(t)\,\mathcal{G}_{slab}(t).
    \label{eq:DSLI}
\end{equation}
We emphasize that Eqs.~\eqref{eq:DSLC2} and~\eqref{eq:DSLI} are exact: both $\mathcal{G}^{pp}$ of Sec.~\ref{sec:PP} and the combination $\mathcal{G}^W - \tfrac12\mathcal{G}^{W,2\mathrm{nd}}$ of Sec.~\ref{sec:PH} represent specific approximations to $\mathcal{G}$. By construction from the cumulant $C_2$, $\mathcal{G}$ satisfies all the (anti)symmetries and the conjugation relation of $\mathcal{G}^{pp}$, Eq.~\eqref{eq:TPPG2Symm}, and vanishes in any Gaussian state.

In the hierarchy of equations of motion, the time evolution of $C_2$ (and thus of $\mathcal{G}$) couples to the three-particle density matrix $\rho_3$. Via the standard cluster (cumulant) expansion~\cite{Fricke1996,Joost2022DSL}, $\rho_3$ decomposes into (anti)symmetrized products of the single-particle density matrix $\rho$ and two-particle cumulant $C_2$, plus the fully connected three-particle cumulant $C_3$:
\begin{equation}
    \rho_3 = \mathcal{A}\!\left[\rho \otimes \rho \otimes \rho\right] + \mathcal{A}\!\left[\rho \otimes C_2\right] + C_3,
    \label{eq:DSL_3rdm_schematic}
\end{equation}
where $\mathcal{A}$ denotes the appropriate (anti)symmetrization over single-particle indices (see the SM for the explicit index-resolved decomposition and equation of motion). To close the hierarchy at the two-particle level, we neglect genuine three-body correlations by setting $C_3 = 0$, allowing $\rho_3$ to be fully reconstructed from $\rho$ and $C_2$. Because this truncation directly closes the equal-time hierarchy without requiring the GKBA reconstruction of Secs.~\ref{sec:PP} and~\ref{sec:PH}, we parallel the notation of those sections by placing a tilde over quantities evaluated under the $C_3 = 0$ closure (such as $\tilde{\mathcal{G}}$).

Power counting shows that $C_3$ is generated at second order in the effective interaction, so setting $C_3 = 0$ introduces errors in $\partial_t C_2$ at third order and in $\partial_t\rho$ at fourth order. Consequently, the truncated hierarchy is diagrammatically exact for $\rho(t)$ through third order; at fourth order, it omits exactly the time orderings that pass through a connected three-particle state, which contain the connected cumulant $C_3$ (Sec.~\ref{sec:DSLrelation}). Because any diagrammatic two-time self-energy $\Sigma(t,t')$ automatically sums over all internal vertex time orderings, the resulting DSL dynamics cannot be derived from a standard two-time self-energy closure, in agreement with the closed-system analysis of Ref.~\cite{Joost2022DSL}.

\subsection{G1--G2 Equations of Motion}\label{sec:DSLG1G2}
With the history integral fixed by Eq.~\eqref{eq:DSLI}, it remains to find the equation of motion of $\tilde{\mathcal{G}}$. We obtain it by inserting the cumulant expansion with $C_3 = 0$ into the exact equation of motion of $C_2$ generated by the open-system Hamiltonian, Eq.~\eqref{eq:OSH_total}. The derivation is lengthy and is given in full in the SM; the result is
\begin{equation}
    \begin{aligned}
        \partial_t\tilde{\mathcal{G}}_{slab}(t) &= \partial_t\tilde{\mathcal{G}}_{slab}\big|_{\rm TPPX}\\
        &\quad+ 2(1+\xi \mathbb{P}_{ab})\Big[\mathfrak{h}^W_{scdb}\,\tilde{\mathcal{G}}_{dlac} + \tilde{\mathcal{G}}_{scdb}\,\mathfrak{h}^{W\dagger}_{dlac}\Big],
    \end{aligned}
    \label{eq:DSLG1G2}
\end{equation}
where $\partial_t\tilde{\mathcal{G}}|_{\rm TPPX}$ denotes the right-hand side of Eq.~\eqref{eq:TPPG2EOM} with $\tilde{\mathcal{G}}^{pp}$ replaced by $\tilde{\mathcal{G}}$, and $\mathbb{P}_{ab}$ exchanges the labels $a$ and $b$. This result is best read in terms of the two-particle channels of the correlator. The four legs of $\tilde{\mathcal{G}}_{slab}$, the outgoing $s,l$ and the incoming $a,b$, can be split into two pairs in three ways . We denote a splitting by its two pairs separated by a bar, for example $(s,l)|(a,b)$. A rung always attaches to the two legs of one pair. In Eq.~\eqref{eq:TPPG2EOM}, $\mathfrak{h}^{pp}$ attaches to the pair $(s,l)$ and $\mathfrak{h}^{pp\dagger}$ to the pair $(a,b)$, so the TPPX rung acts in the splitting $(s,l)|(a,b)$, which is the $pp$ channel. The splitting $(s,b)|(l,a)$ is the $ph$ channel, and $(s,a)|(l,b)$ is the crossed particle--hole ($\overline{ph}$) channel. These are the three channels of the two-particle vertex in parquet theory~\cite{Bickers2004,Rohringer2018}, where $\overline{ph}$ is also called the vertical or transverse particle--hole channel~\cite{Rohringer2018,Kugler2018}.

The $pp$ rung $\mathfrak{h}^{pp}$ and the $ph$ rung $\mathfrak{h}^{W}$, which build the ladders of Figs.~\ref{fig:TPP} and~\ref{fig:W}, enter Eq.~\eqref{eq:DSLG1G2} exactly as they enter the TPPX and m$GW$ equations: the first line is the TPPX equation, Eq.~\eqref{eq:TPPG2EOM}, and the unit part of $(1+\xi\mathbb{P}_{ab})$ in the second line is the  rung term of the m$GW$ equation, Eq.~\eqref{eq:PHG1G2}. Both ladders are therefore resummed in full within the DSL.  

Because the three rung terms  act on the same correlator, they follow one another in any order. Besides the sequences of a single term that make up the TPPX and m$GW$ correlators, the DSL correlator therefore contains sequences that mix the terms; Sec.~\ref{sec:DSLrelation} gives their content in the history integral.   For fermions on a single site with two spin-orbitals the DSL is exact; here $C_3$ vanishes identically. The reason is that $C_3$ is antisymmetric in its three annihilator indices, which on such a site take only two values. Therefore Eq.~\eqref{eq:DSLG1G2} is exact for all times, provided it starts from the exact $\tilde{\mathcal{G}}(0)$, e.g.\ that of an uncorrelated state. For bosons $C_3$ need not vanish, even for a single mode.

\subsection{RTDE Equations of Motion}
A closure of the same kind as $C_3 = 0$, which neglects the connected three-particle correlations, applies one level up, to the two-time functions. By the quantum regression theorem~\cite{Lax1963,Guarnieri2014}, the dependence of a two-time correlator on its later time is generated by the same Lindbladian as that of a one-time average.  For $t > t'$ we define the probed average of an operator $\hat{Y}$,
\begin{equation}
    \Phi_j[\hat{Y}](t,t') = \big\langle\big[\hat{Y}(t),\hat{d}^\dagger_j(t')\big]_{-\xi}\big\rangle,
    \label{eq:DSLPhi}
\end{equation}
with $[\hat{A},\hat{B}]_{-\xi} = \hat{A}\hat{B} - \xi\hat{B}\hat{A}$, so that $G^R_{sj}(t,t') = -i\Phi_j[\hat{d}_s](t,t')$. For the lesser function we instead define $\Phi_j[\hat{Y}](t,t') = \xi\langle\hat{d}^\dagger_j(t')\hat{Y}(t)\rangle$, so that $G^<_{sj}(t,t') = -i\Phi_j[\hat{d}_s](t,t')$; all relations below hold for both definitions. In both cases $\hat{d}^\dagger_j$ acts as a probe: it is applied at the earlier time $t'$, and $\Phi_j[\hat{Y}](t,t')$ records its effect on $\hat{Y}$ at the later time $t$. The equation of motion of $\Phi_j[\hat{d}_s]$ couples to the probed three-point function, which splits, in direct analogy to Eq.~\eqref{eq:DSLcum}, into its Hartree--Fock factorization and a connected remainder $\Phi^c$,
\begin{equation}
    \Phi_j\big[\hat{d}^\dagger_l\hat{d}_b\hat{d}_a\big] = \rho_{bl}\,\Phi_j[\hat{d}_a] + \xi\,\rho_{al}\,\Phi_j[\hat{d}_b] + \Phi^c_{ljab}.
    \label{eq:DSLPhic}
\end{equation}  In $\Phi^c_{ljab}(t,t')$ the indices $l$, $a$ and $b$ belong to the three operators at the later time $t$ and $j$ to the probe at $t'$.
Inserting this decomposition into the exact equation of motion for $G^R$ generated by the open-system Hamiltonian, Eq.~\eqref{eq:OSH_total}, the factorized ($\rho\Phi$) contribution reproduces the mean-field drift $h_o^{\rm MF}$ of Eq.~\eqref{eq:KBEGR},
 while beyond-mean-field correlations enter solely through $\Phi^c$. Matching these correlation terms to the history integrals, Eqs.~\eqref{eq:KBERI} and~\eqref{eq:KBELI}, yields the exact two-time correlator $\mathcal{F}$,
\begin{equation}
    \Phi^c_{ljab}(t,t') = -2i\,\mathcal{F}_{ablj}(t,t'),
    \label{eq:DSLFPhi}
\end{equation}
so that the correlated part of the history integral takes the same form as in TPPX, Eq.~\eqref{eq:TPPIR},
\begin{equation}
    I_{sj}(t,t') = 2\left[\mathcal{X}^F + \bar{\mathcal{X}}^B\right]_{lsab}(t)\,\mathcal{F}_{ablj}(t,t').
    \label{eq:DSLIR}
\end{equation}
As with Eqs.~\eqref{eq:DSLC2} and~\eqref{eq:DSLI} for $\mathcal{G}$, Eqs.~\eqref{eq:DSLFPhi} and~\eqref{eq:DSLIR} are exact: both $\mathcal{F}^{pp}$ of Sec.~\ref{sec:PP} and $\mathcal{F}^W$ of Sec.~\ref{sec:PH} represent specific approximations to $\mathcal{F}$. By construction from the connected remainder $\Phi^c$, $\mathcal{F}$ shares the index ordering and (anti)symmetry $\mathcal{F}_{ablj} = \xi\mathcal{F}_{balj}$ of $\mathcal{F}^{pp}$, and satisfies the exact initial condition $\mathcal{F}_{ablj}(t',t') = 0$ for the retarded and $\mathcal{F}_{ablj}(t',t') = -\xi\mathcal{G}_{ablj}(t')$ for the lesser components.

In the two-time hierarchy, the $t$-evolution of $\Phi^c$ (and thus of $\mathcal{F}$) couples to the probed five-point function $\Phi_j\big[\hat{d}^\dagger\hat{d}^\dagger\hat{d}\hat{d}\hat{d}\big](t,t')$. Extending the cluster expansion of Eq.~\eqref{eq:DSLPhic} by one level, each term in the decomposition of this five-point average contains a single probed block of one, three, or five operators multiplying equal-time correlators:
\begin{equation}
    \Phi_j\big[\hat{d}^\dagger\hat{d}^\dagger\hat{d}\hat{d}\hat{d}\big] = \mathcal{A}\!\left[\rho_2 \otimes \Phi_j[\hat{d}]\right] + \mathcal{A}\!\left[\rho \otimes \Phi^c\right] + \Phi^c_5,
    \label{eq:DSL_Phi5_schematic}
\end{equation}
where $\rho_2$ further splits into $\rho\otimes\rho$ and $C_2$ via Eq.~\eqref{eq:DSLcum}, and $\Phi^c_5$ denotes the fully connected five-point remainder (see the SM for the explicit index-resolved decomposition and equation of motion). To close the hierarchy at the two-particle level, the RTDE of the DSL neglects genuine three-body excitations by setting $\Phi^c_5(t,t') = 0$, allowing the five-point function to be reconstructed entirely from $\rho$, $C_2$, $G^R$, and $\mathcal{F}$. This is a truncation of the same rank as $C_3 = 0$ in Eq.~\eqref{eq:DSL_3rdm_schematic}, but a separate dynamical approximation, since the equal-time state does not determine the five-point function at $t > t'$. The two closures are nonetheless mutually consistent: for the retarded function $\Phi^c_5(t',t') = 0$ holds identically at equal times for any state (even when $C_2 \neq 0$ and $C_3 \neq 0$), while for the lesser function $\Phi^c_5(t',t') = \xi C_3(t')$, up to the order of the indices, which the G1--G2 closure already sets to zero.

Placing a tilde over quantities evaluated under the $\Phi^c_5 = 0$ closure ($\tilde{\mathcal{F}}$) and evaluating the remaining terms with the same turning-point construction as in the G1--G2 case, we find  (see the SM, Sec.~8)
\begin{equation}
    \begin{aligned}
        \partial_t\tilde{\mathcal{F}}_{ablj}(t,t') &= \partial_t\tilde{\mathcal{F}}_{ablj}\big|_{\rm TPPX}\\
        &\quad + (1+\xi \mathbb{P}_{ab})\big[\mathcal{Z}^{W,F} + \mathcal{Z}^{W,G}\big]_{abjl},
    \end{aligned}
    \label{eq:DSLRTDE}
\end{equation}
where $\partial_t\tilde{\mathcal{F}}|_{\rm TPPX}$ is the right-hand side of the TPPX equation, Eq.~\eqref{eq:TPPRTDEEOM}, with $\tilde{\mathcal{F}}^{pp}\to\tilde{\mathcal{F}}$ and $\tilde{\mathcal{G}}^{pp}\to\tilde{\mathcal{G}}$. The terms $\mathcal{Z}^{W,F}$ and $\mathcal{Z}^{W,G}$ are those of the m$GW$ equation, Eq.~\eqref{eq:PHRTDE}, with $\tilde{\mathcal{F}}^W_{abjl}\to\tilde{\mathcal{F}}_{ablj}$ and $\tilde{\mathcal{G}}^W\to\xi\tilde{\mathcal{G}}$, where $\xi$ is the explicit factor $\xi$ of the m$GW$ history integral, Eq.~\eqref{eq:PHIR}, which the DSL history integral, Eq.~\eqref{eq:DSLIR}, does not carry. Both sets of replacements hold at the same time, so every term contains only the DSL correlators, $\tilde{\mathcal{F}}$ and $\tilde{\mathcal{G}}$. As is done for TPPX and m$GW$, we propagate in $t$ at fixed $t'$, here from the initial conditions of Eq.~\eqref{eq:TPPRTDEIC} with $\tilde{\mathcal{F}}^{pp}\to\tilde{\mathcal{F}}$ and $\tilde{\mathcal{G}}^{pp}\to\tilde{\mathcal{G}}$, and integrate $\rho(t)$ and $\tilde{\mathcal{G}}(t)$ alongside with the G1--G2 equations of Sec.~\ref{sec:DSLG1G2}.

Finally, the DSL RTDE is exact in the same limit as the equal-time G1--G2 equation. Power counting shows that $\Phi^c_5(t,t')$ is generated at second order in the effective interaction, so setting $\Phi^c_5 = 0$ retains diagrammatic exactness for $G^R(t,t')$ through third order. Moreover, for fermions on a single site with two spin-orbitals, $\Phi^c_5$ is antisymmetric in three annihilator indices that take only two values and therefore vanishes identically, just as $C_3$ does, rendering the DSL $G^{R/<}(t,t')$ exact for all $t$ and $t'$, provided the G1--G2 equations start from the exact $\tilde{\mathcal{G}}(0)$.

\subsection{Relation to the Ladder Approximations}\label{sec:DSLrelation}
Equation~\eqref{eq:DSLG1G2} contains three rung terms, each acting on one of the three pairings of the legs of $\tilde{\mathcal{G}}_{slab}$ introduced below Eq.~\eqref{eq:DSLG1G2}: the $\mathfrak{h}^{pp}$ rung on $(s,l)|(a,b)$, the unit part of the $\mathfrak{h}^{W}$ rung on $(s,b)|(l,a)$, and its $\xi\mathbb{P}_{ab}$ part on $(s,a)|(l,b)$. TPPX contains only the first, m$GW$ only the second, and only the DSL contains the third (upper rows of Table~\ref{tab:DSL}). Figures~\ref{fig:TPP} and~\ref{fig:W} show the ladder and the chain that define TPPX and m$GW$. Both are built by repeated application of a rung. A diagram of the history integral with $n$ interaction lines consists of the source, $n-2$ rungs and the closing vertex, Eq.~\eqref{eq:DSLI}. The source, every rung and the closing vertex each carry one interaction line. In TPPX and m$GW$ every rung of such a sequence is the same, the $\mathfrak{h}^{pp}$ rung in the ladder of Fig.~\ref{fig:TPP} and the unit part of the $\mathfrak{h}^{W}$ rung in the chain of Fig.~\ref{fig:W}. At order $n$, however, the source can also be followed by $n-2$ rungs of different types in any order. TPPX and m$GW$ miss these sequences, because each contains only one type of rung. Equation~\eqref{eq:DSLG1G2} contains both rungs acting on the same correlator and therefore contains such mixed sequences.

We now use these sequences to count, order by order, which skeleton diagrams of the history integral each approximation contains. At third order there are 10 skeleton diagrams (third-order row of Table~\ref{tab:DSL}). At third order the source is followed by a single rung. The $\mathfrak{h}^{pp}$ rung gives the 2 particle--particle ladder diagrams of Fig.~\ref{fig:TPP}, the third-order content of TPPX. The closing vertex $[\mathcal{X}^F+\bar{\mathcal{X}}^B]_{ablj}$ is (anti)symmetric in $a$ and $b$, Eq.~\eqref{eq:Xtranssymm}, so the unit and the $\xi\mathbb{P}_{ab}$ part of the $\mathfrak{h}^W$ rung contribute equally to $I(t)$, each half the value of every one of the 8 chain diagrams of Fig.~\ref{fig:W}. m$GW$, which has only the unit part, obtains these diagrams in full because its source is doubled. The DSL, with its source counted once, obtains them in full from the two parts together. The DSL therefore contains all 10 third-order diagrams and is exact through third order, as anticipated in Sec.~\ref{sec:DSLclosure}.

At fourth order the DSL is no longer exact. To identify what it misses, we enumerate all 82 fourth-order skeleton diagrams (last row of Table~\ref{tab:DSL}). The history integral now contains one interaction line at time $t$ and three whose times are integrated, so each diagram is the sum of six contributions, one for each ordering of these three times. In TPPX, two $\mathfrak{h}^{pp}$ rungs give the 2 fourth-order particle--particle ladder diagrams. In m$GW$, two unit parts of the $\mathfrak{h}^W$ rung, with the doubled source, give the 16 chain diagrams. The DSL contains both of these sets in every time ordering. Of the remaining 64 diagrams, the DSL captures each in only 2 of its 6 time orderings, the entry $18 + 64^\ast$ of the table. The omitted orderings are those that pass through a connected three-particle state: each of them can be written as an expression containing the connected three-particle cumulant $C_3$, which the closure sets to zero, whereas each retained ordering contains only $\rho$ and $C_2$, either as products of $\rho$ and $C_2$ or as the fully disconnected product of three $\rho$.

By rule (FR3), a self-energy diagram contains every time ordering of its internal vertices. The DSL keeps some time orderings of 64 fourth-order diagrams and drops others; therefore it is not the closure of any self-energy (sixth row of Table~\ref{tab:DSL}), in agreement with Sec.~\ref{sec:DSLclosure} and Ref.~\cite{Joost2022DSL}.

\begin{table}[htpb]
    \centering
    \caption{Upper rows: terms of the G1--G2 equations, Eqs.~\eqref{eq:TPPG2EOM}, \eqref{eq:PHG1G2} and~\eqref{eq:DSLG1G2} (and the RTDEs, Eqs.~\eqref{eq:TPPRTDEEOM}, \eqref{eq:PHRTDE} and~\eqref{eq:DSLRTDE}). Lower rows: whether a self-energy exists, and the number of skeleton self-energy diagrams contained at third order (of 10) and fourth order (of 82), all evaluated with the same Green's-function lines. $^\ast$Each of the 64 is contained in 2 of its 6 internal time orderings (Sec.~\ref{sec:DSLrelation}).}
    \label{tab:DSL}
    \begin{tabular}{llll}
    \hline\hline
    Term & TPPX & m$GW$ & DSL \\
    \hline
    Source & once & twice & once \\
    Counterterm & --- & $\tilde{\mathcal{G}}^{W,2\rm nd}$, $\tilde{\mathcal{F}}^{W,2\rm nd}$ & --- \\
    $\mathfrak{h}^{pp}$ rung & yes & --- & yes \\
    $\mathfrak{h}^{W}$ rung, unit part & --- & yes & yes \\
    $\mathfrak{h}^{W}$ rung, $\xi\mathbb{P}_{ab}$ part & --- & --- & yes \\
    \hline
    Self-energy & yes & yes & no \\
    3rd-order diagrams (of 10) & 2 & 8 & 10 \\
    4th-order diagrams (of 82) & 2 & 16 & $18 + 64^\ast$ \\
    \hline\hline
    \end{tabular}
\end{table}

Finally, perturbative power counting in $\mathcal{X}$ relates the two seemingly distinct truncations, the GKBA propagator reconstruction and the $C_3 = 0$ cumulant truncation.  The generation of fully connected cumulants $C_n$ requires $n-1$ interaction lines, so $C_3$ is of second order. It enters the equation of motion of $C_2$ through one interaction line, and $C_2$ enters that of $\rho$ through another. Truncating $C_3$ therefore changes $C_2$ at third order and $\rho$ at fourth order.  In the G1--G2 formulation of TPPX and m$GW$ (Secs.~\ref{sec:PP} and~\ref{sec:PH}), we use the GKBA to reconstruct the time-off-diagonal Green's functions appearing in the correlated self-energy.  The lowest order correlation self-energy is the second-Born self-energy which is order $\mathcal{X}^2$.  The Green's function lines which appear inside those diagrams are accurate to the mean-field order $\mathcal{X}^1$, so their error is of second order and enters the second-order self-energy at fourth order. Within the diagrams an approximation contains, the GKBA therefore preserves all contributions through third order, matching the perturbative accuracy of the $C_3 = 0$ truncation.

\section{\texorpdfstring{Results}{Results}}
\label{sec:results}
We now test the approximate schemes against exact solutions of the Lindblad equation, Eq.~\eqref{eq:LIND}, for three systems of increasing size: a single lossy site, a lossy plaquette, and a dissipative impurity coupled to a small non-Markovian bath. None of the three systems has an interaction in $\hat H$, so every correlation we compute is generated solely by the loss. The equations of Secs.~\ref{sec:PP}--\ref{sec:DSL} hold for both statistics and for general two-body loss and gain. Here we treat spin-$\tfrac12$ fermions with on-site pair loss. This is the loss process of reactive fermionic KRb molecules~\cite{Yan2013,Zhu2014} and of fermionic ${}^{173}$Yb atoms~\cite{Sponselee2018,Honda2023}. We compare MF (Sec.~\ref{sec:MF}), 2B (Sec.~\ref{sec:PP}), TPPX (Sec.~\ref{sec:PP}), m$GW$ (Sec.~\ref{sec:PH}) and the DSL (Sec.~\ref{sec:DSL}). All runs start from uncorrelated states, specified by $\rho(0)$, with all two-particle correlators zero at $t = 0$. Besides the particle number $N(t)$ we monitor the double occupancy $D_{\mathbf r}(t) = \langle\hat n_{\mathbf r\uparrow}\hat n_{\mathbf r\downarrow}\rangle$. It fixes the loss rate through the exact relation $\dot N = -4\gamma\sum_{\mathbf r}D_{\mathbf r}$, which holds in every scheme. The m$GW$ correlator $\tilde{\mathcal{G}}^W$ lacks the (anti)symmetry of a two-particle density matrix, so for m$GW$ we obtain $D$ from the equation of motion of $\rho$.
\subsection{\texorpdfstring{Single lossy site}{Single lossy site}}
\label{sec:res_site}
\begin{figure*}[t]
    \centering
    \includegraphics[width=\textwidth]{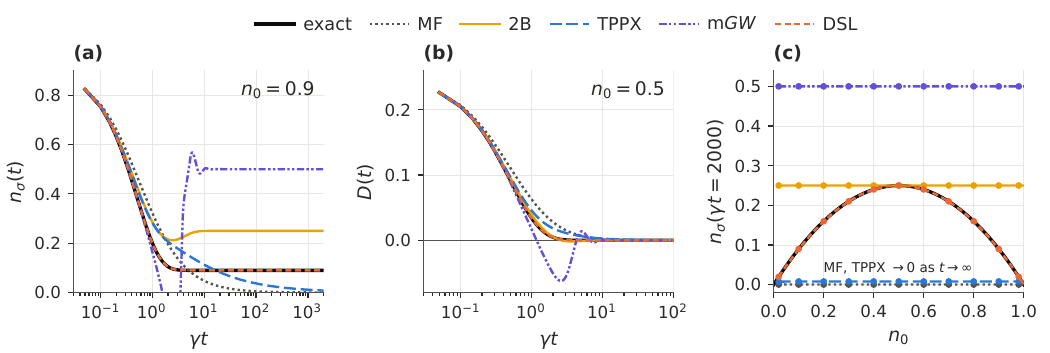}
    \caption{Single lossy site; all observables depend on time only through $\gamma t$. (a)~Occupation per spin $n_\sigma(t)$ from $n_0 = 0.9$. (b)~Double occupancy $D(t)$ from $n_0 = 0.5$; since $\dot n_\sigma = -2\gamma D$, a negative $D$ means that particles are created. (c)~Occupation per spin at $\gamma t = 2000$ versus the initial filling $n_0$. The DSL reproduces the exact steady state $n_\infty = n_0(1-n_0)$; 2B and m$GW$ approach the $n_0$-independent values $n_\sigma = 1/4$ and $1/2$; MF and TPPX decay as $1/(2\gamma t)$ and $(8\gamma t)^{-1/2}$ and are not yet empty at $\gamma t = 2000$. In~(a) the vertical axis is cut at zero; m$GW$ becomes negative during the transient and leaves the frame.}
    \label{fig:site}
\end{figure*}

On a single site with $\hat H = 0$ and $\hat L = \sqrt\gamma\,\hat d_\downarrow\hat d_\uparrow$, every scheme reduces to a few coupled ordinary differential equations, and time enters only through $\gamma t$. We start from uncorrelated states with occupation $n_0$ per spin. The loss acts only on the doubly occupied component, of weight $D(0) = n_0^2$; the singly occupied components are dark. The exact occupation per spin therefore saturates at $n_\infty = n_0(1-n_0)$, which depends on the initial state. Every scheme except the DSL fails qualitatively [Fig.~\ref{fig:site}]. The DSL reproduces the exact dynamics, because for fermions on a single site $C_3$ vanishes identically and the $C_3 = 0$ closure is exact (Sec.~\ref{sec:DSLG1G2}).

The failures of the other schemes are best understood through the double occupancy $D = n^2 + C_2$, which is the sum of its uncorrelated value $n^2$ and the cumulant $C_2$. The loss builds up a negative $C_2$, which lowers $D$ below $n^2$. We call this reduction the on-site correlation hole. Without double occupancy there is no loss, so the exact dynamics reaches its steady state when the correlation hole cancels the uncorrelated value, $C_2 = -n_\infty^2$, and $D = 0$. To stop the loss of particles, an approximation must therefore build up a cumulant large enough to cancel $n^2$. MF and TPPX do not, and they keep draining the site [Fig.~\ref{fig:site}(a)]. MF has no correlation hole, $C_2 = 0$, so $\dot n = -2\gamma n^2$ and $n \simeq 1/(2\gamma t)$. TPPX builds up a negative $C_2$, but a residual double occupancy $D \simeq 2n^3$ remains, which gives the slower decay $n \simeq (8\gamma t)^{-1/2}$.

2B and m$GW$ fail in the opposite way. Neither contains the particle--particle ladder (no $\mathfrak{h}^{pp}$ rung, Table~\ref{tab:DSL}), and in both the correlation hole overshoots, $C_2 < -n^2$. The double occupancy then turns negative and the lossy site gains particles, which shows up as the rebound of $n_\sigma$ in Fig.~\ref{fig:site}(a). The overshoot is much larger in m$GW$ than in 2B, and from $n_0 = 0.9$ the m$GW$ occupation itself becomes negative. At late times the occupations of both 2B and m$GW$ no longer depend on $n_0$ [Fig.~\ref{fig:site}(c)]. For 2B, this steady state coincides with the exact one at $n_0 = 0.5$, which is why 2B appears so accurate in Fig.~\ref{fig:site}(b).

\subsection{\texorpdfstring{Lossy plaquette}{Lossy plaquette}}
\label{sec:res_plaq}
\begin{figure}[t]
\centering
\includegraphics[width=\linewidth]{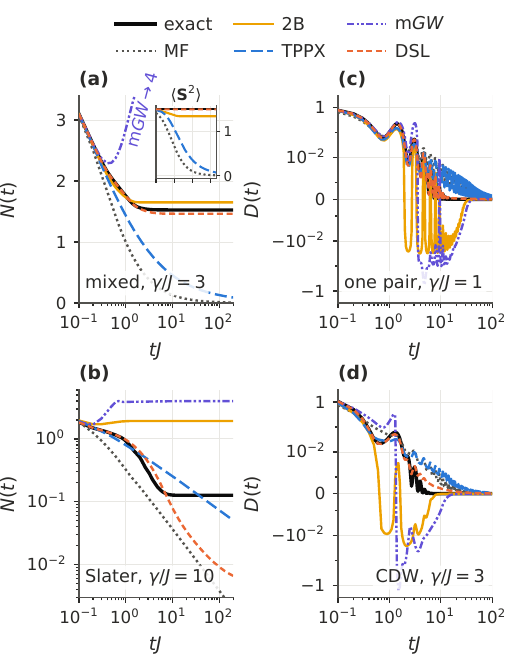}
\caption{Lossy $2\times2$ plaquette ($J = 1$). (a,b)~Total particle number $N(t)$ from (a)~the maximally mixed state $\rho = \tfrac12\mathds 1$ at $\gamma/J = 3$ and (b)~the half-filled Slater determinant at $\gamma/J = 10$ (logarithmic scale); in~(a), m$GW$ leaves the frame and saturates at $N = 4$. Inset of~(a): total spin $\langle\hat{\mathbf S}^2\rangle(t)$ on the time axis of~(a); the exact and DSL curves coincide (m$GW$ omitted, since its two-body density matrix is not defined unambiguously). (c,d)~Total double occupancy $D(t) = \sum_{\mathbf r}D_{\mathbf r}(t)$ from (c)~a single on-site pair at $\gamma/J = 1$ and (d)~a charge-density wave (CDW) at $\gamma/J = 3$, on a symmetric logarithmic axis (linear for $|D| < 10^{-3}$). A negative $D$ means that particles are created, $\dot N = -4\gamma D > 0$.}
\label{fig:plaq}
\end{figure}

We next consider a $2\times2$ plaquette with nearest-neighbor hopping and the same on-site pair loss on every site,
\begin{equation}
\hat H = -J\sum_{\langle\mathbf r\mathbf r'\rangle\sigma}\hat c^\dagger_{\mathbf r\sigma}\hat c_{\mathbf r'\sigma}, \qquad \hat L_{\mathbf r} = \sqrt\gamma\,\hat c_{\mathbf r\downarrow}\hat c_{\mathbf r\uparrow},
\label{eq:plaqmodel}
\end{equation}
where $J = 1$ sets the energy unit. In the notation of Table~\ref{tab:jump_operators}, the two-body loss tensor reads ${\vee}_{iklj} = \tfrac{\gamma}{2}\,\delta_{\mathbf r_i\mathbf r_k}\delta_{\mathbf r_k\mathbf r_l}\delta_{\mathbf r_l\mathbf r_j}\,\epsilon_{\sigma_k\sigma_i}\epsilon_{\sigma_l\sigma_j}$ (with $\epsilon$ the two-dimensional Levi-Civita symbol), and the gain tensor vanishes (${\wedge} = 0$). Equation~\eqref{eq:plaqmodel} is the standard model of on-site two-body loss in ultracold gases, where inelastic collisions, chemical reactions or photoassociation eject both colliding partners from the trap~\cite{Syassen2008,Yan2013,Tomita2017}. We benchmark the approximations across seven uncorrelated initial states: the half-filled Fermi sea (Slater determinant), a charge-density wave (CDW; two doubly occupied sites), the maximally mixed state $\rho = \tfrac12\mathds{1}$, a single localized on-site pair, a partially spin-polarized mixed state ($\rho_\uparrow = \tfrac34\mathds 1$, $\rho_\downarrow = \tfrac14\mathds1$), a spin-imbalanced Slater determinant with three $\uparrow$ and one $\downarrow$ fermion ($3\!\uparrow\!1\!\downarrow$), and the N\'eel state with one fermion per site and alternating spins, the analogue of the singly occupied lattices prepared in two-body loss experiments with ultracold molecules and atoms~\cite{Syassen2008,Sponselee2018}. With five loss rates, $\gamma/J \in \{0.1, 0.3, 1, 3, 10\}$, this gives 35 trajectories, each compared with the exact solution of the Lindblad equation. Table~\ref{tab:plaqerr} gives for every scheme and initial state the deviation of $N(t)$ from the exact $N_{\rm ex}(t)$, relative to the initial particle number and averaged uniformly over the time window $0\le tJ\le200$ of each run, $\frac{J}{200}\int_0^{200/J}dt\,|N(t)-N_{\rm ex}(t)|/N(0)$, and then averaged over the five loss rates. The DSL is the most accurate scheme for each of the seven initial states; its mean error, $0.0085$, is an order of magnitude below those of MF ($0.11$) and TPPX ($0.12$) and further below those of 2B ($0.23$) and m$GW$ ($0.73$).

\begin{table*}[t]
\caption{Lossy plaquette: time-averaged relative error of the total particle number, $\langle|N(t) - N_{\rm ex}(t)|\rangle_t/N(0)$ over $0\le tJ\le200$, averaged across all five loss rates $\gamma/J$ for each approximation and initial state; the last column is the mean over all trajectories of a scheme. ${}^*$Excludes one diverged m$GW$ trajectory at $\gamma/J = 1$. ${}^\dagger$Excludes the diverged DSL trajectory at $\gamma/J = 10$.}
\label{tab:plaqerr}
\begin{ruledtabular}
\begin{tabular}{lcccccccc}
 & Slater & CDW & mixed & pair & polarized & $3\!\uparrow\!1\!\downarrow$ & N\'eel & mean \\
\hline
MF & 0.033 & 0.018 & 0.34 & 0.032 & 0.060 & 0.0011 & 0.29 & 0.11 \\
 2B & 0.34 & 0.37 & 0.029 & 0.73 & 0.056 & 0.00092 & 0.069 & 0.23 \\
TPPX & 0.044 & 0.052 & 0.28 & 0.074 & 0.058 & 0.00074 & 0.33 & 0.12 \\
m$GW$ & 0.77 & 0.85 & 0.57 & 1.7 & 0.38 & 0.28$^*$ & 0.48 & 0.73 \\
DSL & 0.016 & 0.0074 & 0.014 & 0.0047 & 0.0092 & 0.00043 & 0.0081$^\dagger$ & 0.0085 \\
\end{tabular}
\end{ruledtabular}
\end{table*}

\subsubsection{Dark states}
The jump operator $\hat L_{\mathbf r}$ annihilates the on-site spin singlet, so $\hat H$ and every $\hat L_{\mathbf r}$ commute with $\hat S_z$ and $\hat{\mathbf S}^2$, and the adjoint Lindbladian annihilates both operators~\cite{Albert2014,BucaProsen2012}. The weight in each total-spin sector is therefore conserved~\cite{Rosso2021}, and states of nonzero total spin cannot decay completely: once the singlet pairs are lost, the exact $N(t)$ reaches a dark-state plateau of at least $\sum_S 2S\,P_S$, where $P_S$ is the initial weight of total spin $S$~\cite{FossFeig2012}. Such a plateau has been observed in the experiment of Ref.~\cite{Sponselee2018}. When the plateau is fixed by the magnetization $N_\uparrow - N_\downarrow$, a one-body quantity, as for the $3\!\uparrow\!1\!\downarrow$ start, every scheme except m$GW$ reaches the exact $N_\infty = 2$ ($3\!\uparrow\!1\!\downarrow$ column of Table~\ref{tab:plaqerr}).

In spin-balanced states, $\langle\hat S_z\rangle = 0$, the bound depends on the two-body spin correlations that enter $\langle\hat{\mathbf S}^2\rangle$. The plateau can lie above it, because the hopping on the plaquette also admits two dark two-particle spin singlets. From the maximally mixed state at $\gamma/J = 3$ [Fig.~\ref{fig:plaq}(a)] the exact $N$ saturates on a plateau and the DSL just below it, whereas MF and TPPX decay toward zero, 2B overshoots the plateau, and m$GW$ fills the plaquette. MF and TPPX miss the plateau because they lose the total spin [inset of Fig.~\ref{fig:plaq}(a)]. MF replaces the on-site double occupancy by the product of the spin densities, $D_{\mathbf r} = n_{\mathbf r\uparrow}n_{\mathbf r\downarrow}$, and therefore averages over the spin state of the pair. A spin-triplet pair cannot occupy a single site and is dark, but in MF it has the same double occupancy as a singlet pair with the same densities and is lost at the same rate.

The DSL, in contrast, conserves the total spin exactly in every run. This is a property of the DSL equations, not of the particular model or initial state. Because the adjoint Lindbladian annihilates $\hat{\mathbf S}^2$ as an operator, $d\langle\hat{\mathbf S}^2\rangle/dt$, written in terms of the one-, two- and three-body density matrices, vanishes identically, whatever their values. The DSL equations for $\rho$ and $C_2$ are the exact hierarchy equations with only the three-body density matrix replaced by its $C_3 = 0$ form, so they inherit $d\langle\hat{\mathbf S}^2\rangle/dt = 0$. The same argument holds for every one- or two-body observable conserved by the exact dynamics. MF, 2B and TPPX do not propagate the two-particle density matrix with the exact hierarchy equation and therefore carry no such guarantee.

\subsubsection{Strong loss and the limit of the DSL}
The half-filled Slater determinant at $\gamma/J = 10$ [Fig.~\ref{fig:plaq}(b)] is the hardest case for the DSL. The exact $N$ reaches a dark-state plateau, whereas the DSL keeps losing particles. MF and TPPX also decay toward zero, and 2B and m$GW$ gain particles. From the Slater start the DSL deficit grows with the loss rate, and at large $\gamma$ the DSL almost completely empties the lattice. This error comes from the neglected connected three-particle correlations. For lossy fermionic molecules, a mean-field description likewise predicts too low a saturation density, which Ref.~\cite{Zhu2014} attributes to the growth of spin correlations. It shows up as a correlation hole that never becomes complete: $D$ stays positive and keeps draining $N$.

\subsubsection{Double occupancy and correlation hole}
On each site the cumulant $C_{2,\mathbf r} = D_{\mathbf r} - n_{\mathbf r\uparrow}n_{\mathbf r\downarrow}$ measures the on-site correlation hole of Sec.~\ref{sec:res_site}, and the total double occupancy $D(t) = \sum_{\mathbf r}D_{\mathbf r}(t)$ sets the loss rate. From a single on-site pair [Fig.~\ref{fig:plaq}(c)] or the CDW [Fig.~\ref{fig:plaq}(d)], the exact $D(t)$ decays with damped oscillations as pairs tunnel to neighboring sites and back. The DSL follows these oscillations closely and keeps $D \geq 0$ in both cases. Across the broad range of initial states with doubly occupied sites, the DSL gives the most accurate $D(t)$ of all schemes. The two failure modes of Sec.~\ref{sec:res_site} reappear for the diagrammatic approaches. In MF and TPPX, $D$ stays positive, but the correlation hole remains too shallow. At late times their $D$ lies above the exact one, and the oscillations decay too slowly [Fig.~\ref{fig:plaq}(c,d)]. In 2B and m$GW$ the hole overshoots, $C_{2,\mathbf r} < -n_{\mathbf r\uparrow}n_{\mathbf r\downarrow}$, and $D$ turns negative, much more strongly in m$GW$ than in 2B [Fig.~\ref{fig:plaq}(c,d)], so particles are created during the transient.

A negative double occupancy is one form of a violation of positivity. MF never violates the positivity of $D_{\mathbf r}$ and of $\rho$. TPPX and the DSL violate it only weakly, apart from the diverged DSL trajectory, whereas 2B violates it in most runs and m$GW$ in all of them, with strongly negative eigenvalues of $\rho$ in m$GW$. The DSL violates the two-particle positivity conditions more often. We expect that these violations can be removed by purification schemes that restore the positivity of the reduced density matrices during the propagation~\cite{Mazziotti2002,Lackner2015,Lackner2017,Joost2022DSL,Pescoller2025}, which we return to in the outlook (Sec.~\ref{sec:conclusion}).

\subsubsection{Quantum Zeno crossover}
\begin{figure}[t]
\centering
\includegraphics[width=\linewidth]{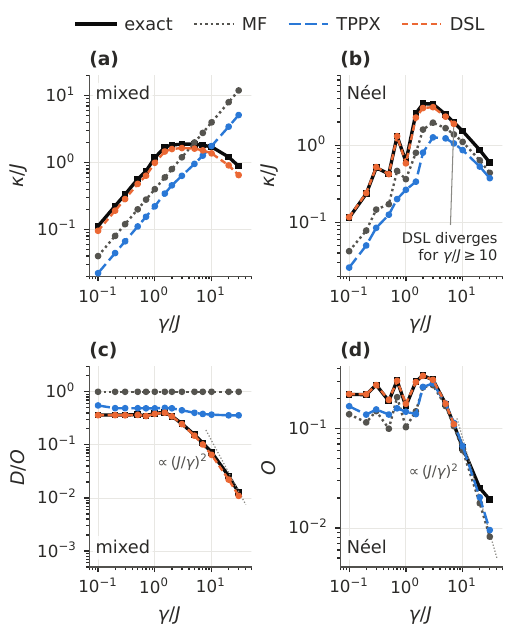}
\caption{Quantum Zeno crossover on the lossy plaquette, from the maximally mixed state (left column) and the N\'eel state (right column). (a,b)~Loss coefficient $\kappa$ (defined in the text) versus $\gamma/J$. For $\gamma/J \lesssim 1$ the N\'eel start loses particles in bursts set by the hopping period, which makes $\kappa$ irregular. The DSL diverges from the N\'eel state for $\gamma/J \geq 10$. (c,d)~Averages over the time window in which $\kappa$ is measured of the quantity that carries the suppression of the loss for each start. (c)~correlation-hole factor $D/O$ from the mixed state, where $O = N^2/16$ by symmetry; (d)~$O$ from the N\'eel state. The dotted lines are $\propto (J/\gamma)^2$.}
\label{fig:zeno}
\end{figure}

The double occupancy sets the loss rate, and at strong loss the loss suppresses the double occupancy itself. The loss rate then falls as the loss strength grows, which is the continuous quantum Zeno effect. It has been observed with bosonic~\cite{Syassen2008} and fermionic~\cite{Zhu2014} molecules in optical lattices, where the effective loss rate falls as $J^2/\gamma$~\cite{Syassen2008,GarciaRipoll2009,Zhu2014}. The full crossover, a loss rate that first grows with the loss strength and then decreases, has been observed with bosonic atoms~\cite{Tomita2017}.
Following these experiments, we characterize the loss by a two-body loss coefficient $\kappa$, which we extract from the decay of $N(t)$ toward its steady state after an initial transient. Figure~\ref{fig:zeno}(a,b) shows $\kappa$ versus $\gamma$ for two different initial conditions. In the exact dynamics $\kappa$ grows linearly with $\gamma$ at weak loss, peaks near $\gamma/J \approx 2$--$3$, and falls off approximately as $J^2/\gamma$ at strong loss. This turnover demonstrates the quantum Zeno effect. Strong loss removes every configuration in which two opposite spins meet on a site faster than hopping can create it, so the double occupancy is suppressed as $D \propto (J/\gamma)^2$, and the loss rate $4\gamma D$ falls as $J^2/\gamma$. Writing $D = O + \sum_{\mathbf r} C_{2,\mathbf r}$, with $O = \sum_{\mathbf r} n_{\mathbf r\uparrow}n_{\mathbf r\downarrow}$ the double occupancy of uncorrelated spins, the suppression can take two forms: the spin densities separate, which lowers $O$ and is a one-body effect available to MF, or the correlation hole deepens, which lowers $D/O$ and is a two-body effect. Which form is available depends on the initial state, and Fig.~\ref{fig:zeno}(c,d) shows, for each start, the quantity that carries the suppression.

From the spin-balanced mixed state [Fig.~\ref{fig:zeno}(a,c)] the site densities stay uniform by symmetry, $O = N^2/16$, so only the correlation hole can suppress the loss. The exact $D/O$ falls as $(J/\gamma)^2$, and the DSL follows it, with $\kappa$ slightly below the exact value but following its trend closely. MF has no correlation hole, $D/O = 1$, so its loss rate $4\gamma O$ is not suppressed and $\kappa$ grows without bound. In TPPX the correlation hole is built but never becomes complete (Sec.~\ref{sec:res_site}). The TPPX $D/O$ starts to decrease at about the same $\gamma$ as the exact one [Fig.~\ref{fig:zeno}(c)], but TPPX misses most of the correlations and $D/O$ levels off at large $\gamma$. As a result, $\kappa$ again grows monotonically.

From the N\'eel state [Fig.~\ref{fig:zeno}(b,d)] the spins start on different sites. The site densities are then not fixed by symmetry, and their separation can carry the suppression. In MF each fermion moves in an absorbing potential on the sites occupied by the opposite spin. A strong absorber suppresses the amplitude of the fermion on these sites, so the spin densities stay staggered and $O$ falls as $(J/\gamma)^2$, a single-particle Zeno effect. MF and TPPX therefore also turn over, TPPX through the same density mechanism with only a weak correlation hole, but both strongly underestimate the peak of $\kappa$. The DSL follows the exact $\kappa$ through the crossover, but from the N\'eel state at $\gamma/J \geq 10$ it diverges. This is the only one of the 35 plaquette trajectories in which the DSL diverges, and we return to it in the outlook.

\subsection{\texorpdfstring{Dissipative impurity with Lindblad pseudomodes}{Dissipative impurity with Lindblad pseudomodes}}
\label{sec:res_imp}
We finally consider an impurity, a single site with the same on-site pair loss as the lossy site and the plaquette, $\hat L = \sqrt\gamma\,\hat d_\downarrow\hat d_\uparrow$, and, like them, no interaction in $\hat H$. The impurity is attached to two non-Markovian baths, one that removes particles from the impurity and one that supplies them. Each bath is represented by a few additional orbitals whose occupations have finite lifetimes. The first consists of $N_>$ \emph{greater} modes $\hat p^>_{k\sigma}$, which are initially empty and subject to one-body loss, so that a particle that hops in from the impurity is eventually removed. The second consists of $N_<$ \emph{lesser} modes $\hat p^<_{k\sigma}$, which are initially filled and subject to one-body gain, so that a hole that hops in from the impurity is eventually refilled. The impurity can therefore reach a steady state in which the pair loss is balanced by refilling from the bath. Such modes are the Lindblad pseudomodes that reproduce the effect of a Gaussian bath on the impurity exactly when their parameters are fitted to its hybridization function~\cite{Garraway1997,tamascelli_nonperturbative_2018,huang_coupled_2026,Pleasance2020}; for fermionic impurities the same construction underlies the auxiliary master equation approach~\cite{Arrigoni2013,Dorda2014}; here we choose them directly, small enough for an exact solution. The Hamiltonian and jump operators are
\begin{equation}
\begin{aligned}
    \hat H ={}& \varepsilon_d\sum_\sigma \hat n_{d\sigma} + \sum_{\sigma,\,\nu=\gtrless}\Big[\sum_{kl}\mathbf H^\nu_{kl}\,\hat p^{\nu\dagger}_{k\sigma}\hat p^\nu_{l\sigma}\\
    &+ \sum_k\big(g^\nu_k\,\hat p^{\nu\dagger}_{k\sigma}\hat d_\sigma + \mathrm{h.c.}\big)\Big],\\
    \hat L^>_{k\sigma} ={}& \sqrt{\Gamma^>_k}\,\hat p^>_{k\sigma}, \qquad \hat L^<_{k\sigma} = \sqrt{\Gamma^<_k}\,\hat p^{<\dagger}_{k\sigma},\\
    \hat L ={}& \sqrt\gamma\,\hat d_\downarrow\hat d_\uparrow .
\end{aligned}
    \label{eq:impmodel}
\end{equation}
Here $\hat d_\sigma$ annihilates a particle of spin $\sigma$ on the impurity, $\mathbf H^\nu$ is the Hermitian single-particle Hamiltonian of the modes of family $\nu$, and $g^\nu_k$ couples mode $k$ to the impurity.

The Lindblad equation, Eq.~\eqref{eq:LIND}, for this system contains three kinds of jump operators: $\hat L^>_{k\sigma}$, one-body loss from greater mode $k$; $\hat L^<_{k\sigma}$, one-body gain into lesser mode $k$; and the pair loss $\hat L$ on the impurity. The first two are the one-body loss and gain rows of Table~\ref{tab:jump_operators}. Their only nonzero coefficients are $a_{k\sigma} = \sqrt{\Gamma^>_k}$ and $b_{k\sigma} = \sqrt{\Gamma^<_k}$, which give the diagonal rate matrices $\ell^>_{k\sigma,k\sigma} = \Gamma^>_k$ on the greater and $\ell^<_{k\sigma,k\sigma} = \Gamma^<_k$ on the lesser modes. They enter only through $h_o$, Eq.~\eqref{eq:ho}. The amplitude of a particle in an isolated greater mode, or of a hole in an isolated lesser mode, decays at the rate $\Gamma^\gtrless_k$, and its occupation at $2\Gamma^\gtrless_k$. Because the bath enters the G1--G2 and RTDE equations exactly through $h_o$, the comparison with the exact solution tests only the treatment of the dissipative interaction.

We study two such models. The strongly damped model has two greater and two lesser modes per spin, damped at rates $\Gamma^\gtrless_k = 0.5$--$0.9$, comparable to or larger than their couplings to the impurity, $g^\gtrless_k = 0.4$--$0.7$. To show where the DSL is less accurate, the weakly damped model is the same model with all four damping rates lowered to $\Gamma^\gtrless_k = 0.2$, well below the couplings. All parameters are listed in Appendix~\ref{app:impmodels}. The Lindblad equation of the enlarged system is solved exactly in each sector of fixed $(N_\uparrow, N_\downarrow)$, which gives the steady state, the transients, and the retarded Green's function by the quantum regression theorem~\cite{Lax1963,Guarnieri2014}. The approximate schemes propagate the G1--G2 equations until they are stationary, after which the RTDE gives $G^R(t,t')$ at fixed $t'$.

\begin{figure}[t]
    \centering
    \includegraphics[width=\linewidth]{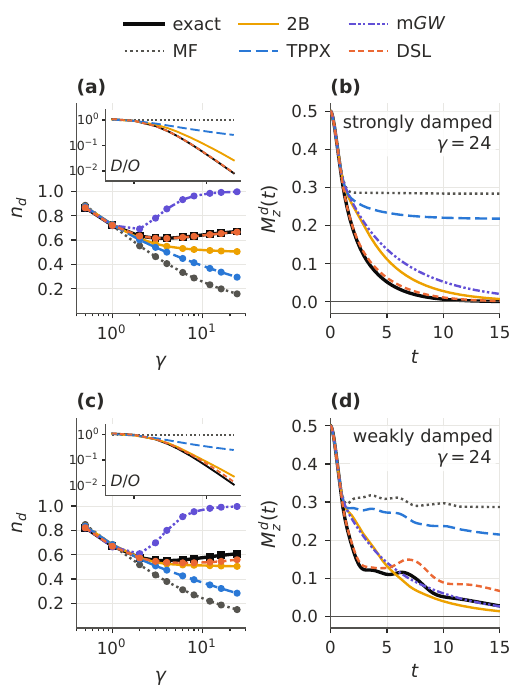}
    \caption{Dissipative impurity with pseudomode baths. Top row: the strongly damped model, with two greater and two lesser pseudomodes per spin; bottom row: the weakly damped model, the same model with all mode damping rates lowered to $\Gamma^\gtrless_k = 0.2$ (parameters in Appendix~\ref{app:impmodels}). (a,c)~Steady-state impurity occupation $n_d = n_{d\uparrow}+n_{d\downarrow}$ versus loss rate, reached from the empty impurity. Insets: correlation-hole factor $D/O$, with $O = n_{d\uparrow}n_{d\downarrow}$ (m$GW$ omitted, since its $D$ is negative at strong loss). (b,d)~Impurity magnetization $M^d_z(t) = (n_{d\uparrow}-n_{d\downarrow})/2$ after starting from a singly occupied ($\uparrow$) impurity, at $\gamma = 24$. In~(b) MF and TPPX relax to spurious polarized steady states; in~(d) MF stays polarized and TPPX relaxes slowly. For the strongly damped model the DSL is nearly exact; for the weakly damped model it underestimates $n_d$ at strong loss and relaxes the magnetization too slowly at late times.}
    \label{fig:impss}
\end{figure}

\subsubsection{Steady state}
The pair loss and the bath compete for the impurity. The lesser modes refill it, and the pair loss empties it whenever both spins are present. The exact steady-state occupation [Fig.~\ref{fig:impss}(a)] is therefore non-monotonic in the loss rate. Weak loss empties the impurity, but beyond a minimum $n_d$ rises again. This is the single-site counterpart of the Zeno crossover of Sec.~\ref{sec:res_plaq}. Strong loss suppresses the double occupancy, and the bath refills the impurity in singly occupied configurations. Strong pair loss thus acts like a large on-site repulsion, as in the infinite-$U$ Anderson impurity of Refs.~\cite{stefanini_dissipative_2024,qu_variational_2024}.

The steady states of Fig.~\ref{fig:impss}(a) are reached from the empty impurity, a spin-symmetric start, and every scheme keeps them spin-symmetric, $n_{d\uparrow} = n_{d\downarrow}$. The spin densities therefore cannot separate, so, as from the mixed plaquette start, only the correlation hole can suppress the double occupancy. We measure it by $D/O$, with $O = n_{d\uparrow}n_{d\downarrow}$ the double occupancy of uncorrelated spins (inset of Fig.~\ref{fig:impss}(a)). The exact $D/O$ falls steeply at strong loss. The DSL builds up this hole as the exact dynamics does and therefore reproduces $n_d$ at every loss rate, including the upturn. The other schemes miss the upturn, and they fail in the two ways seen on the single site. MF has no correlation hole, $D/O = 1$, that is, its double occupancy equals that of uncorrelated spins. Its loss rate therefore grows linearly with $\gamma$, and $n_d$ decreases monotonically [Fig.~\ref{fig:impss}(a)]. TPPX builds a correlation hole, but its $D/O$ levels off at strong loss, with the same result. 2B levels off below the exact occupation. m$GW$ overshoots the correlation hole, so that its double occupancy turns negative, and it fills the impurity completely.

\subsubsection{Spin relaxation}
In the strongly damped model, from a singly occupied impurity with spin up [Fig.~\ref{fig:impss}(b)], the exact magnetization relaxes to zero. Particles leave the impurity into the greater modes and are replaced from the lesser modes of either spin, so the impurity loses its initial polarization. MF and TPPX instead keep a finite polarization. On a single site the only one-body route to a small $O$ is a spin polarization, the counterpart of the density separation from the N\'eel plaquette start, and a polarized impurity is protected from the loss in MF. At strong loss this makes the unpolarized steady states of MF and TPPX unstable. A tiny initial polarization grows to the same polarized state as from the fully polarized start, so MF and TPPX break the spin symmetry, which the exact dynamics does not. 2B and m$GW$ relax too slowly. The DSL relaxes the magnetization on the exact time scale. Like the exact dynamics, it suppresses $D$ through the correlation hole and does not polarize. 

\subsubsection{Weakly damped modes}
The weakly damped model [Fig.~\ref{fig:impss}(c,d)] differs from the strongly damped one only in its damping rates. A particle that hops into a mode now stays there longer and can return to the impurity, so the bath keeps a longer memory of the impurity. This model is harder for every scheme, including the DSL. The exact $n_d$ again has a Zeno minimum and rises at strong loss. The DSL follows it up to the minimum but underestimates the upturn. It is still the most accurate scheme over almost the whole range of $\gamma$, and MF, TPPX, 2B and m$GW$ behave as for the strongly damped model. The magnetization [Fig.~\ref{fig:impss}(d)] shows the same pattern. The DSL reproduces its initial decay but relaxes too slowly at late times, TPPX relaxes much more slowly, and MF stays polarized.

The DSL error has a clear origin. The DSL neglects the three-particle correlations between the lossy impurity pair and a particle in a mode. These correlations relax only at the damping rate $\Gamma$ of the modes. For strongly damped modes they decay quickly, but for weakly damped modes the closure error accumulates over the long memory of the bath instead of being damped away. Accordingly, the steady-state error grows with $g/\Gamma$, independent of the number of modes.

Positivity behaves as on the plaquette. In every impurity run of both models the DSL keeps $D \geq 0$ and the eigenvalues of $\rho$ in $[0,1]$, unlike m$GW$. It violates only the two-particle positivity conditions, and more strongly for the weakly damped model, in which the closure is least accurate. These are the violations that purification schemes are expected to remove (Sec.~\ref{sec:conclusion}). 

\begin{figure*}[t]
    \centering
    \includegraphics[width=\textwidth]{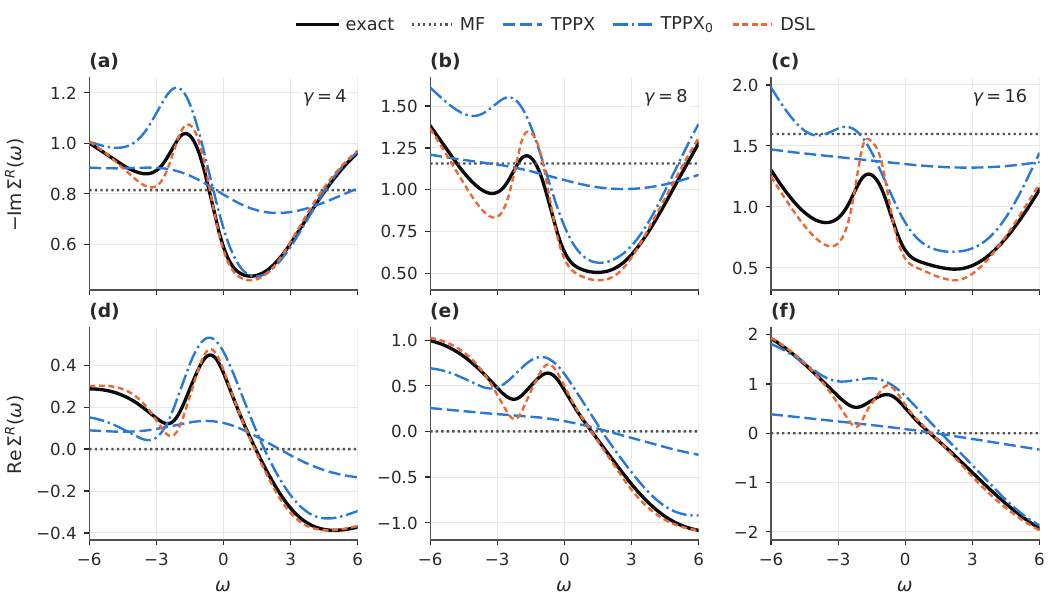}
    \caption{Retarded self-energy of the impurity in the steady state for the strongly damped model, at loss rates $\gamma = 4$, $8$ and $16$ (columns); (a)--(c) $-\mathrm{Im}\,\Sigma^R_{\rm tot}(\omega)$, (d)--(f) $\mathrm{Re}\,\Sigma^R_{\rm tot}(\omega)$. TPPX$_0$ is TPPX with bare propagators in the ladder (mean-field rates removed from the pair drifts); the sequence TPPX $\to$ TPPX$_0$ $\to$ DSL approaches the exact result. 2B and m$GW$ are off scale and not shown. At large $|\omega|$ each curve tends to $-i\gamma n_{d\bar\sigma}$.}
    \label{fig:sigma}
\end{figure*}

\subsubsection{\texorpdfstring{Self-energy}{Self-energy}}
The most detailed test is the retarded self-energy of the impurity in the steady state,
\begin{equation}
    \Sigma^R_{\rm tot}(\omega) = \Sigma^{\rm MF} + \Sigma^R(\omega) = \big[G^R_0(\omega)\big]^{-1} - \big[G^R(\omega)\big]^{-1},
\end{equation}
where $\Sigma^{\rm MF} \equiv [h^{\rm MF}_o - h_o]_{dd}$ is the static mean-field self-energy, $\Sigma^R(\omega)$ the correlation part, $G^R(\omega)$ is the Fourier transform of the impurity element of $G^R(t'+\tau, t')$ and $G^R_0(\omega) = [(\omega - h_o)^{-1}]_{dd}$ is the impurity Green's function without pair loss. Since the bath is the same in both, $\Sigma^R_{\rm tot}$ isolates the effect of the dissipative interaction. For the impurity, $\Sigma^{\rm MF} = -i\gamma n_{d\bar\sigma}$, and the correlation part $\Sigma^R(\omega)$ vanishes at large $|\omega|$, so every scheme approaches its own value of $-i\gamma n_{d\bar\sigma}$ there. Figure~\ref{fig:sigma} compares the schemes for the strongly damped model at three loss rates. The exact self-energy has a pronounced frequency dependence. $-\mathrm{Im}\,\Sigma^R_{\rm tot}$ has a peak at negative $\omega$, in the energy range of the lesser modes, with a dispersive feature in $\mathrm{Re}\,\Sigma^R_{\rm tot}$, a minimum at positive $\omega$, and a slow rise toward the large-$|\omega|$ limit. The pair loss therefore damps an excitation of the impurity at a rate that depends on its energy, which no static rate can describe. MF is static by construction, and TPPX is nearly featureless. Building the ladder from bare propagators instead (TPPX$_0$) restores the main structure, so it is the mean-field loss rates in the TPPX pair propagators that wash it out. TPPX$_0$, however, overestimates the damping, with a peak that is too high and shifted to lower $\omega$. The DSL reproduces both the peak and the dispersive feature. It is nearly exact at the weakest loss and overestimates the amplitude of the structure at strong loss, but even there its maxima and minima lie close to the exact ones. The DSL thus captures the frequency dependence of the dissipative self-energy, not only its static mean-field part.

\section{Conclusion and Outlook}
\label{sec:conclusion}

In this work we have built a many-body theory of two-body loss and gain in Markovian open quantum systems from nonequilibrium Green's functions. The Lindblad equation maps exactly onto a contour-ordered evolution under an open-system Hamiltonian~\cite{Stefanucci2024}, in which two-body loss and gain act as an interaction line that is instantaneous in time but couples the forward and backward branches of the contour~\cite{Blommel2026}. The same diagrammatics also covers particle-number-conserving two-body dissipation through the particle fluctuation line of Ref.~\cite{Blommel2026}, which we have not explored here. With this line, the diagrammatic machinery of closed systems carries over to dissipative systems, including Feynman rules, resummations that improve systematically, and equations of motion that are linear in the propagation time. The resulting theory works with the few-body correlators instead of the full density matrix, holds for bosons and fermions and for general two-body loss and gain, and gives transient dynamics, steady states and spectral functions on the same footing.

Within this framework we developed three ladder resummations of the two-body loss and gain vertex, TPPX, m$GW$ and the DSL, each with time-linear G1--G2 and RTDE equations. Benchmarks against exact Lindblad dynamics single out the DSL. It is exact on a single site, conserves the total spin, which fixes the dark states of the lossy plaquette, and reproduces the quantum Zeno crossover of the loss. For a dissipative impurity it reproduces the Zeno upturn of the occupation, the spin relaxation and the frequency dependence of the retarded self-energy.

The common thread of the benchmarks is the correlation hole. Strong loss is suppressed only if opposite spins avoid each other, and in a spin-balanced state this requires two-body correlations, which MF lacks, TPPX builds only partially, and 2B and m$GW$ overshoot.

The DSL has two limitations. Its only approximation is $C_3 = 0$, which fails where three-particle correlations matter, as at strong loss on the plaquette and for weakly damped bath modes. Like other closures of the reduced-density-matrix hierarchy, it also does not preserve positivity~\cite{Akbari2012,Lackner2015,Joost2022DSL,Tohyama2020}, and in one plaquette run the propagation diverges. Restoring positivity during the propagation, for example by purification~\cite{Mazziotti2002,Lackner2015,Lackner2017,Joost2022DSL,Pescoller2025}, is the next step. Because the bath enters only through $h_o$, pseudomode representations of structured baths~\cite{tamascelli_nonperturbative_2018,huang_coupled_2026} can be combined with each of the schemes at a cost linear in the propagation time. This makes driven lossy lattices and the dissipative Kondo regime of impurities with pair loss~\cite{stefanini_dissipative_2024,qu_variational_2024} accessible to the DSL, together with their spectral functions.

\section{Data availability}
The data that support the findings of this article are openly available~\cite{BlommelZenodo2026}. It contains the source code, the input files, the processed data, and the scripts that regenerate every data figure and table and every number quoted in Sec.~\ref{sec:results}.

\section{Acknowledgments}

This material is based upon work supported by the U.S. Department of Energy (DOE), Office of Science, Office of Basic Energy Sciences, Computational and Theoretical Chemistry program under Award No. DE-SC0026045. This research used resources of the National Energy Research Scientific Computing Center, a DOE Office of Science User Facility supported by the Office of Science of the DOE under NERSC Award No. BES-ERCAP0035975.

All theoretical frameworks, conceptual ideas, and derivations presented in this work were developed and performed by the authors, with the exception of two specific formal derivations. Based on the conclusions of Ref.~\cite{Joost2022DSL}, the authors conjectured the analytical forms of Eqs.~\eqref{eq:DSLG1G2} and \eqref{eq:DSLRTDE}. The formal mathematical derivations of these two equations, presented in Secs.~7 and 8 of the Supplemental Material, respectively, were generated with the assistance of the large language model Claude Opus 5.5 (Anthropic). The authors take full responsibility for their accuracy and validity.

\appendix
\section{Parameters of the impurity models}
\label{app:impmodels}
All impurity models of Sec.~\ref{sec:res_imp} have the form of Eq.~\eqref{eq:impmodel}, with all energies and rates in one common unit, and with spin-diagonal parameters identical for both spins and pair loss $\hat L = \sqrt\gamma\,\hat d_\downarrow\hat d_\uparrow$ on the impurity only. Table~\ref{tab:impmodels} lists the impurity level, the diagonal elements of $\mathbf H^\nu$, the couplings $g^\nu_k$ and the rates $\Gamma^\nu_k$ of the greater modes (initially empty) and lesser modes (initially filled). Neither model has hopping between modes, so $\mathbf H^\nu$ is diagonal.
\begin{table}[h]
\caption{Parameters of the impurity models; $k$-resolved entries are listed in the order $k = 1, 2$.}
\label{tab:impmodels}
\begin{ruledtabular}
\begin{tabular}{lcc}
 & strongly damped & weakly damped \\
\hline
$(N_>,N_<)$ & $(2,2)$ & $(2,2)$ \\
$\varepsilon_d$ & $-0.5$ & $-0.5$ \\
$\mathbf H^>_{kk}$ & $0.8,\ 1.6$ & $0.8,\ 1.6$ \\
$g^>_k$ & $0.6,\ 0.5$ & $0.6,\ 0.5$ \\
$\Gamma^>_k$ & $0.7,\ 0.9$ & $0.2,\ 0.2$ \\
$\mathbf H^<_{kk}$ & $-0.9,\ -1.8$ & $-0.9,\ -1.8$ \\
$g^<_k$ & $0.7,\ 0.4$ & $0.7,\ 0.4$ \\
$\Gamma^<_k$ & $0.8,\ 0.5$ & $0.2,\ 0.2$ \\
\hline
used in & Figs.~\ref{fig:impss}(a,b), \ref{fig:sigma} & Fig.~\ref{fig:impss}(c,d)
\end{tabular}
\end{ruledtabular}
\end{table}

\bibliography{mybib}

\begin{thebibliography}{23}%
\makeatletter
\providecommand \@ifxundefined [1]{%
 \@ifx{#1\undefined}
}%
\providecommand \@ifnum [1]{%
 \ifnum #1\expandafter \@firstoftwo
 \else \expandafter \@secondoftwo
 \fi
}%
\providecommand \@ifx [1]{%
 \ifx #1\expandafter \@firstoftwo
 \else \expandafter \@secondoftwo
 \fi
}%
\providecommand \natexlab [1]{#1}%
\providecommand \enquote  [1]{``#1''}%
\providecommand \bibnamefont  [1]{#1}%
\providecommand \bibfnamefont [1]{#1}%
\providecommand \citenamefont [1]{#1}%
\providecommand \href@noop [0]{\@secondoftwo}%
\providecommand \href [0]{\begingroup \@sanitize@url \@href}%
\providecommand \@href[1]{\@@startlink{#1}\@@href}%
\providecommand \@@href[1]{\endgroup#1\@@endlink}%
\providecommand \@sanitize@url [0]{\catcode `\\12\catcode `\$12\catcode
  `\&12\catcode `\#12\catcode `\^12\catcode `\_12\catcode `\%12\relax}%
\providecommand \@@startlink[1]{}%
\providecommand \@@endlink[0]{}%
\providecommand \url  [0]{\begingroup\@sanitize@url \@url }%
\providecommand \@url [1]{\endgroup\@href {#1}{\urlprefix }}%
\providecommand \urlprefix  [0]{URL }%
\providecommand \Eprint [0]{\href }%
\providecommand \doibase [0]{https://doi.org/}%
\providecommand \selectlanguage [0]{\@gobble}%
\providecommand \bibinfo  [0]{\@secondoftwo}%
\providecommand \bibfield  [0]{\@secondoftwo}%
\providecommand \translation [1]{[#1]}%
\providecommand \BibitemOpen [0]{}%
\providecommand \bibitemStop [0]{}%
\providecommand \bibitemNoStop [0]{.\EOS\space}%
\providecommand \EOS [0]{\spacefactor3000\relax}%
\providecommand \BibitemShut  [1]{\csname bibitem#1\endcsname}%
\let\auto@bib@innerbib\@empty
\bibitem [{\citenamefont {Lipavsk\'y}\ \emph {et~al.}(1986)\citenamefont
  {Lipavsk\'y}, \citenamefont {\ifmmode \check{S}\else
  \v{S}\fi{}pi\ifmmode~\check{c}\else \v{c}\fi{}ka},\ and\ \citenamefont
  {Velick\'y}}]{GKBA_original}%
  \BibitemOpen
  \bibfield  {author} {\bibinfo {author} {\bibfnamefont {P.}~\bibnamefont
  {Lipavsk\'y}}, \bibinfo {author} {\bibfnamefont {V.}~\bibnamefont {\ifmmode
  \check{S}\else \v{S}\fi{}pi\ifmmode~\check{c}\else \v{c}\fi{}ka}},\ and\
  \bibinfo {author} {\bibfnamefont {B.}~\bibnamefont {Velick\'y}},\ }\href
  {https://doi.org/10.1103/PhysRevB.34.6933} {\bibfield  {journal} {\bibinfo
  {journal} {Phys. Rev. B}\ }\textbf {\bibinfo {volume} {34}},\ \bibinfo
  {pages} {6933} (\bibinfo {year} {1986})}\BibitemShut {NoStop}%
\bibitem [{\citenamefont {Latini}\ \emph {et~al.}(2014)\citenamefont {Latini},
  \citenamefont {Perfetto}, \citenamefont {Uimonen}, \citenamefont {van
  Leeuwen},\ and\ \citenamefont {Stefanucci}}]{latini_charge_2014}%
  \BibitemOpen
  \bibfield  {author} {\bibinfo {author} {\bibfnamefont {S.}~\bibnamefont
  {Latini}}, \bibinfo {author} {\bibfnamefont {E.}~\bibnamefont {Perfetto}},
  \bibinfo {author} {\bibfnamefont {A.-M.}\ \bibnamefont {Uimonen}}, \bibinfo
  {author} {\bibfnamefont {R.}~\bibnamefont {van Leeuwen}},\ and\ \bibinfo
  {author} {\bibfnamefont {G.}~\bibnamefont {Stefanucci}},\ }\href
  {https://doi.org/10.1103/PhysRevB.89.075306} {\bibfield  {journal} {\bibinfo
  {journal} {Phys. Rev. B}\ }\textbf {\bibinfo {volume} {89}},\ \bibinfo
  {pages} {075306} (\bibinfo {year} {2014})}\BibitemShut {NoStop}%
\bibitem [{\citenamefont {Schl\"unzen}\ \emph {et~al.}(2020)\citenamefont
  {Schl\"unzen}, \citenamefont {Joost},\ and\ \citenamefont {Bonitz}}]{G1_G2}%
  \BibitemOpen
  \bibfield  {author} {\bibinfo {author} {\bibfnamefont {N.}~\bibnamefont
  {Schl\"unzen}}, \bibinfo {author} {\bibfnamefont {J.-P.}\ \bibnamefont
  {Joost}},\ and\ \bibinfo {author} {\bibfnamefont {M.}~\bibnamefont
  {Bonitz}},\ }\href {https://doi.org/10.1103/PhysRevLett.124.076601}
  {\bibfield  {journal} {\bibinfo  {journal} {Phys. Rev. Lett.}\ }\textbf
  {\bibinfo {volume} {124}},\ \bibinfo {pages} {076601} (\bibinfo {year}
  {2020})}\BibitemShut {NoStop}%
\bibitem [{\citenamefont {Joost}\ \emph {et~al.}(2020)\citenamefont {Joost},
  \citenamefont {Schlünzen},\ and\ \citenamefont {Bonitz}}]{Joost2020}%
  \BibitemOpen
  \bibfield  {author} {\bibinfo {author} {\bibfnamefont {J.-P.}\ \bibnamefont
  {Joost}}, \bibinfo {author} {\bibfnamefont {N.}~\bibnamefont {Schlünzen}},\
  and\ \bibinfo {author} {\bibfnamefont {M.}~\bibnamefont {Bonitz}},\ }\href
  {https://doi.org/10.1103/PhysRevB.101.245101} {\bibfield  {journal} {\bibinfo
   {journal} {Phys. Rev. B}\ }\textbf {\bibinfo {volume} {101}},\ \bibinfo
  {pages} {245101} (\bibinfo {year} {2020})}\BibitemShut {NoStop}%
\bibitem [{\citenamefont {Reeves}\ and\ \citenamefont
  {Vlcek}(2024)}]{Reeves2024}%
  \BibitemOpen
  \bibfield  {author} {\bibinfo {author} {\bibfnamefont {C.~C.}\ \bibnamefont
  {Reeves}}\ and\ \bibinfo {author} {\bibfnamefont {V.}~\bibnamefont {Vlcek}},\
  }\href {https://doi.org/10.1103/PhysRevLett.133.226902} {\bibfield  {journal}
  {\bibinfo  {journal} {Phys. Rev. Lett.}\ }\textbf {\bibinfo {volume} {133}},\
  \bibinfo {pages} {226902} (\bibinfo {year} {2024})}\BibitemShut {NoStop}%
\bibitem [{\citenamefont {Stefanucci}\ and\ \citenamefont {van
  Leeuwen}(2013)}]{SvL2013}%
  \BibitemOpen
  \bibfield  {author} {\bibinfo {author} {\bibfnamefont {G.}~\bibnamefont
  {Stefanucci}}\ and\ \bibinfo {author} {\bibfnamefont {R.}~\bibnamefont {van
  Leeuwen}},\ }\href@noop {} {\emph {\bibinfo {title} {Nonequilibrium Many-Body
  Theory of Quantum Systems}}}\ (\bibinfo  {publisher} {Cambridge University
  Press},\ \bibinfo {address} {Cambridge, UK},\ \bibinfo {year}
  {2013})\BibitemShut {NoStop}%
\bibitem [{\citenamefont {Bickers}\ \emph {et~al.}(1989)\citenamefont
  {Bickers}, \citenamefont {Scalapino},\ and\ \citenamefont
  {White}}]{Bickers1989}%
  \BibitemOpen
  \bibfield  {author} {\bibinfo {author} {\bibfnamefont {N.~E.}\ \bibnamefont
  {Bickers}}, \bibinfo {author} {\bibfnamefont {D.~J.}\ \bibnamefont
  {Scalapino}},\ and\ \bibinfo {author} {\bibfnamefont {S.~R.}\ \bibnamefont
  {White}},\ }\href {https://doi.org/10.1103/PhysRevLett.62.961} {\bibfield
  {journal} {\bibinfo  {journal} {Phys. Rev. Lett.}\ }\textbf {\bibinfo
  {volume} {62}},\ \bibinfo {pages} {961} (\bibinfo {year} {1989})}\BibitemShut
  {NoStop}%
\bibitem [{\citenamefont {Joost}\ \emph {et~al.}(2022)\citenamefont {Joost},
  \citenamefont {Schl\"unzen}, \citenamefont {Ohldag}, \citenamefont {Bonitz},
  \citenamefont {Lackner},\ and\ \citenamefont
  {B\v{r}ezinov\'a}}]{Joost2022DSL}%
  \BibitemOpen
  \bibfield  {author} {\bibinfo {author} {\bibfnamefont {J.-P.}\ \bibnamefont
  {Joost}}, \bibinfo {author} {\bibfnamefont {N.}~\bibnamefont {Schl\"unzen}},
  \bibinfo {author} {\bibfnamefont {H.}~\bibnamefont {Ohldag}}, \bibinfo
  {author} {\bibfnamefont {M.}~\bibnamefont {Bonitz}}, \bibinfo {author}
  {\bibfnamefont {F.}~\bibnamefont {Lackner}},\ and\ \bibinfo {author}
  {\bibfnamefont {I.}~\bibnamefont {B\v{r}ezinov\'a}},\ }\href
  {https://doi.org/10.1103/PhysRevB.105.165155} {\bibfield  {journal} {\bibinfo
   {journal} {Phys. Rev. B}\ }\textbf {\bibinfo {volume} {105}},\ \bibinfo
  {pages} {165155} (\bibinfo {year} {2022})}\BibitemShut {NoStop}%
\bibitem [{\citenamefont {Schroedter}\ \emph {et~al.}(2026)\citenamefont
  {Schroedter}, \citenamefont {Joost}, \citenamefont {Bonitz},\ and\
  \citenamefont {Vl{\v c}ek}}]{Schroedter2026RTDE}%
  \BibitemOpen
  \bibfield  {author} {\bibinfo {author} {\bibfnamefont {E.}~\bibnamefont
  {Schroedter}}, \bibinfo {author} {\bibfnamefont {J.-P.}\ \bibnamefont
  {Joost}}, \bibinfo {author} {\bibfnamefont {M.}~\bibnamefont {Bonitz}},\ and\
  \bibinfo {author} {\bibfnamefont {V.}~\bibnamefont {Vl{\v c}ek}},\
  }\href@noop {} {\bibinfo {title} {{Real-time {Dyson} expansion for the
  nonequilibrium $GW$ approximation: Correlated spectra and dependence on the
  reference propagator}}} (\bibinfo {year} {2026}),\ \Eprint
  {https://arxiv.org/abs/2609.08932} {arXiv:2609.08932} \BibitemShut {NoStop}%
\bibitem [{\citenamefont {Shun-jin}\ and\ \citenamefont
  {Cassing}(1985)}]{WangCassing1985}%
  \BibitemOpen
  \bibfield  {author} {\bibinfo {author} {\bibfnamefont {W.}~\bibnamefont
  {Shun-jin}}\ and\ \bibinfo {author} {\bibfnamefont {W.}~\bibnamefont
  {Cassing}},\ }\href {https://doi.org/10.1016/0003-4916(85)90116-2} {\bibfield
   {journal} {\bibinfo  {journal} {Ann. Phys.}\ }\textbf {\bibinfo {volume}
  {159}},\ \bibinfo {pages} {328} (\bibinfo {year} {1985})}\BibitemShut
  {NoStop}%
\bibitem [{\citenamefont {Tohyama}(2020)}]{Tohyama2020}%
  \BibitemOpen
  \bibfield  {author} {\bibinfo {author} {\bibfnamefont {M.}~\bibnamefont
  {Tohyama}},\ }\href {https://doi.org/10.3389/fphy.2020.00067} {\bibfield
  {journal} {\bibinfo  {journal} {Front. Phys.}\ }\textbf {\bibinfo {volume}
  {8}},\ \bibinfo {pages} {67} (\bibinfo {year} {2020})}\BibitemShut {NoStop}%
\bibitem [{\citenamefont {Akbari}\ \emph {et~al.}(2012)\citenamefont {Akbari},
  \citenamefont {Hashemi}, \citenamefont {Rubio}, \citenamefont {Nieminen},\
  and\ \citenamefont {van Leeuwen}}]{Akbari2012}%
  \BibitemOpen
  \bibfield  {author} {\bibinfo {author} {\bibfnamefont {A.}~\bibnamefont
  {Akbari}}, \bibinfo {author} {\bibfnamefont {M.~J.}\ \bibnamefont {Hashemi}},
  \bibinfo {author} {\bibfnamefont {A.}~\bibnamefont {Rubio}}, \bibinfo
  {author} {\bibfnamefont {R.~M.}\ \bibnamefont {Nieminen}},\ and\ \bibinfo
  {author} {\bibfnamefont {R.}~\bibnamefont {van Leeuwen}},\ }\href
  {https://doi.org/10.1103/PhysRevB.85.235121} {\bibfield  {journal} {\bibinfo
  {journal} {Phys. Rev. B}\ }\textbf {\bibinfo {volume} {85}},\ \bibinfo
  {pages} {235121} (\bibinfo {year} {2012})}\BibitemShut {NoStop}%
\bibitem [{\citenamefont {Lackner}\ \emph {et~al.}(2015)\citenamefont
  {Lackner}, \citenamefont {Březinová}, \citenamefont {Sato}, \citenamefont
  {Ishikawa},\ and\ \citenamefont {Burgdörfer}}]{Lackner2015}%
  \BibitemOpen
  \bibfield  {author} {\bibinfo {author} {\bibfnamefont {F.}~\bibnamefont
  {Lackner}}, \bibinfo {author} {\bibfnamefont {I.}~\bibnamefont
  {Březinová}}, \bibinfo {author} {\bibfnamefont {T.}~\bibnamefont {Sato}},
  \bibinfo {author} {\bibfnamefont {K.~L.}\ \bibnamefont {Ishikawa}},\ and\
  \bibinfo {author} {\bibfnamefont {J.}~\bibnamefont {Burgdörfer}},\ }\href
  {https://doi.org/10.1103/PhysRevA.91.023412} {\bibfield  {journal} {\bibinfo
  {journal} {Phys. Rev. A}\ }\textbf {\bibinfo {volume} {91}},\ \bibinfo
  {pages} {023412} (\bibinfo {year} {2015})}\BibitemShut {NoStop}%
\bibitem [{\citenamefont {Donsa}\ \emph {et~al.}(2023)\citenamefont {Donsa},
  \citenamefont {Lackner}, \citenamefont {Burgdörfer}, \citenamefont {Bonitz},
  \citenamefont {Kloss}, \citenamefont {Rubio},\ and\ \citenamefont
  {Březinová}}]{Donsa2023}%
  \BibitemOpen
  \bibfield  {author} {\bibinfo {author} {\bibfnamefont {S.}~\bibnamefont
  {Donsa}}, \bibinfo {author} {\bibfnamefont {F.}~\bibnamefont {Lackner}},
  \bibinfo {author} {\bibfnamefont {J.}~\bibnamefont {Burgdörfer}}, \bibinfo
  {author} {\bibfnamefont {M.}~\bibnamefont {Bonitz}}, \bibinfo {author}
  {\bibfnamefont {B.}~\bibnamefont {Kloss}}, \bibinfo {author} {\bibfnamefont
  {A.}~\bibnamefont {Rubio}},\ and\ \bibinfo {author} {\bibfnamefont
  {I.}~\bibnamefont {Březinová}},\ }\href
  {https://doi.org/10.1103/PhysRevResearch.5.033022} {\bibfield  {journal}
  {\bibinfo  {journal} {Phys. Rev. Res.}\ }\textbf {\bibinfo {volume} {5}},\
  \bibinfo {pages} {033022} (\bibinfo {year} {2023})}\BibitemShut {NoStop}%
\bibitem [{\citenamefont {Kutzelnigg}\ and\ \citenamefont
  {Mukherjee}(1999)}]{Kutzelnigg1999}%
  \BibitemOpen
  \bibfield  {author} {\bibinfo {author} {\bibfnamefont {W.}~\bibnamefont
  {Kutzelnigg}}\ and\ \bibinfo {author} {\bibfnamefont {D.}~\bibnamefont
  {Mukherjee}},\ }\href {https://doi.org/10.1063/1.478189} {\bibfield
  {journal} {\bibinfo  {journal} {J. Chem. Phys.}\ }\textbf {\bibinfo {volume}
  {110}},\ \bibinfo {pages} {2800} (\bibinfo {year} {1999})}\BibitemShut
  {NoStop}%
\bibitem [{\citenamefont {Fricke}(1996)}]{Fricke1996}%
  \BibitemOpen
  \bibfield  {author} {\bibinfo {author} {\bibfnamefont {J.}~\bibnamefont
  {Fricke}},\ }\href {https://doi.org/10.1006/aphy.1996.0142} {\bibfield
  {journal} {\bibinfo  {journal} {Ann. Phys.}\ }\textbf {\bibinfo {volume}
  {252}},\ \bibinfo {pages} {479} (\bibinfo {year} {1996})}\BibitemShut
  {NoStop}%
\bibitem [{\citenamefont {Stefanucci}(2024)}]{Stefanucci2024}%
  \BibitemOpen
  \bibfield  {author} {\bibinfo {author} {\bibfnamefont {G.}~\bibnamefont
  {Stefanucci}},\ }\href {https://doi.org/10.1103/PhysRevLett.133.066901}
  {\bibfield  {journal} {\bibinfo  {journal} {Phys. Rev. Lett.}\ }\textbf
  {\bibinfo {volume} {133}},\ \bibinfo {pages} {066901} (\bibinfo {year}
  {2024})}\BibitemShut {NoStop}%
\bibitem [{\citenamefont {Kutzelnigg}\ and\ \citenamefont
  {Mukherjee}(1997)}]{Kutzelnigg1997}%
  \BibitemOpen
  \bibfield  {author} {\bibinfo {author} {\bibfnamefont {W.}~\bibnamefont
  {Kutzelnigg}}\ and\ \bibinfo {author} {\bibfnamefont {D.}~\bibnamefont
  {Mukherjee}},\ }\href {https://doi.org/10.1063/1.474405} {\bibfield
  {journal} {\bibinfo  {journal} {J. Chem. Phys.}\ }\textbf {\bibinfo {volume}
  {107}},\ \bibinfo {pages} {432} (\bibinfo {year} {1997})}\BibitemShut
  {NoStop}%
\bibitem [{\citenamefont {Evangelista}(2022)}]{Evangelista2022}%
  \BibitemOpen
  \bibfield  {author} {\bibinfo {author} {\bibfnamefont {F.~A.}\ \bibnamefont
  {Evangelista}},\ }\href {https://doi.org/10.1063/5.0097858} {\bibfield
  {journal} {\bibinfo  {journal} {J. Chem. Phys.}\ }\textbf {\bibinfo {volume}
  {157}},\ \bibinfo {pages} {064111} (\bibinfo {year} {2022})}\BibitemShut
  {NoStop}%
\bibitem [{\citenamefont {van Leeuwen}\ and\ \citenamefont
  {Stefanucci}(2012)}]{vanLeeuwen2012}%
  \BibitemOpen
  \bibfield  {author} {\bibinfo {author} {\bibfnamefont {R.}~\bibnamefont {van
  Leeuwen}}\ and\ \bibinfo {author} {\bibfnamefont {G.}~\bibnamefont
  {Stefanucci}},\ }\href {https://doi.org/10.1103/PhysRevB.85.115119}
  {\bibfield  {journal} {\bibinfo  {journal} {Phys. Rev. B}\ }\textbf {\bibinfo
  {volume} {85}},\ \bibinfo {pages} {115119} (\bibinfo {year}
  {2012})}\BibitemShut {NoStop}%
\bibitem [{\citenamefont {Rohringer}\ \emph {et~al.}(2018)\citenamefont
  {Rohringer}, \citenamefont {Hafermann}, \citenamefont {Toschi}, \citenamefont
  {Katanin}, \citenamefont {Antipov}, \citenamefont {Katsnelson}, \citenamefont
  {Lichtenstein}, \citenamefont {Rubtsov},\ and\ \citenamefont
  {Held}}]{Rohringer2018}%
  \BibitemOpen
  \bibfield  {author} {\bibinfo {author} {\bibfnamefont {G.}~\bibnamefont
  {Rohringer}}, \bibinfo {author} {\bibfnamefont {H.}~\bibnamefont
  {Hafermann}}, \bibinfo {author} {\bibfnamefont {A.}~\bibnamefont {Toschi}},
  \bibinfo {author} {\bibfnamefont {A.~A.}\ \bibnamefont {Katanin}}, \bibinfo
  {author} {\bibfnamefont {A.~E.}\ \bibnamefont {Antipov}}, \bibinfo {author}
  {\bibfnamefont {M.~I.}\ \bibnamefont {Katsnelson}}, \bibinfo {author}
  {\bibfnamefont {A.~I.}\ \bibnamefont {Lichtenstein}}, \bibinfo {author}
  {\bibfnamefont {A.~N.}\ \bibnamefont {Rubtsov}},\ and\ \bibinfo {author}
  {\bibfnamefont {K.}~\bibnamefont {Held}},\ }\href
  {https://doi.org/10.1103/RevModPhys.90.025003} {\bibfield  {journal}
  {\bibinfo  {journal} {Rev. Mod. Phys.}\ }\textbf {\bibinfo {volume} {90}},\
  \bibinfo {pages} {025003} (\bibinfo {year} {2018})}\BibitemShut {NoStop}%
\bibitem [{\citenamefont {Lax}(1963)}]{Lax1963}%
  \BibitemOpen
  \bibfield  {author} {\bibinfo {author} {\bibfnamefont {M.}~\bibnamefont
  {Lax}},\ }\href {https://doi.org/10.1103/PhysRev.129.2342} {\bibfield
  {journal} {\bibinfo  {journal} {Phys. Rev.}\ }\textbf {\bibinfo {volume}
  {129}},\ \bibinfo {pages} {2342} (\bibinfo {year} {1963})}\BibitemShut
  {NoStop}%
\bibitem [{\citenamefont {Guarnieri}\ \emph {et~al.}(2014)\citenamefont
  {Guarnieri}, \citenamefont {Smirne},\ and\ \citenamefont
  {Vacchini}}]{Guarnieri2014}%
  \BibitemOpen
  \bibfield  {author} {\bibinfo {author} {\bibfnamefont {G.}~\bibnamefont
  {Guarnieri}}, \bibinfo {author} {\bibfnamefont {A.}~\bibnamefont {Smirne}},\
  and\ \bibinfo {author} {\bibfnamefont {B.}~\bibnamefont {Vacchini}},\ }\href
  {https://doi.org/10.1103/PhysRevA.90.022110} {\bibfield  {journal} {\bibinfo
  {journal} {Phys. Rev. A}\ }\textbf {\bibinfo {volume} {90}},\ \bibinfo
  {pages} {022110} (\bibinfo {year} {2014})}\BibitemShut {NoStop}%
\end{thebibliography}%


\begin{thebibliography}{136}%
\makeatletter
\providecommand \@ifxundefined [1]{%
 \@ifx{#1\undefined}
}%
\providecommand \@ifnum [1]{%
 \ifnum #1\expandafter \@firstoftwo
 \else \expandafter \@secondoftwo
 \fi
}%
\providecommand \@ifx [1]{%
 \ifx #1\expandafter \@firstoftwo
 \else \expandafter \@secondoftwo
 \fi
}%
\providecommand \natexlab [1]{#1}%
\providecommand \enquote  [1]{``#1''}%
\providecommand \bibnamefont  [1]{#1}%
\providecommand \bibfnamefont [1]{#1}%
\providecommand \citenamefont [1]{#1}%
\providecommand \href@noop [0]{\@secondoftwo}%
\providecommand \href [0]{\begingroup \@sanitize@url \@href}%
\providecommand \@href[1]{\@@startlink{#1}\@@href}%
\providecommand \@@href[1]{\endgroup#1\@@endlink}%
\providecommand \@sanitize@url [0]{\catcode `\\12\catcode `\$12\catcode
  `\&12\catcode `\#12\catcode `\^12\catcode `\_12\catcode `\%12\relax}%
\providecommand \@@startlink[1]{}%
\providecommand \@@endlink[0]{}%
\providecommand \url  [0]{\begingroup\@sanitize@url \@url }%
\providecommand \@url [1]{\endgroup\@href {#1}{\urlprefix }}%
\providecommand \urlprefix  [0]{URL }%
\providecommand \Eprint [0]{\href }%
\providecommand \doibase [0]{https://doi.org/}%
\providecommand \selectlanguage [0]{\@gobble}%
\providecommand \bibinfo  [0]{\@secondoftwo}%
\providecommand \bibfield  [0]{\@secondoftwo}%
\providecommand \translation [1]{[#1]}%
\providecommand \BibitemOpen [0]{}%
\providecommand \bibitemStop [0]{}%
\providecommand \bibitemNoStop [0]{.\EOS\space}%
\providecommand \EOS [0]{\spacefactor3000\relax}%
\providecommand \BibitemShut  [1]{\csname bibitem#1\endcsname}%
\let\auto@bib@innerbib\@empty
\bibitem [{\citenamefont {Ospelkaus}\ \emph {et~al.}(2010)\citenamefont
  {Ospelkaus}, \citenamefont {Ni}, \citenamefont {Wang}, \citenamefont
  {de~Miranda}, \citenamefont {Neyenhuis}, \citenamefont {Quéméner},
  \citenamefont {Julienne}, \citenamefont {Bohn}, \citenamefont {Jin},\ and\
  \citenamefont {Ye}}]{Ospelkaus2010}%
  \BibitemOpen
  \bibfield  {author} {\bibinfo {author} {\bibfnamefont {S.}~\bibnamefont
  {Ospelkaus}}, \bibinfo {author} {\bibfnamefont {K.-K.}\ \bibnamefont {Ni}},
  \bibinfo {author} {\bibfnamefont {D.}~\bibnamefont {Wang}}, \bibinfo {author}
  {\bibfnamefont {M.~H.~G.}\ \bibnamefont {de~Miranda}}, \bibinfo {author}
  {\bibfnamefont {B.}~\bibnamefont {Neyenhuis}}, \bibinfo {author}
  {\bibfnamefont {G.}~\bibnamefont {Quéméner}}, \bibinfo {author}
  {\bibfnamefont {P.~S.}\ \bibnamefont {Julienne}}, \bibinfo {author}
  {\bibfnamefont {J.~L.}\ \bibnamefont {Bohn}}, \bibinfo {author}
  {\bibfnamefont {D.~S.}\ \bibnamefont {Jin}},\ and\ \bibinfo {author}
  {\bibfnamefont {J.}~\bibnamefont {Ye}},\ }\bibfield  {title} {\bibinfo
  {title} {Quantum-state controlled chemical reactions of ultracold
  potassium-rubidium molecules},\ }\href
  {https://doi.org/10.1126/science.1184121} {\bibfield  {journal} {\bibinfo
  {journal} {Science}\ }\textbf {\bibinfo {volume} {327}},\ \bibinfo {pages}
  {853} (\bibinfo {year} {2010})},\ \Eprint {https://arxiv.org/abs/0912.3854}
  {arXiv:0912.3854} \BibitemShut {NoStop}%
\bibitem [{\citenamefont {Ni}\ \emph {et~al.}(2010)\citenamefont {Ni},
  \citenamefont {Ospelkaus}, \citenamefont {Wang}, \citenamefont {Quéméner},
  \citenamefont {Neyenhuis}, \citenamefont {de~Miranda}, \citenamefont {Bohn},
  \citenamefont {Ye},\ and\ \citenamefont {Jin}}]{Ni2010}%
  \BibitemOpen
  \bibfield  {author} {\bibinfo {author} {\bibfnamefont {K.-K.}\ \bibnamefont
  {Ni}}, \bibinfo {author} {\bibfnamefont {S.}~\bibnamefont {Ospelkaus}},
  \bibinfo {author} {\bibfnamefont {D.}~\bibnamefont {Wang}}, \bibinfo {author}
  {\bibfnamefont {G.}~\bibnamefont {Quéméner}}, \bibinfo {author}
  {\bibfnamefont {B.}~\bibnamefont {Neyenhuis}}, \bibinfo {author}
  {\bibfnamefont {M.~H.~G.}\ \bibnamefont {de~Miranda}}, \bibinfo {author}
  {\bibfnamefont {J.~L.}\ \bibnamefont {Bohn}}, \bibinfo {author}
  {\bibfnamefont {J.}~\bibnamefont {Ye}},\ and\ \bibinfo {author}
  {\bibfnamefont {D.~S.}\ \bibnamefont {Jin}},\ }\bibfield  {title} {\bibinfo
  {title} {Dipolar collisions of polar molecules in the quantum regime},\
  }\href {https://doi.org/10.1038/nature08953} {\bibfield  {journal} {\bibinfo
  {journal} {Nature}\ }\textbf {\bibinfo {volume} {464}},\ \bibinfo {pages}
  {1324} (\bibinfo {year} {2010})},\ \Eprint {https://arxiv.org/abs/1001.2809}
  {arXiv:1001.2809} \BibitemShut {NoStop}%
\bibitem [{\citenamefont {Yan}\ \emph {et~al.}(2013)\citenamefont {Yan},
  \citenamefont {Moses}, \citenamefont {Gadway}, \citenamefont {Covey},
  \citenamefont {Hazzard}, \citenamefont {Rey}, \citenamefont {Jin},\ and\
  \citenamefont {Ye}}]{Yan2013}%
  \BibitemOpen
  \bibfield  {author} {\bibinfo {author} {\bibfnamefont {B.}~\bibnamefont
  {Yan}}, \bibinfo {author} {\bibfnamefont {S.~A.}\ \bibnamefont {Moses}},
  \bibinfo {author} {\bibfnamefont {B.}~\bibnamefont {Gadway}}, \bibinfo
  {author} {\bibfnamefont {J.~P.}\ \bibnamefont {Covey}}, \bibinfo {author}
  {\bibfnamefont {K.~R.~A.}\ \bibnamefont {Hazzard}}, \bibinfo {author}
  {\bibfnamefont {A.~M.}\ \bibnamefont {Rey}}, \bibinfo {author} {\bibfnamefont
  {D.~S.}\ \bibnamefont {Jin}},\ and\ \bibinfo {author} {\bibfnamefont
  {J.}~\bibnamefont {Ye}},\ }\bibfield  {title} {\bibinfo {title} {Observation
  of dipolar spin-exchange interactions with lattice-confined polar
  molecules},\ }\href {https://doi.org/10.1038/nature12483} {\bibfield
  {journal} {\bibinfo  {journal} {Nature}\ }\textbf {\bibinfo {volume} {501}},\
  \bibinfo {pages} {521} (\bibinfo {year} {2013})},\ \Eprint
  {https://arxiv.org/abs/1305.5598} {arXiv:1305.5598} \BibitemShut {NoStop}%
\bibitem [{\citenamefont {Tomita}\ \emph {et~al.}(2017)\citenamefont {Tomita},
  \citenamefont {Nakajima}, \citenamefont {Danshita}, \citenamefont {Takasu},\
  and\ \citenamefont {Takahashi}}]{Tomita2017}%
  \BibitemOpen
  \bibfield  {author} {\bibinfo {author} {\bibfnamefont {T.}~\bibnamefont
  {Tomita}}, \bibinfo {author} {\bibfnamefont {S.}~\bibnamefont {Nakajima}},
  \bibinfo {author} {\bibfnamefont {I.}~\bibnamefont {Danshita}}, \bibinfo
  {author} {\bibfnamefont {Y.}~\bibnamefont {Takasu}},\ and\ \bibinfo {author}
  {\bibfnamefont {Y.}~\bibnamefont {Takahashi}},\ }\bibfield  {title} {\bibinfo
  {title} {Observation of the {Mott} insulator to superfluid crossover of a
  driven-dissipative {Bose}-{Hubbard} system},\ }\href
  {https://doi.org/10.1126/sciadv.1701513} {\bibfield  {journal} {\bibinfo
  {journal} {Sci. Adv.}\ }\textbf {\bibinfo {volume} {3}},\ \bibinfo {pages}
  {e1701513} (\bibinfo {year} {2017})},\ \Eprint
  {https://arxiv.org/abs/1705.09942} {arXiv:1705.09942} \BibitemShut {NoStop}%
\bibitem [{\citenamefont {Tomita}\ \emph {et~al.}(2019)\citenamefont {Tomita},
  \citenamefont {Nakajima}, \citenamefont {Takasu},\ and\ \citenamefont
  {Takahashi}}]{Tomita2019}%
  \BibitemOpen
  \bibfield  {author} {\bibinfo {author} {\bibfnamefont {T.}~\bibnamefont
  {Tomita}}, \bibinfo {author} {\bibfnamefont {S.}~\bibnamefont {Nakajima}},
  \bibinfo {author} {\bibfnamefont {Y.}~\bibnamefont {Takasu}},\ and\ \bibinfo
  {author} {\bibfnamefont {Y.}~\bibnamefont {Takahashi}},\ }\bibfield  {title}
  {\bibinfo {title} {Dissipative {Bose}-{Hubbard} system with intrinsic
  two-body loss},\ }\href {https://doi.org/10.1103/PhysRevA.99.031601}
  {\bibfield  {journal} {\bibinfo  {journal} {Phys. Rev. A}\ }\textbf {\bibinfo
  {volume} {99}},\ \bibinfo {pages} {031601} (\bibinfo {year} {2019})},\
  \Eprint {https://arxiv.org/abs/1809.09989} {arXiv:1809.09989} \BibitemShut
  {NoStop}%
\bibitem [{\citenamefont {Misra}\ and\ \citenamefont
  {Sudarshan}(1977)}]{MisraSudarshan1977}%
  \BibitemOpen
  \bibfield  {author} {\bibinfo {author} {\bibfnamefont {B.}~\bibnamefont
  {Misra}}\ and\ \bibinfo {author} {\bibfnamefont {E.~C.~G.}\ \bibnamefont
  {Sudarshan}},\ }\bibfield  {title} {\bibinfo {title} {The {Zeno}'s paradox in
  quantum theory},\ }\href {https://doi.org/10.1063/1.523304} {\bibfield
  {journal} {\bibinfo  {journal} {J. Math. Phys.}\ }\textbf {\bibinfo {volume}
  {18}},\ \bibinfo {pages} {756} (\bibinfo {year} {1977})}\BibitemShut
  {NoStop}%
\bibitem [{\citenamefont {Syassen}\ \emph {et~al.}(2008)\citenamefont
  {Syassen}, \citenamefont {Bauer}, \citenamefont {Lettner}, \citenamefont
  {Volz}, \citenamefont {Dietze}, \citenamefont {García-Ripoll}, \citenamefont
  {Cirac}, \citenamefont {Rempe},\ and\ \citenamefont {Dürr}}]{Syassen2008}%
  \BibitemOpen
  \bibfield  {author} {\bibinfo {author} {\bibfnamefont {N.}~\bibnamefont
  {Syassen}}, \bibinfo {author} {\bibfnamefont {D.~M.}\ \bibnamefont {Bauer}},
  \bibinfo {author} {\bibfnamefont {M.}~\bibnamefont {Lettner}}, \bibinfo
  {author} {\bibfnamefont {T.}~\bibnamefont {Volz}}, \bibinfo {author}
  {\bibfnamefont {D.}~\bibnamefont {Dietze}}, \bibinfo {author} {\bibfnamefont
  {J.~J.}\ \bibnamefont {García-Ripoll}}, \bibinfo {author} {\bibfnamefont
  {J.~I.}\ \bibnamefont {Cirac}}, \bibinfo {author} {\bibfnamefont
  {G.}~\bibnamefont {Rempe}},\ and\ \bibinfo {author} {\bibfnamefont
  {S.}~\bibnamefont {Dürr}},\ }\bibfield  {title} {\bibinfo {title} {Strong
  dissipation inhibits losses and induces correlations in cold molecular
  gases},\ }\href {https://doi.org/10.1126/science.1155309} {\bibfield
  {journal} {\bibinfo  {journal} {Science}\ }\textbf {\bibinfo {volume}
  {320}},\ \bibinfo {pages} {1329} (\bibinfo {year} {2008})},\ \Eprint
  {https://arxiv.org/abs/0806.4310} {arXiv:0806.4310} \BibitemShut {NoStop}%
\bibitem [{\citenamefont {García-Ripoll}\ \emph {et~al.}(2009)\citenamefont
  {García-Ripoll}, \citenamefont {Dürr}, \citenamefont {Syassen},
  \citenamefont {Bauer}, \citenamefont {Lettner}, \citenamefont {Rempe},\ and\
  \citenamefont {Cirac}}]{GarciaRipoll2009}%
  \BibitemOpen
  \bibfield  {author} {\bibinfo {author} {\bibfnamefont {J.~J.}\ \bibnamefont
  {García-Ripoll}}, \bibinfo {author} {\bibfnamefont {S.}~\bibnamefont
  {Dürr}}, \bibinfo {author} {\bibfnamefont {N.}~\bibnamefont {Syassen}},
  \bibinfo {author} {\bibfnamefont {D.~M.}\ \bibnamefont {Bauer}}, \bibinfo
  {author} {\bibfnamefont {M.}~\bibnamefont {Lettner}}, \bibinfo {author}
  {\bibfnamefont {G.}~\bibnamefont {Rempe}},\ and\ \bibinfo {author}
  {\bibfnamefont {J.~I.}\ \bibnamefont {Cirac}},\ }\bibfield  {title} {\bibinfo
  {title} {Dissipation-induced hard-core boson gas in an optical lattice},\
  }\href {https://doi.org/10.1088/1367-2630/11/1/013053} {\bibfield  {journal}
  {\bibinfo  {journal} {New J. Phys.}\ }\textbf {\bibinfo {volume} {11}},\
  \bibinfo {pages} {013053} (\bibinfo {year} {2009})},\ \Eprint
  {https://arxiv.org/abs/0809.3679} {arXiv:0809.3679} \BibitemShut {NoStop}%
\bibitem [{\citenamefont {Zhu}\ \emph {et~al.}(2014)\citenamefont {Zhu},
  \citenamefont {Gadway}, \citenamefont {Foss-Feig}, \citenamefont
  {Schachenmayer}, \citenamefont {Wall}, \citenamefont {Hazzard}, \citenamefont
  {Yan}, \citenamefont {Moses}, \citenamefont {Covey}, \citenamefont {Jin},
  \citenamefont {Ye}, \citenamefont {Holland},\ and\ \citenamefont
  {Rey}}]{Zhu2014}%
  \BibitemOpen
  \bibfield  {author} {\bibinfo {author} {\bibfnamefont {B.}~\bibnamefont
  {Zhu}}, \bibinfo {author} {\bibfnamefont {B.}~\bibnamefont {Gadway}},
  \bibinfo {author} {\bibfnamefont {M.}~\bibnamefont {Foss-Feig}}, \bibinfo
  {author} {\bibfnamefont {J.}~\bibnamefont {Schachenmayer}}, \bibinfo {author}
  {\bibfnamefont {M.~L.}\ \bibnamefont {Wall}}, \bibinfo {author}
  {\bibfnamefont {K.~R.~A.}\ \bibnamefont {Hazzard}}, \bibinfo {author}
  {\bibfnamefont {B.}~\bibnamefont {Yan}}, \bibinfo {author} {\bibfnamefont
  {S.~A.}\ \bibnamefont {Moses}}, \bibinfo {author} {\bibfnamefont {J.~P.}\
  \bibnamefont {Covey}}, \bibinfo {author} {\bibfnamefont {D.~S.}\ \bibnamefont
  {Jin}}, \bibinfo {author} {\bibfnamefont {J.}~\bibnamefont {Ye}}, \bibinfo
  {author} {\bibfnamefont {M.}~\bibnamefont {Holland}},\ and\ \bibinfo {author}
  {\bibfnamefont {A.~M.}\ \bibnamefont {Rey}},\ }\bibfield  {title} {\bibinfo
  {title} {Suppressing the loss of ultracold molecules via the continuous
  quantum {Zeno} effect},\ }\href
  {https://doi.org/10.1103/PhysRevLett.112.070404} {\bibfield  {journal}
  {\bibinfo  {journal} {Phys. Rev. Lett.}\ }\textbf {\bibinfo {volume} {112}},\
  \bibinfo {pages} {070404} (\bibinfo {year} {2014})},\ \Eprint
  {https://arxiv.org/abs/1310.2221} {arXiv:1310.2221} \BibitemShut {NoStop}%
\bibitem [{\citenamefont {Rosso}\ \emph {et~al.}(2023)\citenamefont {Rosso},
  \citenamefont {Biella}, \citenamefont {De~Nardis},\ and\ \citenamefont
  {Mazza}}]{Rosso2023}%
  \BibitemOpen
  \bibfield  {author} {\bibinfo {author} {\bibfnamefont {L.}~\bibnamefont
  {Rosso}}, \bibinfo {author} {\bibfnamefont {A.}~\bibnamefont {Biella}},
  \bibinfo {author} {\bibfnamefont {J.}~\bibnamefont {De~Nardis}},\ and\
  \bibinfo {author} {\bibfnamefont {L.}~\bibnamefont {Mazza}},\ }\bibfield
  {title} {\bibinfo {title} {{Dynamical theory for one-dimensional fermions
  with strong two-body losses: Universal non-{Hermitian} {Zeno} physics and
  spin-charge separation}},\ }\href
  {https://doi.org/10.1103/PhysRevA.107.013303} {\bibfield  {journal} {\bibinfo
   {journal} {Phys. Rev. A}\ }\textbf {\bibinfo {volume} {107}},\ \bibinfo
  {pages} {013303} (\bibinfo {year} {2023})}\BibitemShut {NoStop}%
\bibitem [{\citenamefont {Foss-Feig}\ \emph {et~al.}(2012)\citenamefont
  {Foss-Feig}, \citenamefont {Daley}, \citenamefont {Thompson},\ and\
  \citenamefont {Rey}}]{FossFeig2012}%
  \BibitemOpen
  \bibfield  {author} {\bibinfo {author} {\bibfnamefont {M.}~\bibnamefont
  {Foss-Feig}}, \bibinfo {author} {\bibfnamefont {A.~J.}\ \bibnamefont
  {Daley}}, \bibinfo {author} {\bibfnamefont {J.~K.}\ \bibnamefont
  {Thompson}},\ and\ \bibinfo {author} {\bibfnamefont {A.~M.}\ \bibnamefont
  {Rey}},\ }\bibfield  {title} {\bibinfo {title} {Steady-state many-body
  entanglement of hot reactive fermions},\ }\href
  {https://doi.org/10.1103/PhysRevLett.109.230501} {\bibfield  {journal}
  {\bibinfo  {journal} {Phys. Rev. Lett.}\ }\textbf {\bibinfo {volume} {109}},\
  \bibinfo {pages} {230501} (\bibinfo {year} {2012})},\ \Eprint
  {https://arxiv.org/abs/1207.4741} {arXiv:1207.4741} \BibitemShut {NoStop}%
\bibitem [{\citenamefont {Sponselee}\ \emph {et~al.}(2019)\citenamefont
  {Sponselee}, \citenamefont {Freystatzky}, \citenamefont {Abeln},
  \citenamefont {Diem}, \citenamefont {Hundt}, \citenamefont {Kochanke},
  \citenamefont {Ponath}, \citenamefont {Santra}, \citenamefont {Mathey},
  \citenamefont {Sengstock},\ and\ \citenamefont {Becker}}]{Sponselee2018}%
  \BibitemOpen
  \bibfield  {author} {\bibinfo {author} {\bibfnamefont {K.}~\bibnamefont
  {Sponselee}}, \bibinfo {author} {\bibfnamefont {L.}~\bibnamefont
  {Freystatzky}}, \bibinfo {author} {\bibfnamefont {B.}~\bibnamefont {Abeln}},
  \bibinfo {author} {\bibfnamefont {M.}~\bibnamefont {Diem}}, \bibinfo {author}
  {\bibfnamefont {B.}~\bibnamefont {Hundt}}, \bibinfo {author} {\bibfnamefont
  {A.}~\bibnamefont {Kochanke}}, \bibinfo {author} {\bibfnamefont
  {T.}~\bibnamefont {Ponath}}, \bibinfo {author} {\bibfnamefont
  {B.}~\bibnamefont {Santra}}, \bibinfo {author} {\bibfnamefont
  {L.}~\bibnamefont {Mathey}}, \bibinfo {author} {\bibfnamefont
  {K.}~\bibnamefont {Sengstock}},\ and\ \bibinfo {author} {\bibfnamefont
  {C.}~\bibnamefont {Becker}},\ }\bibfield  {title} {\bibinfo {title} {Dynamics
  of ultracold quantum gases in the dissipative {Fermi}--{Hubbard} model},\
  }\href {https://doi.org/10.1088/2058-9565/aadccd} {\bibfield  {journal}
  {\bibinfo  {journal} {Quantum Sci. Technol.}\ }\textbf {\bibinfo {volume}
  {4}},\ \bibinfo {pages} {014002} (\bibinfo {year} {2019})},\ \Eprint
  {https://arxiv.org/abs/1805.11853} {arXiv:1805.11853} \BibitemShut {NoStop}%
\bibitem [{\citenamefont {Honda}\ \emph {et~al.}(2023)\citenamefont {Honda},
  \citenamefont {Taie}, \citenamefont {Takasu}, \citenamefont {Nishizawa},
  \citenamefont {Nakagawa},\ and\ \citenamefont {Takahashi}}]{Honda2023}%
  \BibitemOpen
  \bibfield  {author} {\bibinfo {author} {\bibfnamefont {K.}~\bibnamefont
  {Honda}}, \bibinfo {author} {\bibfnamefont {S.}~\bibnamefont {Taie}},
  \bibinfo {author} {\bibfnamefont {Y.}~\bibnamefont {Takasu}}, \bibinfo
  {author} {\bibfnamefont {N.}~\bibnamefont {Nishizawa}}, \bibinfo {author}
  {\bibfnamefont {M.}~\bibnamefont {Nakagawa}},\ and\ \bibinfo {author}
  {\bibfnamefont {Y.}~\bibnamefont {Takahashi}},\ }\bibfield  {title} {\bibinfo
  {title} {Observation of the sign reversal of the magnetic correlation in a
  driven-dissipative {Fermi} gas in double wells},\ }\href
  {https://doi.org/10.1103/PhysRevLett.130.063001} {\bibfield  {journal}
  {\bibinfo  {journal} {Phys. Rev. Lett.}\ }\textbf {\bibinfo {volume} {130}},\
  \bibinfo {pages} {063001} (\bibinfo {year} {2023})},\ \Eprint
  {https://arxiv.org/abs/2205.13162} {arXiv:2205.13162} \BibitemShut {NoStop}%
\bibitem [{\citenamefont {Corman}\ \emph {et~al.}(2019)\citenamefont {Corman},
  \citenamefont {Fabritius}, \citenamefont {Häusler}, \citenamefont {Mohan},
  \citenamefont {Dogra}, \citenamefont {Husmann}, \citenamefont {Lebrat},\ and\
  \citenamefont {Esslinger}}]{Corman2019}%
  \BibitemOpen
  \bibfield  {author} {\bibinfo {author} {\bibfnamefont {L.}~\bibnamefont
  {Corman}}, \bibinfo {author} {\bibfnamefont {P.}~\bibnamefont {Fabritius}},
  \bibinfo {author} {\bibfnamefont {S.}~\bibnamefont {Häusler}}, \bibinfo
  {author} {\bibfnamefont {J.}~\bibnamefont {Mohan}}, \bibinfo {author}
  {\bibfnamefont {L.~H.}\ \bibnamefont {Dogra}}, \bibinfo {author}
  {\bibfnamefont {D.}~\bibnamefont {Husmann}}, \bibinfo {author} {\bibfnamefont
  {M.}~\bibnamefont {Lebrat}},\ and\ \bibinfo {author} {\bibfnamefont
  {T.}~\bibnamefont {Esslinger}},\ }\bibfield  {title} {\bibinfo {title}
  {Quantized conductance through a dissipative atomic point contact},\ }\href
  {https://doi.org/10.1103/PhysRevA.100.053605} {\bibfield  {journal} {\bibinfo
   {journal} {Phys. Rev. A}\ }\textbf {\bibinfo {volume} {100}},\ \bibinfo
  {pages} {053605} (\bibinfo {year} {2019})},\ \Eprint
  {https://arxiv.org/abs/1907.06436} {arXiv:1907.06436} \BibitemShut {NoStop}%
\bibitem [{\citenamefont {Huang}\ \emph
  {et~al.}(2023{\natexlab{a}})\citenamefont {Huang}, \citenamefont {Mohan},
  \citenamefont {Visuri}, \citenamefont {Fabritius}, \citenamefont {Talebi},
  \citenamefont {Wili}, \citenamefont {Uchino}, \citenamefont {Giamarchi},\
  and\ \citenamefont {Esslinger}}]{HuangQPC2023}%
  \BibitemOpen
  \bibfield  {author} {\bibinfo {author} {\bibfnamefont {M.-Z.}\ \bibnamefont
  {Huang}}, \bibinfo {author} {\bibfnamefont {J.}~\bibnamefont {Mohan}},
  \bibinfo {author} {\bibfnamefont {A.-M.}\ \bibnamefont {Visuri}}, \bibinfo
  {author} {\bibfnamefont {P.}~\bibnamefont {Fabritius}}, \bibinfo {author}
  {\bibfnamefont {M.}~\bibnamefont {Talebi}}, \bibinfo {author} {\bibfnamefont
  {S.}~\bibnamefont {Wili}}, \bibinfo {author} {\bibfnamefont {S.}~\bibnamefont
  {Uchino}}, \bibinfo {author} {\bibfnamefont {T.}~\bibnamefont {Giamarchi}},\
  and\ \bibinfo {author} {\bibfnamefont {T.}~\bibnamefont {Esslinger}},\
  }\bibfield  {title} {\bibinfo {title} {Superfluid signatures in a dissipative
  quantum point contact},\ }\href
  {https://doi.org/10.1103/PhysRevLett.130.200404} {\bibfield  {journal}
  {\bibinfo  {journal} {Phys. Rev. Lett.}\ }\textbf {\bibinfo {volume} {130}},\
  \bibinfo {pages} {200404} (\bibinfo {year} {2023}{\natexlab{a}})},\ \Eprint
  {https://arxiv.org/abs/2210.03371} {arXiv:2210.03371} \BibitemShut {NoStop}%
\bibitem [{\citenamefont {Fröml}\ \emph {et~al.}(2019)\citenamefont {Fröml},
  \citenamefont {Chiocchetta}, \citenamefont {Kollath},\ and\ \citenamefont
  {Diehl}}]{Froml2019}%
  \BibitemOpen
  \bibfield  {author} {\bibinfo {author} {\bibfnamefont {H.}~\bibnamefont
  {Fröml}}, \bibinfo {author} {\bibfnamefont {A.}~\bibnamefont {Chiocchetta}},
  \bibinfo {author} {\bibfnamefont {C.}~\bibnamefont {Kollath}},\ and\ \bibinfo
  {author} {\bibfnamefont {S.}~\bibnamefont {Diehl}},\ }\bibfield  {title}
  {\bibinfo {title} {Fluctuation-induced quantum {Zeno} effect},\ }\href
  {https://doi.org/10.1103/PhysRevLett.122.040402} {\bibfield  {journal}
  {\bibinfo  {journal} {Phys. Rev. Lett.}\ }\textbf {\bibinfo {volume} {122}},\
  \bibinfo {pages} {040402} (\bibinfo {year} {2019})},\ \Eprint
  {https://arxiv.org/abs/1809.09085} {arXiv:1809.09085} \BibitemShut {NoStop}%
\bibitem [{\citenamefont {Visuri}\ \emph {et~al.}(2022)\citenamefont {Visuri},
  \citenamefont {Giamarchi},\ and\ \citenamefont {Kollath}}]{Visuri2022}%
  \BibitemOpen
  \bibfield  {author} {\bibinfo {author} {\bibfnamefont {A.-M.}\ \bibnamefont
  {Visuri}}, \bibinfo {author} {\bibfnamefont {T.}~\bibnamefont {Giamarchi}},\
  and\ \bibinfo {author} {\bibfnamefont {C.}~\bibnamefont {Kollath}},\
  }\bibfield  {title} {\bibinfo {title} {Symmetry-protected transport through a
  lattice with a local particle loss},\ }\href
  {https://doi.org/10.1103/PhysRevLett.129.056802} {\bibfield  {journal}
  {\bibinfo  {journal} {Phys. Rev. Lett.}\ }\textbf {\bibinfo {volume} {129}},\
  \bibinfo {pages} {056802} (\bibinfo {year} {2022})},\ \Eprint
  {https://arxiv.org/abs/2201.10286} {arXiv:2201.10286} \BibitemShut {NoStop}%
\bibitem [{\citenamefont {Huang}\ \emph {et~al.}(2025)\citenamefont {Huang},
  \citenamefont {Fabritius}, \citenamefont {Mohan}, \citenamefont {Talebi},
  \citenamefont {Wili},\ and\ \citenamefont {Esslinger}}]{Huang2025}%
  \BibitemOpen
  \bibfield  {author} {\bibinfo {author} {\bibfnamefont {M.-Z.}\ \bibnamefont
  {Huang}}, \bibinfo {author} {\bibfnamefont {P.}~\bibnamefont {Fabritius}},
  \bibinfo {author} {\bibfnamefont {J.}~\bibnamefont {Mohan}}, \bibinfo
  {author} {\bibfnamefont {M.}~\bibnamefont {Talebi}}, \bibinfo {author}
  {\bibfnamefont {S.}~\bibnamefont {Wili}},\ and\ \bibinfo {author}
  {\bibfnamefont {T.}~\bibnamefont {Esslinger}},\ }\bibfield  {title} {\bibinfo
  {title} {Saturation of thermal and spin conductances in a dissipative
  superfluid junction},\ }\href {https://doi.org/10.1103/9ks8-zv9b} {\bibfield
  {journal} {\bibinfo  {journal} {Phys. Rev. Lett.}\ }\textbf {\bibinfo
  {volume} {134}},\ \bibinfo {pages} {253403} (\bibinfo {year} {2025})},\
  \Eprint {https://arxiv.org/abs/2412.08525} {arXiv:2412.08525} \BibitemShut
  {NoStop}%
\bibitem [{\citenamefont {Poyatos}\ \emph {et~al.}(1996)\citenamefont
  {Poyatos}, \citenamefont {Cirac},\ and\ \citenamefont
  {Zoller}}]{Poyatos1996}%
  \BibitemOpen
  \bibfield  {author} {\bibinfo {author} {\bibfnamefont {J.~F.}\ \bibnamefont
  {Poyatos}}, \bibinfo {author} {\bibfnamefont {J.~I.}\ \bibnamefont {Cirac}},\
  and\ \bibinfo {author} {\bibfnamefont {P.}~\bibnamefont {Zoller}},\
  }\bibfield  {title} {\bibinfo {title} {Quantum reservoir engineering with
  laser cooled trapped ions},\ }\href
  {https://doi.org/10.1103/physrevlett.77.4728} {\bibfield  {journal} {\bibinfo
   {journal} {Phys. Rev. Lett.}\ }\textbf {\bibinfo {volume} {77}},\ \bibinfo
  {pages} {4728} (\bibinfo {year} {1996})}\BibitemShut {NoStop}%
\bibitem [{\citenamefont {Diehl}\ \emph {et~al.}(2008)\citenamefont {Diehl},
  \citenamefont {Micheli}, \citenamefont {Kantian}, \citenamefont {Kraus},
  \citenamefont {Büchler},\ and\ \citenamefont {Zoller}}]{Diehl2008}%
  \BibitemOpen
  \bibfield  {author} {\bibinfo {author} {\bibfnamefont {S.}~\bibnamefont
  {Diehl}}, \bibinfo {author} {\bibfnamefont {A.}~\bibnamefont {Micheli}},
  \bibinfo {author} {\bibfnamefont {A.}~\bibnamefont {Kantian}}, \bibinfo
  {author} {\bibfnamefont {B.}~\bibnamefont {Kraus}}, \bibinfo {author}
  {\bibfnamefont {H.~P.}\ \bibnamefont {Büchler}},\ and\ \bibinfo {author}
  {\bibfnamefont {P.}~\bibnamefont {Zoller}},\ }\bibfield  {title} {\bibinfo
  {title} {Quantum states and phases in driven open quantum systems with cold
  atoms},\ }\href {https://doi.org/10.1038/nphys1073} {\bibfield  {journal}
  {\bibinfo  {journal} {Nat. Phys.}\ }\textbf {\bibinfo {volume} {4}},\
  \bibinfo {pages} {878} (\bibinfo {year} {2008})},\ \Eprint
  {https://arxiv.org/abs/0803.1482} {arXiv:0803.1482} \BibitemShut {NoStop}%
\bibitem [{\citenamefont {Kraus}\ \emph {et~al.}(2008)\citenamefont {Kraus},
  \citenamefont {Büchler}, \citenamefont {Diehl}, \citenamefont {Kantian},
  \citenamefont {Micheli},\ and\ \citenamefont {Zoller}}]{Kraus2008}%
  \BibitemOpen
  \bibfield  {author} {\bibinfo {author} {\bibfnamefont {B.}~\bibnamefont
  {Kraus}}, \bibinfo {author} {\bibfnamefont {H.~P.}\ \bibnamefont {Büchler}},
  \bibinfo {author} {\bibfnamefont {S.}~\bibnamefont {Diehl}}, \bibinfo
  {author} {\bibfnamefont {A.}~\bibnamefont {Kantian}}, \bibinfo {author}
  {\bibfnamefont {A.}~\bibnamefont {Micheli}},\ and\ \bibinfo {author}
  {\bibfnamefont {P.}~\bibnamefont {Zoller}},\ }\bibfield  {title} {\bibinfo
  {title} {Preparation of entangled states by quantum {Markov} processes},\
  }\href {https://doi.org/10.1103/PhysRevA.78.042307} {\bibfield  {journal}
  {\bibinfo  {journal} {Phys. Rev. A}\ }\textbf {\bibinfo {volume} {78}},\
  \bibinfo {pages} {042307} (\bibinfo {year} {2008})},\ \Eprint
  {https://arxiv.org/abs/0803.1463} {arXiv:0803.1463} \BibitemShut {NoStop}%
\bibitem [{\citenamefont {Verstraete}\ \emph {et~al.}(2009)\citenamefont
  {Verstraete}, \citenamefont {Wolf},\ and\ \citenamefont
  {Ignacio~Cirac}}]{Verstraete2009}%
  \BibitemOpen
  \bibfield  {author} {\bibinfo {author} {\bibfnamefont {F.}~\bibnamefont
  {Verstraete}}, \bibinfo {author} {\bibfnamefont {M.~M.}\ \bibnamefont
  {Wolf}},\ and\ \bibinfo {author} {\bibfnamefont {J.}~\bibnamefont
  {Ignacio~Cirac}},\ }\bibfield  {title} {\bibinfo {title} {Quantum computation
  and quantum-state engineering driven by dissipation},\ }\href
  {https://doi.org/10.1038/nphys1342} {\bibfield  {journal} {\bibinfo
  {journal} {Nat. Phys.}\ }\textbf {\bibinfo {volume} {5}},\ \bibinfo {pages}
  {633} (\bibinfo {year} {2009})}\BibitemShut {NoStop}%
\bibitem [{\citenamefont {Sieberer}\ \emph {et~al.}(2016)\citenamefont
  {Sieberer}, \citenamefont {Buchhold},\ and\ \citenamefont
  {Diehl}}]{Sieberer_2016}%
  \BibitemOpen
  \bibfield  {author} {\bibinfo {author} {\bibfnamefont {L.~M.}\ \bibnamefont
  {Sieberer}}, \bibinfo {author} {\bibfnamefont {M.}~\bibnamefont {Buchhold}},\
  and\ \bibinfo {author} {\bibfnamefont {S.}~\bibnamefont {Diehl}},\ }\bibfield
   {title} {\bibinfo {title} {Keldysh field theory for driven open quantum
  systems},\ }\href {https://doi.org/10.1088/0034-4885/79/9/096001} {\bibfield
  {journal} {\bibinfo  {journal} {Rep. Prog. Phys.}\ }\textbf {\bibinfo
  {volume} {79}},\ \bibinfo {pages} {096001} (\bibinfo {year}
  {2016})}\BibitemShut {NoStop}%
\bibitem [{\citenamefont {Sieberer}\ \emph {et~al.}(2025)\citenamefont
  {Sieberer}, \citenamefont {Buchhold}, \citenamefont {Marino},\ and\
  \citenamefont {Diehl}}]{sieberer2023}%
  \BibitemOpen
  \bibfield  {author} {\bibinfo {author} {\bibfnamefont {L.~M.}\ \bibnamefont
  {Sieberer}}, \bibinfo {author} {\bibfnamefont {M.}~\bibnamefont {Buchhold}},
  \bibinfo {author} {\bibfnamefont {J.}~\bibnamefont {Marino}},\ and\ \bibinfo
  {author} {\bibfnamefont {S.}~\bibnamefont {Diehl}},\ }\bibfield  {title}
  {\bibinfo {title} {Universality in driven open quantum matter},\ }\href
  {https://doi.org/10.1103/revmodphys.97.025004} {\bibfield  {journal}
  {\bibinfo  {journal} {Rev. Mod. Phys.}\ }\textbf {\bibinfo {volume} {97}},\
  \bibinfo {pages} {025004} (\bibinfo {year} {2025})},\ \Eprint
  {https://arxiv.org/abs/2312.03073} {arXiv:2312.03073} \BibitemShut {NoStop}%
\bibitem [{\citenamefont {Lange}\ \emph {et~al.}(2018)\citenamefont {Lange},
  \citenamefont {Lenar{\v c}i{\v c}},\ and\ \citenamefont {Rosch}}]{Lange2018}%
  \BibitemOpen
  \bibfield  {author} {\bibinfo {author} {\bibfnamefont {F.}~\bibnamefont
  {Lange}}, \bibinfo {author} {\bibfnamefont {Z.}~\bibnamefont {Lenar{\v c}i{\v
  c}}},\ and\ \bibinfo {author} {\bibfnamefont {A.}~\bibnamefont {Rosch}},\
  }\bibfield  {title} {\bibinfo {title} {Time-dependent generalized {G}ibbs
  ensembles in open quantum systems},\ }\href
  {https://doi.org/10.1103/PhysRevB.97.165138} {\bibfield  {journal} {\bibinfo
  {journal} {Phys. Rev. B}\ }\textbf {\bibinfo {volume} {97}},\ \bibinfo
  {pages} {165138} (\bibinfo {year} {2018})}\BibitemShut {NoStop}%
\bibitem [{\citenamefont {Ul{\v c}akar}\ and\ \citenamefont {Lenar{\v c}i{\v
  c}}(2025)}]{Ulcakar2025}%
  \BibitemOpen
  \bibfield  {author} {\bibinfo {author} {\bibfnamefont {I.}~\bibnamefont
  {Ul{\v c}akar}}\ and\ \bibinfo {author} {\bibfnamefont {Z.}~\bibnamefont
  {Lenar{\v c}i{\v c}}},\ }\bibfield  {title} {\bibinfo {title} {Generalized
  {G}ibbs ensembles in weakly interacting dissipative systems and digital
  quantum computers},\ }\href {https://doi.org/10.21468/SciPostPhys.19.3.068}
  {\bibfield  {journal} {\bibinfo  {journal} {SciPost Phys.}\ }\textbf
  {\bibinfo {volume} {19}},\ \bibinfo {pages} {068} (\bibinfo {year}
  {2025})}\BibitemShut {NoStop}%
\bibitem [{\citenamefont {Lunkin}\ \emph {et~al.}(2026)\citenamefont {Lunkin},
  \citenamefont {Holubeu}, \citenamefont {Gole{\v z}},\ and\ \citenamefont
  {Lenar{\v c}i{\v c}}}]{Lunkin2026}%
  \BibitemOpen
  \bibfield  {author} {\bibinfo {author} {\bibfnamefont {A.}~\bibnamefont
  {Lunkin}}, \bibinfo {author} {\bibfnamefont {Y.}~\bibnamefont {Holubeu}},
  \bibinfo {author} {\bibfnamefont {D.}~\bibnamefont {Gole{\v z}}},\ and\
  \bibinfo {author} {\bibfnamefont {Z.}~\bibnamefont {Lenar{\v c}i{\v c}}},\
  }\href@noop {} {\bibinfo {title} {Non-equilibrium dissipative stabilization
  of s- and d-wave superconductivity}} (\bibinfo {year} {2026}),\ \Eprint
  {https://arxiv.org/abs/2609.10062} {arXiv:2609.10062} \BibitemShut {NoStop}%
\bibitem [{\citenamefont {Mirrahimi}\ \emph {et~al.}(2014)\citenamefont
  {Mirrahimi}, \citenamefont {Leghtas}, \citenamefont {Albert}, \citenamefont
  {Touzard}, \citenamefont {Schoelkopf}, \citenamefont {Jiang},\ and\
  \citenamefont {Devoret}}]{Mirrahimi2014}%
  \BibitemOpen
  \bibfield  {author} {\bibinfo {author} {\bibfnamefont {M.}~\bibnamefont
  {Mirrahimi}}, \bibinfo {author} {\bibfnamefont {Z.}~\bibnamefont {Leghtas}},
  \bibinfo {author} {\bibfnamefont {V.~V.}\ \bibnamefont {Albert}}, \bibinfo
  {author} {\bibfnamefont {S.}~\bibnamefont {Touzard}}, \bibinfo {author}
  {\bibfnamefont {R.~J.}\ \bibnamefont {Schoelkopf}}, \bibinfo {author}
  {\bibfnamefont {L.}~\bibnamefont {Jiang}},\ and\ \bibinfo {author}
  {\bibfnamefont {M.~H.}\ \bibnamefont {Devoret}},\ }\bibfield  {title}
  {\bibinfo {title} {Dynamically protected cat-qubits: a new paradigm for
  universal quantum computation},\ }\href
  {https://doi.org/10.1088/1367-2630/16/4/045014} {\bibfield  {journal}
  {\bibinfo  {journal} {New J. Phys.}\ }\textbf {\bibinfo {volume} {16}},\
  \bibinfo {pages} {045014} (\bibinfo {year} {2014})},\ \Eprint
  {https://arxiv.org/abs/1312.2017} {arXiv:1312.2017} \BibitemShut {NoStop}%
\bibitem [{\citenamefont {Leghtas}\ \emph {et~al.}(2015)\citenamefont
  {Leghtas}, \citenamefont {Touzard}, \citenamefont {Pop}, \citenamefont {Kou},
  \citenamefont {Vlastakis}, \citenamefont {Petrenko}, \citenamefont {Sliwa},
  \citenamefont {Narla}, \citenamefont {Shankar}, \citenamefont {Hatridge},
  \citenamefont {Reagor}, \citenamefont {Frunzio}, \citenamefont {Schoelkopf},
  \citenamefont {Mirrahimi},\ and\ \citenamefont {Devoret}}]{Leghtas2015}%
  \BibitemOpen
  \bibfield  {author} {\bibinfo {author} {\bibfnamefont {Z.}~\bibnamefont
  {Leghtas}}, \bibinfo {author} {\bibfnamefont {S.}~\bibnamefont {Touzard}},
  \bibinfo {author} {\bibfnamefont {I.~M.}\ \bibnamefont {Pop}}, \bibinfo
  {author} {\bibfnamefont {A.}~\bibnamefont {Kou}}, \bibinfo {author}
  {\bibfnamefont {B.}~\bibnamefont {Vlastakis}}, \bibinfo {author}
  {\bibfnamefont {A.}~\bibnamefont {Petrenko}}, \bibinfo {author}
  {\bibfnamefont {K.~M.}\ \bibnamefont {Sliwa}}, \bibinfo {author}
  {\bibfnamefont {A.}~\bibnamefont {Narla}}, \bibinfo {author} {\bibfnamefont
  {S.}~\bibnamefont {Shankar}}, \bibinfo {author} {\bibfnamefont {M.~J.}\
  \bibnamefont {Hatridge}}, \bibinfo {author} {\bibfnamefont {M.}~\bibnamefont
  {Reagor}}, \bibinfo {author} {\bibfnamefont {L.}~\bibnamefont {Frunzio}},
  \bibinfo {author} {\bibfnamefont {R.~J.}\ \bibnamefont {Schoelkopf}},
  \bibinfo {author} {\bibfnamefont {M.}~\bibnamefont {Mirrahimi}},\ and\
  \bibinfo {author} {\bibfnamefont {M.~H.}\ \bibnamefont {Devoret}},\
  }\bibfield  {title} {\bibinfo {title} {Confining the state of light to a
  quantum manifold by engineered two-photon loss},\ }\href
  {https://doi.org/10.1126/science.aaa2085} {\bibfield  {journal} {\bibinfo
  {journal} {Science}\ }\textbf {\bibinfo {volume} {347}},\ \bibinfo {pages}
  {853} (\bibinfo {year} {2015})},\ \Eprint {https://arxiv.org/abs/1412.4633}
  {arXiv:1412.4633} \BibitemShut {NoStop}%
\bibitem [{\citenamefont {Lescanne}\ \emph {et~al.}(2020)\citenamefont
  {Lescanne}, \citenamefont {Villiers}, \citenamefont {Peronnin}, \citenamefont
  {Sarlette}, \citenamefont {Delbecq}, \citenamefont {Huard}, \citenamefont
  {Kontos}, \citenamefont {Mirrahimi},\ and\ \citenamefont
  {Leghtas}}]{Lescanne2020}%
  \BibitemOpen
  \bibfield  {author} {\bibinfo {author} {\bibfnamefont {R.}~\bibnamefont
  {Lescanne}}, \bibinfo {author} {\bibfnamefont {M.}~\bibnamefont {Villiers}},
  \bibinfo {author} {\bibfnamefont {T.}~\bibnamefont {Peronnin}}, \bibinfo
  {author} {\bibfnamefont {A.}~\bibnamefont {Sarlette}}, \bibinfo {author}
  {\bibfnamefont {M.}~\bibnamefont {Delbecq}}, \bibinfo {author} {\bibfnamefont
  {B.}~\bibnamefont {Huard}}, \bibinfo {author} {\bibfnamefont
  {T.}~\bibnamefont {Kontos}}, \bibinfo {author} {\bibfnamefont
  {M.}~\bibnamefont {Mirrahimi}},\ and\ \bibinfo {author} {\bibfnamefont
  {Z.}~\bibnamefont {Leghtas}},\ }\bibfield  {title} {\bibinfo {title}
  {Exponential suppression of bit-flips in a qubit encoded in an oscillator},\
  }\href {https://doi.org/10.1038/s41567-020-0824-x} {\bibfield  {journal}
  {\bibinfo  {journal} {Nat. Phys.}\ }\textbf {\bibinfo {volume} {16}},\
  \bibinfo {pages} {509} (\bibinfo {year} {2020})},\ \Eprint
  {https://arxiv.org/abs/1907.11729} {arXiv:1907.11729} \BibitemShut {NoStop}%
\bibitem [{\citenamefont {Putterman}\ \emph {et~al.}(2025)\citenamefont
  {Putterman}, \citenamefont {Noh}, \citenamefont {Hann}, \citenamefont
  {MacCabe}, \citenamefont {Aghaeimeibodi}, \citenamefont {Patel},
  \citenamefont {Lee}, \citenamefont {Jones}, \citenamefont {Moradinejad},
  \citenamefont {Rodriguez}, \citenamefont {Mahuli}, \citenamefont {Rose},
  \citenamefont {Owens}, \citenamefont {Levine}, \citenamefont {Rosenfeld},
  \citenamefont {Reinhold}, \citenamefont {Moncelsi}, \citenamefont {Alcid},
  \citenamefont {Alidoust}, \citenamefont {Arrangoiz-Arriola}, \citenamefont
  {Barnett}, \citenamefont {Bienias}, \citenamefont {Carson}, \citenamefont
  {Chen}, \citenamefont {Chen}, \citenamefont {Chinkezian}, \citenamefont
  {Chisholm}, \citenamefont {Chou}, \citenamefont {Clerk}, \citenamefont
  {Clifford}, \citenamefont {Cosmic}, \citenamefont {Curiel}, \citenamefont
  {Davis}, \citenamefont {DeLorenzo}, \citenamefont {D’Ewart}, \citenamefont
  {Diky}, \citenamefont {D’Souza}, \citenamefont {Dumitrescu}, \citenamefont
  {Eisenmann}, \citenamefont {Elkhouly}, \citenamefont {Evenbly}, \citenamefont
  {Fang}, \citenamefont {Fang}, \citenamefont {Fling}, \citenamefont {Fon},
  \citenamefont {Garcia}, \citenamefont {Gorshkov}, \citenamefont {Grant},
  \citenamefont {Gray}, \citenamefont {Grimberg}, \citenamefont {Grimsmo},
  \citenamefont {Haim}, \citenamefont {Hand}, \citenamefont {He}, \citenamefont
  {Hernandez}, \citenamefont {Hover}, \citenamefont {Hung}, \citenamefont
  {Hunt}, \citenamefont {Iverson}, \citenamefont {Jarrige}, \citenamefont
  {Jaskula}, \citenamefont {Jiang}, \citenamefont {Kalaee}, \citenamefont
  {Karabalin}, \citenamefont {Karalekas}, \citenamefont {Keller}, \citenamefont
  {Khalajhedayati}, \citenamefont {Kubica}, \citenamefont {Lee}, \citenamefont
  {Leroux}, \citenamefont {Lieu}, \citenamefont {Ly}, \citenamefont {Madrigal},
  \citenamefont {Marcaud}, \citenamefont {McCabe}, \citenamefont {Miles},
  \citenamefont {Milsted}, \citenamefont {Minguzzi}, \citenamefont {Mishra},
  \citenamefont {Mukherjee}, \citenamefont {Naghiloo}, \citenamefont
  {Oblepias}, \citenamefont {Ortuno}, \citenamefont {Pagdilao}, \citenamefont
  {Pancotti}, \citenamefont {Panduro}, \citenamefont {Paquette}, \citenamefont
  {Park}, \citenamefont {Peairs}, \citenamefont {Perello}, \citenamefont
  {Peterson}, \citenamefont {Ponte}, \citenamefont {Preskill}, \citenamefont
  {Qiao}, \citenamefont {Refael}, \citenamefont {Resnick}, \citenamefont
  {Retzker}, \citenamefont {Reyna}, \citenamefont {Runyan}, \citenamefont
  {Ryan}, \citenamefont {Sahmoud}, \citenamefont {Sanchez}, \citenamefont
  {Sanil}, \citenamefont {Sankar}, \citenamefont {Sato}, \citenamefont
  {Scaffidi}, \citenamefont {Siavoshi}, \citenamefont {Sivarajah},
  \citenamefont {Skogland}, \citenamefont {Su}, \citenamefont {Swenson},
  \citenamefont {Teo}, \citenamefont {Tomada}, \citenamefont {Torlai},
  \citenamefont {Wollack}, \citenamefont {Ye}, \citenamefont {Zerrudo},
  \citenamefont {Zhang}, \citenamefont {Brandão}, \citenamefont {Matheny},\
  and\ \citenamefont {Painter}}]{Putterman2025}%
  \BibitemOpen
  \bibfield  {author} {\bibinfo {author} {\bibfnamefont {H.}~\bibnamefont
  {Putterman}}, \bibinfo {author} {\bibfnamefont {K.}~\bibnamefont {Noh}},
  \bibinfo {author} {\bibfnamefont {C.~T.}\ \bibnamefont {Hann}}, \bibinfo
  {author} {\bibfnamefont {G.~S.}\ \bibnamefont {MacCabe}}, \bibinfo {author}
  {\bibfnamefont {S.}~\bibnamefont {Aghaeimeibodi}}, \bibinfo {author}
  {\bibfnamefont {R.~N.}\ \bibnamefont {Patel}}, \bibinfo {author}
  {\bibfnamefont {M.}~\bibnamefont {Lee}}, \bibinfo {author} {\bibfnamefont
  {W.~M.}\ \bibnamefont {Jones}}, \bibinfo {author} {\bibfnamefont
  {H.}~\bibnamefont {Moradinejad}}, \bibinfo {author} {\bibfnamefont
  {R.}~\bibnamefont {Rodriguez}}, \bibinfo {author} {\bibfnamefont
  {N.}~\bibnamefont {Mahuli}}, \bibinfo {author} {\bibfnamefont
  {J.}~\bibnamefont {Rose}}, \bibinfo {author} {\bibfnamefont {J.~C.}\
  \bibnamefont {Owens}}, \bibinfo {author} {\bibfnamefont {H.}~\bibnamefont
  {Levine}}, \bibinfo {author} {\bibfnamefont {E.}~\bibnamefont {Rosenfeld}},
  \bibinfo {author} {\bibfnamefont {P.}~\bibnamefont {Reinhold}}, \bibinfo
  {author} {\bibfnamefont {L.}~\bibnamefont {Moncelsi}}, \bibinfo {author}
  {\bibfnamefont {J.~A.}\ \bibnamefont {Alcid}}, \bibinfo {author}
  {\bibfnamefont {N.}~\bibnamefont {Alidoust}}, \bibinfo {author}
  {\bibfnamefont {P.}~\bibnamefont {Arrangoiz-Arriola}}, \bibinfo {author}
  {\bibfnamefont {J.}~\bibnamefont {Barnett}}, \bibinfo {author} {\bibfnamefont
  {P.}~\bibnamefont {Bienias}}, \bibinfo {author} {\bibfnamefont {H.~A.}\
  \bibnamefont {Carson}}, \bibinfo {author} {\bibfnamefont {C.}~\bibnamefont
  {Chen}}, \bibinfo {author} {\bibfnamefont {L.}~\bibnamefont {Chen}}, \bibinfo
  {author} {\bibfnamefont {H.}~\bibnamefont {Chinkezian}}, \bibinfo {author}
  {\bibfnamefont {E.~M.}\ \bibnamefont {Chisholm}}, \bibinfo {author}
  {\bibfnamefont {M.-H.}\ \bibnamefont {Chou}}, \bibinfo {author}
  {\bibfnamefont {A.}~\bibnamefont {Clerk}}, \bibinfo {author} {\bibfnamefont
  {A.}~\bibnamefont {Clifford}}, \bibinfo {author} {\bibfnamefont
  {R.}~\bibnamefont {Cosmic}}, \bibinfo {author} {\bibfnamefont {A.~V.}\
  \bibnamefont {Curiel}}, \bibinfo {author} {\bibfnamefont {E.}~\bibnamefont
  {Davis}}, \bibinfo {author} {\bibfnamefont {L.}~\bibnamefont {DeLorenzo}},
  \bibinfo {author} {\bibfnamefont {J.~M.}\ \bibnamefont {D’Ewart}}, \bibinfo
  {author} {\bibfnamefont {A.}~\bibnamefont {Diky}}, \bibinfo {author}
  {\bibfnamefont {N.}~\bibnamefont {D’Souza}}, \bibinfo {author}
  {\bibfnamefont {P.~T.}\ \bibnamefont {Dumitrescu}}, \bibinfo {author}
  {\bibfnamefont {S.}~\bibnamefont {Eisenmann}}, \bibinfo {author}
  {\bibfnamefont {E.}~\bibnamefont {Elkhouly}}, \bibinfo {author}
  {\bibfnamefont {G.}~\bibnamefont {Evenbly}}, \bibinfo {author} {\bibfnamefont
  {M.~T.}\ \bibnamefont {Fang}}, \bibinfo {author} {\bibfnamefont
  {Y.}~\bibnamefont {Fang}}, \bibinfo {author} {\bibfnamefont {M.~J.}\
  \bibnamefont {Fling}}, \bibinfo {author} {\bibfnamefont {W.}~\bibnamefont
  {Fon}}, \bibinfo {author} {\bibfnamefont {G.}~\bibnamefont {Garcia}},
  \bibinfo {author} {\bibfnamefont {A.~V.}\ \bibnamefont {Gorshkov}}, \bibinfo
  {author} {\bibfnamefont {J.~A.}\ \bibnamefont {Grant}}, \bibinfo {author}
  {\bibfnamefont {M.~J.}\ \bibnamefont {Gray}}, \bibinfo {author}
  {\bibfnamefont {S.}~\bibnamefont {Grimberg}}, \bibinfo {author}
  {\bibfnamefont {A.~L.}\ \bibnamefont {Grimsmo}}, \bibinfo {author}
  {\bibfnamefont {A.}~\bibnamefont {Haim}}, \bibinfo {author} {\bibfnamefont
  {J.}~\bibnamefont {Hand}}, \bibinfo {author} {\bibfnamefont {Y.}~\bibnamefont
  {He}}, \bibinfo {author} {\bibfnamefont {M.}~\bibnamefont {Hernandez}},
  \bibinfo {author} {\bibfnamefont {D.}~\bibnamefont {Hover}}, \bibinfo
  {author} {\bibfnamefont {J.~S.~C.}\ \bibnamefont {Hung}}, \bibinfo {author}
  {\bibfnamefont {M.}~\bibnamefont {Hunt}}, \bibinfo {author} {\bibfnamefont
  {J.}~\bibnamefont {Iverson}}, \bibinfo {author} {\bibfnamefont
  {I.}~\bibnamefont {Jarrige}}, \bibinfo {author} {\bibfnamefont {J.-C.}\
  \bibnamefont {Jaskula}}, \bibinfo {author} {\bibfnamefont {L.}~\bibnamefont
  {Jiang}}, \bibinfo {author} {\bibfnamefont {M.}~\bibnamefont {Kalaee}},
  \bibinfo {author} {\bibfnamefont {R.}~\bibnamefont {Karabalin}}, \bibinfo
  {author} {\bibfnamefont {P.~J.}\ \bibnamefont {Karalekas}}, \bibinfo {author}
  {\bibfnamefont {A.~J.}\ \bibnamefont {Keller}}, \bibinfo {author}
  {\bibfnamefont {A.}~\bibnamefont {Khalajhedayati}}, \bibinfo {author}
  {\bibfnamefont {A.}~\bibnamefont {Kubica}}, \bibinfo {author} {\bibfnamefont
  {H.}~\bibnamefont {Lee}}, \bibinfo {author} {\bibfnamefont {C.}~\bibnamefont
  {Leroux}}, \bibinfo {author} {\bibfnamefont {S.}~\bibnamefont {Lieu}},
  \bibinfo {author} {\bibfnamefont {V.}~\bibnamefont {Ly}}, \bibinfo {author}
  {\bibfnamefont {K.~V.}\ \bibnamefont {Madrigal}}, \bibinfo {author}
  {\bibfnamefont {G.}~\bibnamefont {Marcaud}}, \bibinfo {author} {\bibfnamefont
  {G.}~\bibnamefont {McCabe}}, \bibinfo {author} {\bibfnamefont
  {C.}~\bibnamefont {Miles}}, \bibinfo {author} {\bibfnamefont
  {A.}~\bibnamefont {Milsted}}, \bibinfo {author} {\bibfnamefont
  {J.}~\bibnamefont {Minguzzi}}, \bibinfo {author} {\bibfnamefont
  {A.}~\bibnamefont {Mishra}}, \bibinfo {author} {\bibfnamefont
  {B.}~\bibnamefont {Mukherjee}}, \bibinfo {author} {\bibfnamefont
  {M.}~\bibnamefont {Naghiloo}}, \bibinfo {author} {\bibfnamefont
  {E.}~\bibnamefont {Oblepias}}, \bibinfo {author} {\bibfnamefont
  {G.}~\bibnamefont {Ortuno}}, \bibinfo {author} {\bibfnamefont
  {J.}~\bibnamefont {Pagdilao}}, \bibinfo {author} {\bibfnamefont
  {N.}~\bibnamefont {Pancotti}}, \bibinfo {author} {\bibfnamefont
  {A.}~\bibnamefont {Panduro}}, \bibinfo {author} {\bibfnamefont
  {J.}~\bibnamefont {Paquette}}, \bibinfo {author} {\bibfnamefont
  {M.}~\bibnamefont {Park}}, \bibinfo {author} {\bibfnamefont {G.~A.}\
  \bibnamefont {Peairs}}, \bibinfo {author} {\bibfnamefont {D.}~\bibnamefont
  {Perello}}, \bibinfo {author} {\bibfnamefont {E.~C.}\ \bibnamefont
  {Peterson}}, \bibinfo {author} {\bibfnamefont {S.}~\bibnamefont {Ponte}},
  \bibinfo {author} {\bibfnamefont {J.}~\bibnamefont {Preskill}}, \bibinfo
  {author} {\bibfnamefont {J.}~\bibnamefont {Qiao}}, \bibinfo {author}
  {\bibfnamefont {G.}~\bibnamefont {Refael}}, \bibinfo {author} {\bibfnamefont
  {R.}~\bibnamefont {Resnick}}, \bibinfo {author} {\bibfnamefont
  {A.}~\bibnamefont {Retzker}}, \bibinfo {author} {\bibfnamefont {O.~A.}\
  \bibnamefont {Reyna}}, \bibinfo {author} {\bibfnamefont {M.}~\bibnamefont
  {Runyan}}, \bibinfo {author} {\bibfnamefont {C.~A.}\ \bibnamefont {Ryan}},
  \bibinfo {author} {\bibfnamefont {A.}~\bibnamefont {Sahmoud}}, \bibinfo
  {author} {\bibfnamefont {E.}~\bibnamefont {Sanchez}}, \bibinfo {author}
  {\bibfnamefont {R.}~\bibnamefont {Sanil}}, \bibinfo {author} {\bibfnamefont
  {K.}~\bibnamefont {Sankar}}, \bibinfo {author} {\bibfnamefont
  {Y.}~\bibnamefont {Sato}}, \bibinfo {author} {\bibfnamefont {T.}~\bibnamefont
  {Scaffidi}}, \bibinfo {author} {\bibfnamefont {S.}~\bibnamefont {Siavoshi}},
  \bibinfo {author} {\bibfnamefont {P.}~\bibnamefont {Sivarajah}}, \bibinfo
  {author} {\bibfnamefont {T.}~\bibnamefont {Skogland}}, \bibinfo {author}
  {\bibfnamefont {C.-J.}\ \bibnamefont {Su}}, \bibinfo {author} {\bibfnamefont
  {L.~J.}\ \bibnamefont {Swenson}}, \bibinfo {author} {\bibfnamefont {S.~M.}\
  \bibnamefont {Teo}}, \bibinfo {author} {\bibfnamefont {A.}~\bibnamefont
  {Tomada}}, \bibinfo {author} {\bibfnamefont {G.}~\bibnamefont {Torlai}},
  \bibinfo {author} {\bibfnamefont {E.~A.}\ \bibnamefont {Wollack}}, \bibinfo
  {author} {\bibfnamefont {Y.}~\bibnamefont {Ye}}, \bibinfo {author}
  {\bibfnamefont {J.~A.}\ \bibnamefont {Zerrudo}}, \bibinfo {author}
  {\bibfnamefont {K.}~\bibnamefont {Zhang}}, \bibinfo {author} {\bibfnamefont
  {F.~G. S.~L.}\ \bibnamefont {Brandão}}, \bibinfo {author} {\bibfnamefont
  {M.~H.}\ \bibnamefont {Matheny}},\ and\ \bibinfo {author} {\bibfnamefont
  {O.}~\bibnamefont {Painter}},\ }\bibfield  {title} {\bibinfo {title}
  {Hardware-efficient quantum error correction via concatenated bosonic
  qubits},\ }\href {https://doi.org/10.1038/s41586-025-08642-7} {\bibfield
  {journal} {\bibinfo  {journal} {Nature}\ }\textbf {\bibinfo {volume} {638}},\
  \bibinfo {pages} {927} (\bibinfo {year} {2025})},\ \Eprint
  {https://arxiv.org/abs/2409.13025} {arXiv:2409.13025} \BibitemShut {NoStop}%
\bibitem [{\citenamefont {Kumar}\ \emph {et~al.}(2014)\citenamefont {Kumar},
  \citenamefont {Cui}, \citenamefont {Ceballos}, \citenamefont {He},
  \citenamefont {Wang},\ and\ \citenamefont {Zhao}}]{Kumar2014}%
  \BibitemOpen
  \bibfield  {author} {\bibinfo {author} {\bibfnamefont {N.}~\bibnamefont
  {Kumar}}, \bibinfo {author} {\bibfnamefont {Q.}~\bibnamefont {Cui}}, \bibinfo
  {author} {\bibfnamefont {F.}~\bibnamefont {Ceballos}}, \bibinfo {author}
  {\bibfnamefont {D.}~\bibnamefont {He}}, \bibinfo {author} {\bibfnamefont
  {Y.}~\bibnamefont {Wang}},\ and\ \bibinfo {author} {\bibfnamefont
  {H.}~\bibnamefont {Zhao}},\ }\bibfield  {title} {\bibinfo {title}
  {Exciton-exciton annihilation in {MoSe$_2$} monolayers},\ }\href
  {https://doi.org/10.1103/PhysRevB.89.125427} {\bibfield  {journal} {\bibinfo
  {journal} {Phys. Rev. B}\ }\textbf {\bibinfo {volume} {89}},\ \bibinfo
  {pages} {125427} (\bibinfo {year} {2014})}\BibitemShut {NoStop}%
\bibitem [{\citenamefont {Mouri}\ \emph {et~al.}(2014)\citenamefont {Mouri},
  \citenamefont {Miyauchi}, \citenamefont {Toh}, \citenamefont {Zhao},
  \citenamefont {Eda},\ and\ \citenamefont {Matsuda}}]{Mouri2014}%
  \BibitemOpen
  \bibfield  {author} {\bibinfo {author} {\bibfnamefont {S.}~\bibnamefont
  {Mouri}}, \bibinfo {author} {\bibfnamefont {Y.}~\bibnamefont {Miyauchi}},
  \bibinfo {author} {\bibfnamefont {M.}~\bibnamefont {Toh}}, \bibinfo {author}
  {\bibfnamefont {W.}~\bibnamefont {Zhao}}, \bibinfo {author} {\bibfnamefont
  {G.}~\bibnamefont {Eda}},\ and\ \bibinfo {author} {\bibfnamefont
  {K.}~\bibnamefont {Matsuda}},\ }\bibfield  {title} {\bibinfo {title}
  {Nonlinear photoluminescence in atomically thin layered {WSe$_2$} arising
  from diffusion-assisted exciton-exciton annihilation},\ }\href
  {https://doi.org/10.1103/PhysRevB.90.155449} {\bibfield  {journal} {\bibinfo
  {journal} {Phys. Rev. B}\ }\textbf {\bibinfo {volume} {90}},\ \bibinfo
  {pages} {155449} (\bibinfo {year} {2014})}\BibitemShut {NoStop}%
\bibitem [{\citenamefont {Sun}\ \emph {et~al.}(2014)\citenamefont {Sun},
  \citenamefont {Rao}, \citenamefont {Reider}, \citenamefont {Chen},
  \citenamefont {You}, \citenamefont {Brézin}, \citenamefont {Harutyunyan},\
  and\ \citenamefont {Heinz}}]{Sun2014}%
  \BibitemOpen
  \bibfield  {author} {\bibinfo {author} {\bibfnamefont {D.}~\bibnamefont
  {Sun}}, \bibinfo {author} {\bibfnamefont {Y.}~\bibnamefont {Rao}}, \bibinfo
  {author} {\bibfnamefont {G.~A.}\ \bibnamefont {Reider}}, \bibinfo {author}
  {\bibfnamefont {G.}~\bibnamefont {Chen}}, \bibinfo {author} {\bibfnamefont
  {Y.}~\bibnamefont {You}}, \bibinfo {author} {\bibfnamefont {L.}~\bibnamefont
  {Brézin}}, \bibinfo {author} {\bibfnamefont {A.~R.}\ \bibnamefont
  {Harutyunyan}},\ and\ \bibinfo {author} {\bibfnamefont {T.~F.}\ \bibnamefont
  {Heinz}},\ }\bibfield  {title} {\bibinfo {title} {Observation of rapid
  exciton–exciton annihilation in monolayer molybdenum disulfide},\ }\href
  {https://doi.org/10.1021/nl5021975} {\bibfield  {journal} {\bibinfo
  {journal} {Nano Lett.}\ }\textbf {\bibinfo {volume} {14}},\ \bibinfo {pages}
  {5625} (\bibinfo {year} {2014})}\BibitemShut {NoStop}%
\bibitem [{\citenamefont {Lindblad}(1976)}]{Lindblad1976}%
  \BibitemOpen
  \bibfield  {author} {\bibinfo {author} {\bibfnamefont {G.}~\bibnamefont
  {Lindblad}},\ }\bibfield  {title} {\bibinfo {title} {On the generators of
  quantum dynamical semigroups},\ }\href {https://doi.org/10.1007/bf01608499}
  {\bibfield  {journal} {\bibinfo  {journal} {Commun. Math. Phys.}\ }\textbf
  {\bibinfo {volume} {48}},\ \bibinfo {pages} {119} (\bibinfo {year}
  {1976})}\BibitemShut {NoStop}%
\bibitem [{\citenamefont {Gorini}\ \emph {et~al.}(1976)\citenamefont {Gorini},
  \citenamefont {Kossakowski},\ and\ \citenamefont {Sudarshan}}]{GKS1976}%
  \BibitemOpen
  \bibfield  {author} {\bibinfo {author} {\bibfnamefont {V.}~\bibnamefont
  {Gorini}}, \bibinfo {author} {\bibfnamefont {A.}~\bibnamefont
  {Kossakowski}},\ and\ \bibinfo {author} {\bibfnamefont {E.~C.~G.}\
  \bibnamefont {Sudarshan}},\ }\bibfield  {title} {\bibinfo {title} {Completely
  positive dynamical semigroups of n -level systems},\ }\href
  {https://doi.org/10.1063/1.522979} {\bibfield  {journal} {\bibinfo  {journal}
  {J. Math. Phys.}\ }\textbf {\bibinfo {volume} {17}},\ \bibinfo {pages} {821}
  (\bibinfo {year} {1976})}\BibitemShut {NoStop}%
\bibitem [{\citenamefont {Breuer}\ and\ \citenamefont
  {Petruccione}(2002)}]{BreuerPetruccione2002}%
  \BibitemOpen
  \bibfield  {author} {\bibinfo {author} {\bibfnamefont {H.-P.}\ \bibnamefont
  {Breuer}}\ and\ \bibinfo {author} {\bibfnamefont {F.}~\bibnamefont
  {Petruccione}},\ }\href@noop {} {\emph {\bibinfo {title} {The Theory of Open
  Quantum Systems}}}\ (\bibinfo  {publisher} {Oxford University Press},\
  \bibinfo {address} {Oxford},\ \bibinfo {year} {2002})\BibitemShut {NoStop}%
\bibitem [{\citenamefont {Daley}(2014)}]{Daley2014}%
  \BibitemOpen
  \bibfield  {author} {\bibinfo {author} {\bibfnamefont {A.~J.}\ \bibnamefont
  {Daley}},\ }\bibfield  {title} {\bibinfo {title} {Quantum trajectories and
  open many-body quantum systems},\ }\href
  {https://doi.org/10.1080/00018732.2014.933502} {\bibfield  {journal}
  {\bibinfo  {journal} {Adv. Phys.}\ }\textbf {\bibinfo {volume} {63}},\
  \bibinfo {pages} {77} (\bibinfo {year} {2014})}\BibitemShut {NoStop}%
\bibitem [{\citenamefont {Weimer}\ \emph {et~al.}(2021)\citenamefont {Weimer},
  \citenamefont {Kshetrimayum},\ and\ \citenamefont {Orús}}]{Weimer2021}%
  \BibitemOpen
  \bibfield  {author} {\bibinfo {author} {\bibfnamefont {H.}~\bibnamefont
  {Weimer}}, \bibinfo {author} {\bibfnamefont {A.}~\bibnamefont
  {Kshetrimayum}},\ and\ \bibinfo {author} {\bibfnamefont {R.}~\bibnamefont
  {Orús}},\ }\bibfield  {title} {\bibinfo {title} {Simulation methods for open
  quantum many-body systems},\ }\href
  {https://doi.org/10.1103/revmodphys.93.015008} {\bibfield  {journal}
  {\bibinfo  {journal} {Rev. Mod. Phys.}\ }\textbf {\bibinfo {volume} {93}},\
  \bibinfo {pages} {015008} (\bibinfo {year} {2021})}\BibitemShut {NoStop}%
\bibitem [{\citenamefont {Fazio}\ \emph {et~al.}(2025)\citenamefont {Fazio},
  \citenamefont {Keeling}, \citenamefont {Mazza},\ and\ \citenamefont
  {Schirò}}]{Fazio2025}%
  \BibitemOpen
  \bibfield  {author} {\bibinfo {author} {\bibfnamefont {R.}~\bibnamefont
  {Fazio}}, \bibinfo {author} {\bibfnamefont {J.}~\bibnamefont {Keeling}},
  \bibinfo {author} {\bibfnamefont {L.}~\bibnamefont {Mazza}},\ and\ \bibinfo
  {author} {\bibfnamefont {M.}~\bibnamefont {Schirò}},\ }\bibfield  {title}
  {\bibinfo {title} {Many-body open quantum systems},\ }\href
  {https://doi.org/10.21468/scipostphyslectnotes.99} {\bibfield  {journal}
  {\bibinfo  {journal} {SciPost Phys. Lect. Notes}\ ,\ \bibinfo {pages} {99}}
  (\bibinfo {year} {2025})}\BibitemShut {NoStop}%
\bibitem [{\citenamefont {Dalibard}\ \emph {et~al.}(1992)\citenamefont
  {Dalibard}, \citenamefont {Castin},\ and\ \citenamefont
  {Mølmer}}]{Dalibard1992}%
  \BibitemOpen
  \bibfield  {author} {\bibinfo {author} {\bibfnamefont {J.}~\bibnamefont
  {Dalibard}}, \bibinfo {author} {\bibfnamefont {Y.}~\bibnamefont {Castin}},\
  and\ \bibinfo {author} {\bibfnamefont {K.}~\bibnamefont {Mølmer}},\
  }\bibfield  {title} {\bibinfo {title} {Wave-function approach to dissipative
  processes in quantum optics},\ }\href
  {https://doi.org/10.1103/physrevlett.68.580} {\bibfield  {journal} {\bibinfo
  {journal} {Phys. Rev. Lett.}\ }\textbf {\bibinfo {volume} {68}},\ \bibinfo
  {pages} {580} (\bibinfo {year} {1992})}\BibitemShut {NoStop}%
\bibitem [{\citenamefont {Plenio}\ and\ \citenamefont
  {Knight}(1998)}]{Plenio1998}%
  \BibitemOpen
  \bibfield  {author} {\bibinfo {author} {\bibfnamefont {M.~B.}\ \bibnamefont
  {Plenio}}\ and\ \bibinfo {author} {\bibfnamefont {P.~L.}\ \bibnamefont
  {Knight}},\ }\bibfield  {title} {\bibinfo {title} {The quantum-jump approach
  to dissipative dynamics in quantum optics},\ }\href
  {https://doi.org/10.1103/revmodphys.70.101} {\bibfield  {journal} {\bibinfo
  {journal} {Rev. Mod. Phys.}\ }\textbf {\bibinfo {volume} {70}},\ \bibinfo
  {pages} {101} (\bibinfo {year} {1998})}\BibitemShut {NoStop}%
\bibitem [{\citenamefont {Verstraete}\ \emph {et~al.}(2004)\citenamefont
  {Verstraete}, \citenamefont {García-Ripoll},\ and\ \citenamefont
  {Cirac}}]{Verstraete2004}%
  \BibitemOpen
  \bibfield  {author} {\bibinfo {author} {\bibfnamefont {F.}~\bibnamefont
  {Verstraete}}, \bibinfo {author} {\bibfnamefont {J.~J.}\ \bibnamefont
  {García-Ripoll}},\ and\ \bibinfo {author} {\bibfnamefont {J.~I.}\
  \bibnamefont {Cirac}},\ }\bibfield  {title} {\bibinfo {title} {Matrix product
  density operators: Simulation of finite-temperature and dissipative
  systems},\ }\href {https://doi.org/10.1103/PhysRevLett.93.207204} {\bibfield
  {journal} {\bibinfo  {journal} {Phys. Rev. Lett.}\ }\textbf {\bibinfo
  {volume} {93}},\ \bibinfo {pages} {207204} (\bibinfo {year}
  {2004})}\BibitemShut {NoStop}%
\bibitem [{\citenamefont {Zwolak}\ and\ \citenamefont
  {Vidal}(2004)}]{Zwolak2004}%
  \BibitemOpen
  \bibfield  {author} {\bibinfo {author} {\bibfnamefont {M.}~\bibnamefont
  {Zwolak}}\ and\ \bibinfo {author} {\bibfnamefont {G.}~\bibnamefont {Vidal}},\
  }\bibfield  {title} {\bibinfo {title} {Mixed-state dynamics in
  one-dimensional quantum lattice systems: A time-dependent superoperator
  renormalization algorithm},\ }\href
  {https://doi.org/10.1103/PhysRevLett.93.207205} {\bibfield  {journal}
  {\bibinfo  {journal} {Phys. Rev. Lett.}\ }\textbf {\bibinfo {volume} {93}},\
  \bibinfo {pages} {207205} (\bibinfo {year} {2004})}\BibitemShut {NoStop}%
\bibitem [{\citenamefont {Marché}\ \emph {et~al.}(2024)\citenamefont
  {Marché}, \citenamefont {Yoshida}, \citenamefont {Nardin}, \citenamefont
  {Katsura},\ and\ \citenamefont {Mazza}}]{Marche2024}%
  \BibitemOpen
  \bibfield  {author} {\bibinfo {author} {\bibfnamefont {A.}~\bibnamefont
  {Marché}}, \bibinfo {author} {\bibfnamefont {H.}~\bibnamefont {Yoshida}},
  \bibinfo {author} {\bibfnamefont {A.}~\bibnamefont {Nardin}}, \bibinfo
  {author} {\bibfnamefont {H.}~\bibnamefont {Katsura}},\ and\ \bibinfo {author}
  {\bibfnamefont {L.}~\bibnamefont {Mazza}},\ }\bibfield  {title} {\bibinfo
  {title} {Universality and two-body losses: Lessons from the effective
  non-{Hermitian} dynamics of two particles},\ }\href
  {https://doi.org/10.1103/PhysRevA.110.033321} {\bibfield  {journal} {\bibinfo
   {journal} {Phys. Rev. A}\ }\textbf {\bibinfo {volume} {110}},\ \bibinfo
  {pages} {033321} (\bibinfo {year} {2024})},\ \Eprint
  {https://arxiv.org/abs/2405.04789} {arXiv:2405.04789} \BibitemShut {NoStop}%
\bibitem [{\citenamefont {Nakagawa}\ \emph {et~al.}(2021)\citenamefont
  {Nakagawa}, \citenamefont {Kawakami},\ and\ \citenamefont
  {Ueda}}]{Nakagawa2021}%
  \BibitemOpen
  \bibfield  {author} {\bibinfo {author} {\bibfnamefont {M.}~\bibnamefont
  {Nakagawa}}, \bibinfo {author} {\bibfnamefont {N.}~\bibnamefont {Kawakami}},\
  and\ \bibinfo {author} {\bibfnamefont {M.}~\bibnamefont {Ueda}},\ }\bibfield
  {title} {\bibinfo {title} {Exact {Liouvillian} spectrum of a one-dimensional
  dissipative {Hubbard} model},\ }\href
  {https://doi.org/10.1103/physrevlett.126.110404} {\bibfield  {journal}
  {\bibinfo  {journal} {Phys. Rev. Lett.}\ }\textbf {\bibinfo {volume} {126}},\
  \bibinfo {pages} {110404} (\bibinfo {year} {2021})}\BibitemShut {NoStop}%
\bibitem [{\citenamefont {Yamamoto}\ \emph {et~al.}(2022)\citenamefont
  {Yamamoto}, \citenamefont {Nakagawa}, \citenamefont {Tezuka}, \citenamefont
  {Ueda},\ and\ \citenamefont {Kawakami}}]{Yamamoto2022}%
  \BibitemOpen
  \bibfield  {author} {\bibinfo {author} {\bibfnamefont {K.}~\bibnamefont
  {Yamamoto}}, \bibinfo {author} {\bibfnamefont {M.}~\bibnamefont {Nakagawa}},
  \bibinfo {author} {\bibfnamefont {M.}~\bibnamefont {Tezuka}}, \bibinfo
  {author} {\bibfnamefont {M.}~\bibnamefont {Ueda}},\ and\ \bibinfo {author}
  {\bibfnamefont {N.}~\bibnamefont {Kawakami}},\ }\bibfield  {title} {\bibinfo
  {title} {Universal properties of dissipative {Tomonaga}-{Luttinger} liquids:
  Case study of a non-{Hermitian} {XXZ} spin chain},\ }\href
  {https://doi.org/10.1103/physrevb.105.205125} {\bibfield  {journal} {\bibinfo
   {journal} {Phys. Rev. B}\ }\textbf {\bibinfo {volume} {105}},\ \bibinfo
  {pages} {205125} (\bibinfo {year} {2022})}\BibitemShut {NoStop}%
\bibitem [{\citenamefont {Rosso}\ \emph {et~al.}(2022)\citenamefont {Rosso},
  \citenamefont {Biella},\ and\ \citenamefont {Mazza}}]{Rosso2022}%
  \BibitemOpen
  \bibfield  {author} {\bibinfo {author} {\bibfnamefont {L.}~\bibnamefont
  {Rosso}}, \bibinfo {author} {\bibfnamefont {A.}~\bibnamefont {Biella}},\ and\
  \bibinfo {author} {\bibfnamefont {L.}~\bibnamefont {Mazza}},\ }\bibfield
  {title} {\bibinfo {title} {The one-dimensional {Bose} gas with strong
  two-body losses: the effect of the harmonic confinement},\ }\href
  {https://doi.org/10.21468/SciPostPhys.12.1.044} {\bibfield  {journal}
  {\bibinfo  {journal} {SciPost Phys.}\ }\textbf {\bibinfo {volume} {12}},\
  \bibinfo {pages} {044} (\bibinfo {year} {2022})},\ \Eprint
  {https://arxiv.org/abs/2106.08092} {arXiv:2106.08092} \BibitemShut {NoStop}%
\bibitem [{\citenamefont {Bouchoule}\ \emph {et~al.}(2020)\citenamefont
  {Bouchoule}, \citenamefont {Doyon},\ and\ \citenamefont
  {Dubail}}]{Bouchoule2020}%
  \BibitemOpen
  \bibfield  {author} {\bibinfo {author} {\bibfnamefont {I.}~\bibnamefont
  {Bouchoule}}, \bibinfo {author} {\bibfnamefont {B.}~\bibnamefont {Doyon}},\
  and\ \bibinfo {author} {\bibfnamefont {J.}~\bibnamefont {Dubail}},\
  }\bibfield  {title} {\bibinfo {title} {The effect of atom losses on the
  distribution of rapidities in the one-dimensional {Bose} gas},\ }\href
  {https://doi.org/10.21468/SciPostPhys.9.4.044} {\bibfield  {journal}
  {\bibinfo  {journal} {SciPost Phys.}\ }\textbf {\bibinfo {volume} {9}},\
  \bibinfo {pages} {044} (\bibinfo {year} {2020})},\ \Eprint
  {https://arxiv.org/abs/2006.03583} {arXiv:2006.03583} \BibitemShut {NoStop}%
\bibitem [{\citenamefont {Rossini}\ \emph {et~al.}(2021)\citenamefont
  {Rossini}, \citenamefont {Ghermaoui}, \citenamefont {Aguilera}, \citenamefont
  {Vatr{\'e}}, \citenamefont {Bouganne}, \citenamefont {Beugnon}, \citenamefont
  {Gerbier},\ and\ \citenamefont {Mazza}}]{Rossini2021}%
  \BibitemOpen
  \bibfield  {author} {\bibinfo {author} {\bibfnamefont {D.}~\bibnamefont
  {Rossini}}, \bibinfo {author} {\bibfnamefont {A.}~\bibnamefont {Ghermaoui}},
  \bibinfo {author} {\bibfnamefont {M.~B.}\ \bibnamefont {Aguilera}}, \bibinfo
  {author} {\bibfnamefont {R.}~\bibnamefont {Vatr{\'e}}}, \bibinfo {author}
  {\bibfnamefont {R.}~\bibnamefont {Bouganne}}, \bibinfo {author}
  {\bibfnamefont {J.}~\bibnamefont {Beugnon}}, \bibinfo {author} {\bibfnamefont
  {F.}~\bibnamefont {Gerbier}},\ and\ \bibinfo {author} {\bibfnamefont
  {L.}~\bibnamefont {Mazza}},\ }\bibfield  {title} {\bibinfo {title} {Strong
  correlations in lossy one-dimensional quantum gases: From the quantum {Z}eno
  effect to the generalized {G}ibbs ensemble},\ }\href
  {https://doi.org/10.1103/PhysRevA.103.L060201} {\bibfield  {journal}
  {\bibinfo  {journal} {Phys. Rev. A}\ }\textbf {\bibinfo {volume} {103}},\
  \bibinfo {pages} {L060201} (\bibinfo {year} {2021})}\BibitemShut {NoStop}%
\bibitem [{\citenamefont {Kamenev}(2011)}]{Kamenev_2011}%
  \BibitemOpen
  \bibfield  {author} {\bibinfo {author} {\bibfnamefont {A.}~\bibnamefont
  {Kamenev}},\ }\href@noop {} {\emph {\bibinfo {title} {Field Theory of
  Non-Equilibrium Systems}}}\ (\bibinfo  {publisher} {Cambridge University
  Press},\ \bibinfo {year} {2011})\BibitemShut {NoStop}%
\bibitem [{\citenamefont {Thompson}\ and\ \citenamefont
  {Kamenev}(2023)}]{Thompson2023}%
  \BibitemOpen
  \bibfield  {author} {\bibinfo {author} {\bibfnamefont {F.}~\bibnamefont
  {Thompson}}\ and\ \bibinfo {author} {\bibfnamefont {A.}~\bibnamefont
  {Kamenev}},\ }\bibfield  {title} {\bibinfo {title} {Field theory of many-body
  {Lindbladian} dynamics},\ }\href
  {https://doi.org/https://doi.org/10.1016/j.aop.2023.169385} {\bibfield
  {journal} {\bibinfo  {journal} {Ann. Phys.}\ }\textbf {\bibinfo {volume}
  {455}},\ \bibinfo {pages} {169385} (\bibinfo {year} {2023})}\BibitemShut
  {NoStop}%
\bibitem [{\citenamefont {Kakimoto}\ and\ \citenamefont
  {Uchino}(2025)}]{Kakimoto2025}%
  \BibitemOpen
  \bibfield  {author} {\bibinfo {author} {\bibfnamefont {K.}~\bibnamefont
  {Kakimoto}}\ and\ \bibinfo {author} {\bibfnamefont {S.}~\bibnamefont
  {Uchino}},\ }\bibfield  {title} {\bibinfo {title} {Quantum point contact with
  local two-body loss},\ }\href {https://doi.org/10.1103/xfmf-4s1l} {\bibfield
  {journal} {\bibinfo  {journal} {Phys. Rev. Res.}\ }\textbf {\bibinfo {volume}
  {7}},\ \bibinfo {pages} {043220} (\bibinfo {year} {2025})}\BibitemShut
  {NoStop}%
\bibitem [{\citenamefont {Huang}\ \emph
  {et~al.}(2023{\natexlab{b}})\citenamefont {Huang}, \citenamefont
  {Giamarchi},\ and\ \citenamefont {Cazalilla}}]{Huang2023}%
  \BibitemOpen
  \bibfield  {author} {\bibinfo {author} {\bibfnamefont {C.-H.}\ \bibnamefont
  {Huang}}, \bibinfo {author} {\bibfnamefont {T.}~\bibnamefont {Giamarchi}},\
  and\ \bibinfo {author} {\bibfnamefont {M.~A.}\ \bibnamefont {Cazalilla}},\
  }\bibfield  {title} {\bibinfo {title} {{Modeling particle loss in open
  systems using Keldysh path integral and second order cumulant expansion}},\
  }\href {https://doi.org/10.1103/PhysRevResearch.5.043192} {\bibfield
  {journal} {\bibinfo  {journal} {Phys. Rev. Res.}\ }\textbf {\bibinfo {volume}
  {5}},\ \bibinfo {pages} {043192} (\bibinfo {year}
  {2023}{\natexlab{b}})}\BibitemShut {NoStop}%
\bibitem [{\citenamefont {Gerbino}\ \emph {et~al.}(2025)\citenamefont
  {Gerbino}, \citenamefont {Lesanovsky},\ and\ \citenamefont
  {Perfetto}}]{Gerbino2025}%
  \BibitemOpen
  \bibfield  {author} {\bibinfo {author} {\bibfnamefont {F.}~\bibnamefont
  {Gerbino}}, \bibinfo {author} {\bibfnamefont {I.}~\bibnamefont
  {Lesanovsky}},\ and\ \bibinfo {author} {\bibfnamefont {G.}~\bibnamefont
  {Perfetto}},\ }\bibfield  {title} {\bibinfo {title} {{Kinetics of quantum
  reaction-diffusion systems}},\ }\href
  {https://doi.org/10.21468/SciPostPhysCore.8.1.014} {\bibfield  {journal}
  {\bibinfo  {journal} {SciPost Phys. Core}\ }\textbf {\bibinfo {volume} {8}},\
  \bibinfo {pages} {014} (\bibinfo {year} {2025})}\BibitemShut {NoStop}%
\bibitem [{\citenamefont {Stefanini}\ \emph {et~al.}(2025)\citenamefont
  {Stefanini}, \citenamefont {Qu}, \citenamefont {Esslinger}, \citenamefont
  {Gopalakrishnan}, \citenamefont {Demler},\ and\ \citenamefont
  {Marino}}]{stefanini_dissipative_2024}%
  \BibitemOpen
  \bibfield  {author} {\bibinfo {author} {\bibfnamefont {M.}~\bibnamefont
  {Stefanini}}, \bibinfo {author} {\bibfnamefont {Y.-F.}\ \bibnamefont {Qu}},
  \bibinfo {author} {\bibfnamefont {T.}~\bibnamefont {Esslinger}}, \bibinfo
  {author} {\bibfnamefont {S.}~\bibnamefont {Gopalakrishnan}}, \bibinfo
  {author} {\bibfnamefont {E.}~\bibnamefont {Demler}},\ and\ \bibinfo {author}
  {\bibfnamefont {J.}~\bibnamefont {Marino}},\ }\bibfield  {title} {\bibinfo
  {title} {Dissipative realization of {Kondo} models},\ }\href
  {https://doi.org/10.1038/s42005-025-02141-x} {\bibfield  {journal} {\bibinfo
  {journal} {Commun. Phys.}\ }\textbf {\bibinfo {volume} {8}},\ \bibinfo
  {pages} {212} (\bibinfo {year} {2025})}\BibitemShut {NoStop}%
\bibitem [{\citenamefont {Qu}\ \emph {et~al.}(2025)\citenamefont {Qu},
  \citenamefont {Stefanini}, \citenamefont {Shi}, \citenamefont {Esslinger},
  \citenamefont {Gopalakrishnan}, \citenamefont {Marino},\ and\ \citenamefont
  {Demler}}]{qu_variational_2024}%
  \BibitemOpen
  \bibfield  {author} {\bibinfo {author} {\bibfnamefont {Y.-F.}\ \bibnamefont
  {Qu}}, \bibinfo {author} {\bibfnamefont {M.}~\bibnamefont {Stefanini}},
  \bibinfo {author} {\bibfnamefont {T.}~\bibnamefont {Shi}}, \bibinfo {author}
  {\bibfnamefont {T.}~\bibnamefont {Esslinger}}, \bibinfo {author}
  {\bibfnamefont {S.}~\bibnamefont {Gopalakrishnan}}, \bibinfo {author}
  {\bibfnamefont {J.}~\bibnamefont {Marino}},\ and\ \bibinfo {author}
  {\bibfnamefont {E.}~\bibnamefont {Demler}},\ }\bibfield  {title} {\bibinfo
  {title} {Variational approach to the dynamics of dissipative quantum impurity
  models},\ }\href {https://doi.org/10.1103/PhysRevB.111.155113} {\bibfield
  {journal} {\bibinfo  {journal} {Phys. Rev. B}\ }\textbf {\bibinfo {volume}
  {111}},\ \bibinfo {pages} {155113} (\bibinfo {year} {2025})}\BibitemShut
  {NoStop}%
\bibitem [{\citenamefont {Vanhoecke}\ \emph {et~al.}(2026)\citenamefont
  {Vanhoecke}, \citenamefont {Tsuji},\ and\ \citenamefont
  {Schirò}}]{Vanhoecke2026}%
  \BibitemOpen
  \bibfield  {author} {\bibinfo {author} {\bibfnamefont {M.}~\bibnamefont
  {Vanhoecke}}, \bibinfo {author} {\bibfnamefont {N.}~\bibnamefont {Tsuji}},\
  and\ \bibinfo {author} {\bibfnamefont {M.}~\bibnamefont {Schirò}},\
  }\bibfield  {title} {\bibinfo {title} {Dissipative {Kondo} physics in the
  {Anderson} impurity model with two-body losses},\ }\href
  {https://doi.org/10.1103/hjqj-7dxz} {\bibfield  {journal} {\bibinfo
  {journal} {Phys. Rev. B}\ }\textbf {\bibinfo {volume} {114}},\ \bibinfo
  {pages} {115110} (\bibinfo {year} {2026})}\BibitemShut {NoStop}%
\bibitem [{\citenamefont {Sonner}\ \emph {et~al.}(2025)\citenamefont {Sonner},
  \citenamefont {Link},\ and\ \citenamefont {Abanin}}]{sonner_semigroup_2025}%
  \BibitemOpen
  \bibfield  {author} {\bibinfo {author} {\bibfnamefont {M.}~\bibnamefont
  {Sonner}}, \bibinfo {author} {\bibfnamefont {V.}~\bibnamefont {Link}},\ and\
  \bibinfo {author} {\bibfnamefont {D.~A.}\ \bibnamefont {Abanin}},\ }\bibfield
   {title} {\bibinfo {title} {Semigroup influence matrices for nonequilibrium
  quantum impurity models},\ }\href {https://doi.org/10.1103/5gfn-l7w7}
  {\bibfield  {journal} {\bibinfo  {journal} {Phys. Rev. Lett.}\ }\textbf
  {\bibinfo {volume} {135}},\ \bibinfo {pages} {170402} (\bibinfo {year}
  {2025})}\BibitemShut {NoStop}%
\bibitem [{\citenamefont {Kadanoff}\ and\ \citenamefont
  {Baym}(1962)}]{Kadanoff1962Book}%
  \BibitemOpen
  \bibfield  {author} {\bibinfo {author} {\bibfnamefont {L.}~\bibnamefont
  {Kadanoff}}\ and\ \bibinfo {author} {\bibfnamefont {G.}~\bibnamefont
  {Baym}},\ }\href@noop {} {\emph {\bibinfo {title} {Quantum Statistical
  Mechanics}}}\ (\bibinfo  {publisher} {W. A. Benjamin, Inc.},\ \bibinfo
  {address} {New York, USA},\ \bibinfo {year} {1962})\BibitemShut {NoStop}%
\bibitem [{\citenamefont {Baym}\ and\ \citenamefont
  {Kadanoff}(1961)}]{Baym1961}%
  \BibitemOpen
  \bibfield  {author} {\bibinfo {author} {\bibfnamefont {G.}~\bibnamefont
  {Baym}}\ and\ \bibinfo {author} {\bibfnamefont {L.~P.}\ \bibnamefont
  {Kadanoff}},\ }\bibfield  {title} {\bibinfo {title} {{Conservation Laws and
  Correlation Functions}},\ }\href {https://doi.org/10.1103/PhysRev.124.287}
  {\bibfield  {journal} {\bibinfo  {journal} {Phys. Rev.}\ }\textbf {\bibinfo
  {volume} {124}},\ \bibinfo {pages} {287} (\bibinfo {year}
  {1961})}\BibitemShut {NoStop}%
\bibitem [{\citenamefont {Keldysh}(1965)}]{Keldysh1965}%
  \BibitemOpen
  \bibfield  {author} {\bibinfo {author} {\bibfnamefont {L.~V.}\ \bibnamefont
  {Keldysh}},\ }\bibfield  {title} {\bibinfo {title} {{Diagram technique for
  nonequilibrium processes}},\ }\href@noop {} {\bibfield  {journal} {\bibinfo
  {journal} {Sov. Phys. JETP}\ }\textbf {\bibinfo {volume} {20}},\ \bibinfo
  {pages} {1018} (\bibinfo {year} {1965})},\ \bibinfo {note} {russian original:
  Zh. Eksp. Teor. Fiz. 47, 1515 (1964)}\BibitemShut {NoStop}%
\bibitem [{\citenamefont {Danielewicz}(1984)}]{Danielewicz1984}%
  \BibitemOpen
  \bibfield  {author} {\bibinfo {author} {\bibfnamefont {P.}~\bibnamefont
  {Danielewicz}},\ }\bibfield  {title} {\bibinfo {title} {{Quantum theory of
  nonequilibrium processes, I}},\ }\href
  {https://doi.org/10.1016/0003-4916(84)90092-7} {\bibfield  {journal}
  {\bibinfo  {journal} {Ann. Phys.}\ }\textbf {\bibinfo {volume} {152}},\
  \bibinfo {pages} {239} (\bibinfo {year} {1984})}\BibitemShut {NoStop}%
\bibitem [{\citenamefont {Stefanucci}\ and\ \citenamefont {van
  Leeuwen}(2013)}]{SvL2013}%
  \BibitemOpen
  \bibfield  {author} {\bibinfo {author} {\bibfnamefont {G.}~\bibnamefont
  {Stefanucci}}\ and\ \bibinfo {author} {\bibfnamefont {R.}~\bibnamefont {van
  Leeuwen}},\ }\href@noop {} {\emph {\bibinfo {title} {Nonequilibrium Many-Body
  Theory of Quantum Systems}}}\ (\bibinfo  {publisher} {Cambridge University
  Press},\ \bibinfo {address} {Cambridge, UK},\ \bibinfo {year}
  {2013})\BibitemShut {NoStop}%
\bibitem [{\citenamefont {Balzer}\ and\ \citenamefont
  {Bonitz}(2013)}]{BalzerBook}%
  \BibitemOpen
  \bibfield  {author} {\bibinfo {author} {\bibfnamefont {K.}~\bibnamefont
  {Balzer}}\ and\ \bibinfo {author} {\bibfnamefont {M.}~\bibnamefont
  {Bonitz}},\ }\href@noop {} {\emph {\bibinfo {title} {Nonequilibrium {Green}'s
  Functions Approach to Inhomogeneous Systems}}}\ (\bibinfo  {publisher}
  {Springer},\ \bibinfo {address} {Heidelberg, Germany},\ \bibinfo {year}
  {2013})\BibitemShut {NoStop}%
\bibitem [{\citenamefont {Hedin}(1965)}]{Hedin1965}%
  \BibitemOpen
  \bibfield  {author} {\bibinfo {author} {\bibfnamefont {L.}~\bibnamefont
  {Hedin}},\ }\bibfield  {title} {\bibinfo {title} {{New Method for Calculating
  the One-Particle {Green}'s Function with Application to the Electron-Gas
  Problem}},\ }\href {https://doi.org/10.1103/PhysRev.139.A796} {\bibfield
  {journal} {\bibinfo  {journal} {Phys. Rev.}\ }\textbf {\bibinfo {volume}
  {139}},\ \bibinfo {pages} {A796} (\bibinfo {year} {1965})}\BibitemShut
  {NoStop}%
\bibitem [{\citenamefont {Schl{\"u}nzen}\ \emph {et~al.}(2020)\citenamefont
  {Schl{\"u}nzen}, \citenamefont {Hermanns}, \citenamefont {Scharnke},\ and\
  \citenamefont {Bonitz}}]{Schlunzen2020}%
  \BibitemOpen
  \bibfield  {author} {\bibinfo {author} {\bibfnamefont {N.}~\bibnamefont
  {Schl{\"u}nzen}}, \bibinfo {author} {\bibfnamefont {S.}~\bibnamefont
  {Hermanns}}, \bibinfo {author} {\bibfnamefont {M.}~\bibnamefont {Scharnke}},\
  and\ \bibinfo {author} {\bibfnamefont {M.}~\bibnamefont {Bonitz}},\
  }\bibfield  {title} {\bibinfo {title} {Ultrafast dynamics of strongly
  correlated fermions---nonequilibrium {Green} functions and selfenergy
  approximations},\ }\href {https://doi.org/10.1088/1361-648X/ab2d32}
  {\bibfield  {journal} {\bibinfo  {journal} {J. Phys.: Condens. Matter}\
  }\textbf {\bibinfo {volume} {32}},\ \bibinfo {pages} {103001} (\bibinfo
  {year} {2020})}\BibitemShut {NoStop}%
\bibitem [{\citenamefont {Lipavsk\'y}\ \emph {et~al.}(1986)\citenamefont
  {Lipavsk\'y}, \citenamefont {\ifmmode \check{S}\else
  \v{S}\fi{}pi\ifmmode~\check{c}\else \v{c}\fi{}ka},\ and\ \citenamefont
  {Velick\'y}}]{GKBA_original}%
  \BibitemOpen
  \bibfield  {author} {\bibinfo {author} {\bibfnamefont {P.}~\bibnamefont
  {Lipavsk\'y}}, \bibinfo {author} {\bibfnamefont {V.}~\bibnamefont {\ifmmode
  \check{S}\else \v{S}\fi{}pi\ifmmode~\check{c}\else \v{c}\fi{}ka}},\ and\
  \bibinfo {author} {\bibfnamefont {B.}~\bibnamefont {Velick\'y}},\ }\bibfield
  {title} {\bibinfo {title} {{Generalized {Kadanoff}-{Baym} ansatz for deriving
  quantum transport equations}},\ }\href
  {https://doi.org/10.1103/PhysRevB.34.6933} {\bibfield  {journal} {\bibinfo
  {journal} {Phys. Rev. B}\ }\textbf {\bibinfo {volume} {34}},\ \bibinfo
  {pages} {6933} (\bibinfo {year} {1986})}\BibitemShut {NoStop}%
\bibitem [{\citenamefont {Hermanns}\ \emph {et~al.}(2014)\citenamefont
  {Hermanns}, \citenamefont {Schl\"unzen},\ and\ \citenamefont {Bonitz}}]{TGW}%
  \BibitemOpen
  \bibfield  {author} {\bibinfo {author} {\bibfnamefont {S.}~\bibnamefont
  {Hermanns}}, \bibinfo {author} {\bibfnamefont {N.}~\bibnamefont
  {Schl\"unzen}},\ and\ \bibinfo {author} {\bibfnamefont {M.}~\bibnamefont
  {Bonitz}},\ }\bibfield  {title} {\bibinfo {title} {Hubbard nanoclusters far
  from equilibrium},\ }\href {https://doi.org/10.1103/PhysRevB.90.125111}
  {\bibfield  {journal} {\bibinfo  {journal} {Phys. Rev. B}\ }\textbf {\bibinfo
  {volume} {90}},\ \bibinfo {pages} {125111} (\bibinfo {year}
  {2014})}\BibitemShut {NoStop}%
\bibitem [{\citenamefont {Latini}\ \emph {et~al.}(2014)\citenamefont {Latini},
  \citenamefont {Perfetto}, \citenamefont {Uimonen}, \citenamefont {van
  Leeuwen},\ and\ \citenamefont {Stefanucci}}]{latini_charge_2014}%
  \BibitemOpen
  \bibfield  {author} {\bibinfo {author} {\bibfnamefont {S.}~\bibnamefont
  {Latini}}, \bibinfo {author} {\bibfnamefont {E.}~\bibnamefont {Perfetto}},
  \bibinfo {author} {\bibfnamefont {A.-M.}\ \bibnamefont {Uimonen}}, \bibinfo
  {author} {\bibfnamefont {R.}~\bibnamefont {van Leeuwen}},\ and\ \bibinfo
  {author} {\bibfnamefont {G.}~\bibnamefont {Stefanucci}},\ }\bibfield  {title}
  {\bibinfo {title} {Charge dynamics in molecular junctions: Nonequilibrium
  {Green}'s function approach made fast},\ }\href
  {https://doi.org/10.1103/PhysRevB.89.075306} {\bibfield  {journal} {\bibinfo
  {journal} {Phys. Rev. B}\ }\textbf {\bibinfo {volume} {89}},\ \bibinfo
  {pages} {075306} (\bibinfo {year} {2014})}\BibitemShut {NoStop}%
\bibitem [{\citenamefont {Schl\"unzen}\ \emph {et~al.}(2020)\citenamefont
  {Schl\"unzen}, \citenamefont {Joost},\ and\ \citenamefont {Bonitz}}]{G1_G2}%
  \BibitemOpen
  \bibfield  {author} {\bibinfo {author} {\bibfnamefont {N.}~\bibnamefont
  {Schl\"unzen}}, \bibinfo {author} {\bibfnamefont {J.-P.}\ \bibnamefont
  {Joost}},\ and\ \bibinfo {author} {\bibfnamefont {M.}~\bibnamefont
  {Bonitz}},\ }\bibfield  {title} {\bibinfo {title} {{Achieving the Scaling
  Limit for Nonequilibrium {Green} Functions Simulations}},\ }\href
  {https://doi.org/10.1103/PhysRevLett.124.076601} {\bibfield  {journal}
  {\bibinfo  {journal} {Phys. Rev. Lett.}\ }\textbf {\bibinfo {volume} {124}},\
  \bibinfo {pages} {076601} (\bibinfo {year} {2020})}\BibitemShut {NoStop}%
\bibitem [{\citenamefont {Joost}\ \emph {et~al.}(2020)\citenamefont {Joost},
  \citenamefont {Schlünzen},\ and\ \citenamefont {Bonitz}}]{Joost2020}%
  \BibitemOpen
  \bibfield  {author} {\bibinfo {author} {\bibfnamefont {J.-P.}\ \bibnamefont
  {Joost}}, \bibinfo {author} {\bibfnamefont {N.}~\bibnamefont {Schlünzen}},\
  and\ \bibinfo {author} {\bibfnamefont {M.}~\bibnamefont {Bonitz}},\
  }\bibfield  {title} {\bibinfo {title} {{G1-{G2} scheme: Dramatic acceleration
  of nonequilibrium {Green} functions simulations within the Hartree-Fock
  generalized {Kadanoff}-{Baym} ansatz}},\ }\href
  {https://doi.org/10.1103/PhysRevB.101.245101} {\bibfield  {journal} {\bibinfo
   {journal} {Phys. Rev. B}\ }\textbf {\bibinfo {volume} {101}},\ \bibinfo
  {pages} {245101} (\bibinfo {year} {2020})}\BibitemShut {NoStop}%
\bibitem [{\citenamefont {Joost}\ \emph {et~al.}(2022)\citenamefont {Joost},
  \citenamefont {Schl\"unzen}, \citenamefont {Ohldag}, \citenamefont {Bonitz},
  \citenamefont {Lackner},\ and\ \citenamefont
  {B\v{r}ezinov\'a}}]{Joost2022DSL}%
  \BibitemOpen
  \bibfield  {author} {\bibinfo {author} {\bibfnamefont {J.-P.}\ \bibnamefont
  {Joost}}, \bibinfo {author} {\bibfnamefont {N.}~\bibnamefont {Schl\"unzen}},
  \bibinfo {author} {\bibfnamefont {H.}~\bibnamefont {Ohldag}}, \bibinfo
  {author} {\bibfnamefont {M.}~\bibnamefont {Bonitz}}, \bibinfo {author}
  {\bibfnamefont {F.}~\bibnamefont {Lackner}},\ and\ \bibinfo {author}
  {\bibfnamefont {I.}~\bibnamefont {B\v{r}ezinov\'a}},\ }\bibfield  {title}
  {\bibinfo {title} {Dynamically screened ladder approximation: Simultaneous
  treatment of strong electronic correlations and dynamical screening out of
  equilibrium},\ }\href {https://doi.org/10.1103/PhysRevB.105.165155}
  {\bibfield  {journal} {\bibinfo  {journal} {Phys. Rev. B}\ }\textbf {\bibinfo
  {volume} {105}},\ \bibinfo {pages} {165155} (\bibinfo {year}
  {2022})}\BibitemShut {NoStop}%
\bibitem [{\citenamefont {Pavlyukh}\ and\ \citenamefont
  {Tuovinen}(2026)}]{PavlyukhTuovinen2025}%
  \BibitemOpen
  \bibfield  {author} {\bibinfo {author} {\bibfnamefont {Y.}~\bibnamefont
  {Pavlyukh}}\ and\ \bibinfo {author} {\bibfnamefont {R.}~\bibnamefont
  {Tuovinen}},\ }\bibfield  {title} {\bibinfo {title} {Nonequilibrium transport
  through the {Hubbard} dimer},\ }\href
  {https://doi.org/10.1140/epjs/s11734-025-01768-9} {\bibfield  {journal}
  {\bibinfo  {journal} {Eur. Phys. J. Spec. Top.}\ }\textbf {\bibinfo {volume}
  {235}},\ \bibinfo {pages} {2761} (\bibinfo {year} {2026})}\BibitemShut
  {NoStop}%
\bibitem [{\citenamefont {Reeves}\ and\ \citenamefont
  {Vlcek}(2024)}]{Reeves2024}%
  \BibitemOpen
  \bibfield  {author} {\bibinfo {author} {\bibfnamefont {C.~C.}\ \bibnamefont
  {Reeves}}\ and\ \bibinfo {author} {\bibfnamefont {V.}~\bibnamefont {Vlcek}},\
  }\bibfield  {title} {\bibinfo {title} {Real-time {Dyson}-expansion scheme:
  Efficient inclusion of dynamical correlations in nonequilibrium spectral
  properties},\ }\href {https://doi.org/10.1103/PhysRevLett.133.226902}
  {\bibfield  {journal} {\bibinfo  {journal} {Phys. Rev. Lett.}\ }\textbf
  {\bibinfo {volume} {133}},\ \bibinfo {pages} {226902} (\bibinfo {year}
  {2024})}\BibitemShut {NoStop}%
\bibitem [{\citenamefont {Reeves}\ \emph {et~al.}(2025)\citenamefont {Reeves},
  \citenamefont {Kurniawan}, \citenamefont {Zhu}, \citenamefont {Jampana},
  \citenamefont {Brown}, \citenamefont {Yang}, \citenamefont {Ibrahim},\ and\
  \citenamefont {Vlcek}}]{Reeves_JCTC2025}%
  \BibitemOpen
  \bibfield  {author} {\bibinfo {author} {\bibfnamefont {C.~C.}\ \bibnamefont
  {Reeves}}, \bibinfo {author} {\bibfnamefont {M.}~\bibnamefont {Kurniawan}},
  \bibinfo {author} {\bibfnamefont {Y.}~\bibnamefont {Zhu}}, \bibinfo {author}
  {\bibfnamefont {N.}~\bibnamefont {Jampana}}, \bibinfo {author} {\bibfnamefont
  {J.}~\bibnamefont {Brown}}, \bibinfo {author} {\bibfnamefont
  {C.}~\bibnamefont {Yang}}, \bibinfo {author} {\bibfnamefont {K.~Z.}\
  \bibnamefont {Ibrahim}},\ and\ \bibinfo {author} {\bibfnamefont
  {V.}~\bibnamefont {Vlcek}},\ }\bibfield  {title} {\bibinfo {title} {A
  practical framework for simulating time-resolved spectroscopy based on a
  real-time {Dyson} expansion},\ }\bibfield  {journal} {\bibinfo  {journal} {J.
  Chem. Theory Comput.}\ }\href {https://doi.org/10.1021/acs.jctc.5c00696}
  {10.1021/acs.jctc.5c00696} (\bibinfo {year} {2025})\BibitemShut {NoStop}%
\bibitem [{\citenamefont {Blommel}\ \emph
  {et~al.}(2026{\natexlab{a}})\citenamefont {Blommel}, \citenamefont {Lambert},
  \citenamefont {Kurniawan}, \citenamefont {Canestraight},\ and\ \citenamefont
  {Vlcek}}]{Blommel2026RTDE}%
  \BibitemOpen
  \bibfield  {author} {\bibinfo {author} {\bibfnamefont {T.}~\bibnamefont
  {Blommel}}, \bibinfo {author} {\bibfnamefont {M.~R.}\ \bibnamefont
  {Lambert}}, \bibinfo {author} {\bibfnamefont {M.~A.}\ \bibnamefont
  {Kurniawan}}, \bibinfo {author} {\bibfnamefont {A.}~\bibnamefont
  {Canestraight}},\ and\ \bibinfo {author} {\bibfnamefont {V.}~\bibnamefont
  {Vlcek}},\ }\bibfield  {title} {\bibinfo {title} {{Influence of Markovianity
  and self-consistency on time-resolved spectral functions of driven quantum
  systems}},\ }\href {https://doi.org/10.1103/995y-1xsl} {\bibfield  {journal}
  {\bibinfo  {journal} {Phys. Rev. B}\ }\textbf {\bibinfo {volume} {113}},\
  \bibinfo {pages} {195140} (\bibinfo {year} {2026}{\natexlab{a}})}\BibitemShut
  {NoStop}%
\bibitem [{\citenamefont {Schroedter}\ \emph {et~al.}(2026)\citenamefont
  {Schroedter}, \citenamefont {Joost}, \citenamefont {Bonitz},\ and\
  \citenamefont {Vl{\v c}ek}}]{Schroedter2026RTDE}%
  \BibitemOpen
  \bibfield  {author} {\bibinfo {author} {\bibfnamefont {E.}~\bibnamefont
  {Schroedter}}, \bibinfo {author} {\bibfnamefont {J.-P.}\ \bibnamefont
  {Joost}}, \bibinfo {author} {\bibfnamefont {M.}~\bibnamefont {Bonitz}},\ and\
  \bibinfo {author} {\bibfnamefont {V.}~\bibnamefont {Vl{\v c}ek}},\
  }\href@noop {} {\bibinfo {title} {{Real-time {Dyson} expansion for the
  nonequilibrium $GW$ approximation: Correlated spectra and dependence on the
  reference propagator}}} (\bibinfo {year} {2026}),\ \Eprint
  {https://arxiv.org/abs/2609.08932} {arXiv:2609.08932} \BibitemShut {NoStop}%
\bibitem [{\citenamefont {Stefanucci}(2024)}]{Stefanucci2024}%
  \BibitemOpen
  \bibfield  {author} {\bibinfo {author} {\bibfnamefont {G.}~\bibnamefont
  {Stefanucci}},\ }\bibfield  {title} {\bibinfo {title} {Kadanoff-{Baym}
  equations for interacting systems with dissipative {Lindbladian} dynamics},\
  }\href {https://doi.org/10.1103/PhysRevLett.133.066901} {\bibfield  {journal}
  {\bibinfo  {journal} {Phys. Rev. Lett.}\ }\textbf {\bibinfo {volume} {133}},\
  \bibinfo {pages} {066901} (\bibinfo {year} {2024})}\BibitemShut {NoStop}%
\bibitem [{\citenamefont {Müller}\ and\ \citenamefont
  {Stace}(2017)}]{MullerStace2017}%
  \BibitemOpen
  \bibfield  {author} {\bibinfo {author} {\bibfnamefont {C.}~\bibnamefont
  {Müller}}\ and\ \bibinfo {author} {\bibfnamefont {T.~M.}\ \bibnamefont
  {Stace}},\ }\bibfield  {title} {\bibinfo {title} {{Deriving Lindblad master
  equations with Keldysh diagrams: Correlated gain and loss in higher order
  perturbation theory}},\ }\href {https://doi.org/10.1103/PhysRevA.95.013847}
  {\bibfield  {journal} {\bibinfo  {journal} {Phys. Rev. A}\ }\textbf {\bibinfo
  {volume} {95}},\ \bibinfo {pages} {013847} (\bibinfo {year}
  {2017})}\BibitemShut {NoStop}%
\bibitem [{\citenamefont {Blommel}\ \emph
  {et~al.}(2026{\natexlab{b}})\citenamefont {Blommel}, \citenamefont
  {Perfetto}, \citenamefont {Stefanucci},\ and\ \citenamefont
  {Vl\v{c}ek}}]{Blommel2026}%
  \BibitemOpen
  \bibfield  {author} {\bibinfo {author} {\bibfnamefont {T.}~\bibnamefont
  {Blommel}}, \bibinfo {author} {\bibfnamefont {E.}~\bibnamefont {Perfetto}},
  \bibinfo {author} {\bibfnamefont {G.}~\bibnamefont {Stefanucci}},\ and\
  \bibinfo {author} {\bibfnamefont {V.}~\bibnamefont {Vl\v{c}ek}},\ }\bibfield
  {title} {\bibinfo {title} {Many-body perturbation theory for driven
  dissipative quasiparticle flows and fluctuations},\ }\href
  {https://doi.org/10.1103/8k84-ntqz} {\bibfield  {journal} {\bibinfo
  {journal} {Phys. Rev. Lett.}\ }\textbf {\bibinfo {volume} {136}},\ \bibinfo
  {pages} {256403} (\bibinfo {year} {2026}{\natexlab{b}})}\BibitemShut
  {NoStop}%
\bibitem [{\citenamefont {Zhang}\ \emph {et~al.}(2026)\citenamefont {Zhang},
  \citenamefont {Hu}, \citenamefont {Perfetto},\ and\ \citenamefont
  {Stefanucci}}]{Zhang2026}%
  \BibitemOpen
  \bibfield  {author} {\bibinfo {author} {\bibfnamefont {Z.}~\bibnamefont
  {Zhang}}, \bibinfo {author} {\bibfnamefont {W.}~\bibnamefont {Hu}}, \bibinfo
  {author} {\bibfnamefont {E.}~\bibnamefont {Perfetto}},\ and\ \bibinfo
  {author} {\bibfnamefont {G.}~\bibnamefont {Stefanucci}},\ }\bibfield  {title}
  {\bibinfo {title} {{Non-{Hermitian} Bethe-Salpeter Equation for Open Systems:
  Emergence of Exceptional Points in Excitonic Spectra from First
  Principles}},\ }\href {https://doi.org/10.1103/4488-tqfp} {\bibfield
  {journal} {\bibinfo  {journal} {Phys. Rev. X}\ }\textbf {\bibinfo {volume}
  {16}},\ \bibinfo {pages} {031020} (\bibinfo {year} {2026})}\BibitemShut
  {NoStop}%
\bibitem [{\citenamefont {Shun-jin}\ and\ \citenamefont
  {Cassing}(1985)}]{WangCassing1985}%
  \BibitemOpen
  \bibfield  {author} {\bibinfo {author} {\bibfnamefont {W.}~\bibnamefont
  {Shun-jin}}\ and\ \bibinfo {author} {\bibfnamefont {W.}~\bibnamefont
  {Cassing}},\ }\bibfield  {title} {\bibinfo {title} {{Explicit treatment of
  N-body correlations within a density-matrix formalism}},\ }\href
  {https://doi.org/10.1016/0003-4916(85)90116-2} {\bibfield  {journal}
  {\bibinfo  {journal} {Ann. Phys.}\ }\textbf {\bibinfo {volume} {159}},\
  \bibinfo {pages} {328} (\bibinfo {year} {1985})}\BibitemShut {NoStop}%
\bibitem [{\citenamefont {Tohyama}(2020)}]{Tohyama2020}%
  \BibitemOpen
  \bibfield  {author} {\bibinfo {author} {\bibfnamefont {M.}~\bibnamefont
  {Tohyama}},\ }\bibfield  {title} {\bibinfo {title} {{Applications of
  Time-Dependent Density-Matrix Approach}},\ }\href
  {https://doi.org/10.3389/fphy.2020.00067} {\bibfield  {journal} {\bibinfo
  {journal} {Front. Phys.}\ }\textbf {\bibinfo {volume} {8}},\ \bibinfo {pages}
  {67} (\bibinfo {year} {2020})}\BibitemShut {NoStop}%
\bibitem [{\citenamefont {Kira}\ and\ \citenamefont
  {Koch}(2006)}]{Kira2006PQE}%
  \BibitemOpen
  \bibfield  {author} {\bibinfo {author} {\bibfnamefont {M.}~\bibnamefont
  {Kira}}\ and\ \bibinfo {author} {\bibfnamefont {S.}~\bibnamefont {Koch}},\
  }\bibfield  {title} {\bibinfo {title} {{Many-body correlations and excitonic
  effects in semiconductor spectroscopy}},\ }\href
  {https://doi.org/10.1016/j.pquantelec.2006.12.002} {\bibfield  {journal}
  {\bibinfo  {journal} {Prog. Quantum Electron.}\ }\textbf {\bibinfo {volume}
  {30}},\ \bibinfo {pages} {155} (\bibinfo {year} {2006})}\BibitemShut
  {NoStop}%
\bibitem [{\citenamefont {Kira}\ and\ \citenamefont
  {Koch}(2011)}]{KiraKoch2011}%
  \BibitemOpen
  \bibfield  {author} {\bibinfo {author} {\bibfnamefont {M.}~\bibnamefont
  {Kira}}\ and\ \bibinfo {author} {\bibfnamefont {S.~W.}\ \bibnamefont
  {Koch}},\ }\href {https://doi.org/10.1017/CBO9781139016926} {\emph {\bibinfo
  {title} {{Semiconductor Quantum Optics}}}}\ (\bibinfo  {publisher} {Cambridge
  University Press},\ \bibinfo {year} {2011})\BibitemShut {NoStop}%
\bibitem [{\citenamefont {Bonitz}(2016)}]{Bonitz2016}%
  \BibitemOpen
  \bibfield  {author} {\bibinfo {author} {\bibfnamefont {M.}~\bibnamefont
  {Bonitz}},\ }\href {https://doi.org/10.1007/978-3-319-24121-0} {\emph
  {\bibinfo {title} {Quantum Kinetic Theory}}},\ \bibinfo {edition} {2nd}\ ed.\
  (\bibinfo  {publisher} {Springer International Publishing},\ \bibinfo {year}
  {2016})\BibitemShut {NoStop}%
\bibitem [{\citenamefont {Kr{\"a}mer}\ and\ \citenamefont
  {Ritsch}(2015)}]{Kramer2015}%
  \BibitemOpen
  \bibfield  {author} {\bibinfo {author} {\bibfnamefont {S.}~\bibnamefont
  {Kr{\"a}mer}}\ and\ \bibinfo {author} {\bibfnamefont {H.}~\bibnamefont
  {Ritsch}},\ }\bibfield  {title} {\bibinfo {title} {Generalized mean-field
  approach to simulate the dynamics of large open spin ensembles with long
  range interactions},\ }\href {https://doi.org/10.1140/epjd/e2015-60266-5}
  {\bibfield  {journal} {\bibinfo  {journal} {Eur. Phys. J. D}\ }\textbf
  {\bibinfo {volume} {69}},\ \bibinfo {pages} {282} (\bibinfo {year}
  {2015})}\BibitemShut {NoStop}%
\bibitem [{\citenamefont {Plankensteiner}\ \emph {et~al.}(2022)\citenamefont
  {Plankensteiner}, \citenamefont {Hotter},\ and\ \citenamefont
  {Ritsch}}]{Plankensteiner2022}%
  \BibitemOpen
  \bibfield  {author} {\bibinfo {author} {\bibfnamefont {D.}~\bibnamefont
  {Plankensteiner}}, \bibinfo {author} {\bibfnamefont {C.}~\bibnamefont
  {Hotter}},\ and\ \bibinfo {author} {\bibfnamefont {H.}~\bibnamefont
  {Ritsch}},\ }\bibfield  {title} {\bibinfo {title} {{QuantumCumulants.jl: A
  Julia framework for generalized mean-field equations in open quantum
  systems}},\ }\href {https://doi.org/10.22331/q-2022-01-04-617} {\bibfield
  {journal} {\bibinfo  {journal} {Quantum}\ }\textbf {\bibinfo {volume} {6}},\
  \bibinfo {pages} {617} (\bibinfo {year} {2022})}\BibitemShut {NoStop}%
\bibitem [{\citenamefont {Lackner}\ \emph {et~al.}(2015)\citenamefont
  {Lackner}, \citenamefont {Březinová}, \citenamefont {Sato}, \citenamefont
  {Ishikawa},\ and\ \citenamefont {Burgdörfer}}]{Lackner2015}%
  \BibitemOpen
  \bibfield  {author} {\bibinfo {author} {\bibfnamefont {F.}~\bibnamefont
  {Lackner}}, \bibinfo {author} {\bibfnamefont {I.}~\bibnamefont
  {Březinová}}, \bibinfo {author} {\bibfnamefont {T.}~\bibnamefont {Sato}},
  \bibinfo {author} {\bibfnamefont {K.~L.}\ \bibnamefont {Ishikawa}},\ and\
  \bibinfo {author} {\bibfnamefont {J.}~\bibnamefont {Burgdörfer}},\
  }\bibfield  {title} {\bibinfo {title} {{Propagating two-particle reduced
  density matrices without wave functions}},\ }\href
  {https://doi.org/10.1103/PhysRevA.91.023412} {\bibfield  {journal} {\bibinfo
  {journal} {Phys. Rev. A}\ }\textbf {\bibinfo {volume} {91}},\ \bibinfo
  {pages} {023412} (\bibinfo {year} {2015})}\BibitemShut {NoStop}%
\bibitem [{\citenamefont {Lackner}\ \emph {et~al.}(2017)\citenamefont
  {Lackner}, \citenamefont {Březinová}, \citenamefont {Sato}, \citenamefont
  {Ishikawa},\ and\ \citenamefont {Burgdörfer}}]{Lackner2017}%
  \BibitemOpen
  \bibfield  {author} {\bibinfo {author} {\bibfnamefont {F.}~\bibnamefont
  {Lackner}}, \bibinfo {author} {\bibfnamefont {I.}~\bibnamefont
  {Březinová}}, \bibinfo {author} {\bibfnamefont {T.}~\bibnamefont {Sato}},
  \bibinfo {author} {\bibfnamefont {K.~L.}\ \bibnamefont {Ishikawa}},\ and\
  \bibinfo {author} {\bibfnamefont {J.}~\bibnamefont {Burgdörfer}},\
  }\bibfield  {title} {\bibinfo {title} {{High-harmonic spectra from
  time-dependent two-particle reduced-density-matrix theory}},\ }\href
  {https://doi.org/10.1103/PhysRevA.95.033414} {\bibfield  {journal} {\bibinfo
  {journal} {Phys. Rev. A}\ }\textbf {\bibinfo {volume} {95}},\ \bibinfo
  {pages} {033414} (\bibinfo {year} {2017})}\BibitemShut {NoStop}%
\bibitem [{\citenamefont {Donsa}\ \emph {et~al.}(2023)\citenamefont {Donsa},
  \citenamefont {Lackner}, \citenamefont {Burgdörfer}, \citenamefont {Bonitz},
  \citenamefont {Kloss}, \citenamefont {Rubio},\ and\ \citenamefont
  {Březinová}}]{Donsa2023}%
  \BibitemOpen
  \bibfield  {author} {\bibinfo {author} {\bibfnamefont {S.}~\bibnamefont
  {Donsa}}, \bibinfo {author} {\bibfnamefont {F.}~\bibnamefont {Lackner}},
  \bibinfo {author} {\bibfnamefont {J.}~\bibnamefont {Burgdörfer}}, \bibinfo
  {author} {\bibfnamefont {M.}~\bibnamefont {Bonitz}}, \bibinfo {author}
  {\bibfnamefont {B.}~\bibnamefont {Kloss}}, \bibinfo {author} {\bibfnamefont
  {A.}~\bibnamefont {Rubio}},\ and\ \bibinfo {author} {\bibfnamefont
  {I.}~\bibnamefont {Březinová}},\ }\bibfield  {title} {\bibinfo {title}
  {{Nonequilibrium correlation dynamics in the one-dimensional
  {Fermi}-{Hubbard} model: A testbed for the two-particle reduced density
  matrix theory}},\ }\href {https://doi.org/10.1103/PhysRevResearch.5.033022}
  {\bibfield  {journal} {\bibinfo  {journal} {Phys. Rev. Res.}\ }\textbf
  {\bibinfo {volume} {5}},\ \bibinfo {pages} {033022} (\bibinfo {year}
  {2023})}\BibitemShut {NoStop}%
\bibitem [{\citenamefont {Akbari}\ \emph {et~al.}(2012)\citenamefont {Akbari},
  \citenamefont {Hashemi}, \citenamefont {Rubio}, \citenamefont {Nieminen},\
  and\ \citenamefont {van Leeuwen}}]{Akbari2012}%
  \BibitemOpen
  \bibfield  {author} {\bibinfo {author} {\bibfnamefont {A.}~\bibnamefont
  {Akbari}}, \bibinfo {author} {\bibfnamefont {M.~J.}\ \bibnamefont {Hashemi}},
  \bibinfo {author} {\bibfnamefont {A.}~\bibnamefont {Rubio}}, \bibinfo
  {author} {\bibfnamefont {R.~M.}\ \bibnamefont {Nieminen}},\ and\ \bibinfo
  {author} {\bibfnamefont {R.}~\bibnamefont {van Leeuwen}},\ }\bibfield
  {title} {\bibinfo {title} {{Challenges in truncating the hierarchy of
  time-dependent reduced density matrices equations}},\ }\href
  {https://doi.org/10.1103/PhysRevB.85.235121} {\bibfield  {journal} {\bibinfo
  {journal} {Phys. Rev. B}\ }\textbf {\bibinfo {volume} {85}},\ \bibinfo
  {pages} {235121} (\bibinfo {year} {2012})}\BibitemShut {NoStop}%
\bibitem [{\citenamefont {Young}\ \emph {et~al.}(2018)\citenamefont {Young},
  \citenamefont {Boulier}, \citenamefont {Magnan}, \citenamefont {Goldschmidt},
  \citenamefont {Wilson}, \citenamefont {Rolston}, \citenamefont {Porto},\ and\
  \citenamefont {Gorshkov}}]{Young2018}%
  \BibitemOpen
  \bibfield  {author} {\bibinfo {author} {\bibfnamefont {J.~T.}\ \bibnamefont
  {Young}}, \bibinfo {author} {\bibfnamefont {T.}~\bibnamefont {Boulier}},
  \bibinfo {author} {\bibfnamefont {E.}~\bibnamefont {Magnan}}, \bibinfo
  {author} {\bibfnamefont {E.~A.}\ \bibnamefont {Goldschmidt}}, \bibinfo
  {author} {\bibfnamefont {R.~M.}\ \bibnamefont {Wilson}}, \bibinfo {author}
  {\bibfnamefont {S.~L.}\ \bibnamefont {Rolston}}, \bibinfo {author}
  {\bibfnamefont {J.~V.}\ \bibnamefont {Porto}},\ and\ \bibinfo {author}
  {\bibfnamefont {A.~V.}\ \bibnamefont {Gorshkov}},\ }\bibfield  {title}
  {\bibinfo {title} {Dissipation-induced dipole blockade and antiblockade in
  driven {R}ydberg systems},\ }\href
  {https://doi.org/10.1103/PhysRevA.97.023424} {\bibfield  {journal} {\bibinfo
  {journal} {Phys. Rev. A}\ }\textbf {\bibinfo {volume} {97}},\ \bibinfo
  {pages} {023424} (\bibinfo {year} {2018})}\BibitemShut {NoStop}%
\bibitem [{\citenamefont {S{\'a}nchez-Barquilla}\ \emph
  {et~al.}(2020)\citenamefont {S{\'a}nchez-Barquilla}, \citenamefont {Silva},\
  and\ \citenamefont {Feist}}]{SanchezBarquilla2020}%
  \BibitemOpen
  \bibfield  {author} {\bibinfo {author} {\bibfnamefont {M.}~\bibnamefont
  {S{\'a}nchez-Barquilla}}, \bibinfo {author} {\bibfnamefont {R.~E.~F.}\
  \bibnamefont {Silva}},\ and\ \bibinfo {author} {\bibfnamefont
  {J.}~\bibnamefont {Feist}},\ }\bibfield  {title} {\bibinfo {title} {Cumulant
  expansion for the treatment of light--matter interactions in arbitrary
  material structures},\ }\href {https://doi.org/10.1063/1.5138937} {\bibfield
  {journal} {\bibinfo  {journal} {J. Chem. Phys.}\ }\textbf {\bibinfo {volume}
  {152}},\ \bibinfo {pages} {034108} (\bibinfo {year} {2020})}\BibitemShut
  {NoStop}%
\bibitem [{\citenamefont {Fowler-Wright}\ \emph {et~al.}(2023)\citenamefont
  {Fowler-Wright}, \citenamefont {Arnard{\'o}ttir}, \citenamefont {Kirton},
  \citenamefont {Lovett},\ and\ \citenamefont {Keeling}}]{FowlerWright2023}%
  \BibitemOpen
  \bibfield  {author} {\bibinfo {author} {\bibfnamefont {P.}~\bibnamefont
  {Fowler-Wright}}, \bibinfo {author} {\bibfnamefont {K.~B.}\ \bibnamefont
  {Arnard{\'o}ttir}}, \bibinfo {author} {\bibfnamefont {P.}~\bibnamefont
  {Kirton}}, \bibinfo {author} {\bibfnamefont {B.~W.}\ \bibnamefont {Lovett}},\
  and\ \bibinfo {author} {\bibfnamefont {J.}~\bibnamefont {Keeling}},\
  }\bibfield  {title} {\bibinfo {title} {Determining the validity of cumulant
  expansions for central spin models},\ }\href
  {https://doi.org/10.1103/PhysRevResearch.5.033148} {\bibfield  {journal}
  {\bibinfo  {journal} {Phys. Rev. Res.}\ }\textbf {\bibinfo {volume} {5}},\
  \bibinfo {pages} {033148} (\bibinfo {year} {2023})}\BibitemShut {NoStop}%
\bibitem [{\citenamefont {Mazziotti}(2002)}]{Mazziotti2002}%
  \BibitemOpen
  \bibfield  {author} {\bibinfo {author} {\bibfnamefont {D.~A.}\ \bibnamefont
  {Mazziotti}},\ }\bibfield  {title} {\bibinfo {title} {{Purification of
  correlated reduced density matrices}},\ }\href
  {https://doi.org/10.1103/PhysRevE.65.026704} {\bibfield  {journal} {\bibinfo
  {journal} {Phys. Rev. E}\ }\textbf {\bibinfo {volume} {65}},\ \bibinfo
  {pages} {026704} (\bibinfo {year} {2002})}\BibitemShut {NoStop}%
\bibitem [{\citenamefont {Pescoller}\ \emph {et~al.}(2025)\citenamefont
  {Pescoller}, \citenamefont {Eder},\ and\ \citenamefont
  {B{\v{r}}ezinov{\'a}}}]{Pescoller2025}%
  \BibitemOpen
  \bibfield  {author} {\bibinfo {author} {\bibfnamefont {E.}~\bibnamefont
  {Pescoller}}, \bibinfo {author} {\bibfnamefont {M.}~\bibnamefont {Eder}},\
  and\ \bibinfo {author} {\bibfnamefont {I.}~\bibnamefont
  {B{\v{r}}ezinov{\'a}}},\ }\bibfield  {title} {\bibinfo {title} {Projective
  purification of correlated reduced density matrices},\ }\href
  {https://doi.org/10.1103/PhysRevResearch.7.013211} {\bibfield  {journal}
  {\bibinfo  {journal} {Phys. Rev. Res.}\ }\textbf {\bibinfo {volume} {7}},\
  \bibinfo {pages} {013211} (\bibinfo {year} {2025})},\ \Eprint
  {https://arxiv.org/abs/2412.13566} {arXiv:2412.13566} \BibitemShut {NoStop}%
\bibitem [{\citenamefont {Tohyama}\ and\ \citenamefont
  {Gong}(1989)}]{TohyamaGong1989}%
  \BibitemOpen
  \bibfield  {author} {\bibinfo {author} {\bibfnamefont {M.}~\bibnamefont
  {Tohyama}}\ and\ \bibinfo {author} {\bibfnamefont {M.}~\bibnamefont {Gong}},\
  }\bibfield  {title} {\bibinfo {title} {Small amplitude limit of the time
  dependent density matrix theory},\ }\href
  {https://doi.org/10.1007/BF01295456} {\bibfield  {journal} {\bibinfo
  {journal} {Z. Phys. A}\ }\textbf {\bibinfo {volume} {332}},\ \bibinfo {pages}
  {269} (\bibinfo {year} {1989})}\BibitemShut {NoStop}%
\bibitem [{\citenamefont {Schuck}\ and\ \citenamefont
  {Tohyama}(2016)}]{SchuckTohyama2016PRB}%
  \BibitemOpen
  \bibfield  {author} {\bibinfo {author} {\bibfnamefont {P.}~\bibnamefont
  {Schuck}}\ and\ \bibinfo {author} {\bibfnamefont {M.}~\bibnamefont
  {Tohyama}},\ }\bibfield  {title} {\bibinfo {title} {Progress in many-body
  theory with the equation of motion method: Time-dependent density matrix
  meets self-consistent {RPA} and applications to solvable models},\ }\href
  {https://doi.org/10.1103/PhysRevB.93.165117} {\bibfield  {journal} {\bibinfo
  {journal} {Phys. Rev. B}\ }\textbf {\bibinfo {volume} {93}},\ \bibinfo
  {pages} {165117} (\bibinfo {year} {2016})}\BibitemShut {NoStop}%
\bibitem [{\citenamefont {Kirton}\ and\ \citenamefont
  {Keeling}(2018)}]{Kirton2018}%
  \BibitemOpen
  \bibfield  {author} {\bibinfo {author} {\bibfnamefont {P.}~\bibnamefont
  {Kirton}}\ and\ \bibinfo {author} {\bibfnamefont {J.}~\bibnamefont
  {Keeling}},\ }\bibfield  {title} {\bibinfo {title} {{Superradiant and lasing
  states in driven-dissipative Dicke models}},\ }\href
  {https://doi.org/10.1088/1367-2630/aaa11d} {\bibfield  {journal} {\bibinfo
  {journal} {New J. Phys.}\ }\textbf {\bibinfo {volume} {20}},\ \bibinfo
  {pages} {015009} (\bibinfo {year} {2018})}\BibitemShut {NoStop}%
\bibitem [{\citenamefont {Zubarev}(1960)}]{Zubarev1960}%
  \BibitemOpen
  \bibfield  {author} {\bibinfo {author} {\bibfnamefont {D.~N.}\ \bibnamefont
  {Zubarev}},\ }\bibfield  {title} {\bibinfo {title} {{DOUBLE-TIME GREEN
  FUNCTIONS IN STATISTICAL PHYSICS}},\ }\href
  {https://doi.org/10.1070/PU1960v003n03ABEH003275} {\bibfield  {journal}
  {\bibinfo  {journal} {Sov. Phys. Usp.}\ }\textbf {\bibinfo {volume} {3}},\
  \bibinfo {pages} {320} (\bibinfo {year} {1960})}\BibitemShut {NoStop}%
\bibitem [{\citenamefont {Hubbard}(1963)}]{Hubbard1963}%
  \BibitemOpen
  \bibfield  {author} {\bibinfo {author} {\bibfnamefont {J.}~\bibnamefont
  {Hubbard}},\ }\bibfield  {title} {\bibinfo {title} {Electron correlations in
  narrow energy bands},\ }\href {https://doi.org/10.1098/rspa.1963.0204}
  {\bibfield  {journal} {\bibinfo  {journal} {Proc. R. Soc. Lond. A}\ }\textbf
  {\bibinfo {volume} {276}},\ \bibinfo {pages} {238} (\bibinfo {year}
  {1963})}\BibitemShut {NoStop}%
\bibitem [{\citenamefont {Meir}\ \emph {et~al.}(1993)\citenamefont {Meir},
  \citenamefont {Wingreen},\ and\ \citenamefont {Lee}}]{Meir1993}%
  \BibitemOpen
  \bibfield  {author} {\bibinfo {author} {\bibfnamefont {Y.}~\bibnamefont
  {Meir}}, \bibinfo {author} {\bibfnamefont {N.~S.}\ \bibnamefont {Wingreen}},\
  and\ \bibinfo {author} {\bibfnamefont {P.~A.}\ \bibnamefont {Lee}},\
  }\bibfield  {title} {\bibinfo {title} {{Low-temperature transport through a
  quantum dot: The {Anderson} model out of equilibrium}},\ }\href
  {https://doi.org/10.1103/PhysRevLett.70.2601} {\bibfield  {journal} {\bibinfo
   {journal} {Phys. Rev. Lett.}\ }\textbf {\bibinfo {volume} {70}},\ \bibinfo
  {pages} {2601} (\bibinfo {year} {1993})}\BibitemShut {NoStop}%
\bibitem [{\citenamefont {Tamascelli}\ \emph {et~al.}(2018)\citenamefont
  {Tamascelli}, \citenamefont {Smirne}, \citenamefont {Huelga},\ and\
  \citenamefont {Plenio}}]{tamascelli_nonperturbative_2018}%
  \BibitemOpen
  \bibfield  {author} {\bibinfo {author} {\bibfnamefont {D.}~\bibnamefont
  {Tamascelli}}, \bibinfo {author} {\bibfnamefont {A.}~\bibnamefont {Smirne}},
  \bibinfo {author} {\bibfnamefont {S.~F.}\ \bibnamefont {Huelga}},\ and\
  \bibinfo {author} {\bibfnamefont {M.~B.}\ \bibnamefont {Plenio}},\ }\bibfield
   {title} {\bibinfo {title} {Nonperturbative treatment of non-{Markovian}
  dynamics of open quantum systems},\ }\href
  {https://doi.org/10.1103/PhysRevLett.120.030402} {\bibfield  {journal}
  {\bibinfo  {journal} {Phys. Rev. Lett.}\ }\textbf {\bibinfo {volume} {120}},\
  \bibinfo {pages} {030402} (\bibinfo {year} {2018})}\BibitemShut {NoStop}%
\bibitem [{\citenamefont {Huang}\ \emph {et~al.}(2026)\citenamefont {Huang},
  \citenamefont {Park}, \citenamefont {Chan},\ and\ \citenamefont
  {Lin}}]{huang_coupled_2026}%
  \BibitemOpen
  \bibfield  {author} {\bibinfo {author} {\bibfnamefont {Z.}~\bibnamefont
  {Huang}}, \bibinfo {author} {\bibfnamefont {G.}~\bibnamefont {Park}},
  \bibinfo {author} {\bibfnamefont {G.~K.-L.}\ \bibnamefont {Chan}},\ and\
  \bibinfo {author} {\bibfnamefont {L.}~\bibnamefont {Lin}},\ }\bibfield
  {title} {\bibinfo {title} {Coupled {Lindblad} pseudomode theory for
  simulating open quantum systems},\ }\href {https://doi.org/10.1103/qfkp-jc7s}
  {\bibfield  {journal} {\bibinfo  {journal} {Phys. Rev. Lett.}\ }\textbf
  {\bibinfo {volume} {136}},\ \bibinfo {pages} {090403} (\bibinfo {year}
  {2026})}\BibitemShut {NoStop}%
\bibitem [{\citenamefont {Canovi}\ \emph {et~al.}(2014)\citenamefont {Canovi},
  \citenamefont {Werner},\ and\ \citenamefont {Eckstein}}]{Canovi2014}%
  \BibitemOpen
  \bibfield  {author} {\bibinfo {author} {\bibfnamefont {E.}~\bibnamefont
  {Canovi}}, \bibinfo {author} {\bibfnamefont {P.}~\bibnamefont {Werner}},\
  and\ \bibinfo {author} {\bibfnamefont {M.}~\bibnamefont {Eckstein}},\
  }\bibfield  {title} {\bibinfo {title} {First-order dynamical phase
  transitions},\ }\href {https://doi.org/10.1103/PhysRevLett.113.265702}
  {\bibfield  {journal} {\bibinfo  {journal} {Phys. Rev. Lett.}\ }\textbf
  {\bibinfo {volume} {113}},\ \bibinfo {pages} {265702} (\bibinfo {year}
  {2014})}\BibitemShut {NoStop}%
\bibitem [{\citenamefont {Levitov}\ \emph {et~al.}(1996)\citenamefont
  {Levitov}, \citenamefont {Lee},\ and\ \citenamefont {Lesovik}}]{Levitov1996}%
  \BibitemOpen
  \bibfield  {author} {\bibinfo {author} {\bibfnamefont {L.~S.}\ \bibnamefont
  {Levitov}}, \bibinfo {author} {\bibfnamefont {H.}~\bibnamefont {Lee}},\ and\
  \bibinfo {author} {\bibfnamefont {G.~B.}\ \bibnamefont {Lesovik}},\
  }\bibfield  {title} {\bibinfo {title} {Electron counting statistics and
  coherent states of electric current},\ }\href
  {https://doi.org/10.1063/1.531672} {\bibfield  {journal} {\bibinfo  {journal}
  {J. Math. Phys.}\ }\textbf {\bibinfo {volume} {37}},\ \bibinfo {pages} {4845}
  (\bibinfo {year} {1996})}\BibitemShut {NoStop}%
\bibitem [{\citenamefont {Esposito}\ \emph {et~al.}(2009)\citenamefont
  {Esposito}, \citenamefont {Harbola},\ and\ \citenamefont
  {Mukamel}}]{Esposito2009}%
  \BibitemOpen
  \bibfield  {author} {\bibinfo {author} {\bibfnamefont {M.}~\bibnamefont
  {Esposito}}, \bibinfo {author} {\bibfnamefont {U.}~\bibnamefont {Harbola}},\
  and\ \bibinfo {author} {\bibfnamefont {S.}~\bibnamefont {Mukamel}},\
  }\bibfield  {title} {\bibinfo {title} {Nonequilibrium fluctuations,
  fluctuation theorems, and counting statistics in quantum systems},\ }\href
  {https://doi.org/10.1103/RevModPhys.81.1665} {\bibfield  {journal} {\bibinfo
  {journal} {Rev. Mod. Phys.}\ }\textbf {\bibinfo {volume} {81}},\ \bibinfo
  {pages} {1665} (\bibinfo {year} {2009})}\BibitemShut {NoStop}%
\bibitem [{\citenamefont {Prosen}(2008)}]{Prosen2008}%
  \BibitemOpen
  \bibfield  {author} {\bibinfo {author} {\bibfnamefont {T.}~\bibnamefont
  {Prosen}},\ }\bibfield  {title} {\bibinfo {title} {Third quantization: a
  general method to solve master equations for quadratic open {F}ermi
  systems},\ }\href {https://doi.org/10.1088/1367-2630/10/4/043026} {\bibfield
  {journal} {\bibinfo  {journal} {New J. Phys.}\ }\textbf {\bibinfo {volume}
  {10}},\ \bibinfo {pages} {043026} (\bibinfo {year} {2008})}\BibitemShut
  {NoStop}%
\bibitem [{\citenamefont {Barthel}\ and\ \citenamefont
  {Zhang}(2022)}]{Barthel2022}%
  \BibitemOpen
  \bibfield  {author} {\bibinfo {author} {\bibfnamefont {T.}~\bibnamefont
  {Barthel}}\ and\ \bibinfo {author} {\bibfnamefont {Y.}~\bibnamefont
  {Zhang}},\ }\bibfield  {title} {\bibinfo {title} {Solving quasi-free and
  quadratic {L}indblad master equations for open fermionic and bosonic
  systems},\ }\href {https://doi.org/10.1088/1742-5468/ac8e5c} {\bibfield
  {journal} {\bibinfo  {journal} {J. Stat. Mech.: Theory Exp.}\ }\textbf
  {\bibinfo {volume} {2022}}\bibinfo  {number} { (11)},\ \bibinfo {pages}
  {113101}}\BibitemShut {NoStop}%
\bibitem [{\citenamefont {Martin}\ and\ \citenamefont
  {Schwinger}(1959)}]{MartinSchwinger1959}%
  \BibitemOpen
\bibfield  {number} {  }\bibfield  {author} {\bibinfo {author} {\bibfnamefont
  {P.~C.}\ \bibnamefont {Martin}}\ and\ \bibinfo {author} {\bibfnamefont
  {J.}~\bibnamefont {Schwinger}},\ }\bibfield  {title} {\bibinfo {title}
  {Theory of many-particle systems. {I}},\ }\href
  {https://doi.org/10.1103/PhysRev.115.1342} {\bibfield  {journal} {\bibinfo
  {journal} {Phys. Rev.}\ }\textbf {\bibinfo {volume} {115}},\ \bibinfo {pages}
  {1342} (\bibinfo {year} {1959})}\BibitemShut {NoStop}%
\bibitem [{\citenamefont {Langreth}(1976)}]{Langreth1976}%
  \BibitemOpen
  \bibfield  {author} {\bibinfo {author} {\bibfnamefont {D.~C.}\ \bibnamefont
  {Langreth}},\ }\bibfield  {title} {\bibinfo {title} {Linear and nonlinear
  response theory with applications},\ }in\ \href
  {https://doi.org/10.1007/978-1-4757-0875-2_1} {\emph {\bibinfo {booktitle}
  {Linear and Nonlinear Electron Transport in Solids}}},\ \bibinfo {series}
  {NATO Advanced Study Institutes Series}, Vol.~\bibinfo {volume} {17},\
  \bibinfo {editor} {edited by\ \bibinfo {editor} {\bibfnamefont {J.~T.}\
  \bibnamefont {Devreese}}\ and\ \bibinfo {editor} {\bibfnamefont {V.~E.}\
  \bibnamefont {van Doren}}}\ (\bibinfo  {publisher} {Springer},\ \bibinfo
  {address} {Boston, MA},\ \bibinfo {year} {1976})\ pp.\ \bibinfo {pages}
  {3--32}\BibitemShut {NoStop}%
\bibitem [{\citenamefont {Blommel}\ \emph {et~al.}(2024)\citenamefont
  {Blommel}, \citenamefont {Gardner}, \citenamefont {Woodward},\ and\
  \citenamefont {Gull}}]{Blommel2024}%
  \BibitemOpen
  \bibfield  {author} {\bibinfo {author} {\bibfnamefont {T.}~\bibnamefont
  {Blommel}}, \bibinfo {author} {\bibfnamefont {D.~J.}\ \bibnamefont
  {Gardner}}, \bibinfo {author} {\bibfnamefont {C.~S.}\ \bibnamefont
  {Woodward}},\ and\ \bibinfo {author} {\bibfnamefont {E.}~\bibnamefont
  {Gull}},\ }\bibfield  {title} {\bibinfo {title} {Adaptive time stepping for
  the two-time integro-differential {Kadanoff}-{Baym} equations},\ }\href
  {https://doi.org/10.1103/PhysRevB.110.205134} {\bibfield  {journal} {\bibinfo
   {journal} {Phys. Rev. B}\ }\textbf {\bibinfo {volume} {110}},\ \bibinfo
  {pages} {205134} (\bibinfo {year} {2024})}\BibitemShut {NoStop}%
\bibitem [{\citenamefont {Bonitz}\ \emph {et~al.}(2024)\citenamefont {Bonitz},
  \citenamefont {Joost}, \citenamefont {Makait}, \citenamefont {Schroedter},
  \citenamefont {Kalsberger},\ and\ \citenamefont
  {Balzer}}]{Accelerating_GKBA}%
  \BibitemOpen
  \bibfield  {author} {\bibinfo {author} {\bibfnamefont {M.}~\bibnamefont
  {Bonitz}}, \bibinfo {author} {\bibfnamefont {J.-P.}\ \bibnamefont {Joost}},
  \bibinfo {author} {\bibfnamefont {C.}~\bibnamefont {Makait}}, \bibinfo
  {author} {\bibfnamefont {E.}~\bibnamefont {Schroedter}}, \bibinfo {author}
  {\bibfnamefont {T.}~\bibnamefont {Kalsberger}},\ and\ \bibinfo {author}
  {\bibfnamefont {K.}~\bibnamefont {Balzer}},\ }\bibfield  {title} {\bibinfo
  {title} {Accelerating nonequilibrium {Green} functions simulations: The
  {G1}–{G2} scheme and beyond},\ }\href
  {https://doi.org/10.1002/pssb.202300578} {\bibfield  {journal} {\bibinfo
  {journal} {Phys. Status Solidi B}\ }\textbf {\bibinfo {volume} {261}},\
  \bibinfo {pages} {2300578} (\bibinfo {year} {2024})}\BibitemShut {NoStop}%
\bibitem [{\citenamefont {Tuovinen}\ \emph {et~al.}(2020)\citenamefont
  {Tuovinen}, \citenamefont {Gole\ifmmode~\check{z}\else \v{z}\fi{}},
  \citenamefont {Eckstein},\ and\ \citenamefont {Sentef}}]{GKBA_KBE_bench}%
  \BibitemOpen
  \bibfield  {author} {\bibinfo {author} {\bibfnamefont {R.}~\bibnamefont
  {Tuovinen}}, \bibinfo {author} {\bibfnamefont {D.}~\bibnamefont
  {Gole\ifmmode~\check{z}\else \v{z}\fi{}}}, \bibinfo {author} {\bibfnamefont
  {M.}~\bibnamefont {Eckstein}},\ and\ \bibinfo {author} {\bibfnamefont
  {M.~A.}\ \bibnamefont {Sentef}},\ }\bibfield  {title} {\bibinfo {title}
  {Comparing the generalized {Kadanoff}-{Baym} ansatz with the full
  {Kadanoff}-{Baym} equations for an excitonic insulator out of equilibrium},\
  }\href {https://doi.org/10.1103/PhysRevB.102.115157} {\bibfield  {journal}
  {\bibinfo  {journal} {Phys. Rev. B}\ }\textbf {\bibinfo {volume} {102}},\
  \bibinfo {pages} {115157} (\bibinfo {year} {2020})}\BibitemShut {NoStop}%
\bibitem [{SM()}]{SM}%
  \BibitemOpen
  \href@noop {} {}\bibinfo {note} {See Supplemental Material at [URL will be
  inserted by publisher] for the derivations of the G1--G2 and real-time Dyson
  equations of motion of TPPX, m$GW$, and the DSL, the contour structure of the
  screened interaction, and the counting of the $GW$ and $T^{ph}$ diagrams,
  which includes
  Refs.~\cite{Kutzelnigg1999,Kutzelnigg1997,Evangelista2022,vanLeeuwen2012}}\BibitemShut
  {NoStop}%
\bibitem [{\citenamefont {Kutzelnigg}\ and\ \citenamefont
  {Mukherjee}(1999)}]{Kutzelnigg1999}%
  \BibitemOpen
  \bibfield  {author} {\bibinfo {author} {\bibfnamefont {W.}~\bibnamefont
  {Kutzelnigg}}\ and\ \bibinfo {author} {\bibfnamefont {D.}~\bibnamefont
  {Mukherjee}},\ }\bibfield  {title} {\bibinfo {title} {Cumulant expansion of
  the reduced density matrices},\ }\href {https://doi.org/10.1063/1.478189}
  {\bibfield  {journal} {\bibinfo  {journal} {J. Chem. Phys.}\ }\textbf
  {\bibinfo {volume} {110}},\ \bibinfo {pages} {2800} (\bibinfo {year}
  {1999})}\BibitemShut {NoStop}%
\bibitem [{\citenamefont {Kutzelnigg}\ and\ \citenamefont
  {Mukherjee}(1997)}]{Kutzelnigg1997}%
  \BibitemOpen
  \bibfield  {author} {\bibinfo {author} {\bibfnamefont {W.}~\bibnamefont
  {Kutzelnigg}}\ and\ \bibinfo {author} {\bibfnamefont {D.}~\bibnamefont
  {Mukherjee}},\ }\bibfield  {title} {\bibinfo {title} {Normal order and
  extended {W}ick theorem for a multiconfiguration reference wave function},\
  }\href {https://doi.org/10.1063/1.474405} {\bibfield  {journal} {\bibinfo
  {journal} {J. Chem. Phys.}\ }\textbf {\bibinfo {volume} {107}},\ \bibinfo
  {pages} {432} (\bibinfo {year} {1997})}\BibitemShut {NoStop}%
\bibitem [{\citenamefont {Evangelista}(2022)}]{Evangelista2022}%
  \BibitemOpen
  \bibfield  {author} {\bibinfo {author} {\bibfnamefont {F.~A.}\ \bibnamefont
  {Evangelista}},\ }\bibfield  {title} {\bibinfo {title} {Automatic derivation
  of many-body theories based on general {F}ermi vacua},\ }\href
  {https://doi.org/10.1063/5.0097858} {\bibfield  {journal} {\bibinfo
  {journal} {J. Chem. Phys.}\ }\textbf {\bibinfo {volume} {157}},\ \bibinfo
  {pages} {064111} (\bibinfo {year} {2022})}\BibitemShut {NoStop}%
\bibitem [{\citenamefont {van Leeuwen}\ and\ \citenamefont
  {Stefanucci}(2012)}]{vanLeeuwen2012}%
  \BibitemOpen
  \bibfield  {author} {\bibinfo {author} {\bibfnamefont {R.}~\bibnamefont {van
  Leeuwen}}\ and\ \bibinfo {author} {\bibfnamefont {G.}~\bibnamefont
  {Stefanucci}},\ }\bibfield  {title} {\bibinfo {title} {Wick theorem for
  general initial states},\ }\href {https://doi.org/10.1103/PhysRevB.85.115119}
  {\bibfield  {journal} {\bibinfo  {journal} {Phys. Rev. B}\ }\textbf {\bibinfo
  {volume} {85}},\ \bibinfo {pages} {115119} (\bibinfo {year}
  {2012})}\BibitemShut {NoStop}%
\bibitem [{\citenamefont {Bickers}\ \emph {et~al.}(1989)\citenamefont
  {Bickers}, \citenamefont {Scalapino},\ and\ \citenamefont
  {White}}]{Bickers1989}%
  \BibitemOpen
  \bibfield  {author} {\bibinfo {author} {\bibfnamefont {N.~E.}\ \bibnamefont
  {Bickers}}, \bibinfo {author} {\bibfnamefont {D.~J.}\ \bibnamefont
  {Scalapino}},\ and\ \bibinfo {author} {\bibfnamefont {S.~R.}\ \bibnamefont
  {White}},\ }\bibfield  {title} {\bibinfo {title} {Conserving approximations
  for strongly correlated electron systems: {B}ethe-{S}alpeter equation and
  dynamics for the two-dimensional {H}ubbard model},\ }\href
  {https://doi.org/10.1103/PhysRevLett.62.961} {\bibfield  {journal} {\bibinfo
  {journal} {Phys. Rev. Lett.}\ }\textbf {\bibinfo {volume} {62}},\ \bibinfo
  {pages} {961} (\bibinfo {year} {1989})}\BibitemShut {NoStop}%
\bibitem [{\citenamefont {Bickers}(2004)}]{Bickers2004}%
  \BibitemOpen
  \bibfield  {author} {\bibinfo {author} {\bibfnamefont {N.~E.}\ \bibnamefont
  {Bickers}},\ }\bibfield  {title} {\bibinfo {title} {Self-consistent many-body
  theory for condensed matter systems},\ }in\ \href
  {https://doi.org/10.1007/0-387-21717-7_6} {\emph {\bibinfo {booktitle}
  {Theoretical Methods for Strongly Correlated Electrons}}},\ \bibinfo {series
  and number} {CRM Series in Mathematical Physics},\ \bibinfo {editor} {edited
  by\ \bibinfo {editor} {\bibfnamefont {D.}~\bibnamefont {S\'en\'echal}},
  \bibinfo {editor} {\bibfnamefont {A.-M.}\ \bibnamefont {Tremblay}},\ and\
  \bibinfo {editor} {\bibfnamefont {C.}~\bibnamefont {Bourbonnais}}}\ (\bibinfo
   {publisher} {Springer},\ \bibinfo {address} {New York},\ \bibinfo {year}
  {2004})\ pp.\ \bibinfo {pages} {237--296}\BibitemShut {NoStop}%
\bibitem [{\citenamefont {Rohringer}\ \emph {et~al.}(2018)\citenamefont
  {Rohringer}, \citenamefont {Hafermann}, \citenamefont {Toschi}, \citenamefont
  {Katanin}, \citenamefont {Antipov}, \citenamefont {Katsnelson}, \citenamefont
  {Lichtenstein}, \citenamefont {Rubtsov},\ and\ \citenamefont
  {Held}}]{Rohringer2018}%
  \BibitemOpen
  \bibfield  {author} {\bibinfo {author} {\bibfnamefont {G.}~\bibnamefont
  {Rohringer}}, \bibinfo {author} {\bibfnamefont {H.}~\bibnamefont
  {Hafermann}}, \bibinfo {author} {\bibfnamefont {A.}~\bibnamefont {Toschi}},
  \bibinfo {author} {\bibfnamefont {A.~A.}\ \bibnamefont {Katanin}}, \bibinfo
  {author} {\bibfnamefont {A.~E.}\ \bibnamefont {Antipov}}, \bibinfo {author}
  {\bibfnamefont {M.~I.}\ \bibnamefont {Katsnelson}}, \bibinfo {author}
  {\bibfnamefont {A.~I.}\ \bibnamefont {Lichtenstein}}, \bibinfo {author}
  {\bibfnamefont {A.~N.}\ \bibnamefont {Rubtsov}},\ and\ \bibinfo {author}
  {\bibfnamefont {K.}~\bibnamefont {Held}},\ }\bibfield  {title} {\bibinfo
  {title} {Diagrammatic routes to nonlocal correlations beyond dynamical mean
  field theory},\ }\href {https://doi.org/10.1103/RevModPhys.90.025003}
  {\bibfield  {journal} {\bibinfo  {journal} {Rev. Mod. Phys.}\ }\textbf
  {\bibinfo {volume} {90}},\ \bibinfo {pages} {025003} (\bibinfo {year}
  {2018})}\BibitemShut {NoStop}%
\bibitem [{\citenamefont {Fricke}(1996)}]{Fricke1996}%
  \BibitemOpen
  \bibfield  {author} {\bibinfo {author} {\bibfnamefont {J.}~\bibnamefont
  {Fricke}},\ }\bibfield  {title} {\bibinfo {title} {Transport equations
  including many-particle correlations for an arbitrary quantum system: A
  general formalism},\ }\href {https://doi.org/10.1006/aphy.1996.0142}
  {\bibfield  {journal} {\bibinfo  {journal} {Ann. Phys.}\ }\textbf {\bibinfo
  {volume} {252}},\ \bibinfo {pages} {479} (\bibinfo {year}
  {1996})}\BibitemShut {NoStop}%
\bibitem [{\citenamefont {Kugler}\ and\ \citenamefont {von
  Delft}(2018)}]{Kugler2018}%
  \BibitemOpen
  \bibfield  {author} {\bibinfo {author} {\bibfnamefont {F.~B.}\ \bibnamefont
  {Kugler}}\ and\ \bibinfo {author} {\bibfnamefont {J.}~\bibnamefont {von
  Delft}},\ }\bibfield  {title} {\bibinfo {title} {Multiloop functional
  renormalization group for general models},\ }\href
  {https://doi.org/10.1103/PhysRevB.97.035162} {\bibfield  {journal} {\bibinfo
  {journal} {Phys. Rev. B}\ }\textbf {\bibinfo {volume} {97}},\ \bibinfo
  {pages} {035162} (\bibinfo {year} {2018})}\BibitemShut {NoStop}%
\bibitem [{\citenamefont {Lax}(1963)}]{Lax1963}%
  \BibitemOpen
  \bibfield  {author} {\bibinfo {author} {\bibfnamefont {M.}~\bibnamefont
  {Lax}},\ }\bibfield  {title} {\bibinfo {title} {Formal theory of quantum
  fluctuations from a driven state},\ }\href
  {https://doi.org/10.1103/PhysRev.129.2342} {\bibfield  {journal} {\bibinfo
  {journal} {Phys. Rev.}\ }\textbf {\bibinfo {volume} {129}},\ \bibinfo {pages}
  {2342} (\bibinfo {year} {1963})}\BibitemShut {NoStop}%
\bibitem [{\citenamefont {Guarnieri}\ \emph {et~al.}(2014)\citenamefont
  {Guarnieri}, \citenamefont {Smirne},\ and\ \citenamefont
  {Vacchini}}]{Guarnieri2014}%
  \BibitemOpen
  \bibfield  {author} {\bibinfo {author} {\bibfnamefont {G.}~\bibnamefont
  {Guarnieri}}, \bibinfo {author} {\bibfnamefont {A.}~\bibnamefont {Smirne}},\
  and\ \bibinfo {author} {\bibfnamefont {B.}~\bibnamefont {Vacchini}},\
  }\bibfield  {title} {\bibinfo {title} {Quantum regression theorem and
  non-{M}arkovianity of quantum dynamics},\ }\href
  {https://doi.org/10.1103/PhysRevA.90.022110} {\bibfield  {journal} {\bibinfo
  {journal} {Phys. Rev. A}\ }\textbf {\bibinfo {volume} {90}},\ \bibinfo
  {pages} {022110} (\bibinfo {year} {2014})}\BibitemShut {NoStop}%
\bibitem [{\citenamefont {Albert}\ and\ \citenamefont
  {Jiang}(2014)}]{Albert2014}%
  \BibitemOpen
  \bibfield  {author} {\bibinfo {author} {\bibfnamefont {V.~V.}\ \bibnamefont
  {Albert}}\ and\ \bibinfo {author} {\bibfnamefont {L.}~\bibnamefont {Jiang}},\
  }\bibfield  {title} {\bibinfo {title} {Symmetries and conserved quantities in
  {L}indblad master equations},\ }\href
  {https://doi.org/10.1103/PhysRevA.89.022118} {\bibfield  {journal} {\bibinfo
  {journal} {Phys. Rev. A}\ }\textbf {\bibinfo {volume} {89}},\ \bibinfo
  {pages} {022118} (\bibinfo {year} {2014})}\BibitemShut {NoStop}%
\bibitem [{\citenamefont {Bu{\v c}a}\ and\ \citenamefont
  {Prosen}(2012)}]{BucaProsen2012}%
  \BibitemOpen
  \bibfield  {author} {\bibinfo {author} {\bibfnamefont {B.}~\bibnamefont
  {Bu{\v c}a}}\ and\ \bibinfo {author} {\bibfnamefont {T.}~\bibnamefont
  {Prosen}},\ }\bibfield  {title} {\bibinfo {title} {A note on symmetry
  reductions of the {L}indblad equation: transport in constrained open spin
  chains},\ }\href {https://doi.org/10.1088/1367-2630/14/7/073007} {\bibfield
  {journal} {\bibinfo  {journal} {New J. Phys.}\ }\textbf {\bibinfo {volume}
  {14}},\ \bibinfo {pages} {073007} (\bibinfo {year} {2012})}\BibitemShut
  {NoStop}%
\bibitem [{\citenamefont {Rosso}\ \emph {et~al.}(2021)\citenamefont {Rosso},
  \citenamefont {Rossini}, \citenamefont {Biella},\ and\ \citenamefont
  {Mazza}}]{Rosso2021}%
  \BibitemOpen
  \bibfield  {author} {\bibinfo {author} {\bibfnamefont {L.}~\bibnamefont
  {Rosso}}, \bibinfo {author} {\bibfnamefont {D.}~\bibnamefont {Rossini}},
  \bibinfo {author} {\bibfnamefont {A.}~\bibnamefont {Biella}},\ and\ \bibinfo
  {author} {\bibfnamefont {L.}~\bibnamefont {Mazza}},\ }\bibfield  {title}
  {\bibinfo {title} {One-dimensional spin-1/2 fermionic gases with two-body
  losses: Weak dissipation and spin conservation},\ }\href
  {https://doi.org/10.1103/PhysRevA.104.053305} {\bibfield  {journal} {\bibinfo
   {journal} {Phys. Rev. A}\ }\textbf {\bibinfo {volume} {104}},\ \bibinfo
  {pages} {053305} (\bibinfo {year} {2021})}\BibitemShut {NoStop}%
\bibitem [{\citenamefont {Garraway}(1997)}]{Garraway1997}%
  \BibitemOpen
  \bibfield  {author} {\bibinfo {author} {\bibfnamefont {B.~M.}\ \bibnamefont
  {Garraway}},\ }\bibfield  {title} {\bibinfo {title} {Nonperturbative decay of
  an atomic system in a cavity},\ }\href
  {https://doi.org/10.1103/PhysRevA.55.2290} {\bibfield  {journal} {\bibinfo
  {journal} {Phys. Rev. A}\ }\textbf {\bibinfo {volume} {55}},\ \bibinfo
  {pages} {2290} (\bibinfo {year} {1997})}\BibitemShut {NoStop}%
\bibitem [{\citenamefont {Pleasance}\ \emph {et~al.}(2020)\citenamefont
  {Pleasance}, \citenamefont {Garraway},\ and\ \citenamefont
  {Petruccione}}]{Pleasance2020}%
  \BibitemOpen
  \bibfield  {author} {\bibinfo {author} {\bibfnamefont {G.}~\bibnamefont
  {Pleasance}}, \bibinfo {author} {\bibfnamefont {B.~M.}\ \bibnamefont
  {Garraway}},\ and\ \bibinfo {author} {\bibfnamefont {F.}~\bibnamefont
  {Petruccione}},\ }\bibfield  {title} {\bibinfo {title} {Generalized theory of
  pseudomodes for exact descriptions of non-{M}arkovian quantum processes},\
  }\href {https://doi.org/10.1103/PhysRevResearch.2.043058} {\bibfield
  {journal} {\bibinfo  {journal} {Phys. Rev. Res.}\ }\textbf {\bibinfo {volume}
  {2}},\ \bibinfo {pages} {043058} (\bibinfo {year} {2020})}\BibitemShut
  {NoStop}%
\bibitem [{\citenamefont {Arrigoni}\ \emph {et~al.}(2013)\citenamefont
  {Arrigoni}, \citenamefont {Knap},\ and\ \citenamefont {von~der
  Linden}}]{Arrigoni2013}%
  \BibitemOpen
  \bibfield  {author} {\bibinfo {author} {\bibfnamefont {E.}~\bibnamefont
  {Arrigoni}}, \bibinfo {author} {\bibfnamefont {M.}~\bibnamefont {Knap}},\
  and\ \bibinfo {author} {\bibfnamefont {W.}~\bibnamefont {von~der Linden}},\
  }\bibfield  {title} {\bibinfo {title} {Nonequilibrium dynamical mean-field
  theory: An auxiliary quantum master equation approach},\ }\href
  {https://doi.org/10.1103/PhysRevLett.110.086403} {\bibfield  {journal}
  {\bibinfo  {journal} {Phys. Rev. Lett.}\ }\textbf {\bibinfo {volume} {110}},\
  \bibinfo {pages} {086403} (\bibinfo {year} {2013})}\BibitemShut {NoStop}%
\bibitem [{\citenamefont {Dorda}\ \emph {et~al.}(2014)\citenamefont {Dorda},
  \citenamefont {Nuss}, \citenamefont {von~der Linden},\ and\ \citenamefont
  {Arrigoni}}]{Dorda2014}%
  \BibitemOpen
  \bibfield  {author} {\bibinfo {author} {\bibfnamefont {A.}~\bibnamefont
  {Dorda}}, \bibinfo {author} {\bibfnamefont {M.}~\bibnamefont {Nuss}},
  \bibinfo {author} {\bibfnamefont {W.}~\bibnamefont {von~der Linden}},\ and\
  \bibinfo {author} {\bibfnamefont {E.}~\bibnamefont {Arrigoni}},\ }\bibfield
  {title} {\bibinfo {title} {Auxiliary master equation approach to
  nonequilibrium correlated impurities},\ }\href
  {https://doi.org/10.1103/PhysRevB.89.165105} {\bibfield  {journal} {\bibinfo
  {journal} {Phys. Rev. B}\ }\textbf {\bibinfo {volume} {89}},\ \bibinfo
  {pages} {165105} (\bibinfo {year} {2014})}\BibitemShut {NoStop}%
\bibitem [{\citenamefont {Blommel}\ and\ \citenamefont {Vl{\v
  c}ek}(2026)}]{BlommelZenodo2026}%
  \BibitemOpen
  \bibfield  {author} {\bibinfo {author} {\bibfnamefont {T.}~\bibnamefont
  {Blommel}}\ and\ \bibinfo {author} {\bibfnamefont {V.}~\bibnamefont {Vl{\v
  c}ek}},\ }\href {https://doi.org/10.5281/zenodo.24802696} {\bibinfo {title}
  {{two-body-loss-ladders: code and data for ``Ladder Resummations and
  Time-Linear {Green}'s Functions for Two-Body Loss and Gain in Open Quantum
  Systems''}}} (\bibinfo {year} {2026}),\ \bibinfo {note} {version
  1.1.0}\BibitemShut {NoStop}%
\end{thebibliography}%

\end{document}


\setlength{\emergencystretch}{2em}
\maketitle

\tableofcontents

\section{TPPX: G1--G2 Equations of Motion}
\label{sec:TPPXG1G2}
In this section we reduce the history integral generated by the particle--particle $T$-matrix self-energy to an expression involving a single one-time object, $\mathcal{G}^{pp}(t)$, as is stated in the main text.  We then derive the equation of motion for this quantity using the GKBA.

\subsection{Self-Energy and History Integral}
We begin with the self-energy. Only the correlated part of the $T$-matrix, $T^c = \varepsilon^{-1}\mathcal{X}$, enters here; the bare term in $T = \mathcal{X} + T^c$ reproduces the mean-field self-energy, which is already accounted for in the one-body evolution. Closing $T^c$ with a Green's-function loop produces a direct and an exchange contraction,
\begin{equation}
    \begin{aligned}
        \Sigma_{ij}(z_1,\bar{z}_2) &= \xi i T^c_{iklj}(z_1,\bar{z}_2)G_{lk}(\bar{z}_2,z_1) + i T^c_{ikjl}(z_1,\bar{z}_2)G_{lk}(\bar{z}_2,z_1)\\
        &= 2i T^c_{ikjl}(z_1,\bar{z}_2)G_{lk}(\bar{z}_2,z_1)\\
        &= 2i T^c_{kilj}(z_1,\bar{z}_2)G_{lk}(\bar{z}_2,z_1),
    \end{aligned}
\end{equation}
where the second line follows from the single-pair transposition (anti)symmetry $T^c_{iklj} = \xi T^c_{ikjl}$, which $T^c$ inherits from the bare interaction tensors, and the third line from the ($\xi$-free) double transposition $T^c_{ikjl} = T^c_{kilj}$.

As a consistency check, we verify that $\Sigma$ obeys the same contour-reflection (anti-Hermiticity) symmetry as the Green's function itself, $\Sigma_{ij}(z,z') = -\Sigma^*_{ji}(\bwz',\bwz)$. Conjugating the defining expression termwise, each contour object contributes one minus sign, mirrors and exchanges its contour arguments, and exchanges its index pairs: $T^{c*}_{kilj}(z,z') = -T^c_{ljki}(\bwz',\bwz)$ and $G^*_{lk}(z',z) = -G_{kl}(\bwz,\bwz')$. Thus
\begin{equation}
\begin{aligned}
    \left[ \Sigma_{ij}(z, z') \right]^* &= 2\left[ i T^c_{kilj}(z, z') G_{lk}(z', z) \right]^* \\
    &= -2i T^{c*}_{kilj}(z, z') G^*_{lk}(z', z) \\
    &= -2i \left( -T^c_{ljki}(\bwz', \bwz) \right) \left( -G_{kl}(\bwz, \bwz') \right) \\
    &= -2i T^c_{ljki}(\bwz', \bwz) G_{kl}(\bwz, \bwz') \\
    &= -\Sigma_{ji}(\bwz', \bwz),
\end{aligned}
\end{equation}
where the final step is a relabeling of the dummy indices $k \leftrightarrow l$.
We now insert this self-energy into the history integral appearing in the equation of motion for the one-particle density matrix. The strategy is to (i) combine the two Green's functions into the pair bubble $L$, (ii) integrate out the internal vertex of $T^c = \varepsilon^{-1}\mathcal{X}$ using the single-argument decomposition of $\mathcal{X}$, and (iii) use the Keldysh symmetry of $\varepsilon^{-1}$ [Eq.~\eqref{main-eq:KeldyshSymm} of the main text] to factor the vertex functions out of the remaining contour integral. Starting from the definition,
\begin{equation}
    I_{sj}(t) = \int_{\mathcal{C}} dz' G_{si}(t_+, z') \Sigma_{ij}(z', t_-)
    = 2i\int_{\mathcal{C}} dz' G_{si}(t_+, z') T^c_{kilj}(z', t_-) G_{lk}(t_-, z').
\end{equation}
Both external arguments sit at the measurement time $t$, the latest real time on the contour, while the integration variable $z'$ carries real times $t' \leq t$. Using the Keldysh symmetry of $G$, we can therefore substitute  $G_{lk}(t_-, z') = G_{lk}(t_+, z')$. Moving it to the backward branch lets the two propagators share their first argument, so that they combine into the pair bubble $L_{slki} = iG_{si}G_{lk}$. Writing out $T^c = \varepsilon^{-1}\mathcal{X}$ explicitly, we then have
\begin{equation}
\begin{aligned}
    I_{sj}(t) &=2\int_{\mathcal{C}} dz' \big[iG_{lk}(t_+, z')G_{si}(t_+, z')\big] T^c_{kilj}(z', t_-) \\
    &=2\int_{\mathcal{C}} dz' L_{slki}(t_+, z') T^c_{kilj}(z', t_-) \\
    &=2\int_{\mathcal{C}} dz' dz'' L_{slki}(t_+, z') \varepsilon^{-1}_{kiab}(z', z'') \mathcal{X}_{ablj}(z'', t_-).
\end{aligned}
\end{equation}
We can use the definition of $\mathcal{X}$ from the main text to perform the $z''$ integral, giving us both a forward and backward function.  The forward function, proportional to $\delta(z'',t_-)$,
leaves the argument of $\varepsilon^{-1}$ at $t_-$, while the backward term mirrors it to $t_+$,
\begin{equation}
    I_{sj}(t) = 2\int_{\mathcal{C}} dz' L_{slki}(t_+, z') \big[\varepsilon^{-1}_{kiab}(z', t_-) \mathcal{X}^F_{ablj}(t_-) + \varepsilon^{-1}_{kiab}(z', t_+) \bar{\mathcal{X}}^B_{ablj}(t_-)\big].
\end{equation}
At this point, we can recognize that the integration variable $z'$ has the property that $t'<t$, meaning that we can use the Keldysh symmetry of $\varepsilon^{-1}$, which gets pulled out of the bracket.  What remains in the bracket is the branch-independent sum $\big[\mathcal{X}^F + \bar{\mathcal{X}}^B\big](t) = i[\vee - \wedge](t)$, which factors out of the integral entirely:
\begin{equation}
    I_{sj}(t) =2\big[\mathcal{X}^F + \bar{\mathcal{X}}^B\big]_{ablj}(t)\int_{\mathcal{C}} dz' L_{slki}(t_+, z') \varepsilon^{-1}_{kiab}(z', t_-)
    =2\big[\mathcal{X}^F + \bar{\mathcal{X}}^B\big]_{ablj}(t)\, \mathcal{G}^{pp}_{slab}(t),
    \label{eq:TPPX_IXG2}
\end{equation}
where we have defined the one-time object
\begin{equation}
    \mathcal{G}^{pp}_{slab}(t)=\int_{\mathcal{C}} dz' L_{slki}(t_+, z') \varepsilon^{-1}_{kiab}(z', t_-).
    \label{eq:SM_Gdef}
\end{equation}
This is the central simplification of this section: the entire memory of the collision integral is stored in $\mathcal{G}^{pp}(t)$, and if $\mathcal{G}^{pp}$ can be propagated by a time-local equation of motion, no history integral ever needs to be evaluated explicitly.

The Keldysh symmetry of $\varepsilon^{-1}$ used above is the one in its second argument, Eq.~\eqref{main-eq:epsinvKeldysh2} of the main text. The same symmetry also holds for the first contour argument whenever it carries the later time,
\begin{equation}
    \varepsilon^{-1}_{ikab}(z_1, z_2)|_{t_1>t_2} = \varepsilon^{-1}_{ikab}(\zeta_1, z_2)|_{t_1>t_2},
    \label{eq:epsinvKeldysh1}
\end{equation}
so that $\varepsilon^{-1}$, like the bubble $L$ itself, is insensitive to the branch of whichever argument is the later of the two.  To see this, write the right-grouped recursion as $\varepsilon^{-1}_{ikab}(z_1,z_2) = \mathcal{X}_{ikdc}(z_1,\bar{z}_1)\,f_{dcab}(\bar{z}_1,z_2)$, with $f \equiv L + L\varepsilon^{-1}$. Internal contour times later than the latest external time cancel between the two branches, so for $\bar{t}_1>t_2$ the function $f(\bar{z}_1,z_2)$ inherits from $L$ the Keldysh symmetry in its first argument. Performing the $\bar{z}_1$ integral with the decomposition Eq.~\eqref{main-eq:Xdecomp2} of the main text then gives
\begin{equation}
    \begin{aligned}
    \varepsilon^{-1}_{ikab}(z_1,z_2)|_{t_1>t_2} &= \mathcal{X}^F_{ikdc}(z_1)f_{dcab}(z_1,z_2)\\
    &\quad + \mathcal{X}^B_{ikdc}(z_1)f_{dcab}(\zeta_1,z_2)\\
    &= [\mathcal{X}^F + \mathcal{X}^B]_{ikdc}(t_1)\,f_{dcab}(z_1,z_2),
    \end{aligned}
\end{equation}
which is independent of the branch of $z_1$, because the sum of the forward and backward interaction lines is branch independent, Eq.~\eqref{main-eq:XFBsum} of the main text.

\subsubsection*{Endpoint Evaluation of $\varepsilon^{-1}$}
In the equation of motion derived below, we will encounter terms that arise from differentiating the length of the contour being integrated over in the definition of $\mathcal{G}^{pp}$.  This requires us to evaluate the integrand of Eq.~\eqref{eq:SM_Gdef} at the turning point of the contour, one term from the end of the forward branch, and another from the start of the backward branch.  In order to avoid ambiguous equal-time quantities, we will evaluate the integrand at $(t^-)_\pm$, which denotes the real time $t - 0^+$ placed on the forward ($-$) or backward ($+$) branch. The infinitesimal real-time shift is essential bookkeeping: an equal-time, equal-branch expression such as $\varepsilon^{-1}(t_-, t_-)$ does not identify a unique Keldysh component.   With the shift, however, the real-time ordering of the two arguments is definite. The second argument may be left as a general $z$ at real time $t$: it carries the strictly latest time, so by the Keldysh symmetry of $\varepsilon^{-1}$ its branch is irrelevant.

We start from the right-grouped form of the recursive equation for $\varepsilon^{-1}$
\begin{equation}
\begin{aligned}
\varepsilon^{-1}_{kiab}\big((t^-)_\pm, z\big) &= \int_{\mathcal{C}} d\bar{z}\; \mathcal{X}_{kidc}\big((t^-)_\pm, \bar{z}\big)\, L_{dcab}(\bar{z}, z)\\
&\quad + \int_{\mathcal{C}} d\bar{z}\, dz'\; \mathcal{X}_{kief}\big((t^-)_\pm, \bar{z}\big)\, L_{efdc}(\bar{z}, z')\, \varepsilon^{-1}_{dcab}(z', z).
\end{aligned}
\end{equation}
As in the history integral, we can explicitly evaluate the
$\bar{z}$ integral using the forward and backward functions of $\mathcal{X}$ to obtain
\begin{equation}
\begin{aligned}
\varepsilon^{-1}_{kiab}\big((t^-)_\pm, z\big) &= \mathcal{X}^F_{kidc}(t_\pm)\, L_{dcab}\big((t^-)_\pm, z\big) + \mathcal{X}^B_{kidc}(t_\pm)\, L_{dcab}\big((t^-)_\mp, z\big)\\
&\quad + \mathcal{X}^F_{kief}(t_\pm) \int_{\mathcal{C}} dz'\, L_{efdc}\big((t^-)_\pm, z'\big)\, \varepsilon^{-1}_{dcab}(z', z)\\
&\quad + \mathcal{X}^B_{kief}(t_\pm) \int_{\mathcal{C}} dz'\, L_{efdc}\big((t^-)_\mp, z'\big)\, \varepsilon^{-1}_{dcab}(z', z).
\end{aligned}
\end{equation}
The bare terms are now elementary as the Keldysh symmetry of $L$ guarantees that their Keldysh components are independent of their second argument, which has a larger real time: $L_{dcab}\big((t^-)_-, z\big) = L^<_{dcab}(t^-, t)$ and $L_{dcab}\big((t^-)_+, z\big) = L^>_{dcab}(t^-, t)$. Since the lesser and greater components are continuous in their real-time arguments, the infinitesimal shift may then be dropped. For the upper sign this produces $\mathcal{X}^F(t_+)L^> + \mathcal{X}^B(t_+)L^<$, and for the lower sign $\mathcal{X}^F(t_-)L^< + \mathcal{X}^B(t_-)L^>$.

In the two remaining terms that contain a contour integral, we can easily see it is guaranteed that $t>t'$.  The Keldysh symmetry of $L$ gives us that $L\big((t^-)_\pm, z'\big)$ is independent of the branch, and therefore the integrals in the second and third lines are equivalent.  Placing the first argument at $t_+$, and using the Keldysh symmetry of $\varepsilon^{-1}$ in its second argument to set $z \to t_-$, this integral is recognized as $\mathcal{G}^{pp}$ itself,
\begin{equation}
    \int_{\mathcal{C}} dz'\, L_{efdc}\big((t^-)_\pm, z'\big)\, \varepsilon^{-1}_{dcab}(z', z) = \int_{\mathcal{C}} dz'\, L_{efdc}(t_+, z')\, \varepsilon^{-1}_{dcab}(z', t_-) = \mathcal{G}^{pp}_{efab}(t).
\end{equation}
The two ladder terms therefore add coherently, yielding the final result that
\begin{equation}
    \varepsilon^{-1}_{kiab}\big((t^-)_\pm, z\big) = \mathcal{X}^F_{kidc}(t_\pm)L^\gtrless_{dcab}(t,t)+\mathcal{X}^B_{kidc}(t_\pm)L^\lessgtr_{dcab}(t,t)+\big[\mathcal{X}^F+\mathcal{X}^B\big]_{kidc}(t)\,\mathcal{G}^{pp}_{dcab}(t),
    \label{eq:SM_endpoint}
\end{equation}
with upper (lower) signs and components read together.

\subsection{Equation of Motion for $\mathcal{G}^{pp}$}
The next step is to find an EOM for $\mathcal{G}^{pp}$. According to Eq.~\eqref{eq:SM_Gdef}, $\mathcal{G}^{pp}$ depends on $t$ in three distinct ways: through the length of the contour (the integration domain), through the first argument of the bubble $L(t_+, z')$, and through the second argument of $\varepsilon^{-1}(z', t_-)$. The time derivative accordingly splits into three terms,
\begin{equation}
    \partial_t\mathcal{G}^{pp}_{slab}(t) = [\partial_t\mathcal{G}^{pp}_{slab}(t)]_{\int} + [\partial_t\mathcal{G}^{pp}_{slab}(t)]_{L} + [\partial_t\mathcal{G}^{pp}_{slab}(t)]_{\varepsilon},
\end{equation}
which we evaluate in turn.

\subsection{$\int$ Term}
The first term is the boundary term generated by the $t$ dependence of the integration domain. Parametrizing the contour integral by real time, $\int_{\mathcal{C}} dz' f(z') = \int_0^t d\bar{t}\,\big[f(\bar{t}_-) - f(\bar{t}_+)\big]$, the derivative of the upper limit evaluates the integrand at real time $t$, approached from below, once on each branch. This is exactly the configuration for which the endpoint formula Eq.~\eqref{eq:SM_endpoint} was constructed:
\begin{equation}
\begin{aligned}
    \relax[\partial_t\mathcal{G}^{pp}_{slab}(t)]_{\int}
    &= L_{slki}\big(t_+, (t^-)_-\big)\, \varepsilon^{-1}_{kiab}\big((t^-)_-, t_-\big) - L_{slki}\big(t_+, (t^-)_+\big)\, \varepsilon^{-1}_{kiab}\big((t^-)_+, t_-\big)\\
    &= L_{slki}^>(t,t)\, \varepsilon^{-1}_{kiab}\big((t^-)_-, t_-\big) - L_{slki}^<(t,t)\, \varepsilon^{-1}_{kiab}\big((t^-)_+, t_-\big).
\end{aligned}
\end{equation}
In the second line we again see the necessity of the infinitesimal shift in order to accurately extract the lesser component from the anti-time-ordered $L$.  What remains is to insert Eq.~\eqref{eq:SM_endpoint} to obtain
\begin{equation}
\begin{aligned}
    \relax[\partial_t\mathcal{G}^{pp}_{slab}(t)]_{\int}
    &=\quad L_{slki}^>(t,t)\mathcal{X}^F_{kidc}(t_-) L^<_{dcab}(t, t)\\
    &\quad+L_{slki}^>(t,t)\mathcal{X}^B_{kidc}(t_-) L^{>}_{dcab}(t, t)\\
    &\quad-L_{slki}^<(t,t)\mathcal{X}^F_{kidc}(t_+) L^{>}_{dcab}(t, t)\\
    &\quad-L_{slki}^<(t,t)\mathcal{X}^B_{kidc}(t_+) L^{<}_{dcab}(t, t)\\
    &\quad+\big[L_{slki}^>(t,t)-L_{slki}^<(t,t)\big][\mathcal{X}^F+\mathcal{X}^B]_{kief}(t) \mathcal{G}^{pp}_{efab}(t)\\
\end{aligned}
\end{equation}
Using the definition of $L$ at equal times gives us $L^\gtrless_{slki}(t,t) = -i\rho^\gtrless_{si}\rho^\gtrless_{lk}$.  Inserting this, along with transposing the interaction tensor indices gives us
\begin{equation}
\begin{aligned}
    \relax[\partial_t\mathcal{G}^{pp}_{slab}(t)]_{\int}
    &=-\rho_{si}^>\rho_{lk}^>\mathcal{X}^F_{ikcd}(t_-) \rho_{ca}^<\rho_{db}^<\\
    &\quad-\rho_{si}^>\rho_{lk}^>\mathcal{X}^B_{ikcd}(t_-) \rho_{ca}^>\rho_{db}^>\\
    &\quad+\rho_{si}^<\rho_{lk}^<\mathcal{X}^F_{ikcd}(t_+) \rho_{ca}^>\rho_{db}^>\\
    &\quad+\rho_{si}^<\rho_{lk}^<\mathcal{X}^B_{ikcd}(t_+) \rho_{ca}^<\rho_{db}^<\\
    &\quad-i\xi\big[\rho_{si}^>\rho_{lk}^>-\rho_{si}^<\rho_{lk}^<\big][\mathcal{X}^F+\mathcal{X}^B]_{ikef}(t) \mathcal{G}^{pp}_{efab}(t).
\end{aligned}
\label{eq:SM_introws}
\end{equation}
Finally, we insert the explicit branch-resolved values of the vertex functions from the main text,
\begin{equation*}
    \mathcal{X}^F(t_\mp) = \mp i\big[\wedge + \vee\big], \qquad
    \mathcal{X}^B(t_-) = 2i\wedge, \qquad
    \mathcal{X}^B(t_+) = -2i\vee, \qquad
    \big[\mathcal{X}^F+\mathcal{X}^B\big](t) = i\big[\wedge - \vee\big],
\end{equation*}
to obtain
\begin{equation}
\begin{aligned}
    \relax[\partial_t\mathcal{G}^{pp}_{slab}(t)]_{\int}
    &=i\rho_{si}^>\rho_{lk}^>\big[{{\wedge+\vee}}\big]_{ikcd} \rho_{ca}^<\rho_{db}^<\\
    &\quad-2i\rho_{si}^>\rho_{lk}^>\big[{{\wedge}}\big]_{ikcd} \rho_{ca}^>\rho_{db}^>\\
    &\quad+i\rho_{si}^<\rho_{lk}^<\big[{{\wedge+\vee}}\big]_{ikcd} \rho_{ca}^>\rho_{db}^>\\
    &\quad-2i\rho_{si}^<\rho_{lk}^<\big[{\vee}\big]_{ikcd} \rho_{ca}^<\rho_{db}^<\\
    &\quad+\xi\big[\rho_{si}^>\rho_{lk}^>-\rho_{si}^<\rho_{lk}^<\big][{{\wedge}}-{{\vee}}]_{ikef}(t) \mathcal{G}^{pp}_{efab}(t)\\
\end{aligned}
\end{equation}
To bring this into its final form, we collect the loss (${\vee}$) and gain (${\wedge}$) terms and introduce the $\mathfrak{L}$ tensors from the main text
\begin{equation*}
    \mathfrak{L}^\gtrless_{slab} = \rho_{sb}^\gtrless\rho_{la}^\gtrless, \qquad \mathfrak{L}_{slab} = \mathfrak{L}^>_{slab}-\mathfrak{L}^<_{slab}.
\end{equation*}
The first pair of density matrices in each line above is already of this form, while the second pair gives us $\rho^\gtrless_{ca}\rho^\gtrless_{db} = \mathfrak{L}^{\gtrless}_{dcab}$; a double transposition of the interaction tensor and the relabeling $c\leftrightarrow d$ then give every term the contraction structure of the recursion. The final result is
\begin{equation}
\begin{aligned}
    \relax[\partial_t\mathcal{G}^{pp}_{slab}(t)]_{\int}
    &=\quad i\mathfrak{L}_{slki}{\vee}_{kicd}\mathfrak{L}^{<}_{cdab} + i\mathfrak{L}^<_{slki}{\vee}_{kicd}\mathfrak{L}_{cdab}\\
    &\quad- i\mathfrak{L}_{slki}{\wedge}_{kicd}\mathfrak{L}^{>}_{cdab} - i\mathfrak{L}^>_{slki}{\wedge}_{kicd}\mathfrak{L}_{cdab}\\
    &\quad+\mathfrak{h}^{pp}_{slef} \mathcal{G}^{pp}_{efab}\\
    \mathfrak{h}^{pp}_{slab}&=\mathfrak{L}_{slki}[{{\wedge}}-{{\vee}}]_{kiab}\\
    &=\xi\mathfrak{h}^{pp}_{slba}\\
    &=\xi\mathfrak{h}^{pp}_{lsab}\\
\end{aligned}
\label{eq:SM_intfinal}
\end{equation}
The transposition (anti)symmetries of $\mathfrak{h}^{pp}$ quoted in the last two lines follow from the transposition (anti)symmetry of the interaction tensors, in the first case directly and in the second after relabeling the contracted pair $i \leftrightarrow k$ together with the identity $\mathfrak{L}_{lsik} = \mathfrak{L}_{slki}$.

\subsection{$L$ Term}
The second contribution to the time derivative comes from the explicit $t$ dependence of the first argument of the external bubble, $L_{slki}(t_+, z')$,
\begin{equation}
\relax[\partial_t\mathcal{G}^{pp}_{slab}(t)]_{L} = \int_{\mathcal{C}} dz' \left[ \partial_t L_{slki}(t_+,z')\right] \varepsilon^{-1}_{kiab}(z',t_-).
\end{equation}
It is here, and in the $\varepsilon^{-1}$ term below, that the GKBA Green's functions~\cite{GKBA_original,latini_charge_2014} enter the derivation explicitly.  For $t>t'$, as is the case here, the derivative of the Green's functions is approximated
\begin{equation*}
    \begin{aligned}
        \partial_t G^\gtrless(t,t') &\approx \xi\partial_t G^{R,\mathrm{MF}}(t,t')\rho^\gtrless(t')\\
        &= -i\xi h_o^{\rm MF}(t) G^{R,\mathrm{MF}}(t,t')\rho^\gtrless(t')\\
        &\approx  -ih_o^{\rm MF}(t) G^\gtrless(t,t').
    \end{aligned}
\end{equation*}
(Following the tilde convention of the main text, all GKBA-evaluated objects should carry tildes; we suppress them until the final result.) Using the definition of the pair bubble,
\begin{equation}
\partial_t L_{slki}(t_+,z') = i \left[\partial_t G_{si}(t_+, z')\right] G_{lk}(t_+, z') + i G_{si}(t_+, z') \left[\partial_t G_{lk}(t_+, z')\right].
\end{equation}
The coherent evolution terms close back onto the bubble, $\partial_t L_{slki}(t_+,z') = -ih^{\rm MF}_{o,sx}L_{xlki}(t_+,z') -ih^{\rm MF}_{o,lx}L_{sxki}(t_+,z')$, and since $h_o^{\rm MF}(t)$ carries no dependence on the integration variable, the $z'$ integral simply rebuilds $\mathcal{G}^{pp}$:
\begin{equation}
\relax[\partial_t\mathcal{G}^{pp}_{slab}(t)]_{L} = -ih^{\rm MF}_{o,sx} \mathcal{G}^{pp}_{xlab} -i h^{\rm MF}_{o,lx} \mathcal{G}^{pp}_{sxab}.
\label{eq:SM_Lterm}
\end{equation}
These are the coherent one-body drift terms acting on the first index pair of $\mathcal{G}^{pp}$.

\subsection{$\varepsilon^{-1}$ Term}
What remains is the contribution from the $t$ dependence of the second argument of $\varepsilon^{-1}(z', t_-)$,
\begin{equation}
    \relax[\partial_t\mathcal{G}^{pp}_{slab}(t)]_{\varepsilon} = \int_{\mathcal{C}} dz'\, L_{slki}(t_+,z')\, \partial_t\, \varepsilon^{-1}_{kiab}(z',t_-).
\end{equation}
Since the derivative acts on the \emph{second} argument, we expand $\varepsilon^{-1}$ with the left-grouped recursion of the main text,
\begin{equation}
    \varepsilon^{-1}(z', t_-) = \mathcal{X} * L + \varepsilon^{-1} * \mathcal{X} * L,
\end{equation}
where $*$ denotes contour convolution and the final $L$ of each term carries the argument $t_-$. The right-hand side depends on $t$ in two ways: through the argument $t_-$ of the closing bubble, and through the length of the contour over which the internal convolutions run. The derivative accordingly produces two types of terms, $[\partial_t\mathcal{G}^{pp}]_{\varepsilon} = [\partial_t\mathcal{G}^{pp}]_{\varepsilon,L} + [\partial_t\mathcal{G}^{pp}]_{\varepsilon,\int}$: \emph{$L$ terms}, in which $\partial_t$ hits the closing $L(\,\cdot\,, t_-)$, and \emph{boundary terms}, from differentiating the endpoint of the internal contour integrals.

\subsubsection*{$[\partial_t\mathcal{G}^{pp}]_{\varepsilon,L}$ Part}
Every term of the infinite series ends in the closing bubble, so these terms are of the form
\begin{equation}
    \int_{\mathcal{C}} dz'' \big( \dots \big)\, \partial_{t} L_{dcab}(z'', t_-).
\end{equation}
This time the derivative acts on the \emph{second} argument of the Green's functions inside $L$ and we have $t''<t$, therefore the GKBA gives
\begin{equation*}
    \begin{aligned}
        \partial_t G^\gtrless(t'',t) &\approx -\xi\partial_t \rho^{\gtrless}(t'')G^{A,\mathrm{MF}}(t'',t)\\
        &= -i\xi \rho^\gtrless(t'') G^{A,\mathrm{MF}}(t'',t) h^{{\rm MF}\dagger}_o(t)\\
        &\approx  i G^\gtrless(t'',t) h^{{\rm MF}\dagger}_o(t).
    \end{aligned}
\end{equation*}
Once again, these coherent terms close back onto the bubble: $\partial_t L_{dcab}(z'',t_-) = i L_{dcxb}(z'',t_-)\,h^{{\rm MF}\dagger}_{o,xa} + i L_{dcax}(z'',t_-)\,h^{{\rm MF}\dagger}_{o,xb}$. Resumming the series and contracting with the external bubble then rebuilds $\mathcal{G}^{pp}$, now dressed from the right:
\begin{equation}
\relax[\partial_t\mathcal{G}^{pp}_{slab}(t)]_{\varepsilon,L} = i\mathcal{G}^{pp}_{slxb}h^{{\rm MF}\dagger}_{o,xa} + i\mathcal{G}^{pp}_{slax}h^{{\rm MF}\dagger}_{o,xb}.
\label{eq:SM_epsL}
\end{equation}
These are the Hermitian-conjugate partners of the drift terms found in the $L$ term, acting on the second index pair of $\mathcal{G}^{pp}$.

\subsubsection*{$[\partial_t\mathcal{G}^{pp}]_{\varepsilon,\int}$ Part}
The bare term $\mathcal{X} * L$ produces no boundary contribution: its single integral is trivial over the delta functions in $\mathcal{X}$.
The boundary terms come entirely from the ladder term $\varepsilon^{-1} * \mathcal{X} * L$. There, one of the two internal integrals is completed by the vertex $\delta$ functions while the other remains free.  Differentiating the endpoint of the free integral evaluates its integrand at the turning point of the contour, i.e.\ at $(t^-)_\pm$, same as in the $\int$ term. Which of the two integrals is the free one depends on which contour argument of the vertex is collapsed first.  Since the result cannot depend on that choice, we perform the computation both ways as a consistency check on the vertex calculus. Below, $|_{\int}$ denotes the boundary part of the derivative and indices are suppressed (all contractions are nearest neighbor).

Collapsing the first contour argument of the $\mathcal{X}$ (the $z''$ integral) and evaluating the boundary derivative term of the remaining $z'''$ integral gives
\begin{equation}
\begin{aligned}
&\partial_t\Big|_{\int}\int_{\mathcal{C}}dz''dz'''\,\varepsilon^{-1}(z',z'')\mathcal{X}(z'',z''')L(z''',t_-)\\
=&\ \partial_t\Big|_{\int}\int_{\mathcal{C}}dz'''\,\Big[\varepsilon^{-1}(z',z''')\mathcal{X}^F(z''') + \varepsilon^{-1}(z',\bwz''')\bar{\mathcal{X}}^B(z''')\Big]L(z''',t_-)\\
=&\ \varepsilon^{-1}\big(z',(t^-)_-\big)\mathcal{X}^F(t_-)L\big((t^-)_-,t_-\big) + \varepsilon^{-1}\big(z',(t^-)_+\big)\bar{\mathcal{X}}^B(t_-)L\big((t^-)_-,t_-\big)\\ &\quad- \varepsilon^{-1}\big(z',(t^-)_+\big)\mathcal{X}^F(t_+)L\big((t^-)_+,t_-\big) - \varepsilon^{-1}\big(z',(t^-)_-\big)\bar{\mathcal{X}}^B(t_+)L\big((t^-)_+,t_-\big).
\end{aligned}
\end{equation}
In the second line we collapsed the $z''$ integral using the delta functions of $\mathcal{X}$.  The boundary evaluation then places the free variable $z'''$ at $(t^-)_-$ on the forward branch and at $(t^-)_+$ on the backward branch (with the relative minus sign coming from the direction of the contour orientation), and the mirrored argument $\bwz'''$ lands on the opposite branch.  We can then use the Keldysh symmetry of $\varepsilon^{-1}$, as well as evaluate the Keldysh components of $L$ to recover
\begin{equation}
\begin{aligned}
=&\ \varepsilon^{-1}\big(z',(t^-)_-\big)\Big[\big(\mathcal{X}^F(t_-)+\bar{\mathcal{X}}^B(t_-)\big)L^< - \big(\mathcal{X}^F(t_+)+\bar{\mathcal{X}}^B(t_+)\big)L^>\Big]\\
=&\ \varepsilon^{-1}\big(z',(t^-)_-\big)\Big[\big(\mathcal{X}^F+\bar{\mathcal{X}}^B\big)\big(L^<-L^>\big) \Big]\\
=&\ i\varepsilon^{-1}\big(z',(t^-)_-\big)\Big[\big({{\vee}}-{{\wedge}}\big)\big(L^<-L^>\big) \Big],
\end{aligned}
\end{equation}
where in the second line we use that the sum of the forward and backward interaction functions is branch-independent.

As a sanity check, we repeat the computation by first collapsing the second slot of the vertex (the $z'''$ integral), so that $z''$ is the free variable:
\begin{equation}
\begin{aligned}
&\partial_t\Big|_{\int}\int_{\mathcal{C}}dz''dz'''\,\varepsilon^{-1}(z',z'')\mathcal{X}(z'',z''')L(z''',t_-)\\
=&\ \partial_t\Big|_{\int}\int_{\mathcal{C}}dz''\,\varepsilon^{-1}(z',z'')\Big[\mathcal{X}^F(z'')L(z'',t_-) + \mathcal{X}^B(z'')L(\bwz'',t_-)\Big]\\
=&\ \varepsilon^{-1}\big(z',(t^-)_-\big)\Big[\mathcal{X}^F(t_-)L\big((t^-)_-,t_-\big) + \mathcal{X}^B(t_-)L\big((t^-)_+,t_-\big)\Big]\\ &\quad- \varepsilon^{-1}\big(z',(t^-)_+\big)\Big[\mathcal{X}^F(t_+)L\big((t^-)_+,t_-\big) + \mathcal{X}^B(t_+)L\big((t^-)_-,t_-\big)\Big]\\
=&\ \varepsilon^{-1}\big(z',(t^-)_-\big)\Big[\big(\mathcal{X}^F(t_-)- \mathcal{X}^B(t_+)\big)L^< - \big(\mathcal{X}^F(t_+) - \mathcal{X}^B(t_-)\big)L^>\Big]\\
=&\ \varepsilon^{-1}\big(z',(t^-)_-\big)\Big[\big(-i{\wedge}+i\vee\big)L^< - \big(-i{\wedge}+i\vee\big)L^>\Big]
\;=\; i\,\varepsilon^{-1}\big(z',(t^-)_-\big)\Big[\big(\vee-{\wedge}\big)\big(L^< - L^>\big)\Big],
\end{aligned}
\end{equation}
in agreement with the first computation, where the third equality again used the branch flip of the second argument of $\varepsilon^{-1}$. Note that branch independence arises slightly differently here, via the differences $\mathcal{X}^F(t_-) - \mathcal{X}^B(t_+) = \mathcal{X}^F(t_+) - \mathcal{X}^B(t_-) = i[\vee - \wedge]$, which can easily be seen as branch independent using the definitions in the main text.

It remains to contract the boundary term with the external bubble. The resulting integral, $\int_{\mathcal{C}} dz'\, L_{slki}(t_+,z')\,\varepsilon^{-1}_{kicd}\big(z',(t^-)_-\big)$, is again $\mathcal{G}^{pp}_{slcd}(t)$: the second argument of $\varepsilon^{-1}$ carries the later time throughout the integration region, so the infinitesimal shift may be dropped. Absorbing the two relative minus signs, $i(\vee-\wedge)(L^<-L^>) = i(\wedge-\vee)(L^>-L^<)$, the boundary contribution takes the form of $\mathcal{G}^{pp}$ multiplied by an equal-time kernel $\mathfrak{k}$,
\begin{equation}
\begin{aligned}
\relax[\partial_t\mathcal{G}^{pp}_{slab}(t)]_{\varepsilon,{\int}} &= \mathcal{G}^{pp}_{slcd}\,\mathfrak{k}_{cdab},\\
\mathfrak{k}_{cdab}&=i({\wedge}-\vee)_{cdef}\,(L^> - L^<)_{efab}(t,t)\\
&=({\wedge}-\vee)_{cdef}\,(\rho^>_{fa}\rho^>_{eb} - \rho^<_{fa}\rho^<_{eb})\\
&=\xi({\wedge}-\vee)_{cdfe}\,(\rho^>_{fa}\rho^>_{eb} - \rho^<_{fa}\rho^<_{eb})\\
&=\mathfrak{h}^{pp*}_{badc} = \mathfrak{h}^{pp*}_{abcd} = \mathfrak{h}^{pp\dagger}_{cdab}.
\end{aligned}
\end{equation}
In the second line we used the equal-time values $L^\gtrless_{efab}(t,t) = -i\rho^\gtrless_{eb}\rho^\gtrless_{fa}$; in the third, the single-pair transposition of the interaction tensor, costing one factor of $\xi$; the fourth line identifies the kernel as the adjoint of $\mathfrak{h}^{pp}$ in pair space, $A^\dagger_{slab} \equiv A^*_{absl}$, using the conjugation symmetry of ${\vee}$ and ${\wedge}$, together with the Hermiticity of $\rho^\gtrless$.
\begin{equation}
\relax[\partial_t\mathcal{G}^{pp}_{slab}(t)]_{\varepsilon,{\int}} = \mathcal{G}^{pp}_{slef}\,\mathfrak{h}^{pp\dagger}_{efab},
\label{eq:SM_epsint}
\end{equation}
the conjugate partner of the memory term $\mathfrak{h}^{pp}_{slef}\mathcal{G}^{pp}_{efab}$ found in the $\int$ term: interpreting the index pairs as matrix indices, the two combine into the Lyapunov-type dressing $\mathfrak{h}^{pp}\mathcal{G}^{pp} + \mathcal{G}^{pp}\mathfrak{h}^{pp\dagger}$.

\subsection{Final Equation of Motion}
Collecting the three contributions --- the boundary ($\int$) term, the $L$ term, and the two pieces of the $\varepsilon^{-1}$ term --- and restoring the tilde notation for the GKBA-evaluated objects, we arrive at a closed, time-local equation of motion,
\begin{equation}
\begin{aligned}
    \partial_t\tilde{\mathcal{G}}^{pp}_{slab}(t) &=-ih^{\rm MF}_{o,sx} \tilde{\mathcal{G}}^{pp}_{xlab} -i h^{\rm MF}_{o,lx} \tilde{\mathcal{G}}^{pp}_{sxab}\\
    &\quad+i\tilde{\mathcal{G}}^{pp}_{slxb}h^{{\rm MF}\dagger}_{o,xa} + i\tilde{\mathcal{G}}^{pp}_{slax}h^{{\rm MF}\dagger}_{o,xb}\\
    &\quad+ i\mathfrak{L}_{slki}{\vee}_{kicd}\mathfrak{L}^{<}_{cdab} + i\mathfrak{L}^<_{slki}{\vee}_{kicd}\mathfrak{L}_{cdab}\\
    &\quad- i\mathfrak{L}_{slki}{\wedge}_{kicd}\mathfrak{L}^{>}_{cdab} - i\mathfrak{L}^>_{slki}{\wedge}_{kicd}\mathfrak{L}_{cdab}\\
    &\quad+\mathfrak{h}^{pp}_{slef} \tilde{\mathcal{G}}^{pp}_{efab}+\tilde{\mathcal{G}}^{pp}_{slef}\mathfrak{h}^{pp\dagger}_{efab},\\
    \mathfrak{h}^{pp}_{slab}&=\mathfrak{L}_{slki}[{{\wedge}}-{{\vee}}]_{kiab},
\end{aligned}
\end{equation}
in exact agreement with the equation of motion quoted in the main text. The structure is transparent. The first two lines propagate the two-particle fluctuation coherently, with the mean-field single-particle open-system Hamiltonian matrix $h_o^{\rm MF}$ acting on the first index pair and $h_o^{{\rm MF}\dagger}$ on the second. The $\vee$ (loss) and $\wedge$ (gain) lines are inhomogeneous source terms, driving $\tilde{\mathcal{G}}^{pp}$ with scattering-in/scattering-out combinations of the pair densities. The last line dresses $\tilde{\mathcal{G}}^{pp}$ with the memory kernel in Lyapunov form, $\mathfrak{h}^{pp}\tilde{\mathcal{G}}^{pp} + \tilde{\mathcal{G}}^{pp}\mathfrak{h}^{pp\dagger}$. Every quantity on the right-hand side is local in time, so that, together with the equation of motion for the one-particle density matrix, the system closes without any history integral, and the propagation cost scales linearly in the final time, as in the closed-system G1--G2 scheme~\cite{G1_G2,Joost2020}.

\section{TPPX: RTDE Equations of Motion}
\label{sec:TPPXRTDE}
We now turn to the real-time Dyson equation (RTDE)~\cite{Reeves2024} for the retarded and lesser Green's functions, which gives access to the spectral features of the dissipative system. Their equations of motion contain the history integral $I_{sj}(t,t')$, and the goal of this section is to repeat the program of the previous sections for this object: write it exactly in terms of a two-time auxiliary quantity $\mathcal{F}^{pp}(t,t')$, and then show that $\mathcal{F}^{pp}$ obeys an equation of motion that is local in $t$ at fixed $t'$. The tools are the same: the single-argument decomposition of the interaction line, the Keldysh symmetry of $\varepsilon^{-1}$ [Eq.~\eqref{main-eq:KeldyshSymm} of the main text] in its second argument, and the endpoint formula Eq.~\eqref{eq:SM_endpoint}, together with the contour-reflection symmetry of the self-energy.

\subsection{History Integral}
For fixed $t'$, the history integrals of the retarded and lesser Green's functions, Eqs.~\eqref{main-eq:KBERI} and \eqref{main-eq:KBELI} of the main text, read
\begin{equation*}
I_{sj}(t,t') = \int_{t'}^{t} d\bar{t}\; \Sigma_{si}^R (t, \bar{t})\, G_{ij}^{R/<} (\bar{t}, t')
+ \int_{0}^{t'} d\bar{t}\, \big[ \Sigma_{si}^>(t, \bar{t})\, G^<_{ij}(\bar{t}, t') - \Sigma_{si}^<(t, \bar{t})\, G^>_{ij}(\bar{t}, t') \big],
\end{equation*}
where the superscript $R/<$ denotes $G^R$ for the retarded and $G^<$ for the lesser function, and the second integral is present only for the lesser function. Since $\bar{t} < t$ throughout both integration regions, only the greater and lesser components of the self-energy are needed, with $\Sigma^R(t,\bar{t}) = \Sigma^>(t,\bar{t}) - \Sigma^<(t,\bar{t})$.

Before expanding the self-energy, a choice of argument order is required. In $\Sigma^\gtrless_{si}(t,\bar{t})$ the later time $t$ sits at the \emph{first} argument, whereas in $T^c = \varepsilon^{-1}\mathcal{X}$ the bare interaction vertex sits at the \emph{second} argument: expanding in this form would leave the vertex functions inside the $\bar{t}$ integral, where they cannot be factored out. We cure this by moving the later time to the second argument with the contour-reflection symmetry of the self-energy, Eq.~\eqref{main-eq:Greflectsymm} of the main text, $\Sigma_{ij}(z,z') = -\Sigma^*_{ji}(\bwz',\bwz)$, so that the bare vertex is evaluated at the external time $t$. In components,
\begin{equation*}
    \Sigma^{>}_{si}(t, \bar{t}) = -\big[\Sigma^{>}_{is}(\bar{t}, t)\big]^*, \qquad
    \Sigma^{<}_{si}(t, \bar{t}) = -\big[\Sigma^{<}_{is}(\bar{t}, t)\big]^*,
\end{equation*}
and the self-energy on the right-hand side is $\Sigma_{is}(\bar{z},z) = 2i\,T^c_{liks}(\bar{z},z)\,G_{kl}(z,\bar{z})$, with the later time $t$ carried by $z$. Now we expand $T^c = \varepsilon^{-1}\mathcal{X}$, with the internal argument $\bar{\bar{z}}$ integrated over the contour,
\begin{equation}
\Sigma_{is}(\bar{z},z) = 2i \int_{\mathcal{C}} d\bar{\bar{z}}\; \varepsilon^{-1}_{liab}(\bar{z}, \bar{\bar{z}})\, \mathcal{X}_{abks}(\bar{\bar{z}}, z)\, G_{kl}(z, \bar{z}).
\end{equation}

The $\bar{\bar{z}}$ integral, now over the first slot of $\mathcal{X}$, can be done exactly using the $\delta$ functions of Eq.~\eqref{main-eq:Xdecomp1} of the main text
\begin{equation}
\Sigma_{is}(\bar{z},z) = 2i \Big[ \varepsilon^{-1}_{liab}(\bar{z}, z)\, \mathcal{X}^{F}_{abks}(z) + \varepsilon^{-1}_{liab}(\bar{z}, \bwz)\, \bar{\mathcal{X}}^{B}_{abks}(z) \Big] G_{kl}(z, \bar{z}).
\end{equation}

The same mechanism as in the G1--G2 derivation now operates. The second argument of $\varepsilon^{-1}$ carries the latest time $t$, so, by the Keldysh symmetry of $\varepsilon^{-1}$ in its second argument, Eq.~\eqref{main-eq:epsinvKeldysh2} of the main text, its branch is immaterial: $\varepsilon^{-1}_{liab}(\bar{z}, \bwz) = \varepsilon^{-1}_{liab}(\bar{z}, z)$. The branch-dependent vertex functions then combine into the branch-independent sum, which carries only the external time:
\begin{equation*}
\Sigma_{is}(\bar{z},z) = 2i\, \varepsilon^{-1}_{liab}(\bar{z}, z) \left[ \mathcal{X}^F + \bar{\mathcal{X}}^B \right]_{abks}(t)\, G_{kl}(z, \bar{z}).
\end{equation*}
The Keldysh components follow from the branch of the earlier argument $\bar{z} = \bar{t}_\pm$, with $z$ on the opposite branch,
\begin{equation}
\begin{aligned}
\Sigma^{>}_{is}(\bar{t},t) &= 2i\, \varepsilon^{-1,>}_{liab}(\bar{t}, t) \left[ \mathcal{X}^F + \bar{\mathcal{X}}^B \right]_{abks}(t)\, G^{<}_{kl}(t, \bar{t}),\\
\Sigma^{<}_{is}(\bar{t},t) &= 2i\, \varepsilon^{-1,<}_{liab}(\bar{t}, t) \left[ \mathcal{X}^F + \bar{\mathcal{X}}^B \right]_{abks}(t)\, G^{>}_{kl}(t, \bar{t}),
\end{aligned}
\end{equation}
where $\varepsilon^{-1,\gtrless}(\bar{t},t) \equiv \varepsilon^{-1}(\bar{t}_\pm, z)$ are the Keldysh components of $\varepsilon^{-1}$, whose second argument carries the later time.

Finally, we undo the reflection. Complex conjugation reverses the index string of the branch-independent sum, $\big[\mathcal{X}^F + \bar{\mathcal{X}}^B\big]^*_{abks} = -\big[\mathcal{X}^F + \bar{\mathcal{X}}^B\big]_{ksab}$, by the conjugation symmetries of ${\vee}$ and ${\wedge}$ and a double transposition, and the lesser and greater Green's functions obey $\big[G^\lessgtr_{kl}(t,\bar{t})\big]^* = -G^\lessgtr_{lk}(\bar{t},t)$. These two minus signs cancel each other, and the sign of the reflection cancels the one from conjugating the prefactor $2i$. After relabeling $k\leftrightarrow l$ the components take the form $\Sigma^\gtrless_{si}(t,\bar{t}) = 2i\big[\mathcal{X}^F + \bar{\mathcal{X}}^B\big]_{lsab}(t)\,\Lambda^{pp,\gtrless}_{abli}(t,\bar{t})$, where $\Lambda^{pp,\gtrless}(t,\bar{t}) \equiv \Lambda^{pp}(t_\pm,\bar{t}_\mp)$ are the Keldysh components of the contour function
\begin{equation}
\Lambda^{pp}_{abli}(z,\bar{z}) \equiv \big[\varepsilon^{-1}_{kiab}(\bar{\zeta},z)\big]^*\, G_{kl}(\bar{z},z).
\label{eq:SM_Lambda}
\end{equation}
For $t>\bar{t}$, $\Lambda^{pp}$ is independent of the branch of $z$, by the Keldysh symmetry of $\varepsilon^{-1}$ in its second argument and of $G$, so the retarded component $\Sigma^R$ carries $\Lambda^{pp,R}(t,\bar{t}) \equiv \theta(t-\bar{t})\big[\Lambda^{pp,>}(t,\bar{t}) - \Lambda^{pp,<}(t,\bar{t})\big]$. Inserting these into the history integrals, we obtain
\begin{equation}
I_{sj}(t,t') = 2 \left[ \mathcal{X}^F + \bar{\mathcal{X}}^B \right]_{lsab}(t)\, \mathcal{F}^{pp}_{ablj}(t, t'),
\label{eq:SM_IRfinal}
\end{equation}
where we have defined the two-time object
\begin{equation}
\begin{aligned}
\mathcal{F}^{pp}_{ablj}(t, t') &= i \int_{t'}^{t} d\bar{t}\, \Lambda^{pp,R}_{abli}(t,\bar{t})\, G_{ij}^{R/<}(\bar{t}, t')\\
&\quad + i \int_{0}^{t'} d\bar{t}\, \big[\Lambda^{pp,>}_{abli}(t,\bar{t})\, G^<_{ij}(\bar{t},t') - \Lambda^{pp,<}_{abli}(t,\bar{t})\, G^>_{ij}(\bar{t},t')\big],
\end{aligned}
\label{eq:SM_Fdef}
\end{equation}
where, as in the history integral, the second integral is present only for the lesser function.

Compared with $\mathcal{G}^{pp}$, this object has visibly less symmetry: one of its Green's-function legs is anchored at $t'$ rather than $t$, so neither the last index pair nor the conjugation relations of $\mathcal{G}^{pp}$ survive. What does survive is the transposition (anti)symmetry of the first pair, inherited from $\varepsilon^{-1}_{kiab} = \xi\varepsilon^{-1}_{kiba}$ (in the left-grouped recursion, the double transposition of the closing $L$ passes on that of the vertex):
\begin{equation*}
    \mathcal{F}^{pp}_{ablj}(t,t') = \xi \mathcal{F}^{pp}_{balj}(t,t').
\end{equation*}

\subsection{Equation of Motion for $\mathcal{F}^{pp}$}
The next step is to find an EOM for $\mathcal{F}^{pp}$. According to Eq.~\eqref{eq:SM_Fdef}, $\mathcal{F}^{pp}$ depends on $t$ in three distinct ways: through the upper limit of the first $\bar{t}$ integral, through the second argument of the Green's function $G_{kl}(\bar{z},z)$ in $\Lambda^{pp}$, and through the second argument of $\varepsilon^{-1}_{kiab}(\bar{\zeta},z)$ in $\Lambda^{pp}$ --- the same argument that was differentiated in the $\varepsilon^{-1}$ term of the G1--G2 derivation. The Green's functions $G_{ij}(\bar{t},t')$ carry no $t$ dependence, and $t'$ is a spectator throughout. The time derivative accordingly splits into three terms,
\begin{equation}
    \partial_t\mathcal{F}^{pp}_{ablj}(t,t') = [\partial_t\mathcal{F}^{pp}_{ablj}(t,t')]_{\int} + [\partial_t\mathcal{F}^{pp}_{ablj}(t,t')]_{G} + [\partial_t\mathcal{F}^{pp}_{ablj}(t,t')]_{\varepsilon},
\end{equation}
which we evaluate in turn.

\subsection{$\int$ Term}
Differentiating the upper limit of the first integral of Eq.~\eqref{eq:SM_Fdef} simply evaluates its integrand at $\bar{t} = t^-$; the second integral has fixed limits. There is no two-branch boundary structure here, because the branch assignments are already encoded in the lesser and greater components of $\Lambda^{pp}$:
\begin{equation}
\begin{aligned}
\relax[\partial_t \mathcal{F}^{pp}_{ablj}(t, t')]_{\int} &= i\,\Lambda^{pp,R}_{abli}(t,t^-)\, G^{R/<}_{ij}(t,t')\\
&= i \left\{ \big[\varepsilon^{-1,>}_{kiab}(t^-, t)\big]^*\, G_{kl}^<(t, t) - \big[\varepsilon^{-1,<}_{kiab}(t^-, t)\big]^*\, G_{kl}^>(t, t) \right\} G_{ij}^{R/<}(t, t'),
\end{aligned}
\end{equation}
where the infinitesimal shift is retained wherever equal-time components still need to be disambiguated. The equal-time objects $\big[\varepsilon^{-1,\gtrless}(t^-,t)\big]^*$ then follow from the endpoint formula, Eq.~\eqref{eq:SM_endpoint}, by complex conjugation term by term. The interaction components conjugate with a mirrored branch label and a reversed index string, $\mathcal{X}^{F*}_{kidc}(t_\pm) = \mathcal{X}^F_{dcki}(t_\mp)$ and $\mathcal{X}^{B*}_{kidc}(t_\pm) = \bar{\mathcal{X}}^B_{dcki}(t_\mp)$, the bubbles as $L^{\gtrless*}_{dcab}(t,t) = i\mathfrak{L}^\gtrless_{abdc}$, and the correlator as $\mathcal{G}^{pp*}_{dcab} = -\mathcal{G}^{pp}_{abdc}$:
\begin{equation}
\big[\varepsilon^{-1,\gtrless}_{kiab}(t^-,t)\big]^*
= i \mathfrak{L}^\gtrless_{abdc}\, \mathcal{X}_{dcki}^F(t_\mp)
+ i \mathfrak{L}^\lessgtr_{abdc}\, \bar{\mathcal{X}}_{dcki}^B(t_\mp)
- \mathcal{G}^{pp}_{abdc}(t)\left[ \mathcal{X}^F + \bar{\mathcal{X}}^B \right]_{dcki}(t),
\label{eq:SM_endpointconj}
\end{equation}
with the upper (lower) of the two Keldysh component symbols read together with the upper (lower) branch label, and $\mathfrak{L}^\gtrless_{abdc} = \rho^\gtrless_{ac}\rho^\gtrless_{bd}$.

Inserting Eq.~\eqref{eq:SM_endpointconj} into the boundary term, and evaluating the remaining equal-time Green's functions, $G^\gtrless_{kl}(t,t) = -i\xi\rho^\gtrless_{kl}$, gives
\begin{equation}
\begin{aligned}
\relax[\partial_t \mathcal{F}^{pp}_{ablj}(t, t')]_{\int}
&= -i\xi \Big\{ \mathfrak{L}^<_{abdc}\, \mathcal{X}_{dcki}^{F}(t_+)\, \rho_{kl}^> - \mathfrak{L}^>_{abdc}\, \mathcal{X}_{dcki}^{F}(t_-)\, \rho_{kl}^< \\
&\qquad\quad + \mathfrak{L}^>_{abdc}\, \bar{\mathcal{X}}_{dcki}^{B}(t_+)\, \rho_{kl}^> - \mathfrak{L}^<_{abdc}\, \bar{\mathcal{X}}_{dcki}^{B}(t_-)\, \rho_{kl}^< \\
&\qquad\quad + i\,\mathcal{G}^{pp}_{abef}(t)\left[ \mathcal{X}^F + \bar{\mathcal{X}}^B \right]_{efki}(t) \big[\rho_{kl}^>-\rho_{kl}^<\big] \Big\}\, G^{R/<}_{ij}(t,t'),
\end{aligned}
\end{equation}
where all equal-time quantities are evaluated at $t$. We can simplify by explicitly writing $\mathcal{X}$ in terms of $\vee$ and $\wedge$, giving

\begin{equation}
\begin{aligned}
\relax[\partial_t \mathcal{F}^{pp}_{ablj}(t, t')]_{\int}
&= \xi\Big\{ \mathfrak{L}_{abdc}\,{\vee}_{dcki}\,\rho^<_{kl} + \mathfrak{L}^<_{abdc}\,{\vee}_{dcki}\,(\rho^>-\rho^<)_{kl} \\
&\qquad - \mathfrak{L}_{abdc}\,{\wedge}_{dcki}\,\rho^>_{kl} - \mathfrak{L}^>_{abdc}\,{\wedge}_{dcki}\,(\rho^>-\rho^<)_{kl} \\
&\qquad - i\,\mathcal{G}^{pp}_{abef}\left[\wedge-\vee\right]_{efki}\,(\rho^>-\rho^<)_{kl} \Big\}\, G^{R/<}_{ij}(t,t').
\end{aligned}
\end{equation}
Both bracketed combinations display the scattering-in/scattering-out structure of the G1--G2 equations, with one important difference: the second pair tensor $\mathfrak{L}$ is replaced by a single density $\rho^\lessgtr_{kl}$, contracted into $G^{R/<}$.  This arises from the fact that one leg of $\mathcal{F}^{pp}$ is evaluated at $t'$. Finally, the difference factors collapse through the exact equal-time (anti)commutation relation, $(\rho^> - \rho^<)_{kl} = \xi\delta_{kl}$.  The result is
\begin{equation}
\begin{aligned}
\relax[\partial_t \mathcal{F}^{pp}_{ablj}(t, t')]_{\int}
&= \Big\{ \mathfrak{L}^<_{abdc}\,{\vee}_{dcli} - \mathfrak{L}^>_{abdc}\,{\wedge}_{dcli}
+ \xi\,\mathfrak{L}_{abdc}\big[{\vee}_{dcki}\,\rho^<_{kl} - {\wedge}_{dcki}\,\rho^>_{kl}\big]\\
&\qquad - i\,\mathcal{G}^{pp}_{abef}\left[\wedge-\vee\right]_{efli} \Big\}\, G^{R/<}_{ij}(t,t'),
\end{aligned}
\end{equation}
which is equivalent to the source terms in the main text.

\subsection{$\varepsilon^{-1}$ Term}
Next we evaluate the contribution from the $t$ dependence of the second argument of $\varepsilon^{-1}_{kiab}(\bar{\zeta},z)$ in $\Lambda^{pp}$,
\begin{equation}
\begin{aligned}
\relax[\partial_t\mathcal{F}^{pp}_{ablj}(t,t')]_{\varepsilon} &= i \int_{t'}^{t} d\bar{t}\, \big[\partial_t\Lambda^{pp,R}_{abli}(t,\bar{t})\big]_{\varepsilon}\, G_{ij}^{R/<}(\bar{t}, t')\\
&\quad + i \int_{0}^{t'} d\bar{t}\, \Big\{\big[\partial_t\Lambda^{pp,>}_{abli}(t,\bar{t})\big]_{\varepsilon}\, G^<_{ij}(\bar{t},t') - \big[\partial_t\Lambda^{pp,<}_{abli}(t,\bar{t})\big]_{\varepsilon}\, G^>_{ij}(\bar{t},t')\Big\}.
\end{aligned}
\end{equation}

In $\Lambda^{pp}(z,\bar{z})$ the first argument of $\varepsilon^{-1}$ is $\bar{\zeta}$, at the earlier time $\bar{t}$ on either branch, and the second argument $z$ carries the latest time $t$. By the Keldysh symmetry of $\varepsilon^{-1}$, it therefore suffices to differentiate $\varepsilon^{-1}(\bar{z}, t_-)$ for a generic first argument $\bar{z} = \bar{t}_\pm$. This is exactly the derivative evaluated in the $\varepsilon^{-1}$ term of the G1--G2 derivation, where the first argument $z'$ was an earlier contour point that was integrated only at the very end, against the external bubble. Expanding with the left-grouped recursion, $\varepsilon^{-1} = \mathcal{X} * L + \varepsilon^{-1} * \mathcal{X} * L$, in which the differentiated argument enters only through the closing bubble, the derivative splits into \emph{$L$ terms}, in which $\partial_t$ hits the closing $L(\,\cdot\,,t_-)$, and \emph{boundary terms}, from the endpoint of the internal contour integrals,
\begin{equation}
\relax[\partial_t\mathcal{F}^{pp}_{ablj}(t,t')]_{\varepsilon} = [\partial_t\mathcal{F}^{pp}_{ablj}(t,t')]_{\varepsilon,L} + [\partial_t\mathcal{F}^{pp}_{ablj}(t,t')]_{\varepsilon,\int}.
\end{equation}

\subsubsection*{$[\partial_t\mathcal{F}^{pp}]_{\varepsilon,L}$ Part}
The resummation argument of the G1--G2 section applies without change.  Replacing $L \to \partial_t L$ in the closing slot of every term of the ladder series rebuilds $\varepsilon^{-1}$, dressed from the right, as in Eq.~\eqref{eq:SM_epsL} before the contraction with the external bubble:
\begin{equation}
\partial_t\varepsilon^{-1}_{kiab}(\bar{z},t_-)\big|_{L} = i\,\varepsilon^{-1}_{kixb}(\bar{z},t_-)\,h^{{\rm MF}\dagger}_{o,xa}(t) + i\,\varepsilon^{-1}_{kiax}(\bar{z},t_-)\,h^{{\rm MF}\dagger}_{o,xb}(t).
\end{equation}

By the Keldysh symmetry in the second argument, the same drift acts on all of $\Lambda^{pp}$, and complex conjugation, $\big(h^{{\rm MF}\dagger}_{o,xa}\big)^* = h^{\rm MF}_{o,ax}$, turns it into a forward drift,
\begin{equation}
\big[\partial_t \Lambda^{pp}_{abli}(z,\bar{z})\big]_{\varepsilon,L} = -ih^{\rm MF}_{o,ax}(t)\,\Lambda^{pp}_{xbli}(z,\bar{z}) - ih^{\rm MF}_{o,bx}(t)\,\Lambda^{pp}_{axli}(z,\bar{z}),
\end{equation}
and reinserting into Eq.~\eqref{eq:SM_Fdef} rebuilds $\mathcal{F}^{pp}$:
\begin{equation}
\relax[\partial_t\mathcal{F}^{pp}_{ablj}(t, t')]_{\varepsilon,L} = -i h^{\rm MF}_{o,ax}(t)\, \mathcal{F}^{pp}_{xblj}(t,t') -i h^{\rm MF}_{o,bx}(t)\, \mathcal{F}^{pp}_{axlj}(t,t').
\end{equation}

\subsubsection*{$[\partial_t\mathcal{F}^{pp}]_{\varepsilon,\int}$ Part}
As in the G1--G2 derivation, the bare term of the recursion produces no boundary contribution (its single internal integral is completed by the vertex $\delta$ functions), and in the ladder term, one internal integral is completed while the other remains free. The boundary evaluation of the free integral at $(t^-)_\pm$ was carried out there, collapsing the vertex in both orders as a consistency check, with the result $\varepsilon^{-1}_{kicd}\big(\bar{z},(t^-)_-\big)\,\mathfrak{k}_{cdab}$, $\mathfrak{k}_{cdab} = \mathfrak{h}^{pp\dagger}_{cdab}$. Since $\bar{t}<t$, the second argument of $\varepsilon^{-1}$ carries the later time and the infinitesimal shift may be dropped:
\begin{equation}
\partial_t\varepsilon^{-1}_{kiab}(\bar{z},t_-)\big|_{\rm bdy} = \varepsilon^{-1}_{kicd}(\bar{z},t_-)\,\mathfrak{h}^{pp\dagger}_{cdab}(t).
\end{equation}

What remains is to undo the conjugation. Complex conjugation turns the kernel back into $\mathfrak{h}^{pp}$, now acting from the left, on all of $\Lambda^{pp}$:
\begin{equation}
\big[\partial_t\Lambda^{pp}_{abli}(z,\bar{z})\big]_{\varepsilon,\int} = \mathfrak{h}^{pp}_{abcd}(t)\,\Lambda^{pp}_{cdli}(z,\bar{z}).
\end{equation}

Reinserting into Eq.~\eqref{eq:SM_Fdef} rebuilds $\mathcal{F}^{pp}_{cdlj}$:
\begin{equation}
\relax[\partial_t\mathcal{F}^{pp}_{ablj}(t, t')]_{\varepsilon,{\int}} = \mathfrak{h}^{pp}_{abcd}(t)\,\mathcal{F}^{pp}_{cdlj}(t,t').
\end{equation}

This is the RTDE counterpart of the $\mathfrak{h}^{pp}$-dressing of $\mathcal{G}^{pp}$: the memory kernel acts on the first index pair of $\mathcal{F}^{pp}$, the one anchored at the equal-time side of the object. It is the complex conjugate of the kernel term $\mathcal{G}^{pp}\mathfrak{h}^{pp\dagger}$ of the G1--G2 equation, the term generated by the same argument of $\varepsilon^{-1}$.

\subsection{$G$ Term}
The last contribution comes from the $t$ dependence of the Green's function $G_{kl}(\bar{z},z)$ in $\Lambda^{pp}$. The derivative acts on its \emph{second} argument, and using the exact same arguments as in the G1--G2 derivation, we get a factor of $ih^{{\rm MF}\dagger}_o(t)$ on all of $\Lambda^{pp}$.  This additional factor is not dependent on the integration variable $\bar{t}$ and thus can be pulled out of both integrals.  The remaining terms exactly rebuild $\mathcal{F}^{pp}$ :
\begin{equation}
\begin{aligned}
    \big[\partial_t\Lambda^{pp}_{abli}(z,\bar{z})\big]_{G} &= \big[\varepsilon^{-1}_{kiab}(\bar{\zeta},z)\big]^*\, \partial_t G_{kl}(\bar{z},z) = i\,\Lambda^{pp}_{abxi}(z,\bar{z})\, h^{{\rm MF}\dagger}_{o,xl}(t),\\
    \relax[\partial_t\mathcal{F}^{pp}_{ablj}(t,t')]_{G} &= i\,\mathcal{F}^{pp}_{abxj}(t,t')\, h^{{\rm MF}\dagger}_{o,xl}(t).
\end{aligned}
\end{equation}

\subsection{Final Equation of Motion}
Collecting the three contributions --- the boundary ($\int$) term, the two pieces of the $\varepsilon^{-1}$ term, and the $G$ term --- and restoring the tilde notation for the GKBA-evaluated objects, we arrive at a closed system for the retarded and lesser Green's functions: at fixed $t'$, $G^{R/<}$ is propagated in $t$ alongside the auxiliary object $\tilde{\mathcal{F}}^{pp}$, whose equation of motion is local in $t$,
\begin{equation}
\begin{aligned}
        \partial_tG^{R/<}_{sj}(t, t^{\prime})&=-ih^{\rm MF}_{o,sx}(t)\,G_{xj}^{R/<}(t, t^{\prime})-iI_{sj}(t,t'),\\
        I_{sj}(t,t')&= 2 \left[ \mathcal{X}^F + \bar{\mathcal{X}}^B \right]_{lsab}(t)\, \tilde{\mathcal{F}}^{pp}_{ablj}(t, t'),\\
        \partial_t\tilde{\mathcal{F}}^{pp}_{ablj}(t,t') &= -i h^{\rm MF}_{o,ax}\, \tilde{\mathcal{F}}^{pp}_{xblj} -i h^{\rm MF}_{o,bx}\, \tilde{\mathcal{F}}^{pp}_{axlj} + i \tilde{\mathcal{F}}^{pp}_{abxj}\, h^{{\rm MF}\dagger}_{o,xl}\\
        &\quad+ \Big\{ \mathfrak{L}^<_{abdc}\,{\vee}_{dcli} - \mathfrak{L}^>_{abdc}\,{\wedge}_{dcli}
        + \xi\,\mathfrak{L}_{abdc}\big[{\vee}_{dcki}\,\rho^<_{kl} - {\wedge}_{dcki}\,\rho^>_{kl}\big]\Big\}\, G^{R/<}_{ij}\\
        &\quad+ \mathcal{Z}^{pp,F}_{ablj} + \mathcal{Z}^{pp,G}_{ablj},\\
        \mathcal{Z}^{pp,F}_{ablj} &= \mathfrak{h}^{pp}_{abcd}\,\tilde{\mathcal{F}}^{pp}_{cdlj},\\
        \mathcal{Z}^{pp,G}_{ablj} &= - i\,\tilde{\mathcal{G}}^{pp}_{abef}[{\wedge}-{\vee}]_{efli}\, G^{R/<}_{ij},
    \end{aligned}
    \label{eq:TPP_RTDE_FINALEOM}
\end{equation}
where all quantities on the right-hand side are evaluated at time $t$ except $\tilde{\mathcal{F}}^{pp}$ and $G^{R/<}$, which carry $(t,t')$. The 2B approximation is obtained by setting $\mathcal{Z}^{pp,F} = \mathcal{Z}^{pp,G} = 0$. The two components differ only in their initial conditions, retarded (first line) and lesser (second line),
\begin{equation}
\begin{aligned}
G^R(t'^+,t') &= -i, & \tilde{\mathcal{F}}^{pp}(t',t') &= 0,\\
G^<(t',t') &= -i\xi\rho(t'), & \tilde{\mathcal{F}}^{pp}_{ablj}(t',t') &= -\xi\tilde{\mathcal{G}}^{pp}_{ablj}(t').
\end{aligned}
\label{eq:SM_TPPRTDEIC}
\end{equation}
The retarded initial condition of $\tilde{\mathcal{F}}^{pp}$ follows from Eq.~\eqref{eq:SM_Fdef} at $t = t'$, where the first integral vanishes and the second is absent. For the lesser function the second integral survives. There $t'$ is the latest time, so by the Keldysh symmetry $\Lambda^{pp,<}(t',\bar{t}) = \Lambda^{pp}(t'_+,\bar{t}_+)$ and $G^>(\bar{t},t') = G(\bar{t}_+,t'_+)$, and the two terms combine into a single integral over the contour of length $t'$,
\begin{equation}
\mathcal{F}^{pp}_{ablj}(t',t') = i\int_{\mathcal{C}} d\bar{z}\, \Lambda^{pp}_{abli}(t'_+,\bar{z})\, G_{ij}(\bar{z},t'_+) = i\int_{\mathcal{C}} d\bar{z}\, \big[\varepsilon^{-1}_{kiab}(\bar{\zeta},t'_+)\big]^*\, G_{kl}(\bar{z},t'_+)\, G_{ij}(\bar{z},t'_+).
\end{equation}
The reflection symmetry of $G$, applied to both Green's functions (the two minus signs cancel), gives $G_{kl}(\bar{z},t'_+)G_{ij}(\bar{z},t'_+) = iL^*_{jlki}(t'_-,\bar{\zeta})$. Substituting $\bar{z}\to\bar{\zeta}$, which costs one minus sign, and moving the latest-time arguments to the opposite branch by the Keldysh symmetry, we recognize the definition of $\mathcal{G}^{pp}$, Eq.~\eqref{eq:SM_Gdef},
\begin{equation}
\mathcal{F}^{pp}_{ablj}(t',t') = \Big[\int_{\mathcal{C}} dz'\, L_{jlki}(t'_+,z')\, \varepsilon^{-1}_{kiab}(z',t'_-)\Big]^* = \mathcal{G}^{pp*}_{jlab}(t') = -\xi\mathcal{G}^{pp}_{ablj}(t'),
\end{equation}
where the last step uses the symmetries of $\mathcal{G}^{pp}$, Eq.~\eqref{main-eq:TPPG2Symm} of the main text. The Green's functions of the second integral of Eq.~\eqref{eq:SM_Fdef} carry times before $t'$; taking them at the GKBA level, as in the G1--G2 history integral, turns $\mathcal{G}^{pp}$ into $\tilde{\mathcal{G}}^{pp}$. In the 2B approximation the lesser initial condition keeps its form, with $\tilde{\mathcal{G}}^{pp}$ the 2B correlator, even though $\mathcal{Z}^{pp,G}$ is absent.

\section{m$GW$: Counting the $GW$ and $T^{ph}$ Diagrams}
\label{sec:mGWcounting}
\begin{figure}[!htbp]
    \centering
    \includegraphics[width=\linewidth]{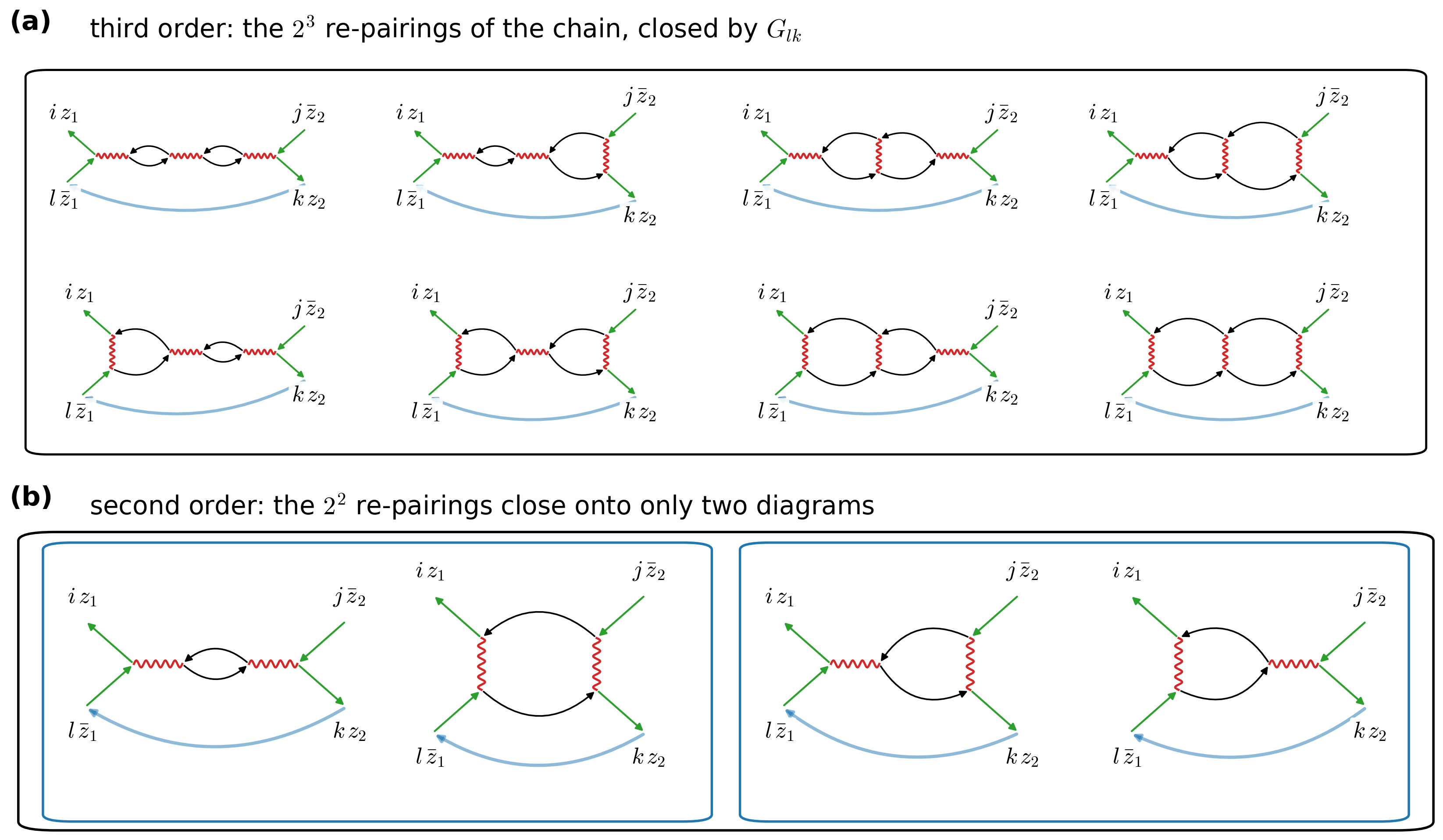}
    \caption{Particle--hole chain diagrams of $W_{ikjl}(z_1,z_2,\bar z_2,\bar z_1)$ and their self-energy closures by $G_{lk}(\bar z_1,z_2)$ (blue). Each interaction line is drawn either along the chain or across it as a rung of a particle--hole ladder (a re-pairing of the line). Within each black box the open diagrams are equal as four-point functions.
    (a) Third order: the $2^3$ re-pairings of the chain. Their closures are eight distinct skeleton self-energy diagrams of equal value, the third-order m$GW$ self-energy diagrams. The first diagram is the $GW$ chain of polarization bubbles, the last the particle--hole ladder $T^{ph}$.
    (b) Second order: the $2^2$ re-pairings. Each blue box encloses two open diagrams that become topologically equivalent once closed (in the sense of Ref.~\cite{SvL2013} and FR1): left, the chain and the ladder, which close onto the direct second-order diagram; right, the two mixed re-pairings, which close onto the exchange diagram. Keeping both copies would violate (FR1) of the main text.}
    \label{fig:mGWrepair}
\end{figure}
Figure~\ref{fig:mGWrepair}(a) shows the third-order particle--hole chain diagrams: three bare interaction lines joined only by particle--hole pairs of Green's functions, with external legs $W_{ikjl}(z_1,z_2,\bar z_2,\bar z_1)$. Each interaction line can be drawn along the chain or across it, as a rung of a particle--hole ladder; we call the change from one drawing to the other a re-pairing of the line.  All eight diagrams of Fig.~\ref{fig:mGWrepair}(a) are equal as four-point functions. Re-pairing one interaction line costs a factor $\xi$ from the transposition (anti)symmetry $\mathcal{X}_{iklj}(z,\bar z) = \xi\,\mathcal{X}_{ikjl}(z,\bar z)$ and changes the number of loops by one, which costs a second factor $\xi$ in (FR2). The first and the last diagram are the Coulomb diagrams of the $GW$ approximation (a chain of polarization bubbles) and of the particle--hole $T$-matrix $T^{ph}$ (a particle--hole ladder). For the Coulomb interaction they are different diagrams. For the interaction line $\mathcal{X}$ they are equal, so in this theory the $GW$ and the $T^{ph}$ approximations are equivalent.

\textbf{The modified screened interaction.}
Each of the $n$ lines of an $n$th-order chain can be re-paired, so at order $n$ there are $2^n$ equal-valued diagrams, those of Fig.~\ref{fig:mGWrepair}(a) for $n=3$. We define $W$ as their sum at every order $n$,
\begin{equation}
    \begin{aligned}
        W_{ikjl}(z_1,z_2,\bar z_2,\bar z_1) &= \sum_{n\geq1}\;\sum_{\text{$2^n$ re-pairings}} \big[\text{diagram}\big]_{ikjl}(z_1,z_2,\bar z_2,\bar z_1)\\
        &= \sum_{n\geq1}\;2^n \big[\text{diagram}\big]_{ikjl}(z_1,z_2,\bar z_2,\bar z_1)
    \end{aligned}
    \label{eq:mGWcount_def}
\end{equation}
The standard $GW$ approximation~\cite{SvL2013} keeps only the chain itself, without the factor $2^n$; the modified $GW$ approximation (m$GW$) we have just introduced keeps all $2^n$ diagrams.

The self-energy diagrams are obtained by closing $W$ with a single Green's function from the outgoing leg at one end to the incoming leg at the other, $G_{lk}(\bar z_1,z_2)$, with a factor $i$. This is the only admissible closure. Joining the two legs at the same end closes the end interaction line on itself. This produces a mean-field-dressed tadpole, which the self-consistent mean field already contains. The admissible closure looks like a Fock (exchange) diagram when drawn on the chain (first diagram of Fig.~\ref{fig:mGWrepair}(a)) and like a Hartree (loop) diagram when drawn on the ladder (last diagram of Fig.~\ref{fig:mGWrepair}(a)).  At third order the eight closures of Fig.~\ref{fig:mGWrepair}(a) are eight distinct skeleton self-energy diagrams of equal value. They are the third-order m$GW$ self-energy diagrams, and they account for the factor $2^3$ in Eq.~\eqref{eq:mGWcount_def}. Second order is the exception: there the four closures coincide in pairs (Fig.~\ref{fig:mGWrepair}(b) and Sec.~\ref{sec:mGWsymm}).

\subsection{The Second-Order Symmetry Factor}
\label{sec:mGWsymm}
At first order each open diagram is the bare interaction line, and
\begin{equation*}
    W^{1\rm st}_{ikjl}(z_1,z_2,\bar z_2,\bar z_1) = 2\mathcal{X}_{ikjl}(z_1,\bar z_1)\,\delta(z_1,z_2)\,\delta(\bar z_1,\bar z_2),
\end{equation*}
where the superscript denotes the order of the term.  The closure gives
\begin{equation*}
    \begin{aligned}
    \Sigma^{1\rm st,{\rm m}GW}_{ij}(z_1,\bar z_2) &= i\int_{\mathcal{C}} dz_2\,d\bar z_1\;W^{1\rm st}_{ikjl}(z_1,z_2,\bar z_2,\bar z_1)\,G_{lk}(\bar z_1,z_2)\\
    &= 2\xi i\,\mathcal{X}_{iklj}(z_1,\bar z_2)\,G_{lk}(\bar z_2,z_1)\\
    &= \Sigma^{\rm MF}_{ij}(z_1,\bar z_2),
    \end{aligned}
\end{equation*}
which is the full mean-field self-energy of the main text: Hartree and Fock are both contained in the factor 2, so no separate tadpole is needed.

At second order the four re-pairings of the two-vertex chain are shown in Fig.~\ref{fig:mGWrepair}(b), which when read from left to right are
\begin{equation}
    \begin{aligned}
    W^{2\rm nd}_{ikjl}(z_1,z_2,\bar z_2,\bar z_1) &= i\big[\xi\,\mathcal{X}_{icdl}\mathcal{X}_{fkje} + \xi\,\mathcal{X}_{icld}\mathcal{X}_{fkej} + \mathcal{X}_{icdl}\mathcal{X}_{fkej} + \mathcal{X}_{icld}\mathcal{X}_{fkje}\big]\\
    &\qquad\times G_{df}(\bar z_1,z_2)\,G_{ec}(\bar z_2,z_1) \\
    &= 2^2\,\xi i\,\mathcal{X}_{icdl}\,G_{df}(\bar z_1,z_2)\,G_{ec}(\bar z_2,z_1)\,\mathcal{X}_{fkje},
    \end{aligned}
    \label{eq:mGWcount_2B}
\end{equation}
where we include the open-chain prefactor $i^{n-1}=i$, and suppress the contour arguments $\mathcal{X}_{icdl}\equiv\mathcal{X}_{icdl}(z_1,\bar z_1)$ and $\mathcal{X}_{fkje}\equiv\mathcal{X}_{fkje}(z_2,\bar z_2)$.  Figure~\ref{fig:mGWrepair}(b) shows, however, that upon closure into self-energy diagrams, the four diagrams decompose into two groups of two topologically equivalent diagrams.  Evaluating the second-order self-energy naively using $W^{2\rm nd}$ would therefore introduce a double counting of diagrams.  To remedy this, we must explicitly subtract a counterterm to obtain the correct diagram prefactors
\begin{equation*}
    \begin{aligned}
        \Sigma^{2\rm nd,{\rm m}GW}_{ij}(z_1,\bar z_2) &= i\int_{\mathcal{C}} dz_2\,d\bar z_1\;W^{2\rm nd}_{ikjl}(z_1,z_2,\bar z_2,\bar z_1)\,G_{lk}(\bar z_1,z_2)\\
        &\quad- \Sigma^{\rm 2B}_{ij}(z_1,\bar{z}_2),
    \end{aligned}
\end{equation*}
where $\Sigma^{\rm 2B}_{ij}(z_1,\bar z_2) \equiv \tfrac{i}{2}\int_{\mathcal{C}} dz_2\,d\bar z_1\;W^{2\rm nd}_{ikjl}(z_1,z_2,\bar z_2,\bar z_1)\,G_{lk}(\bar z_1,z_2)$ is the second-order (direct plus exchange) self-energy, which is also the second-order term of the particle--particle ladder.
This allows us to write the correlated self-energy as
\begin{equation}
    \begin{aligned}
    \Sigma^{{\rm m}GW}_{ij}(z_1,\bar z_2) &= i\int_{\mathcal{C}} dz_2\,d\bar z_1\;W^c_{ikjl}(z_1,z_2,\bar z_2,\bar z_1)\,G_{lk}(\bar z_1,z_2) - \Sigma^{\rm 2B}_{ij}(z_1,\bar z_2)
    \end{aligned}
    \label{eq:mGW_Sigma}
\end{equation}
where the correlated interaction removes the bare interaction term $W^c = W - W^{1\rm st}$: $W^c$ is the correlation part of the screened interaction, whose closure (minus $\Sigma^{\rm 2B}$) is the correlation self-energy, while the closure of $W^{1\rm st}$ is $\Sigma^{\rm MF}$.

The subtraction of $\Sigma^{\rm 2B}$ is the familiar double-counting correction of multi-channel approximations. In the fluctuation-exchange approximation (FLEX)~\cite{Bickers1989}, written in NEGF form in Ref.~\cite{Joost2022DSL}, the self-energy is the sum of the particle--particle $T$-matrix, the particle--hole $T$-matrix and the $GW$ self-energies minus twice the second-order self-energy. Each of the three contains the second-order diagram, which is therefore counted three times and subtracted twice. For the interaction line $\mathcal{X}$, m$GW$ by construction contains both the $GW$ and the particle--hole $T$-matrix diagrams. At second order these are the same diagrams, so m$GW$ counts them twice and subtracts $\Sigma^{\rm 2B}$ once, Eq.~\eqref{eq:mGW_Sigma}, exactly as FLEX does for its two particle--hole terms. At the level of the correlators, the counterterm correlator $\mathcal{G}^{W,2\rm nd}$, the part of $\mathcal{G}^W$ that generates the second-order diagrams of the history integral after the correlator is contracted with $\mathcal{X}$, contains these diagrams twice, and the counterterm $-\tfrac12\mathcal{G}^{W,2\rm nd}$ in Eq.~\eqref{eq:GWG1G2_Ifinal} removes precisely the half that is double counted within $\mathcal{G}^W$ (likewise $-\tfrac12\mathcal{F}^{W,2\rm nd}$ in Eq.~\eqref{eq:GWRTDE_Ifinal_J}).

\section{m$GW$: Contour Structure of the Screened Interaction}
\label{sec:GWscreened}
\begin{figure}[h!]
    \centering
    \includegraphics[width=0.75\linewidth]{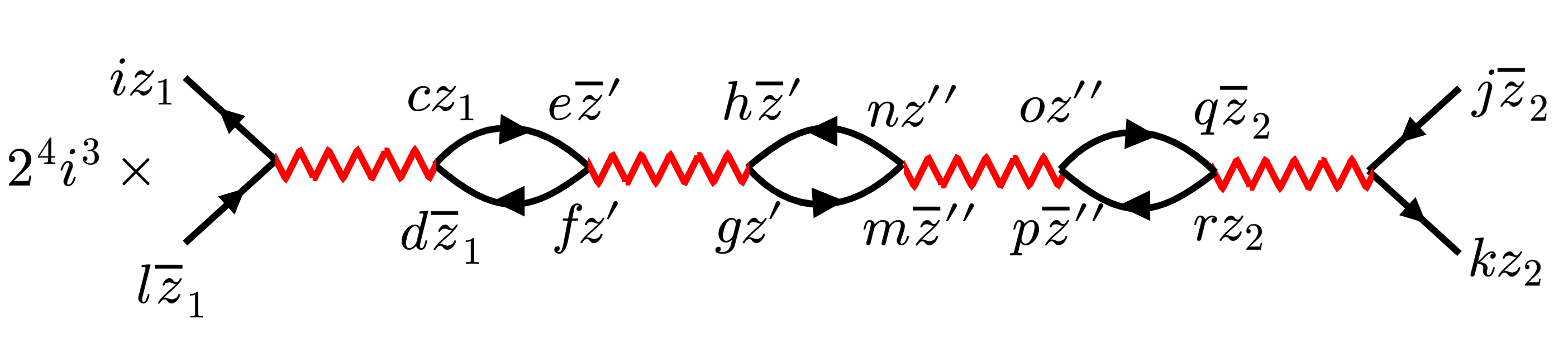}
    \caption{Fourth-order chain diagram of the modified screened interaction $W$, Eq.~\eqref{eq:GWsyn_fourth}. It represents all $2^4$ equal-valued re-pairings of Sec.~\ref{sec:mGWcounting} and therefore carries the extra prefactor $2^4$ in addition to the open-chain prefactor $i^3$.}
    \label{fig:GW-TPH-Sigma}
\end{figure}

To fix convention, we write out the fourth-order diagram of Fig.~\ref{fig:GW-TPH-Sigma} explicitly, including the factor $2^4$ and with all internal arguments integrated over the contour:
\begin{equation}
\begin{aligned}
    W^{4\rm th}_{ikjl}(z_1, z_2, \bar{z}_2, \bar{z}_1) &= 2^4\,\mathcal{X}_{icdl}(z_1, \bar{z}_1)\, P_{defc}(\bar{z}_1, \bar{z}', z', z_1)\, \mathcal{X}_{fghe}(z', \bar{z}') \\
    &\quad \times P_{hmng}(\bar{z}', \bar{z}'', z'', z')\, \mathcal{X}_{nopm}(z'', \bar{z}'') \\
    &\quad \times P_{pqro}(\bar{z}'', \bar{z}_2, z_2, z'')\, \mathcal{X}_{rkjq}(z_2, \bar{z}_2),
\end{aligned}
\label{eq:GWsyn_fourth}
\end{equation}
where we define the particle--hole bubbles,
\begin{equation}
    P_{slab}(\bar{z}_1, \bar{z}_2, z_2, z_1) = \xi i\, G_{sa}(\bar{z}_1, z_2)\, G_{lb}(\bar{z}_2, z_1).
\end{equation}
Each bubble carries the factor $\xi i$, so the three bubbles supply the prefactor $i^3$ and the factor $\xi^3$ of the three closed loops of Fig.~\ref{fig:GW-TPH-Sigma}. It can easily be checked by substitution that all bubble chain diagrams of all orders are generated by the recursion
\begin{equation}
    \begin{aligned}
        W_{ikjl}(z_1, z_2, \bar{z}_2, \bar{z}_1) &= 2\mathcal{X}_{ikjl}(z_1,\bar{z}_1)\,\delta(z_1,z_2)\,\delta(\bar{z}_1,\bar{z}_2)\\ &\quad + 2\mathcal{X}_{icdl}(z_1,\bar{z}_1)\,P_{defc}(\bar{z}_1, \bar{z}', z', z_1)\,W_{fkje}(z', z_2, \bar{z}_2, \bar{z}')\\
        &= 2\mathcal{X}_{ikjl}(z_1,\bar{z}_1)\,\delta(z_1,z_2)\,\delta(\bar{z}_1,\bar{z}_2)\\ &\quad + 2W_{icdl}(z_1, z', \bar{z}', \bar{z}_1)\,P_{defc}(\bar{z}', \bar{z}_2, z_2, z')\,\mathcal{X}_{fkje}(z_2,\bar{z}_2),
    \end{aligned}
    \label{eq:GWsyn_Wrec}
\end{equation}
with internal arguments integrated.

It is worth pausing on the orbital contraction structure of Eqs.~\eqref{eq:GWsyn_fourth} and \eqref{eq:GWsyn_Wrec}, because one rule fixes every contraction of four-index tensors from here on. Reading an expression from left to right: indices $1$ and $4$ of the left-hand side are carried by the \emph{first} tensor, in its positions $1$ and $4$; indices $2$ and $3$ of the left-hand side by the \emph{last} tensor, in its positions $2$ and $3$; and each tensor hands its index pair $(2,3)$ to its right neighbor, which receives it in positions $(4,1)$ --- that is, $2 \to 4$ and $3 \to 1$. Diagrammatically, positions $(1,4)$ are a tensor's \emph{left face} and $(2,3)$ its \emph{right face}, and chaining joins right face to left face. One can check this link by link in the fourth-order diagram Eq.~\eqref{eq:GWsyn_fourth}, in both groupings of the recursion Eq.~\eqref{eq:GWsyn_Wrec}, and it persists in every composite object built below --- for example in the memory object of the history integral, Eq.~\eqref{eq:GWG1G2_Ifinal}, where $\mathbf{\Pi}_{skib}$ hands $(2,3) = (k,i)$ to positions $(4,1) = (k,i)$ of $\boldsymbol{\varepsilon}^{-1}_{ilak}$.

\subsection{Four-Argument Functions as Matrices}
What is unique about this expansion compared to the $T^{pp}$ channel is that the objects $W$ and $P$ have four contour arguments instead of the two carried by $T$ and $L$.  This is due to the way that the interaction tensors are connected in the expansion of $W$ and to their contour structure, in which the two outgoing (incoming) legs share a contour argument.  Upon further inspection, however, several facts greatly simplify the analysis of these objects.  The first is that while $W$ and $P$ do have four contour arguments, these are not independent: they come in two pairs, and the two arguments of a pair are at the same real time.  We denote this pairing by using the same symbol (e.g.\ $z$, $z_1$, or $z'$) for both arguments and placing a bar over one of them.  Equation~\eqref{eq:GWsyn_fourth} shows that the pairing is inherited from the arguments of the interaction tensors $\mathcal{X}$, which are instantaneous in real time.

Because of this pairing, the four-argument functions are \emph{two-argument contour functions in disguise}: all that the extra arguments add is one discrete bit of information per pair.  It is then natural to keep one member of each pair as the \emph{anchor} of that pair.  For example, if we choose $z_1$ as the anchor, then $\bar{z}_1$ can only take the values $\{z_1,\bwz_1\}$, and we record this choice by an index that states whether the partner is \emph{aligned} with the anchor (index $1$) or \emph{mirrored} (index $2$).  We define the partner function $p_1(z) \equiv z$, $p_2(z) \equiv \bwz$, as well as the two contour delta functions
\begin{equation}
    \Delta_1(\bar{z};z) \equiv \delta(\bar{z},z), \qquad \Delta_2(\bar{z};z) \equiv \delta(\bar{z},\bwz),
    \qquad \int_{\mathcal{C}} d\bar{z}\; \Delta_\alpha(\bar{z};z)\, f(\bar{z}) = f\big(p_\alpha(z)\big).
\end{equation}
Both are pinning deltas in their first slot, so these collapses carry no extra sign.

We first apply this notation to the simplest object that carries such a pair, the interaction line $\mathcal{X}(z,\bar{z})$ itself (orbital indices suppressed).  Its two arguments are at the same real time, and the main text already decomposes it into a forward and a backward part.  In the new notation this decomposition reads
\begin{equation}
    \begin{aligned}
        \mathcal{X}(z,\bar{z}) &= \mathcal{X}^F(z)\,\Delta_1(\bar{z};z) + \mathcal{X}^B(z)\,\Delta_2(\bar{z};z)\\
        &= \mathcal{X}^F(\bar{z})\,\Delta_1(z;\bar{z}) + \bar{\mathcal{X}}^B(\bar{z})\,\Delta_2(z;\bar{z}).
    \end{aligned}
\end{equation}
Nothing new is presented here: the $\delta$-functions of the main text have only been rewritten as $\Delta_1$ and $\Delta_2$.  Since the interaction line has a single pair of arguments, its two coefficients form a vector,
\begin{equation}
    \begin{aligned}
        \mathcal{X}(z,\bar{z}) &= \sum_{\alpha=1}^{2} \mathbf{x}_\alpha(z)\, \Delta_\alpha(\bar{z};z), \qquad
        \mathbf{x}(z) = \begin{pmatrix} \mathcal{X}^F(z) \\ \mathcal{X}^B(z) \end{pmatrix} \\
        &= \sum_{\alpha=1}^{2} \mathbf{x}^{(2)}_\alpha(\bar{z})\, \Delta_\alpha(z;\bar{z}),
         \qquad
        \mathbf{x}^{(2)}(\bar{z}) = \begin{pmatrix} \mathcal{X}^F(\bar{z}) \\ \bar{\mathcal{X}}^B(\bar{z}) \end{pmatrix}.
        \label{eq:GWsyn_x}
    \end{aligned}
\end{equation}
The vector index dictates where an attached function is evaluated, at the anchor for index $1$ and at its mirror for index $2$:
\begin{equation}
    \int_{\mathcal{C}} d\bar{z}\; \mathcal{X}(z,\bar{z})\, f(\bar{z}) = \mathbf{x}_1(z)\, f(z) + \mathbf{x}_2(z)\, f(\bwz),
    \qquad
    \int_{\mathcal{C}} dz\; \mathcal{X}(z,\bar{z})\, f(z) = \mathbf{x}^{(2)}_1(\bar{z})\, f(\bar{z}) + \mathbf{x}^{(2)}_2(\bar{z})\, f(\bar{\bwz}),
\end{equation}
which are the integration rules for the interaction line in the main text.  The two lines of Eq.~\eqref{eq:GWsyn_x} differ only in the choice of anchor: $\mathbf{x}$ is anchored on $z$, $\mathbf{x}^{(2)}$ on $\bar{z}$.  They are not independent objects.  Re-anchoring leaves the \emph{aligned} component untouched and, in the \emph{mirrored} component, mirrors the new anchor and flips the sign,
\begin{equation}
    \mathbf{x}^{(2)}_1(\bar{z}) = \mathbf{x}_1(\bar{z}), \qquad
    \mathbf{x}^{(2)}_2(\bar{z}) = -\,\mathbf{x}_2(\bar{\bwz}),
    \label{eq:GWsyn_xswap}
\end{equation}
the mirrored-component relation being precisely $\bar{\mathcal{X}}^B(\bar{z}) = -\mathcal{X}^B(\bar{\bwz})$ from the main text.  The sign originates from the mirror rule $\delta(\bar{z},\bwz) = -\delta(z,\bar{\bwz})$.

\subsection{The Screened Interaction as a Matrix}
The screened interaction $W$ carries two pairs of arguments, $(z_1,\bar{z}_1)$ and $(z_2,\bar{z}_2)$, so the same construction gives one alignment index per pair, i.e.\ a $2\times2$ matrix.  The matrix $\mathbf{W}(z_1,z_2)$, anchored on $(z_1,z_2)$, is defined by the exact decomposition
\begin{equation}
    W_{ikjl}(z_1,z_2,\bar{z}_2,\bar{z}_1) = \sum_{\alpha,\beta=1}^{2} \mathbf{W}_{\alpha\beta,ikjl}(z_1,z_2)\,\Delta_\alpha(\bar{z}_1;z_1)\,\Delta_\beta(\bar{z}_2;z_2).
    \label{eq:GWsyn_align}
\end{equation}
Exactly as for $\mathbf{x}$, integrating $W$ against test functions evaluates them at the anchor or at its mirror, according to the matrix indices,
\begin{equation}
\begin{aligned}
    \int_{\mathcal{C}} d\bar{z}_1\, d\bar{z}_2\; W_{ikjl}(z_1, z_2, \bar{z}_2, \bar{z}_1)\, G(\bar{z}_1)\, H(\bar{z}_2) &= \mathbf{W}_{11}(z_1,z_2)\,G(z_1)\,H(z_2) + \mathbf{W}_{12}(z_1,z_2)\,G(z_1)\,H(\bwz_2)\\
    &\;+ \mathbf{W}_{21}(z_1,z_2)\,G(\bwz_1)\,H(z_2) + \mathbf{W}_{22}(z_1,z_2)\,G(\bwz_1)\,H(\bwz_2).
\end{aligned}
\label{eq:GWsyn_collapse1}
\end{equation}
Once an anchoring is fixed, the resulting $\mathbf{W}_{\alpha\beta}(z_1,z_2)$ is an ordinary two-argument contour function, no different in kind from $G$, $L$, or $\varepsilon^{-1}$: its Keldysh components ($\mathbf{W}^{\lessgtr}_{\alpha\beta}$, etc.) are defined by the branch placements of its two contour arguments exactly as for any two-time function, and the alignment indices play no role in the component structure.

Just as the interaction line could be anchored on either of its arguments, each pair of $W$ can be anchored on either of its members.  For example, choosing $z_1$ and $\bar{z}_2$ as the anchors, the matrix indices record the values of $\bar{z}_1$ and $z_2$ relative to them.  We call this function $\mathbf{W}^{(2)}(z_1,\bar{z}_2)$; it evaluates integrals of the form
\begin{equation}
\begin{aligned}
    \int_{\mathcal{C}} d\bar{z}_1\, dz_2\; W_{ikjl}(z_1, z_2, \bar{z}_2, \bar{z}_1)\, G(\bar{z}_1)\, H(z_2) &= \mathbf{W}^{(2)}_{11}(z_1,\bar{z}_2)\,G(z_1)\,H(\bar{z}_2) + \mathbf{W}^{(2)}_{12}(z_1,\bar{z}_2)\,G(z_1)\,H(\bar{\bwz}_2)\\
    &\;+ \mathbf{W}^{(2)}_{21}(z_1,\bar{z}_2)\,G(\bwz_1)\,H(\bar{z}_2) + \mathbf{W}^{(2)}_{22}(z_1,\bar{z}_2)\,G(\bwz_1)\,H(\bar{\bwz}_2).
\end{aligned}
\label{eq:GWsyn_collapse2}
\end{equation}
The two anchorings are again not independent.  Re-anchoring the second pair acts on the second matrix index exactly as Eq.~\eqref{eq:GWsyn_xswap} acts on the vector index: the aligned column is untouched, and the mirrored column mirrors the new anchor and flips the sign,
\begin{equation}
    \mathbf{W}^{(2)}_{\alpha 1}(z_1,\bar{z}_2) = \mathbf{W}_{\alpha 1}(z_1,\bar{z}_2), \qquad
    \mathbf{W}^{(2)}_{\alpha 2}(z_1,\bar{z}_2) = -\,\mathbf{W}_{\alpha 2}(z_1, \bar{\bwz}_2).
    \label{eq:GWsyn_swap}
\end{equation}
Where the interaction line has two anchorings, $W$ has four.\footnote{We explicitly use only the anchorings $\mathbf{W}$ and $\mathbf{W}^{(2)}$; the remaining two, $\mathbf{W}^{(3)}$ (first pair anchored on $\bar{z}_1$) and $\mathbf{W}^{(4)}$ (both pairs re-anchored), exist as well and are related to $\mathbf{W}$ by re-anchoring relations of the same form as Eq.~\eqref{eq:GWsyn_swap}, applied pair by pair.} There is, in other words, exactly \emph{one} matrix-valued screened interaction, presented in whichever anchoring an integral calls for.

\subsection{Polarization Matrix}
The recursive equation for $W$, Eq.~\eqref{eq:GWsyn_Wrec}, contains $W$, $\mathcal{X}$, and $P$.  We have so far promoted $W$ and $\mathcal{X}$ to $\mathbf{W}$ and $\mathbf{x}$, so what remains is to promote $P$ to this new space.  Let us look closely at the first three terms in the explicit fourth-order diagram Eq.~\eqref{eq:GWsyn_fourth}
\begin{equation*}
    \mathcal{X}_{icdl}(z_1, \bar{z}_1)\, P_{defc}(\bar{z}_1, \bar{z}', z', z_1)\, \mathcal{X}_{fghe}(z', \bar{z}').
\end{equation*}
It is clear that if we choose $z_1$ and $z'$ to be the anchors of $\mathcal{X}$ (corresponding to the choice of $\mathbf{x}$), then the function $P$ will correspondingly be evaluated at $P_{defc}\big(p_\alpha(z_1),\, p_\beta(z'),\, z',\, z_1\big)$.  This beautifully defines the matrix
\begin{equation}
    \begin{aligned}
    \mathbf{\Pi}_{\alpha\beta,slab}(z_1,z_2) &\equiv P_{slab}\big(p_\alpha(z_1),\, p_\beta(z_2),\, z_2,\, z_1\big) \\
     &= \xi i \begin{pmatrix}
        G(z_1,z_2)\,G(z_2,z_1) & G(z_1,z_2)\,G(\bwz_2,z_1)\\
        G(\bwz_1,z_2)\,G(z_2,z_1) & G(\bwz_1,z_2)\,G(\bwz_2,z_1)
    \end{pmatrix}
    \label{eq:GWsyn_Pi}
\end{aligned}
\end{equation}
(orbital indices suppressed in the explicit matrix: the first propagator is $G_{sa}$, the second $G_{lb}$).

\subsection{Chains as Matrix Products}
Here is where we get a massive simplification and the payoff for introducing this matrix notation.  It turns out that the large chains of $\mathcal{X}$ and $P$ that appear in the fourth-order diagram $W^{4\rm th}$ Eq.~\eqref{eq:GWsyn_fourth} can be exactly represented as the contraction
\begin{equation}
    \mathbf{W}^{4\rm th}_{\alpha\beta}(z_1,z_2) = 2^4\,\mathbf{x}_{\alpha}\mathbf{\Pi}_{\alpha\gamma}\mathbf{x}_{\gamma}\mathbf{\Pi}_{\gamma\delta}\mathbf{x}_{\delta}\mathbf{\Pi}_{\delta\beta}\mathbf{x}_{\beta}.
\end{equation}
Note here that the superscript without parentheses denotes the order of the diagram, not the anchoring choice, which as defined above uses parentheses.
This can be written in the even simpler matrix notation
\begin{equation}
\mathbf{W}^{4\rm th}(z_1,z_2) = 2^4\hat{\mathbf{x}}\mathbf{\Pi}\,\hat{\mathbf{x}}\mathbf{\Pi}\,\hat{\mathbf{x}}\mathbf{\Pi}\,\hat{\mathbf{x}}
\end{equation}
where we define $\hat{\mathbf{x}}\equiv \mathrm{diag}(\mathbf{x})$.
Summing the series order by order, the recursions Eq.~\eqref{eq:GWsyn_Wrec} become matrix recursions,
\begin{equation}
    \begin{aligned}
    \mathbf{W} &= 2\hat{\mathbf{x}}\delta + 2\hat{\mathbf{x}}\,\mathbf{\Pi}\,\mathbf{W} \\
    &= 2\hat{\mathbf{x}}\delta + 2\mathbf{W}\,\mathbf{\Pi}\,\hat{\mathbf{x}}
    \end{aligned}
    \label{eq:GWsyn_Wmatrec}
\end{equation}
where the lone vertex matrix in this two-argument equation stands for $2\hat{\mathbf{x}}(z_1)\,\delta(z_1,z_2)$.

In exact analogy with the particle--particle resummation $\varepsilon^{-1} = \mathcal{X}L + \mathcal{X}L\,\varepsilon^{-1}$, we define the matrix-valued inverse dielectric function
\begin{equation}
    \begin{aligned}
    \boldsymbol{\varepsilon}^{-1} &= 2\hat{\mathbf{x}}\,\mathbf{\Pi} + 2\hat{\mathbf{x}}\,\mathbf{\Pi}\,\boldsymbol{\varepsilon}^{-1}\\
    &= 2\hat{\mathbf{x}}\,\mathbf{\Pi} + 2\boldsymbol{\varepsilon}^{-1}\,\hat{\mathbf{x}}\,\mathbf{\Pi},
    \end{aligned}
    \label{eq:GWsyn_eps}
\end{equation}
in terms of which
\begin{equation}
    \mathbf{W} = 2\hat{\mathbf{x}} + 2\boldsymbol{\varepsilon}^{-1}\,\hat{\mathbf{x}}, \qquad \mathbf{W}\,\mathbf{\Pi} = \boldsymbol{\varepsilon}^{-1}.
    \label{eq:GWsyn_WofEps}
\end{equation}

\subsection{Correlated Self-Energy}
The correlated part of the m$GW$ self-energy, Eq.~\eqref{eq:mGW_Sigma}, is built from the dynamically screened interaction $W$,
\begin{equation}
    \Sigma_{ij}(z_1, \bar{z}_2) = i \int_{\mathcal{C}} d\bar{z}_1 \int_{\mathcal{C}} dz_2\; W^c_{ikjl}(z_1, z_2, \bar{z}_2, \bar{z}_1)\, G_{lk}(\bar{z}_1, z_2) - \Sigma^{\rm 2B}_{ij}(z_1,\bar{z}_2).
    \label{eq:GWsyn_Sigma}
\end{equation}
The first term is an integral in the exact same form as Eq.~\eqref{eq:GWsyn_collapse2}, whose right-hand side indicates we need $\mathbf{W}^{(2)}$ instead of $\mathbf{W}$.  We already have that $\mathbf{W}^c=\boldsymbol{\varepsilon}^{-1}\,2\hat{\mathbf{x}}$, but it turns out that there is a remarkably simple way to get $\mathbf{W}^{(2),c}$ from $\boldsymbol{\varepsilon}^{-1}$ using the re-anchoring rules of $\mathbf{W}^c$ Eq.~\eqref{eq:GWsyn_swap} and $\mathbf{x}$ Eq.~\eqref{eq:GWsyn_xswap}.  We start by explicitly writing the components of $\mathbf{W}^c$
\begin{equation*}
    \mathbf{W}^{c}_{\alpha\beta}(z_1,z_2) = 2\boldsymbol{\varepsilon}^{-1}_{\alpha\beta}(z_1,z_2)\,\mathbf{x}_\beta(z_2),
\end{equation*}
The re-anchoring rule for the \emph{aligned} column states that
\begin{equation*}
    \begin{aligned}
        \mathbf{W}^{(2),c}_{\alpha 1}(z_1,\bar{z}_2) &= \mathbf{W}^{c}_{\alpha 1}(z_1,\bar{z}_2)\\
        &= 2\boldsymbol{\varepsilon}^{-1}_{\alpha 1}(z_1,\bar{z}_2)\,\mathbf{x}_1(\bar{z}_2)\\
        &= 2\boldsymbol{\varepsilon}^{-1}_{\alpha 1}(z_1,\bar{z}_2)\,\mathbf{x}^{(2)}_1(\bar{z}_2).
    \end{aligned}
\end{equation*}
where in the last line, we used the re-anchoring rule for $\mathbf{x}$.
In the \emph{mirrored} column we get
\begin{equation*}
    \begin{aligned}
        \mathbf{W}^{(2),c}_{\alpha 2}(z_1,\bar{z}_2)
        &= -\,\mathbf{W}^{c}_{\alpha 2}(z_1,\bar{\bwz}_2)
        && [\text{re-anchoring rule for } \mathbf{W}]\\
        &= -2\,\boldsymbol{\varepsilon}^{-1}_{\alpha 2}(z_1,\bar{\bwz}_2)\,\mathbf{x}_2(\bar{\bwz}_2)
        && [\mathbf{W}^{c} = \boldsymbol{\varepsilon}^{-1}2\hat{\mathbf{x}}]\\
        &= +2\,\boldsymbol{\varepsilon}^{-1}_{\alpha 2}(z_1,\bar{\bwz}_2)\,\mathbf{x}^{(2)}_2(\bar{z}_2)
        && [\text{re-anchoring rule for } \mathbf{x}]\\
        &=_{\bar{t}_2>t_1}\, 2\,\boldsymbol{\varepsilon}^{-1}_{\alpha 2}(z_1,\bar{z}_2)\,\mathbf{x}^{(2)}_2(\bar{z}_2)
        && [\text{Keldysh Sym.; needs } \bar{t}_2>t_1].
    \end{aligned}
    \end{equation*}
Together, they give the simple result that
\begin{equation}
    \mathbf{W}^{(2),c}\big|_{t_2>t_1} = 2\boldsymbol{\varepsilon}^{-1}\,\hat{\mathbf{x}}^{(2)},
    \label{eq:GWsyn_W2Ex}
\end{equation}
which, while only valid for $t_2>t_1$, is enough to continue our analysis of the history integrals in G1--G2 and RTDE.

\section{m$GW$: G1--G2 Equations of Motion}
\label{sec:GWG1G2}
\subsection{Self-Energy and History Integral}
We begin from the correlated self-energy, Eq.~\eqref{eq:GWsyn_Sigma}. Its first term is an integral over $\bar{z}_1$ and $z_2$ of exactly the form Eq.~\eqref{eq:GWsyn_collapse2} and can therefore be written as
\begin{equation}
    \Sigma_{ij}(z_1,\bar{z}_2) = i \sum_{\alpha\beta}\, \mathbf{W}^{(2),c}_{\alpha\beta,ikjl}(z_1,\bar{z}_2)\; G_{lk}\big(p_\alpha(z_1),\, p_\beta(\bar{z}_2)\big) - \Sigma^{\rm 2B}_{ij}(z_1,\bar{z}_2).
\label{eq:GWG1G2_SigmaW2}
\end{equation}
The counterterm $\Sigma^{\rm 2B}$ is the second-order part of the first term with weight $\tfrac12$ [Eq.~\eqref{eq:mGWcount_2B}]. It is carried through all steps below unchanged in form and reappears as $-\tfrac12\mathcal{G}^{W,2\rm nd}$ in Eq.~\eqref{eq:GWG1G2_Ifinal}.

We now insert Eq.~\eqref{eq:GWG1G2_SigmaW2} into the collision integral of the 1RDM equation of motion:
\begin{equation*}
    \begin{aligned}
        I_{sj}(t) &= \int_{\mathcal{C}} dz'\; G_{si}(t_+, z')\, \Sigma_{ij}(z', t_-)\\
        &= i \sum_{\alpha\beta} \int_{\mathcal{C}} dz'\; \mathbf{W}^{(2),c}_{\alpha\beta,ibjk}(z', t_-)\; G_{kb}\big(p_\alpha(z'),\, p_\beta(t_-)\big)\; G_{si}(t_+, z') - I^{\rm 2B}_{sj}(t),
    \end{aligned}
\end{equation*}
where $I^{\rm 2B}$ is the history integral of $\Sigma^{\rm 2B}$. A large simplification occurs if we use the Keldysh symmetry of $G$ [Eq.~\eqref{main-eq:KeldyshSymm} of the main text] for $t' < t$. Because $t$ is the latest time, $G_{kb}(p_\alpha(z'),p_\beta(t_-)) = G_{kb}(p_\alpha(z'),t_-)$, and by the same argument we can rewrite $G_{si}(t_+,z') = G_{si}(p_\beta(t_-),z')$. These manipulations convert the product of the Green's functions into the exact form appearing in the definition of $\mathbf{\Pi}$ Eq.~\eqref{eq:GWsyn_Pi},
\begin{equation}
    \xi i\; G_{kb}\big(p_\alpha(z'),\, t_-\big)\; G_{si}\big(p_\beta(t_-),\, z'\big) = \mathbf{\Pi}_{\alpha\beta,ksbi}(z', t_-).
\label{eq:GWG1G2_PiAssembled}
\end{equation}
The history integral becomes
\begin{equation}
    I_{sj}(t) = \xi \int_{\mathcal{C}} dz'\; \mathrm{Tr}\Big[ \mathbf{W}^{(2),c\,T}_{ibjk}(z', t_-)\; \mathbf{\Pi}_{ksbi}(z', t_-) \Big] - I^{\rm 2B}_{sj}(t),
\label{eq:GWG1G2_WPi}
\end{equation}
where the trace is taken over the aligned/mirrored matrix indices of $\mathbf{W}^{(2),c}$ and $\mathbf{\Pi}$. Finally, we again use $t' < t$ to invoke Eq.~\eqref{eq:GWsyn_W2Ex}, $\mathbf{W}^{(2),c} = 2\boldsymbol{\varepsilon}^{-1}\hat{\mathbf{x}}^{(2)}$, giving
\begin{equation*}
    I_{sj}(t) = 2\xi \int_{\mathcal{C}} dz'\; \mathrm{Tr}\Big[\big(\boldsymbol{\varepsilon}^{-1}\,\hat{\mathbf{x}}^{(2)}\big)^T_{ibjk}(z', t_-)\;\mathbf{\Pi}_{ksbi}(z', t_-)\Big] - I^{\rm 2B}_{sj}(t).
\end{equation*}
To proceed, we make the orbital contractions and the trace explicit,
\begin{equation}
    I_{sj}(t) = 2\xi \sum_{\alpha,\beta} \int_{\mathcal{C}} dz'\; \boldsymbol{\varepsilon}^{-1}_{\alpha\beta,ilak}(z', t_-)\;\mathbf{x}^{(2)}_{\beta,abjl}(t_-)\;\mathbf{\Pi}_{\alpha\beta,ksbi}(z', t_-) - I^{\rm 2B}_{sj}(t).
    \label{eq:GWG1G2_Iexplicit}
\end{equation}
In the region $t' < t$ of the history integral, both $\mathbf{\Pi}$ and $\boldsymbol{\varepsilon}^{-1}$ are independent of their column index $\beta$. For $\mathbf{\Pi}$ this holds by construction, as shown immediately above Eq.~\eqref{eq:GWG1G2_PiAssembled}. For $\boldsymbol{\varepsilon}^{-1}_{\alpha\beta}(z',t_-)$ it holds term by term in its series Eq.~\eqref{eq:GWsyn_eps}: every term contains the column index only on its final bubble, $\mathbf{\Pi}_{\gamma\beta}(\,\cdot\,, t_-)$, which we just established to be independent of $\beta$. Denoting the common value of the two columns by a $\bullet$, the sum over $\beta$ touches only the two components of $\mathbf{x}^{(2)}$ and produces the branch-independent vertex sum $\sum_\beta \mathbf{x}^{(2)}_\beta = \mathcal{X}^F + \bar{\mathcal{X}}^B = i\big[\vee-\wedge\big](t)$ [Eq.~\eqref{eq:GWsyn_x}], so that
\begin{equation}
    I_{sj}(t) = 2\xi\, \big[\mathcal{X}^F + \bar{\mathcal{X}}^B\big]_{abjl}(t) \sum_{\alpha} \int_{\mathcal{C}} dz'\; \boldsymbol{\varepsilon}^{-1}_{\alpha\bullet,ilak}(z', t_-)\;\mathbf{\Pi}_{\alpha\bullet,ksbi}(z', t_-) - I^{\rm 2B}_{sj}(t).
    \label{eq:GWG1G2_Ibullet}
\end{equation}
To turn the history integral into a standard convolution on the contour, we use the transpose property of the bubble, which follows directly from its definition Eq.~\eqref{eq:GWsyn_Pi},
\begin{equation}
    \mathbf{\Pi}_{\alpha\beta,slab}(z_1,z_2) = \mathbf{\Pi}_{\beta\alpha,lsba}(z_2,z_1).
    \label{eq:GWG1G2_PiT}
\end{equation}
This gives us the one-time memory object $\mathcal{G}^{W}$, where in the last step we used the transposition (anti)symmetry of the interaction tensors, $\xi\big[\mathcal{X}^F + \bar{\mathcal{X}}^B\big]_{abjl} = \big[\mathcal{X}^F + \bar{\mathcal{X}}^B\big]_{ablj}$:
\begin{equation}
\begin{aligned}
    I_{sj}(t) &= 2\, \big[\mathcal{X}^F + \bar{\mathcal{X}}^B\big]_{ablj}(t)\;\Big[\mathcal{G}^{W}_{slab}(t) - \tfrac{1}{2}\,\mathcal{G}^{W,2\rm nd}_{slab}(t)\Big],\\
    \mathcal{G}^{W}_{slab}(t) &\equiv \sum_\alpha \int_{\mathcal{C}} dz'\; \mathbf{\Pi}_{\bullet\alpha,skib}(t_-, z')\;\boldsymbol{\varepsilon}^{-1}_{\alpha\bullet,ilak}(z', t_-).
\end{aligned}
\label{eq:GWG1G2_Ifinal}
\end{equation}
Here $\mathcal{G}^{W,2\rm nd}$ is the part of $\mathcal{G}^{W}$ that generates the second-order diagrams of the history integral after the correlator is contracted with $\mathcal{X}$, i.e.\ the same integral with $\boldsymbol{\varepsilon}^{-1}$ truncated to the first term $2\hat{\mathbf{x}}\mathbf{\Pi}$ of Eq.~\eqref{eq:GWsyn_eps}; following the convention of Sec.~\ref{sec:GWscreened}, the bare superscript denotes the order and not an anchoring. The term containing $-\tfrac12\mathcal{G}^{W,2\rm nd}$ is $-I^{\rm 2B}$.

Using the transpose property of $\mathbf{\Pi}$ Eq.~\eqref{eq:GWG1G2_PiT}, the diagonality of $\hat{\mathbf{x}}$, and the transposition (anti)symmetry of $\mathcal{X}$, one shows --- by reversing the $\boldsymbol{\varepsilon}^{-1}$ chain term by term and relabeling the internal dummies --- that $\mathcal{G}^{W}$ possesses the double-transposition symmetry
\begin{equation}
    \mathcal{G}^{W}_{slab}(t) = \mathcal{G}^{W}_{lsba}(t).
    \label{eq:GWG1G2_Gsym}
\end{equation}
The counterterm $\mathcal{G}^{W,2\rm nd}$ has in addition the single-pair (anti)symmetries $\mathcal{G}^{W,2\rm nd}_{slab} = \xi\mathcal{G}^{W,2\rm nd}_{lsab} = \xi\mathcal{G}^{W,2\rm nd}_{slba}$, since at second order the legs $s,l$ (and $a,b$) attach to the same index pair of a single vertex.
Under complex conjugation, $\mathcal{G}^{W}$ obeys
\begin{equation}
    \mathcal{G}^{W*}_{slab}(t) = -\,\mathcal{G}^{W}_{bals}(t).
    \label{eq:GWG1G2_Gconj}
\end{equation}
To show this, one uses the contour-reflection identities $G_{ij}(z,z') = -G^*_{ji}(\bwz', \bwz)$ and $\mathcal{X}_{iklj}(\bar{z}, z) = -\mathcal{X}^*_{ljik}(\bwz, \bar{\bwz})$ and applies them to each term in the expansion of $\boldsymbol{\varepsilon}^{-1}$. Both symmetries hold order by order and therefore also for $\mathcal{G}^{W,2\rm nd}$.

\subsubsection*{Endpoint Evaluation of $\boldsymbol{\varepsilon}^{-1}$}
In the equation of motion we will derive below, part of the time derivative of $\mathcal{G}^{W}$ comes from differentiating the length of the contour. This term requires that we evaluate the integrand of Eq.~\eqref{eq:GWG1G2_Ifinal} at the turning point of the contour: at real time $t$, approached from below, once on each branch. We therefore need $\boldsymbol{\varepsilon}^{-1}$ evaluated with its first argument at $(t^-)_\pm$ --- the real time $t - 0^+$ placed on the forward ($-$) or backward ($+$) branch, exactly as in the particle--particle endpoint formula, Eq.~\eqref{eq:SM_endpoint}. The infinitesimal real-time shift plays the same role as there: an equal-time, equal-branch expression such as $\boldsymbol{\varepsilon}^{-1}(t_-, t_-)$ does not identify unique Keldysh components, whereas with the shift the real-time ordering of the two contour arguments is restored. The second argument may be left as a general $z$ at real time $t$: it carries the strictly latest time, so by the Keldysh symmetry of $\boldsymbol{\varepsilon}^{-1}$ its branch is irrelevant.

We start from the right-grouped recursion Eq.~\eqref{eq:GWsyn_eps}, in which the first argument enters exclusively through the leading interaction and the first slot of the adjacent bubble. In contrast to the particle--particle derivation, we do not need to integrate over the delta functions of the interaction line: the matrix formalism has already absorbed them. Written out with the orbital contractions of the chain,
\begin{equation}
    \boldsymbol{\varepsilon}^{-1}_{ilak}\big((t^-)_\pm, z\big)
    = 2\hat{\mathbf{x}}_{icdk}(t_\pm)\,\Big[\, \mathbf{\Pi}_{dlac}\big((t^-)_\pm, z\big)
    + \mathbf{\Pi}_{dfec}\big(t_\pm, z'\big)\, \boldsymbol{\varepsilon}^{-1}_{elaf}(z', z) \,\Big].
    \label{eq:GWG1G2_endpointrec}
\end{equation}
As the infinitesimal shift only serves to determine the Keldysh components of equal-time functions unambiguously, we drop it from the interaction line, $\hat{\mathbf{x}}\big((t^-)_\pm\big) = \hat{\mathbf{x}}(t_\pm)$, and from the unequal-time bubble, $\mathbf{\Pi}\big((t^-)_\pm, z'\big)=\mathbf{\Pi}\big(t_\pm, z'\big)$.

The bare term is elementary. In $\mathbf{\Pi}_{\alpha\beta,dlac}\big((t^-)_\pm, z\big) = \xi i\, G_{da}\big(p_\alpha((t^-)_\pm), z\big)\, G_{lc}\big(p_\beta(z), (t^-)_\pm\big)$, every argument at time $t$ is the strictly later one, so its branch is immaterial, and the Keldysh components are selected entirely by the branches of the two $t^-$ arguments. Using $G^\gtrless(t,t) = -i\xi\rho^\gtrless$, we find
\begin{equation}
    \mathbf{\Pi}_{dlac}\big((t^-)_\pm, z\big) = -\xi i
    \begin{pmatrix}
        \rho^{\gtrless}_{da}\,\rho^{\lessgtr}_{lc} & \rho^{\gtrless}_{da}\,\rho^{\lessgtr}_{lc} \\[2pt]
        \rho^{\lessgtr}_{da}\,\rho^{\lessgtr}_{lc} & \rho^{\lessgtr}_{da}\,\rho^{\lessgtr}_{lc}
    \end{pmatrix},
    \label{eq:GWG1G2_PiEqualTime}
\end{equation}
with the $\gtrless$ symbols correlated with the $\pm$ of the left-hand side. Note a characteristic difference from the particle--particle channel: because the two propagators of the particle--hole bubble run in opposite directions, the equal-time bubble mixes greater and lesser densities, whereas the $pp$ bubble produced the pure pair densities $L^\gtrless(t,t) = -i\rho^\gtrless\rho^\gtrless$.

In the ladder term, the integration variable always lies at an earlier time, $t'<t$. From the definition of $\mathbf{\Pi}$ Eq.~\eqref{eq:GWG1G2_PiAssembled}, its two rows are then degenerate, and we have already shown that the columns of $\boldsymbol{\varepsilon}^{-1}(z', z)$ are degenerate for $t'<t$. The product $\mathbf{\Pi}\boldsymbol{\varepsilon}^{-1}$ in the contour integral is therefore independent of its matrix indices,
\begin{equation}
    \mathbf{\Pi}_{dfec}(t_-, z')\, \boldsymbol{\varepsilon}^{-1}_{elaf}(z', t_-) = \mathcal{G}^{W}_{dlac}(t)\big(\begin{smallmatrix} 1 & 1 \\ 1 & 1 \end{smallmatrix}\big).
    \label{eq:GWG1G2_ladderG}
\end{equation}
Reinserted into Eq.~\eqref{eq:GWG1G2_endpointrec}, this gives
\begin{equation}
    \boldsymbol{\varepsilon}^{-1}_{ilak}\big((t^-)_\pm, z\big)
    = 2\hat{\mathbf{x}}_{icdk}(t_\pm)\,\Big[\, \mathbf{\Pi}_{dlac}\big((t^-)_\pm, z\big) + \mathcal{G}^{W}_{dlac}(t) \,\Big],
    \label{eq:GWG1G2_endpoint}
\end{equation}
with upper (lower) signs read together, and the ones matrix attached to $\mathcal{G}^{W}$ left implicit. Since $\boldsymbol{\varepsilon}^{-1}\big((t^-)_\pm, z\big)$ is independent of its column index, we can write its two rows explicitly in terms of $\mathcal{X}^{F/B}$ and $\rho^\gtrless$,
\begin{equation}
\begin{aligned}
    \boldsymbol{\varepsilon}^{-1}_{1\beta,ilak}\big((t^-)_\pm, z\big) &= 2\mathcal{X}^F_{icdk}(t_\pm)\,\Big[ -\xi i\,\rho^{\gtrless}_{da}\,\rho^{\lessgtr}_{lc} + \mathcal{G}^{W}_{dlac}(t) \Big],\\
    \boldsymbol{\varepsilon}^{-1}_{2\beta,ilak}\big((t^-)_\pm, z\big) &= 2\mathcal{X}^B_{icdk}(t_\pm)\,\Big[ -\xi i\,\rho^{\lessgtr}_{da}\,\rho^{\lessgtr}_{lc} + \mathcal{G}^{W}_{dlac}(t) \Big].
\end{aligned}
\label{eq:GWG1G2_endpointrows}
\end{equation}
For the counterterm $\mathcal{G}^{W,2\rm nd}$, $\boldsymbol{\varepsilon}^{-1}$ is replaced by its first term, and the endpoint values are Eqs.~\eqref{eq:GWG1G2_endpoint} and \eqref{eq:GWG1G2_endpointrows} without the $\mathcal{G}^{W}$ terms.

\subsection{Equation of Motion for $\mathcal{G}^{W}$}
Before deriving it, we note what the result implies for the counterterm. The counterterm correlator $\mathcal{G}^{W,2\rm nd}$ of Eq.~\eqref{eq:GWG1G2_Ifinal} is the part of $\mathcal{G}^{W}$ that gives the second-order diagrams of the history integral. In the equation of motion derived below, the source terms, which carry one interaction line, generate exactly this part, the second-order diagrams of the history integral after the correlator is contracted with $\mathcal{X}$ as in Eq.~\eqref{eq:GWG1G2_Ifinal}, while the  $\mathfrak{h}^{W}$ terms come from the recursive resummation, which 2B lacks. Therefore, $\mathcal{G}^{W,2\rm nd}$ obeys the same equation as $\mathcal{G}^{W}$ but with the memory terms removed.

The next step is to find an EOM for $\mathcal{G}^{W}$. According to Eq.~\eqref{eq:GWG1G2_Ifinal}, $\mathcal{G}^{W}$ depends on $t$ in three distinct ways: through the length of the contour (the integration domain), through the first argument of the bubble $\mathbf{\Pi}(t_-, z')$, and through the second argument of $\boldsymbol{\varepsilon}^{-1}(z', t_-)$. The time derivative accordingly splits into three terms,
\begin{equation}
    \partial_t\mathcal{G}^{W}_{slab}(t) = [\partial_t\mathcal{G}^{W}_{slab}(t)]_{\int} + [\partial_t\mathcal{G}^{W}_{slab}(t)]_{\mathbf{\Pi}} + [\partial_t\mathcal{G}^{W}_{slab}(t)]_{\varepsilon},
    \label{eq:GWG1G2_EOMsplit}
\end{equation}
which we evaluate in turn; the same split holds for $\mathcal{G}^{W,2\rm nd}$. (As in the particle--particle derivation, GKBA-evaluated objects should from here on carry tildes, which we suppress until the final result.)

\subsection{$\int$ Term}
The first term is the boundary term generated by the $t$ dependence of the integration domain. Parametrizing the contour integral by real time, $\int_{\mathcal{C}} dz' f(z') = \int_0^t d\bar{t}\,\big[f(\bar{t}_-) - f(\bar{t}_+)\big]$, the derivative of the upper limit evaluates the integrand at the turning point of the contour --- at real time $t$, approached from below, once on each branch --- which is exactly the configuration for which the endpoint formula Eq.~\eqref{eq:GWG1G2_endpoint} was constructed:
\begin{equation}
    [\partial_t\mathcal{G}^{W}_{slab}(t)]_{\int} = \sum_\alpha \Big[ \mathbf{\Pi}_{\bullet\alpha,skib}\big(t_-, (t^-)_-\big)\, \boldsymbol{\varepsilon}^{-1}_{\alpha\bullet,ilak}\big((t^-)_-, t_-\big) - \mathbf{\Pi}_{\bullet\alpha,skib}\big(t_-, (t^-)_+\big)\, \boldsymbol{\varepsilon}^{-1}_{\alpha\bullet,ilak}\big((t^-)_+, t_-\big) \Big].
    \label{eq:GWG1G2_bdy}
\end{equation}
Before inserting the endpoint formula, we use the transpose rule Eq.~\eqref{eq:GWG1G2_PiT} to turn the left bubble around,
$\mathbf{\Pi}_{\bullet\alpha,skib}\big(t_-,(t^-)_\pm\big) = \mathbf{\Pi}_{\alpha\bullet,ksbi}\big((t^-)_\pm, t_-\big)$,
so that both bubbles appear with the same argument ordering. Inserting Eq.~\eqref{eq:GWG1G2_endpoint} for the two endpoint factors, the lower-sign version in the first term and the upper-sign version in the second,
\begin{equation}
\begin{aligned}
    \relax[\partial_t\mathcal{G}^{W}_{slab}(t)]_{\int} &= 2\sum_\alpha \mathbf{\Pi}_{\alpha\bullet,ksbi}\big((t^-)_-, t_-\big)\, \mathbf{x}_{\alpha,icdk}(t_-)\, \Big[ \mathbf{\Pi}_{\alpha\bullet,dlac}\big((t^-)_-, t_-\big) + \mathcal{G}^{W}_{dlac}(t) \Big] \\
    &\quad- 2\sum_\alpha \mathbf{\Pi}_{\alpha\bullet,ksbi}\big((t^-)_+, t_-\big)\, \mathbf{x}_{\alpha,icdk}(t_+)\, \Big[ \mathbf{\Pi}_{\alpha\bullet,dlac}\big((t^-)_+, t_-\big) + \mathcal{G}^{W}_{dlac}(t) \Big].
\end{aligned}
\label{eq:GWG1G2_bdylemma}
\end{equation}
Every bubble is now an instance of the equal-time matrix Eq.~\eqref{eq:GWG1G2_PiEqualTime}. Inserting it and writing $\mathbf{x}$ in terms of $\mathcal{X}^{F/B}$, the expression reduces to four source terms and a memory term,
\begin{equation}
\begin{aligned}
    \relax[\partial_t\mathcal{G}^{W}_{slab}(t)]_{\int} &=
          - 2\mathcal{X}^F_{icdk}(t_-)\, \rho_{si}^>\,  \rho_{lc}^>\, \rho_{da}^<\, \rho_{kb}^<
          - 2\mathcal{X}^B_{icdk}(t_-)\, \rho_{si}^>\,  \rho_{lc}^>\, \rho_{da}^>\, \rho_{kb}^> \\
    &\quad+ 2\mathcal{X}^F_{icdk}(t_+)\, \rho_{si}^<\,  \rho_{lc}^<\, \rho_{da}^>\, \rho_{kb}^>
          + 2\mathcal{X}^B_{icdk}(t_+)\, \rho_{si}^<\,  \rho_{lc}^<\, \rho_{da}^<\, \rho_{kb}^< \\
    &\quad+ 2\mathfrak{h}^{W}_{scdb}(t)\;  \mathcal{G}^{W}_{dlac}(t).
\end{aligned}
\label{eq:GWG1G2_intterm}
\end{equation}
Here all density matrices are evaluated at $t$, and the memory kernel collects the coefficients of $2\mathcal{G}^{W}_{dlac}$,
\begin{equation}
\begin{aligned}
    \mathfrak{h}^{W}_{slab}(t) &= -i\xi\left[\mathcal{X}^F_{ilak}(t_-)\, \rho_{si}^>\, \rho_{kb}^< - \mathcal{X}^F_{ilak}(t_+)\,\rho_{si}^<\, \rho_{kb}^> \right]
    -i\xi\left[\mathcal{X}^B_{ilak}(t_-)\,\rho_{si}^>\, \rho_{kb}^> - \mathcal{X}^B_{ilak}(t_+)\,\rho_{si}^<\, \rho_{kb}^<\right]\\
    &= \xi\,{\wedge}_{ilak}\left[\rho^>_{si}\,(\rho^>{-}\rho^<)_{kb} + (\rho^>{-}\rho^<)_{si}\,\rho^>_{kb}\right]
    - \xi\,{\vee}_{ilak}\left[\rho^<_{si}\,(\rho^>{-}\rho^<)_{kb} + (\rho^>{-}\rho^<)_{si}\,\rho^<_{kb}\right]\\
    &= {\wedge}_{ilak}\left[\rho^>_{si}\,\delta_{kb} + \delta_{si}\,\rho^>_{kb}\right]
    - {\vee}_{ilak}\left[\rho^<_{si}\,\delta_{kb} + \delta_{si}\,\rho^<_{kb}\right].
\end{aligned}
\label{eq:GWG1G2_hW}
\end{equation}
The second line replaces $\mathcal{X}^{F/B}$ with $\vee$ and $\wedge$ and collects the loss and gain terms. The third uses the equal-time (anti)commutation relation $(\rho^> - \rho^<)_{kb} = \xi\,\delta_{kb}$. Conjugating termwise, with the Hermiticity of $\rho^\gtrless$ and the real-time conjugation rule of the interaction tensors, the kernel obeys
\begin{equation}
    \mathfrak{h}^{W*}_{slab}(t) = \mathfrak{h}^{W}_{bals}(t).
    \label{eq:GWG1G2_hWconj}
\end{equation}
The memory term $\mathfrak{h}^{W}_{scdb}\,\mathcal{G}^{W}_{dlac}$ obeys the same contraction structure as the recursion Eq.~\eqref{eq:GWsyn_Wrec}. For $\mathcal{G}^{W,2\rm nd}$ only the four source terms of Eq.~\eqref{eq:GWG1G2_intterm} survive, since its endpoint values carry no $\mathcal{G}^{W}$ term.

\subsection{$\mathbf{\Pi}$ Term}
The second contribution comes from the explicit $t$ dependence of the first argument of the external bubble, at fixed integration domain,
\begin{equation*}
    [\partial_t\mathcal{G}^{W}_{slab}(t)]_{\mathbf{\Pi}} = \sum_\alpha \int_{\mathcal{C}} dz'\; \big[\partial_t \mathbf{\Pi}_{\bullet\alpha,skib}(t_-, z')\big]\; \boldsymbol{\varepsilon}^{-1}_{\alpha\bullet,ilak}(z', t_-).
\end{equation*}
This is where the GKBA Green's functions enter. The particle--hole bubble carries the time $t$ in \emph{both} of its propagators, but in different slots: writing out $\mathbf{\Pi}_{\beta\alpha,skib}(t_-,z') = \xi i\, G_{si}\big(p_\beta(t_-), z'\big)\, G_{kb}\big(p_\alpha(z'), t_-\big)$, the first propagator has $t$ in its first argument and the second has $t$ in its second argument. The GKBA reconstruction handles the two cases with opposite-side derivatives: for $t > t'$ the advanced piece of the reconstruction vanishes, so
\begin{equation*}
    \begin{aligned}
        \partial_t G^\gtrless(t,t') &\approx \xi\,\partial_t G^{R,\mathrm{MF}}(t,t')\,\rho^\gtrless(t')
        = -i\,\xi\, h_o^{\rm MF}(t)\, G^{R,\mathrm{MF}}(t,t')\,\rho^\gtrless(t')
        \approx -i\, h_o^{\rm MF}(t)\, G^\gtrless(t,t'),
    \end{aligned}
\end{equation*}
while for $t'' < t$ the retarded piece vanishes, so
\begin{equation*}
    \begin{aligned}
        \partial_t G^\gtrless(t'',t) &\approx -\xi\,\partial_t\, \rho^{\gtrless}(t'')\,G^{A,\mathrm{MF}}(t'',t)
        = -i\,\xi\, \rho^\gtrless(t'')\, G^{A,\mathrm{MF}}(t'',t)\, h^{{\rm MF}\dagger}_o(t)
        \approx  i\, G^\gtrless(t'',t)\, h^{{\rm MF}\dagger}_o(t).
    \end{aligned}
\end{equation*}
Both conditions hold throughout the integration region, so the derivative of the bubble closes back onto bubbles,
\begin{equation*}
    \partial_t \mathbf{\Pi}_{\bullet\alpha,skib}(t_-, z') = -i\, h^{\rm MF}_{o,sx}(t)\, \mathbf{\Pi}_{\bullet\alpha,xkib}(t_-, z') + i\, \mathbf{\Pi}_{\bullet\alpha,skix}(t_-, z')\, h^{{\rm MF}\dagger}_{o,xb}(t),
\end{equation*}
and since $h_o^{\rm MF}(t)$ does not depend on the integration variable, the $z'$ integral simply rebuilds $\mathcal{G}^{W}$:
\begin{equation}
    [\partial_t\mathcal{G}^{W}_{slab}(t)]_{\mathbf{\Pi}} = -i\, h^{\rm MF}_{o,sx}(t)\, \mathcal{G}^{W}_{xlab}(t) + i\, \mathcal{G}^{W}_{slax}(t)\, h^{{\rm MF}\dagger}_{o,xb}(t),
    \label{eq:GWG1G2_Piterm}
\end{equation}
and likewise for $\mathcal{G}^{W,2\rm nd}$.

\subsection{$\varepsilon^{-1}$ Term}
What remains is the contribution from the $t$ dependence of the second argument of $\boldsymbol{\varepsilon}^{-1}(z', t_-)$,
\begin{equation*}
    [\partial_t\mathcal{G}^{W}_{slab}(t)]_{\varepsilon} = \sum_\alpha \int_{\mathcal{C}} dz'\; \mathbf{\Pi}_{\bullet\alpha,skib}(t_-, z')\; \partial_t\, \boldsymbol{\varepsilon}^{-1}_{\alpha\bullet,ilak}(z', t_-).
\end{equation*}
Since the derivative acts on the second argument, we expand $\boldsymbol{\varepsilon}^{-1}$ with the left-grouped recursion of Eq.~\eqref{eq:GWsyn_eps}, in which that argument enters exclusively through the closing bubble $\mathbf{\Pi}(\,\cdot\,, t_-)$ of every term of the series. The derivative accordingly produces two types of terms,
\begin{equation*}
    [\partial_t\mathcal{G}^{W}]_{\varepsilon} = [\partial_t\mathcal{G}^{W}]_{\varepsilon,\mathbf{\Pi}} + [\partial_t\mathcal{G}^{W}]_{\varepsilon,\int},
\end{equation*}
$\mathbf{\Pi}$ \emph{terms}, in which $\partial_t$ hits the closing bubble, and \emph{boundary terms}, from differentiating the endpoint of the internal convolutions.

\subsubsection*{$[\partial_t\mathcal{G}^{W}]_{\varepsilon,\mathbf{\Pi}}$ Part}
Every term of the series for $\boldsymbol{\varepsilon}^{-1}$ ends in the closing bubble, written out with the orbital indices
$\mathbf{\Pi}_{\gamma\beta,nlam}(z'', t_-) = \xi i\, G_{na}\big(p_\gamma(z''), t_-\big)\, G_{lm}\big(p_\beta(t_-), z''\big)$. Exactly as in the $\mathbf{\Pi}$ term, its two propagators carry the time $t$ in opposite slots, so the GKBA derivative structure delivers one drift of each kind --- a conjugate drift on the orbital $a$ and a forward drift on the orbital $l$:
\begin{equation*}
    \partial_t \mathbf{\Pi}_{\gamma\beta,nlam}(z'', t_-) = -i\, h^{\rm MF}_{o,lx}(t)\, \mathbf{\Pi}_{\gamma\beta,nxam}(z'', t_-) + i\, \mathbf{\Pi}_{\gamma\beta,nlxm}(z'', t_-)\, h^{{\rm MF}\dagger}_{o,xa}(t).
\end{equation*}
Replacing the closing bubble term by term resums the series back into $\boldsymbol{\varepsilon}^{-1}$, and the $z'$ integral rebuilds $\mathcal{G}^{W}$:
\begin{equation}
    [\partial_t\mathcal{G}^{W}_{slab}(t)]_{\varepsilon,\mathbf{\Pi}} = -i\, h^{\rm MF}_{o,lx}(t)\, \mathcal{G}^{W}_{sxab}(t) + i\, \mathcal{G}^{W}_{slxb}(t)\, h^{{\rm MF}\dagger}_{o,xa}(t),
    \label{eq:GWG1G2_epsPiterm}
\end{equation}
and likewise for $\mathcal{G}^{W,2\rm nd}$, whose single bubble is also its closing bubble.

\subsubsection*{$[\partial_t\mathcal{G}^{W}]_{\varepsilon,\int}$ Part}
The boundary terms come from the single free internal integral of the ladder term $2\boldsymbol{\varepsilon}^{-1}\hat{\mathbf{x}}\,\mathbf{\Pi}$. Differentiating its endpoint evaluates the integrand at the turning point, $z'' = (t^-)_\pm$, with the relative minus sign supplied by the contour orientation:
\begin{equation}
\begin{aligned}
    \partial_t\, \boldsymbol{\varepsilon}^{-1}_{ilak}(z', t_-)\Big|_{\rm bdy}
    &= 2\boldsymbol{\varepsilon}^{-1}_{ighk}\big(z', t_-\big)\, \hat{\mathbf{x}}_{hmng}(t_-)\, \mathbf{\Pi}_{nlam}\big((t^-)_-, t_-\big)\\
    &\quad- 2\boldsymbol{\varepsilon}^{-1}_{ighk}\big(z', t_+\big)\, \hat{\mathbf{x}}_{hmng}(t_+)\, \mathbf{\Pi}_{nlam}\big((t^-)_+, t_-\big).
\end{aligned}
\label{eq:GWG1G2_epsbdy}
\end{equation}
The second-order part $2\hat{\mathbf{x}}\mathbf{\Pi}$ has no internal convolution, so $\mathcal{G}^{W,2\rm nd}$ has no term of this kind. The factor of $\boldsymbol{\varepsilon}^{-1}$ can be pulled out of the difference using its Keldysh symmetry, as its second argument carries the later time throughout the $z'$ integration region, and we recognize the combination $2\hat{\mathbf{x}}\mathbf{\Pi}$ as the bare part of the endpoint formula Eq.~\eqref{eq:GWG1G2_endpoint}:
\begin{equation}
\begin{aligned}
    \partial_t\, \boldsymbol{\varepsilon}^{-1}_{ilak}(z', t_-)\Big|_{\rm bdy}
    = \boldsymbol{\varepsilon}^{-1}_{ighk}(z', t_-)\, \Big[ &\boldsymbol{\varepsilon}^{-1}_{hlag}\big((t^-)_-, t_-\big) - 2\hat{\mathbf{x}}_{hmng}(t_-)\,\mathcal{G}^{W}_{nlam}(t) \\
    -\, &\boldsymbol{\varepsilon}^{-1}_{hlag}\big((t^-)_+, t_-\big) + 2\hat{\mathbf{x}}_{hmng}(t_+)\,\mathcal{G}^{W}_{nlam}(t) \Big],
\end{aligned}
\label{eq:GWG1G2_epsbdyfour}
\end{equation}
where we again leave the ones matrix attached to $\mathcal{G}^{W}$ implicit. The two $\mathcal{G}^{W}$ terms cancel,
\begin{equation}
    -2\,\boldsymbol{\varepsilon}^{-1}_{ighk}(z', t_-)\,\Big[\hat{\mathbf{x}}_{hmng}(t_-) - \hat{\mathbf{x}}_{hmng}(t_+)\Big]\,\mathcal{G}^{W}_{nlam}(t) = 0.
    \label{eq:GWG1G2_epsGcancel}
\end{equation}
To see this, note that the $\boldsymbol{\varepsilon}^{-1}$ on the left is independent of its column, while the implicit ones matrix attached to $\mathcal{G}^{W}$ is independent of its row. The matrix product therefore reduces each of the two terms in the bracket to a sum over its diagonal components, $\sum_\gamma \mathbf{x}_{\gamma,hmng}(t_-) = \sum_\gamma \mathbf{x}_{\gamma,hmng}(t_+) = \big[\mathcal{X}^F + \mathcal{X}^B\big]_{hmng}(t)$, which is branch independent, and the difference vanishes. The boundary term is therefore
\begin{equation}
    \partial_t\, \boldsymbol{\varepsilon}^{-1}_{ilak}(z', t_-)\Big|_{\rm bdy}
    = \boldsymbol{\varepsilon}^{-1}_{ighk}(z', t_-)\, \Big[\boldsymbol{\varepsilon}^{-1}_{hlag}\big((t^-)_-, t_-\big) - \boldsymbol{\varepsilon}^{-1}_{hlag}\big((t^-)_+, t_-\big)\Big].
    \label{eq:GWG1G2_epsbdydisc}
\end{equation}
Each $\boldsymbol{\varepsilon}^{-1}$ in this expression is column independent, since its second argument is at the later time. With Eq.~\eqref{eq:GWG1G2_endpointrows}, which writes the endpoint rows in terms of $\mathcal{X}^{F/B}$ and $\rho^\gtrless$, we obtain
\begin{equation}
    \begin{aligned}
        \sum_\gamma \Big[\boldsymbol{\varepsilon}^{-1}_{\gamma\bullet,hlag}\big((t^-)_-, t_-\big) &- \boldsymbol{\varepsilon}^{-1}_{\gamma\bullet,hlag}\big((t^-)_+, t_-\big)\Big] \\
        &= -2\xi i\left[\mathcal{X}^F_{hmng}(t_-)\, \rho^{<}_{na}\,\rho^{>}_{lm} - \mathcal{X}^F_{hmng}(t_+)\, \rho^{>}_{na}\,\rho^{<}_{lm}\right] \\
        &\quad\, -2\xi i\left[\mathcal{X}^B_{hmng}(t_-)\, \rho^{>}_{na}\,\rho^{>}_{lm} - \mathcal{X}^B_{hmng}(t_+)\, \rho^{<}_{na}\,\rho^{<}_{lm}\right]\\
        &= 2\mathfrak{h}^{W}_{lhga}(t).
    \end{aligned}
    \label{eq:GWG1G2_epsbdyrows}
\end{equation}
This is the same memory kernel that appeared in the $\int$ term. Inserted into Eq.~\eqref{eq:GWG1G2_epsbdydisc}, it relates the boundary term of the derivative of $\boldsymbol{\varepsilon}^{-1}$ to $\boldsymbol{\varepsilon}^{-1}$ itself, and the $z'$ integral of the expression at the start of this subsection rebuilds $\mathcal{G}^{W}$:
\begin{equation}
    [\partial_t\mathcal{G}^{W}_{slab}(t)]_{\varepsilon,\int} = 2\mathcal{G}^{W}_{scdb}(t)\; \mathfrak{h}^{W}_{ldca}(t).
    \label{eq:GWG1G2_epsintterm}
\end{equation}

This is the conjugate partner of the memory kernel of the $\int$ term. It does not seem to follow the contraction alignment of every other four-index tensor expression in the m$GW$ theory, but this is superficial. With the conjugation rule Eq.~\eqref{eq:GWG1G2_hWconj}, $\mathfrak{h}^{W}_{ldca} = \mathfrak{h}^{W*}_{acdl} \equiv \mathfrak{h}^{W\dagger}_{dlac}$, the pair-space adjoint of Sec.~\ref{sec:TPPXG1G2}, the term becomes $2\mathcal{G}^{W}_{scdb}(t)\, \mathfrak{h}^{W\dagger}_{dlac}(t)$, which has the standard contraction structure and mirrors the coherent $h_o^{\rm MF}\mathcal{G}^{W}$ and $\mathcal{G}^{W}h_o^{{\rm MF}\dagger}$ terms of the EOM.

\subsection{Final Equation of Motion}
Collecting all terms, the total derivative is
\begin{equation}
\begin{aligned}
    \partial_t \tilde{\mathcal{G}}^{W}_{slab}(t) &=
          - 2\mathcal{X}^F_{icdk}(t_-)\, \rho_{si}^>\,  \rho_{lc}^>\, \rho_{da}^<\, \rho_{kb}^<
        \;-\; 2\mathcal{X}^B_{icdk}(t_-)\, \rho_{si}^>\,  \rho_{lc}^>\, \rho_{da}^>\, \rho_{kb}^> \\
    &\quad+ 2\mathcal{X}^F_{icdk}(t_+)\, \rho_{si}^<\,  \rho_{lc}^<\, \rho_{da}^>\, \rho_{kb}^>
        \;+\; 2\mathcal{X}^B_{icdk}(t_+)\, \rho_{si}^<\,  \rho_{lc}^<\, \rho_{da}^<\, \rho_{kb}^< \\
    &\quad+ 2\mathfrak{h}^{W}_{scdb}(t)\,  \tilde{\mathcal{G}}^{W}_{dlac}(t)
        \;-\; i\, h^{\rm MF}_{o,sx}(t)\, \tilde{\mathcal{G}}^{W}_{xlab}(t) \;+\; i\, \tilde{\mathcal{G}}^{W}_{slax}(t)\, h^{{\rm MF}\dagger}_{o,xb}(t) \\
    &\quad- i\, h^{\rm MF}_{o,lx}(t)\, \tilde{\mathcal{G}}^{W}_{sxab}(t) \;+\; i\, \tilde{\mathcal{G}}^{W}_{slxb}(t)\, h^{{\rm MF}\dagger}_{o,xa}(t)
        \;+\; 2\tilde{\mathcal{G}}^{W}_{scdb}(t)\, \mathfrak{h}^{W}_{ldca}(t),
\end{aligned}
\label{eq:GWG1G2_totalraw}
\end{equation}
where we have restored the tilde notation for the GKBA-evaluated objects, and all density matrices are evaluated at time $t$.

To retain the contraction structure on the source terms, we introduce the four-index density-density tensors
\begin{equation}
    \begin{aligned}
        \mathfrak{P}^{>}_{slab}(t) &\equiv \rho^{>}_{sa}(t)\,\rho^{<}_{lb}(t),\qquad
        \mathfrak{P}^{<}_{slab}(t) \equiv \rho^{<}_{sa}(t)\,\rho^{>}_{lb}(t),\\
        \mathfrak{P}^{>>}_{slab}(t) &\equiv \rho^{>}_{sa}(t)\,\rho^{>}_{lb}(t),\qquad
        \mathfrak{P}^{<<}_{slab}(t) \equiv \rho^{<}_{sa}(t)\,\rho^{<}_{lb}(t),
    \end{aligned}
    \label{eq:GWG1G2_Pfrak}
\end{equation}
which give the final expression
\begin{equation}
    \begin{aligned}
        \partial_t \tilde{\mathcal{G}}^{W}_{slab}(t) &= -i\, h^{\rm MF}_{o,sx}\, \tilde{\mathcal{G}}^{W}_{xlab} - i\, h^{\rm MF}_{o,lx}\, \tilde{\mathcal{G}}^{W}_{sxab} + i\, \tilde{\mathcal{G}}^{W}_{slxb}\, h^{{\rm MF}\dagger}_{o,xa} + i\, \tilde{\mathcal{G}}^{W}_{slax}\, h^{{\rm MF}\dagger}_{o,xb}\\
        &\quad+ 2\Big\{ i\,\big[{\wedge}+{\vee}\big]_{icdk} \Big[ \mathfrak{P}^{>}_{skib}\,\mathfrak{P}^{<}_{dlac} + \mathfrak{P}^{<}_{skib}\,\mathfrak{P}^{>}_{dlac} \Big]\\
        &\qquad\quad - 2i\,{\wedge}_{icdk}\; \mathfrak{P}^{>>}_{skib}\,\mathfrak{P}^{>>}_{dlac}
        - 2i\,{\vee}_{icdk}\; \mathfrak{P}^{<<}_{skib}\,\mathfrak{P}^{<<}_{dlac} \Big\} \\
        &\quad+ 2\mathfrak{h}^{W}_{scdb}\, \tilde{\mathcal{G}}^{W}_{dlac} + 2\tilde{\mathcal{G}}^{W}_{scdb}\, \mathfrak{h}^{W\dagger}_{dlac},
    \end{aligned}
    \label{eq:GWG1G2_total}
\end{equation}
where all contractions match the contraction structure of m$GW$. The source is exactly twice the particle--particle source, written with the $\mathfrak{P}$ tensors to keep the m$GW$ contraction structure.  In both equations the source carries one interaction line and generates the second-order diagrams of the history integral after the correlator is contracted with $\mathcal{X}$; the factor 2 is the double counting of these diagrams, Sec.~\ref{sec:mGWsymm}.  The counterterm, as mentioned previously, obeys the same source equation, but with the memory terms removed
\begin{equation}
    \begin{aligned}
        \partial_t \tilde{\mathcal{G}}^{W,2\rm nd}_{slab}(t) &= -i\, h^{\rm MF}_{o,sx}\, \tilde{\mathcal{G}}^{W,2\rm nd}_{xlab} - i\, h^{\rm MF}_{o,lx}\, \tilde{\mathcal{G}}^{W,2\rm nd}_{sxab} + i\, \tilde{\mathcal{G}}^{W,2\rm nd}_{slxb}\, h^{{\rm MF}\dagger}_{o,xa} + i\, \tilde{\mathcal{G}}^{W,2\rm nd}_{slax}\, h^{{\rm MF}\dagger}_{o,xb}\\
        &\quad+ 2\Big\{ i\,\big[{\wedge}+{\vee}\big]_{icdk} \Big[ \mathfrak{P}^{>}_{skib}\,\mathfrak{P}^{<}_{dlac} + \mathfrak{P}^{<}_{skib}\,\mathfrak{P}^{>}_{dlac} \Big]\\
        &\qquad\quad - 2i\,{\wedge}_{icdk}\; \mathfrak{P}^{>>}_{skib}\,\mathfrak{P}^{>>}_{dlac}
        - 2i\,{\vee}_{icdk}\; \mathfrak{P}^{<<}_{skib}\,\mathfrak{P}^{<<}_{dlac} \Big\},
    \end{aligned}
    \label{eq:GWG1G2_total2nd}
\end{equation}
and the history integral is $I_{sj} = 2[\mathcal{X}^F+\bar{\mathcal{X}}^B]_{ablj}\big[\tilde{\mathcal{G}}^{W} - \tfrac12\tilde{\mathcal{G}}^{W,2\rm nd}\big]_{slab}$.

\section{m$GW$: RTDE Equations of Motion}
\label{sec:GWRTDE}

We now turn to the RTDE for the retarded and the lesser components of the Green's function, this time for the m$GW$ self-energy~\cite{Schroedter2026RTDE}. The program is the same as for the particle--particle channel: write the history integral exactly in terms of a two-time auxiliary tensor, and then show that this tensor obeys an equation of motion that is local in $t$ at fixed $t'$. The tools are those of the two preceding sections --- the contour-reflection symmetry of the self-energy, the Keldysh symmetry of $\boldsymbol{\varepsilon}^{-1}$ [Eq.~\eqref{main-eq:KeldyshSymm} of the main text] in its second argument, and the endpoint evaluation of $\boldsymbol{\varepsilon}^{-1}$.
\subsection{History Integral}
For fixed $t'$, the history integrals of the retarded and the lesser function, Eqs.~\eqref{main-eq:KBERI} and \eqref{main-eq:KBELI} of the main text, contain the self-energy only at $\bar{t} < t$, where the retarded self-energy reduces to the difference of its greater and lesser components,
\begin{equation}
\begin{aligned}
    I_{sj}(t,t') &= \int_{t'}^{t} d\bar{t}\; \Sigma_{si}^R (t, \bar{t})\, G^{R/<}_{ij} (\bar{t}, t') + \int_{0}^{t'} d\bar{t}\, \Big[ \Sigma_{si}^>(t, \bar{t})\, G^<_{ij}(\bar{t}, t') - \Sigma_{si}^<(t, \bar{t})\, G^>_{ij}(\bar{t}, t') \Big]\\
    &= \int_{t'}^{t} d\bar{t} \left[ \Sigma_{si}^>(t, \bar{t}) - \Sigma_{si}^<(t, \bar{t}) \right] G^{R/<}_{ij}(\bar{t}, t') + \int_{0}^{t'} d\bar{t}\, \Big[ \Sigma_{si}^>(t, \bar{t})\, G^<_{ij}(\bar{t}, t') - \Sigma_{si}^<(t, \bar{t})\, G^>_{ij}(\bar{t}, t') \Big].
\end{aligned}
    \label{eq:GWRTDE_I_J}
\end{equation}

The second integral is present only for the lesser function. As in Sec.~\ref{sec:GWG1G2}, the correlated self-energy carries the counterterm $-\Sigma^{\rm 2B}$ of Eq.~\eqref{eq:GWsyn_Sigma}. It is carried along linearly through all steps below and reappears as $-\tfrac12\mathcal{F}^{W,2\rm nd}$ in Eq.~\eqref{eq:GWRTDE_Ifinal_J}; until then we treat only the first term of Eq.~\eqref{eq:GWsyn_Sigma}.

As in the particle--particle derivation, a choice of argument order is required before expanding: in $\Sigma^\gtrless_{ij}(t,\bar{t})$ the \emph{first} argument carries the later time, whereas in $\mathbf{W}^{(2),c} = 2\boldsymbol{\varepsilon}^{-1}\hat{\mathbf{x}}^{(2)}$ the bare vertex sits at the second argument, where it would remain inside the $\bar{t}$ integral. We cure this by moving the later time to the second argument with the contour-reflection symmetry of the self-energy, Eq.~\eqref{main-eq:Greflectsymm} of the main text, $\Sigma_{ij}(z,z') = -\Sigma^*_{ji}(\bwz',\bwz)$. In components,
\begin{equation}
    \Sigma^>_{si}(t,\bar{t}) = -\big[\Sigma^>_{is}(\bar{t},t)\big]^*, \qquad \Sigma^<_{si}(t,\bar{t}) = -\big[\Sigma^<_{is}(\bar{t},t)\big]^*,
    \label{eq:GWRTDE_reflect_J}
\end{equation}
so that the bare vertex of the objects appearing in the integral is evaluated at the external time $t$.

For $\bar{t} < t$, the later time now sits at the second argument of the self-energy, which is the configuration of the G1--G2 derivation. We start from Eq.~\eqref{eq:GWG1G2_SigmaW2}, insert $\mathbf{W}^{(2),c} = 2\boldsymbol{\varepsilon}^{-1}\hat{\mathbf{x}}^{(2)}$, Eq.~\eqref{eq:GWsyn_W2Ex}, which holds because the second argument carries the later time, and write out the orbital contractions as in Eq.~\eqref{eq:GWG1G2_Iexplicit}, with the external labels $(i,s)$:
\begin{equation}
    \Sigma_{is}(\bar{z}, z) = 2i\; \boldsymbol{\varepsilon}^{-1}_{\alpha\beta,ilak}(\bar{z}, z)\; \mathbf{x}^{(2)}_{\beta,absl}(z)\; G_{kb}\big(p_\alpha(\bar{z}),\, p_\beta(z)\big),
\label{eq:GWRTDE_SigmaW2_J}
\end{equation}
where the sums over the alignment indices $\alpha$ and $\beta$ are implied. Since $\bar{t} < t$, two simplifications occur: $\boldsymbol{\varepsilon}^{-1}$ is independent of $\beta$, by its Keldysh symmetry in the second argument (every term of its series contains the column index only on its closing bubble, as shown above Eq.~\eqref{eq:GWG1G2_Ibullet}), and the Keldysh symmetry of $G$ makes it independent of $\beta$ as well. The sum over $\beta$ therefore acts only on the interaction vector $\mathbf{x}^{(2)}$, which gives the branch-independent sum of Eq.~\eqref{eq:GWsyn_x}:
\begin{equation}
    \Sigma_{is}(\bar{z}, z)\big|_{\bar{t}<t} = 2i\,\big[\mathcal{X}^F + \bar{\mathcal{X}}^B\big]_{absl}(t)\, \sum_\alpha\, \boldsymbol{\varepsilon}^{-1}_{\alpha\bullet,ilak}(\bar{z}, z)\; G_{kb}\big(p_\alpha(\bar{z}),\, z\big).
    \label{eq:GWRTDE_Sigmacollapse_J}
\end{equation}

What remains of the matrix structure is the row index $\alpha$, which also sets the first argument of $G$. Anticipating the undoing of the reflection below, we collect the sum over the rows into the contour function
\begin{equation}
    \Lambda^{W}_{abli}(z,\bar{z}) \equiv \sum_\alpha \big[\boldsymbol{\varepsilon}^{-1}_{\alpha\bullet,ilak}(\bar{\bwz}, z)\big]^*\, G_{bk}\big(z, p_\alpha(\bar{z})\big),
    \label{eq:GWRTDE_Lambda}
\end{equation}
where $z$ is any contour point at the later time $t$: by the Keldysh symmetry of $\boldsymbol{\varepsilon}^{-1}$ in its second argument and of $G$ in its first, $\Lambda^W$ does not depend on the branch of $z$, and its Keldysh components, $\Lambda^{W,\gtrless}(t,\bar{t}) \equiv \Lambda^W(t_\pm,\bar{t}_\mp)$ and $\Lambda^{W,R}(t,\bar{t}) \equiv \theta(t-\bar{t})\big[\Lambda^{W,>} - \Lambda^{W,<}\big](t,\bar{t})$, are fixed by the branch of $\bar{z}$. The row index comes from the first vertex of the chain, which is anchored on the external argument $\bar{z}$, so that row $1$ carries the interaction component $\mathcal{X}^F$ and row $2$ the component $\mathcal{X}^B$ of $\mathbf{x}$, Eq.~\eqref{eq:GWsyn_x}.

Extracting the Keldysh components of Eq.~\eqref{eq:GWRTDE_Sigmacollapse_J}, $\Sigma^\gtrless_{is}(\bar{t},t) = \Sigma_{is}(\bar{t}_\pm, z)$%
, with the branch of the first argument of $G$ set by the row, $p_1(\bar{t}_\pm) = \bar{t}_\pm$ and $p_2(\bar{t}_\pm) = \bar{t}_\mp$, and with the contour-reflection symmetry of $G$, $\big[G_{kb}\big(p_\alpha(\bar{t}_\pm), z\big)\big]^* = -G_{bk}\big(t_\pm, p_\alpha(\bar{t}_\mp)\big)$, gives
\begin{equation}
    \Sigma^{\gtrless}_{is}(\bar{t},t) = -2i\,\big[\mathcal{X}^F + \bar{\mathcal{X}}^B\big]_{absl}(t)\, \big[\Lambda^{W,\gtrless}_{abli}(t,\bar{t})\big]^*.
    \label{eq:GWRTDE_Sigmagtrless_J}
\end{equation}
Finally, we undo the reflection. Complex conjugation reverses the index string of the branch-independent sum, $\big[\mathcal{X}^F + \bar{\mathcal{X}}^B\big]^*_{absl} = -\big[\mathcal{X}^F + \bar{\mathcal{X}}^B\big]_{lsba} = -\big[\mathcal{X}^F + \bar{\mathcal{X}}^B\big]_{slab}$, by the conjugation symmetries of ${\vee}$ and ${\wedge}$ and a double transposition. This minus sign cancels the one of the reflection, and conjugating the prefactor $-2i$ gives $\Sigma^{\gtrless}_{si}(t,\bar{t}) = 2i\,\big[\mathcal{X}^F + \bar{\mathcal{X}}^B\big]_{slab}(t)\, \Lambda^{W,\gtrless}_{abli}(t,\bar{t})$. Inserting the result into the history integral, Eq.~\eqref{eq:GWRTDE_I_J}, with the transposition (anti)symmetry of the interaction tensors, $\big[\mathcal{X}^F + \bar{\mathcal{X}}^B\big]_{slab} = \xi\big[\mathcal{X}^F + \bar{\mathcal{X}}^B\big]_{lsab}$, and restoring the counterterm gives
\begin{equation}
    I_{sj}(t,t') = 2\xi\,\big[\mathcal{X}^F + \bar{\mathcal{X}}^B\big]_{lsab}(t)\; \Big[\mathcal{F}^{W}_{abjl}(t,t') - \tfrac12\,\mathcal{F}^{W,2\rm nd}_{abjl}(t,t')\Big],
    \label{eq:GWRTDE_Ifinal_J}
\end{equation}
where we have defined the two-time object,
\begin{equation}
\begin{aligned}
    \mathcal{F}^{W}_{abjl}(t,t') &= i \int_{t'}^{t} d\bar{t}\, \Lambda^{W,R}_{abli}(t,\bar{t})\, G^{R/<}_{ij}(\bar{t}, t')\\
    &\quad + i \int_{0}^{t'} d\bar{t}\, \Big[\Lambda^{W,>}_{abli}(t,\bar{t})\, G^<_{ij}(\bar{t},t') - \Lambda^{W,<}_{abli}(t,\bar{t})\, G^>_{ij}(\bar{t},t')\Big],
\end{aligned}
\label{eq:GWRTDE_Fdef_J}
\end{equation}
and $\mathcal{F}^{W,2\rm nd}$, the part of $\mathcal{F}^{W}$ that generates the second-order diagrams of the history integral, is the same object with $\boldsymbol{\varepsilon}^{-1}$ truncated to the first term $2\hat{\mathbf{x}}\mathbf{\Pi}$ of Eq.~\eqref{eq:GWsyn_eps}.

The term containing $-\tfrac12\mathcal{F}^{W,2\rm nd}$ is the history integral of $-\Sigma^{\rm 2B}$. Unlike $\mathcal{F}^{W}$, the counterterm $\mathcal{F}^{W,2\rm nd}$ has the (anti)symmetry $\mathcal{F}^{W,2\rm nd}_{abjl} = \xi\mathcal{F}^{W,2\rm nd}_{bajl}$, since at second order the legs $a,b$ attach to the same index pair of a single vertex.

\subsection{Equation of Motion for $\mathcal{F}^{W}$}
Before differentiating, we note that just as in the G1--G2 equations, the counterterm $\mathcal{F}^{W,2\rm nd}$ will obey a similar equation of motion as $\mathcal{F}^{W}$, only missing the terms which come from the recursive term in the definition of $\boldsymbol{\varepsilon}^{-1}$.

As before, the definition Eq.~\eqref{eq:GWRTDE_Fdef_J} is the starting point for the derivation. $\mathcal{F}^{W}$ depends on $t$ in three distinct ways: through the upper limit of the first $\bar{t}$ integral, through the first argument of the Green's function $G_{bk}\big(z,p_\alpha(\bar{z})\big)$ in $\Lambda^W$, and through the second argument of $\boldsymbol{\varepsilon}^{-1}(\bar{\bwz}, z)$ in $\Lambda^W$ --- the same argument that was differentiated in the $\boldsymbol{\varepsilon}^{-1}$ term of the G1--G2 derivation. The time derivative accordingly splits into three terms,
\begin{equation}
    \partial_t\mathcal{F}^{W}_{abjl}(t,t') = [\partial_t\mathcal{F}^{W}_{abjl}(t,t')]_{\int} + [\partial_t\mathcal{F}^{W}_{abjl}(t,t')]_{G} + [\partial_t\mathcal{F}^{W}_{abjl}(t,t')]_{\varepsilon},
    \label{eq:GWRTDE_EOMsplit_J}
\end{equation}
which we evaluate in turn.
\subsection{$\int$ Term}
Since the first integral of Eq.~\eqref{eq:GWRTDE_Fdef_J} is an ordinary real-time integral, differentiating its upper limit simply evaluates its integrand at $\bar{t} = t^-$, while the second integral has fixed limits. There is no two-branch boundary structure here, because the branch assignments are already encoded in the component labels:
\begin{equation}
\begin{aligned}
    \relax[\partial_t \mathcal{F}^{W}_{abjl}(t, t')]_{\int} &= i\Big[\Lambda^{W,>}_{abli}(t,t^-) - \Lambda^{W,<}_{abli}(t,t^-)\Big]\, G^{R/<}_{ij}(t,t'),\\
    \Lambda^{W,\gtrless}_{abli}(t,t^-) &= \big[\boldsymbol{\varepsilon}^{-1}_{1\bullet,ilak}\big((t^-)_\pm,z\big)\big]^*\, G^{\gtrless}_{bk}(t,t) + \big[\boldsymbol{\varepsilon}^{-1}_{2\bullet,ilak}\big((t^-)_\pm,z\big)\big]^*\, G^{\lessgtr}_{bk}(t,t),
\end{aligned}
\label{eq:GWRTDE_intbdy_J}
\end{equation}
where the infinitesimal shift is retained wherever equal-time components still need to be disambiguated. The equal-time rows $\big[\boldsymbol{\varepsilon}^{-1}_{1\bullet/2\bullet}\big((t^-)_\pm,z\big)\big]^*$ then follow from the endpoint evaluation, Eq.~\eqref{eq:GWG1G2_endpointrows}, by complex conjugation term by term. The interaction components conjugate with a mirrored branch label and a reversed index string, $\mathcal{X}^{F*}_{iefk}(t_\pm) = \mathcal{X}^F_{fkie}(t_\mp)$ and $\mathcal{X}^{B*}_{iefk}(t_\pm) = \bar{\mathcal{X}}^B_{fkie}(t_\mp)$ (the double transposition $\mathcal{X}_{kfei} = \mathcal{X}_{fkie}$ puts the vertex in chain order), the density products become the pair tensors $\mathfrak{P}_{aefl}$ of Eq.~\eqref{eq:GWG1G2_Pfrak}, and the memory tensor reverses its full index string, $\mathcal{G}^{W*}_{flae}(t) = -\,\mathcal{G}^{W}_{ealf}(t) = -\,\mathcal{G}^{W}_{aefl}(t)$ [Eqs.~\eqref{eq:GWG1G2_Gconj} and \eqref{eq:GWG1G2_Gsym}]:
\begin{equation}
\begin{aligned}
    \big[\boldsymbol{\varepsilon}^{-1}_{1\bullet,ilak}\big((t^-)_\pm,z\big)\big]^* &= 2\Big[\xi i\,\mathfrak{P}^{\gtrless}_{aefl} - \mathcal{G}^{W}_{aefl}(t)\Big]\,\mathcal{X}^F_{fkie}(t_\mp),\\
    \big[\boldsymbol{\varepsilon}^{-1}_{2\bullet,ilak}\big((t^-)_\pm,z\big)\big]^* &= 2\Big[\xi i\,\mathfrak{P}^{\lessgtr\lessgtr}_{aefl} - \mathcal{G}^{W}_{aefl}(t)\Big]\,\bar{\mathcal{X}}^B_{fkie}(t_\mp),
\end{aligned}
\label{eq:GWRTDE_Erowsconj_J}
\end{equation}
with the upper (lower) of the two Keldysh component symbols read together with the upper (lower) branch label. For $\mathcal{F}^{W,2\rm nd}$ the $\mathcal{G}^{W}$ pieces are absent. Inserting these expressions into Eq.~\eqref{eq:GWRTDE_intbdy_J}, with $G^\gtrless_{bk}(t,t) = -i\xi\rho^\gtrless_{bk}$, and evaluating the interaction components in terms of $\vee$ and $\wedge$ gives
\begin{equation}
    \begin{aligned}
        \relax[\partial_t \mathcal{F}^{W}_{abjl}(t, t')]_{\int} = \Big\{
        &2\Big[\Big(\mathfrak{P}^{>}_{aefl}\,\rho^>_{bk} + \mathfrak{P}^{<}_{aefl}\,\rho^<_{bk}\Big)\big[{\wedge}+{\vee}\big]_{fkie}
        - 2\mathfrak{P}^{>>}_{aefl}\,{\wedge}_{fkie}\,\rho^>_{bk} - 2\mathfrak{P}^{<<}_{aefl}\,{\vee}_{fkie}\,\rho^<_{bk}\Big]\\
        &+ 2i\,\mathcal{G}^{W}_{aefl}(t)\,\big[{\vee}-{\wedge}\big]_{fbie}
        \Big\}\, G^{R/<}_{ij}(t,t').
    \end{aligned}
    \label{eq:GWRTDE_intterm_J}
\end{equation}

For $\mathcal{F}^{W,2\rm nd}$ only the first line survives, since its endpoint values, Eq.~\eqref{eq:GWRTDE_Erowsconj_J}, carry no $\mathcal{G}^W$ term.
\subsection{$G$ Term}
The second contribution comes from the $t$ dependence of the Green's function $G_{bk}\big(z,p_\alpha(\bar{z})\big)$ in $\Lambda^W$, and here we again use the GKBA. For $t > \bar{t}$ the advanced piece of the GKBA reconstruction vanishes, so $\partial_t G^{\gtrless}_{bk}(t,\bar{t}) \approx -i\,h^{\rm MF}_{o,bx}(t)\, G^{\gtrless}_{xk}(t,\bar{t})$ for both components, and the same drift acts on all of $\Lambda^W$, $\partial_t\Lambda^{W}_{abli}\big|_G = -i\,h^{\rm MF}_{o,bx}\,\Lambda^{W}_{axli}$. The quadratic open-system Hamiltonian is independent of the integration variable $\bar{t}$ and pulls out of both integrals, and the remaining terms exactly rebuild $\mathcal{F}^{W}$:
\begin{equation}
\begin{aligned}
    \relax[\partial_t\mathcal{F}^{W}_{abjl}(t,t')]_{G} &= i \int_{t'}^{t} d\bar{t}\, \partial_t\Lambda^{W,R}_{abli}(t,\bar{t})\big|_G\, G^{R/<}_{ij}(\bar{t}, t') + i \int_{0}^{t'} d\bar{t}\, \Big[\partial_t\Lambda^{W,>}_{abli}\big|_G\, G^<_{ij} - \partial_t\Lambda^{W,<}_{abli}\big|_G\, G^>_{ij}\Big]\\
    &= -i\,h^{\rm MF}_{o,bx}(t)\;\mathcal{F}^{W}_{axjl}(t,t'),
\end{aligned}
\label{eq:GWRTDE_Gterm_J}
\end{equation}
and likewise for $\mathcal{F}^{W,2\rm nd}$.
\subsection{$\varepsilon^{-1}$ Term}
What remains is the contribution from the $t$ dependence of the second argument of $\boldsymbol{\varepsilon}^{-1}(\bar{\bwz}, z)$ in $\Lambda^W$,
\begin{equation}
    \relax[\partial_t\mathcal{F}^{W}_{abjl}(t,t')]_{\varepsilon} = i \int_{t'}^{t} d\bar{t}\, \partial_t\Lambda^{W,R}_{abli}(t,\bar{t})\big|_\varepsilon\, G^{R/<}_{ij}(\bar{t}, t') + i \int_{0}^{t'} d\bar{t}\, \Big[\partial_t\Lambda^{W,>}_{abli}\big|_\varepsilon\, G^<_{ij} - \partial_t\Lambda^{W,<}_{abli}\big|_\varepsilon\, G^>_{ij}\Big].
    \label{eq:GWRTDE_epsterm_J}
\end{equation}

By definition, $\Lambda^W(z,\bar{z})$ contains $\boldsymbol{\varepsilon}^{-1}(\bar{\bwz}, z)$, Eq.~\eqref{eq:GWRTDE_Lambda}, whose first argument is at the earlier time $\bar{t}$. Since the second argument carries the latest time, the Keldysh symmetry of $\boldsymbol{\varepsilon}^{-1}$ in its second argument holds, and it suffices to differentiate $\boldsymbol{\varepsilon}^{-1}(\bar{z}, t_-)$ for a generic first argument $\bar{z} = \bar{t}_\pm$. This is exactly the object we differentiated in the $\boldsymbol{\varepsilon}^{-1}$ term of the G1--G2 section, where the first argument $z'$ was an earlier contour point that was integrated only at the very end, against the external bubble. Expanding $\boldsymbol{\varepsilon}^{-1}$ with the left-grouped recursion $\boldsymbol{\varepsilon}^{-1} = 2\hat{\mathbf{x}}\,\mathbf{\Pi} + 2\boldsymbol{\varepsilon}^{-1}\,\hat{\mathbf{x}}\,\mathbf{\Pi}$, in which the second argument enters only through the closing bubble, the derivative splits into $\mathbf{\Pi}$ terms and boundary terms,
\begin{equation*}
    \relax[\partial_t\mathcal{F}^{W}_{abjl}(t,t')]_{\varepsilon} = [\partial_t\mathcal{F}^{W}_{abjl}(t,t')]_{\varepsilon,\mathbf{\Pi}} + [\partial_t\mathcal{F}^{W}_{abjl}(t,t')]_{\varepsilon,\int}.
\end{equation*}

The resummation argument of the G1--G2 section applies without change: replacing the closing bubble, $\mathbf{\Pi}_{\gamma\beta,nlam}(z'', t_-) = \xi i\, G_{na}\big(p_\gamma(z''), t_-\big)\, G_{lm}\big(p_\beta(t_-), z''\big)$, by its GKBA derivative in every term of the series rebuilds $\boldsymbol{\varepsilon}^{-1}$, with a forward drift on the orbital $l$ and a conjugate drift on the orbital $a$, as in Eq.~\eqref{eq:GWG1G2_epsPiterm} before the contraction with the external bubble:
\begin{equation*}
    \partial_t\,\boldsymbol{\varepsilon}^{-1}_{ilak}(\bar{z},t_-)\Big|_{\mathbf{\Pi}} = -i\,h^{\rm MF}_{o,lx}(t)\,\boldsymbol{\varepsilon}^{-1}_{ixak}(\bar{z},t_-) + i\,\boldsymbol{\varepsilon}^{-1}_{ilxk}(\bar{z},t_-)\,h^{{\rm MF}\dagger}_{o,xa}(t).
\end{equation*}

By the Keldysh symmetry in the second argument, the same drift acts on both rows and for either branch of the first argument, and complex conjugation, $\big(h^{\rm MF}_{o,lx}\big)^* = h^{{\rm MF}\dagger}_{o,xl}$ and $\big(h^{{\rm MF}\dagger}_{o,xa}\big)^* = h^{\rm MF}_{o,ax}$, exchanges the two kinds of drift, so that it acts on all of $\Lambda^W$,
\begin{equation*}
    \partial_t\Lambda^{W}_{abli}(z,\bar{z})\Big|_{\varepsilon,\mathbf{\Pi}} = -i\,h^{\rm MF}_{o,ax}(t)\,\Lambda^{W}_{xbli}(z,\bar{z}) + i\,\Lambda^{W}_{abxi}(z,\bar{z})\,h^{{\rm MF}\dagger}_{o,xl}(t),
\end{equation*}
and reinserting into both integrals of Eq.~\eqref{eq:GWRTDE_Fdef_J} rebuilds $\mathcal{F}^{W}$:
\begin{equation}
    \relax[\partial_t\mathcal{F}^{W}_{abjl}(t, t')]_{\varepsilon,\mathbf{\Pi}} = -i\, h^{\rm MF}_{o,ax}(t)\, \mathcal{F}^{W}_{xbjl}(t,t') + i\, \mathcal{F}^{W}_{abjx}(t,t')\, h^{{\rm MF}\dagger}_{o,xl}(t),
    \label{eq:GWRTDE_epsPiterm_J}
\end{equation}
and likewise for $\mathcal{F}^{W,2\rm nd}$, whose single bubble is its closing bubble.

The boundary contribution has also already been computed in the G1--G2 derivation. Differentiating the length of the internal integral of the ladder term $2\boldsymbol{\varepsilon}^{-1}\hat{\mathbf{x}}\,\mathbf{\Pi}$ evaluates the integrand at the turning point, $(t^-)_\pm$, with the relative minus sign of the contour orientation. There $\boldsymbol{\varepsilon}^{-1}(\bar{z},t_-)$ is column degenerate, since $\bar{t} < t$, and factors out, and the remaining combination is the branch discontinuity of the endpoint rows, Eqs.~\eqref{eq:GWG1G2_epsbdydisc} and \eqref{eq:GWG1G2_epsbdyrows}, i.e.\ $2\mathfrak{h}^{W}$. This gives
\begin{equation*}
    \partial_t\,\boldsymbol{\varepsilon}^{-1}_{\alpha\bullet,ilak}(\bar{z},t_-)\Big|_{\rm bdy} = 2\,\boldsymbol{\varepsilon}^{-1}_{\alpha\bullet,icdk}(\bar{z},t_-)\;\mathfrak{h}^{W}_{ldca}(t).
\end{equation*}

This result holds row by row and for either branch of the first argument, and therefore for all of $\Lambda^W$. What remains is to undo the conjugation: with the conjugation rule Eq.~\eqref{eq:GWG1G2_hWconj}, $\mathfrak{h}^{W*}_{ldca} = \mathfrak{h}^{W}_{acdl}$, the kernel acts from the left,
\begin{equation*}
    \partial_t\Lambda^{W}_{abli}(z,\bar{z})\Big|_{\varepsilon,{\rm bdy}} = 2\mathfrak{h}^{W}_{acdl}(t)\,\Lambda^{W}_{dbci}(z,\bar{z}).
\end{equation*}
Reinserting into both integrals of Eq.~\eqref{eq:GWRTDE_Fdef_J} rebuilds $\mathcal{F}^{W}$, dressed by the kernel itself,
\begin{equation}
    \relax[\partial_t\mathcal{F}^{W}_{abjl}(t, t')]_{\varepsilon,\int} = 2\mathfrak{h}^{W}_{acdl}(t)\;\mathcal{F}^{W}_{dbjc}(t,t').
    \label{eq:GWRTDE_epsintterm_J}
\end{equation}
The second-order part $2\hat{\mathbf{x}}\mathbf{\Pi}$ of $\boldsymbol{\varepsilon}^{-1}$ has no internal convolution, so this term is absent for $\mathcal{F}^{W,2\rm nd}$. The kernel acts from the left on the outer face $(a,l)$ and hands $(c,d)$ to positions $(4,1)$ of $\mathcal{F}^{W}$, exactly like the memory term $2\mathfrak{h}^{W}_{scdb}\mathcal{G}^{W}_{dlac}$ of Eq.~\eqref{eq:GWG1G2_intterm}. It is the complex conjugate of the kernel term $2\mathcal{G}^{W}_{scdb}\mathfrak{h}^{W}_{ldca}$ of the G1--G2 equation, Eq.~\eqref{eq:GWG1G2_epsintterm}, the term generated by the same argument of $\boldsymbol{\varepsilon}^{-1}$.

\subsection{Final Equation of Motion}
Collecting the four contributions --- the boundary ($\int$) term, the $G$ term, and the two pieces of the $\boldsymbol{\varepsilon}^{-1}$ term --- and restoring the tilde notation for the GKBA-evaluated objects, we arrive at a closed system of equations for the retarded and the lesser Green's function. At fixed $t'$, $G^{R/<}(t,t')$, $\tilde{\mathcal{F}}^{W}(t,t')$ and $\tilde{\mathcal{F}}^{W,2\rm nd}(t,t')$ are propagated in $t$ alongside the density matrix $\rho(t)$ and the correlation tensors $\tilde{\mathcal{G}}^{W}(t)$ and $\tilde{\mathcal{G}}^{W,2\rm nd}(t)$ of Sec.~\ref{sec:GWG1G2}:
\begin{equation}
    \begin{aligned}
        \partial_tG^{R/<}_{sj}(t, t')&=-ih^{\rm MF}_{o,sx}(t)\,G^{R/<}_{xj}(t, t')-iI_{sj}(t,t'),\\
        I_{sj}(t,t')&= 2\xi\big[\mathcal{X}^F + \bar{\mathcal{X}}^B\big]_{lsab}(t)\, \Big[\tilde{\mathcal{F}}^{W}_{abjl}(t, t') - \tfrac12\tilde{\mathcal{F}}^{W,2\rm nd}_{abjl}(t, t')\Big],\\
        \partial_t\tilde{\mathcal{F}}^{W}_{abjl}(t,t') &= -i\, h^{\rm MF}_{o,ax}\, \tilde{\mathcal{F}}^{W}_{xbjl} - i\, h^{\rm MF}_{o,bx}\, \tilde{\mathcal{F}}^{W}_{axjl} + i\, \tilde{\mathcal{F}}^{W}_{abjx}\, h^{{\rm MF}\dagger}_{o,xl}\\
        &\quad+ \Big\{ 2\Big[\Big(\mathfrak{P}^{>}_{aefl}\,\rho^>_{bk} + \mathfrak{P}^{<}_{aefl}\,\rho^<_{bk}\Big)\big[{\wedge}+{\vee}\big]_{fkie}\\
        &\qquad\quad - 2\mathfrak{P}^{>>}_{aefl}\,{\wedge}_{fkie}\,\rho^>_{bk} - 2\mathfrak{P}^{<<}_{aefl}\,{\vee}_{fkie}\,\rho^<_{bk}\Big]\Big\}\, G^{R/<}_{ij}(t,t')
        + \mathcal{Z}^{W,F}_{abjl} + \mathcal{Z}^{W,G}_{abjl},\\
        \mathcal{Z}^{W,F}_{abjl} &= 2\mathfrak{h}^{W}_{acdl}\,\tilde{\mathcal{F}}^{W}_{dbjc},\\
        \mathcal{Z}^{W,G}_{abjl} &= 2i\,\tilde{\mathcal{G}}^{W}_{aefl}\,\big[{\vee}-{\wedge}\big]_{fbie}\, G^{R/<}_{ij}(t,t'),
    \end{aligned}
    \label{eq:GWRTDE_final_J}
\end{equation}
where all quantities on the right-hand side are evaluated at time $t$ except $\tilde{\mathcal{F}}^{W}$ and $G^{R/<}$, which carry $(t,t')$. Every term has the contraction structure of the chain; $\mathcal{Z}^{W,F}$ is the kernel term of Eq.~\eqref{eq:GWRTDE_epsintterm_J} and $\mathcal{Z}^{W,G}$ the $\tilde{\mathcal{G}}^W$ term of Eq.~\eqref{eq:GWRTDE_intterm_J}. The counterterm obeys the same equation with only the drift and the $\rho$-source terms, i.e.\ Eq.~\eqref{eq:GWRTDE_final_J} with $\mathcal{Z}^{W,F} = \mathcal{Z}^{W,G} = 0$,
\begin{equation}
    \begin{aligned}
        \partial_t\tilde{\mathcal{F}}^{W,2\rm nd}_{abjl}(t,t') &= -i\, h^{\rm MF}_{o,ax}\, \tilde{\mathcal{F}}^{W,2\rm nd}_{xbjl} - i\, h^{\rm MF}_{o,bx}\, \tilde{\mathcal{F}}^{W,2\rm nd}_{axjl} + i\, \tilde{\mathcal{F}}^{W,2\rm nd}_{abjx}\, h^{{\rm MF}\dagger}_{o,xl}\\
        &\quad+ 2\Big[\Big(\mathfrak{P}^{>}_{aefl}\,\rho^>_{bk} + \mathfrak{P}^{<}_{aefl}\,\rho^<_{bk}\Big)\big[{\wedge}+{\vee}\big]_{fkie}\\
        &\qquad\quad - 2\mathfrak{P}^{>>}_{aefl}\,{\wedge}_{fkie}\,\rho^>_{bk} - 2\mathfrak{P}^{<<}_{aefl}\,{\vee}_{fkie}\,\rho^<_{bk}\Big]\, G^{R/<}_{ij}(t,t').
    \end{aligned}
    \label{eq:GWRTDE_final2nd_J}
\end{equation}
The initial conditions are, for the retarded (first line) and lesser (second line) functions,
\begin{equation}
\begin{aligned}
G^R(t'^+,t') &= -i, & \tilde{\mathcal{F}}^{W}(t',t') &= 0,\\
G^<(t',t') &= -i\xi\rho(t'), & \tilde{\mathcal{F}}^{W}_{abjl}(t',t') &= -\xi\tilde{\mathcal{G}}^{W}_{abjl}(t'),
\end{aligned}
\label{eq:GWRTDE_IC}
\end{equation}
and the counterterm $\tilde{\mathcal{F}}^{W,2\rm nd}$ obeys the same initial conditions with $\tilde{\mathcal{G}}^{W}\to\tilde{\mathcal{G}}^{W,2\rm nd}$. At $t = t'$ the first integral of Eq.~\eqref{eq:GWRTDE_Fdef_J} vanishes, which gives the retarded initial condition. For the lesser function the second integral remains; we take its Green's functions before $t'$ at the GKBA level, as in the G1--G2 history integral. On the contour of length $t'$ it reads $i\int_{\mathcal{C}} d\bar{z}\, \Lambda^{W}_{abli}(t'_+,\bar{z})\, G_{ij}(\bar{z}, t'_+)$. We write both Green's functions with their contour-reflection symmetry, substitute $\bar{z} \to \bar{\bwz}$, which reverses the sign of the contour integral, and move the latest time $t'$ to the forward branch. The two Green's functions then form the bubble $\mathbf{\Pi}_{\bullet\alpha,jkib}(t'_-,\bar{z})$, and by the definition of $\mathcal{G}^W$, Eq.~\eqref{eq:GWG1G2_Ifinal}, the integral equals $\xi\,\mathcal{G}^{W*}_{jlab}(t') = -\xi\,\mathcal{G}^{W}_{abjl}(t')$ [Eqs.~\eqref{eq:GWG1G2_Gconj} and \eqref{eq:GWG1G2_Gsym}]. With $\boldsymbol{\varepsilon}^{-1}$ truncated to its first term, the same steps give the counterterm.

\section{DSL: Cumulant Closure and G1--G2 Equations of Motion}
\label{sec:FXC}
In this section we show that the time-linear equations of the previous sections are, up to one term, the equations of the simplest closure of the equal-time Lindblad hierarchy. The exact dynamics of the one-particle density matrix $\rho$ involves the two-particle density matrix, whose equation of motion involves the three-particle density matrix, and so on. Writing the reduced density matrices in terms of cumulants and setting the connected three-particle cumulant to zero, $C_3 = 0$, closes the first two levels~\cite{WangCassing1985,Tohyama2020,Akbari2012}. This is the simplest closure of the time-dependent two-particle reduced-density-matrix (TD2RDM) hierarchy~\cite{Lackner2015,Donsa2023}. For closed systems, Joost \emph{et al.}~\cite{Joost2022DSL} showed that the G1--G2 scheme obtained by neglecting only the three-particle correlations is the \emph{dynamically screened ladder} (DSL) approximation, whose equation contains the memory terms of the $GW$ and of the particle--particle and particle--hole $T$-matrix approximations, all acting on a single two-particle correlator, and for which no closed self-energy approximation is known. Following that usage we call the $C_3=0$ closure of the Lindblad hierarchy the dissipative DSL. We will show that its G1--G2 equation is the TPPX equation of Sec.~\ref{sec:TPPXG1G2} plus the m$GW$ particle--hole rung of Sec.~\ref{sec:GWG1G2} together with its image under $a\leftrightarrow b$, acting on the same correlator $\tilde{\mathcal{G}}$, and its RTDE is the TPPX RTDE of Sec.~\ref{sec:TPPXRTDE} plus the two m$GW$ memory terms of Sec.~\ref{sec:GWRTDE} together with their images under $a\leftrightarrow b$, acting on the same $\tilde{\mathcal{F}}$.

\subsection{Lindblad Hierarchy and Cumulant Closure}
\label{sec:DSLhier}
To compare the closure with the self-energy schemes of Secs.~\ref{sec:TPPXG1G2}--\ref{sec:GWRTDE}, we need the exact equation of motion of $\rho$ written so that correlations appear only through a cumulant. Matching that equation to Eq.~\eqref{main-eq:KBErho} of the main text then fixes the normalization of the exact correlator $\mathcal{G}$, the object that all the approximations of Secs.~\ref{sec:TPPXG1G2}--\ref{sec:GWRTDE} approximate. Here and in Sec.~\ref{sec:DSLRTDE} we omit the one-body jump operators, $\ell^\gtrless = 0$, so that the mean-field rates of Eq.~\eqref{main-eq:MFrates} of the main text are the mean-field loops alone, $\ell^{>,\rm MF} = 2\vee\rho^<$ and $\ell^{<,\rm MF} = 2\xi\wedge\rho^>$ (indices as in Eq.~\eqref{main-eq:MFrates}). With one-body jump operators, the results below hold unchanged, since $h_o^{\rm MF}$ and $\ell^{\gtrless,\rm MF}$ of the main text already contain $\ell^\gtrless$.

We write the one- and two-particle density matrices at time $t$ as $\rho_{sa} = \langle \hat d^\dagger_a \hat d_s\rangle$ (the $\rho$ of the main text) and $\langle \hat d^\dagger_a\hat d^\dagger_b\hat d_l\hat d_s\rangle$. To tie these to the contour Green's functions of the main text, and to fix the index convention used throughout this section, we note that the latter is the equal-time limit of the two-particle Green's function
\begin{equation}
    G_{2,slab}(z_1,z_2,\bar z_2,\bar z_1) = (-i)^2\big\langle\mathcal{T}_\mathcal{C}\,\hat d_s(z_1)\,\hat d_l(z_2)\,\hat d^\dagger_a(\bar z_2)\,\hat d^\dagger_b(\bar z_1)\big\rangle.
    \label{eq:DSL_G2def}
\end{equation}
At equal times, with the four arguments ordered along the contour as $z_1 < z_2 < \bar z_2 < \bar z_1$ (both creation operators contour-later than both annihilation operators), contour ordering reverses the operator string at no cost in sign, and
\begin{equation}
    G_{2,slab}(t) = -\xi\,\big\langle \hat d^\dagger_a\hat d^\dagger_b\hat d_l\hat d_s\big\rangle .
    \label{eq:DSL_G2eqt}
\end{equation}
The two-particle density matrix splits into its Hartree--Fock value and a remainder, which defines the connected two-particle cumulant $C_2$~\cite{Kutzelnigg1999,Fricke1996}:
\begin{equation}
    \langle \hat d^\dagger_a\hat d^\dagger_b\hat d_l\hat d_s\rangle = \rho_{sa}\rho_{lb} + \xi\,\rho_{la}\rho_{sb} + C_{2,slab}.
    \label{eq:DSL_cumdict}
\end{equation}
The two splittings agree. The uncorrelated part of $G_2$ is $G_{sb}G_{la} + \xi G_{sa}G_{lb}$, and at equal times each annihilator is contour-earlier than each creator, so every factor is $G_{xy}(z,z^+) = -i\xi\rho_{xy}$. Hence
\begin{equation*}
    G_{sb}G_{la} + \xi G_{sa}G_{lb} = (-i\xi)^2\big(\rho_{sb}\rho_{la} + \xi\rho_{sa}\rho_{lb}\big) = -\xi\big(\rho_{sa}\rho_{lb} + \xi\rho_{la}\rho_{sb}\big),
\end{equation*}
which is $-\xi$ times the Hartree--Fock part of Eq.~\eqref{eq:DSL_cumdict}, as Eq.~\eqref{eq:DSL_G2eqt} requires.

\textit{The exact equation for $\rho$.} We derive this equation directly from the Lindblad equation because that route is short; Step 3 below recovers it from the open-system Hamiltonian, the route used for every other equation in this section.  For an observable $\hat O$, the Lindblad equation, Eq.~\eqref{main-eq:LIND} of the main text, and the cyclicity of the trace give, with the sum over $\gamma$ implied,
\begin{equation}
    \partial_t\langle\hat O\rangle = \big\langle i[\hat H,\hat O] + 2\hat L^\dagger_\gamma\hat O\hat L_\gamma - \hat O\hat L^\dagger_\gamma\hat L_\gamma - \hat L^\dagger_\gamma\hat L_\gamma\hat O\big\rangle
    = \big\langle i[\hat H,\hat O] + \hat L^\dagger_\gamma[\hat O,\hat L_\gamma] + [\hat L^\dagger_\gamma,\hat O]\hat L_\gamma\big\rangle .
    \label{eq:DSL_adjoint}
\end{equation}
We take $\hat O = \hat d^\dagger_j\hat d_s$, so that $\langle\hat O\rangle = \rho_{sj}$. Since $[\hat L^\dagger,\hat O] = [\hat O^\dagger,\hat L]^\dagger$ with $\hat O^\dagger = \hat d^\dagger_s\hat d_j$, the last term of Eq.~\eqref{eq:DSL_adjoint} is the complex conjugate of the middle one with $s$ and $j$ exchanged. We write $[\cdots]^*_{s\leftrightarrow j}$ for the complex conjugate of the preceding term with $s\leftrightarrow j$. The one-body part of $\hat H$ and the one-body jump operators give the one-body terms of Eq.~\eqref{main-eq:KBErho} of the main text; we work out the two-body loss and gain operators of Table~\ref{main-tab:jump_operators} of the main text.

\textit{Two-body loss}, $\hat L = a_{mn}\hat d_m\hat d_n$ with $a_{mn} = \xi a_{nm}$. Moving $\hat d^\dagger_j$ through $\hat d_m\hat d_n$ gives
\begin{equation*}
    [\hat d^\dagger_j\hat d_s,\,\hat d_m\hat d_n] = -\delta_{jn}\,\hat d_m\hat d_s - \xi\,\delta_{jm}\,\hat d_n\hat d_s ,
\end{equation*}
and after contraction with $a_{mn}$ the two terms are equal, $[\hat O,\hat L] = -2a_{mj}\hat d_m\hat d_s$. With $\hat L^\dagger = a^*_{pq}\hat d^\dagger_q\hat d^\dagger_p$ and $\vee_{iklj} = 2a^*_{ki}a_{lj}$, and relabeling $(q,p,m)\to(a,b,l)$,
\begin{equation}
    \partial_t\rho_{sj}\big|_{\vee} = -2a^*_{pq}a_{mj}\,\langle\hat d^\dagger_q\hat d^\dagger_p\hat d_m\hat d_s\rangle + [\cdots]^*_{s\leftrightarrow j}
    = -\vee_{ablj}\,\langle\hat d^\dagger_a\hat d^\dagger_b\hat d_l\hat d_s\rangle + [\cdots]^*_{s\leftrightarrow j}.
    \label{eq:DSL_rholoss}
\end{equation}

\textit{Two-body gain}, $\hat L = b^*_{nm}\hat d^\dagger_m\hat d^\dagger_n$ with $b_{nm} = \xi b_{mn}$. Now $[\hat d^\dagger_j\hat d_s,\hat d^\dagger_m\hat d^\dagger_n] = \delta_{sm}\hat d^\dagger_j\hat d^\dagger_n + \xi\delta_{sn}\hat d^\dagger_j\hat d^\dagger_m$, so $[\hat O,\hat L] = 2b^*_{ns}\hat d^\dagger_j\hat d^\dagger_n$. With $\hat L^\dagger = b_{pq}\hat d_p\hat d_q$, the product $\hat d_p\hat d_q\hat d^\dagger_j\hat d^\dagger_n$ must be normal ordered:
\begin{equation*}
    \hat L^\dagger[\hat O,\hat L] = 2b_{pq}b^*_{ns}\Big[\hat d^\dagger_j\hat d^\dagger_n\hat d_p\hat d_q
    + \big(\delta_{qn}\hat d^\dagger_j\hat d_p + \xi\delta_{pn}\hat d^\dagger_j\hat d_q\big)
    + \big(\xi\delta_{qj}\hat d^\dagger_n\hat d_p + \delta_{pj}\hat d^\dagger_n\hat d_q\big)
    + \delta_{qj}\delta_{pn} + \xi\delta_{pj}\delta_{qn}\Big].
\end{equation*}
By $b_{pq} = \xi b_{qp}$ the two terms in each bracket are equal. With $\wedge_{iklj} = 2b^*_{ki}b_{lj}$ and the one-body shift $V_{mn} = 2\wedge_{mjnj}$ of the main text (so that $2\wedge_{snpn} = V_{sp}$ and $2\wedge_{snnj} = 2\xi\wedge_{snjn} = \xi V_{sj}$), its expectation value is
\begin{equation*}
    \langle\hat L^\dagger[\hat O,\hat L]\rangle = \wedge_{snpq}\langle\hat d^\dagger_j\hat d^\dagger_n\hat d_p\hat d_q\rangle + V_{sp}\rho_{pj} + 2\xi\wedge_{snpj}\rho_{pn} + \xi V_{sj}.
\end{equation*}
The conjugate term $[\cdots]^*_{s\leftrightarrow j}$ has the same three one-body terms, with $V\rho$ replaced by $\rho V$ (the term $2\xi\wedge_{snpj}\rho_{pn}$ is mapped onto itself by $\wedge^*_{iklj} = \wedge_{jlki}$ and the Hermiticity of $\rho$). Its quartic term, after relabeling $(q,p,n)\to(a,b,l)$, is $\wedge_{ablj}\langle\hat d^\dagger_a\hat d^\dagger_b\hat d_l\hat d_s\rangle$. Keeping the quartic terms in the order of Eq.~\eqref{eq:DSL_rholoss} and the one-body terms separate,
\begin{equation}
    \partial_t\rho_{sj}\big|_{\wedge} = \Big\{\wedge_{ablj}\,\langle\hat d^\dagger_a\hat d^\dagger_b\hat d_l\hat d_s\rangle + [\cdots]^*_{s\leftrightarrow j}\Big\} + (V\rho + \rho V)_{sj} + 4\xi\wedge_{snpj}\rho_{pn} + 2\xi V_{sj}.
    \label{eq:DSL_rhogain}
\end{equation}

\textit{Hartree--Fock part.} We insert Eq.~\eqref{eq:DSL_cumdict} into the quartic terms. By $\vee_{ablj} = \xi\vee_{balj}$ the exchange term equals the direct one, and with $\ell^{>,\rm MF}_{aj} = 2\vee_{ablj}\rho_{lb}$, Eq.~\eqref{main-eq:MFrates} of the main text,
\begin{equation*}
    -\vee_{ablj}\big(\rho_{sa}\rho_{lb} + \xi\rho_{la}\rho_{sb}\big) = -2\vee_{ablj}\rho_{sa}\rho_{lb} = -\big(\rho\,\ell^{>,\rm MF}\big)_{sj}.
\end{equation*}
For the gain term we need $2\wedge_{ablj}\rho_{lb}$ in terms of the gain rate. By Eq.~\eqref{main-eq:MFrates}, $\ell^{<,\rm MF}_{aj} = 2\wedge_{ablj}(\xi\rho_{lb} + \delta_{lb}) = 2\xi\wedge_{ablj}\rho_{lb} + 2\wedge_{abbj}$, and $2\wedge_{abbj} = 2\xi\wedge_{abjb} = \xi V_{aj}$. Multiplying by $\xi$,
\begin{equation*}
    2\wedge_{ablj}\rho_{lb} = \xi\ell^{<,\rm MF}_{aj} - V_{aj},
    \qquad
    \wedge_{ablj}\big(\rho_{sa}\rho_{lb} + \xi\rho_{la}\rho_{sb}\big) = 2\wedge_{ablj}\rho_{sa}\rho_{lb} = \big[\rho\,(\xi\ell^{<,\rm MF} - V)\big]_{sj}.
\end{equation*}
Adding the conjugate partners, which give the same products with $\rho$ on the right (the rates and $V$ are Hermitian), the Hartree--Fock parts of the quartic terms are
\begin{equation*}
    -\big(\rho\,\ell^{>,\rm MF} + \ell^{>,\rm MF}\rho\big)_{sj} + \xi\big(\rho\,\ell^{<,\rm MF} + \ell^{<,\rm MF}\rho\big)_{sj} - (\rho V + V\rho)_{sj}.
\end{equation*}
The last term cancels the normal-ordering term $(V\rho + \rho V)_{sj}$ of Eq.~\eqref{eq:DSL_rhogain}. The two remaining one-body terms of Eq.~\eqref{eq:DSL_rhogain} combine into the gain source: with the first relation above at $(a,b,l)\to(s,n,p)$,
\begin{equation*}
    4\xi\wedge_{snpj}\rho_{pn} + 2\xi V_{sj} = 2\xi\big(\xi\ell^{<,\rm MF}_{sj} - V_{sj}\big) + 2\xi V_{sj} = 2\ell^{<,\rm MF}_{sj}.
\end{equation*}
Altogether, the sum of Eqs.~\eqref{eq:DSL_rholoss} and \eqref{eq:DSL_rhogain} is
\begin{equation}
    \partial_t\rho_{sj}\big|_{\vee,\wedge} = -\big[(\ell^{>,\rm MF} - \xi\ell^{<,\rm MF})\rho + \rho(\ell^{>,\rm MF} - \xi\ell^{<,\rm MF})\big]_{sj} + 2\ell^{<,\rm MF}_{sj}
    - [\vee-\wedge]_{ablj}\,C_{2,slab} + [\cdots]^*_{s\leftrightarrow j},
    \label{eq:DSL_rhoexact}
\end{equation}
where $[\cdots]^*_{s\leftrightarrow j}$ now refers to the cumulant term. This is exact; correlations enter only through the cumulant term. The one-body terms are the mean-field level of Eq.~\eqref{main-eq:KBErho} of the main text. By Sec.~\ref{main-sec:MF} of the main text, the mean-field self-energy $\Sigma^{\rm MF}$, which Eq.~\eqref{main-eq:KBErho} carries on its one-body side, renormalizes the rates by $\ell^{\gtrless,\rm MF}$ of Eq.~\eqref{main-eq:MFrates}, so that without one-body jump operators and with $I = 0$ Eq.~\eqref{main-eq:KBErho} becomes $\partial_t\rho = -ih_o^{\rm MF}\rho + i\rho\,h_o^{{\rm MF}\dagger} + 2\ell^{<,\rm MF}$ with $h_o^{\rm MF} = h - i[\ell^{>,\rm MF} - \xi\ell^{<,\rm MF}]$. Its two-body part is exactly the first two terms of Eq.~\eqref{eq:DSL_rhoexact}.

\textit{Matching.} In Eq.~\eqref{main-eq:KBErho} of the main text the remaining correlations enter only as $-\xi[I + I^{\dagger}]_{sj}$, with $(I^{\dagger})_{sj} = (I_{js})^*$, so the cumulant term of Eq.~\eqref{eq:DSL_rhoexact} must have this form. We define the exact correlator by
\begin{equation}
    C_{2,slab} = 2i\xi\,\mathcal{G}_{slab}.
    \label{eq:DSL_C2G}
\end{equation}
The cumulant term then reads $-2i\xi[\vee-\wedge]_{ablj}\mathcal{G}_{slab} + [\cdots]^*_{s\leftrightarrow j} = -\xi[I + I^{\dagger}]_{sj}$, with
\begin{equation}
    I_{sj} = 2i\,[\vee-\wedge]_{ablj}\,\mathcal{G}_{slab} = 2\big[\mathcal{X}^F+\bar{\mathcal{X}}^B\big]_{ablj}\,\mathcal{G}_{slab},
    \label{eq:DSL_IcG}
\end{equation}
where the second form uses the branch-independent sum $\mathcal{X}^F + \bar{\mathcal{X}}^B = i[\vee-\wedge]$, Eq.~\eqref{main-eq:XFBbarsum} of the main text. The exact correlator carries no tilde; the approximations of Secs.~\ref{sec:TPPXG1G2}--\ref{sec:GWRTDE} approximate it.
From the properties of the cumulant, $C_{2,slab} = \xi C_{2,lsab} = \xi C_{2,slba}$ and $C^*_{2,slab} = C_{2,absl}$, the exact correlator obeys $\mathcal{G}_{slab} = \xi\mathcal{G}_{lsab} = \xi\mathcal{G}_{slba}$ and $\mathcal{G}_{slab} = -\mathcal{G}^*_{absl}$, and it vanishes in any Gaussian state, consistent with $\mathcal{G}(0)=0$.

\subsubsection*{Derivation of the DSL Equation for $\tilde{\mathcal{G}}$}
We now derive the equation of motion of the correlator under the closure $C_3=0$. The route is the open-system Hamiltonian at the turning point of the contour (Step 1), followed by the equal-time cumulant expansion of the resulting operator strings (Steps 2--5); the surviving classes of terms are then evaluated one by one (Steps 6--9) and assembled (Step 10). Along the way the exact $\rho$ equation of Eq.~\eqref{eq:DSL_rhoexact} is re-derived as a check (Step 3).

\paragraph{Step 0. The three-particle density matrix and $C_3$.}
The exact equation for $\rho$, Eq.~\eqref{eq:DSL_rhoexact}, involves the two-particle density matrix. In the same way, the equation of motion of the two-particle density matrix will involve the three-particle density matrix (Step 4). To close the hierarchy at the two-particle level we must state precisely which part of the three-particle density matrix is kept and which is dropped. We therefore extend the cumulant decomposition Eq.~\eqref{eq:DSL_cumdict} by one level.

We write the three-particle density matrix with the annihilators $J = (J_0,J_1,J_2) = (s,l,n)$ and the creators $I = (I_0,I_1,I_2) = (a,b,c)$, ordered as in Eq.~\eqref{eq:DSL_cumdict}, so that $I_x$ and $J_x$ sit at mirror positions of the operator string,
\begin{equation}
    \big\langle \hat d^\dagger_a\hat d^\dagger_b\hat d^\dagger_c\hat d_n\hat d_l\hat d_s\big\rangle
    = \sum_{\sigma\in S_3}\xi^{|\sigma|}\,\rho_{J_0I_{\sigma(0)}}\rho_{J_1I_{\sigma(1)}}\rho_{J_2I_{\sigma(2)}}
    + \sum_{x,y=0}^{2}\xi^{x+y}\,\rho_{J_xI_y}\,C_{2,J'_0J'_1I'_0I'_1}
    + C_{3,slnabc}.
    \label{eq:DSL_3rdm}
\end{equation}
Here $|\sigma|$ is the number of transpositions in $\sigma$, and $J'$ ($I'$) denotes $J$ ($I$) with $J_x$ ($I_y$) removed, the order of the two remaining indices being kept.

The first sum is the Hartree--Fock value: the determinant (fermions) or permanent (bosons) of the $3\times3$ matrix $\rho_{J_xI_y}$. Its two-particle analogue is the Hartree--Fock part of Eq.~\eqref{eq:DSL_cumdict}, the determinant or permanent of $\big(\begin{smallmatrix}\rho_{sa}&\rho_{sb}\\\rho_{la}&\rho_{lb}\end{smallmatrix}\big)$, $\rho_{sa}\rho_{lb}+\xi\rho_{sb}\rho_{la}$.

The second sum contains the nine ways of contracting one annihilator $\hat d_{J_x}$ with one creator $\hat d^\dagger_{I_y}$ into $\rho_{J_xI_y} = \langle\hat d^\dagger_{I_y}\hat d_{J_x}\rangle$, while the remaining four operators form a two-particle cumulant. The sign follows from moving $\hat d^\dagger_{I_y}$ to the front of the creators ($y$ transpositions) and $\hat d_{J_x}$ to the end of the annihilators ($x$ transpositions). The pair then encloses the remaining string, $\langle\hat d^\dagger_{I_y}(\hat d^\dagger_{I'_0}\hat d^\dagger_{I'_1}\hat d_{J'_1}\hat d_{J'_0})\hat d_{J_x}\rangle$, exactly as $\hat d^\dagger_a$ and $\hat d_s$ enclose $\hat d^\dagger_b\hat d_l$ in Eq.~\eqref{eq:DSL_cumdict}, which costs no further sign. For example, $(x,y) = (0,0)$ gives $\rho_{sa}C_{2,lnbc}$ and $(x,y) = (0,1)$ gives $\xi\rho_{sb}C_{2,lnac}$.

The remainder $C_{3,slnabc}$ is the connected three-particle cumulant, defined by Eq.~\eqref{eq:DSL_3rdm}. It is the part of the three-particle density matrix that cannot be reduced to $\rho$ and $C_2$, i.e.\ the genuine three-body correlation. Its index order (annihilators $s,l,n$, then creators $a,b,c$) extends that of $C_{2,slab}$, and it vanishes in any Gaussian state.

The DSL keeps the first two groups and sets $C_3 = 0$. Equation~\eqref{eq:DSL_3rdm} is the only place where this approximation enters; we use it in Step 4.

\paragraph{Step 1. The open-system Hamiltonian at the turning point.}
The exact $\rho$ equation of Eq.~\eqref{eq:DSL_rhoexact} was obtained from the Lindblad equation directly. To relate the two-particle equation to the time-linear equations of Secs.~\ref{sec:TPPXG1G2}--\ref{sec:GWRTDE}, which are built from the open-system Hamiltonian on the contour, we instead derive the time derivative of an equal-time expectation value from the open-system Hamiltonian. The mechanism is the one behind the $\int$ terms of Secs.~\ref{sec:TPPXG1G2} and \ref{sec:GWG1G2}: there, differentiating the length of the contour in the definition of $\mathcal{G}^{pp}$ placed the integrand at the turning point, one term at the end of the forward branch and one at the start of the backward branch. Here we differentiate the length of the contour on which the expectation value itself is evaluated.

The forward and backward evolution of the Lindblad equation preserve the trace, so all evolution at real times later than the latest operator insertion cancels between the two branches~\cite{Stefanucci2024}. The expectation value of an equal-time operator $\hat O$ at time $t$ can therefore be evaluated on the contour $\mathcal{C}_t$ of length $t$, with $\hat O$ placed at its turning point,
\begin{equation}
    \langle\hat O\rangle(t) = \Big\langle\mathcal{T}_\mathcal{C}\Big\{e^{-i\int_{\mathcal{C}_t}dz\,\hat H(z)}\,\hat O\Big\}\Big\rangle_0,
    \label{eq:DSL_Ocontour}
\end{equation}
where $\langle\cdots\rangle_0 = \mathrm{Tr}[\hat\rho(0)\cdots]$ is the trace with the initial density matrix. That this contour average equals the Lindblad expectation value $\mathrm{Tr}[\hat O\hat\rho(t)]$ is the content of the open-system contour formalism~\cite{Stefanucci2024}. The scalar term dropped from the open-system Hamiltonian (after Eq.~\eqref{main-eq:OSH_total} of the main text) multiplies every such contour average by the same factor; we normalize so that $\langle\hat 1\rangle(t) = 1$, and the scalar then cancels and plays no role below.

\textit{The quartic sector as a single contour integral.} Relabeling $z\leftrightarrow\bar z$ in the gain line of Eq.~\eqref{main-eq:OSH_total} of the main text, both quartic lines combine into one term with the particle flow line $\mathcal{X} = \vee+\wedge$, with the creators at the first and the annihilators at the second argument,
\begin{equation}
    -i\int_{\mathcal{C}_t}dz\,\hat H_4(z) = -\frac{i}{2}\int_{\mathcal{C}_t}dz_1\int_{\mathcal{C}_t}dz_2\;\mathcal{X}_{mnqp}(z_1,z_2)\,\hat d^\dagger_m(z_1^+)\hat d^\dagger_n(z_1^+)\,\hat d_q(z_2)\hat d_p(z_2).
    \label{eq:DSL_action}
\end{equation}
The $z_2$ integral collapses by the decomposition, Eq.~\eqref{main-eq:Xdecomp2} of the main text,
\begin{equation*}
\begin{aligned}
    \mathcal{X}(z_1,z_2) &= \mathcal{X}^F(z_1)\,\delta(z_1,z_2) + \mathcal{X}^B(z_1)\,\delta(\bwz_1,z_2),\\
    \int_{\mathcal{C}_t} dz_2\,\mathcal{X}(z_1,z_2)f(z_2) &= \mathcal{X}^F(z_1)f(z_1) + \mathcal{X}^B(z_1)f(\bwz_1).
\end{aligned}
\end{equation*}
The two delta functions pin $z_2$ to $z_1$ and to its mirror point, with no additional sign since $z_2$ is the integration variable of a pinning delta in each term. Since $\bwz_1$ lies on the truncated contour whenever $z_1$ does, the quartic sector becomes a single contour integral over $z_1$,
\begin{equation}
    -i\int_{\mathcal{C}_t}dz\,\hat H_4(z) = -\frac{i}{2}\int_{\mathcal{C}_t}dz_1\,\Big[\mathcal{X}^F_{mnqp}(z_1)\,\hat d^\dagger_m\hat d^\dagger_n(z_1^+)\,\hat d_q\hat d_p(z_1) + \mathcal{X}^B_{mnqp}(z_1)\,\hat d^\dagger_m\hat d^\dagger_n(z_1)\,\hat d_q\hat d_p(\bwz_1)\Big].
    \label{eq:DSL_action1}
\end{equation}

\textit{Differentiating the contour length.} Extending the contour from $t$ to $t+dt$ adds a forward piece at the end of the forward branch, which is contour-earlier than $\hat O$, and a backward piece at the start of the backward branch, which is contour-later than $\hat O$. The forward piece runs from $t$ to $t+dt$, so its measure is $+dt$; the backward piece runs from $t+dt$ back to $t$, so its measure is $-dt$. The two pieces therefore contribute $-i\,dt\,(\cdots)|_{z_1=t_-}$ and $+i\,dt\,(\cdots)|_{z_1=t_+}$ to the exponent. Under contour ordering, operators at $t_-$ stand to the right of $\hat O$ and operators at $t_+$ to its left. The vertex operators always move in pairs, so this rearrangement costs no sign. The $\mathcal{X}^B$ term of Eq.~\eqref{eq:DSL_action1} has its annihilators at the mirror point $\bwz_1$, so they end up on the opposite side of $\hat O$ from its creators. Labeling each placement by the branches of $(z_1,z_2)$, with F for forward ($t_-$) and B for backward ($t_+$), we obtain four terms. Each is a weight times the equal-time expectation value of an operator string,
\begin{equation*}
\begin{gathered}
    \text{FF}:\ \langle\hat O\,\hat d^\dagger_m\hat d^\dagger_n\hat d_q\hat d_p\rangle,\qquad
    \text{FB}:\ \langle\hat d_q\hat d_p\,\hat O\,\hat d^\dagger_m\hat d^\dagger_n\rangle,\\
    \text{BB}:\ \langle\hat d^\dagger_m\hat d^\dagger_n\hat d_q\hat d_p\,\hat O\rangle,\qquad
    \text{BF}:\ \langle\hat d^\dagger_m\hat d^\dagger_n\,\hat O\,\hat d_q\hat d_p\rangle,
\end{gathered}
\end{equation*}
with the weights
\begin{center}
\begin{tabular}{llll}
    placement & $(z_1,z_2)$ & weight, $\mathcal{X}$ form & weight, tensor form \\ \hline
    FF & $(t_-,t_-)$ & $-\tfrac{i}{2}\,\mathcal{X}^F_{mnqp}(t_-)$ & $-\tfrac12(\wedge+\vee)_{mnqp}$ \\
    FB & $(t_-,t_+)$ & $-\tfrac{i}{2}\,\mathcal{X}^B_{mnqp}(t_-)$ & $\wedge_{mnqp}$ \\
    BB & $(t_+,t_+)$ & $+\tfrac{i}{2}\,\mathcal{X}^F_{mnqp}(t_+)$ & $-\tfrac12(\wedge+\vee)_{mnqp}$ \\
    BF & $(t_+,t_-)$ & $+\tfrac{i}{2}\,\mathcal{X}^B_{mnqp}(t_+)$ & $\vee_{mnqp}$
\end{tabular}
\end{center}
The last column uses Eqs.~\eqref{main-eq:XF} and \eqref{main-eq:XB} of the main text, $\mathcal{X}^F(t_\mp) = \mp i(\wedge+\vee)$, $\mathcal{X}^B(t_-) = 2i\wedge$, $\mathcal{X}^B(t_+) = -2i\vee$. All operators are at time $t$. The one-body part of the open-system Hamiltonian is treated in the same way. The term $h_{mn}-is(z)V_{mn}$ gives $i\langle[h_{mn}\hat d^\dagger_m\hat d_n,\hat O]\rangle - V_{mn}\langle\{\hat O,\hat d^\dagger_m\hat d_n\}\rangle$, and the one-body jump terms give their analogues. Collecting terms, we obtain the turning-point form of the equation of motion:
\begin{equation}
\begin{aligned}
    \partial_t\langle\hat O\rangle ={}& -\tfrac12(\wedge+\vee)_{mnqp}\big\langle\{\hat O,\hat d^\dagger_m\hat d^\dagger_n\hat d_q\hat d_p\}\big\rangle
    + \wedge_{mnqp}\big\langle\hat d_q\hat d_p\,\hat O\,\hat d^\dagger_m\hat d^\dagger_n\big\rangle
    + \vee_{mnqp}\big\langle\hat d^\dagger_m\hat d^\dagger_n\,\hat O\,\hat d_q\hat d_p\big\rangle\\
    &+ i\big\langle[h_{mn}\hat d^\dagger_m\hat d_n,\hat O]\big\rangle - V_{mn}\big\langle\{\hat O,\hat d^\dagger_m\hat d_n\}\big\rangle + (\text{one-body jump terms}).
\end{aligned}
\label{eq:DSL_TP}
\end{equation}
The FF and BB placements combine into an anticommutator because $\mathcal{X}^F(t_+) = -\mathcal{X}^F(t_-)$. The FB and BF placements, in which the vertex straddles $\hat O$, are the two-body recycling terms.

\textit{Check against the Lindblad equation.} Equation~\eqref{eq:DSL_TP} is Eq.~\eqref{eq:DSL_adjoint} written in terms of the interaction tensors. For two-body loss, $\hat L = a_{lj}\hat d_l\hat d_j$ and $\vee_{iklj} = 2a^*_{ki}a_{lj}$ give $\hat L^\dagger\hat L = \tfrac12\vee_{iklj}\hat d^\dagger_i\hat d^\dagger_k\hat d_l\hat d_j$ and $2\hat L^\dagger\hat O\hat L = \vee_{iklj}\hat d^\dagger_i\hat d^\dagger_k\,\hat O\,\hat d_l\hat d_j$. These are the $\vee$ parts of the anticommutator and of the BF term. For two-body gain, $2\hat L\hat O\hat L^\dagger$ with $\hat L = b^*_{nm}\hat d^\dagger_m\hat d^\dagger_n$ is the FB term. Normal ordering $\hat L^\dagger\hat L$ gives the quartic $\wedge$ term of the anticommutator, the one-body shift $V$, and a scalar; the scalar is the one dropped from the open-system Hamiltonian. Unlike Eq.~\eqref{eq:DSL_adjoint}, Eq.~\eqref{eq:DSL_TP} gives every term a definite branch placement of the vertex, with the coefficient of the corresponding row of the $\int$ terms of Secs.~\ref{sec:TPPXG1G2} and \ref{sec:GWG1G2}, and the remaining steps use this placement structure to sort the terms.

\paragraph{Step 2. Equal-time Wick rules and the branch-blind cancellation.}
Every term of Eq.~\eqref{eq:DSL_TP} is the expectation value of a product of field operators at time $t$, but most of these products are not normal ordered. In the FB term $\langle\hat d_q\hat d_p\,\hat O\,\hat d^\dagger_m\hat d^\dagger_n\rangle$, for example, the vertex annihilators stand to the left of everything and the vertex creators to the right. The cumulants $C_2$ and $C_3$ of Eqs.~\eqref{eq:DSL_cumdict} and \eqref{eq:DSL_3rdm}, on the other hand, are defined through normal-ordered products. Before we can insert them we therefore need a rule that decomposes a product in arbitrary order into density matrices and cumulants. Since the operator order in Eq.~\eqref{eq:DSL_TP} is the contour order, this rule will also tell us how each term depends on the branch placement of the vertex.

\textit{The expansion of an arbitrary product.} Let $\hat A_1\cdots\hat A_N$ be a product of creation and annihilation operators at time $t$, in arbitrary order. A partition $\pi$ of the string splits its operators into disjoint blocks, each with as many creators as annihilators. A block is either a pair, with one $\hat d$ and one $\hat d^\dagger$, or a larger block of four, six or more operators. A pair takes the expectation value of its two operators in the order in which they stand in the string,
\begin{equation}
    \big(\cdots\hat d^\dagger_y\cdots\hat d_x\cdots\big)\ \to\ \langle\hat d^\dagger_y\hat d_x\rangle = \rho^<_{xy},
    \qquad
    \big(\cdots\hat d_x\cdots\hat d^\dagger_y\cdots\big)\ \to\ \langle\hat d_x\hat d^\dagger_y\rangle = \delta_{xy} + \xi\rho^<_{xy} = \xi\rho^>_{xy},
    \label{eq:DSL_pairvalues}
\end{equation}
where the second value follows from the (anti)commutator and $\rho^> = \rho^< + \xi\mathds{1}$, with $\rho^\gtrless = \xi iG^\gtrless(t,t)$ of the main text. A block of four is written in normal order as $\hat d^\dagger_u\hat d^\dagger_v\hat d_w\hat d_x$, keeping the creators and the annihilators each in their string order; by comparison with Eq.~\eqref{eq:DSL_cumdict}, its value is $C_{2,xwuv}$. Blocks of six take the value $C_3$ of Eq.~\eqref{eq:DSL_3rdm} in the same way, and blocks of eight the connected four-particle cumulant. Each partition carries the sign $\xi^{P_\pi}$, where $P_\pi$ is the parity of the permutation that rearranges the string into the concatenation of its blocks, each pair kept in its string order and each larger block written in normal order. For the remainder of this step we abbreviate the sum over partitions by
\begin{equation}
    \mathcal{K}\big[\hat A_1\cdots\hat A_N\big] \equiv \sum_\pi \xi^{P_\pi}\prod_{\text{blocks of }\pi}(\text{block value}).
    \label{eq:DSL_Wick}
\end{equation}
For a normal-ordered string every pair takes the value $\rho^<$, and Eq.~\eqref{eq:DSL_Wick} is just the cumulant decomposition. This is the generalized Wick theorem for correlated states~\cite{Kutzelnigg1997,Evangelista2022,vanLeeuwen2012}. In $\langle\hat d^\dagger_a\hat d^\dagger_b\hat d_l\hat d_s\rangle$, for instance, the partition $\{(\hat d^\dagger_a\hat d_s),(\hat d^\dagger_b\hat d_l)\}$ requires the even rearrangement $(a,b,l,s)\to(a,s,b,l)$ and gives $\rho_{sa}\rho_{lb}$, while $\{(\hat d^\dagger_a\hat d_l),(\hat d^\dagger_b\hat d_s)\}$ requires the odd rearrangement $(a,b,l,s)\to(a,l,b,s)$ and gives $\xi\rho_{la}\rho_{sb}$, reproducing Eq.~\eqref{eq:DSL_cumdict}. By the definition of the cumulants, $\langle\hat A_1\cdots\hat A_N\rangle = \mathcal{K}[\hat A_1\cdots\hat A_N]$ for every normal-ordered string.

We now show that the same holds in any order. Suppose a string contains an annihilator immediately followed by a creator, $\hat X\,\hat d_x\hat d^\dagger_y\,\hat Y$. The (anti)commutator gives the exact identity
\begin{equation}
    \big\langle\hat X\,\hat d_x\hat d^\dagger_y\,\hat Y\big\rangle = \xi\,\big\langle\hat X\,\hat d^\dagger_y\hat d_x\,\hat Y\big\rangle + \delta_{xy}\,\big\langle\hat X\hat Y\big\rangle,
    \label{eq:DSL_swap}
\end{equation}
and we show that $\mathcal{K}$ obeys the same identity. The two strings contain the same operators, so their partitions correspond one to one, and we compare the two terms of a given partition. If $\hat d_x$ and $\hat d^\dagger_y$ lie in different blocks, no block changes its internal order, so the values agree, while the rearranging permutations differ by one transposition: the first term is $\xi$ times the second. If they lie in the same block of four or more, that block is written in normal order in both strings, so again the values agree and the signs differ by $\xi$. Finally, if they form a pair, the permutations are identical, but by Eq.~\eqref{eq:DSL_pairvalues} the pair values are $\delta_{xy}+\xi\rho^<_{xy}$ and $\rho^<_{xy}$; the first term is then $\xi$ times the second plus $\delta_{xy}$ times a partition of $\hat X\hat Y$ with the same sign. Summing over partitions,
\begin{equation*}
    \mathcal{K}\big[\hat X\,\hat d_x\hat d^\dagger_y\,\hat Y\big] = \xi\,\mathcal{K}\big[\hat X\,\hat d^\dagger_y\hat d_x\,\hat Y\big] + \delta_{xy}\,\mathcal{K}\big[\hat X\hat Y\big].
\end{equation*}
Repeated application of Eq.~\eqref{eq:DSL_swap} reduces any string to normal-ordered strings, each step either removing one annihilator--creator inversion or shortening the string, so by induction
\begin{equation}
    \big\langle\hat A_1\cdots\hat A_N\big\rangle = \mathcal{K}\big[\hat A_1\cdots\hat A_N\big]\qquad\text{for every order of the operators.}
    \label{eq:DSL_Wickall}
\end{equation}
The middle case of the proof is the property we need throughout: a block of four or more operators has the same value whatever the order of the string, and only the pairs depend on the order. Physically, reordering a product only ever produces one-body contractions, because the (anti)commutator of two field operators is a number.

\textit{The leg rule.} In Eq.~\eqref{eq:DSL_TP} the operators stand in the contour order of Step 1: vertex operators on the forward branch stand to the right of $\hat O$, those on the backward branch to its left. A pair formed by a vertex operator and an operator of $\hat O$ therefore takes a value fixed by the branch of the vertex slot. Consider an annihilator $\hat d_s$ and a creator $\hat d^\dagger_a$ of $\hat O$, contracted with $\hat d^\dagger_m$ and $\hat d_q$ of the vertex. In FF both vertex operators stand to the right, giving $\langle\hat d_s\hat d^\dagger_m\rangle = \xi\rho^>_{sm}$ and $\langle\hat d^\dagger_a\hat d_q\rangle = \rho^<_{qa}$. In FB the creators stay to the right ($\xi\rho^>_{sm}$) but the annihilators move to the left ($\langle\hat d_q\hat d^\dagger_a\rangle = \xi\rho^>_{qa}$). In BB both stand to the left ($\rho^<_{sm}$ and $\xi\rho^>_{qa}$), and in BF the creators are to the left and the annihilators to the right ($\rho^<_{sm}$ and $\rho^<_{qa}$). In every case the value depends only on the branch of the slot carrying the vertex operator:
\begin{center}
\begin{tabular}{lcc}
    contraction & slot forward ($t_-$) & slot backward ($t_+$) \\ \hline
    $\hat d_x$ of $\hat O$ with vertex creator $\hat d^\dagger_m$ ($z_1$) & $\xi\rho^>_{xm}$ & $\rho^<_{xm}$ \\
    vertex annihilator $\hat d_q$ ($z_2$) with $\hat d^\dagger_y$ of $\hat O$ & $\rho^<_{qy}$ & $\xi\rho^>_{qy}$
\end{tabular}
\end{center}
We call this the \emph{leg rule}. A contraction between two operators of $\hat O$ takes the same value in all placements, since $\hat O$ is never split. A contraction $\hat d^\dagger_m$--$\hat d_p$ inside the vertex gives $\rho^<_{pm}$ in FF, BB and BF, where the creators stand to the left. In FB it gives $\langle\hat d_p\hat d^\dagger_m\rangle = \xi\rho^>_{pm}$, and the reversed order of the pair costs one more transposition in $P_\pi$. Relative to the other three placements the FB placement therefore carries $\rho^>_{pm}$ in place of $\rho^<_{pm}$, an excess of $\rho^>_{pm} - \rho^<_{pm} = \xi\delta_{pm}$, which we call the \emph{FB excess}.

\textit{Linked partitions.} A partition in which no block contains both a vertex operator and an operator of $\hat O$ factorizes into a partition of $\hat O$ and a partition of the vertex, at no cost in sign since the vertex operators move in pairs. Summed over placements, these unlinked terms give $\langle\hat O\rangle$ times the right-hand side of Eq.~\eqref{eq:DSL_TP} for $\hat O = \hat 1$, i.e.\ the term that would make the unnormalized average of $\hat 1$ time dependent. With the normalization of Step 1, $\partial_t\langle\hat 1\rangle = 0$, so they cancel; they are the contribution of the scalar term dropped from the open-system Hamiltonian. From now on we keep only linked partitions, in which at least one block joins the vertex to $\hat O$.

\textit{The branch-blind cancellation.} Consider a linked partition in which every vertex operator lies in a block of four or more, so that none belongs to a pair. We call such a partition \emph{branch-blind}. Its value is the same in all four placements, because the only blocks whose members move between placements contain vertex operators and are therefore order independent. Its sign is also the same, because the four strings differ only by moving the vertex pairs $\hat d^\dagger_m\hat d^\dagger_n$ and $\hat d_q\hat d_p$ as units, and moving a pair past any operator costs $\xi^2 = 1$. The contribution of a branch-blind partition is thus its common value times the sum of the four placement weights,
\begin{equation}
    -\frac{i}{2}\Big[\mathcal{X}^F(t_-) + \mathcal{X}^B(t_-) - \mathcal{X}^F(t_+) - \mathcal{X}^B(t_+)\Big]_{mnqp}
    = -\frac{i}{2}\Big[i(\wedge-\vee) - i(\wedge-\vee)\Big]_{mnqp} = 0,
    \label{eq:DSL_blindsum}
\end{equation}
by Eq.~\eqref{main-eq:XFBsum} of the main text on each branch (in tensor form, $-\tfrac12(\wedge+\vee) + \wedge - \tfrac12(\wedge+\vee) + \vee = 0$). The cancellation is exact and holds partition by partition. It is the trace preservation of the dissipator: the vertex learns on which branches it sits only through a one-body contraction, and a branch-blind partition has none.

For $\hat O = \hat d^\dagger_j\hat d_s$ the only linked branch-blind partition is the single block of six, $C_3$ with all four vertex legs, so the $\rho$ equation contains no three-particle cumulant, as found directly in Eq.~\eqref{eq:DSL_rhoexact}. For $\hat O = \hat d^\dagger_a\hat d^\dagger_b\hat d_l\hat d_s$ the linked branch-blind partitions are: all eight operators in one block; the four vertex operators with two operators of $\hat O$ in a $C_3$, the other two operators of $\hat O$ contracted with each other; two $C_2$'s each holding two vertex operators; and two $C_2$'s holding one and three vertex operators. All of them cancel exactly. In particular, the four-particle cumulant never enters the two-particle equation, and $C_3$ survives only in partitions in which some vertex operator is contracted in a pair; these are the terms removed by the closure in Step 4. More generally, if some vertex operator sits in a pair, the largest remaining block holds at most $2k+2$ operators for a $k$-particle $\hat O$, so the equation of motion of the $k$-particle density matrix involves cumulants of at most $k+1$ particles.

The cancellation Eq.~\eqref{eq:DSL_blindsum} is a property of the quartic vertex. In the quadratic part of Eq.~\eqref{eq:DSL_TP} the commutator with $h$ also vanishes on branch-blind partitions, since its two weights are $\pm i$, but the anticommutator with the shift $V$ does not, since both its weights are $-V$. These branch-blind $V$ terms are kept; in Steps 3 and 5 they cancel against the FB excess.

\paragraph{Step 3. Calibration: the $\rho$ equation from the turning point.}
Before we apply the turning-point form Eq.~\eqref{eq:DSL_TP} and the rules of Step 2 to the two-particle density matrix, we test them on the one-particle density matrix, whose exact equation of motion, Eq.~\eqref{eq:DSL_rhoexact}, we already know from the commutator route. This fixes every sign and factor of the new route on a known result---the placement weights, the leg rule, the FB excess, the shift $V$ and the signs $\xi^{P_\pi}$---and it shows on a small example how the vertex sorts the terms: the mean-field rates come from contractions inside the vertex, and the cumulant term comes with a branch-independent sum of $\mathcal{X}^F$ and $\mathcal{X}^B$, selected by the slot of the vertex that lies inside $C_2$.

\textit{The strings.} We take $\hat O = \hat d^\dagger_j\hat d_s$, so that $\langle\hat O\rangle = \rho_{sj}$. The four placements of Eq.~\eqref{eq:DSL_TP} contain the six-operator strings
\begin{equation}
\begin{aligned}
    \text{FF}:&\ \ -\tfrac12(\wedge+\vee)_{mnqp}\,\langle\hat d^\dagger_j\hat d_s\,\hat d^\dagger_m\hat d^\dagger_n\hat d_q\hat d_p\rangle, &\qquad
    \text{FB}:&\ \ \wedge_{mnqp}\,\langle\hat d_q\hat d_p\,\hat d^\dagger_j\hat d_s\,\hat d^\dagger_m\hat d^\dagger_n\rangle,\\
    \text{BB}:&\ \ -\tfrac12(\wedge+\vee)_{mnqp}\,\langle\hat d^\dagger_m\hat d^\dagger_n\hat d_q\hat d_p\,\hat d^\dagger_j\hat d_s\rangle, &\qquad
    \text{BF}:&\ \ \vee_{mnqp}\,\langle\hat d^\dagger_m\hat d^\dagger_n\,\hat d^\dagger_j\hat d_s\,\hat d_q\hat d_p\rangle.
\end{aligned}
\label{eq:DSL_rho_strings}
\end{equation}
The quadratic part contributes $(-ih-V)_{ur}\langle\hat d^\dagger_j\hat d_s\,\hat d^\dagger_u\hat d_r\rangle + (ih-V)_{ur}\langle\hat d^\dagger_u\hat d_r\,\hat d^\dagger_j\hat d_s\rangle$, which are the two terms $i\langle[h_{ur}\hat d^\dagger_u\hat d_r,\hat O]\rangle - V_{ur}\langle\{\hat O,\hat d^\dagger_u\hat d_r\}\rangle$ of Eq.~\eqref{eq:DSL_TP}. The one-body jump terms of Eq.~\eqref{eq:DSL_TP} are omitted here: they are quadratic, enter like $h$ and like the one-body rates in $h_o$ and in $2\ell^<$, and Eq.~\eqref{eq:DSL_rhoexact} likewise lists only the two-body ($\vee$, $\wedge$) part.

\textit{The linked partitions.} Each vertex string has three creators, $\hat d^\dagger_j,\hat d^\dagger_m,\hat d^\dagger_n$, and three annihilators, $\hat d_s,\hat d_q,\hat d_p$. A partition into number-conserving blocks is therefore of one of three kinds: a single block of six, a block of four and a pair, or three pairs. The single block of six is $C_3$ holding all four vertex operators. It is branch-blind, so by Step 2 it cancels. In a partition into a block of four and a pair, the pair joins one of the three creators to one of the three annihilators, which gives four possibilities. The pair $(\hat d^\dagger_j,\hat d_s)$ leaves all four vertex operators in the block; the partition is unlinked and is discarded. A vertex creator paired with a vertex annihilator leaves a block holding one vertex creator, one vertex annihilator, $\hat d^\dagger_j$ and $\hat d_s$; we call these the \emph{shift partitions}. A vertex creator paired with $\hat d_s$ leaves a block holding the other vertex creator, both vertex annihilators and $\hat d^\dagger_j$, and $\hat d^\dagger_j$ paired with a vertex annihilator leaves a block holding both vertex creators, the other vertex annihilator and $\hat d_s$; we call these two kinds the \emph{cumulant partitions}. In a partition into three pairs, $\hat d^\dagger_j$ is paired with $\hat d_s$, $\hat d_q$ or $\hat d_p$. If it is paired with $\hat d_s$, all four vertex operators are contracted among themselves and the partition is unlinked. If it is paired with a vertex annihilator, $\hat d_s$ must be paired with a vertex creator, and the remaining vertex creator and annihilator are contracted with each other. We call these four partitions (two choices of annihilator, two of creator) the \emph{mean-field partitions}. The quadratic strings have four operators. Their linked partitions are the two pairs $(\hat d_s,\hat d^\dagger_u)$, $(\hat d^\dagger_j,\hat d_r)$, and the single block of four. This list is complete, and we evaluate it in turn.

\textit{Mean-field partitions, and the sign-included leg rule.} Take as representative the pairs $(\hat d_s,\hat d^\dagger_m)$, $(\hat d^\dagger_j,\hat d_q)$ and $(\hat d^\dagger_n,\hat d_p)$, and start with the FF string $\hat d^\dagger_j\hat d_s\hat d^\dagger_m\hat d^\dagger_n\hat d_q\hat d_p$. The pair values of Eq.~\eqref{eq:DSL_pairvalues} are $\langle\hat d_s\hat d^\dagger_m\rangle = \xi\rho^>_{sm}$, since $\hat d_s$ stands to the left, and $\langle\hat d^\dagger_j\hat d_q\rangle = \rho^<_{qj}$ and $\langle\hat d^\dagger_n\hat d_p\rangle = \rho^<_{pn}$. To bring the string into the concatenation $(\hat d_s\hat d^\dagger_m)(\hat d^\dagger_j\hat d_q)(\hat d^\dagger_n\hat d_p)$, we move $\hat d_s$ to the front past $\hat d^\dagger_j$ (one transposition), then $\hat d^\dagger_m$ into second place past $\hat d^\dagger_j$ (one), and finally $\hat d_q$ to the left past $\hat d^\dagger_n$ (one). Three transpositions give the sign $\xi$, and the FF value is $\xi\cdot\xi\rho^>_{sm}\,\rho^<_{qj}\,\rho^<_{pn} = \rho^>_{sm}\rho^<_{qj}\rho^<_{pn}$.

The factor $\xi$ carried by the pair value cancelled against the factor $\xi$ of the sign. This happens in every linked partition, for the following reason. In the BF string every pair stands with its creator to the left: the vertex creators are to the left of $\hat O$, the vertex annihilators to its right, and $\hat O$ and the vertex are each normal-ordered. The other three strings differ from BF by moving the vertex pairs $\hat d^\dagger_m\hat d^\dagger_n$ and $\hat d_q\hat d_p$ as units, which costs no sign. A pair whose annihilator ends up on the left has to be written in that order in the concatenation, which costs one transposition more than in BF; at the same time its value carries the factor $\xi$ of $\xi\rho^>$. A larger block is rewritten in normal order, and the reordering is compensated by the graded symmetry of the cumulant ($C_{2,slab} = \xi C_{2,lsab} = \xi C_{2,slba}$). Hence the value of a linked partition in any placement is its BF value with $\rho^<$ replaced by $\rho^>$ in every pair whose annihilator stands to the left:
\begin{equation}
    \big(\text{value in any placement}\big) = \xi^{P^{\rm BF}_\pi}\prod_{\text{pairs}}\rho^{\gtrless}\prod_{\text{blocks}}(\text{block value in BF}),
    \label{eq:DSL_signrule}
\end{equation}
where $\xi^{P^{\rm BF}_\pi}$ is the sign of the partition in the BF string, and each pair contributes $\rho^>$ if its annihilator stands to the left in the given placement and $\rho^<$ otherwise. For the contractions that involve the vertex, this is the leg rule of Step 2 with its factors $\xi$ absorbed, together with the FB excess:
\begin{center}
\begin{tabular}{p{7.2cm}cccc}
    contraction & FF & FB & BB & BF \\ \hline
    annihilator $\hat d_x$ of $\hat O$ with vertex creator $\hat d^\dagger_m$ ($z_1$) & $\rho^>_{xm}$ & $\rho^>_{xm}$ & $\rho^<_{xm}$ & $\rho^<_{xm}$ \\
    vertex annihilator $\hat d_q$ ($z_2$) with creator $\hat d^\dagger_y$ of $\hat O$ & $\rho^<_{qy}$ & $\rho^>_{qy}$ & $\rho^>_{qy}$ & $\rho^<_{qy}$ \\
    vertex creator $\hat d^\dagger_m$ with vertex annihilator $\hat d_p$ & $\rho^<_{pm}$ & $\rho^>_{pm}$ & $\rho^<_{pm}$ & $\rho^<_{pm}$
\end{tabular}
\end{center}
Contractions between two operators of $\hat O$ give $\rho^<$ in every placement. We call this table the \emph{sign-included leg rule}; it is the form used in the remaining steps. For the representative mean-field partition the BF sign is $+1$, and the rule gives the four values $\rho^>_{sm}\rho^<_{qj}\rho^<_{pn}$ (FF), $\rho^>_{sm}\rho^>_{qj}\rho^>_{pn}$ (FB), $\rho^<_{sm}\rho^>_{qj}\rho^<_{pn}$ (BB) and $\rho^<_{sm}\rho^<_{qj}\rho^<_{pn}$ (BF). Direct counting of the transpositions in each string, as done above for FF, confirms them.

The other three mean-field partitions follow from the representative by exchanging $m\leftrightarrow n$ or $q\leftrightarrow p$. Each exchange changes the sign $\xi^{P_\pi}$ by $\xi$ and is compensated by $\mathcal{X}_{mnqp} = \xi\mathcal{X}_{nmqp} = \xi\mathcal{X}_{mnpq}$, which holds for $\wedge$ and $\vee$ separately. The four partitions are therefore equal, and their sum is
\begin{equation}
    4\Big[-\tfrac12(\wedge+\vee)_{mnqp}\rho^>_{sm}\rho^<_{qj}\rho^<_{pn} + \wedge_{mnqp}\rho^>_{sm}\rho^>_{qj}\rho^>_{pn} - \tfrac12(\wedge+\vee)_{mnqp}\rho^<_{sm}\rho^>_{qj}\rho^<_{pn} + \vee_{mnqp}\rho^<_{sm}\rho^<_{qj}\rho^<_{pn}\Big],
    \label{eq:DSL_rho_gauss}
\end{equation}
the four terms being FF, FB, BB and BF.

The contraction inside the vertex is a mean-field loop. With Eq.~\eqref{main-eq:MFrates} of the main text relabeled by $(i,k,l,j)\to(m,n,p,q)$, $\ell^{>,\rm MF}_{mq} = 2\vee_{mnpq}\rho_{pn}$ and $\ell^{<,\rm MF}_{mq} = 2\wedge_{mnpq}(\xi\rho_{pn}+\delta_{pn}) = 2\xi\wedge_{mnpq}\rho^>_{pn}$, and with the transposition $\mathcal{X}_{mnqp} = \xi\mathcal{X}_{mnpq}$, the loops are
\begin{equation}
    \vee_{mnqp}\rho^<_{pn} = \tfrac{\xi}{2}\,\ell^{>,\rm MF}_{mq},\qquad
    \wedge_{mnqp}\rho^>_{pn} = \tfrac12\,\ell^{<,\rm MF}_{mq},\qquad
    \wedge_{mnqp}\rho^<_{pn} = \tfrac12\,\ell^{<,\rm MF}_{mq} - \xi\wedge_{mnqn} = \tfrac12\,\ell^{<,\rm MF}_{mq} - \tfrac{\xi}{2}V_{mq},
    \label{eq:DSL_rho_loops}
\end{equation}
where $V_{mq} = 2\wedge_{mjqj}$. This answers where the $\rho^>$ in the gain rate comes from. The gain rate $\ell^{<,\rm MF}$ is the gain loop of the FB placement, the recycling term of gain, in which the leg rule makes the vertex loop anti-normal-ordered. In the FF and BB placements the gain loop is normal-ordered and falls short of $\ell^{<,\rm MF}$ by the FB excess $\xi\wedge_{mnqn} = \tfrac{\xi}{2}V_{mq}$. The loss loop appears only in FF, BB and BF and is $\tfrac{\xi}{2}\ell^{>,\rm MF}$ in all three.

Inserting Eq.~\eqref{eq:DSL_rho_loops} into Eq.~\eqref{eq:DSL_rho_gauss} and writing $(\rho^>M\rho^<)_{sj} = \rho^>_{sm}M_{mq}\rho^<_{qj}$ gives
\begin{equation*}
    -\rho^>\big(\ell^{<,\rm MF} + \xi\ell^{>,\rm MF} - \xi V\big)\rho^< + 2\rho^>\ell^{<,\rm MF}\rho^> - \rho^<\big(\ell^{<,\rm MF} + \xi\ell^{>,\rm MF} - \xi V\big)\rho^> + 2\xi\rho^<\ell^{>,\rm MF}\rho^<.
\end{equation*}
With $\rho^>_{xy} = \rho_{xy} + \xi\delta_{xy}$, i.e.\ $\rho^> = \rho + \xi\mathds{1}$ as matrices (and $\xi^2 = 1$), we collect the three rates separately. The gain rate gives
\begin{equation*}
    -(\rho+\xi\mathds{1})\ell^{<,\rm MF}\rho - \rho\ell^{<,\rm MF}(\rho+\xi\mathds{1}) + 2(\rho+\xi\mathds{1})\ell^{<,\rm MF}(\rho+\xi\mathds{1}) = \xi\ell^{<,\rm MF}\rho + \xi\rho\ell^{<,\rm MF} + 2\ell^{<,\rm MF},
\end{equation*}
in which the terms quadratic in $\rho$ cancel. The loss rate gives
\begin{equation*}
    -\xi(\rho+\xi\mathds{1})\ell^{>,\rm MF}\rho - \xi\rho\ell^{>,\rm MF}(\rho+\xi\mathds{1}) + 2\xi\rho\ell^{>,\rm MF}\rho = -\ell^{>,\rm MF}\rho - \rho\ell^{>,\rm MF},
\end{equation*}
and the shift gives $\xi(\rho+\xi\mathds{1})V\rho + \xi\rho V(\rho+\xi\mathds{1}) = V\rho + \rho V + 2\xi\rho V\rho$.
The mean-field partitions therefore contribute
\begin{equation}
    -\big[(\ell^{>,\rm MF} - \xi\ell^{<,\rm MF})\rho + \rho(\ell^{>,\rm MF} - \xi\ell^{<,\rm MF})\big]_{sj} + 2\ell^{<,\rm MF}_{sj} + \big[V\rho + \rho V + 2\xi\rho V\rho\big]_{sj}.
    \label{eq:DSL_rho_mf}
\end{equation}

The two-pair partition of the quadratic strings removes the last bracket. In $\hat d^\dagger_j\hat d_s\,\hat d^\dagger_u\hat d_r$ the pairs are $\langle\hat d_s\hat d^\dagger_u\rangle = \xi\rho^>_{su}$ and $\langle\hat d^\dagger_j\hat d_r\rangle = \rho^<_{rj}$, and the concatenation $(\hat d_s\hat d^\dagger_u)(\hat d^\dagger_j\hat d_r)$ is reached by moving $\hat d_s$ and $\hat d^\dagger_u$ each past $\hat d^\dagger_j$ (two transpositions, sign $+$). In $\hat d^\dagger_u\hat d_r\,\hat d^\dagger_j\hat d_s$ the pairs are $\langle\hat d^\dagger_u\hat d_s\rangle = \rho^<_{su}$ and $\langle\hat d_r\hat d^\dagger_j\rangle = \xi\rho^>_{rj}$, again with sign $+$. With $\xi\rho^> = \xi\rho + \mathds{1}$,
\begin{equation}
    (\xi\rho+\mathds{1})(-ih-V)\rho + \rho(ih-V)(\xi\rho+\mathds{1}) = -i[h,\rho] - V\rho - \rho V - 2\xi\rho V\rho.
    \label{eq:DSL_rho_quad}
\end{equation}
The terms $\pm i\xi\rho h\rho$ cancel. The shift terms cancel the last bracket of Eq.~\eqref{eq:DSL_rho_mf} exactly, leaving the coherent drift $-i[h,\rho]$.

\textit{Shift partitions.} Take the pair $(\hat d^\dagger_n,\hat d_p)$ inside the vertex and the block $\{\hat d^\dagger_m,\hat d_q,\hat d^\dagger_j,\hat d_s\}$. In the BF string $\hat d^\dagger_m\hat d^\dagger_n\hat d^\dagger_j\hat d_s\hat d_q\hat d_p$ the pair gives $\rho^<_{pn}$ and the block, in normal order $\hat d^\dagger_m\hat d^\dagger_j\hat d_s\hat d_q$, gives $C_{2,qsmj}$; separating the pair from the block takes five transpositions, so the BF value is $\xi\rho^<_{pn}C_{2,qsmj}$. Since blocks of four or more operators have the same value in every placement (Step 2), only the pair changes: by Eq.~\eqref{eq:DSL_signrule} it is $\rho^<_{pn}$ in FF, BB and BF and $\rho^>_{pn}$ in FB. The sum over placements is therefore the vanishing weight sum Eq.~\eqref{eq:DSL_blindsum} times $\rho^<_{pn}$, plus the FB weight times the excess, $\xi C_{2,qsmj}\,\wedge_{mnqp}\,\xi\delta_{pn} = \tfrac12V_{mq}C_{2,qsmj}$. The four choices of the internal pair are equal, as before. Relabeling $(m,q)\to(u,r)$ and using the double transposition $C_{2,rsuj} = C_{2,srju}$, the shift partitions contribute $2V_{ur}C_{2,srju}$.

The block of four of the quadratic strings cancels this. In $\hat d^\dagger_j\hat d_s\hat d^\dagger_u\hat d_r$ the normal order $\hat d^\dagger_j\hat d^\dagger_u\hat d_s\hat d_r$ costs one transposition and gives $\xi C_{2,rsju}$. In $\hat d^\dagger_u\hat d_r\hat d^\dagger_j\hat d_s$ the normal order $\hat d^\dagger_u\hat d^\dagger_j\hat d_r\hat d_s$ gives $\xi C_{2,sruj} = \xi C_{2,rsju}$. Both have weight $-V_{ur}$, so the total is $-2\xi V_{ur}C_{2,rsju} = -2V_{ur}C_{2,srju}$. This is the branch-blind $V$ term announced in Step 2. It cancels the FB excess of the shift partitions exactly.

\textit{Cumulant partitions with the annihilating pair inside $C_2$.} Take the pair $\hat d^\dagger_j$--$\hat d_q$ and the block $\{\hat d^\dagger_m,\hat d^\dagger_n,\hat d_p,\hat d_s\}$, which contains the whole creating slot $z_1$. In BF the pair gives $\langle\hat d^\dagger_j\hat d_q\rangle = \rho^<_{qj}$ and the block, in normal order $\hat d^\dagger_m\hat d^\dagger_n\hat d_s\hat d_p$, gives $C_{2,psmn}$, with an odd number of transpositions (five) to separate them; the BF value is $\xi\rho^<_{qj}C_{2,psmn}$. By Eq.~\eqref{eq:DSL_signrule}, the value is $\xi\rho^<_{qj}C_{2,psmn}$ in FF and BF and $\xi\rho^>_{qj}C_{2,psmn}$ in BB and FB.
The value depends only on the branch of $z_2$, through the sign-included leg rule, because the slot $z_1$ lies inside $C_2$ and is blind. We therefore group the weights by $z_2$. For $z_2 = t_-$, FF and BF give $-\tfrac12(\wedge+\vee)+\vee = -\tfrac{i}{2}\big[\mathcal{X}^F(t_-) - \mathcal{X}^B(t_+)\big]$. For $z_2 = t_+$, BB and FB give $-\tfrac12(\wedge+\vee)+\wedge = +\tfrac{i}{2}\big[\mathcal{X}^F(t_+) - \mathcal{X}^B(t_-)\big]$.

With the shorthand $\bar{\mathcal{X}}^B(z) = -\mathcal{X}^B(\bwz)$ of Eq.~\eqref{main-eq:Xdecomp1} of the main text, these are $\mp\tfrac{i}{2}[\mathcal{X}^F+\bar{\mathcal{X}}^B](t_\mp)$. By Eq.~\eqref{main-eq:XFBbarsum} of the main text both brackets equal $i(\vee-\wedge)$, so the two weights are $-\tfrac12(\wedge-\vee)$ and $+\tfrac12(\wedge-\vee)$. This is the same branch-independent sum that appears when the first slot of $\mathcal{X}$ is integrated out with Eq.~\eqref{main-eq:Xdecomp1}. The choice $q$ or $p$ for the annihilator paired with $\hat d^\dagger_j$ gives a factor 2. The cumulant partitions of this kind give
\begin{equation}
    2\,\xi C_{2,psmn}\,\tfrac12(\wedge-\vee)_{mnqp}\big(\rho^>_{qj} - \rho^<_{qj}\big) = (\wedge-\vee)_{mnjp}\,C_{2,psmn} = -[\vee-\wedge]_{ablj}\,C_{2,slab},
    \label{eq:DSL_rho_B3}
\end{equation}
where $\rho^>-\rho^< = \xi\delta$ was used, and the last form follows from relabeling $(m,n,p)\to(a,b,l)$ and the two transpositions $(\wedge-\vee)_{abjl} = \xi(\wedge-\vee)_{ablj}$, $C_{2,lsab} = \xi C_{2,slab}$. The parts of the leg-rule values proportional to $\rho^<$ cancel between the two branches. What survives is the vertex annihilator placed directly on the external index $j$, which is the commutator form of Eq.~\eqref{eq:DSL_rholoss}. With $C_2 = 2i\xi\mathcal{G}$, Eq.~\eqref{eq:DSL_C2G}, this term is $-2i\xi[\vee-\wedge]_{ablj}\mathcal{G}_{slab} = -\xi I_{sj}$ with $I_{sj} = 2[\mathcal{X}^F+\bar{\mathcal{X}}^B]_{ablj}\mathcal{G}_{slab}$, Eq.~\eqref{eq:DSL_IcG}. The barred sum appears in $I$ precisely because here it is the creating slot of the vertex that lies inside the correlation.

\textit{Cumulant partitions with the creating pair inside $C_2$.} Take the pair $\hat d_s$--$\hat d^\dagger_m$ and the block $\{\hat d^\dagger_j,\hat d^\dagger_n,\hat d_q,\hat d_p\}$, which contains the whole annihilating slot $z_2$. In BF the pair gives $\langle\hat d^\dagger_m\hat d_s\rangle = \rho^<_{sm}$ and the block, in normal order $\hat d^\dagger_n\hat d^\dagger_j\hat d_q\hat d_p$, gives $C_{2,pqnj} = \xi C_{2,pqjn}$, with an even number of transpositions to separate them; the BF value is $\xi\rho^<_{sm}C_{2,pqjn}$. By Eq.~\eqref{eq:DSL_signrule}, the value is $\xi\rho^>_{sm}C_{2,pqjn}$ in FF and FB and $\xi\rho^<_{sm}C_{2,pqjn}$ in BB and BF.
Now $z_2$ is blind, and we group by $z_1$. For $z_1 = t_-$, FF and FB give $-\tfrac12(\wedge+\vee)+\wedge = -\tfrac{i}{2}[\mathcal{X}^F+\mathcal{X}^B](t_-)$. For $z_1 = t_+$, BB and BF give $-\tfrac12(\wedge+\vee)+\vee = +\tfrac{i}{2}[\mathcal{X}^F+\mathcal{X}^B](t_+)$. By Eq.~\eqref{main-eq:XFBsum} of the main text both brackets equal $i(\wedge-\vee)$; this is the sum that appears when the second slot is integrated out with Eq.~\eqref{main-eq:Xdecomp2}. With the factor 2 from the choice $m$ or $n$,
\begin{equation}
    2\,\xi C_{2,pqjn}\,\tfrac12(\wedge-\vee)_{mnqp}\big(\rho^>_{sm} - \rho^<_{sm}\big) = (\wedge-\vee)_{snqp}\,C_{2,pqjn} = (\wedge-\vee)_{slba}\,C_{2,abjl}.
    \label{eq:DSL_rho_B2}
\end{equation}
This is the complex conjugate of Eq.~\eqref{eq:DSL_rho_B3} with $s\leftrightarrow j$. Indeed, $\big[(\wedge-\vee)_{abls}C_{2,jlab}\big]^* = (\wedge-\vee)_{slba}C_{2,abjl}$ by the conjugation rule $\wedge^*_{iklj} = \wedge_{jlki}$ (and likewise for $\vee$) and $C^*_{2,slab} = C_{2,absl}$.

\textit{Result.} Adding Eqs.~\eqref{eq:DSL_rho_mf}, \eqref{eq:DSL_rho_quad}, \eqref{eq:DSL_rho_B3} and \eqref{eq:DSL_rho_B2}, the $V$ terms cancel between the mean-field and quadratic two-pair partitions and between the shift partitions and the quadratic block of four:
\begin{equation}
    \partial_t\rho_{sj} = -i[h,\rho]_{sj} - \big[(\ell^{>,\rm MF} - \xi\ell^{<,\rm MF})\rho + \rho(\ell^{>,\rm MF} - \xi\ell^{<,\rm MF})\big]_{sj} + 2\ell^{<,\rm MF}_{sj} - [\vee-\wedge]_{ablj}C_{2,slab} + [\cdots]^*_{s\leftrightarrow j}.
    \label{eq:DSL_rho_total}
\end{equation}
Apart from the coherent drift $-i[h,\rho]$, which Eq.~\eqref{eq:DSL_rhoexact} does not list, this is Eq.~\eqref{eq:DSL_rhoexact} term by term. The cumulant term is $-\xi[I + I^{\dagger}]_{sj}$ with $I$ of Eq.~\eqref{eq:DSL_IcG}. No term of Eq.~\eqref{eq:DSL_rho_total} involves $C_3$; the only partition containing it cancelled by Step 2. The factors are fixed as follows: the factor $4$ of the mean-field partitions times the $\tfrac12$ of the weights gives the factor $2$ of the mean-field rates; in the cumulant partitions the factor $2$ times the $\tfrac12$ of the grouped weights gives $1$; and the $2$ of $I$ is the $2$ of $C_2 = 2i\xi\mathcal{G}$.

The turning-point form with the sign-included leg rule Eq.~\eqref{eq:DSL_signrule} thus reproduces the exact $\rho$ equation with all signs and factors. The same three kinds of partitions return in the two-particle equation: the mean-field partitions give the $h_o^{\rm MF}$ drift (Step 8), the partitions in which all four vertex operators are contracted with operators of $\hat O$ give the source (Step 6), and the cumulant partitions give the particle--particle and particle--hole rungs (Steps 7 and 9).

\paragraph{Step 4. The two-particle equation and the closure $C_3 = 0$.}
We now turn to the two-particle density matrix. Its equation of motion is exact until the three-particle density matrix appears, and that is where the DSL makes its single approximation. To state the approximation precisely, we list all terms that the turning-point form Eq.~\eqref{eq:DSL_TP} produces for a two-particle operator, identify those that contain the connected three-particle cumulant $C_3$, drop them, and write every surviving class in a generic form that displays its structure. The classes are then evaluated in Steps 5--9.

\textit{The strings.} We take $\hat O = \hat d^\dagger_a\hat d^\dagger_b\hat d_l\hat d_s$. By Eq.~\eqref{eq:DSL_cumdict},
\begin{equation*}
    \langle\hat O\rangle = \rho_{sa}\rho_{lb} + \xi\rho_{la}\rho_{sb} + C_{2,slab}.
\end{equation*}
The four placements of Eq.~\eqref{eq:DSL_TP} contain the eight-operator strings
\begin{equation}
\begin{aligned}
    \text{FF}:&\ \ -\tfrac12(\wedge+\vee)_{mnqp}\,\langle\hat d^\dagger_a\hat d^\dagger_b\hat d_l\hat d_s\,\hat d^\dagger_m\hat d^\dagger_n\hat d_q\hat d_p\rangle, &\quad
    \text{FB}:&\ \ \wedge_{mnqp}\,\langle\hat d_q\hat d_p\,\hat d^\dagger_a\hat d^\dagger_b\hat d_l\hat d_s\,\hat d^\dagger_m\hat d^\dagger_n\rangle,\\
    \text{BB}:&\ \ -\tfrac12(\wedge+\vee)_{mnqp}\,\langle\hat d^\dagger_m\hat d^\dagger_n\hat d_q\hat d_p\,\hat d^\dagger_a\hat d^\dagger_b\hat d_l\hat d_s\rangle, &\quad
    \text{BF}:&\ \ \vee_{mnqp}\,\langle\hat d^\dagger_m\hat d^\dagger_n\,\hat d^\dagger_a\hat d^\dagger_b\hat d_l\hat d_s\,\hat d_q\hat d_p\rangle,
\end{aligned}
\label{eq:DSL_G2_strings}
\end{equation}
and the quadratic part contributes $(-ih-V)_{ur}\langle\hat O\,\hat d^\dagger_u\hat d_r\rangle + (ih-V)_{ur}\langle\hat d^\dagger_u\hat d_r\,\hat O\rangle$. As in Step 3, the one-body jump terms are omitted.

For the generic forms below we abbreviate the placement weights, i.e.\ the last column of the table of Step 1, as
\begin{equation*}
    \varpi_{\rm FF} = \varpi_{\rm BB} = -\tfrac12(\wedge+\vee),\qquad \varpi_{\rm FB} = \wedge,\qquad \varpi_{\rm BF} = \vee,
\end{equation*}
so that $\sum_P\varpi_P = 0$ by Eq.~\eqref{eq:DSL_blindsum}. We also abbreviate the three rows of the sign-included leg rule (the table below Eq.~\eqref{eq:DSL_signrule}) as one-body matrices that depend on the placement $P$:
\begin{center}
\begin{tabular}{llcccc}
    symbol & contraction & FF & FB & BB & BF \\ \hline
    $\rho^{\rm cr}_P$ & annihilator of $\hat O$ with a vertex creator & $\rho^>$ & $\rho^>$ & $\rho^<$ & $\rho^<$ \\
    $\rho^{\rm an}_P$ & vertex annihilator with a creator of $\hat O$ & $\rho^<$ & $\rho^>$ & $\rho^>$ & $\rho^<$ \\
    $\rho^{\rm lp}_P$ & vertex creator with a vertex annihilator & $\rho^<$ & $\rho^>$ & $\rho^<$ & $\rho^<$
\end{tabular}
\end{center}
A contraction between two operators of $\hat O$ is $\rho^<$ in every placement.

\textit{The partitions.} Each vertex string has four creators ($\hat d^\dagger_a,\hat d^\dagger_b$ of $\hat O$, $\hat d^\dagger_m,\hat d^\dagger_n$ of the vertex) and four annihilators ($\hat d_l,\hat d_s$; $\hat d_q,\hat d_p$). Its partitions into number-conserving blocks have one of five block structures: one block of eight; a block of six and a pair; two blocks of four; a block of four and two pairs; four pairs. We go through them in turn.

\emph{One block of eight; two blocks of four.} No vertex operator lies in a pair, so these partitions are branch-blind or unlinked, and they cancel by Step 2.

\emph{A block of six and a pair.} The block of six is a $C_3$. If the pair joins two operators of $\hat O$, all four vertex operators lie in the $C_3$ and the partition is branch-blind; it cancels by Step 2. Otherwise the pair contains a vertex operator, and the partition survives the branch-blind cancellation but contains $C_3$. There are three kinds, according to whether the pair joins a vertex creator to an annihilator of $\hat O$, a vertex annihilator to a creator of $\hat O$, or a vertex creator to a vertex annihilator. These are the partitions removed by the closure; we return to them below.

\emph{A block of four and two pairs.} The block is a $C_2$. We classify by the number of vertex operators it holds, $0$ to $4$. If it holds none or all four, the remaining operators pair up within the vertex or within $\hat O$, and the partition is unlinked.
If the block holds exactly one vertex operator, it holds three operators of $\hat O$ and one vertex operator in place of the fourth leg of $\hat O$. The remaining three vertex operators and one operator of $\hat O$ form two pairs. Of these, one pair must join two vertex operators, since three vertex operators cannot all be paired with the single remaining operator of $\hat O$. These are the \emph{mean-field partitions} of Step 3, now acting on $C_2$: a contraction inside the vertex, and one contraction between the vertex and the leg of $\hat O$ that the vertex replaces in $C_2$.

If the block holds three vertex operators, it holds one operator of $\hat O$; the fourth vertex operator is paired with an operator of $\hat O$, and the remaining two operators of $\hat O$ are paired with each other. These contain a contraction within $\hat O$; we call them \emph{collision-type Hartree--Fock partitions}.

If the block holds two vertex operators, it also holds two operators of $\hat O$. If the two vertex operators are both creators, or both annihilators, the two operators of $\hat O$ in the block are both annihilators ($\hat d_s,\hat d_l$) or both creators ($\hat d^\dagger_a,\hat d^\dagger_b$). The other vertex pair must then be contracted with the other pair of $\hat O$, one by one, since two vertex creators cannot be contracted with each other. We call these \emph{particle--particle rung partitions}: one whole vertex pair sits inside $C_2$ together with one whole pair of $\hat O$. If instead the block holds one vertex creator and one vertex annihilator, it also holds one creator and one annihilator of $\hat O$. The remaining vertex creator, vertex annihilator, creator of $\hat O$ and annihilator of $\hat O$ form two pairs in one of two ways. Either each vertex operator is contracted with an operator of $\hat O$; we call these \emph{particle--hole rung partitions}. Or the two vertex operators are contracted with each other and the two operators of $\hat O$ with each other; these are the \emph{shift partitions} of Step 3, now with an additional contraction inside $\hat O$.

\emph{Four pairs.} Let $k$ be the number of pairs that join a vertex operator to an operator of $\hat O$; $k$ is even. For $k = 0$ the partition is unlinked. For $k = 2$ there is one contraction inside the vertex and one inside $\hat O$; we call these \emph{mean-field-type Hartree--Fock partitions}. Together with the collision-type ones they form the \emph{Hartree--Fock partitions}, all of which contain a contraction between two operators of $\hat O$. For $k = 4$ the two vertex creators are contracted with $\hat d_s,\hat d_l$ and the two vertex annihilators with $\hat d^\dagger_a,\hat d^\dagger_b$; we call these the \emph{source partitions}.

\emph{The quadratic strings} have six operators. A block of six holding $\hat d^\dagger_u,\hat d_r$ and all of $\hat O$ is a $C_3$: it vanishes for the commutator with $h$ by Step 2 and is removed by the closure for the anticommutator with $V$. A block of four and a pair gives three cases. If the pair is $(\hat d^\dagger_u,\hat d_r)$, the partition is unlinked. If one of $\hat d^\dagger_u,\hat d_r$ is in the block and the other is contracted with $\hat O$, the one-body operator acts on one leg of $C_2$; this is the quadratic counterpart of the mean-field partitions. If both are in the block and two operators of $\hat O$ are paired, this is the branch-blind $V$ term that cancels the shift partitions. Three pairs give a contraction inside $\hat O$ and are Hartree--Fock partitions.

Every partition of the vertex and quadratic strings falls into exactly one of these cases, so the list is complete.

\textit{The closure.} The partitions with a block of six and a pair containing a vertex operator are the only surviving terms that involve $C_3$. In the language of Step 0 they are precisely the terms of the three-particle density matrix Eq.~\eqref{eq:DSL_3rdm} that carry $C_3$. Contracting one vertex operator with $\hat O$ (or within the vertex) leaves a normal-ordered three-particle product of the other six operators, whose decomposition Eq.~\eqref{eq:DSL_3rdm} contains a Hartree--Fock part, the $\rho\,C_2$ terms and $C_{3}$. The first two are among the partitions listed above; the last is this class. A typical dropped term, with $\hat d^\dagger_m$ contracted with $\hat d_s$ and the other six operators in one block, is
\begin{equation}
    \sum_{P}\varpi_{P,mnqp}\,\big(\rho^{\rm cr}_P\big)_{sm}\,C_{3,pqlnab},
    \label{eq:DSL_C3dropped}
\end{equation}
where the BF sign of this partition is $+1$ and the block, in BF normal order $\hat d^\dagger_n\hat d^\dagger_a\hat d^\dagger_b\hat d_l\hat d_q\hat d_p$, has the value $C_{3,pqlnab}$. Here $(\varpi_P)_{mnqp}$ carries the tensor indices of the placement weight.

The DSL sets $C_3 = 0$, and with it every term of this class. This is the only approximation. Among the dropped terms are the $C_3$ analogue of the shift partitions (a contraction inside the vertex, with the other six operators in a $C_3$) and the $C_3$ analogue of the branch-blind $V$ term (the quadratic block of six). As in Step 3, the FB excess of the former and the latter cancel each other exactly in the full equation. Dropping both together therefore makes no additional approximation.

Physically, the neglected terms are those in which the vertex couples to the correlated pair through a connected three-particle correlation. One leg of the vertex touches a third particle, and the other legs are not merely factorized into one-body densities and the pair correlation $C_2$, but correlated with it.

Diagrammatically, the neglected terms are of high order in the vertex, which we count as follows. Start from an uncorrelated (Gaussian) state, $\mathcal{G}(0) = 0$, so that $C_2 = C_3 = 0$. In the equation for a cumulant, every term on the right-hand side is connected: a term in which some operators of $\hat O$ are contracted only among themselves belongs to the product of lower cumulants and is removed with them (we show this for the Hartree--Fock partitions in Step 5). One application of the vertex, with its four legs, can therefore build at most a connected two-particle correlation out of one-body densities, the source partitions. A connected three-particle correlation needs at least two vertices, so $C_3$ is of second order. It enters $\partial_tC_2$ only through one more vertex (third order), and $\partial_t\rho$ only through $C_2$ (fourth order). The closed equation, integrated in time, generates time-ordered diagrams in which the correlation carried forward at every intermediate time is at most two-particle. It therefore contains every diagram through third order. At fourth order it misses exactly those time orderings of the internal vertices in which an intermediate time slice carries a connected three-particle intermediate state, i.e.\ those that can be written with the connected cumulant $C_3$. A self-energy diagram integrates over all time orderings of its internal vertices, so a scheme that keeps some time orderings of a diagram and discards others is not the closure of any two-time self-energy. This is why the DSL has no closed self-energy representation, in agreement with the closed-system statement of Ref.~\cite{Joost2022DSL}.

The closure is exact in one case: a single site with two spin-orbitals and fermions. $C_{3,slnabc}$ is antisymmetric in its three annihilator indices $s,l,n$ for fermions. When these take only two values, two of them coincide and $C_3 \equiv 0$ identically. For bosons, $C_3$ is symmetric in these indices and need not vanish, so the closure is an approximation even on a single mode.

\textit{Generic forms of the surviving classes.} By Eq.~\eqref{eq:DSL_signrule}, every surviving partition is the sign $\xi^{P^{\rm BF}_\pi}$, which we call the \emph{BF sign} of the partition, times the product of its pair values $\rho^{\rm cr}_P,\rho^{\rm an}_P,\rho^{\rm lp}_P$ or $\rho^<$, times its $C_2$ in BF normal order. This is then summed over the placements with the weights $\varpi_P$. For each class we give one representative and its multiplicity. The multiplicity counts the choices of vertex operators (which of the two creators, which of the two annihilators) that give equal terms, because $\mathcal{X}_{mnqp} = \xi\mathcal{X}_{nmqp} = \xi\mathcal{X}_{mnpq}$ compensates the change of sign $\xi^{P_\pi}$ (as in Step 3). The BF sign is obtained, as in Step 3, by counting the transpositions that bring the BF string $\hat d^\dagger_m\hat d^\dagger_n\hat d^\dagger_a\hat d^\dagger_b\hat d_l\hat d_s\hat d_q\hat d_p$ into the concatenation of the blocks. For example, for the particle--hole partition with the pairs $(\hat d^\dagger_m\hat d_s)$, $(\hat d^\dagger_b\hat d_q)$ and the block $\{\hat d^\dagger_n,\hat d^\dagger_a,\hat d_l,\hat d_p\}$, we move $\hat d_s$ to the left past $\hat d_l,\hat d^\dagger_b,\hat d^\dagger_a,\hat d^\dagger_n$ (four transpositions), then $\hat d^\dagger_b$ to the left past $\hat d^\dagger_a,\hat d^\dagger_n$ (two), and $\hat d_q$ to the left past $\hat d_l,\hat d^\dagger_a,\hat d^\dagger_n$ (three). This reaches $(\hat d^\dagger_m\hat d_s)(\hat d^\dagger_b\hat d_q)(\hat d^\dagger_n\hat d^\dagger_a\hat d_l\hat d_p)$, with the block already in normal order, so its value is $C_{2,plna}$. Nine transpositions give the BF sign $\xi$.

The source partitions have all four vertex operators contracted with $\hat O$. With $\hat d^\dagger_m,\hat d^\dagger_n$ contracted with $\hat d_s,\hat d_l$ and $\hat d_q,\hat d_p$ with $\hat d^\dagger_b,\hat d^\dagger_a$, the BF sign is $+1$, and the four choices give
\begin{equation}
    \big[\partial_t C_{2,slab}\big]_{\rm S} = 4\sum_P\varpi_{P,mnqp}\,\big(\rho^{\rm cr}_P\big)_{sm}\big(\rho^{\rm cr}_P\big)_{ln}\big(\rho^{\rm an}_P\big)_{qb}\big(\rho^{\rm an}_P\big)_{pa}.
    \label{eq:DSL_G2_S}
\end{equation}
The placement enters through all four contractions, and no cumulant appears.

There are two kinds of particle--particle rung partitions, each with multiplicity 2 and BF sign $+1$. When the annihilating pair of the vertex sits in $C_2$ with $\hat d^\dagger_a,\hat d^\dagger_b$,
\begin{equation}
    \big[\partial_t C_{2,slab}\big]_{{\rm pp},z_2} = 2\sum_P\varpi_{P,mnqp}\,\big(\rho^{\rm cr}_P\big)_{sm}\big(\rho^{\rm cr}_P\big)_{ln}\,C_{2,pqab},
    \label{eq:DSL_G2_pp2}
\end{equation}
and when the creating pair sits in $C_2$ with $\hat d_s,\hat d_l$,
\begin{equation}
    \big[\partial_t C_{2,slab}\big]_{{\rm pp},z_1} = 2\sum_P\varpi_{P,mnqp}\,\big(\rho^{\rm an}_P\big)_{qb}\big(\rho^{\rm an}_P\big)_{pa}\,C_{2,slmn}.
    \label{eq:DSL_G2_pp1}
\end{equation}
In each, one slot of the vertex lies entirely inside $C_2$, and the placement enters only through the contractions of the other slot.

\begin{figure}[!htbp]
    \centering
    \includegraphics[width=\linewidth]{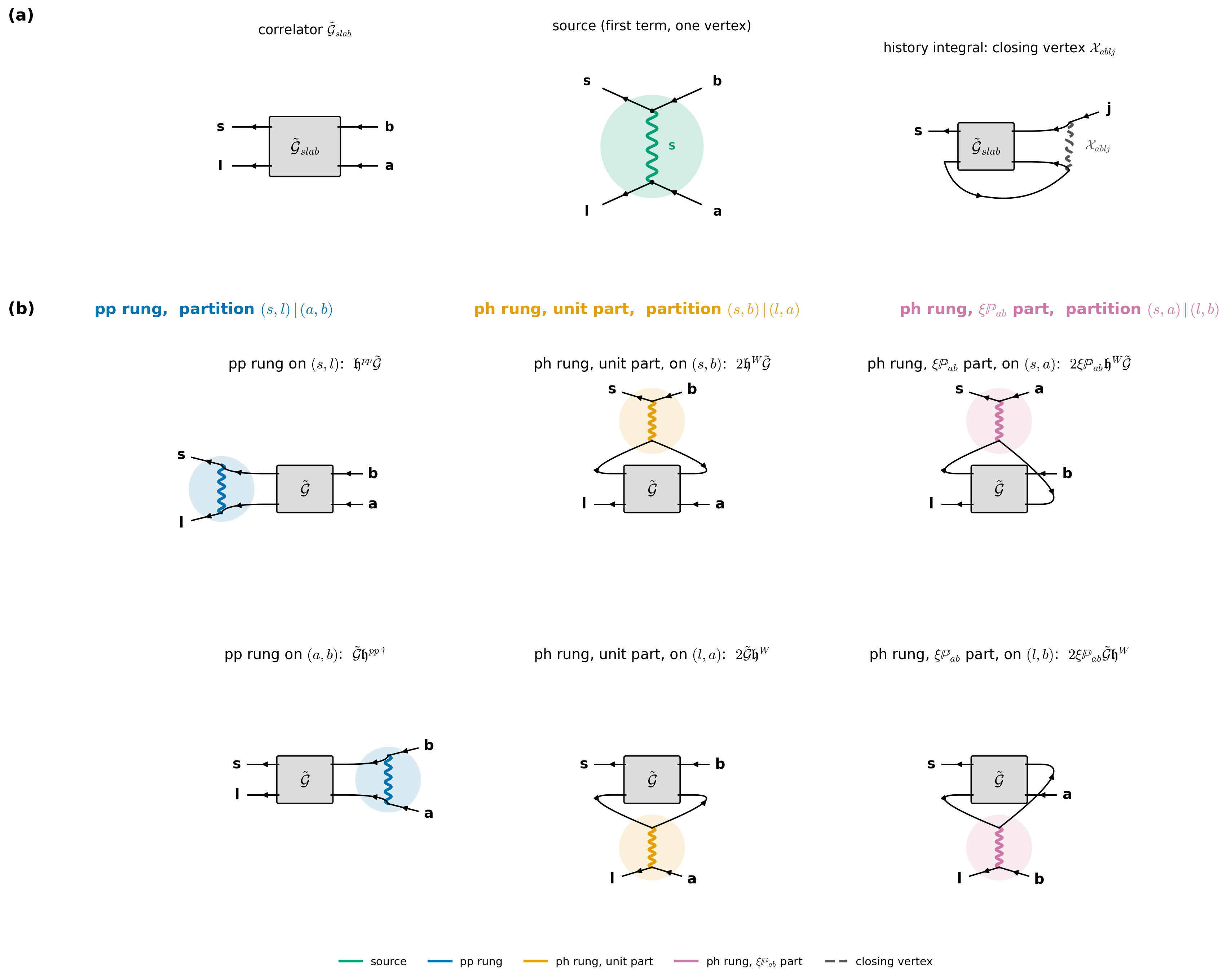}
    \caption{Rungs of the DSL equation as gluing operations on the correlator. Vertex colors: source (green), pp rung (blue), unit part of the particle--hole rung (orange), its $\xi\mathbb{P}_{ab}$ part (pink), closing vertex of the history integral (gray, dashed). (a) The correlator $\tilde{\mathcal{G}}_{slab}$ with outgoing legs $s,l$ and incoming legs $a,b$; its first term, the source, is a single vertex; the history integral closes it with the vertex $\mathcal{X}_{ablj}$, Eq.~\eqref{eq:DSL_IcG}. (b) The six rung attachments, each drawn in one of its equal-valued re-pairings, with the term of Eq.~\eqref{eq:DSL_decomp} that produces them. Top row: $\mathfrak{h}\tilde{\mathcal{G}}$ terms; bottom row: $\tilde{\mathcal{G}}\mathfrak{h}$ terms. Each column header gives the split of the legs of the new correlator, the parquet channel of its vertex.}
    \label{fig:DSLrungs}
\end{figure}

The particle--hole rung partitions are labeled by the pair of external legs that the vertex contracts: an annihilator of $\hat O$ (contracted with a vertex creator) and a creator of $\hat O$ (contracted with a vertex annihilator). The four attachments $(s,b)$, $(l,a)$, $(s,a)$ and $(l,b)$ each have multiplicity 4:
\begin{equation}
\begin{aligned}
    \big[\partial_t C_{2,slab}\big]_{{\rm ph},(s,b)} &= 4\xi\sum_P\varpi_{P,mnqp}\,\big(\rho^{\rm cr}_P\big)_{sm}\big(\rho^{\rm an}_P\big)_{qb}\,C_{2,plna},\\
    \big[\partial_t C_{2,slab}\big]_{{\rm ph},(l,a)} &= 4\xi\sum_P\varpi_{P,mnqp}\,\big(\rho^{\rm cr}_P\big)_{ln}\big(\rho^{\rm an}_P\big)_{pa}\,C_{2,qsmb},\\
    \big[\partial_t C_{2,slab}\big]_{{\rm ph},(s,a)} &= 4\sum_P\varpi_{P,mnqp}\,\big(\rho^{\rm cr}_P\big)_{sm}\big(\rho^{\rm an}_P\big)_{qa}\,C_{2,plnb},\\
    \big[\partial_t C_{2,slab}\big]_{{\rm ph},(l,b)} &= 4\sum_P\varpi_{P,mnqp}\,\big(\rho^{\rm cr}_P\big)_{ln}\big(\rho^{\rm an}_P\big)_{pb}\,C_{2,qsma}.
\end{aligned}
\label{eq:DSL_G2_ph}
\end{equation}
Here the BF signs are $\xi,\xi,+1,+1$. Each slot of the vertex has exactly one contraction with $\hat O$, so the placement enters through both slots and no slot is blind. The attachments $(s,a)$ and $(l,b)$ follow from $(s,b)$ and $(l,a)$ by exchanging $a\leftrightarrow b$ with the factor $\xi$ of $\hat O_{ab} = \xi\hat O_{ba}$. The attachments $(s,b)$ and $(l,a)$ split the legs of $\tilde{\mathcal{G}}$ as $(s,b)\vert(l,a)$ and give the unit part of the particle--hole rung; $(s,a)$ and $(l,b)$ split them as $(s,a)\vert(l,b)$ and give its $\xi\mathbb{P}_{ab}$ part (Step 9, Fig.~\ref{fig:DSLrungs}).

The mean-field partitions are labeled by the leg of $\hat O$ that the vertex replaces in $C_2$. For the legs $s$ and $b$ (multiplicity 4, BF signs $+1$ and $\xi$),
\begin{equation}
\begin{aligned}
    \big[\partial_t C_{2,slab}\big]_{{\rm MF},s} &= 4\sum_P\varpi_{P,mnqp}\,\big(\rho^{\rm cr}_P\big)_{sm}\big(\rho^{\rm lp}_P\big)_{pn}\,C_{2,qlab},\\
    \big[\partial_t C_{2,slab}\big]_{{\rm MF},b} &= 4\xi\sum_P\varpi_{P,mnqp}\,\big(\rho^{\rm an}_P\big)_{qb}\big(\rho^{\rm lp}_P\big)_{pn}\,C_{2,slma}.
\end{aligned}
    \label{eq:DSL_G2_MF}
\end{equation}
The legs $l$ and $a$ follow by the exchanges $s\leftrightarrow l$ and $a\leftrightarrow b$, each with a factor $\xi$. To these the quadratic partitions with one leg in $C_2$ are added.

The shift partitions have, as representative, the contraction $\hat d^\dagger_n$--$\hat d_p$ inside the vertex, $\hat d^\dagger_a$--$\hat d_s$ inside $\hat O$, and the block $\{\hat d^\dagger_m,\hat d^\dagger_b,\hat d_l,\hat d_q\}$. Their BF sign is $\xi$, and they read $\xi\sum_P\varpi_{P,mnqp}(\rho^{\rm lp}_P)_{pn}\,\rho_{sa}\,C_{2,qlmb}$. Since only $\rho^{\rm lp}_P$ depends on the placement, and it differs from $\rho^<$ only in FB, their sum is the FB excess of Step 2. This is cancelled by the branch-blind $V$ term of the quadratic part, exactly as in Step 3.

The Hartree--Fock partitions contain a contraction within $\hat O$; we give one representative each of the collision-type and the mean-field-type Hartree--Fock partitions. In the collision type, $C_2$ holds three vertex operators and one operator of $\hat O$: $(\rho^{\rm an}_P)_{pa}\,\rho_{lb}\,C_{2,qsmn}$, with BF sign $+1$. In the mean-field type, four pairs with $k = 2$: $\xi(\rho^{\rm cr}_P)_{sm}(\rho^{\rm an}_P)_{qb}(\rho^{\rm lp}_P)_{pn}\,\rho_{la}$, with BF sign $\xi$. In both, a factor $\rho$ of $\hat O$ multiplies a term of the $\rho$ equation of Step 3 on the two remaining legs; Step 5 shows that these reproduce $\partial_t$ of the Hartree--Fock part of $\langle\hat O\rangle$.

With $C_3 = 0$, the time derivative of $\langle\hat d^\dagger_a\hat d^\dagger_b\hat d_l\hat d_s\rangle$ is therefore exactly the sum of the source, particle--particle rung, particle--hole rung, mean-field, shift and Hartree--Fock partitions, Eqs.~\eqref{eq:DSL_G2_S}--\eqref{eq:DSL_G2_MF}, and the only approximation is the removal of the $C_3$ partitions Eq.~\eqref{eq:DSL_C3dropped}. The Hartree--Fock and shift partitions are removed in Step 5, and the remaining classes are evaluated in Steps 6--9.

\paragraph{Step 5. Subtracting the Hartree--Fock part.}
The correlator is the connected part of the two-particle density matrix,
\begin{equation*}
    C_{2,slab} = \langle\hat O\rangle - \rho_{sa}\rho_{lb} - \xi\rho_{la}\rho_{sb},
\end{equation*}
so its equation of motion is $\partial_t\langle\hat O\rangle$ from Step 4 minus the time derivative of the Hartree--Fock part. The latter follows from the product rule,
\begin{equation}
    \partial_t\big(\rho_{sa}\rho_{lb} + \xi\rho_{la}\rho_{sb}\big) = \rho_{sa}\,\partial_t\rho_{lb} + \rho_{lb}\,\partial_t\rho_{sa} + \xi\rho_{la}\,\partial_t\rho_{sb} + \xi\rho_{sb}\,\partial_t\rho_{la},
    \label{eq:DSL_HFprod}
\end{equation}
with $\partial_t\rho$ given by Eq.~\eqref{eq:DSL_rho_total}. Each term is one contraction of two operators of $\hat O$ times the derivative of the density matrix on the remaining two. Recall that $\partial_t\rho$ was obtained in Step 3 as the complete sum of linked partitions of the strings Eq.~\eqref{eq:DSL_rho_strings}, and that $C_3$ appeared there only in a branch-blind partition. Equation~\eqref{eq:DSL_rho_total} therefore holds without any closure, the subtraction makes no approximation, and the closure $C_3 = 0$ acts only on what is left after it. We now show that Eq.~\eqref{eq:DSL_HFprod} removes precisely the partitions of Step 4 in which two operators of $\hat O$ are contracted with each other. This is why the equation for $C_2$ contains only connected terms.

\textit{A pair inside $\hat O$.} A linked partition of the strings Eq.~\eqref{eq:DSL_G2_strings}, or of the quadratic strings, can contain at most one of the four pairs
\begin{equation*}
    (\hat d^\dagger_a,\hat d_s),\qquad (\hat d^\dagger_b,\hat d_l),\qquad (\hat d^\dagger_a,\hat d_l),\qquad (\hat d^\dagger_b,\hat d_s),
\end{equation*}
since two of them would close $\hat O$ on itself. Removing the pair leaves the vertex (or one-body) operators together with one creator and one annihilator of $\hat O$, standing in exactly the order of the corresponding Step 3 string. Conversely, every linked partition of a Step 3 string extends uniquely to one of Step 4 by adding the pair back, and the weights are unchanged. The pair itself gives $\rho^<$, since its creator stands to the left inside the normal-ordered $\hat O$. To factor it out, we make its two operators adjacent inside $\hat O = \hat d^\dagger_a\hat d^\dagger_b\hat d_l\hat d_s$ by moving the annihilator to the left, and then move the adjacent pair to the front, which costs no sign:
\begin{equation*}
\begin{array}{llll}
    (\hat d^\dagger_b,\hat d_l): & \text{already adjacent}, & +1, & \text{remainder } \hat d^\dagger_a\hat d_s,\\
    (\hat d^\dagger_a,\hat d_s): & \hat d_s \text{ past } \hat d_l,\hat d^\dagger_b, & +1, & \text{remainder } \hat d^\dagger_b\hat d_l,\\
    (\hat d^\dagger_a,\hat d_l): & \hat d_l \text{ past } \hat d^\dagger_b, & \xi, & \text{remainder } \hat d^\dagger_b\hat d_s,\\
    (\hat d^\dagger_b,\hat d_s): & \hat d_s \text{ past } \hat d_l, & \xi, & \text{remainder } \hat d^\dagger_a\hat d_l.
\end{array}
\end{equation*}
The partitions containing these four pairs therefore sum to $\rho_{lb}\,\partial_t\rho_{sa}$, $\rho_{sa}\,\partial_t\rho_{lb}$, $\xi\rho_{la}\,\partial_t\rho_{sb}$ and $\xi\rho_{sb}\,\partial_t\rho_{la}$, respectively, which are exactly the four terms of Eq.~\eqref{eq:DSL_HFprod}.

Under this correspondence the classes map onto each other in parallel. With a pair of $\hat O$ attached, the cumulant, mean-field, shift and quadratic partitions of Step 3 become, respectively, the collision-type and mean-field-type Hartree--Fock partitions, the shift partitions, and the quadratic partitions of Step 4 that contain a pair inside $\hat O$. The branch-blind $C_3$ partition of Step 3 maps onto a branch-blind partition of Step 4, and both cancel.

As an explicit check of the signs, take the collision-type representative of Step 4, with pairs $(\hat d^\dagger_a,\hat d_p)$, $(\hat d^\dagger_b,\hat d_l)$ and the block $\{\hat d^\dagger_m,\hat d^\dagger_n,\hat d_q,\hat d_s\}$. It has BF sign $+1$ and value $(\rho^{\rm an}_P)_{pa}\,\rho_{lb}\,C_{2,qsmn}$. Its pair inside $\hat O$ is $(\hat d^\dagger_b,\hat d_l)$, which costs nothing. The rest is the Step 3 cumulant partition with $j\to a$, in which $\hat d^\dagger_j$ is paired with $\hat d_p$. In the Step 3 BF string $\hat d^\dagger_m\hat d^\dagger_n\hat d^\dagger_j\hat d_s\hat d_q\hat d_p$, separating the pair $(\hat d^\dagger_j\hat d_p)$ from the block takes six transpositions, so its value is $+(\rho^{\rm an}_P)_{pj}C_{2,qsmn}$. With $j = a$ and the factor $\rho_{lb}$ this reproduces the Step 4 representative, including the sign. Similarly, the mean-field-type representative $\xi(\rho^{\rm cr}_P)_{sm}(\rho^{\rm an}_P)_{qb}(\rho^{\rm lp}_P)_{pn}\,\rho_{la}$, with BF sign $\xi$, is the pair $(\hat d^\dagger_a,\hat d_l)$ (sign $\xi$) times the representative mean-field partition of Step 3 with $j = b$ (sign $+1$). All other Hartree--Fock partitions follow from these two by relabeling the vertex operators, which is compensated by the transposition (anti)symmetry of $\mathcal{X}$.

\textit{The shift $V$.} The shift enters in two ways, which end up in different places. First, every shift partition of Step 4 contains a pair inside $\hat O$. After the contraction inside the vertex, the remaining vertex creator and annihilator share a $C_2$ with one creator and one annihilator of $\hat O$, and the last two operators of $\hat O$ can then only be contracted with each other. (Had either vertex operator been contracted with $\hat O$ instead, the partition would be a mean-field partition; had all six remaining operators formed one block, it would contain $C_3$.) The shift partitions are therefore $\rho$ times the shift partitions of Step 3, and they cancel against $\rho$ times the quadratic block of four, as in Step 3. They are removed with the Hartree--Fock part. This differs from Step R5, where a vertex annihilator can be probed on its own. Second, the mean-field partitions carry $V$ terms through the FB excess. For the mean-field-type Hartree--Fock partitions these again cancel as $\rho$ times Step 3 and are removed. For the mean-field partitions without a pair inside $\hat O$, and for the quadratic partitions with one leg in $C_2$, they survive into $\partial_tC_2$, and we treat them in Step 8.

\textit{Result.} What remains after the subtraction are the partitions in which no two operators of $\hat O$ are contracted with each other. With $C_3 = 0$ these are, by the enumeration of Step 4, the source partitions Eq.~\eqref{eq:DSL_G2_S}, the particle--particle rung partitions Eqs.~\eqref{eq:DSL_G2_pp2} and \eqref{eq:DSL_G2_pp1}, the particle--hole rung partitions Eq.~\eqref{eq:DSL_G2_ph}, and the mean-field partitions Eq.~\eqref{eq:DSL_G2_MF} on all four legs together with the quadratic one-leg partitions:
\begin{equation}
    \partial_t C_{2,slab}\big|_{C_3=0} = \big[\partial_tC_{2,slab}\big]_{\rm S} + \big[\partial_tC_{2,slab}\big]_{{\rm pp},z_2} + \big[\partial_tC_{2,slab}\big]_{{\rm pp},z_1} + \sum_{(x,y)}\big[\partial_tC_{2,slab}\big]_{{\rm ph},(x,y)} + \big[\partial_tC_{2,slab}\big]_{\rm MF},
    \label{eq:DSL_C2eq}
\end{equation}
where the sum runs over the four attachments $(s,b),(l,a),(s,a),(l,b)$. Finally, with $C_2 = 2i\xi\tilde{\mathcal{G}}$, Eq.~\eqref{eq:DSL_C2G}, and $1/(2i\xi) = -\tfrac{i\xi}{2}$, the correlator obeys
\begin{equation}
    \partial_t\tilde{\mathcal{G}}_{slab} = -\frac{i\xi}{2}\Big\{\big[\partial_tC_{2,slab}\big]_{\rm S} + \big[\partial_tC_{2,slab}\big]_{{\rm pp},z_2} + \big[\partial_tC_{2,slab}\big]_{{\rm pp},z_1} + \sum_{(x,y)}\big[\partial_tC_{2,slab}\big]_{{\rm ph},(x,y)} + \big[\partial_tC_{2,slab}\big]_{\rm MF}\Big\},
    \label{eq:DSL_Gtilde_classes}
\end{equation}
where each bracket is evaluated with $C_2 = 2i\xi\tilde{\mathcal{G}}$ in its cumulant factor, while the source, which contains no $C_2$, is simply divided by $2i\xi$. This is the equation that Steps 6--9 evaluate: the source in Step 6, the particle--particle rungs in Step 7, the mean-field drift in Step 8, and the particle--hole rungs in Step 9.

\paragraph{Step 6. Source terms.}
The source partitions are the only terms of Eq.~\eqref{eq:DSL_Gtilde_classes} that do not contain $\tilde{\mathcal{G}}$. They drive the correlation out of an uncorrelated state and fix the second-order content of the theory. In Sec.~\ref{sec:TPPXG1G2} the source came from the $\int$ term of $\partial_t\mathcal{G}^{pp}$, and in Sec.~\ref{sec:GWG1G2} from that of $\partial_t\mathcal{G}^W$. We now show that the DSL source is exactly the particle--particle source of Eq.~\eqref{main-eq:TPPG2EOM} of the main text, row by row in the branch placements, and that it is one half of the m$GW$ source, so that the source, which carries one interaction line, is counted once.

\textit{The four placements.} By Eqs.~\eqref{eq:DSL_G2_S} and \eqref{eq:DSL_Gtilde_classes},
\begin{equation}
    \big[\partial_t\tilde{\mathcal{G}}_{slab}\big]_{\rm S} = -\frac{i\xi}{2}\cdot4\sum_P\varpi_{P,mnqp}\,\big(\rho^{\rm cr}_P\big)_{sm}\big(\rho^{\rm cr}_P\big)_{ln}\big(\rho^{\rm an}_P\big)_{qb}\big(\rho^{\rm an}_P\big)_{pa}.
    \label{eq:DSL_S_start}
\end{equation}
The placement weights are, by the table of Step 1, $\varpi_{\rm FF} = -\tfrac{i}{2}\mathcal{X}^F(t_-)$, $\varpi_{\rm FB} = -\tfrac{i}{2}\mathcal{X}^B(t_-)$, $\varpi_{\rm BB} = +\tfrac{i}{2}\mathcal{X}^F(t_+)$ and $\varpi_{\rm BF} = +\tfrac{i}{2}\mathcal{X}^B(t_+)$. The prefactor of Eq.~\eqref{eq:DSL_S_start} turns them into
\begin{equation*}
    -\frac{i\xi}{2}\cdot4\cdot\Big(\mp\frac{i}{2}\Big)\mathcal{X}^{F/B}(t_\mp)
    = \underbrace{4\cdot\tfrac12\cdot\tfrac12}_{=1}\,(-i\xi)(\mp i)\,\mathcal{X}^{F/B}(t_\mp)
    = \mp\,\xi\,\mathcal{X}^{F/B}(t_\mp),
\end{equation*}
where the $4$ counts the leg choices, one $\tfrac12$ is the $\tfrac12$ of the action contained in $\varpi_P$, the other $\tfrac12$ comes from $1/(2i\xi)$, and the $\xi$ of $1/(2i\xi)$ remains. With the matrices of the table of Step 4 ($\rho^{\rm cr} = \rho^>$ for a forward creating slot, $\rho^{\rm an} = \rho^<$ for a forward annihilating slot, and the opposite for backward slots),
\begin{equation}
\begin{aligned}
    \big[\partial_t\tilde{\mathcal{G}}_{slab}\big]_{\rm S} ={}& -\xi\,\mathcal{X}^F_{mnqp}(t_-)\,\rho^>_{sm}\rho^>_{ln}\rho^<_{qb}\rho^<_{pa}
    - \xi\,\mathcal{X}^B_{mnqp}(t_-)\,\rho^>_{sm}\rho^>_{ln}\rho^>_{qb}\rho^>_{pa}\\
    &+ \xi\,\mathcal{X}^F_{mnqp}(t_+)\,\rho^<_{sm}\rho^<_{ln}\rho^>_{qb}\rho^>_{pa}
    + \xi\,\mathcal{X}^B_{mnqp}(t_+)\,\rho^<_{sm}\rho^<_{ln}\rho^<_{qb}\rho^<_{pa},
\end{aligned}
\label{eq:DSL_S_rows}
\end{equation}
in the order FF, FB, BB, BF. The creators of the vertex see $\rho^>$ when the creating slot is on the forward branch, and the annihilators see $\rho^<$ when the annihilating slot is on the forward branch.

\textit{The pair tensors.} With $\mathfrak{L}^\gtrless_{slab} = \rho^\gtrless_{sb}\rho^\gtrless_{la}$ of the main text, the first two factors of each row are $\rho^\gtrless_{sm}\rho^\gtrless_{ln} = \mathfrak{L}^\gtrless_{slnm}$. The last two form the same pair tensor, with the vertex indices in its first pair,
\begin{equation*}
    \rho^\gtrless_{qb}\rho^\gtrless_{pa} = \mathfrak{L}^{\gtrless}_{qpab}.
\end{equation*}
We rename the summation indices $(m,n,q,p)\to(i,k,c,d)$ and use the single transposition $\mathcal{X}_{ikcd} = \xi\mathcal{X}_{kicd}$, which removes the $\xi$ of Eq.~\eqref{eq:DSL_S_rows}:
\begin{equation}
    \big[\partial_t\tilde{\mathcal{G}}_{slab}\big]_{\rm S} = -\mathfrak{L}^>_{slki}\,\mathcal{X}^F_{kicd}(t_-)\,\mathfrak{L}^{<}_{cdab} - \mathfrak{L}^>_{slki}\,\mathcal{X}^B_{kicd}(t_-)\,\mathfrak{L}^{>}_{cdab} + \mathfrak{L}^<_{slki}\,\mathcal{X}^F_{kicd}(t_+)\,\mathfrak{L}^{>}_{cdab} + \mathfrak{L}^<_{slki}\,\mathcal{X}^B_{kicd}(t_+)\,\mathfrak{L}^{<}_{cdab}.
    \label{eq:DSL_S_L}
\end{equation}
These four rows are the four $\rho^4$ rows of the $\int$ term of Sec.~\ref{sec:TPPXG1G2}, Eq.~\eqref{eq:SM_introws}, which reads $-\rho^>_{si}\rho^>_{lk}\allowbreak\mathcal{X}^F_{ikcd}(t_-)\allowbreak\rho^<_{ca}\rho^<_{db}$ in its first row, and so on. Factor by factor,
\begin{equation*}
    \rho^\gtrless_{si}\rho^\gtrless_{lk} = \mathfrak{L}^\gtrless_{slki},\qquad
    \rho^\gtrless_{ca}\rho^\gtrless_{db} = \mathfrak{L}^{\gtrless}_{dcab},\qquad
    \mathcal{X}_{ikcd}\,\mathfrak{L}^{\gtrless}_{dcab} \overset{c\leftrightarrow d}{=} \mathcal{X}_{ikdc}\,\mathfrak{L}^{\gtrless}_{cdab} = \mathcal{X}_{kicd}\,\mathfrak{L}^{\gtrless}_{cdab},
\end{equation*}
where the last step is the double transposition $\mathcal{X}_{ikdc} = \xi^2\mathcal{X}_{kicd} = \mathcal{X}_{kicd}$. Each row of Eq.~\eqref{eq:SM_introws} therefore becomes the corresponding row of Eq.~\eqref{eq:DSL_S_L}, with the same sign and the same $\mathcal{X}^{F/B}(t_\mp)$. The FF and BB placements give the rows with $\mathcal{X}^F$, and the two recycling placements FB and BF give the rows with $\mathcal{X}^B$. There, the four rows arose from the turning point of the contour integral that defines $\mathcal{G}^{pp}$; here they arise from the turning point of the contour on which $\langle\hat O\rangle$ is evaluated.

\textit{The main-text form.} With Eqs.~\eqref{main-eq:XF} and \eqref{main-eq:XB} of the main text, $\mathcal{X}^F(t_\mp) = \mp i(\wedge+\vee)$, $\mathcal{X}^B(t_-) = 2i\wedge$ and $\mathcal{X}^B(t_+) = -2i\vee$, Eq.~\eqref{eq:DSL_S_L} becomes
\begin{equation*}
    \big[\partial_t\tilde{\mathcal{G}}_{slab}\big]_{\rm S} = i\mathfrak{L}^>_{slki}(\wedge+\vee)_{kicd}\mathfrak{L}^{<}_{cdab} + i\mathfrak{L}^<_{slki}(\wedge+\vee)_{kicd}\mathfrak{L}^{>}_{cdab} - 2i\mathfrak{L}^>_{slki}\wedge_{kicd}\mathfrak{L}^{>}_{cdab} - 2i\mathfrak{L}^<_{slki}\vee_{kicd}\mathfrak{L}^{<}_{cdab}.
\end{equation*}
We now expand the source lines of Eq.~\eqref{main-eq:TPPG2EOM} with $\mathfrak{L} = \mathfrak{L}^> - \mathfrak{L}^<$. The loss line gives
\begin{equation*}
    i\mathfrak{L}_{slki}\vee_{kicd}\mathfrak{L}^{<}_{cdab} + i\mathfrak{L}^<_{slki}\vee_{kicd}\mathfrak{L}_{cdab} = i\big[\mathfrak{L}^>_{slki}\vee_{kicd}\mathfrak{L}^{<}_{cdab} + \mathfrak{L}^<_{slki}\vee_{kicd}\mathfrak{L}^{>}_{cdab} - 2\mathfrak{L}^<_{slki}\vee_{kicd}\mathfrak{L}^{<}_{cdab}\big],
\end{equation*}
and the gain line gives
\begin{equation*}
    -i\mathfrak{L}_{slki}\wedge_{kicd}\mathfrak{L}^{>}_{cdab} - i\mathfrak{L}^>_{slki}\wedge_{kicd}\mathfrak{L}_{cdab} = i\big[\mathfrak{L}^>_{slki}\wedge_{kicd}\mathfrak{L}^{<}_{cdab} + \mathfrak{L}^<_{slki}\wedge_{kicd}\mathfrak{L}^{>}_{cdab} - 2\mathfrak{L}^>_{slki}\wedge_{kicd}\mathfrak{L}^{>}_{cdab}\big].
\end{equation*}
Their sum is the expression above. Therefore
\begin{equation}
    \big[\partial_t\tilde{\mathcal{G}}_{slab}\big]_{\rm S} = i\mathfrak{L}_{slki}\vee_{kicd}\mathfrak{L}^{<}_{cdab} + i\mathfrak{L}^<_{slki}\vee_{kicd}\mathfrak{L}_{cdab} - i\mathfrak{L}_{slki}\wedge_{kicd}\mathfrak{L}^{>}_{cdab} - i\mathfrak{L}^>_{slki}\wedge_{kicd}\mathfrak{L}_{cdab},
    \label{eq:DSL_S_final}
\end{equation}
the source lines of Eq.~\eqref{main-eq:TPPG2EOM} of the main text, term by term. The mixed products $\mathfrak{L}^>\mathfrak{L}^{<}$ and $\mathfrak{L}^<\mathfrak{L}^{>}$ come from the coherent placements FF and BB, and the pure products $\mathfrak{L}^>\mathfrak{L}^{>}$ (gain) and $\mathfrak{L}^<\mathfrak{L}^{<}$ (loss) from the recycling placements FB and BF.

\textit{The same source in cross pairs.} Equation~\eqref{eq:DSL_S_rows} can also be grouped by the cross pairs of legs. Each vertex creator is contracted with an annihilator of $\hat O$ and each vertex annihilator with a creator of $\hat O$, and we group $(s,m)$ with $(q,b)$ and $(l,n)$ with $(p,a)$. With the particle--hole pair tensors $\mathfrak{P}^{\mu\nu}_{slab} = \rho^\mu_{sa}\rho^\nu_{lb}$ of Eq.~\eqref{eq:GWG1G2_Pfrak} and the relabeling $(m,q,n,p)\to(i,k,c,d)$, the FF row reads
\begin{equation*}
    -\xi\,\mathcal{X}^F_{ickd}(t_-)\,\rho^>_{si}\rho^<_{kb}\;\rho^>_{lc}\rho^<_{da}
    = i(\wedge+\vee)_{icdk}\,\mathfrak{P}^{>}_{skib}\,\mathfrak{P}^{<}_{dlac},
\end{equation*}
where we used $-\xi\mathcal{X}^F_{ickd}(t_-) = i\xi(\wedge+\vee)_{ickd} = i(\wedge+\vee)_{icdk}$, and $\mathfrak{P}^>_{skib} = \rho^>_{si}\rho^<_{kb}$, $\mathfrak{P}^<_{dlac} = \rho^<_{da}\rho^>_{lc}$. With the same relabeling the other three rows are
\begin{align*}
    \text{BB}:&\quad +\xi\,\mathcal{X}^F_{ickd}(t_+)\,\rho^<_{si}\rho^>_{kb}\;\rho^<_{lc}\rho^>_{da} = i(\wedge+\vee)_{icdk}\,\mathfrak{P}^{<}_{skib}\,\mathfrak{P}^{>}_{dlac},\\
    \text{FB}:&\quad -\xi\,\mathcal{X}^B_{ickd}(t_-)\,\rho^>_{si}\rho^>_{kb}\;\rho^>_{lc}\rho^>_{da} = -2i\wedge_{icdk}\,\mathfrak{P}^{>>}_{skib}\,\mathfrak{P}^{>>}_{dlac},\\
    \text{BF}:&\quad +\xi\,\mathcal{X}^B_{ickd}(t_+)\,\rho^<_{si}\rho^<_{kb}\;\rho^<_{lc}\rho^<_{da} = -2i\vee_{icdk}\,\mathfrak{P}^{<<}_{skib}\,\mathfrak{P}^{<<}_{dlac},
\end{align*}
using $\xi\mathcal{X}^F_{ickd}(t_+) = i\xi(\wedge+\vee)_{ickd} = i(\wedge+\vee)_{icdk}$, $-\xi\mathcal{X}^B_{ickd}(t_-) = -2i\xi\wedge_{ickd} = -2i\wedge_{icdk}$ and $\xi\mathcal{X}^B_{ickd}(t_+) = -2i\xi\vee_{ickd} = -2i\vee_{icdk}$, with $\mathfrak{P}^{<}_{skib} = \rho^<_{si}\rho^>_{kb}$, $\mathfrak{P}^{>}_{dlac} = \rho^>_{da}\rho^<_{lc}$, and $\mathfrak{P}^{>>}$, $\mathfrak{P}^{<<}$ the same-component products. Hence
\begin{equation}
    \big[\partial_t\tilde{\mathcal{G}}_{slab}\big]_{\rm S} = i[\wedge+\vee]_{icdk}\big[\mathfrak{P}^{>}_{skib}\mathfrak{P}^{<}_{dlac} + \mathfrak{P}^{<}_{skib}\mathfrak{P}^{>}_{dlac}\big] - 2i\wedge_{icdk}\mathfrak{P}^{>>}_{skib}\mathfrak{P}^{>>}_{dlac} - 2i\vee_{icdk}\mathfrak{P}^{<<}_{skib}\mathfrak{P}^{<<}_{dlac}.
    \label{eq:DSL_S_P}
\end{equation}
This is the bracket $\{\cdots\}$ of Eq.~\eqref{eq:GWG1G2_total}.

We can now state the relations in the order in which they were derived. Grouped by the vertex pairs, the DSL source is Eq.~\eqref{eq:DSL_S_final}, the source of the particle--particle equation, Eq.~\eqref{main-eq:TPPG2EOM} of the main text. Grouped by the cross pairs, it is Eq.~\eqref{eq:DSL_S_P}, the bracket of Eq.~\eqref{eq:GWG1G2_total}. The m$GW$ equation carries this bracket with a factor 2, the double counting of the second-order diagram of Sec.~\ref{sec:mGWsymm}, which is removed there by the counterterm $\tilde{\mathcal{G}}^{W,2\rm nd}$ of Eq.~\eqref{eq:GWG1G2_total2nd}. So the DSL source is one half of the m$GW$ source. In the DSL the source, which carries one interaction line and generates the second-order diagrams of the history integral, appears once, from a single class of partitions, without any counterterm. The two forms Eqs.~\eqref{eq:DSL_S_final} and \eqref{eq:DSL_S_P} are the same four placements grouped by the vertex pairs (particle--particle) or by the cross pairs (particle--hole).

The source of the DSL equation is therefore Eq.~\eqref{eq:DSL_S_final}, the source of Eq.~\eqref{main-eq:TPPG2EOM} of the main text, counted once.

\paragraph{Step 7. Particle--particle rung, $\mathfrak{h}^{pp}\tilde{\mathcal{G}} + \tilde{\mathcal{G}}\mathfrak{h}^{pp\dagger}$.}
In the particle--particle rung partitions one whole vertex pair sits inside the correlation together with one whole pair of $\hat O$: the vertex scatters the correlated pair as a pair. In Sec.~\ref{sec:TPPXG1G2} these terms arose as the memory terms of $\partial_t\mathcal{G}^{pp}$. Here we obtain them directly from the two classes of Step 4, and the mechanism is the same in both. One slot of the vertex lies entirely inside $\tilde{\mathcal{G}}$ and cannot tell which branch it is on, so its two placements merge, and what remains is a branch-independent combination of $\mathcal{X}^F$ and $\mathcal{X}^B$ at the other slot.

To make this precise, recall that the vertex has a creating slot $z_1$, carrying $\hat d^\dagger_m,\hat d^\dagger_n$, and an annihilating slot $z_2$, carrying $\hat d_q,\hat d_p$. We call a slot \emph{blind} in a given partition when all of its operators sit in a block of four or more. By Step 2 such a block has the same value in every placement, so the placement enters only through the contractions at the other slot. (A branch-blind partition is one in which both slots are blind; the cumulant partitions of Step 3 had exactly one blind slot, inside $C_2$.) We will also use the placement weights in the form
\begin{equation*}
    \varpi_{\rm FF} = -\tfrac{i}{2}\mathcal{X}^F(t_-),\qquad \varpi_{\rm FB} = -\tfrac{i}{2}\mathcal{X}^B(t_-),\qquad \varpi_{\rm BB} = \tfrac{i}{2}\mathcal{X}^F(t_+),\qquad \varpi_{\rm BF} = \tfrac{i}{2}\mathcal{X}^B(t_+).
\end{equation*}

\textit{Annihilating vertex pair inside $\tilde{\mathcal{G}}$.} By Eqs.~\eqref{eq:DSL_G2_pp2} and \eqref{eq:DSL_Gtilde_classes}, with $C_{2,pqab} = 2i\xi\tilde{\mathcal{G}}_{pqab}$ and $(-\tfrac{i\xi}{2})(2i\xi) = 1$,
\begin{equation}
    \big[\partial_t\tilde{\mathcal{G}}_{slab}\big]_{{\rm pp},z_2} = 2\sum_P\varpi_{P,mnqp}\big(\rho^{\rm cr}_P\big)_{sm}\big(\rho^{\rm cr}_P\big)_{ln}\,\tilde{\mathcal{G}}_{pqab}.
    \label{eq:DSL_pp2_start}
\end{equation}
Here $z_2$ is blind, and the branch of $z_1$ enters only through $\rho^{\rm cr}_P$, which is $\rho^>$ for FF and FB and $\rho^<$ for BB and BF. Grouping the placements by $z_1$ and using Eq.~\eqref{main-eq:XFBsum} of the main text, $\mathcal{X}^F+\mathcal{X}^B = i(\wedge-\vee)$ on either branch, we find
\begin{equation*}
    \varpi_{\rm FF}+\varpi_{\rm FB} = -\tfrac{i}{2}\big[\mathcal{X}^F+\mathcal{X}^B\big](t_-) = \tfrac12(\wedge-\vee),\qquad
    \varpi_{\rm BB}+\varpi_{\rm BF} = \tfrac{i}{2}\big[\mathcal{X}^F+\mathcal{X}^B\big](t_+) = -\tfrac12(\wedge-\vee).
\end{equation*}
The multiplicity $2$ cancels the $\tfrac12$, and with $\rho^>_{sm}\rho^>_{ln} - \rho^<_{sm}\rho^<_{ln} = \mathfrak{L}_{slnm}$,
\begin{equation*}
    \big[\partial_t\tilde{\mathcal{G}}_{slab}\big]_{{\rm pp},z_2} = (\wedge-\vee)_{mnqp}\,\mathfrak{L}_{slnm}\,\tilde{\mathcal{G}}_{pqab}.
\end{equation*}
Renaming $(m,n,q,p)\to(i,k,f,e)$ and using the double transposition $(\wedge-\vee)_{ikfe} = (\wedge-\vee)_{kief}$, this is
\begin{equation}
    \big[\partial_t\tilde{\mathcal{G}}_{slab}\big]_{{\rm pp},z_2} = \mathfrak{L}_{slki}\,(\wedge-\vee)_{kief}\,\tilde{\mathcal{G}}_{efab} = \mathfrak{h}^{pp}_{slef}\,\tilde{\mathcal{G}}_{efab},
    \label{eq:DSL_pp2}
\end{equation}
with $\mathfrak{h}^{pp}_{slab} = \mathfrak{L}_{slki}[\wedge-\vee]_{kiab}$ of the main text.

\textit{Creating vertex pair inside $\tilde{\mathcal{G}}$.} The same argument applies with the roles of the two slots exchanged. By Eqs.~\eqref{eq:DSL_G2_pp1} and \eqref{eq:DSL_Gtilde_classes},
\begin{equation}
    \big[\partial_t\tilde{\mathcal{G}}_{slab}\big]_{{\rm pp},z_1} = 2\sum_P\varpi_{P,mnqp}\big(\rho^{\rm an}_P\big)_{qb}\big(\rho^{\rm an}_P\big)_{pa}\,\tilde{\mathcal{G}}_{slmn}.
    \label{eq:DSL_pp1_start}
\end{equation}
Now $z_1$ is blind, and the branch of $z_2$ enters only through $\rho^{\rm an}_P$, which is $\rho^<$ for FF and BF and $\rho^>$ for BB and FB. Grouping by $z_2$ pairs each $\mathcal{X}^F$ with the $\mathcal{X}^B$ of the opposite branch. With $\bar{\mathcal{X}}^B(z) = -\mathcal{X}^B(\bwz)$ of Eq.~\eqref{main-eq:Xdecomp1} and the branch independence $\mathcal{X}^F+\bar{\mathcal{X}}^B = i(\vee-\wedge)$, Eq.~\eqref{main-eq:XFBbarsum} of the main text,
\begin{equation*}
    \varpi_{\rm FF}+\varpi_{\rm BF} = -\tfrac{i}{2}\big[\mathcal{X}^F+\bar{\mathcal{X}}^B\big](t_-) = \tfrac12(\vee-\wedge),\qquad
    \varpi_{\rm BB}+\varpi_{\rm FB} = \tfrac{i}{2}\big[\mathcal{X}^F+\bar{\mathcal{X}}^B\big](t_+) = -\tfrac12(\vee-\wedge).
\end{equation*}
This is the barred sum, because it is now the creating slot that is blind, and the coefficients that survive are those of the decomposition, Eq.~\eqref{main-eq:Xdecomp1}, exactly as for the history integral $I$ in Step 3. Again the multiplicity cancels the $\tfrac12$, giving
\begin{equation*}
    \big[\partial_t\tilde{\mathcal{G}}_{slab}\big]_{{\rm pp},z_1} = (\wedge-\vee)_{mnqp}\big[\rho^>_{qb}\rho^>_{pa} - \rho^<_{qb}\rho^<_{pa}\big]\tilde{\mathcal{G}}_{slmn}.
\end{equation*}
To identify the kernel we write out its pair-space adjoint, $A^\dagger_{slab} \equiv A^*_{absl}$ of the main text. With the Hermiticity of each $\rho^\gtrless$, the conjugation rule $(\wedge-\vee)^*_{kief} = (\wedge-\vee)_{feik}$ of the real-time tensors and a double transposition,
\begin{equation*}
    \mathfrak{h}^{pp\dagger}_{efab} = \mathfrak{h}^{pp*}_{abef} = \mathfrak{L}^*_{abki}\,(\wedge-\vee)^*_{kief} = (\wedge-\vee)_{efki}\big[\rho^>_{kb}\rho^>_{ia} - \rho^<_{kb}\rho^<_{ia}\big] = (\wedge-\vee)_{efki}\,\mathfrak{L}_{kiab}.
\end{equation*}
Renaming $(m,n,q,p)\to(e,f,k,i)$ in our result, we obtain
\begin{equation}
    \big[\partial_t\tilde{\mathcal{G}}_{slab}\big]_{{\rm pp},z_1} = \tilde{\mathcal{G}}_{slef}\,(\wedge-\vee)_{efki}\big[\rho^>_{kb}\rho^>_{ia} - \rho^<_{kb}\rho^<_{ia}\big] = \tilde{\mathcal{G}}_{slef}\,\mathfrak{h}^{pp\dagger}_{efab}.
    \label{eq:DSL_pp1}
\end{equation}

Together, Eqs.~\eqref{eq:DSL_pp2} and \eqref{eq:DSL_pp1} are the memory terms $\mathfrak{h}^{pp}_{slef}\tilde{\mathcal{G}}_{efab} + \tilde{\mathcal{G}}_{slef}\mathfrak{h}^{pp\dagger}_{efab}$ of Eq.~\eqref{main-eq:TPPG2EOM} of the main text, with weight one. It is instructive to compare with Sec.~\ref{sec:TPPXG1G2}, where these two terms arose in different places. There, $\mathfrak{h}^{pp}\mathcal{G}^{pp}$ came from the $\int$ term, Eq.~\eqref{eq:SM_intfinal}, through the memory piece $[\mathcal{X}^F+\mathcal{X}^B]\mathcal{G}^{pp}$ of the endpoint lemma, Eq.~\eqref{eq:SM_endpoint}, while $\mathcal{G}^{pp}\mathfrak{h}^{pp\dagger}$ came from the boundary part of the $\varepsilon^{-1}$ term, Eq.~\eqref{eq:SM_epsint}, through the barred combination. Here both arise from a single class of partitions at the turning point, and which slot sits inside $\tilde{\mathcal{G}}$ decides which of the two branch-independent sums appears.

\paragraph{Step 8. Drift terms with $h_o^{\rm MF}$.}
The remaining class without particle--hole structure consists of the mean-field partitions. In each of them one vertex leg replaces a leg of $\hat O$ inside $C_2$, the vertex is closed on itself by one contraction, and its remaining leg is contracted with the replaced leg of $\hat O$. Together with the quadratic partitions in which the one-body operator replaces a leg of $\hat O$, they propagate the four legs of $\tilde{\mathcal{G}}$. In the self-energy route of Sec.~\ref{sec:TPPXG1G2} this propagation was supplied by the GKBA, through the derivatives of the mean-field propagators in the $L$ term and the $\varepsilon^{-1},L$ portion. Here no GKBA is needed: the drift comes from the vertex itself, closed on itself at the turning point. We show that it is exactly the drift with $h_o^{\rm MF} = h - i[\ell^{>,\rm MF} - \xi\ell^{<,\rm MF}]$, and we count the partitions explicitly to see why each leg receives exactly one drift term. (The shift partitions were already removed with the Hartree--Fock part in Step 5.)

\textit{Leg $s$: the partitions.} The mean-field partitions on leg $s$ are given by Eq.~\eqref{eq:DSL_G2_MF}. One vertex creator is contracted with $\hat d_s$, the other vertex creator is contracted with one vertex annihilator, and the remaining vertex annihilator sits in $C_2$ in place of $\hat d_s$. There are two choices for the creator contracted with $\hat d_s$ ($\hat d^\dagger_m$ or $\hat d^\dagger_n$) and two for the annihilator that sits in $C_2$ ($\hat d_q$ or $\hat d_p$). These four partitions are equal by $\mathcal{X}_{mnqp} = \xi\mathcal{X}_{nmqp} = \xi\mathcal{X}_{mnpq}$ together with the sign $\xi^{P_\pi}$, which gives the multiplicity 4. Each occurs in all four placements. Dividing by $2i\xi$ with $C_{2,qlab} = 2i\xi\tilde{\mathcal{G}}_{qlab}$, and using $(-\tfrac{i\xi}{2})(2i\xi) = 1$,
\begin{equation}
    \big[\partial_t\tilde{\mathcal{G}}_{slab}\big]_{{\rm MF},s} = 4\sum_P\varpi_{P,mnqp}\,\big(\rho^{\rm cr}_P\big)_{sm}\big(\rho^{\rm lp}_P\big)_{pn}\,\tilde{\mathcal{G}}_{qlab}.
    \label{eq:DSL_MFs_start}
\end{equation}
By the table of Step 4, the contraction with $\hat d_s$ is $\rho^>$ in FF and FB and $\rho^<$ in BB and BF, and the vertex loop is $\rho^>$ in FB and $\rho^<$ otherwise. The loops follow from Eq.~\eqref{eq:DSL_rho_loops}: $\vee_{mnqp}\rho^<_{pn} = \tfrac{\xi}{2}\ell^{>,\rm MF}_{mq}$, $\wedge_{mnqp}\rho^>_{pn} = \tfrac12\ell^{<,\rm MF}_{mq}$ and $\wedge_{mnqp}\rho^<_{pn} = \tfrac12\ell^{<,\rm MF}_{mq} - \tfrac{\xi}{2}V_{mq}$. With them, the four placements give the matrices $\varpi_{P,mnqp}(\rho^{\rm lp}_P)_{pn}$ (indices $mq$):
\begin{equation*}
\begin{aligned}
    \text{FF},\ \text{BB}:&\quad -\tfrac12\big[\tfrac12\ell^{<,\rm MF} - \tfrac{\xi}{2}V + \tfrac{\xi}{2}\ell^{>,\rm MF}\big], &\qquad
    \text{FB}:&\quad \tfrac12\ell^{<,\rm MF}, &\qquad
    \text{BF}:&\quad \tfrac{\xi}{2}\ell^{>,\rm MF}.
\end{aligned}
\end{equation*}

\textit{Leg $s$: the count.} We sum Eq.~\eqref{eq:DSL_MFs_start} separately for the loss and gain terms. The loss tensor appears in FF, BB and BF, with weights $-\tfrac12$, $-\tfrac12$, $+1$ and the same loop $\tfrac{\xi}{2}\ell^{>,\rm MF}$. Its contraction with $\hat d_s$ is $\rho^>$ in FF and $\rho^<$ in BB and BF, so
\begin{equation*}
    4\cdot\tfrac{\xi}{2}\big[-\tfrac12\rho^> - \tfrac12\rho^< + \rho^<\big]\ell^{>,\rm MF} = -\xi\big(\rho^> - \rho^<\big)\ell^{>,\rm MF} = -\xi\cdot\xi\,\ell^{>,\rm MF} = -\ell^{>,\rm MF}.
\end{equation*}
The loss weights sum to zero, so the parts proportional to $\rho^<$ cancel, as for every branch-blind combination in Step 2. Only the difference $\rho^> - \rho^< = \xi\mathds{1}$ of the FF placement survives. This difference puts the vertex creator directly on the leg $s$, and its coefficient is
\begin{equation*}
    4\ \text{(partitions)}\times\tfrac12\ \text{(FF weight)}\times\tfrac12\ \text{(loop, } \ell^{>,\rm MF} = 2\vee\rho\text{)} = 1.
\end{equation*}
This is why the leg carries exactly one rate $\ell^{>,\rm MF}$. The gain tensor appears in FF, FB and BB, with weights $-\tfrac12$, $+1$, $-\tfrac12$. Its loop is normal-ordered in FF and BB and anti-normal-ordered in FB, so
\begin{equation*}
\begin{aligned}
    &4\Big[-\tfrac12\rho^>\big(\tfrac12\ell^{<,\rm MF} - \tfrac{\xi}{2}V\big) + \rho^>\,\tfrac12\ell^{<,\rm MF} - \tfrac12\rho^<\big(\tfrac12\ell^{<,\rm MF} - \tfrac{\xi}{2}V\big)\Big]\\
    &\qquad= (\rho^> - \rho^<)\ell^{<,\rm MF} + \xi(\rho^> + \rho^<)V
    = \xi\ell^{<,\rm MF} + V + 2\xi\rho V.
\end{aligned}
\end{equation*}
Again only $\rho^> - \rho^< = \xi\mathds{1}$ survives in the rate, with the same coefficient one. The remainder $V + 2\xi\rho V$ is the deficit of the normal-ordered gain loops in FF and BB, i.e.\ the FB excess, now attached to the contraction with $\hat d_s$. The vertex part of leg $s$ is therefore
\begin{equation}
    \big[\partial_t\tilde{\mathcal{G}}_{slab}\big]_{{\rm MF},s} = \big[-(\ell^{>,\rm MF} - \xi\ell^{<,\rm MF}) + V + 2\xi\rho V\big]_{sq}\,\tilde{\mathcal{G}}_{qlab}.
    \label{eq:DSL_MFs_vertex}
\end{equation}

\textit{Leg $s$: the quadratic partitions.} In the quadratic strings $(-ih-V)_{ur}\langle\hat O\,\hat d^\dagger_u\hat d_r\rangle$ and $(ih-V)_{ur}\langle\hat d^\dagger_u\hat d_r\,\hat O\rangle$, the partitions on leg $s$ pair $\hat d^\dagger_u$ with $\hat d_s$ and put $\hat d_r$ into $C_2$ in place of $\hat d_s$. In the second string, $\hat d^\dagger_u\hat d_r\hat d^\dagger_a\hat d^\dagger_b\hat d_l\hat d_s$, every pair has its creator to the left. Moving $\hat d_s$ to the left past $\hat d_l,\hat d^\dagger_b,\hat d^\dagger_a,\hat d_r$ (four transpositions), and then $\hat d_r$ to the right past $\hat d^\dagger_a,\hat d^\dagger_b$ (two), gives the value $\rho^<_{su}C_{2,lrab} = \xi\rho^<_{su}C_{2,rlab}$. In the first string $\hat d_s$ stands to the left of $\hat d^\dagger_u$, so by the sign rule Eq.~\eqref{eq:DSL_signrule} the value is $\xi\rho^>_{su}C_{2,rlab}$. Dividing by $2i\xi$ and writing $C_{2,rlab} = 2i\xi\tilde{\mathcal{G}}_{rlab}$, the prefactor of these terms is
\begin{equation*}
    -\frac{i\xi}{2}\cdot\xi\cdot2i\xi = \xi,
\end{equation*}
i.e.\ $(-\tfrac{i\xi}{2})(2i\xi) = 1$ and the $\xi$ of $C_{2,lrab} = \xi C_{2,rlab}$ remains as an overall factor. It combines with the pair values through $\xi\rho^> = \xi\rho + \mathds{1}$, and with $\rho^< = \rho$ we obtain
\begin{equation}
    \xi\big[\rho^>(-ih-V) + \rho^<(ih-V)\big]_{sr}\tilde{\mathcal{G}}_{rlab} = \big[-ih - V - 2\xi\rho V\big]_{sr}\,\tilde{\mathcal{G}}_{rlab}.
    \label{eq:DSL_MFs_quad}
\end{equation}
The terms $\pm i\xi\rho h$ cancel, and the $V$ terms cancel those of Eq.~\eqref{eq:DSL_MFs_vertex} exactly, as in Step 3. The total on leg $s$ is
\begin{equation}
    -i\big[h - i(\ell^{>,\rm MF} - \xi\ell^{<,\rm MF})\big]_{sx}\tilde{\mathcal{G}}_{xlab} = -ih^{\rm MF}_{o,sx}\,\tilde{\mathcal{G}}_{xlab}.
    \label{eq:DSL_MFs}
\end{equation}

\textit{Leg $l$.} Since $\hat d^\dagger_a\hat d^\dagger_b\hat d_s\hat d_l = \xi\,\hat d^\dagger_a\hat d^\dagger_b\hat d_l\hat d_s$, every partition of the equation for $C_{2,slab}$ in which the vertex replaces $\hat d_l$ is $\xi$ times the corresponding partition of the equation for $C_{2,lsab}$ in which it replaces $\hat d_l$ in the first annihilator slot. By Eq.~\eqref{eq:DSL_MFs} with $s\leftrightarrow l$, and $\tilde{\mathcal{G}}_{xsab} = \xi\tilde{\mathcal{G}}_{sxab}$,
\begin{equation*}
    \big[\partial_t\tilde{\mathcal{G}}_{slab}\big]_{l} = \xi\cdot\big(-ih^{\rm MF}_{o,lx}\tilde{\mathcal{G}}_{xsab}\big) = -ih^{\rm MF}_{o,lx}\,\tilde{\mathcal{G}}_{sxab}.
\end{equation*}

\textit{Leg $b$: the conjugate drift.} On a creation leg the roles of the two slots are exchanged. The vertex annihilator $\hat d_q$ is contracted with $\hat d^\dagger_b$, the vertex creator $\hat d^\dagger_m$ sits in $C_2$ in place of $\hat d^\dagger_b$, and $\hat d^\dagger_n$ and $\hat d_p$ form the loop. By Eq.~\eqref{eq:DSL_G2_MF}, after division by $2i\xi$,
\begin{equation*}
    \big[\partial_t\tilde{\mathcal{G}}_{slab}\big]_{{\rm MF},b} = 4\xi\sum_P\varpi_{P,mnqp}\,\big(\rho^{\rm an}_P\big)_{qb}\big(\rho^{\rm lp}_P\big)_{pn}\,\tilde{\mathcal{G}}_{slma}.
\end{equation*}
We bring $\tilde{\mathcal{G}}$ to the index order of the drift with $\tilde{\mathcal{G}}_{slma} = \xi\tilde{\mathcal{G}}_{slam}$, which removes the prefactor $\xi$, and use the loop matrices of leg $s$, now multiplying the contraction from the left: $\tilde{\mathcal{G}}_{slam}\,\varpi_{P,mnqp}(\rho^{\rm lp}_P)_{pn}\,(\rho^{\rm an}_P)_{qb}$. By the leg rule, the contraction with the creator $\hat d^\dagger_b$ of $\hat O$ is $\rho^<$ when the annihilating slot is forward (FF, BF) and $\rho^>$ when it is backward (BB, FB). This is the mirror image of leg $s$, where $\rho^>$ went with a forward creating slot.

The loss tensor appears in FF, BB and BF, with weights $-\tfrac12$, $-\tfrac12$, $+1$ and loop $\tfrac{\xi}{2}\ell^{>,\rm MF}$. Its contraction with $\hat d^\dagger_b$ is $\rho^<$ in FF and BF and $\rho^>$ in BB, so
\begin{equation*}
    4\cdot\tfrac{\xi}{2}\,\ell^{>,\rm MF}\big[-\tfrac12\rho^< - \tfrac12\rho^> + \rho^<\big] = -\xi\,\ell^{>,\rm MF}(\rho^> - \rho^<) = -\ell^{>,\rm MF}.
\end{equation*}
The weights again sum to zero, and the surviving difference $\rho^>-\rho^< = \xi\mathds{1}$ now comes from the BB placement, where the annihilating slot is backward. Its coefficient is $4\times\tfrac12\times\tfrac12 = 1$, as on leg $s$. The gain tensor appears in FF, FB and BB, with weights $-\tfrac12$, $+1$, $-\tfrac12$ and contractions $\rho^<$, $\rho^>$, $\rho^>$, so
\begin{equation*}
\begin{aligned}
    &4\Big[-\tfrac12\big(\tfrac12\ell^{<,\rm MF} - \tfrac{\xi}{2}V\big)\rho^< + \tfrac12\ell^{<,\rm MF}\rho^> - \tfrac12\big(\tfrac12\ell^{<,\rm MF} - \tfrac{\xi}{2}V\big)\rho^>\Big]\\
    &\qquad= \ell^{<,\rm MF}(\rho^> - \rho^<) + \xi V(\rho^< + \rho^>) = \xi\ell^{<,\rm MF} + V + 2\xi V\rho.
\end{aligned}
\end{equation*}
The vertex part of leg $b$ is therefore
\begin{equation*}
    \big[\partial_t\tilde{\mathcal{G}}_{slab}\big]_{{\rm MF},b} = \tilde{\mathcal{G}}_{slam}\big[-(\ell^{>,\rm MF} - \xi\ell^{<,\rm MF}) + V + 2\xi V\rho\big]_{mb}.
\end{equation*}
The dissipative part, $-(\ell^{>,\rm MF} - \xi\ell^{<,\rm MF})$, is the same as on leg $s$: on both legs, the loss and gain of the mean field damp the correlation in the same way. The two legs differ only in the side from which the matrix acts, and in the sign of the coherent part, which comes from the quadratic strings and is fixed below.
The quadratic partitions on leg $b$ pair $\hat d_r$ with $\hat d^\dagger_b$ and put $\hat d^\dagger_u$ in $C_2$. In $\hat d^\dagger_a\hat d^\dagger_b\hat d_l\hat d_s\hat d^\dagger_u\hat d_r$ the pair $(\hat d^\dagger_b,\hat d_r)$ has its creator to the left, and separating it from the block $\hat d^\dagger_a\hat d^\dagger_u\hat d_l\hat d_s$ takes seven transpositions. This gives $\xi\rho^<_{rb}C_{2,slau}$ in the first string and, by the sign rule, $\xi\rho^>_{rb}C_{2,slau}$ in the second. Hence
\begin{equation*}
    \xi\,\tilde{\mathcal{G}}_{slau}\big[(-ih-V)\rho^< + (ih-V)\rho^>\big]_{ub} = \tilde{\mathcal{G}}_{slau}\big[ih - V - 2\xi V\rho\big]_{ub}.
\end{equation*}
The coherent part enters with $+ih$, the opposite sign of leg $s$, because the commutator $i[h,\hat O]$ acts on a creator of $\hat O$ with the opposite sign to an annihilator. The $V$ terms cancel again. This is where $h_o^{\rm MF}$ turns into $h_o^{{\rm MF}\dagger}$: with $h_o^{{\rm MF}\dagger} = h + i(\ell^{>,\rm MF} - \xi\ell^{<,\rm MF})$, since $\ell^{\gtrless,\rm MF}$ are Hermitian, a coherent part $+ih$ together with an unchanged damping $-(\ell^{>,\rm MF} - \xi\ell^{<,\rm MF})$ is exactly $ih_o^{{\rm MF}\dagger}$. The total on leg $b$ is
\begin{equation}
    \tilde{\mathcal{G}}_{slax}\big[ih - (\ell^{>,\rm MF} - \xi\ell^{<,\rm MF})\big]_{xb} = i\,\tilde{\mathcal{G}}_{slax}\,h^{{\rm MF}\dagger}_{o,xb}.
    \label{eq:DSL_MFb}
\end{equation}
Leg $a$ follows from leg $b$ by $a\leftrightarrow b$, since $\hat d^\dagger_b\hat d^\dagger_a\hat d_l\hat d_s = \xi\hat d^\dagger_a\hat d^\dagger_b\hat d_l\hat d_s$ and $\tilde{\mathcal{G}}_{slbx} = \xi\tilde{\mathcal{G}}_{slxb}$. This gives $i\tilde{\mathcal{G}}_{slxb}h^{{\rm MF}\dagger}_{o,xa}$.

\textit{Result.} The mean-field and quadratic one-leg partitions give
\begin{equation}
    \big[\partial_t\tilde{\mathcal{G}}_{slab}\big]_{\rm MF} = -ih^{\rm MF}_{o,sx}\tilde{\mathcal{G}}_{xlab} - ih^{\rm MF}_{o,lx}\tilde{\mathcal{G}}_{sxab} + i\tilde{\mathcal{G}}_{slxb}h^{{\rm MF}\dagger}_{o,xa} + i\tilde{\mathcal{G}}_{slax}h^{{\rm MF}\dagger}_{o,xb},
    \label{eq:DSL_MF_final}
\end{equation}
the four drift terms of Eq.~\eqref{main-eq:TPPG2EOM} of the main text, with the mean-field dressed $h_o^{\rm MF} = h - i[\ell^{>,\rm MF} - \xi\ell^{<,\rm MF}]$. In Sec.~\ref{sec:TPPXG1G2} the first two terms come from the $L$ term, Eq.~\eqref{eq:SM_Lterm}, and the last two from the $\varepsilon^{-1},L$ portion, Eq.~\eqref{eq:SM_epsL}; the m$GW$ drifts arise in the same way, Eqs.~\eqref{eq:GWG1G2_Piterm} and \eqref{eq:GWG1G2_epsPiterm}, through the GKBA derivatives $\partial_tG^\gtrless(t,t') \approx -ih_o^{\rm MF}(t)G^\gtrless(t,t')$ and $\partial_tG^\gtrless(t'',t) \approx iG^\gtrless(t'',t)h_o^{{\rm MF}\dagger}(t)$ of the mean-field propagators. Here they arise without any reconstruction of two-time propagators. The vertex closed on itself is the equal-time limit of the mean-field self-energy $\Sigma^{\rm MF}$ of the main text (Sec.~\ref{main-sec:MF}), whose closure with $\rho$ gives the rates $\ell^{\gtrless,\rm MF}$ of Eq.~\eqref{main-eq:MFrates}. On each leg its four placements add up, through the leg rule, to exactly one factor $\ell^{>,\rm MF} - \xi\ell^{<,\rm MF}$. This damping enters with the same sign on annihilation and creation legs, while the coherent part $h$ changes sign; together they give the forward drift $-ih_o^{\rm MF}$ on the annihilation legs and the conjugate drift $ih_o^{{\rm MF}\dagger}$ on the creation legs.

The mean-field partitions therefore give the drift Eq.~\eqref{eq:DSL_MF_final}, which in the self-energy route of Sec.~\ref{sec:TPPXG1G2} is supplied by the GKBA.

\paragraph{Step 9. Particle--hole rung and the factor $(1+\xi \mathbb{P}_{ab})$.}
The particle--hole rung partitions are the only class with no counterpart in the particle--particle equation of Sec.~\ref{sec:TPPXG1G2}. In them, one creator and one annihilator of the vertex enter $\tilde{\mathcal{G}}$, while the other two are contracted with one annihilator and one creator of $\hat O$: the vertex scatters a particle and a hole of the correlated pair, as in the particle--hole chain of Sec.~\ref{sec:mGWcounting}. Two independent choices enter these partitions. The first is which vertex legs go into $\tilde{\mathcal{G}}$, and it produces the factor $2$ per interaction line of Sec.~\ref{sec:mGWcounting}. The second is which two external legs of $\hat O$ the vertex contracts. Two of the four attachments, $(s,b)$ and $(l,a)$, are those of the m$GW$ equation; the other two, $(s,a)$ and $(l,b)$, split the legs as $(s,a)\vert(l,b)$ and produce the term $\xi \mathbb{P}_{ab}$. We evaluate $(s,b)$ in full, then $(l,a)$, and then turn to $(s,a)$ and $(l,b)$.

\textit{The attachment $(s,b)$.} Here $\hat d^\dagger_m$ is contracted with $\hat d_s$ and $\hat d_q$ with $\hat d^\dagger_b$, while $\hat d^\dagger_n$ and $\hat d_p$ sit in $\tilde{\mathcal{G}}$ together with $\hat d_l$ and $\hat d^\dagger_a$. By Eqs.~\eqref{eq:DSL_G2_ph} and \eqref{eq:DSL_Gtilde_classes}, with $C_{2,plna} = 2i\xi\tilde{\mathcal{G}}_{plna}$ and $(-\tfrac{i\xi}{2})(2i\xi) = 1$,
\begin{equation}
    \big[\partial_t\tilde{\mathcal{G}}_{slab}\big]_{{\rm ph},(s,b)} = 4\xi\sum_P\varpi_{P,mnqp}\,\big(\rho^{\rm cr}_P\big)_{sm}\big(\rho^{\rm an}_P\big)_{qb}\,\tilde{\mathcal{G}}_{plna}.
    \label{eq:DSL_ph_start}
\end{equation}
In contrast to Step 7, neither slot of the vertex is blind: the creating slot carries the contraction with $\hat d_s$ and the annihilating slot the contraction with $\hat d^\dagger_b$. Nothing collapses, and each placement contributes its own pair of components. With the weights $\varpi_P$ of Step 7 and the table of Step 4, in the order FF, BB, FB, BF,
\begin{equation*}
\begin{aligned}
    \big[\partial_t\tilde{\mathcal{G}}_{slab}\big]_{{\rm ph},(s,b)} = -2i\xi\Big[&\mathcal{X}^F_{mnqp}(t_-)\rho^>_{sm}\rho^<_{qb} - \mathcal{X}^F_{mnqp}(t_+)\rho^<_{sm}\rho^>_{qb}\\
    &+ \mathcal{X}^B_{mnqp}(t_-)\rho^>_{sm}\rho^>_{qb} - \mathcal{X}^B_{mnqp}(t_+)\rho^<_{sm}\rho^<_{qb}\Big]\tilde{\mathcal{G}}_{plna}.
\end{aligned}
\end{equation*}
These four rows are, in the same order, the four rows of the particle--hole kernel of Sec.~\ref{sec:GWG1G2} in its first form, Eq.~\eqref{eq:GWG1G2_hW},
\begin{equation}
    \mathfrak{h}^W_{slab} = -i\xi\Big[\mathcal{X}^F_{ilak}(t_-)\rho^>_{si}\rho^<_{kb} - \mathcal{X}^F_{ilak}(t_+)\rho^<_{si}\rho^>_{kb} + \mathcal{X}^B_{ilak}(t_-)\rho^>_{si}\rho^>_{kb} - \mathcal{X}^B_{ilak}(t_+)\rho^<_{si}\rho^<_{kb}\Big].
    \label{eq:DSL_hWrows}
\end{equation}
In Sec.~\ref{sec:GWG1G2} these rows came from the endpoint rows of $\boldsymbol{\varepsilon}^{-1}$, Eq.~\eqref{eq:GWG1G2_endpointrows}; here they are simply the four branch placements of the vertex at the turning point. Renaming $(m,n,q,p)\to(i,c,k,d)$ and using $\mathcal{X}_{ickd} = \xi\mathcal{X}_{icdk}$, the bracket equals $\xi\cdot i\xi\,\mathfrak{h}^W_{scdb} = i\,\mathfrak{h}^W_{scdb}$, so that, with $\tilde{\mathcal{G}}_{dlca} = \xi\tilde{\mathcal{G}}_{dlac}$,
\begin{equation}
    \big[\partial_t\tilde{\mathcal{G}}_{slab}\big]_{{\rm ph},(s,b)} = 2\xi\,\mathfrak{h}^W_{scdb}\,\tilde{\mathcal{G}}_{dlca} = 2\,\mathfrak{h}^W_{scdb}\,\tilde{\mathcal{G}}_{dlac}.
    \label{eq:DSL_ph_sb}
\end{equation}

\textit{The attachment $(l,a)$.} Now $\hat d^\dagger_n$ is contracted with $\hat d_l$ and $\hat d_p$ with $\hat d^\dagger_a$, while $\hat d^\dagger_m$ and $\hat d_q$ sit in $\tilde{\mathcal{G}}$ with $\hat d_s$ and $\hat d^\dagger_b$. The same table gives
\begin{equation*}
\begin{aligned}
    \big[\partial_t\tilde{\mathcal{G}}_{slab}\big]_{{\rm ph},(l,a)} = -2i\xi\Big[&\mathcal{X}^F_{mnqp}(t_-)\rho^>_{ln}\rho^<_{pa} - \mathcal{X}^F_{mnqp}(t_+)\rho^<_{ln}\rho^>_{pa}\\
    &+ \mathcal{X}^B_{mnqp}(t_-)\rho^>_{ln}\rho^>_{pa} - \mathcal{X}^B_{mnqp}(t_+)\rho^<_{ln}\rho^<_{pa}\Big]\tilde{\mathcal{G}}_{qsmb}.
\end{aligned}
\end{equation*}
Renaming $(n,m,q,p)\to(i,d,c,k)$ and using $\mathcal{X}_{mnqp} = \xi\mathcal{X}_{idck}$, the bracket is again $i\,\mathfrak{h}^W_{ldca}$, and with $\tilde{\mathcal{G}}_{csdb} = \xi\tilde{\mathcal{G}}_{scdb}$ we find $2\,\tilde{\mathcal{G}}_{scdb}\,\mathfrak{h}^W_{ldca} = 2\,\tilde{\mathcal{G}}_{scdb}\,\mathfrak{h}^{W\dagger}_{dlac}$, with the pair-space adjoint $\mathfrak{h}^{W\dagger}_{dlac} \equiv \mathfrak{h}^{W*}_{acdl} = \mathfrak{h}^W_{ldca}$, Eq.~\eqref{eq:GWG1G2_hWconj}. The kernel now acts from the other side: its middle indices carry the external pair $(l,a)$, and its outer indices contract the second and third slots of $\tilde{\mathcal{G}}$. The attachments $(s,b)$ and $(l,a)$ together are
\begin{equation}
    \big[\partial_t\tilde{\mathcal{G}}_{slab}\big]_{{\rm ph},(s,b)+(l,a)} = 2\big[\mathfrak{h}^W_{scdb}\,\tilde{\mathcal{G}}_{dlac} + \tilde{\mathcal{G}}_{scdb}\,\mathfrak{h}^{W\dagger}_{dlac}\big],
    \label{eq:DSL_ph_direct}
\end{equation}
which are term by term the memory terms $2\mathfrak{h}^W_{scdb}\tilde{\mathcal{G}}^W_{dlac} + 2\tilde{\mathcal{G}}^W_{scdb}\mathfrak{h}^{W\dagger}_{dlac}$ of the m$GW$ equation Eq.~\eqref{eq:GWG1G2_total}.

\textit{The factor 2.} In each attachment, the four choices of which vertex creator ($\hat d^\dagger_m$ or $\hat d^\dagger_n$) and which vertex annihilator ($\hat d_q$ or $\hat d_p$) enter $\tilde{\mathcal{G}}$ give equal contributions, since each exchange changes the sign of the partition by $\xi$ and is compensated by the transposition (anti)symmetry of $\mathcal{X}$. These four choices are precisely the re-pairings of a single interaction line, and four of them times the $\tfrac12$ of the action give the factor $2$. This is the per-line factor of Sec.~\ref{sec:mGWcounting}, $W^{1\rm st} = 2\mathcal{X}$, and the reason the kernel appears as $2\mathfrak{h}^W$ both here and in the m$GW$ equation.

\textit{The $\xi\mathbb{P}_{ab}$ term.} The attachments $(s,a)$ and $(l,b)$ contract the vertex with the other creator of $\hat O$. Since $\hat d^\dagger_b\hat d^\dagger_a\hat d_l\hat d_s = \xi\,\hat d^\dagger_a\hat d^\dagger_b\hat d_l\hat d_s$, every partition in which the vertex annihilator is contracted with $\hat d^\dagger_a$ is $\xi$ times the corresponding partition with $a$ and $b$ exchanged. (In the Step 4 forms this is visible directly: exchanging $a\leftrightarrow b$ in the $(s,b)$ line of Eq.~\eqref{eq:DSL_G2_ph} and multiplying by $\xi$ gives the $(s,a)$ line.) Hence
\begin{equation}
    \big[\partial_t\tilde{\mathcal{G}}_{slab}\big]_{{\rm ph},(s,a)+(l,b)} = \xi \mathbb{P}_{ab}\Big(2\big[\mathfrak{h}^W_{scdb}\,\tilde{\mathcal{G}}_{dlac} + \tilde{\mathcal{G}}_{scdb}\,\mathfrak{h}^{W\dagger}_{dlac}\big]\Big) = 2\xi\big[\mathfrak{h}^W_{scda}\,\tilde{\mathcal{G}}_{dlbc} + \tilde{\mathcal{G}}_{scda}\,\mathfrak{h}^{W\dagger}_{dlbc}\big],
    \label{eq:DSL_ph_crossed}
\end{equation}
where $\mathbb{P}_{ab}$ exchanges the labels $a$ and $b$.

\textit{Rungs as gluing.} Figure~\ref{fig:DSLrungs} draws the memory terms as gluing operations on the correlator. $\tilde{\mathcal{G}}$ has no zeroth-order term: its first term is the source, a single vertex (panel a). Each memory term glues one further vertex onto two legs of the current correlator, at a later time than every vertex already present, so the gluing order is the time order of the vertices. $\mathfrak{h}\tilde{\mathcal{G}}$ glues at the outgoing end, $\tilde{\mathcal{G}}\mathfrak{h}$ at the incoming end, and a particle--hole rung takes one leg from each end (panel b). The new vertex carries two of the four external legs and is connected to the rest of the diagram only through the two legs it was glued onto. The new correlator is therefore two-line reducible in exactly one split of its legs, fixed by the outermost rung: $(s,l)\vert(a,b)$ for the pp rung, $(s,b)\vert(l,a)$ for the unit part and $(s,a)\vert(l,b)$ for the $\xi\mathbb{P}_{ab}$ part of the particle--hole rung. Writing $\tilde{\mathcal{G}}$ as four propagator legs around an amputated vertex, these splits are the three parquet channels of that vertex~\cite{Bickers1989,Rohringer2018}. We checked by enumerating all labeled attachments for one and two rungs that every glued diagram is reducible in the channel of its outermost rung and in no other. This is a property of the open correlator: after the closure in the history integral, the unit and the $\xi\mathbb{P}_{ab}$ part give the same contribution when they are the outermost rung (below). The attachments $(s,a)$ and $(l,b)$ are the $\xi \mathbb{P}_{ab}$ image of $(s,b)$ and $(l,a)$, Eq.~\eqref{eq:DSL_ph_crossed}; on a correlator with the exchange (anti)symmetry $\tilde{\mathcal{G}}_{slab} = \xi\tilde{\mathcal{G}}_{slba}$, which the DSL correlator has, they are the gluing onto $(s,a)$ and $(l,b)$ drawn in panel (b).

m$GW$ contains only the unit part of the particle--hole rung. The correlator is closed in the history integral, Eq.~\eqref{eq:DSL_IcG}, by the vertex $\mathcal{X}_{ablj}$, not by $G_{lj}$. Since $\mathcal{X}_{ablj} = \xi\mathcal{X}_{balj}$, the $\xi\mathbb{P}_{ab}$ part acting as the last rung before this closure gives $\mathcal{X}_{ablj}\,\xi \mathbb{P}_{ab}[\,\cdot\,]_{slab} = \xi^2\mathcal{X}_{ablj}[\,\cdot\,]_{slab}$, exactly what the unit part gives. m$GW$ obtains this factor $2$ from its doubled source instead. At third order the source is followed by a single rung, which is therefore the last one: the unit and the $\xi\mathbb{P}_{ab}$ part each give one half of every one of the 8 third-order chain diagrams, and together they reproduce the third-order m$GW$ history integral; we verified this numerically for both statistics, with loss, gain, and both. At fourth order the source is followed by two rungs. We fitted the history integral of every sequence of two rungs to the 82 fourth-order skeleton diagrams, each resolved into the six orderings of its internal times (Sec.~\ref{main-sec:DSLrelation} of the main text), for both statistics and with loss, gain, and both. The unit and the $\xi\mathbb{P}_{ab}$ part give the same contribution whenever the particle--hole rung is the last rung or is followed by an $\mathfrak{h}^{pp}$ rung; they differ only when it is followed by another particle--hole rung. Two $\mathfrak{h}^{pp}$ rungs give the 2 particle--particle ladder diagrams in every time ordering. The two sequences that start with the unit part and continue with either part of the particle--hole rung give together the 16 chain diagrams in every time ordering. The two sequences that start with the $\xi\mathbb{P}_{ab}$ part and continue with either part give together 2 of the 6 time orderings of each of 32 of the remaining 64 diagrams, which no other sequence contains. The four sequences that combine an $\mathfrak{h}^{pp}$ rung with either part of the particle--hole rung give together 2 of the 6 time orderings of each of the other 32. This is the fourth-order content of the DSL in Table~\ref{main-tab:DSL} of the main text. The equation needs both parts of the particle--hole rung: only their sum keeps the exchange (anti)symmetry $\tilde{\mathcal{G}}_{slab} = \xi\tilde{\mathcal{G}}_{slba}$. None of the diagrams generated in this way closes onto a self-energy insertion: up to two rungs, every closure by $\mathcal{X}_{ablj}$ is a skeleton diagram.

\textit{Result.} Adding Eqs.~\eqref{eq:DSL_ph_direct} and \eqref{eq:DSL_ph_crossed},
\begin{equation}
    \big[\partial_t\tilde{\mathcal{G}}_{slab}\big]_{\rm ph} = 2(1+\xi \mathbb{P}_{ab})\big[\mathfrak{h}^W_{scdb}\,\tilde{\mathcal{G}}_{dlac} + \tilde{\mathcal{G}}_{scdb}\,\mathfrak{h}^{W\dagger}_{dlac}\big],
    \label{eq:DSL_ph_final}
\end{equation}
with $\mathfrak{h}^W$ of Eq.~\eqref{eq:DSL_hWrows}. The factor $2$ is the re-pairing of the rung line (Sec.~\ref{sec:mGWcounting}), and the factor $(1+\xi \mathbb{P}_{ab})$ is the attachment to either creation leg of the correlator, the attachments $(s,a)$ and $(l,b)$ being the $\xi \mathbb{P}_{ab}$ term. Using $\rho^> - \rho^< = \xi\delta$, $\mathfrak{h}^W$ can be brought into its $\delta$ form (third line of Eq.~\eqref{eq:GWG1G2_hW}), which puts the vertex directly on an external leg, as the commutator route of Eq.~\eqref{eq:DSL_adjoint} would produce. An equivalent form without $\mathfrak{h}^W$ is given in Step 10, Eq.~\eqref{eq:DSL_Yform}.

\paragraph{Step 10. Assembly.}
We now collect the four kinds of terms evaluated in Steps 6--9 into the DSL equation, read off its structure, and record its properties.

Adding the drift, Eq.~\eqref{eq:DSL_MF_final}, the source, Eq.~\eqref{eq:DSL_S_final}, the particle--particle rung, Eqs.~\eqref{eq:DSL_pp2} and \eqref{eq:DSL_pp1}, and the particle--hole rung, Eq.~\eqref{eq:DSL_ph_final}, gives
\begin{equation}
\begin{aligned}
    \partial_t\tilde{\mathcal{G}}_{slab}\big|_{\rm DSL} ={}& -ih^{\rm MF}_{o,sx}\tilde{\mathcal{G}}_{xlab} - ih^{\rm MF}_{o,lx}\tilde{\mathcal{G}}_{sxab} + i\tilde{\mathcal{G}}_{slxb}h^{{\rm MF}\dagger}_{o,xa} + i\tilde{\mathcal{G}}_{slax}h^{{\rm MF}\dagger}_{o,xb}\\
    &+ i\mathfrak{L}_{slki}\vee_{kicd}\mathfrak{L}^{<}_{cdab} + i\mathfrak{L}^<_{slki}\vee_{kicd}\mathfrak{L}_{cdab} - i\mathfrak{L}_{slki}\wedge_{kicd}\mathfrak{L}^{>}_{cdab} - i\mathfrak{L}^>_{slki}\wedge_{kicd}\mathfrak{L}_{cdab}\\
    &+ \mathfrak{h}^{pp}_{slef}\tilde{\mathcal{G}}_{efab} + \tilde{\mathcal{G}}_{slef}\mathfrak{h}^{pp\dagger}_{efab}\\
    &+ 2(1+\xi \mathbb{P}_{ab})\big[\mathfrak{h}^W_{scdb}\,\tilde{\mathcal{G}}_{dlac} + \tilde{\mathcal{G}}_{scdb}\,\mathfrak{h}^{W\dagger}_{dlac}\big],
\end{aligned}
\label{eq:DSL_final}
\end{equation}
with $h_o^{\rm MF} = h - i[\ell^{>,\rm MF} - \xi\ell^{<,\rm MF}]$, $\mathfrak{L}^\gtrless_{slab} = \rho^\gtrless_{sb}\rho^\gtrless_{la}$, $\mathfrak{L} = \mathfrak{L}^> - \mathfrak{L}^<$, $\mathfrak{h}^{pp}_{slab} = \mathfrak{L}_{slki}[\wedge-\vee]_{kiab}$ and the pair-space adjoint $A^\dagger_{slab} \equiv A^*_{absl}$ of the main text, $\mathfrak{h}^W$ of Eq.~\eqref{eq:DSL_hWrows} (equivalently Eq.~\eqref{eq:GWG1G2_hW}), and $\mathbb{P}_{ab}$ the exchange of the labels $a$ and $b$. The first three lines are, term by term, the right-hand side of Eq.~\eqref{main-eq:TPPG2EOM} of the main text, the TPPX equation. The DSL equation is therefore
\begin{equation}
    \partial_t\tilde{\mathcal{G}}_{slab}\big|_{\rm DSL} = \partial_t\tilde{\mathcal{G}}_{slab}\big|_{\rm TPPX} + 2(1+\xi \mathbb{P}_{ab})\big[\mathfrak{h}^W_{scdb}\,\tilde{\mathcal{G}}_{dlac} + \tilde{\mathcal{G}}_{scdb}\,\mathfrak{h}^{W\dagger}_{dlac}\big],
    \label{eq:DSL_final_short}
\end{equation}
and it is propagated together with the $\rho$ equation Eq.~\eqref{eq:DSL_rho_total}, in which $C_2 = 2i\xi\tilde{\mathcal{G}}$. With this substitution the cumulant term of Eq.~\eqref{eq:DSL_rho_total} is $-\xi[I + I^{\dagger}]$ with $I_{sj} = 2[\mathcal{X}^F+\bar{\mathcal{X}}^B]_{ablj}\tilde{\mathcal{G}}_{slab}$, Eq.~\eqref{eq:DSL_IcG}. The $\rho$ equation is therefore exactly Eq.~\eqref{main-eq:KBErho} of the main text, unchanged by the closure.

It is sometimes convenient to write the particle--hole term without $\mathfrak{h}^W$, as
\begin{equation}
\begin{aligned}
    2(1+\xi \mathbb{P}_{ab})\big[\mathfrak{h}^W_{scdb}\,\tilde{\mathcal{G}}_{dlac} + \tilde{\mathcal{G}}_{scdb}\,\mathfrak{h}^{W\dagger}_{dlac}\big] &= \mathcal{Y}_{slab} - \mathcal{Y}^\dagger_{slab},\\
    \mathcal{Y}_{slab} & = -2\xi\,(1+\xi \mathbb{P}_{sl})(1+\xi \mathbb{P}_{ab})\big[\vee_{qpma}\rho^<_{sq}\tilde{\mathcal{G}}_{lmpb} - \wedge_{msqp}\rho^>_{qa}\tilde{\mathcal{G}}_{plbm}\big],
\end{aligned}
    \label{eq:DSL_Yform}
\end{equation}
with $\mathbb{P}_{sl}$ the exchange of $s$ and $l$, and $\mathcal{Y}^\dagger_{slab} \equiv \mathcal{Y}^*_{absl}$ the pair-space adjoint. In this form the loss term describes the vertex removing a pair in which one member is exchanged with a third particle, tied to it only by the one-body coherence $\rho^<_{sq}$; the gain term is its mirror image with $\rho^>$.

To derive Eq.~\eqref{eq:DSL_Yform}, we insert the $\delta$ form of the kernel, the third line of Eq.~\eqref{eq:GWG1G2_hW},
\begin{equation*}
    \mathfrak{h}^W_{slab} = \wedge_{ilak}\big[\rho^>_{si}\delta_{kb} + \delta_{si}\rho^>_{kb}\big] - \vee_{ilak}\big[\rho^<_{si}\delta_{kb} + \delta_{si}\rho^<_{kb}\big],
\end{equation*}
into the bracket $B_{slab} = \mathfrak{h}^W_{scdb}\tilde{\mathcal{G}}_{dlac} + \tilde{\mathcal{G}}_{scdb}\mathfrak{h}^{W\dagger}_{dlac}$, with $\mathfrak{h}^{W\dagger}_{dlac} = \mathfrak{h}^W_{ldca}$. Its loss part has four terms, two from each kernel:
\begin{equation*}
    B^{\vee}_{slab} = \underbrace{-\vee_{icdb}\,\rho^<_{si}\,\tilde{\mathcal{G}}_{dlac}}_{t_1} \;\underbrace{-\,\vee_{scdq}\,\rho^<_{qb}\,\tilde{\mathcal{G}}_{dlac}}_{t_2} \;\underbrace{-\,\vee_{idca}\,\rho^<_{li}\,\tilde{\mathcal{G}}_{scdb}}_{t_3} \;\underbrace{-\,\vee_{ldcq}\,\rho^<_{qa}\,\tilde{\mathcal{G}}_{scdb}}_{t_4}.
\end{equation*}
In $t_1$ and $t_3$ the density matrix sits on an annihilation leg ($s$ or $l$); in $t_2$ and $t_4$ on a creation leg ($b$ or $a$). The terms come in pairs related by the double exchange $\mathbb{P}_{sl}\mathbb{P}_{ab}$. Applying it to $t_1$ gives $-\vee_{icda}\rho^<_{li}\tilde{\mathcal{G}}_{dsbc}$; after relabeling $c\leftrightarrow d$ and with the double transposition $\tilde{\mathcal{G}}_{csbd} = \tilde{\mathcal{G}}_{scdb}$ this is $t_3$. In the same way $t_2 = \mathbb{P}_{sl}\mathbb{P}_{ab}\,t_4$. Since $\mathbb{P}_{sl}$ and $\mathbb{P}_{ab}$ commute and $(1+\xi \mathbb{P}_{ab})(1+\mathbb{P}_{sl}\mathbb{P}_{ab}) = (1+\xi \mathbb{P}_{sl})(1+\xi \mathbb{P}_{ab})$,
\begin{equation*}
    2(1+\xi \mathbb{P}_{ab})B^{\vee} = (1+\xi \mathbb{P}_{sl})(1+\xi \mathbb{P}_{ab})\big[2t_1 + 2t_4\big].
\end{equation*}
Next we bring $2t_1$ and $2t_4$ into the form of $\mathcal{Y}$. Renaming $(i,d,c)\to(q,m,p)$ in $t_1$ and using $\tilde{\mathcal{G}}_{mlap} = \tilde{\mathcal{G}}_{lmpa}$,
\begin{equation*}
    2t_1 = -2\,\vee_{qpmb}\,\rho^<_{sq}\,\tilde{\mathcal{G}}_{lmpa} = \xi \mathbb{P}_{ab}\big[-2\xi\,\vee_{qpma}\,\rho^<_{sq}\,\tilde{\mathcal{G}}_{lmpb}\big] \equiv \xi \mathbb{P}_{ab}\,Y^\vee_{slab}.
\end{equation*}
Renaming $(d,c)\to(m,p)$ in $t_4$ and using $\tilde{\mathcal{G}}_{smpb} = \tilde{\mathcal{G}}_{msbp}$,
\begin{equation*}
    2t_4 = -2\,\vee_{lmpq}\,\rho^<_{qa}\,\tilde{\mathcal{G}}_{psbm} = \xi \mathbb{P}_{sl}\big[-2\xi\,\vee_{smpq}\,\rho^<_{qa}\,\tilde{\mathcal{G}}_{plbm}\big] \equiv \xi \mathbb{P}_{sl}\,X^\vee_{slab}.
\end{equation*}
Since $(1+\xi \mathbb{P}_{ab})\,\xi \mathbb{P}_{ab} = 1+\xi \mathbb{P}_{ab}$ and likewise for $\mathbb{P}_{sl}$, the loss part is
\begin{equation*}
    2(1+\xi \mathbb{P}_{ab})B^{\vee} = (1+\xi \mathbb{P}_{sl})(1+\xi \mathbb{P}_{ab})\big[Y^\vee_{slab} + X^\vee_{slab}\big].
\end{equation*}
The first term is the loss part of $\mathcal{Y}_{slab}$. The second is the loss part of $-\mathcal{Y}^\dagger_{slab}$: with $\vee^*_{qpms} = \vee_{smpq}$, $\rho^{<*}_{aq} = \rho^<_{qa}$ and $\tilde{\mathcal{G}}^*_{bmpl} = -\tilde{\mathcal{G}}_{plbm}$, the conjugate of $Y^\vee_{absl} = -2\xi\vee_{qpms}\rho^<_{aq}\tilde{\mathcal{G}}_{bmpl}$ is $-X^\vee_{slab}$, and the symmetrizers $(1+\xi \mathbb{P}_{sl})(1+\xi \mathbb{P}_{ab})$ are invariant under $(s,l)\leftrightarrow(a,b)$. The gain part follows from the same steps with $-\vee\to\wedge$ and $\rho^<\to\rho^>$, but now the two roles are exchanged: $2t_4$ gives the gain part of $\mathcal{Y}_{slab}$, $2\xi\,\wedge_{msqp}\rho^>_{qa}\tilde{\mathcal{G}}_{plbm}$ (with $\wedge_{smpq} = \wedge_{msqp}$), and $2t_1$ gives that of $-\mathcal{Y}^\dagger_{slab}$. Adding loss and gain gives Eq.~\eqref{eq:DSL_Yform}.

\textit{Structure.} Combining Eq.~\eqref{eq:DSL_final_short} with the split of the particle--hole rung in Step 9, the DSL equation reads
\begin{equation}
\begin{aligned}
    \partial_t\tilde{\mathcal{G}}\big|_{\rm DSL} = {}&\underbrace{\partial_t\tilde{\mathcal{G}}\big|_{\rm TPPX}}_{\substack{\text{drift (Step 8), source once (Step 6),}\\ \text{particle--particle rung (Step 7)}}}
    + \underbrace{2\big[\mathfrak{h}^W\tilde{\mathcal{G}} + \tilde{\mathcal{G}}\mathfrak{h}^{W\dagger}\big]}_{\substack{\text{unit part of the particle--hole rung (m$GW$),}\\ \text{Fig.~\ref{fig:DSLrungs}(b)}}}\\
    &+ \underbrace{2\xi \mathbb{P}_{ab}\big[\mathfrak{h}^W\tilde{\mathcal{G}} + \tilde{\mathcal{G}}\mathfrak{h}^{W\dagger}\big]}_{\substack{\text{$\xi\mathbb{P}_{ab}$ part of the particle--hole rung,}\\ \text{Fig.~\ref{fig:DSLrungs}(b)}}}.
\end{aligned}
    \label{eq:DSL_decomp}
\end{equation}
In words: TPPX is the DSL without the particle--hole rungs. The unit part of the particle--hole rung is the memory term of the m$GW$ equation Eq.~\eqref{eq:GWG1G2_total}, acting on the same correlator. The $\xi\mathbb{P}_{ab}$ part is a term of neither self-energy scheme. In the history integral it gives what the unit part gives whenever it is the last rung or is followed by an $\mathfrak{h}^{pp}$ rung; followed by another particle--hole rung, it gives, at fourth order, 2 of the 6 time orderings of each of 32 diagrams that no sequence without it contains (Step 9).

Every numerical factor in Eq.~\eqref{eq:DSL_final} is a count of contraction patterns. The source carries $4\times\tfrac12\times\tfrac12 = 1$ (four leg choices, the $\tfrac12$ of the action, the $\tfrac12$ of $1/(2i\xi)$), so it is counted once; its factor 2 in the m$GW$ equation is the double counting of Sec.~\ref{sec:mGWsymm}, removed there by a counterterm. The particle--particle rung carries $2\times\tfrac12 = 1$, and the particle--hole rung $4\times\tfrac12 = 2$ per attachment, the per-line factor of Sec.~\ref{sec:mGWcounting}; in both, the $\tfrac12$ of $1/(2i\xi)$ is cancelled by the $2$ of $C_2 = 2i\xi\tilde{\mathcal{G}}$, which is also the origin of the 2 in $I$.

\textit{(Anti)symmetries and conjugation.} The closure preserves the (anti)symmetries and the conjugation relation $\tilde{\mathcal{G}}_{slab} = \xi\tilde{\mathcal{G}}_{lsab} = \xi\tilde{\mathcal{G}}_{slba} = -\tilde{\mathcal{G}}^*_{absl}$ of the correlator. For the first three lines of Eq.~\eqref{eq:DSL_final} this holds because they form the TPPX equation, whose right-hand side has these relations (Sec.~\ref{sec:TPPXG1G2}). For the particle--hole term, write $B_{slab} = \mathfrak{h}^W_{scdb}\tilde{\mathcal{G}}_{dlac} + \tilde{\mathcal{G}}_{scdb}\mathfrak{h}^{W\dagger}_{dlac}$ for the bracket. First, $2(1+\xi \mathbb{P}_{ab})B$ is $\xi$-symmetric in $(a,b)$ by construction, since $\mathbb{P}_{ab}(1+\xi \mathbb{P}_{ab}) = \xi(1+\xi \mathbb{P}_{ab})$. Second, the bracket has the double-swap symmetry $B_{lsba} = B_{slab}$: exchanging $(s,a)\leftrightarrow(l,b)$ maps the first term of $B$ onto the second after relabeling $c\leftrightarrow d$ and using $\tilde{\mathcal{G}}_{csbd} = \tilde{\mathcal{G}}_{scdb}$ and $\mathfrak{h}^W_{ldca} = \mathfrak{h}^{W\dagger}_{dlac}$, and vice versa. Hence $\mathbb{P}_{sl}B = \mathbb{P}_{ab}B$ and $\mathbb{P}_{sl}(1+\xi \mathbb{P}_{ab})B = \xi(1+\xi \mathbb{P}_{ab})B$, the (anti)symmetry in $(s,l)$. Third, with the conjugation rule $\mathfrak{h}^{W*}_{slab} = \mathfrak{h}^W_{bals}$, Eq.~\eqref{eq:GWG1G2_hWconj}, and $\tilde{\mathcal{G}}^*_{slab} = -\tilde{\mathcal{G}}_{absl}$, one finds $B^*_{absl} = -B_{slab}$; together with the double-swap symmetry the full term $T = 2(1+\xi \mathbb{P}_{ab})B$ obeys $T_{slab} = -T^*_{absl}$.

\textit{Statistics and exactness.} Every step holds for both statistics: the signs $\xi^{P_\pi}$, the relation $\rho^> = \rho^< + \xi\mathds{1}$, the dictionary $C_2 = 2i\xi\tilde{\mathcal{G}}$ and the transposition (anti)symmetries of $\mathcal{X}$ were kept general throughout. The only approximation, $C_3 = 0$, was made in Step 4. Hence the closed equation reproduces the exact $\partial_t\mathcal{G}$ at any instant at which $C_3 = 0$, for instance in a Gaussian state, but this does not make it exact at later times, since the exact dynamics generally builds up $C_3$. It is exact for all times only where $C_3 \equiv 0$ identically, i.e.\ for fermions on a single site with two spin-orbitals (Step 4). For bosons on a single mode the closure remains an approximation.

\textit{Summary.} We have derived the equation of motion of the two-particle correlator under the $C_3=0$ closure of the Lindblad hierarchy from the open-system Hamiltonian alone, as the boundary term of the contour at its turning point expanded in cumulants. Setting $C_3 = 0$ in Step 4 is the only approximation. The result, Eq.~\eqref{eq:DSL_decomp}, is the TPPX equation of Sec.~\ref{sec:TPPXG1G2}, plus the memory of the m$GW$ equation of Sec.~\ref{sec:GWG1G2}, plus the $\xi\mathbb{P}_{ab}$ part of the particle--hole rung, which is a term of neither self-energy scheme.

\section{DSL: RTDE Equations of Motion}
\label{sec:DSLRTDE}

The G1--G2 equations of Sec.~\ref{sec:FXC} propagate the time diagonal: the one-particle density matrix and the equal-time correlator. Spectral information, such as the steady-state spectral function of the main text, requires the retarded and lesser Green's functions $G^{R/<}(t,t')$ away from the time diagonal. In Secs.~\ref{sec:TPPXRTDE} and \ref{sec:GWRTDE} these were obtained from the RTDE. There, the history integral was written exactly in terms of a two-time object $\mathcal{F}^{pp}(t,t')$ or $\mathcal{F}^W(t,t')$, which the GKBA turned into an equation that is local in $t$ at fixed $t'$. In this section we apply the closure of Sec.~\ref{sec:FXC} one level up. By the quantum regression theorem~\cite{Lax1963,Guarnieri2014}, the dependence of two-time correlators on their later time is generated by the same Lindbladian as the dependence of one-time averages. The two-time functions therefore obey a hierarchy of the same structure as the equal-time one. The equation of motion of $G^{R/<}(t,t')$ involves a probed three-point function, whose equation involves a probed five-point function, and setting the connected part of the latter to zero closes the hierarchy. The result is again an equation local in $t$, obtained without any self-energy and without the GKBA.

We will show that the RTDE of the DSL is the particle--particle RTDE of Sec.~\ref{sec:TPPXRTDE}, Eq.~\eqref{eq:TPP_RTDE_FINALEOM}, plus the two memory terms of the m$GW$ RTDE of Sec.~\ref{sec:GWRTDE}, the kernel term $2\mathfrak{h}^W\tilde{\mathcal{F}}^W$ and the $\mathcal{G}^W$ term, acting on the same $\tilde{\mathcal{F}}$ and $\tilde{\mathcal{G}}$ together with their images under $a\leftrightarrow b$, the factor $(1+\xi \mathbb{P}_{ab})$. The section parallels Sec.~\ref{sec:FXC}. We first derive the exact equation of motion of $G^{R/<}$ from the Lindblad equation and match its connected part to the history integral of Sec.~\ref{sec:TPPXRTDE}, which fixes the exact two-time correlator $\mathcal{F}$, the counterpart of $C_2 = 2i\xi\mathcal{G}$. We then derive the equation of motion of $\mathcal{F}$ under the closure step by step.
The correlator $\mathcal{F}$ is defined in the index order of $\mathcal{F}^{pp}$ in Eq.~\eqref{eq:TPP_RTDE_FINALEOM}, Eq.~\eqref{eq:DSLR_FPhi}.

\subsection{Two-Time Hierarchy and the Exact $\mathcal{F}$}
\label{sec:DSLRhier}
We need the exact equation of motion of $G^{R/<}(t,t')$ in its first time argument, written in terms of objects whose closure can be stated precisely. In the self-energy route, Sec.~\ref{sec:TPPXRTDE}, this equation is $\partial_tG^{R/<} = -ih_o^{\rm MF}G^{R/<} - iI$ with the history integral $I$. Here we derive it from the Lindblad equation, as Eq.~\eqref{eq:DSL_rhoexact} was derived for $\rho$. The comparison identifies the exact two-time correlator.

\textit{The retarded functions.} The retarded Green's function of the main text is
\begin{equation}
    G^R_{sj}(t,t') = \theta(t-t')\big[G^>_{sj}(t,t') - G^<_{sj}(t,t')\big] = -i\theta(t-t')\big\langle\big[\hat d_{s}(t),\hat d^\dagger_{j}(t')\big]_{-\xi}\big\rangle,
    \label{eq:DSLR_GR}
\end{equation}
with $[\hat A,\hat B]_{-\xi} = \hat A\hat B - \xi\hat B\hat A$ (the anticommutator for fermions, the commutator for bosons). This follows from $G^>_{sj}(t,t') = -i\langle\hat d_{s}(t)\hat d^\dagger_{j}(t')\rangle$ and $G^<_{sj}(t,t') = -i\xi\langle\hat d^\dagger_{j}(t')\hat d_{s}(t)\rangle$. In an open system the two-time averages are given by the quantum regression theorem~\cite{Lax1963,Guarnieri2014}; for the Lindblad dynamics these coincide with the two-time functions of the contour open-system Hamiltonian, Eq.~\eqref{main-eq:OSH_total} of the main text~\cite{Stefanucci2024}. For $t > t'$, define the operator $\hat\chi_{j}(t,t')$ as the solution of the Lindblad equation, Eq.~\eqref{main-eq:LIND} of the main text, in the variable $t$,
\begin{equation}
    \partial_t\hat\chi_{j}(t,t') = -i\big[\hat H,\hat\chi_{j}\big] + 2\hat L_\gamma\hat\chi_{j}\hat L^\dagger_\gamma - \hat L^\dagger_\gamma\hat L_\gamma\hat\chi_{j} - \hat\chi_{j}\hat L^\dagger_\gamma\hat L_\gamma,
    \qquad
    \hat\chi_{j}(t',t') = \hat d^\dagger_{j}\hat\rho(t') - \xi\,\hat\rho(t')\hat d^\dagger_{j},
    \label{eq:DSLR_chi}
\end{equation}
and the probed average of an operator $\hat Y$,
\begin{equation}
    \Phi_{j}[\hat Y](t,t') \equiv \mathrm{Tr}\big[\hat Y\hat\chi_{j}(t,t')\big] = \big\langle\big[\hat Y(t),\hat d^\dagger_{j}(t')\big]_{-\xi}\big\rangle,\qquad t>t'.
    \label{eq:DSLR_Phi}
\end{equation}
The pair jump operators are even in the field operators, so the recycling term $2\hat L\hat\chi_{j}\hat L^\dagger$ acts on the odd operator $\hat\chi_{j}$ without an extra sign. The one-body jump operators are omitted, as in Sec.~\ref{sec:DSLhier}; they only contribute their rates to $h_o$. With these definitions,
\begin{equation*}
    G^R_{sj}(t,t') = -i\,\Phi_{j}[\hat d_{s}](t,t').
\end{equation*}
The probe index $j$ and the earlier time $t'$ are spectators in everything that follows, and we mostly suppress them. At $t = t'$, $\Phi_{j}[\hat d_{s}] = \langle[\hat d_{s},\hat d^\dagger_{j}]_{-\xi}\rangle = \delta_{sj}$, so $G^R_{sj}(t'^+,t') = -i\delta_{sj}$. For the lesser function we instead start Eq.~\eqref{eq:DSLR_chi} from $\hat\chi_{j}(t',t') = \xi\hat\rho(t')\hat d^\dagger_{j}$, so that $\Phi_{j}[\hat Y](t,t') = \xi\langle\hat d^\dagger_{j}(t')\hat Y(t)\rangle$ and $G^<_{sj}(t,t') = -i\Phi_{j}[\hat d_{s}](t,t')$, with $G^<_{sj}(t',t') = -i\xi\rho_{sj}(t')$. Every step below uses only the $t$ dependence of $\hat\chi_{j}$, generated by Eq.~\eqref{eq:DSLR_chi}, and not its initial value, except where the initial values are evaluated explicitly; all relations therefore hold for both definitions. We write them for the retarded function; for the lesser function $G^R$ is replaced by $G^<$.

\textit{The equation of motion.} Differentiating Eq.~\eqref{eq:DSLR_Phi} with Eq.~\eqref{eq:DSLR_chi}, and moving the operators around $\hat Y$ by the cyclicity of the trace, gives
\begin{equation}
    \partial_t\Phi_{j}[\hat Y] = \Phi_{j}\Big[i[\hat H,\hat Y] + \hat L^\dagger_\gamma[\hat Y,\hat L_\gamma] + [\hat L^\dagger_\gamma,\hat Y]\hat L_\gamma\Big].
    \label{eq:DSLR_adjoint}
\end{equation}
This is Eq.~\eqref{eq:DSL_adjoint} with the average $\langle\cdots\rangle$ replaced by the probed average $\Phi_{j}[\cdots]$. The adjoint Lindbladian acts on $\hat Y$ alone, and the probe is carried by $\hat\chi_{j}$. We take $\hat Y = \hat d_{s}$. The one-body part gives
\begin{equation*}
    i\big[h_{mn}\hat d^\dagger_m\hat d_n,\hat d_{s}\big] = -ih_{sn}\hat d_n.
\end{equation*}

\textit{Two-body loss}, $\hat L = a_{mn}\hat d_m\hat d_n$ with $a_{mn} = \xi a_{nm}$. The annihilator $\hat d_{s}$ commutes with the pair $\hat d_m\hat d_n$ (two exchanges, $\xi^2 = 1$), so $[\hat d_{s},\hat L] = 0$, and only the last term of Eq.~\eqref{eq:DSLR_adjoint} contributes. With $\hat L^\dagger = a^*_{pq}\hat d^\dagger_q\hat d^\dagger_p$, moving $\hat d_{s}$ through the two creators gives
\begin{equation*}
    \hat d_{s}\hat d^\dagger_q\hat d^\dagger_p = \delta_{sq}\hat d^\dagger_p + \xi\delta_{sp}\hat d^\dagger_q + \hat d^\dagger_q\hat d^\dagger_p\hat d_{s},
    \qquad\text{so}\qquad
    [\hat L^\dagger,\hat d_{s}] = -a^*_{ps}\hat d^\dagger_p - \xi a^*_{sq}\hat d^\dagger_q = -2a^*_{ps}\hat d^\dagger_p,
\end{equation*}
where the two terms are equal by $a_{sq} = \xi a_{qs}$. With $\vee_{iklj} = 2a^*_{ki}a_{lj}$ and the relabeling $(p,m,n)\to(l,k,i)$,
\begin{equation}
    \partial_t\Phi_{j}[\hat d_{s}]\big|_\vee = -2a^*_{ps}a_{mn}\,\Phi_{j}[\hat d^\dagger_p\hat d_m\hat d_n] = -\vee_{slki}\,\Phi_{j}[\hat d^\dagger_{l}\hat d_{k}\hat d_{i}].
    \label{eq:DSLR_loss}
\end{equation}

\textit{Two-body gain}, $\hat L = b^*_{nm}\hat d^\dagger_m\hat d^\dagger_n$ with $b_{nm} = \xi b_{mn}$. Now $[\hat L^\dagger,\hat d_{s}] = 0$ for $\hat L^\dagger = b_{pq}\hat d_p\hat d_q$, and
\begin{equation*}
    [\hat d_{s},\hat d^\dagger_m\hat d^\dagger_n] = \delta_{sm}\hat d^\dagger_n + \xi\delta_{sn}\hat d^\dagger_m,
    \qquad\text{so}\qquad
    [\hat d_{s},\hat L] = b^*_{ns}\hat d^\dagger_n + \xi b^*_{sm}\hat d^\dagger_m = 2b^*_{ns}\hat d^\dagger_n.
\end{equation*}
The product $\hat L^\dagger[\hat d_{s},\hat L] = 2b_{pq}b^*_{ns}\hat d_p\hat d_q\hat d^\dagger_n$ must be normal ordered:
\begin{equation*}
    \hat d_p\hat d_q\hat d^\dagger_n = \hat d^\dagger_n\hat d_p\hat d_q + \delta_{qn}\hat d_p + \xi\delta_{pn}\hat d_q.
\end{equation*}
With $\wedge_{iklj} = 2b^*_{ki}b_{lj}$, i.e.\ $2b^*_{ns}b_{pq} = \wedge_{snpq}$, the two one-body terms are equal: $\xi\wedge_{snnq}\hat d_q = \wedge_{snqn}\hat d_q$. Together they give $2\wedge_{snpn}\hat d_p = V_{sp}\hat d_p$, with the one-body shift $V_{mn} = 2\wedge_{mjnj}$ of the main text. Therefore
\begin{equation}
    \partial_t\Phi_{j}[\hat d_{s}]\big|_\wedge = \wedge_{slki}\,\Phi_{j}[\hat d^\dagger_{l}\hat d_{k}\hat d_{i}] + V_{sp}\,\Phi_{j}[\hat d_p].
    \label{eq:DSLR_gain}
\end{equation}
Collecting the one-body part and Eqs.~\eqref{eq:DSLR_loss} and \eqref{eq:DSLR_gain},
\begin{equation}
    \partial_t\Phi_{j}[\hat d_{s}] = -ih_{sx}\Phi_{j}[\hat d_x] + V_{sx}\Phi_{j}[\hat d_x] + [\wedge-\vee]_{slki}\,\Phi_{j}[\hat d^\dagger_{l}\hat d_{k}\hat d_{i}].
    \label{eq:DSLR_exact1}
\end{equation}
This is exact. The retarded one-point function couples to the retarded three-point function, just as $\rho$ couples to the two-particle density matrix.

\textit{The connected three-point function.} As for $C_2$ in Eq.~\eqref{eq:DSL_cumdict}, we split the three-point function into a Hartree--Fock part and a connected remainder. The Hartree--Fock part contracts the creator with one of the two annihilators into the density matrix at time $t$, $\rho_{xl} = \langle\hat d^\dagger_{l}\hat d_x\rangle$, and leaves the other annihilator probed. The sign is that of bringing the contracted pair together, as in Eq.~\eqref{eq:DSL_cumdict}: for $\hat d^\dagger_{l}\hat d_b\hat d_a$, the pair $(\hat d^\dagger_{l},\hat d_b)$ is adjacent, while $\hat d_a$ must pass $\hat d_b$ (sign $\xi$). We define the connected three-point function $\Phi^c$ by
\begin{equation}
    \Phi_{j}[\hat d^\dagger_{l}\hat d_b\hat d_a] = \rho_{bl}\,\Phi_{j}[\hat d_a] + \xi\,\rho_{al}\,\Phi_{j}[\hat d_b] + \Phi^c_{ljab},
    \label{eq:DSLR_cum}
\end{equation}
Exchanging the two annihilators, $\hat d_b\hat d_a = \xi\hat d_a\hat d_b$, exchanges the two Hartree--Fock terms with the factor $\xi$. Hence
\begin{equation*}
    \Phi^c_{ljab} = \xi\,\Phi^c_{ljba}.
\end{equation*}
The index order of $\Phi^c$ follows the operator string (creator $l$, probe $j$, then the annihilators $a,b$ in reverse string order); the correlator $\mathcal{F}$ defined from it below lists the annihilator pair first and the probe last, $\mathcal{F}_{ablj}$, the index order of $\mathcal{F}^{pp}_{ablj}$ in Sec.~\ref{sec:TPPXRTDE}.
At equal times the connected part vanishes. Moving $\hat d^\dagger_{j}$ through $\hat d^\dagger_{l}\hat d_b\hat d_a$ gives $\Phi_{j}[\hat d^\dagger_{l}\hat d_b\hat d_a](t',t') = \delta_{aj}\rho_{bl} + \xi\delta_{bj}\rho_{al}$, which is exactly the Hartree--Fock part with $\Phi_{j}[\hat d_x](t',t') = \delta_{xj}$. So $\Phi^c(t',t') = 0$.

\textit{The Hartree--Fock part is the mean-field drift.} We insert Eq.~\eqref{eq:DSLR_cum} into Eq.~\eqref{eq:DSLR_exact1}, with $\hat d^\dagger_{l}\hat d_{k}\hat d_{i}$ in the role of $\hat d^\dagger_{l}\hat d_b\hat d_a$, i.e.\ $(b,a)\to(k,i)$. The two Hartree--Fock terms are equal: relabeling $k\leftrightarrow i$ in the second and using $[\wedge-\vee]_{slik} = \xi[\wedge-\vee]_{slki}$,
\begin{equation*}
    [\wedge-\vee]_{slki}\big(\rho_{kl}\Phi_{j}[\hat d_{i}] + \xi\rho_{il}\Phi_{j}[\hat d_{k}]\big) = 2[\wedge-\vee]_{slki}\,\rho_{kl}\,\Phi_{j}[\hat d_{i}].
\end{equation*}
With Eq.~\eqref{main-eq:MFrates} of the main text, $2\vee_{slki}\rho_{kl} = \ell^{>,\rm MF}_{si}$ and $2\wedge_{slki}\rho_{kl} = \xi\big(\ell^{<,\rm MF}_{si} - 2\wedge_{slli}\big) = \xi\ell^{<,\rm MF}_{si} - V_{si}$, since $2\wedge_{slli} = 2\xi\wedge_{slil} = \xi V_{si}$. The Hartree--Fock part is therefore $\big[\xi\ell^{<,\rm MF} - V - \ell^{>,\rm MF}\big]_{si}\Phi_{j}[\hat d_{i}]$. The shift $V$ cancels the second term of Eq.~\eqref{eq:DSLR_exact1}, as in Eq.~\eqref{eq:DSL_rhoexact}, and
\begin{equation*}
    \partial_t\Phi_{j}[\hat d_{s}] = -i\big[h - i(\ell^{>,\rm MF} - \xi\ell^{<,\rm MF})\big]_{sx}\Phi_{j}[\hat d_x] + [\wedge-\vee]_{slki}\,\Phi^c_{ljik}
    = -ih^{\rm MF}_{o,sx}\Phi_{j}[\hat d_x] + [\wedge-\vee]_{slki}\,\Phi^c_{ljik},
\end{equation*}
where $h_o^{\rm MF} = h - i[\ell^{>,\rm MF} - \xi\ell^{<,\rm MF}]$ is the mean-field dressed $h_o$ of the main text (Eq.~\eqref{main-eq:hoMF}).
Multiplying by $-i$, with $G^R_{sj} = -i\Phi_{j}[\hat d_{s}]$,
\begin{equation}
    \partial_tG^R_{sj}(t,t') = -ih^{\rm MF}_{o,sx}(t)\,G^R_{xj}(t,t') - i\,[\wedge-\vee]_{slki}(t)\,\Phi^c_{ljik}(t,t').
    \label{eq:DSLR_GRexact}
\end{equation}
This is exact. The Hartree--Fock part of the three-point function is the mean-field drift $h_o^{\rm MF}$, and correlations enter only through $\Phi^c$.

\textit{Matching.} In Eq.~\eqref{main-eq:KBEGR} of the main text, $[i\partial_t - h^{\rm MF}_o]G^R = I^R$, the history integral $I^R$ of Eq.~\eqref{main-eq:KBERI}, and its lesser counterpart $I^<$ of Eq.~\eqref{main-eq:KBELI} in the equation for $G^<$, contain the correlation self-energy; its mean-field part is already in $h^{\rm MF}_o$ [Eqs.~\eqref{main-eq:Sigmasplit} and~\eqref{main-eq:hoMF} of the main text]. With $I$ the correlated history integral, so that
\begin{equation*}
    \partial_tG^{R/<}_{sj} = -ih^{\rm MF}_{o,sx}G^{R/<}_{xj} - iI_{sj}.
\end{equation*}
In Eq.~\eqref{eq:DSLR_GRexact} correlations enter only through the connected term $-i[\wedge-\vee]_{slki}\Phi^c_{ljik}$. We bring it into the index order of Sec.~\ref{sec:TPPXRTDE} with the single transposition $[\wedge-\vee]_{slki} = \xi[\wedge-\vee]_{lski}$, the relabeling $(k,i)\to(a,b)$ and $\Phi^c_{ljba} = \xi\Phi^c_{ljab}$,
\begin{equation*}
    [\wedge-\vee]_{slki}\,\Phi^c_{ljik} = \xi[\wedge-\vee]_{lsab}\,\Phi^c_{ljba} = [\wedge-\vee]_{lsab}\,\Phi^c_{ljab}.
\end{equation*}
We define the exact two-time correlator $\mathcal{F}$ by
\begin{equation}
    \Phi^c_{ljab}(t,t') = -2i\,\mathcal{F}_{ablj}(t,t'),
    \label{eq:DSLR_FPhi}
\end{equation}
which transposes the two index pairs.
With the branch-independent sum $\mathcal{X}^F+\bar{\mathcal{X}}^B = i(\vee-\wedge)$, Eq.~\eqref{main-eq:XFBbarsum} of the main text, i.e.\ $[\wedge-\vee] = i[\mathcal{X}^F+\bar{\mathcal{X}}^B]$, the connected term then reads $-i[\wedge-\vee]_{lsab}\Phi^c_{ljab} = -iI_{sj}$ with
\begin{equation}
    I_{sj}(t,t') = 2\big[\mathcal{X}^F+\bar{\mathcal{X}}^B\big]_{lsab}(t)\,\mathcal{F}_{ablj}(t,t') = 2i\,[\vee-\wedge]_{lsab}(t)\,\mathcal{F}_{ablj}(t,t').
    \label{eq:DSLR_I}
\end{equation}
This is the form of Eq.~\eqref{eq:SM_IRfinal}, with $\mathcal{F}^{pp}$ replaced by the exact $\mathcal{F}$. The normalization Eq.~\eqref{eq:DSLR_FPhi} is the one in which the exact $\mathcal{F}$ enters the equation of motion of $G^R$ through the same contraction as $\mathcal{F}^{pp}$ of Sec.~\ref{sec:TPPXRTDE} and $\mathcal{F}^W$ of Sec.~\ref{sec:GWRTDE}, so that those objects are approximations to it.
Unlike $C_2 = 2i\xi\mathcal{G}$, the relation Eq.~\eqref{eq:DSLR_FPhi} carries no $\xi$. The equation for $\rho$, Eq.~\eqref{main-eq:KBErho} of the main text, contains the history integral with the prefactor $-\xi$, which produced the $\xi$ of Eq.~\eqref{eq:DSL_C2G}. The equation for $G^R$ contains it with the prefactor $-i$ and no $\xi$. The contraction with the graded tensor in Eq.~\eqref{eq:DSLR_I} determines only the part of $\mathcal{F}$ that is $\xi$-symmetric in $(a,b)$. Since $\Phi^c$ itself has this (anti)symmetry, the definition is unique and
\begin{equation*}
    \mathcal{F}_{ablj}(t,t') = \xi\,\mathcal{F}_{balj}(t,t'),\qquad \mathcal{F}_{ablj}(t',t') = 0.
\end{equation*}
These are also the (anti)symmetry and the retarded initial value of $\mathcal{F}^{pp}$, Eq.~\eqref{eq:SM_Fdef}. For the lesser function the connected part does not vanish at $t = t'$. There $\Phi_{j}[\hat d^\dagger_{l}\hat d_b\hat d_a](t',t') = \xi\langle\hat d^\dagger_{j}\hat d^\dagger_{l}\hat d_b\hat d_a\rangle = \langle\hat d^\dagger_{l}\hat d^\dagger_{j}\hat d_b\hat d_a\rangle$ is the two-particle density matrix, and $\Phi_{j}[\hat d_x](t',t') = \xi\rho_{xj}$. The Hartree--Fock part of Eq.~\eqref{eq:DSLR_cum} is then $\rho_{al}\rho_{bj} + \xi\rho_{bl}\rho_{aj}$, the Hartree--Fock part of Eq.~\eqref{eq:DSL_cumdict}, so that $\Phi^c_{ljab}(t',t') = C_{2,ablj}(t')$. With Eqs.~\eqref{eq:DSL_C2G} and \eqref{eq:DSLR_FPhi},
\begin{equation}
    \mathcal{F}_{ablj}(t',t') = -\xi\,\mathcal{G}_{ablj}(t')\qquad(\text{lesser}),
    \label{eq:DSLR_Fless}
\end{equation}
the lesser initial value of $\mathcal{F}^{pp}$ in Sec.~\ref{sec:TPPXRTDE}. Under the closure, $\rho$ and $\tilde{\mathcal{G}}$ are taken from the G1--G2 equations, and $\tilde{\mathcal{F}}_{ablj}(t',t') = -\xi\tilde{\mathcal{G}}_{ablj}(t')$.
As in Sec.~\ref{sec:DSLhier}, we denote by $\tilde{\mathcal{F}}$ the two-time correlator obtained under the closure: the tilde marks the closure here, as it marks the GKBA in Secs.~\ref{sec:TPPXRTDE} and \ref{sec:GWRTDE}. Equations~\eqref{eq:DSLR_GRexact}--\eqref{eq:DSLR_I} are exact. The closure enters only in the equation of motion of $\mathcal{F}$, which involves the retarded five-point function, and it is derived in the following subsections.

\subsubsection*{Derivation of the DSL Equation for $\tilde{\mathcal{F}}$}
\paragraph{Step R0. Probed cumulants and the closure.}
The exact equation Eq.~\eqref{eq:DSLR_GRexact} couples $G^R$ to the connected three-point function $\Phi^c_{ljab}$, i.e.\ to $\mathcal{F}$. In the same way, the equation of motion of $\Phi_{j}[\hat d^\dagger_{l}\hat d_b\hat d_a]$ will involve probed averages of five operators (Step R4). To close the hierarchy at this level we must state precisely which part of the five-point function is kept and which is dropped. We therefore extend the decomposition Eq.~\eqref{eq:DSLR_cum} by one level, as Step 0 extended Eq.~\eqref{eq:DSL_cumdict}.

\textit{Probed blocks.} In a decomposition of a probed average $\Phi_{j}[\cdots]$, exactly one group of operators, the \emph{probed block}, carries the correlation with $\hat d^\dagger_{j}(t')$; it holds one annihilator more than creators, and the remaining operators form equal-time blocks ($\rho$, $C_2$, $C_3$ of Sec.~\ref{sec:DSLhier}). We write the probed block last, next to $\hat\chi_{j}$ in $\mathrm{Tr}[\cdots\hat\chi_{j}]$, as in Eq.~\eqref{eq:DSLR_cum}; Step R2 makes the rules precise. The connected probed averages of one and three operators are $\Phi_{j}[\hat d_x] = iG^R_{xj}$ and $\Phi^c_{ljab} = -2i\mathcal{F}_{ablj}$, Eqs.~\eqref{eq:DSLR_Phi} and \eqref{eq:DSLR_FPhi}.

\textit{The five-point decomposition.} We write the creators as $I = (I_0,I_1) = (l,m)$ and the annihilators as $J = (J_0,J_1,J_2) = (a,b,c)$, ordered as in Step 0 so that $I_x$ and $J_x$ sit at mirror positions of the string $\hat d^\dagger_{l}\hat d^\dagger_m\hat d_c\hat d_b\hat d_a$. Every term of its decomposition has one probed block of one, three or five operators, and we treat the three cases in turn.

\emph{Probed block of one operator.} The probed annihilator $\hat d_{J_x}$ is moved to the right end of the string, past the $x$ annihilators to its right ($x$ transpositions). The remaining four operators $\hat d^\dagger_{l}\hat d^\dagger_m\hat d_{J'_1}\hat d_{J'_0}$ form an equal-time average, the two-particle density matrix, with all its blocks. Here $J'$ denotes $J$ with $J_x$ removed. This gives $\xi^x\langle\hat d^\dagger_{l}\hat d^\dagger_m\hat d_{J'_1}\hat d_{J'_0}\rangle\,\Phi_{j}[\hat d_{J_x}]$. By Eq.~\eqref{eq:DSL_cumdict}, the two-particle density matrix contains its Hartree--Fock part and $C_2$; for instance
\begin{equation*}
    \langle\hat d^\dagger_{l}\hat d^\dagger_m\hat d_c\hat d_b\rangle = \rho_{bl}\rho_{cm} + \xi\rho_{cl}\rho_{bm} + C_{2,bclm}.
\end{equation*}

\emph{Probed block of three operators.} One creator $\hat d^\dagger_{I_y}$ and one annihilator $\hat d_{J_x}$ are contracted into $\rho_{J_xI_y} = \langle\hat d^\dagger_{I_y}\hat d_{J_x}\rangle$. The remaining creator $\hat d^\dagger_{I_{1-y}}$ and annihilators $\hat d_{J'_1}\hat d_{J'_0}$ form the probed block, with value $\Phi^c_{I_{1-y}jJ'_0J'_1}$ in the index convention of Eq.~\eqref{eq:DSLR_cum}. The sign is obtained in three moves. First, as in Step 0, $\hat d^\dagger_{I_y}$ is brought to the front of the creators ($y$ transpositions) and $\hat d_{J_x}$ to the end of the annihilators ($x$ transpositions). The pair then encloses the three operators of the probed block. Second, to put the probed block last, $\hat d_{J_x}$ is moved to the left past those three operators (three transpositions). The contracted pair then stands at the front, and moving it as a unit costs nothing. The total sign is $\xi^{x+y+3} = \xi^{x+y+1}$.

\emph{Probed block of five operators.} The connected remainder, which we denote by $\Phi^c_{5,lmjabc}$. Its indices are the creators $l,m$ in string order, the probe $j$, and the annihilators $a,b,c$ in reverse string order, extending the order of $\Phi^c_{ljab}$; the subscript 5 counts its operators, as the subscripts of $C_2$ and $C_3$ count particles.

Collecting the three cases, with $(x,y)$ written out,
\begin{equation}
\begin{aligned}
    \Phi_{j}\big[\hat d^\dagger_{l}\hat d^\dagger_m\hat d_c\hat d_b\hat d_a\big] ={}& \langle\hat d^\dagger_{l}\hat d^\dagger_m\hat d_c\hat d_b\rangle\,\Phi_{j}[\hat d_a] + \xi\,\langle\hat d^\dagger_{l}\hat d^\dagger_m\hat d_c\hat d_a\rangle\,\Phi_{j}[\hat d_b] + \langle\hat d^\dagger_{l}\hat d^\dagger_m\hat d_b\hat d_a\rangle\,\Phi_{j}[\hat d_c]\\
    &+ \xi\rho_{al}\,\Phi^c_{mjbc} + \rho_{bl}\,\Phi^c_{mjac} + \xi\rho_{cl}\,\Phi^c_{mjab}
    + \rho_{am}\,\Phi^c_{ljbc} + \xi\rho_{bm}\,\Phi^c_{ljac} + \rho_{cm}\,\Phi^c_{ljab}\\
    &+ \Phi^c_{5,lmjabc}.
\end{aligned}
\label{eq:DSLR_5pt}
\end{equation}
The first line has $x = 0,1,2$. In the second line the first three terms have $y = 0$ ($\hat d^\dagger_{l}$ contracted) and $x = 0,1,2$, and the last three have $y = 1$ ($\hat d^\dagger_m$ contracted). For example, $(x,y) = (0,0)$ contracts $\hat d^\dagger_{l}$ with $\hat d_a$ with sign $\xi^{0+0+1} = \xi$ and leaves $\hat d^\dagger_m\hat d_c\hat d_b$ probed. Equation~\eqref{eq:DSLR_5pt} defines $\Phi^c_5$.

$\Phi^c_5$ is graded-symmetric in $(l,m)$ and in $(a,b,c)$. Under $l\leftrightarrow m$ the left-hand side changes by $\xi$. Each term of the first line maps onto itself with the factor $\xi$ (the two creators of $\langle\cdots\rangle$ are exchanged), and the six terms of the second line are exchanged in pairs with the factor $\xi$, for example $\xi\rho_{al}\Phi^c_{mjbc}\leftrightarrow\rho_{am}\Phi^c_{ljbc}$. Under an exchange of two annihilators, for example $a\leftrightarrow b$, the first line maps $\langle\cdots\hat d_c\hat d_b\rangle\Phi_{j}[\hat d_a]\leftrightarrow\xi\langle\cdots\hat d_c\hat d_a\rangle\Phi_{j}[\hat d_b]$ and the third term onto itself with $\langle\cdots\hat d_a\hat d_b\rangle = \xi\langle\cdots\hat d_b\hat d_a\rangle$; in the second line $\xi\rho_{al}\Phi^c_{mjbc}\leftrightarrow\rho_{bl}\Phi^c_{mjac}$, and the terms with both $a$ and $b$ in the probed block map onto themselves by $\Phi^c_{ljab} = \xi\Phi^c_{ljba}$; every image again carries the factor $\xi$. Hence the remainder changes by $\xi$ as well,
\begin{equation*}
    \Phi^c_{5,lmjabc} = \xi\,\Phi^c_{5,mljabc} = \xi\,\Phi^c_{5,lmjbac}.
\end{equation*}

\textit{When it vanishes.} For the retarded function, at equal times, $t = t'$, we move $\hat d^\dagger_{j}$ through the string. Each annihilator gives a term $\delta\times\langle\hat d^\dagger\hat d^\dagger\hat d\hat d\rangle$, and the five-operator remainder cancels in the graded commutator, leaving
\begin{equation*}
    \Phi_{j}\big[\hat d^\dagger_{l}\hat d^\dagger_m\hat d_c\hat d_b\hat d_a\big](t',t') = \delta_{aj}\langle\hat d^\dagger_{l}\hat d^\dagger_m\hat d_c\hat d_b\rangle + \xi\delta_{bj}\langle\hat d^\dagger_{l}\hat d^\dagger_m\hat d_c\hat d_a\rangle + \delta_{cj}\langle\hat d^\dagger_{l}\hat d^\dagger_m\hat d_b\hat d_a\rangle.
\end{equation*}
This is exactly the first line of Eq.~\eqref{eq:DSLR_5pt} with $\Phi_{j}[\hat d_x](t',t') = \delta_{xj}$. The second line vanishes because $\Phi^c(t',t') = 0$ (Sec.~\ref{sec:DSLRhier}). Hence $\Phi^c_5(t',t') = 0$ for any state, including correlated ones with $C_2\neq0$ and $C_3\neq0$. Both $\Phi^c$ and $\Phi^c_5$ also vanish for a Gaussian state propagated by a quadratic Hamiltonian, for which every connected function beyond the one-body level is zero. For fermions on a single site with two spin-orbitals, $\Phi^c_5$ is graded-antisymmetric in three annihilator indices that take only two values, so it vanishes identically. This is the counterpart of $C_3\equiv0$ in Step 4. For the lesser function, $\Phi_{j}[\cdots](t',t') = \xi\langle\hat d^\dagger_{j}\cdots\rangle$ is an equal-time average, and the same comparison with Eqs.~\eqref{eq:DSL_cumdict} and \eqref{eq:DSL_3rdm} gives $\Phi^c_{ljab}(t',t') = C_{2,ablj}(t')$ and $\Phi^c_{5,lmjabc}(t',t') = \xi C_{3,abclmj}(t')$, which the closure $C_3 = 0$ of the G1--G2 equations sets to zero.

\textit{The closure.} The RTDE of the DSL sets
\begin{equation}
    \Phi^c_{5,lmjabc}(t,t') = 0,
    \label{eq:DSLR_closure}
\end{equation}
and keeps the first two lines of Eq.~\eqref{eq:DSLR_5pt}. This is the only approximation of the RTDE. Physically, it neglects the connected correlation between the probed particle and two other particles, i.e.\ a connected three-particle correlation in the two-time sense. Equation~\eqref{eq:DSLR_closure} is a truncation of the same rank as $C_3 = 0$ of Sec.~\ref{sec:DSLhier}, but it is a separate one, not implied by it. $C_3$ is an equal-time cumulant, and the equal-time state does not determine the connected five-point function at $t > t'$. The two closures are nevertheless consistent. At $t = t'$ the RTDE closure is exact for the retarded function, as shown above, whatever $C_3$ is, and for the lesser function exactly when $C_3 = 0$, the closure of the G1--G2 equations. Step R4 will show that $C_3$ enters the three-point equation only through branch-blind partitions, which cancel, so that $C_3 = 0$ is never used in the RTDE equation itself. The two-time equation uses the equal-time correlations only through $\rho$ and $C_2 = 2i\xi\tilde{\mathcal{G}}$, which are taken from the G1--G2 equations of Sec.~\ref{sec:FXC}, and it is there that $C_3 = 0$ enters.

\textit{Remark (conjecture).} $\Phi^c_5$ may be the first-order response of the equal-time three-particle cumulant $C_3$ to a source that couples to $\hat d^\dagger_{j}$ at $t'$. If so, the closure Eq.~\eqref{eq:DSLR_closure} is the linearization of $C_3 = 0$ along the probed evolution, and the retarded Green's function of the DSL is the linear response of its G1--G2 equations. We have not shown this, and nothing below depends on it.

We have thus fixed what the closure keeps: the probed blocks of one and three operators, $iG^R$ and $-2i\mathcal{F}$, and the two-particle density matrix of the first line of Eq.~\eqref{eq:DSLR_5pt}, which carries $C_2$ and so couples the RTDE to $\tilde{\mathcal{G}}$. Step R4 shows which terms of the three-point equation contain $\Phi^c_5$ and are removed by Eq.~\eqref{eq:DSLR_closure}.

\paragraph{Step R1. The probed turning-point form.}
In the G1--G2 derivation, the turning-point form Eq.~\eqref{eq:DSL_TP} gave every term of $\partial_t\langle\hat O\rangle$ a definite branch placement of the vertex, with the coefficient of the corresponding row of the $\int$ terms of Secs.~\ref{sec:TPPXG1G2} and \ref{sec:GWG1G2}. This made it possible to sort the terms by how the vertex attaches and to recognize the kernels $\mathfrak{h}^{pp}$ and $\mathfrak{h}^W$. We need the same structure for the probed averages $\Phi_{j}[\hat O]$ of Sec.~\ref{sec:DSLRhier}, from which the equation for $\mathcal{F}$ will follow. In this step we show that the turning-point form holds for probed averages without any change, and we settle two points that differ from Step 1: the operator $\hat\chi_{j}$ is odd in the field operators, and it is not normalized.

\textit{The four placements.} By Eq.~\eqref{eq:DSLR_Phi}, $\Phi_{j}[\hat O](t,t') = \mathrm{Tr}[\hat O\hat\chi_{j}(t,t')]$, and by Eq.~\eqref{eq:DSLR_chi},
\begin{equation*}
    \partial_t\Phi_{j}[\hat O] = -i\,\mathrm{Tr}\big[\hat O\hat H\hat\chi_{j}\big] + i\,\mathrm{Tr}\big[\hat O\hat\chi_{j}\hat H\big] + \sum_\gamma\Big(2\,\mathrm{Tr}\big[\hat O\hat L_\gamma\hat\chi_{j}\hat L^\dagger_\gamma\big] - \mathrm{Tr}\big[\hat O\hat L^\dagger_\gamma\hat L_\gamma\hat\chi_{j}\big] - \mathrm{Tr}\big[\hat O\hat\chi_{j}\hat L^\dagger_\gamma\hat L_\gamma\big]\Big).
\end{equation*}
In each term we move the operators that stand to the right of $\hat\chi_{j}$ to the front, using only the cyclicity of the trace, $\mathrm{Tr}[\hat A\hat B] = \mathrm{Tr}[\hat B\hat A]$:
\begin{equation*}
    \mathrm{Tr}\big[\hat O\hat\chi_{j}\hat H\big] = \mathrm{Tr}\big[\hat H\hat O\hat\chi_{j}\big],\qquad
    \mathrm{Tr}\big[\hat O\hat L\hat\chi_{j}\hat L^\dagger\big] = \mathrm{Tr}\big[\hat L^\dagger\hat O\hat L\hat\chi_{j}\big],\qquad
    \mathrm{Tr}\big[\hat O\hat\chi_{j}\hat L^\dagger\hat L\big] = \mathrm{Tr}\big[\hat L^\dagger\hat L\hat O\hat\chi_{j}\big].
\end{equation*}
Every term now has the form $\mathrm{Tr}[(\text{string})\,\hat\chi_{j}] = \Phi_{j}[\text{string}]$. The operators that stood between $\hat O$ and $\hat\chi_{j}$ stay to the right of $\hat O$, and those that stood to the right of $\hat\chi_{j}$ now stand to its left. This is Eq.~\eqref{eq:DSLR_adjoint} before the commutators are collected.

We insert the two-body jump operators as in Step 1. For loss, $\hat L^\dagger\hat L = \tfrac12\vee_{mnqp}\hat d^\dagger_m\hat d^\dagger_n\hat d_q\hat d_p$ and $2\hat L^\dagger\hat O\hat L = \vee_{mnqp}\hat d^\dagger_m\hat d^\dagger_n\,\hat O\,\hat d_q\hat d_p$. For gain, $2\hat L^\dagger\hat O\hat L = \wedge_{mnqp}\hat d_q\hat d_p\,\hat O\,\hat d^\dagger_m\hat d^\dagger_n$, and normal ordering $\hat L^\dagger\hat L$ gives the quartic $\wedge$ term, the one-body shift $V$, and the scalar dropped from the open-system Hamiltonian. Collecting terms,
\begin{equation}
\begin{aligned}
    \partial_t\Phi_{j}[\hat O] ={}& -\tfrac12(\wedge+\vee)_{mnqp}\Phi_{j}\big[\{\hat O,\hat d^\dagger_m\hat d^\dagger_n\hat d_q\hat d_p\}\big]
    + \wedge_{mnqp}\Phi_{j}\big[\hat d_q\hat d_p\,\hat O\,\hat d^\dagger_m\hat d^\dagger_n\big]
    + \vee_{mnqp}\Phi_{j}\big[\hat d^\dagger_m\hat d^\dagger_n\,\hat O\,\hat d_q\hat d_p\big]\\
    &+ i\,\Phi_{j}\big[[h_{mn}\hat d^\dagger_m\hat d_n,\hat O]\big] - V_{mn}\,\Phi_{j}\big[\{\hat O,\hat d^\dagger_m\hat d_n\}\big]\;(\text{unlinked partitions omitted}).
\end{aligned}
\label{eq:DSLR_TP}
\end{equation}
This is Eq.~\eqref{eq:DSL_TP} with $\langle\cdots\rangle\to\Phi_{j}[\cdots]$, term by term. The four placements, their strings and their weights are those of the table of Step 1, with the same labels FF, FB, BB, BF and the same weights $\varpi_P$ (Step 4). The remark ``unlinked partitions omitted'' is explained at the end of this step.

\textit{No extra sign from the odd $\hat\chi_{j}$.} Both $\hat\chi_{j}$ and, for the operators of interest ($\hat d_{s}$, $\hat d^\dagger_{l}\hat d_b\hat d_a$), $\hat O$ contain an odd number of field operators. One might expect a sign when operators are moved past $\hat\chi_{j}$. None arises, because the only manipulation used above is the cyclicity of the trace of linear operators on Fock space. It holds for any two operators, whatever their parity. The sign of a graded cyclic permutation belongs to supertraces and to Grassmann-valued sources, neither of which occurs here.

Parity matters in two other places. First, in the regression definition Eq.~\eqref{eq:DSLR_chi} itself: an odd jump operator acting on the odd $\hat\chi_{j}$ would carry a sign in the recycling term. The pair jump operators are even, so this does not arise, as noted in Sec.~\ref{sec:DSLRhier}. Second, in the reordering of operators within a string, which produces the signs $\xi^{P_\pi}$ of the cumulant expansion. These are handled by the rules of Step R2.

\textit{Normalization and unlinked partitions.} Unlike $\hat\rho$, the operator $\hat\chi_{j}$ is not normalized. Its trace is $\mathrm{Tr}\,\hat\chi_{j} = \Phi_{j}[\hat 1]$, which is $\langle[\hat 1,\hat d^\dagger_{j}]_{-\xi}\rangle = (1-\xi)\langle\hat d^\dagger_{j}\rangle$ for the retarded and $\xi\langle\hat d^\dagger_{j}\rangle$ for the lesser function. For the retarded bosonic function the prefactor vanishes. Otherwise, $\langle\hat d^\dagger_{j}\rangle = 0$ in every state that commutes with the particle-number parity, which includes every fermionic state of this work: the initial states commute with the particle-number parity, and the dynamics preserves this, since the Hamiltonian and the pair jump operators conserve parity and a one-body jump operator, which is odd, acts on both sides of $\hat\rho$. Since the Lindblad evolution preserves the trace, $\mathrm{Tr}\,\hat\chi_{j} = 0$ at all times. There is therefore no analogue of the normalization $\langle\hat 1\rangle = 1$ to divide by, and the unlinked partitions must be handled directly. Step R2 shows that they factorize into the scalar dropped from the open-system Hamiltonian times $\Phi_{j}[\hat O]$; the exact Lindbladian contains that scalar and cancels them. Hence Eq.~\eqref{eq:DSLR_TP}, with the unlinked partitions omitted, is exact for probed averages without any normalization of $\hat\chi_{j}$.

This shows that the probed averages obey the same turning-point form as equal-time averages, with the same four placements and weights. Steps R2--R4 evaluate its strings with the probed Wick rules.

\paragraph{Step R2. Wick rules for probed strings.}
Every term of the probed turning-point form Eq.~\eqref{eq:DSLR_TP} is a probed average $\Phi_{j}[\cdots]$ of a product of field operators at time $t$, in the order fixed by the placement. We evaluate these terms with the expansion of Step 2, modified in one respect: every partition contains exactly one probed block, written last. The proof of Step 2 then goes through with one new case, which we show below. This step is also the home of the factorization of the unlinked partitions announced in Step R1.

\textit{The expansion.} Let $\hat A_1\cdots\hat A_N$ be a product of field operators at time $t$ with one annihilator more than creators, in an arbitrary order. A partition $\pi$ of the string splits it into equal-time blocks, each with equally many creators and annihilators, and exactly one \emph{probed block}, with one annihilator more than creators. Pairs and equal-time blocks of four or more operators take the values of Step 2, Eq.~\eqref{eq:DSL_pairvalues} and the cumulants $C_2$, $C_3$, \ldots{} of $\hat\rho(t)$. The probed block is written in normal order, creators first, with the creators and the annihilators each kept in their string order. Its value is the connected probed average of Step R0 with the matching indices: $\Phi_{j}[\hat d_x] = iG^R_{xj}$ for one operator, $\Phi^c_{ljxw}$ for $\hat d^\dagger_{l}\hat d_w\hat d_x$, $\Phi^c_{5,lmjyxw}$ for $\hat d^\dagger_{l}\hat d^\dagger_m\hat d_w\hat d_x\hat d_y$, and so on. The sign is $\xi^{P_\pi}$, with $P_\pi$ the parity of the permutation that brings the string into the concatenation of the blocks, the equal-time blocks first (their order is immaterial, since they are even) and the probed block last. We denote the sum over partitions by $\mathcal{K}_{j}[\hat A_1\cdots\hat A_N]$. For a normal-ordered string, $\mathcal{K}_{j}$ is the decomposition of Eqs.~\eqref{eq:DSLR_cum} and \eqref{eq:DSLR_5pt} and its higher analogues, so $\Phi_{j}[\cdots] = \mathcal{K}_{j}[\cdots]$ by the definition of the connected probed averages.

\textit{Order independence.} The swap identity Eq.~\eqref{eq:DSL_swap} holds with $\langle\cdots\rangle\to\Phi_{j}[\cdots]$, since $\Phi_{j}$ is linear, and $\hat X\hat Y$ again has one annihilator more than creators. The proof that $\mathcal{K}_{j}$ obeys the same identity is that of Step 2, with three cases: $\hat d_x$ and $\hat d^\dagger_y$ in different blocks (signs differ by $\xi$), in the same block (written in normal order in both strings), or forming an equal-time pair (pair values differ by $\delta_{xy}$; a pair is never probed, since a probed block has an odd number of operators). The cases in which neither operator lies in the probed block are literally those of Step 2. The new case is the one in which the probed block is involved, and it falls into the first two cases as follows. If $\hat d_x$ and $\hat d^\dagger_y$ both lie in the probed block, that block is written in normal order in both strings, so its value is the same and the signs differ by $\xi$. If only one of them lies in the probed block, no block changes its internal order, so again the values agree and the signs differ by $\xi$. This includes the single-operator block $\Phi_{j}[\hat d_x]$: its value has no internal order at all, and the transposition only changes the sign. Hence $\mathcal{K}_{j}[\hat X\hat d_x\hat d^\dagger_y\hat Y] = \xi\mathcal{K}_{j}[\hat X\hat d^\dagger_y\hat d_x\hat Y] + \delta_{xy}\mathcal{K}_{j}[\hat X\hat Y]$, and the induction of Step 2 gives
\begin{equation}
    \Phi_{j}\big[\hat A_1\cdots\hat A_N\big] = \mathcal{K}_{j}\big[\hat A_1\cdots\hat A_N\big]\qquad\text{for every order of the operators.}
    \label{eq:DSLR_Wick}
\end{equation}
As in Step 2, only the equal-time pairs depend on the order of the string. The probed block, including the single operator $\Phi_{j}[\hat d_x]$, does not, and neither do the equal-time blocks of four or more operators.

\textit{Leg rule and sign rule.} A contraction between a vertex operator and an operator of $\hat O$ is an equal-time pair. Its value depends only on whether the creator or the annihilator stands to the left, and in Eq.~\eqref{eq:DSLR_TP} this is fixed by the placement exactly as in Step 2. The leg rule, the FB excess of a contraction inside the vertex, and the sign-included rule Eq.~\eqref{eq:DSL_signrule} therefore hold unchanged. The argument for Eq.~\eqref{eq:DSL_signrule} in Step 3 used only that the placements differ by moving the vertex pairs as units, and that the blocks of four or more operators are rewritten in normal order at the cost of their graded symmetry. Both hold for the probed block, which is graded-symmetric in its creators and in its annihilators (Step R0). The BF sign of a probed partition is defined as in Step 4, with the probed block last.

\textit{Unlinked partitions.} We now prove the factorization announced in Step R1. Consider a partition in which no block contains both a vertex operator and an operator of $\hat O$. The probed block cannot consist of vertex operators only. The vertex has equally many creators and annihilators, so the operators of $\hat O$, which have one annihilator more than creators, could then not all be placed in equal-time blocks. The probed block therefore consists of operators of $\hat O$ only, and the vertex operators form equal-time blocks among themselves, which are cumulants of $\hat\rho(t)$. Separating the vertex blocks from the blocks of $\hat O$ moves the vertex operators in the pairs $\hat d^\dagger_m\hat d^\dagger_n$ and $\hat d_q\hat d_p$, which costs no sign. The term is thus the product of a partition of the vertex alone, with the same left/right arrangement as in Step 2, and a partition of $\hat O$. Summing over partitions and placements,
\begin{equation*}
    (\text{unlinked}) = \Big[\sum_P\varpi_P\big(\text{vertex-only partitions in }\hat\rho(t)\big) + (\text{quadratic analogue})\Big]\,\Phi_{j}[\hat O].
\end{equation*}
The bracket is the right-hand side of Eq.~\eqref{eq:DSL_TP} for $\hat O = \hat 1$, the contribution of the scalar term dropped from the open-system Hamiltonian, as in Step 2. This is the factorization announced in Step R1.

\textit{Branch-blind partitions.} A vertex operator inside the probed block carries no branch information. By Eq.~\eqref{eq:DSLR_Wick}, the value of the probed block does not depend on whether that operator stands to the left or to the right of $\hat O$. We therefore extend the definition of Step 2: a linked probed partition is \emph{branch-blind} if no vertex operator lies in an equal-time pair, i.e.\ every vertex operator lies in an equal-time block of four or more operators or in the probed block. The four placements give such a partition the same value, by Eq.~\eqref{eq:DSLR_Wick}, and the same sign, since the placement strings differ only by moving the vertex pairs $\hat d^\dagger_m\hat d^\dagger_n$ and $\hat d_q\hat d_p$ as units, so its contribution is its common value times the vanishing weight sum Eq.~\eqref{eq:DSL_blindsum}. Branch information enters a probed partition only through the equal-time pairs of the vertex.

\textit{Which terms are removed.} For $\hat O = \hat d_{s}$ the placement strings have five operators. The linked branch-blind partitions are those in which all five form the probed block ($\Phi^c_5$ holding the whole vertex), and those in which one vertex annihilator is the single probed block and the other four operators (both vertex creators, the other vertex annihilator and $\hat d_{s}$) form a $C_2$. Both cancel.

For $\hat O = \hat d^\dagger_{l}\hat d_b\hat d_a$ the strings have seven operators. There are five classes of linked branch-blind partitions: all seven operators in the probed block (i); the four vertex operators and one of $\hat d_a,\hat d_b$ in a probed block of five, with $\hat d^\dagger_{l}$ contracted with the other (ii); a probed block of three and a $C_2$ that together hold all seven operators (iii); a single probed operator and a $C_3$ holding the other six (iv); and a single probed vertex annihilator, a $C_2$ holding the other three vertex operators and one of $\hat d_a,\hat d_b$, with $\hat d^\dagger_{l}$ contracted with the remaining one (v).
All of them cancel exactly. In particular, $C_3$ appears in the three-point equation only in the branch-blind class (iv), as anticipated in Step R0. Probed blocks of five operators survive only when some vertex operator is in an equal-time pair, and these are the terms removed by the closure Eq.~\eqref{eq:DSLR_closure}.

\textit{One level up.} In a partition that survives, some vertex operator lies in an equal-time pair. If its partner is another vertex operator, the probed block can hold at most the other two vertex operators and all $2n+1$ operators of a probed string $\hat O$ with $n$ creators. If its partner belongs to $\hat O$, the probed block can hold at most the other three vertex operators and the remaining $2n$ operators of $\hat O$. In both cases the probed block has at most $2n+3$ operators. The equation of motion of a probed average of $2n+1$ operators therefore involves connected probed averages of at most $2n+3$ operators: $G^R$ couples to $\Phi^c$, and $\Phi^c$ couples to $\Phi^c_5$.

We have shown that probed strings are evaluated by Eq.~\eqref{eq:DSLR_Wick}, with the leg rule and sign rule of Steps 2 and 3 for the equal-time pairs, and that unlinked and branch-blind partitions drop out. Steps R3 and R4 use these rules for $\hat O = \hat d_{s}$ and $\hat O = \hat d^\dagger_{l}\hat d_b\hat d_a$.

\paragraph{Step R3. Calibration: the $G^R$ equation from the probed turning point.}
Before applying Steps R1 and R2 to the three-point function, we apply them to the one-point function $\Phi_{j}[\hat d_{s}] = iG^R_{sj}$. Its exact equation of motion, Eq.~\eqref{eq:DSLR_GRexact}, was derived in Sec.~\ref{sec:DSLRhier} by the commutator route. Rederiving it here tests the probed rules---the probed block, the leg rule with a probe, the FB excess, the shift $V$ and the signs---against a known result, as Step 3 did for $\rho$. It also shows the two mechanisms that will recur. The mean-field partitions give the drift $h_o^{\rm MF}$ exactly as in Step 8. In the cumulant partitions, the slot of the vertex that lies inside the probed block is blind, and its placements collapse to a branch-independent sum.

\textit{The strings.} With $\hat O = \hat d_{s}$, the probed turning-point form Eq.~\eqref{eq:DSLR_TP} contains the five-operator strings
\begin{equation}
\begin{aligned}
    \text{FF}:&\ \ -\tfrac12(\wedge+\vee)_{mnqp}\,\Phi_{j}\big[\hat d_{s}\,\hat d^\dagger_m\hat d^\dagger_n\hat d_q\hat d_p\big], &\quad
    \text{FB}:&\ \ \wedge_{mnqp}\,\Phi_{j}\big[\hat d_q\hat d_p\,\hat d_{s}\,\hat d^\dagger_m\hat d^\dagger_n\big],\\
    \text{BB}:&\ \ -\tfrac12(\wedge+\vee)_{mnqp}\,\Phi_{j}\big[\hat d^\dagger_m\hat d^\dagger_n\hat d_q\hat d_p\,\hat d_{s}\big], &\quad
    \text{BF}:&\ \ \vee_{mnqp}\,\Phi_{j}\big[\hat d^\dagger_m\hat d^\dagger_n\,\hat d_{s}\,\hat d_q\hat d_p\big],
\end{aligned}
\label{eq:DSLR_GR_strings}
\end{equation}
and the quadratic part contributes $(-ih-V)_{ur}\Phi_{j}[\hat d_{s}\hat d^\dagger_u\hat d_r] + (ih-V)_{ur}\Phi_{j}[\hat d^\dagger_u\hat d_r\hat d_{s}]$.

\textit{The linked partitions.} Each vertex string has two creators, $\hat d^\dagger_m$ and $\hat d^\dagger_n$, and three annihilators, $\hat d_{s}$, $\hat d_q$ and $\hat d_p$. A partition has one probed block of one, three or five operators, and equal-time blocks for the rest. We go through the three possibilities.

\emph{Probed block of five.} This is branch-blind and cancels (Step R2).

\emph{Probed block of three and a pair.} The pair joins one of the two vertex creators to one of the three annihilators.
If its partner is $\hat d_{s}$, the probed block holds the other vertex creator and both vertex annihilators; we call these the \emph{cumulant partitions}. If its partner is a vertex annihilator, the probed block holds the other vertex creator, the other vertex annihilator and $\hat d_{s}$; these are the \emph{shift partitions} of Step 3, with the probed block in place of $C_2$.

\emph{Single probed operator and a block of four.} If $\hat d_{s}$ is probed, the four vertex operators form equal-time blocks among themselves, and the partition is unlinked. If a vertex annihilator is probed, the other four operators form either a $C_2$, which is branch-blind and cancels (Step R2), or two pairs. One pair must join $\hat d_{s}$ to a vertex creator, since $\hat d_{s}$ has no other partner, and the other then joins the remaining vertex creator and annihilator. These are the \emph{mean-field partitions} of Step 3. There are four of them: two choices of the creator contracted with $\hat d_{s}$ and two of the probed annihilator.

\emph{The quadratic strings.} The partition in which $\hat d^\dagger_u$ is contracted with $\hat d_{s}$ and $\hat d_r$ is probed is the quadratic counterpart of the mean-field partitions. The probed block of all three operators is the branch-blind $V$ term. The partition with $\hat d_{s}$ probed and $(\hat d^\dagger_u,\hat d_r)$ paired is unlinked.

This list is complete.

\textit{Mean-field partitions, with one sign count.} Take the representative in which $\hat d_{s}$ is contracted with $\hat d^\dagger_m$, $\hat d^\dagger_n$ with $\hat d_p$, and $\hat d_q$ is probed. In the FF string $\hat d_{s}\hat d^\dagger_m\hat d^\dagger_n\hat d_q\hat d_p$, the pair $(\hat d_{s},\hat d^\dagger_m)$ has its annihilator to the left and gives $\langle\hat d_{s}\hat d^\dagger_m\rangle = \xi\rho^>_{sm}$. The pair $(\hat d^\dagger_n,\hat d_p)$ gives $\rho^<_{pn}$. The probed block is $\Phi_{j}[\hat d_q]$. To bring the string into the concatenation $(\hat d_{s}\hat d^\dagger_m)(\hat d^\dagger_n\hat d_p)(\hat d_q)$, with the probed block last, we move $\hat d_q$ to the right past $\hat d_p$, which is one transposition with sign $\xi$. The FF value is therefore $\xi\cdot\xi\rho^>_{sm}\,\rho^<_{pn}\,\Phi_{j}[\hat d_q] = \rho^>_{sm}\rho^<_{pn}\Phi_{j}[\hat d_q]$. In the BF string $\hat d^\dagger_m\hat d^\dagger_n\hat d_{s}\hat d_q\hat d_p$ every pair has its creator to the left. The rearrangement takes two transpositions ($\hat d_{s}$ past $\hat d^\dagger_n$, then $\hat d_q$ past $\hat d_p$), so the BF sign is $+1$, in agreement with the FF value through the sign-included rule Eq.~\eqref{eq:DSL_signrule}. With the four equal partitions, and $\Phi_{j}[\hat d_q] = iG^R_{qj}$,
\begin{equation*}
    \big[\partial_t\Phi_{j}[\hat d_{s}]\big]_{\rm MF} = 4\sum_P\varpi_{P,mnqp}\,\big(\rho^{\rm cr}_P\big)_{sm}\big(\rho^{\rm lp}_P\big)_{pn}\,\Phi_{j}[\hat d_q].
\end{equation*}
The coefficient of $\Phi_{j}[\hat d_q]$ is literally the coefficient of $\tilde{\mathcal{G}}_{qlab}$ in the leg-$s$ mean-field partitions of Step 8, Eq.~\eqref{eq:DSL_MFs_start}: the same multiplicity 4, the same weights $\varpi_P$ and the same pair matrices $\rho^{\rm cr}_P$, $\rho^{\rm lp}_P$,
\begin{equation*}
\begin{gathered}
    \big[\partial_t\Phi_{j}[\hat d_{s}]\big]_{\rm MF} = \Big[4\sum_P\varpi_{P,mnqp}\big(\rho^{\rm cr}_P\big)_{sm}\big(\rho^{\rm lp}_P\big)_{pn}\Big]\Phi_{j}[\hat d_q],\\
    \big[\partial_t\tilde{\mathcal{G}}_{slab}\big]_{{\rm MF},s} = \Big[4\sum_P\varpi_{P,mnqp}\big(\rho^{\rm cr}_P\big)_{sm}\big(\rho^{\rm lp}_P\big)_{pn}\Big]\tilde{\mathcal{G}}_{qlab}.
\end{gathered}
\end{equation*}
Step 8 evaluated this matrix without using anything about the object it multiplies. With the loops of Eq.~\eqref{eq:DSL_rho_loops} inserted per placement, the loss terms give $4\cdot\tfrac{\xi}{2}\big[-\tfrac12\rho^> - \tfrac12\rho^< + \rho^<\big]\ell^{>,\rm MF} = -\ell^{>,\rm MF}$, and the gain terms give $(\rho^>-\rho^<)\ell^{<,\rm MF} + \xi(\rho^>+\rho^<)V = \xi\ell^{<,\rm MF} + V + 2\xi\rho V$. Hence, as in Eq.~\eqref{eq:DSL_MFs_vertex},
\begin{equation}
    \big[\partial_t\Phi_{j}[\hat d_{s}]\big]_{\rm MF} = \big[-(\ell^{>,\rm MF} - \xi\ell^{<,\rm MF}) + V + 2\xi\rho V\big]_{sq}\,\Phi_{j}[\hat d_q].
    \label{eq:DSLR_GR_MF}
\end{equation}
The coefficient one of each rate is the count $4\times\tfrac12\times\tfrac12 = 1$ of Step 8: four partitions, the $\tfrac12$ of the weight, and the $\tfrac12$ of the loop ($\ell^{>,\rm MF} = 2\vee\rho$).

In the quadratic strings, $\Phi_{j}[\hat d_{s}\hat d^\dagger_u\hat d_r]$ gives $\langle\hat d_{s}\hat d^\dagger_u\rangle\Phi_{j}[\hat d_r] = \xi\rho^>_{su}\Phi_{j}[\hat d_r]$ with no reordering. $\Phi_{j}[\hat d^\dagger_u\hat d_r\hat d_{s}]$ gives $\rho^<_{su}\Phi_{j}[\hat d_r]$, with one transposition (moving $\hat d_r$ to the end), i.e.\ $\xi\rho^<_{su}\Phi_{j}[\hat d_r]$. With $\xi\rho^> = \xi\rho + \mathds{1}$,
\begin{equation}
    \xi\big[\rho^>(-ih-V) + \rho^<(ih-V)\big]_{sr}\,\Phi_{j}[\hat d_r] = \big[-ih - V - 2\xi\rho V\big]_{sr}\,\Phi_{j}[\hat d_r].
    \label{eq:DSLR_GR_quad}
\end{equation}
The $V$ terms cancel against Eq.~\eqref{eq:DSLR_GR_MF}, and the sum is $-ih^{\rm MF}_{o,sx}\Phi_{j}[\hat d_x]$ with $h_o^{\rm MF} = h - i[\ell^{>,\rm MF} - \xi\ell^{<,\rm MF}]$.

\textit{Shift partitions.} Take the loop $(\hat d^\dagger_n,\hat d_p)$ and the probed block $\{\hat d^\dagger_m,\hat d_{s},\hat d_q\}$. In the BF string the probed block in normal order is $\hat d^\dagger_m\hat d_{s}\hat d_q$, with value $\Phi^c_{mjqs}$. Separating the loop takes four transpositions, so the BF value is $\rho^<_{pn}\Phi^c_{mjqs}$. Only the loop depends on the placement: it is $\rho^<_{pn}$ except in FB, which carries the excess $\xi\delta_{pn}$ (Step 2). With the four choices of the loop, the shift partitions give
\begin{equation*}
    4\,\wedge_{mnqp}\,\xi\delta_{pn}\,\Phi^c_{mjqs} = 2\xi V_{ur}\,\Phi^c_{ujrs},
\end{equation*}
after relabeling $(m,q)\to(u,r)$ and using $\wedge_{mnqn} = \tfrac12V_{mq}$. The quadratic probed block of all three operators gives $\xi\Phi^c_{ujrs}$ in both strings ($\hat d_{s}\hat d^\dagger_u\hat d_r$ needs one transposition to normal order, and $\hat d^\dagger_u\hat d_r\hat d_{s}$ is already normal ordered, with $\Phi^c_{ujsr} = \xi\Phi^c_{ujrs}$). Both strings carry the weight $-V_{ur}$, while the $h$ terms cancel, so the total is $-2\xi V_{ur}\Phi^c_{ujrs}$. The shift partitions and the branch-blind $V$ term cancel exactly, as in Step 3.

\textit{Cumulant partitions.} Take $\hat d_{s}$ contracted with $\hat d^\dagger_m$ and the probed block $\{\hat d^\dagger_n,\hat d_q,\hat d_p\}$, which holds both vertex annihilators. In the BF string $\hat d^\dagger_m\hat d^\dagger_n\hat d_{s}\hat d_q\hat d_p$, the pair gives $\rho^<_{sm}$. The probed block in normal order is $\hat d^\dagger_n\hat d_q\hat d_p$, with value $\Phi^c_{njpq}$. The rearrangement takes one transposition ($\hat d_{s}$ past $\hat d^\dagger_n$), so the BF value is $\xi\rho^<_{sm}\Phi^c_{njpq}$. The annihilating slot $z_2$ lies entirely inside the probed block and is blind. The value depends on the placement only through the contraction with $\hat d_{s}$, which by the sign-included rule is $\rho^>_{sm}$ for a forward creating slot (FF, FB) and $\rho^<_{sm}$ for a backward one (BB, BF). Grouping the placements by $z_1$,
\begin{equation*}
    \varpi_{\rm FF}+\varpi_{\rm FB} = -\tfrac{i}{2}\big[\mathcal{X}^F+\mathcal{X}^B\big](t_-) = \tfrac12(\wedge-\vee),\qquad
    \varpi_{\rm BB}+\varpi_{\rm BF} = +\tfrac{i}{2}\big[\mathcal{X}^F+\mathcal{X}^B\big](t_+) = -\tfrac12(\wedge-\vee),
\end{equation*}
by Eq.~\eqref{main-eq:XFBsum} of the main text. This is the collapse of Step 7 for the annihilating pair inside the correlation. With the two choices of the creator contracted with $\hat d_{s}$,
\begin{equation}
    \big[\partial_t\Phi_{j}[\hat d_{s}]\big]_{\rm cum} = 2\,\xi\,\tfrac12(\wedge-\vee)_{mnqp}\big(\rho^>-\rho^<\big)_{sm}\Phi^c_{njpq} = (\wedge-\vee)_{snqp}\,\Phi^c_{njpq} = [\wedge-\vee]_{slki}\,\Phi^c_{ljik},
    \label{eq:DSLR_GR_cum}
\end{equation}
after relabeling $(n,q,p)\to(l,k,i)$. The parts proportional to $\rho^<$ cancel between the branches. What survives is $\rho^>-\rho^< = \xi\delta$, which puts the vertex creator directly on the external index $s$: the commutator form of Eq.~\eqref{eq:DSLR_loss} and Eq.~\eqref{eq:DSLR_gain}.

Here the sum that appears is $\mathcal{X}^F+\mathcal{X}^B$, because the annihilating slot is the one inside the probed block. In Eq.~\eqref{eq:DSLR_I} the same term is written with the second branch-independent sum, $[\wedge-\vee] = i[\mathcal{X}^F+\bar{\mathcal{X}}^B]$, Eq.~\eqref{main-eq:XFBbarsum} of the main text. The two forms are equal, since $\mathcal{X}^F+\bar{\mathcal{X}}^B = -[\mathcal{X}^F+\mathcal{X}^B]$. The barred form matches Sec.~\ref{sec:TPPXRTDE}, where the history integral was obtained by integrating the second slot of $\mathcal{X}$. In the probed expansion there is only one kind of cumulant partition, the counterpart of the partitions of Step 3 with the annihilating pair inside $C_2$. The other kind, with both vertex creators inside the probed block, would need a probed block with two creators and three operators, which does not exist.

\textit{Result.} Adding Eqs.~\eqref{eq:DSLR_GR_MF}, \eqref{eq:DSLR_GR_quad} and \eqref{eq:DSLR_GR_cum}, the shift partitions cancelling the branch-blind $V$ term,
\begin{equation*}
    \partial_t\Phi_{j}[\hat d_{s}] = -ih^{\rm MF}_{o,sx}\,\Phi_{j}[\hat d_x] + [\wedge-\vee]_{slki}\,\Phi^c_{ljik},
\end{equation*}
which is Eq.~\eqref{eq:DSLR_GRexact} after multiplication by $-i$. The factors are as follows: $4\times\tfrac12\times\tfrac12 = 1$ for each mean-field rate, $2\times\tfrac12 = 1$ for the cumulant term, and the 2 of $I = 2[\mathcal{X}^F+\bar{\mathcal{X}}^B]\mathcal{F}$ is the 2 of $\Phi^c = -2i\mathcal{F}$.

The probed rules thus reproduce the exact $G^R$ equation with all signs and factors: the mean-field partitions on an annihilator leg give $-ih_o^{\rm MF}$, and a vertex slot inside the probed block is blind and collapses to a branch-independent sum, as a slot inside $C_2$ does. Both mechanisms return in the three-point equation of Step R4.

\paragraph{Step R4. The three-point equation and the closure.}
The equation of motion of the connected three-point function $\Phi^c$, and hence of $\mathcal{F}$, is where the RTDE of the DSL makes its single approximation. To state it precisely, we need the complete list of terms that the probed turning-point form Eq.~\eqref{eq:DSLR_TP} produces for $\hat O = \hat d^\dagger_{l}\hat d_b\hat d_a$, and we need to see which of them contain the connected five-operator function $\Phi^c_5$. This step draws up that list, drops the $\Phi^c_5$ terms by the closure Eq.~\eqref{eq:DSLR_closure}, and writes every surviving class in a generic form that displays its structure. The classes are evaluated in Steps R5--R10.

\textit{The strings.} With $\hat O = \hat d^\dagger_{l}\hat d_b\hat d_a$, Eq.~\eqref{eq:DSLR_TP} contains the seven-operator strings
\begin{equation}
\begin{aligned}
    \text{FF}:&\ \ \varpi_{\rm FF}\,\Phi_{j}\big[\hat d^\dagger_{l}\hat d_b\hat d_a\,\hat d^\dagger_m\hat d^\dagger_n\hat d_q\hat d_p\big], &\quad
    \text{FB}:&\ \ \varpi_{\rm FB}\,\Phi_{j}\big[\hat d_q\hat d_p\,\hat d^\dagger_{l}\hat d_b\hat d_a\,\hat d^\dagger_m\hat d^\dagger_n\big],\\
    \text{BB}:&\ \ \varpi_{\rm BB}\,\Phi_{j}\big[\hat d^\dagger_m\hat d^\dagger_n\hat d_q\hat d_p\,\hat d^\dagger_{l}\hat d_b\hat d_a\big], &\quad
    \text{BF}:&\ \ \varpi_{\rm BF}\,\Phi_{j}\big[\hat d^\dagger_m\hat d^\dagger_n\,\hat d^\dagger_{l}\hat d_b\hat d_a\,\hat d_q\hat d_p\big],
\end{aligned}
\label{eq:DSLR_3pt_strings}
\end{equation}
with the weights $\varpi_P$ (tensor indices $mnqp$) and the matrices $\rho^{\rm cr,an,lp}_P$ of Step 4. The quadratic part contributes $(-ih-V)_{ur}\Phi_{j}[\hat O\,\hat d^\dagger_u\hat d_r] + (ih-V)_{ur}\Phi_{j}[\hat d^\dagger_u\hat d_r\,\hat O]$.

\textit{The partitions.} Each string has three creators ($\hat d^\dagger_{l}$; $\hat d^\dagger_m$, $\hat d^\dagger_n$) and four annihilators ($\hat d_b$, $\hat d_a$; $\hat d_q$, $\hat d_p$). A partition has one probed block of one, three, five or seven operators, and equal-time blocks for the rest. The block structures are therefore seven; five plus a pair; three plus a $C_2$; three plus two pairs; one plus a $C_3$; one plus a $C_2$ and a pair; and one plus three pairs. We go through them in turn, using the branch-blind classes of Step R2.

\emph{Seven; three plus a $C_2$; one plus a $C_3$.} In each of these no vertex operator lies in an equal-time pair. They are branch-blind (classes (i), (iii), (iv) of Step R2) or unlinked, and cancel.

\emph{Five plus a pair.} If the pair joins $\hat d^\dagger_{l}$ to $\hat d_a$ or $\hat d_b$, the probed block holds the whole vertex and the partition is branch-blind (class (ii) of Step R2). Otherwise the pair contains a vertex operator, and the partition survives the cancellation but contains $\Phi^c_5$. These are the partitions removed by the closure; we return to them below.

\emph{Three plus two pairs.} Since $\hat d^\dagger_{l}$ is the only creator of $\hat O$, at least one pair contains a vertex operator, so these partitions are never branch-blind. We classify them by the probed block, which holds one creator and two annihilators. If its creator is $\hat d^\dagger_{l}$ and both annihilators are those of the vertex, the two vertex creators are contracted with $\hat d_a$ and $\hat d_b$; one whole vertex pair sits inside the probed block together with $\hat d^\dagger_{l}$. These are the \emph{particle--particle rung partitions} on $\mathcal{F}$. If its creator is $\hat d^\dagger_{l}$ and one annihilator is $\hat d_a$ or $\hat d_b$, the other a vertex annihilator, one vertex creator is contracted with the remaining annihilator of $\hat O$ and the other with the remaining vertex annihilator: the \emph{mean-field partitions} on the annihilation legs. If its creator is $\hat d^\dagger_{l}$ and the annihilators are $\hat d_a$ and $\hat d_b$, the vertex is closed on itself and the partition is unlinked. If its creator is a vertex creator and the annihilators are $\hat d_a$ and $\hat d_b$, then $\hat d^\dagger_{l}$ is contracted with a vertex annihilator and the other vertex creator with the other vertex annihilator: the \emph{mean-field partitions} on the creation leg $l$. If its creator is a vertex creator and one annihilator is $\hat d_a$ or $\hat d_b$, the other a vertex annihilator, the two remaining pairs either join $\hat d^\dagger_{l}$ to the remaining vertex annihilator and the other vertex creator to the remaining annihilator of $\hat O$ (the \emph{particle--hole rung partitions} on $\mathcal{F}$), or join $\hat d^\dagger_{l}$ to the remaining annihilator of $\hat O$ and close the vertex on itself (a contraction inside $\hat O$, see below). Finally, if its creator is a vertex creator and both annihilators are those of the vertex, $\hat d^\dagger_{l}$ is contracted with $\hat d_a$ or $\hat d_b$ (again a contraction inside $\hat O$).

\emph{One plus a $C_2$ and a pair.} If the probed operator is $\hat d_a$ or $\hat d_b$, the partition carries $\Phi_{j}[\hat d]$ times an equal-time partition of the rest; we return to these below. If the probed operator is a vertex annihilator, the pair decides the class. If it joins $\hat d^\dagger_{l}$ to the other vertex annihilator, the $C_2$ holds both vertex creators together with $\hat d_a$ and $\hat d_b$: the \emph{particle--particle $\mathcal{G}$-coupling}. If it joins a vertex creator to $\hat d_a$ or $\hat d_b$, the $C_2$ holds the other vertex creator, the other vertex annihilator, $\hat d^\dagger_{l}$ and the remaining annihilator of $\hat O$: the \emph{particle--hole $\mathcal{G}$-coupling}. If it closes the vertex on itself, the $C_2$ holds one vertex creator and the three operators of $\hat O$: we call these \emph{shift partitions}, as in Step 3. If it joins $\hat d^\dagger_{l}$ to $\hat d_a$ or $\hat d_b$, the partition is branch-blind (class (v) of Step R2).

\emph{One plus three pairs.} If the probed operator is a vertex annihilator and no pair lies inside $\hat O$, the pairs join $\hat d^\dagger_{l}$ to the other vertex annihilator and the two vertex creators to $\hat d_a$ and $\hat d_b$. These are the \emph{source partitions}. The remaining cases contain a contraction inside $\hat O$ or a probed annihilator of $\hat O$.

\emph{Hartree--Fock partitions.} The partitions set aside above have one of two features. Either they contain a contraction between $\hat d^\dagger_{l}$ and $\hat d_a$ or $\hat d_b$, so that they carry a factor $\rho$ of the Hartree--Fock part of Eq.~\eqref{eq:DSLR_cum}. Or the probed block is a single annihilator of $\hat O$, so that they carry the factor $\Phi_{j}[\hat d]$ of that Hartree--Fock part. We call both \emph{Hartree--Fock partitions}. Step R5 shows that they reproduce $\partial_t$ of the Hartree--Fock part of $\Phi_{j}[\hat d^\dagger_{l}\hat d_b\hat d_a]$, i.e.\ $\partial_t\rho\cdot\Phi_{j}[\hat d] + \rho\cdot\partial_t\Phi_{j}[\hat d]$.

\emph{The quadratic strings} contain five operators. Their partitions fall into the same classes: one-leg partitions, in which $\hat d^\dagger_u$ or $\hat d_r$ replaces a leg of $\hat O$ in the probed block (counterparts of the mean-field partitions); the branch-blind $V$ term, with $\hat d_r$ probed and $\hat d^\dagger_u$ in a $C_2$ with the three operators of $\hat O$ (it cancels the shift partitions); a probed block of five, dropped by the closure; and Hartree--Fock partitions.

Every partition falls into exactly one of these cases, so the list is complete.

\textit{The closure.} The partitions consisting of a probed block of five and a pair that contains a vertex operator are the only surviving terms with $\Phi^c_5$. They come in three kinds, according to whether the pair joins a vertex creator to $\hat d_a$ or $\hat d_b$, joins $\hat d^\dagger_{l}$ to a vertex annihilator, or closes the vertex on itself. After the one contraction, the remaining five operators form a probed string with two creators and three annihilators. Its decomposition Eq.~\eqref{eq:DSLR_5pt} contains the two-particle density matrix times $\Phi_{j}[\hat d]$, the products $\rho\,\Phi^c$, and $\Phi^c_5$. The first two are among the partitions listed above, and the last is this class. A typical dropped term, with $\hat d^\dagger_m$ contracted with $\hat d_a$, is
\begin{equation}
    \xi\sum_P\varpi_{P,mnqp}\,\big(\rho^{\rm cr}_P\big)_{am}\,\Phi^c_{5,nljpqb},
    \label{eq:DSLR_dropped}
\end{equation}
with BF sign $\xi$ and the probed block $\hat d^\dagger_n\hat d^\dagger_{l}\hat d_b\hat d_q\hat d_p$ in the BF normal order. The closure $\Phi^c_5 = 0$ removes all of them. Among them, the third kind (the vertex closed on itself, with the other five operators in $\Phi^c_5$) and the quadratic probed block of five are the $\Phi^c_5$ counterparts of the shift partitions and the branch-blind $V$ term, which cancel each other in the full equation. Dropping both together makes no additional approximation.

\textit{$C_3$ appears only in branch-blind partitions.} A $C_3$ block holds six operators, three creators and three annihilators. In a seven-operator string the only operator left over is the probed annihilator, so there is no equal-time pair. By the definition of Step R2, every partition containing $C_3$ is therefore branch-blind and cancels. The equal-time three-particle cumulant never enters the equation for $\Phi^c$. The closure $C_3 = 0$ of Sec.~\ref{sec:DSLhier} enters the RTDE only through the input $\tilde{\mathcal{G}}$, as anticipated in Step R0.

\textit{Generic forms of the surviving classes.} With the sign-included leg rule, every surviving partition is its BF sign times its pair values $\rho^{\rm cr}_P$, $\rho^{\rm an}_P$, $\rho^{\rm lp}_P$, times its equal-time block ($C_2$, in BF normal order) and its probed block, summed over the placements with the weights $\varpi_P$. The BF string is $\hat d^\dagger_m\hat d^\dagger_n\hat d^\dagger_{l}\hat d_b\hat d_a\hat d_q\hat d_p$, and the probed block is written last.

As a worked count, take the particle--hole partition with the pairs $(\hat d^\dagger_{l},\hat d_p)$, $(\hat d^\dagger_n,\hat d_b)$ and the probed block $\{\hat d^\dagger_m,\hat d_a,\hat d_q\}$. We move $\hat d^\dagger_{l}$ to the front past $\hat d^\dagger_n,\hat d^\dagger_m$ (two transpositions), and $\hat d_p$ next to it past $\hat d_q,\hat d_a,\hat d_b,\hat d^\dagger_n,\hat d^\dagger_m$ (five). Then $\hat d^\dagger_m$ goes to the right past $\hat d^\dagger_n,\hat d_b$ (two). This reaches $(\hat d^\dagger_{l}\hat d_p)(\hat d^\dagger_n\hat d_b)(\hat d^\dagger_m\hat d_a\hat d_q)$, with the probed block in normal order and value $\Phi^c_{mjqa}$. Nine transpositions give the BF sign $\xi$.

Here $\varpi_P$ carries the tensor indices $mnqp$ of the vertex, and $[\partial_t\Phi_{j}]_X$ denotes the contribution of class $X$ to $\partial_t\Phi_{j}[\hat d^\dagger_{l}\hat d_b\hat d_a]$ (index structure $lab$, probe $j$). The multiplicity counts the equal choices of vertex operators; they are equal because $\mathcal{X}_{mnqp} = \xi\mathcal{X}_{nmqp} = \xi\mathcal{X}_{mnpq}$ compensates the change of the sign $\xi^{P_\pi}$, as in Step 4. The prefactor of each form is its multiplicity times its BF sign, both listed beside it. The source partitions (which vertex annihilator is probed, which vertex creator goes to $\hat d_a$) are
\begin{equation}
    {}[\partial_t\Phi_{j}]_{\rm S} = 4\xi\sum_P\varpi_P\,\big(\rho^{\rm an}_P\big)_{pl}\big(\rho^{\rm cr}_P\big)_{am}\big(\rho^{\rm cr}_P\big)_{bn}\,\Phi_{j}[\hat d_q]
    \qquad(\text{mult.\ }4,\ \text{BF sign }\xi).
    \label{eq:DSLR_S_gen}
\end{equation}
The $\mathcal{G}$-couplings all have the probed vertex annihilator $\Phi_{j}[\hat d_q]$. In the particle--hole ones a vertex creator is contracted with $\hat d_b$ or $\hat d_a$:
\begin{equation}
\begin{aligned}
    {}[\partial_t\Phi_{j}]_{\mathcal{G},\rm pp} &= 2\xi\sum_P\varpi_P\,\big(\rho^{\rm an}_P\big)_{pl}\,C_{2,abmn}\,\Phi_{j}[\hat d_q] &&(\text{mult.\ }2,\ \text{BF sign }\xi),\\
    {}[\partial_t\Phi_{j}]_{\mathcal{G},{\rm ph},b} &= 4\xi\sum_P\varpi_P\,\big(\rho^{\rm cr}_P\big)_{bm}\,C_{2,panl}\,\Phi_{j}[\hat d_q] &&(\text{mult.\ }4,\ \text{BF sign }\xi),\\
    {}[\partial_t\Phi_{j}]_{\mathcal{G},{\rm ph},a} &= 4\sum_P\varpi_P\,\big(\rho^{\rm cr}_P\big)_{am}\,C_{2,pbnl}\,\Phi_{j}[\hat d_q] &&(\text{mult.\ }4,\ \text{BF sign }{+1}),\\
    {}[\partial_t\Phi_{j}]_{\rm shift} &= 4\sum_P\varpi_P\,\big(\rho^{\rm lp}_P\big)_{pn}\,C_{2,abml}\,\Phi_{j}[\hat d_q] &&(\text{mult.\ }4,\ \text{BF sign }{+1}).
\end{aligned}
\label{eq:DSLR_G_gen}
\end{equation}
In the $\mathcal{F}$ partitions, the particle--hole rung has $\hat d^\dagger_{l}$ contracted with a vertex annihilator and a vertex creator with $\hat d_a$ or $\hat d_b$, and the mean-field partitions sit on the legs $a$, $b$, $l$:
\begin{equation}
\begin{aligned}
    {}[\partial_t\Phi_{j}]_{\mathcal{F},\rm pp} &= 2\sum_P\varpi_P\,\big(\rho^{\rm cr}_P\big)_{am}\big(\rho^{\rm cr}_P\big)_{bn}\,\Phi^c_{ljpq} &&(\text{mult.\ }2,\ \text{BF sign }{+1}),\\
    {}[\partial_t\Phi_{j}]_{\mathcal{F},{\rm ph},a} &= 4\sum_P\varpi_P\,\big(\rho^{\rm an}_P\big)_{pl}\big(\rho^{\rm cr}_P\big)_{an}\,\Phi^c_{mjqb} &&(\text{mult.\ }4,\ \text{BF sign }{+1}),\\
    {}[\partial_t\Phi_{j}]_{\mathcal{F},{\rm ph},b} &= 4\xi\sum_P\varpi_P\,\big(\rho^{\rm an}_P\big)_{pl}\big(\rho^{\rm cr}_P\big)_{bn}\,\Phi^c_{mjqa} &&(\text{mult.\ }4,\ \text{BF sign }\xi),\\
    {}[\partial_t\Phi_{j}]_{\mathcal{F},{\rm MF},a} &= 4\sum_P\varpi_P\,\big(\rho^{\rm cr}_P\big)_{am}\big(\rho^{\rm lp}_P\big)_{pn}\,\Phi^c_{ljqb} &&(\text{mult.\ }4,\ \text{BF sign }{+1}),\\
    {}[\partial_t\Phi_{j}]_{\mathcal{F},{\rm MF},b} &= 4\xi\sum_P\varpi_P\,\big(\rho^{\rm cr}_P\big)_{bm}\big(\rho^{\rm lp}_P\big)_{pn}\,\Phi^c_{ljqa} &&(\text{mult.\ }4,\ \text{BF sign }\xi),\\
    {}[\partial_t\Phi_{j}]_{\mathcal{F},{\rm MF},l} &= 4\sum_P\varpi_P\,\big(\rho^{\rm an}_P\big)_{ql}\big(\rho^{\rm lp}_P\big)_{pn}\,\Phi^c_{mjab} &&(\text{mult.\ }4,\ \text{BF sign }{+1}).
\end{aligned}
\label{eq:DSLR_F_gen}
\end{equation}
Two representatives of the Hartree--Fock partitions show the structure that Step R5 removes. The first has $\hat d^\dagger_{l}$ contracted with $\hat d_a$, $\hat d^\dagger_n$ with $\hat d_b$, and the probed block $\{\hat d^\dagger_m,\hat d_q,\hat d_p\}$. It reads $\xi\sum_P\varpi_P\,\rho_{al}(\rho^{\rm cr}_P)_{bn}\Phi^c_{mjpq}$, which is $\rho_{al}$ times a cumulant partition of Step R3. The second has $\hat d^\dagger_{l}$ contracted with $\hat d_b$ and a loop, and reads $\sum_P\varpi_P\,\rho_{bl}(\rho^{\rm lp}_P)_{pn}\Phi^c_{mjqa}$, which is $\rho_{bl}$ times a shift partition of Step R3.

In each class the placement enters through the pairs alone. In the particle--particle classes one vertex slot lies entirely inside a block and is blind. In the particle--hole classes each slot has exactly one pair, and no slot is blind.

\textit{The particle--hole attachments.} In the particle--hole $\mathcal{F}$ partitions the vertex contracts $\hat d^\dagger_{l}$ and one annihilator of $\hat O$. In the particle--hole $\mathcal{G}$-couplings it contracts one annihilator of $\hat O$ while the probe sits on a vertex annihilator. Since $\hat d_b\hat d_a = \xi\hat d_a\hat d_b$, the attachment to $\hat d_b$ is $\xi$ times the image of the attachment to $\hat d_a$ under $a\leftrightarrow b$, as in Step 9. One attachment of each pair gives the unit part of $(1+\xi\mathbb{P}_{ab})$: the particle--hole $\mathcal{F}$ partitions with $\hat d_a$, and the $\mathcal{G}$-couplings with $\hat d_b$. The asymmetry comes from the index layout. In the m$GW$ chain, $\tilde{\mathcal{F}}^W_{abjl}$ of Sec.~\ref{sec:GWRTDE}, with the identification $\tilde{\mathcal{F}}_{ablj}\leftrightarrow\tilde{\mathcal{F}}^W_{abjl}$ of Steps R7 and R10, the legs $(a,l)$ form the outer face and $b$ sits with the probe in the transfer face $(b,j)$. The $\mathcal{F}$ partition of the unit part puts the rung on the outer face (the vertex contracts $\hat d^\dagger_{l}$ and $\hat d_a$), like the kernel $2\mathfrak{h}^W_{acdl}\tilde{\mathcal{F}}^W_{dbjc}$, while the $\mathcal{G}$-coupling of the unit part keeps $(a,l)$ inside the correlator, $\tilde{\mathcal{G}}_{ayxl}$, and attaches the vertex to the leg $b$, like $2i\tilde{\mathcal{G}}^W_{aefl}[\vee-\wedge]_{fbie}$. These attachments form the unit part of the particle--hole rung, and Steps R7 and R10 show that they reproduce the m$GW$ memory terms of Eq.~\eqref{eq:GWRTDE_final_J}. Their $\xi \mathbb{P}_{ab}$ images form the $\xi\mathbb{P}_{ab}$ part, as in Step 9.

With $\Phi^c_5 = 0$, the time derivative of $\Phi_{j}[\hat d^\dagger_{l}\hat d_b\hat d_a]$ is therefore exactly the sum of the source, $\mathcal{G}$-coupling, $\mathcal{F}$, Hartree--Fock and shift partitions, Eqs.~\eqref{eq:DSLR_S_gen}--\eqref{eq:DSLR_F_gen}, and the closure removes nothing else. Step R5 removes the Hartree--Fock partitions and cancels the shift partitions, and Steps R6--R10 evaluate the remaining classes.

\paragraph{Step R5. Subtracting the Hartree--Fock part.}
The quantity we want to propagate is the connected part of the three-point function, Eq.~\eqref{eq:DSLR_cum},
\begin{equation*}
    \Phi^c_{ljab} = \Phi_{j}[\hat d^\dagger_{l}\hat d_b\hat d_a] - \rho_{bl}\,\Phi_{j}[\hat d_a] - \xi\,\rho_{al}\,\Phi_{j}[\hat d_b].
\end{equation*}
Its equation of motion is therefore $\partial_t\Phi_{j}[\hat d^\dagger_{l}\hat d_b\hat d_a]$ from Step R4 minus the time derivative of the Hartree--Fock part. The latter follows from the product rule,
\begin{equation}
    \partial_t\big(\rho_{bl}\,\Phi_{j}[\hat d_a] + \xi\rho_{al}\,\Phi_{j}[\hat d_b]\big) = \rho_{bl}\,\partial_t\Phi_{j}[\hat d_a] + \xi\rho_{al}\,\partial_t\Phi_{j}[\hat d_b] + \partial_t\rho_{bl}\,\Phi_{j}[\hat d_a] + \xi\,\partial_t\rho_{al}\,\Phi_{j}[\hat d_b],
    \label{eq:DSLR_HFprod}
\end{equation}
with $\partial_t\rho$ given by Eq.~\eqref{eq:DSL_rho_total} and $\partial_t\Phi_{j}[\hat d_{s}] = -ih^{\rm MF}_{o,sx}\Phi_{j}[\hat d_x] + [\wedge-\vee]_{slki}\Phi^c_{ljik}$ given by Step R3. Both of these were obtained as complete sums of linked partitions (Steps 3 and R3), and neither involves an approximation: $\Phi^c_5$ never occurs in Step R3, and $C_3$ occurs in Step 3 only in a branch-blind partition. The subtraction is therefore exact, and the closure Eq.~\eqref{eq:DSLR_closure} acts only on what remains. We will show that Eq.~\eqref{eq:DSLR_HFprod} removes exactly the Hartree--Fock partitions of Step R4 and nothing else.

Recall that a Hartree--Fock partition of Step R4 either contains one of the pairs $(\hat d^\dagger_{l},\hat d_b)$, $(\hat d^\dagger_{l},\hat d_a)$, or has a single annihilator of $\hat O = \hat d^\dagger_{l}\hat d_b\hat d_a$ as its probed block. A linked partition cannot do both: if $\hat d^\dagger_{l}$ is paired with one annihilator of $\hat O$ and the other is probed alone, the vertex is left contracted only with itself. Since $\hat O$ has a single creator, it also cannot contain both pairs. The Hartree--Fock partitions thus fall into four disjoint sets, which we now match onto the four terms of Eq.~\eqref{eq:DSLR_HFprod}.

\textit{A pair inside $\hat O$.} Take a linked partition containing $(\hat d^\dagger_{l},\hat d_b)$. Removing this pair leaves the vertex (or one-body) operators together with $\hat d_a$, standing in exactly the order of the corresponding Step R3 string with $\hat d_{s}\to\hat d_a$, in every placement. Conversely, every linked partition of a Step R3 string extends uniquely to one of Step R4 by adding the pair back, and the weights $\varpi_P$ are the same. The pair itself has its creator on the left and gives $\rho_{bl}$ in every placement. To factor it out we make its two operators adjacent inside $\hat O$ and move the adjacent pair to the front, which costs no sign. The pair $(\hat d^\dagger_{l},\hat d_b)$ is already adjacent, while for $(\hat d^\dagger_{l},\hat d_a)$ we must first move $\hat d_a$ past $\hat d_b$, at a cost of $\xi$. The partitions with a pair inside $\hat O$ therefore sum to
\begin{equation*}
    \rho_{bl}\,\partial_t\Phi_{j}[\hat d_a] + \xi\rho_{al}\,\partial_t\Phi_{j}[\hat d_b],
\end{equation*}
the first two terms of Eq.~\eqref{eq:DSLR_HFprod}.

\textit{A probed annihilator of $\hat O$.} Now take a linked partition in which $\hat d_a$ alone is probed. By the probed Wick rule Eq.~\eqref{eq:DSLR_Wick}, its value is $\Phi_{j}[\hat d_a]$ times the equal-time value of the remaining operators, times the sign of moving $\hat d_a$ to the end of the string. That move crosses four vertex operators in FF, two in FB and BF, none in BB, and two or none in the two quadratic strings, so the sign is always $+1$. What is left is the Step 3 string of the same placement with $\hat d^\dagger_j\hat d_s\to\hat d^\dagger_{l}\hat d_b$. For $\hat d_b$ probed alone we first write $\hat d_b\hat d_a = \xi\hat d_a\hat d_b$ and argue in the same way. These partitions therefore sum to
\begin{equation*}
    \partial_t\rho_{bl}\,\Phi_{j}[\hat d_a] + \xi\,\partial_t\rho_{al}\,\Phi_{j}[\hat d_b],
\end{equation*}
the last two terms of Eq.~\eqref{eq:DSLR_HFprod}.

Under these two correspondences the classes map onto each other in parallel. With a pair of $\hat O$ attached, the cumulant, shift, mean-field and quadratic partitions of Step R3 become the collision-type, shift-type, mean-field-type and quadratic Hartree--Fock partitions of Step R4. With $\Phi_{j}[\hat d]$ attached, the classes of Step 3 become the partitions with a single probed annihilator of $\hat O$. Branch-blind partitions map onto branch-blind partitions and cancel on both sides.

As an explicit check of the signs, take the collision-type representative of Step R4, with pairs $(\hat d^\dagger_{l},\hat d_a)$, $(\hat d^\dagger_n,\hat d_b)$ and probed block $\{\hat d^\dagger_m,\hat d_q,\hat d_p\}$. In the BF string $\hat d^\dagger_m\hat d^\dagger_n\hat d^\dagger_{l}\hat d_b\hat d_a\hat d_q\hat d_p$ we move $\hat d_a$ past $\hat d_b$ (one transposition), move the pair $(\hat d^\dagger_{l}\hat d_a)$ to the front (no sign), and move $\hat d^\dagger_m$ past $\hat d^\dagger_n$ and $\hat d_b$ (two transpositions). The BF sign is $\xi$, and the value is $\xi\sum_P\varpi_P\,\rho_{al}(\rho^{\rm cr}_P)_{bn}\Phi^c_{mjpq}$, as listed in Step R4. On the other side, the pair $(\hat d^\dagger_{l},\hat d_a)$ carries the sign $\xi$, and the remainder is the Step R3 BF string $\hat d^\dagger_m\hat d^\dagger_n\hat d_b\hat d_q\hat d_p$, whose value $(\rho^{\rm cr}_P)_{bn}\Phi^c_{mjpq}$ comes with two transpositions and hence a plus sign. The product reproduces the representative. Summing over the choice of vertex creator and the placements, Eq.~\eqref{eq:DSLR_GR_cum} with $s = b$ gives $\xi\rho_{al}[\wedge-\vee]_{bxyz}\Phi^c_{xjzy}$, which is precisely the cumulant part of $\xi\rho_{al}\,\partial_t\Phi_{j}[\hat d_b]$. The shift-type representative $\sum_P\varpi_P\,\rho_{bl}(\rho^{\rm lp}_P)_{pn}\Phi^c_{mjqa}$ works the same way, with the pair sign $+1$ and the Step R3 BF sign $+1$ (four transpositions). All other Hartree--Fock partitions follow from these two by relabeling the vertex operators, which is compensated by the transposition (anti)symmetry of $\mathcal{X}$.

\textit{The shift partitions.} Shift partitions appear in three places. Those attached to a pair of $\hat O$ are $\rho$ times the shift partitions of Step R3, and those attached to a probed annihilator of $\hat O$ are $\Phi_{j}[\hat d]$ times the shift partitions of Step 3. Both cancel against the corresponding quadratic terms, exactly as they did in Steps R3 and 3, and are removed with the Hartree--Fock part. The remaining shift partitions of Eq.~\eqref{eq:DSLR_G_gen}, with the probe on a vertex annihilator and no pair inside $\hat O$, are not Hartree--Fock partitions and survive the subtraction. We show directly that they too cancel. Only the loop $(\rho^{\rm lp}_P)_{pn}$ depends on the placement: it is $\rho^<_{pn}$ in FF, BB and BF, and $\rho^>_{pn} = \rho^<_{pn} + \xi\delta_{pn}$ in FB. Since the placement weights sum to zero, Eq.~\eqref{eq:DSL_blindsum}, only the FB weight times the excess $\xi\delta_{pn}$ survives, and with $\wedge_{mnqn} = \tfrac12V_{mq}$,
\begin{equation*}
    {}[\partial_t\Phi_{j}]_{\rm shift} = 4\,\wedge_{mnqp}\,\xi\delta_{pn}\,C_{2,abml}\,\Phi_{j}[\hat d_q] = 2\xi\,V_{ur}\,C_{2,abul}\,\Phi_{j}[\hat d_r].
\end{equation*}
Its partner is the quadratic partition in which $\hat d_r$ is probed and $\hat d^\dagger_u$ forms a $C_2$ with the three operators of $\hat O$. Bringing $\hat d^\dagger_u$ (or $\hat d_r$) past the three operators of $\hat O$ costs $\xi$ in either quadratic string, the $h$ terms cancel, and
\begin{equation*}
    \xi\big[(-ih-V) + (ih-V)\big]_{ur}\,C_{2,abul}\,\Phi_{j}[\hat d_r] = -2\xi\,V_{ur}\,C_{2,abul}\,\Phi_{j}[\hat d_r].
\end{equation*}
The two cancel exactly, and neither enters the equation for $\Phi^c$.

\textit{Result.} What remains after the subtraction are the linked partitions in which $\hat d^\dagger_{l}$ is not contracted with an annihilator of $\hat O$ and the probe does not sit on an annihilator of $\hat O$ alone. With $\Phi^c_5 = 0$, these are the source partitions Eq.~\eqref{eq:DSLR_S_gen}, the $\mathcal{G}$-couplings of Eq.~\eqref{eq:DSLR_G_gen}, the $\mathcal{F}$ partitions Eq.~\eqref{eq:DSLR_F_gen}, and the quadratic one-leg partitions:
\begin{equation}
\begin{aligned}
    \partial_t\Phi^c_{ljab}\big|_{\Phi^c_5=0} ={}& [\partial_t\Phi_{j}]_{\rm S} + [\partial_t\Phi_{j}]_{\mathcal{G},\rm pp} + [\partial_t\Phi_{j}]_{\mathcal{G},{\rm ph},a} + [\partial_t\Phi_{j}]_{\mathcal{G},{\rm ph},b} + [\partial_t\Phi_{j}]_{\mathcal{F},\rm pp}\\
    &+ [\partial_t\Phi_{j}]_{\mathcal{F},{\rm ph},a} + [\partial_t\Phi_{j}]_{\mathcal{F},{\rm ph},b} + [\partial_t\Phi_{j}]_{\rm MF},
\end{aligned}
\label{eq:DSLR_Phic_classes}
\end{equation}
where $[\partial_t\Phi_{j}]_{\rm MF}$ collects the mean-field partitions on the legs $a$, $b$ and $l$ together with the quadratic one-leg partitions. Finally, with $\Phi^c = -2i\mathcal{F}$, Eq.~\eqref{eq:DSLR_FPhi}, and writing $\tilde{\mathcal{F}}$ under the closure, we multiply by $\tfrac{i}{2}$ to obtain
\begin{equation}
\begin{aligned}
    \partial_t\tilde{\mathcal{F}}_{ablj} = \frac{i}{2}\Big\{&[\partial_t\Phi_{j}]_{\rm S} + [\partial_t\Phi_{j}]_{\mathcal{G},\rm pp} + [\partial_t\Phi_{j}]_{\mathcal{G},{\rm ph},a} + [\partial_t\Phi_{j}]_{\mathcal{G},{\rm ph},b} + [\partial_t\Phi_{j}]_{\mathcal{F},\rm pp}\\
    &+ [\partial_t\Phi_{j}]_{\mathcal{F},{\rm ph},a} + [\partial_t\Phi_{j}]_{\mathcal{F},{\rm ph},b} + [\partial_t\Phi_{j}]_{\rm MF}\Big\}.
\end{aligned}
\label{eq:DSLR_Ftilde_classes}
\end{equation}
Each bracket is to be evaluated with $\Phi^c = -2i\tilde{\mathcal{F}}$ in its probed block, $\Phi_{j}[\hat d_q] = iG^R_{qj}$, and $C_2 = 2i\xi\tilde{\mathcal{G}}$. In the $\mathcal{F}$ partitions the prefactors combine to $\tfrac{i}{2}(-2i) = 1$, so they keep the coefficients of Eq.~\eqref{eq:DSLR_F_gen} with $\Phi^c\to\tilde{\mathcal{F}}$. In the source they combine to $\tfrac{i}{2}\cdot i = -\tfrac12$, and in the $\mathcal{G}$-couplings to $\tfrac{i}{2}\cdot2i\xi\cdot i = -i\xi$, giving
\begin{equation*}
\begin{aligned}
    \tfrac{i}{2}[\partial_t\Phi_{j}]_{\rm S} &= -2\xi\sum_P\varpi_P\,\big(\rho^{\rm an}_P\big)_{pl}\big(\rho^{\rm cr}_P\big)_{am}\big(\rho^{\rm cr}_P\big)_{bn}\,G^R_{qj},\\
    \tfrac{i}{2}[\partial_t\Phi_{j}]_{\mathcal{G},\rm pp} &= -2i\sum_P\varpi_P\,\big(\rho^{\rm an}_P\big)_{pl}\,\tilde{\mathcal{G}}_{abmn}\,G^R_{qj},\\
    \tfrac{i}{2}[\partial_t\Phi_{j}]_{\mathcal{G},{\rm ph},b} &= -4i\sum_P\varpi_P\,\big(\rho^{\rm cr}_P\big)_{bm}\,\tilde{\mathcal{G}}_{panl}\,G^R_{qj},\\
    \tfrac{i}{2}[\partial_t\Phi_{j}]_{\mathcal{G},{\rm ph},a} &= -4i\xi\sum_P\varpi_P\,\big(\rho^{\rm cr}_P\big)_{am}\,\tilde{\mathcal{G}}_{pbnl}\,G^R_{qj}.
\end{aligned}
\end{equation*}
The equal-time inputs $\rho$ and $\tilde{\mathcal{G}}$ are those of the DSL equations of Sec.~\ref{sec:DSLhier}. Equation~\eqref{eq:DSLR_Ftilde_classes} is the equation that Steps R6--R10 evaluate term by term: the source in Step R6, the $\mathcal{G}$-couplings in Step R7, the particle--particle rung in Step R8, the mean-field drift in Step R9, and the particle--hole rung in Step R10.

\paragraph{Step R6. RTDE source terms.}
The source partitions are the only terms of Eq.~\eqref{eq:DSLR_Ftilde_classes} that contain neither $\tilde{\mathcal{F}}$ nor $\tilde{\mathcal{G}}$: the vertex is contracted with all three operators of $\hat O$ by equal-time pairs, and its remaining annihilator is probed. They are therefore the terms that drive $\tilde{\mathcal{F}}$ away from its retarded initial value $\tilde{\mathcal{F}}(t',t') = 0$; every other term of Eq.~\eqref{eq:DSLR_Ftilde_classes} is linear in a correlator. In the particle--particle RTDE of Sec.~\ref{sec:TPPXRTDE} the source came from the $\int$ term of $\partial_t\mathcal{F}^{pp}$, and in Sec.~\ref{sec:GWRTDE} from that of $\partial_t\mathcal{F}^W$. We show that the DSL source is the source line of Eq.~\eqref{eq:TPP_RTDE_FINALEOM} and relate it to the m$GW$ source of Eq.~\eqref{eq:GWRTDE_final_J}. The derivation follows Step 6. The difference is that $\hat O = \hat d^\dagger_{l}\hat d_b\hat d_a$ has one creator, where the $\hat O$ of Step 6 had two: the second vertex annihilator, which in Step 6 was contracted with the second creator of $\hat O$, is now the probed block.

\textit{The four placements.} The source partitions were listed in Eq.~\eqref{eq:DSLR_S_gen} of Step R4,
\begin{equation*}
    {}[\partial_t\Phi_{j}]_{\rm S} = 4\xi\sum_P\varpi_P\,\big(\rho^{\rm an}_P\big)_{pl}\big(\rho^{\rm cr}_P\big)_{am}\big(\rho^{\rm cr}_P\big)_{bn}\,\Phi_{j}[\hat d_q].
\end{equation*}
The vertex creators $\hat d^\dagger_m$, $\hat d^\dagger_n$ are contracted with $\hat d_a$, $\hat d_b$, the vertex annihilator $\hat d_p$ with $\hat d^\dagger_{l}$, and $\hat d_q$ is probed. The prefactor $4\xi$ is the multiplicity times the BF sign. The sign follows from the BF string $\hat d^\dagger_m\hat d^\dagger_n\hat d^\dagger_{l}\hat d_b\hat d_a\hat d_q\hat d_p$: moving $\hat d_a$ to the left past $\hat d_b$, $\hat d^\dagger_{l}$, $\hat d^\dagger_n$ (three transpositions), $\hat d_b$ past $\hat d^\dagger_{l}$ (one) and $\hat d_p$ past $\hat d_q$ (one) gives $(\hat d^\dagger_m\hat d_a)(\hat d^\dagger_n\hat d_b)(\hat d^\dagger_{l}\hat d_p)(\hat d_q)$, with the probed block last. Five transpositions give the BF sign $\xi$. The multiplicity counts two choices: which vertex annihilator is probed ($\hat d_q$ or $\hat d_p$), and which vertex creator is contracted with $\hat d_a$ ($\hat d^\dagger_m$ or $\hat d^\dagger_n$). Exchanging the roles of $\hat d_q$ and $\hat d_p$ changes the rearranging permutation by one transposition, a factor $\xi$; relabeling the summation indices $q\leftrightarrow p$ then restores the original form at the cost of the graded exchange $\mathcal{X}_{mnpq} = \xi\mathcal{X}_{mnqp}$ of the weight, a second factor $\xi$, and $\xi^2 = 1$. The exchange $\hat d^\dagger_m\leftrightarrow\hat d^\dagger_n$ works in the same way with $\mathcal{X}_{nmqp} = \xi\mathcal{X}_{mnqp}$. The four choices are therefore equal.

By Eq.~\eqref{eq:DSLR_Ftilde_classes}, the source contribution to $\partial_t\tilde{\mathcal{F}}_{ablj}$ is $\tfrac{i}{2}$ times $[\partial_t\Phi_{j}]_{\rm S}$, with the probed block $\Phi_{j}[\hat d_q] = iG^R_{qj}$:
\begin{equation}
\begin{aligned}
    \big[\partial_t\tilde{\mathcal{F}}_{ablj}\big]_{\rm S} &= \frac{i}{2}\cdot4\xi\sum_P\varpi_{P,mnqp}\,\big(\rho^{\rm an}_P\big)_{pl}\big(\rho^{\rm cr}_P\big)_{am}\big(\rho^{\rm cr}_P\big)_{bn}\cdot iG^R_{qj}\\
    &= -2\xi\sum_P\varpi_{P,mnqp}\,\big(\rho^{\rm an}_P\big)_{pl}\big(\rho^{\rm cr}_P\big)_{am}\big(\rho^{\rm cr}_P\big)_{bn}\,G^R_{qj}.
\end{aligned}
    \label{eq:DSLR_S_start}
\end{equation}
The placement weights $\varpi_P$ are those abbreviated in Step 4, in the form of the third column of the table of Step 1: $\varpi_{\rm FF} = -\tfrac{i}{2}\mathcal{X}^F(t_-)$, $\varpi_{\rm FB} = -\tfrac{i}{2}\mathcal{X}^B(t_-)$, $\varpi_{\rm BB} = +\tfrac{i}{2}\mathcal{X}^F(t_+)$ and $\varpi_{\rm BF} = +\tfrac{i}{2}\mathcal{X}^B(t_+)$. The prefactor of Eq.~\eqref{eq:DSLR_S_start} turns them into
\begin{equation*}
    -2\xi\cdot\Big(\mp\frac{i}{2}\Big)\mathcal{X}^{F/B}(t_\mp) = \pm\, i\xi\,\mathcal{X}^{F/B}(t_\mp).
\end{equation*}
The pair matrices are those of the table of Step 4 (the rows of the sign-included leg rule Eq.~\eqref{eq:DSL_signrule}): $\rho^{\rm cr}_P = \rho^>$ when the creating slot is on the forward branch (FF, FB) and $\rho^<$ when it is on the backward branch (BB, BF), and $\rho^{\rm an}_P = \rho^<$ when the annihilating slot is on the forward branch (FF, BF) and $\rho^>$ when it is on the backward branch (FB, BB). The four placements are therefore, in the order FF, FB, BB, BF,
\begin{equation}
\begin{aligned}
    \big[\partial_t\tilde{\mathcal{F}}_{ablj}\big]_{\rm S} = i\xi\Big[&\mathcal{X}^F_{mnqp}(t_-)\,\rho^<_{pl}\,\rho^>_{am}\rho^>_{bn} + \mathcal{X}^B_{mnqp}(t_-)\,\rho^>_{pl}\,\rho^>_{am}\rho^>_{bn}\\
    &- \mathcal{X}^F_{mnqp}(t_+)\,\rho^>_{pl}\,\rho^<_{am}\rho^<_{bn} - \mathcal{X}^B_{mnqp}(t_+)\,\rho^<_{pl}\,\rho^<_{am}\rho^<_{bn}\Big]G^R_{qj}.
\end{aligned}
\label{eq:DSLR_S_rows}
\end{equation}
As in Eq.~\eqref{eq:DSL_S_rows}, the two contractions of the creating slot carry the same component, fixed by the branch of $z_1$, and the contraction $\rho_{pl}$ of the annihilating slot is fixed by the branch of $z_2$. No slot is blind: both slots carry an equal-time pair.

\textit{The pair tensors.} With $\mathfrak{L}^\gtrless_{slab} = \rho^\gtrless_{sb}\rho^\gtrless_{la}$ of the main text, the two contractions of the creating slot form a pair tensor,
\begin{equation*}
    \rho^\gtrless_{am}\rho^\gtrless_{bn} = \mathfrak{L}^\gtrless_{abnm}.
\end{equation*}
We rename the summation indices $(m,n,q,p)\to(c,d,i,k)$, so that $\mathfrak{L}^\gtrless_{abnm}\to\mathfrak{L}^\gtrless_{abdc}$, $\rho_{pl}\to\rho_{kl}$ and $G^R_{qj}\to G^R_{ij}$, and insert Eqs.~\eqref{main-eq:XF} and \eqref{main-eq:XB} of the main text, $\mathcal{X}^F(t_\mp) = \mp i(\wedge+\vee)$, $\mathcal{X}^B(t_-) = 2i\wedge$, $\mathcal{X}^B(t_+) = -2i\vee$. The four coefficients become
\begin{equation*}
\begin{gathered}
    i\xi\,\mathcal{X}^F(t_-) = \xi(\wedge+\vee),\qquad
    i\xi\,\mathcal{X}^B(t_-) = -2\xi\wedge,\\
    -i\xi\,\mathcal{X}^F(t_+) = \xi(\wedge+\vee),\qquad
    -i\xi\,\mathcal{X}^B(t_+) = -2\xi\vee,
\end{gathered}
\end{equation*}
and Eq.~\eqref{eq:DSLR_S_rows} reads
\begin{equation}
\begin{aligned}
    \big[\partial_t\tilde{\mathcal{F}}_{ablj}\big]_{\rm S} = \xi\Big\{&(\wedge+\vee)_{cdik}\big[\rho^<_{kl}\mathfrak{L}^>_{abdc} + \rho^>_{kl}\mathfrak{L}^<_{abdc}\big]\\
    &- 2\wedge_{cdik}\,\rho^>_{kl}\mathfrak{L}^>_{abdc} - 2\vee_{cdik}\,\rho^<_{kl}\mathfrak{L}^<_{abdc}\Big\}G^R_{ij}.
\end{aligned}
    \label{eq:DSLR_S_L}
\end{equation}
The placements FF and BB, which combine into the anticommutator of Eq.~\eqref{eq:DSL_TP}, give the mixed products, in which the contraction with $\hat d^\dagger_{l}$ has the opposite component from the pair tensor. The recycling placements FB (gain) and BF (loss) of Step 1 give the products with a single component throughout.

\textit{The collapsed form.} We split Eq.~\eqref{eq:DSLR_S_L} into its loss and gain terms and use the equal-time identity $\rho^> - \rho^< = \xi\mathds{1}$ once in each. The loss terms give
\begin{equation*}
\begin{aligned}
    &\xi\vee_{cdik}\big[\rho^<_{kl}\mathfrak{L}^>_{abdc} + \rho^>_{kl}\mathfrak{L}^<_{abdc} - 2\rho^<_{kl}\mathfrak{L}^<_{abdc}\big]\\
    &\quad= \xi\vee_{cdik}\big[\rho^<_{kl}\mathfrak{L}_{abdc} + (\rho^>-\rho^<)_{kl}\mathfrak{L}^<_{abdc}\big]
    = \xi\rho^<_{kl}\vee_{cdik}\mathfrak{L}_{abdc} + \vee_{cdil}\mathfrak{L}^<_{abdc},
\end{aligned}
\end{equation*}
with $\mathfrak{L} = \mathfrak{L}^> - \mathfrak{L}^<$ and $\xi\cdot\xi\delta_{kl} = \delta_{kl}$. The gain terms give
\begin{equation*}
\begin{aligned}
    &\xi\wedge_{cdik}\big[\rho^<_{kl}\mathfrak{L}^>_{abdc} + \rho^>_{kl}\mathfrak{L}^<_{abdc} - 2\rho^>_{kl}\mathfrak{L}^>_{abdc}\big]\\
    &\quad= -\xi\wedge_{cdik}\big[\rho^>_{kl}\mathfrak{L}_{abdc} + (\rho^>-\rho^<)_{kl}\mathfrak{L}^>_{abdc}\big]
    = -\xi\rho^>_{kl}\wedge_{cdik}\mathfrak{L}_{abdc} - \wedge_{cdil}\mathfrak{L}^>_{abdc}.
\end{aligned}
\end{equation*}
This collapsed form is the one printed in Eq.~\eqref{eq:TPP_RTDE_FINALEOM}.

\textit{Result.} Adding the loss and gain terms,
\begin{equation}
    \big[\partial_t\tilde{\mathcal{F}}_{ablj}\big]_{\rm S} = \Big\{\xi\big[\rho^<_{kl}\vee_{cdik} - \rho^>_{kl}\wedge_{cdik}\big]\mathfrak{L}_{abdc} + \vee_{cdil}\,\mathfrak{L}^<_{abdc} - \wedge_{cdil}\,\mathfrak{L}^>_{abdc}\Big\}\,G^R_{ij}(t,t'),
    \label{eq:DSLR_S}
\end{equation}
which is, term by term, the source line of Eq.~\eqref{eq:TPP_RTDE_FINALEOM}.
With the double swaps $\vee_{cdil}=\vee_{dcli}$, $\vee_{cdik}=\vee_{dcki}$ and likewise for $\wedge$, it is the source of $\tilde{\mathcal{F}}_{ablj}$,
\begin{equation*}
    \big[\partial_t\tilde{\mathcal{F}}_{ablj}\big]_{\rm S} = \Big\{\mathfrak{L}^<_{abdc}\vee_{dcli} - \mathfrak{L}^>_{abdc}\wedge_{dcli} + \xi\,\mathfrak{L}_{abdc}\big[\vee_{dcki}\rho^<_{kl} - \wedge_{dcki}\rho^>_{kl}\big]\Big\}G^R_{ij}(t,t'),
\end{equation*}
the source line of Eq.~\eqref{eq:TPP_RTDE_FINALEOM} for $\tilde{\mathcal{F}}^{pp}_{ablj}$ symbol for symbol.

\textit{Relation to the m$GW$ source.} The DSL correlator and the m$GW$ correlator enter the equation for $G^R$ through their history integrals, so we match them there. In Eq.~\eqref{eq:DSLR_I} the history integral contracts $\mathcal{F}_{ablj}$ with $[\mathcal{X}^F+\bar{\mathcal{X}}^B]_{lsab}$, which is graded in $(a,b)$. Relabeling $a\leftrightarrow b$ and using $[\mathcal{X}^F+\bar{\mathcal{X}}^B]_{lsba} = \xi[\mathcal{X}^F+\bar{\mathcal{X}}^B]_{lsab}$ shows that the contraction sees only the $\xi$-symmetric part of whatever stands in place of $\mathcal{F}$,
\begin{equation*}
    2\big[\mathcal{X}^F+\bar{\mathcal{X}}^B\big]_{lsab}\,\mathcal{F}_{ablj} = 2\big[\mathcal{X}^F+\bar{\mathcal{X}}^B\big]_{lsab}\,\Big[\tfrac12(1+\xi \mathbb{P}_{ab})\mathcal{F}\Big]_{ablj},
\end{equation*}
with $\mathbb{P}_{ab}$ the exchange of $a$ and $b$. The m$GW$ history integral, Eq.~\eqref{eq:GWRTDE_Ifinal_J}, is $2\xi[\mathcal{X}^F+\bar{\mathcal{X}}^B]_{lsab}[\mathcal{F}^W-\tfrac12\mathcal{F}^{W,2\rm nd}]_{abjl}$, with an explicit factor $\xi$. It has the form of Eq.~\eqref{eq:DSLR_I},
\begin{equation*}
    2\big[\mathcal{X}^F+\bar{\mathcal{X}}^B\big]_{lsab}\;\xi\big[\mathcal{F}^W-\tfrac12\mathcal{F}^{W,2\rm nd}\big]_{abjl}.
\end{equation*}
Hence $\tilde{\mathcal{F}}_{ablj}$ corresponds to $\tfrac12(1+\xi \mathbb{P}_{ab})\,\xi[\mathcal{F}^W-\tfrac12\mathcal{F}^{W,2\rm nd}]_{abjl}$, with $\mathbb{P}_{ab}$ acting on the first two indices of both. The projection is needed because $\mathcal{F}^W$, unlike $\tilde{\mathcal{F}}$, is not $\xi$-symmetric in $(a,b)$: in Eq.~\eqref{eq:GWRTDE_final_J} the kernel $2\mathfrak{h}^W_{acdl}\tilde{\mathcal{F}}^W_{dbjc}$ acts on the outer face $(a,l)$ only.

By Eqs.~\eqref{eq:GWRTDE_final_J} and \eqref{eq:GWRTDE_final2nd_J}, $\tilde{\mathcal{F}}^W$ and $\tilde{\mathcal{F}}^{W,2\rm nd}$ are driven by the same source,
\begin{equation*}
    S^W_{abjl} = 2\Big[\big(\mathfrak{P}^{>}_{aefl}\rho^>_{bk} + \mathfrak{P}^{<}_{aefl}\rho^<_{bk}\big)[\wedge+\vee]_{fkie} - 2\mathfrak{P}^{>>}_{aefl}\wedge_{fkie}\rho^>_{bk} - 2\mathfrak{P}^{<<}_{aefl}\vee_{fkie}\rho^<_{bk}\Big]G^R_{ij},
\end{equation*}
with the particle--hole pair tensors $\mathfrak{P}^{\mu\nu}_{slab} = \rho^\mu_{sa}\rho^\nu_{lb}$ of Eq.~\eqref{eq:GWG1G2_Pfrak}, so the combination $\mathcal{F}^W-\tfrac12\mathcal{F}^{W,2\rm nd}$ is driven by $\tfrac12 S^W$. The source itself is already $\xi$-symmetric in its pair $(a,b)$, $S^W_{abjl} = \xi S^W_{bajl}$, so the projection acts on it as the identity. Comparing with Eq.~\eqref{eq:DSLR_S},
\begin{equation*}
    \big[\partial_t\tilde{\mathcal{F}}_{ablj}\big]_{\rm S} = \frac{\xi}{2}\,S^W_{abjl} = \frac{\xi}{4}(1+\xi \mathbb{P}_{ab})\,S^W_{abjl}:
\end{equation*}
the DSL source is exactly the source of the m$GW$ object identified above. The $\tfrac12$ is the counterterm $-\tfrac12\mathcal{F}^{W,2\rm nd}$, which halves the m$GW$ source just as $-\tfrac12\tilde{\mathcal{G}}^{W,2\rm nd}$ did in Step 6, and the $\xi$ is the explicit factor $\xi$ of the m$GW$ two-time history integral, Eq.~\eqref{eq:GWRTDE_Ifinal_J}. The projection, trivial for the source, matters for the memory terms, which in m$GW$ act on $(a,b)$ asymmetrically.

As in Step 6, the source, which carries one interaction line and generates the second-order diagrams of the history integral, appears in the DSL once, from a single class of partitions, without any counterterm.

\paragraph{Step R7. Coupling to $\tilde{\mathcal{G}}$: the TPPX and m$GW$ terms.}
The $\mathcal{G}$-couplings are the partitions of Eq.~\eqref{eq:DSLR_Ftilde_classes} in which a vertex annihilator is probed alone, $\Phi_{j}[\hat d_q] = iG^R_{qj}$, while the equal-time cumulant $C_2 = 2i\xi\tilde{\mathcal{G}}$ holds other vertex operators. Through them the correlation carried by the state at time $t$ enters the two-time correlator. They have no counterpart in the G1--G2 equation. There the unknown is $C_2$ itself, so every partition containing a $C_2$ is a rung acting on the correlator being propagated (Steps 7 and 9). In the RTDE the unknown is the probed block $\Phi^c$; when the probed block is a single operator, the $C_2$ is a known equal-time input, and the partition is inhomogeneous in $\tilde{\mathcal{F}}$, like the source of Step R6. We split the couplings by which vertex operators sit in $C_2$: a whole vertex pair (particle--particle type) or one creator and one annihilator (particle--hole type); the shift partitions, the third kind in Eq.~\eqref{eq:DSLR_G_gen}, cancelled in Step R5.

\textit{The starting forms.} By Eqs.~\eqref{eq:DSLR_G_gen} and \eqref{eq:DSLR_Ftilde_classes}, with $C_2 = 2i\xi\tilde{\mathcal{G}}$ and $\Phi_{j}[\hat d_q] = iG^R_{qj}$, each $\mathcal{G}$-coupling is multiplied by $\tfrac{i}{2}\cdot2i\xi\cdot i = -i\xi$, which turns the prefactors $2\xi$, $4\xi$ and $4$ of Eq.~\eqref{eq:DSLR_G_gen} into $-2i$, $-4i$ and $-4i\xi$:
\begin{equation}
\begin{aligned}
    \big[\partial_t\tilde{\mathcal{F}}_{ablj}\big]_{\mathcal{G},\rm pp} &= -2i\sum_P\varpi_{P,mnqp}\,\big(\rho^{\rm an}_P\big)_{pl}\,\tilde{\mathcal{G}}_{abmn}\,G^R_{qj},\\
    \big[\partial_t\tilde{\mathcal{F}}_{ablj}\big]_{\mathcal{G},{\rm ph},b} &= -4i\sum_P\varpi_{P,mnqp}\,\big(\rho^{\rm cr}_P\big)_{bm}\,\tilde{\mathcal{G}}_{panl}\,G^R_{qj},\\
    \big[\partial_t\tilde{\mathcal{F}}_{ablj}\big]_{\mathcal{G},{\rm ph},a} &= -4i\xi\sum_P\varpi_{P,mnqp}\,\big(\rho^{\rm cr}_P\big)_{am}\,\tilde{\mathcal{G}}_{pbnl}\,G^R_{qj}.
\end{aligned}
\label{eq:DSLR_G_start}
\end{equation}
In each of them one vertex slot is blind, in the sense of Step 7: its operators sit in $C_2$ or in the probed block, and by Step R2 a vertex operator in either carries no branch information. The placement then enters only through the single pair at the other slot, and the two placements of the blind slot merge into a branch-independent sum.

\textit{Particle--particle type.} In the first line of Eq.~\eqref{eq:DSLR_G_start} both vertex creators $\hat d^\dagger_m$, $\hat d^\dagger_n$ sit in $\tilde{\mathcal{G}}_{abmn}$ together with $\hat d_a$, $\hat d_b$, so the creating slot $z_1$ is blind. The annihilating slot carries the pair $(\hat d_p,\hat d^\dagger_{l})$, whose value $\rho^{\rm an}_P$ is $\rho^<$ for a forward annihilating slot (FF, BF) and $\rho^>$ for a backward one (FB, BB), by the table of Step 4. We therefore group the placements by $z_2$. With the weights in the form of the third column of the table of Step 1,
\begin{equation*}
\begin{aligned}
    \varpi_{\rm FF}+\varpi_{\rm BF} &= -\tfrac{i}{2}\big[\mathcal{X}^F(t_-) - \mathcal{X}^B(t_+)\big] = -\tfrac{i}{2}\big[\mathcal{X}^F+\bar{\mathcal{X}}^B\big](t_-) = \tfrac12(\vee-\wedge),\\
    \varpi_{\rm BB}+\varpi_{\rm FB} &= +\tfrac{i}{2}\big[\mathcal{X}^F(t_+) - \mathcal{X}^B(t_-)\big] = +\tfrac{i}{2}\big[\mathcal{X}^F+\bar{\mathcal{X}}^B\big](t_+) = -\tfrac12(\vee-\wedge),
\end{aligned}
\end{equation*}
with $\bar{\mathcal{X}}^B(z) = -\mathcal{X}^B(\bwz)$ of Eq.~\eqref{main-eq:Xdecomp1} of the main text and the branch independence $\mathcal{X}^F+\bar{\mathcal{X}}^B = i(\vee-\wedge)$, Eq.~\eqref{main-eq:XFBbarsum} of the main text. The barred sum appears because the creating slot is blind: the coefficients that survive multiply a function of the annihilating slot, and these are the coefficients $\mathcal{X}^F$, $\bar{\mathcal{X}}^B$ of the decomposition, Eq.~\eqref{main-eq:Xdecomp1}, as in the creating-pair case of Step 7. Inserting the grouped weights, only the difference $\rho^> - \rho^< = \xi\mathds{1}$ survives,
\begin{equation*}
    \big[\partial_t\tilde{\mathcal{F}}_{ablj}\big]_{\mathcal{G},\rm pp} = -2i\cdot\tfrac12(\vee-\wedge)_{mnqp}\big[\rho^<_{pl} - \rho^>_{pl}\big]\tilde{\mathcal{G}}_{abmn}G^R_{qj}
    = -i\xi\,(\wedge-\vee)_{mnql}\,\tilde{\mathcal{G}}_{abmn}\,G^R_{qj}.
\end{equation*}
Renaming $(m,n,q)\to(e,f,i)$ and using the single transposition $(\wedge-\vee)_{efil} = \xi(\wedge-\vee)_{efli}$ of the second index pair,
\begin{equation}
    \big[\partial_t\tilde{\mathcal{F}}_{ablj}\big]_{\mathcal{G},\rm pp} = -i\,[\wedge-\vee]_{efli}\,\tilde{\mathcal{G}}_{abef}\,G^R_{ij}(t,t').
    \label{eq:DSLR_Gpp}
\end{equation}
This is, symbol for symbol, the term $\mathcal{Z}^{pp,G}_{ablj} = -i\tilde{\mathcal{G}}^{pp}_{abef}[\wedge-\vee]_{efli}G^R_{ij}$ of Eq.~\eqref{eq:TPP_RTDE_FINALEOM}, with $\tilde{\mathcal{G}}^{pp}$ replaced by the DSL correlator $\tilde{\mathcal{G}}$. The vertex acts on the creation leg $l$ alone, through $\rho^>-\rho^<$, and the correlated pair $(a,b)$ is carried over unchanged from $\tilde{\mathcal{G}}$.

\textit{Particle--hole type, direct attachment.} In the second line of Eq.~\eqref{eq:DSLR_G_start} the vertex creator $\hat d^\dagger_m$ is contracted with $\hat d_b$, the vertex creator $\hat d^\dagger_n$ and the vertex annihilator $\hat d_p$ sit in $\tilde{\mathcal{G}}_{panl}$ with $\hat d_a$ and $\hat d^\dagger_{l}$, and $\hat d_q$ is probed. Both operators of the annihilating slot, $\hat d_p$ in $C_2$ and $\hat d_q$ in the probed block, carry no branch information, so the annihilating slot $z_2$ is blind. The creating slot carries the pair $(\hat d_b,\hat d^\dagger_m)$, whose value $\rho^{\rm cr}_P$ is $\rho^>$ for a forward creating slot (FF, FB) and $\rho^<$ for a backward one (BB, BF). Grouping by $z_1$,
\begin{equation*}
\begin{aligned}
    \varpi_{\rm FF}+\varpi_{\rm FB} &= -\tfrac{i}{2}\big[\mathcal{X}^F+\mathcal{X}^B\big](t_-) = \tfrac12(\wedge-\vee),\\
    \varpi_{\rm BB}+\varpi_{\rm BF} &= +\tfrac{i}{2}\big[\mathcal{X}^F+\mathcal{X}^B\big](t_+) = -\tfrac12(\wedge-\vee),
\end{aligned}
\end{equation*}
by the branch independence $\mathcal{X}^F+\mathcal{X}^B = i(\wedge-\vee)$, Eq.~\eqref{main-eq:XFBsum} of the main text. The plain sum appears because the annihilating slot is blind: the coefficients that survive multiply a function of the creating slot, and these are the coefficients $\mathcal{X}^F$, $\mathcal{X}^B$ of the decomposition, Eq.~\eqref{main-eq:Xdecomp2}, as in the annihilating-pair case of Step 7 and the cumulant partitions of Step R3. Inserting the grouped weights,
\begin{equation*}
    \big[\partial_t\tilde{\mathcal{F}}_{ablj}\big]_{\mathcal{G},{\rm ph},b} = -4i\cdot\tfrac12(\wedge-\vee)_{mnqp}\big[\rho^>_{bm} - \rho^<_{bm}\big]\tilde{\mathcal{G}}_{panl}G^R_{qj}
    = -2i\xi\,(\wedge-\vee)_{bnqp}\,\tilde{\mathcal{G}}_{panl}\,G^R_{qj}.
\end{equation*}
We rename $(n,p,q)\to(x,y,z)$ and use two single transpositions, $(\wedge-\vee)_{bxzy} = \xi(\wedge-\vee)_{bxyz}$ in the second pair of the vertex and $\tilde{\mathcal{G}}_{yaxl} = \xi\tilde{\mathcal{G}}_{yalx}$ in the second index pair of the correlator (the (anti)symmetry $\mathcal{G}_{slab} = \xi\mathcal{G}_{slba}$ of Sec.~\ref{sec:DSLhier}), which together cost $\xi^2 = 1$:
\begin{equation*}
    \big[\partial_t\tilde{\mathcal{F}}_{ablj}\big]_{\mathcal{G},{\rm ph},b} = -2i\xi\,(\wedge-\vee)_{bxyz}\,\tilde{\mathcal{G}}_{yalx}\,G^R_{zj} = 2\xi\,\big[i[\vee-\wedge]_{bxyz}\,\tilde{\mathcal{G}}_{yalx}\big]G^R_{zj}.
\end{equation*}
The vertex acts on the annihilation leg $b$ alone, through $\rho^>-\rho^<$, while the correlator keeps the legs $a$ and $l$.

\textit{Particle--hole type, crossed attachment.} In the third line of Eq.~\eqref{eq:DSLR_G_start} the vertex creator is contracted with $\hat d_a$ instead. The same grouping by $z_1$ gives
\begin{equation*}
    \big[\partial_t\tilde{\mathcal{F}}_{ablj}\big]_{\mathcal{G},{\rm ph},a} = -4i\xi\cdot\tfrac12(\wedge-\vee)_{mnqp}\,\xi\delta_{am}\,\tilde{\mathcal{G}}_{pbnl}G^R_{qj} = -2i\,(\wedge-\vee)_{anqp}\,\tilde{\mathcal{G}}_{pbnl}\,G^R_{qj},
\end{equation*}
This is $\xi \mathbb{P}_{ab}$ applied to the direct attachment before the renaming, as follows from $\hat d_b\hat d_a = \xi\hat d_a\hat d_b$ (Step R4):
\begin{equation*}
    \xi \mathbb{P}_{ab}\Big[-2i\xi\,(\wedge-\vee)_{bnqp}\,\tilde{\mathcal{G}}_{panl}\,G^R_{qj}\Big] = -2i\,(\wedge-\vee)_{anqp}\,\tilde{\mathcal{G}}_{pbnl}\,G^R_{qj}.
\end{equation*} With $\mathbb{P}_{ab}$ the exchange of $a$ and $b$, the two attachments add up to
\begin{equation}
    \big[\partial_t\tilde{\mathcal{F}}_{ablj}\big]_{\mathcal{G},{\rm ph},b} + \big[\partial_t\tilde{\mathcal{F}}_{ablj}\big]_{\mathcal{G},{\rm ph},a} = 2\xi\,(1+\xi \mathbb{P}_{ab})\big[i[\vee-\wedge]_{bxyz}\,\tilde{\mathcal{G}}_{yalx}\big]G^R_{zj}(t,t').
    \label{eq:DSLR_ZG}
\end{equation}

\textit{Identification with m$GW$.} We match with m$GW$ through the history integral, as in Step R6. The matching reads $\tilde{\mathcal{F}}_{ablj}\leftrightarrow\tfrac12(1+\xi \mathbb{P}_{ab})\,\xi[\mathcal{F}^W-\tfrac12\mathcal{F}^{W,2\rm nd}]_{abjl}$, where the $\xi$ is the explicit factor $\xi$ of the m$GW$ two-time history integral, Eq.~\eqref{eq:GWRTDE_Ifinal_J}. Equation~\eqref{eq:GWRTDE_final_J} writes the $\tilde{\mathcal{G}}^W$ term as $2i\tilde{\mathcal{G}}^W_{aefl}[\vee-\wedge]_{fbie}G^R_{ij}$, inherited from Eq.~\eqref{eq:GWRTDE_intterm_J}. The counterterm equation Eq.~\eqref{eq:GWRTDE_final2nd_J} has no such term, so the combination $\mathcal{F}^W-\tfrac12\mathcal{F}^{W,2\rm nd}$ carries it with weight one. Renaming the summation indices $(e,f,i)\to(y,x,z)$ gives $2i\tilde{\mathcal{G}}^W_{ayxl}[\vee-\wedge]_{xbzy}G^R_{zj}$. The double swaps $\tilde{\mathcal{G}}^W_{ayxl}=\tilde{\mathcal{G}}^W_{yalx}$ (Eq.~\eqref{eq:GWG1G2_Gsym}) and $[\vee-\wedge]_{xbzy}=[\vee-\wedge]_{bxyz}$ return the index string $[\vee-\wedge]_{bxyz}\tilde{\mathcal{G}}^W_{yalx}$ of Eq.~\eqref{eq:DSLR_ZG}; the DSL $\tilde{\mathcal{G}}$ has the double swap as well, and replacing $\tilde{\mathcal{G}}^W$ by $\tilde{\mathcal{G}}$ in this way is the DSL--m$GW$ correspondence used in Step 9. Multiplied by the $\xi$ of the matching,
\begin{equation*}
    \xi\cdot2i\,\tilde{\mathcal{G}}_{ayxl}[\vee-\wedge]_{xbzy}\,G^R_{zj} = 2\xi\big[i\,\tilde{\mathcal{G}}_{ayxl}[\vee-\wedge]_{xbzy}\big]G^R_{zj},
\end{equation*}
which is exactly the attachment of the unit part. Unlike the source, this term is not $\xi$-symmetric in $(a,b)$, so the projection does not act trivially: $\tfrac12(1+\xi \mathbb{P}_{ab})$ applied to it gives one half of Eq.~\eqref{eq:DSLR_ZG}. The other half is its $\xi\mathbb{P}_{ab}$ part, as in Step 9. m$GW$ contains only the unit part, while the DSL contains both with equal weight, so Eq.~\eqref{eq:DSLR_ZG}, $2\cdot\tfrac12(1+\xi \mathbb{P}_{ab})\big[\xi\cdot2i[\vee-\wedge]_{bxyz}\tilde{\mathcal{G}}_{yalx}G^R_{zj}\big]$, is twice the projected m$GW$ term. Its unit part equals $\mathcal{Z}^{W,G}$ of Eq.~\eqref{eq:GWRTDE_final_J} under the substitution $\tilde{\mathcal{F}}^W_{abjl}\to\tilde{\mathcal{F}}_{ablj}$, $\tilde{\mathcal{G}}^W\to\xi\tilde{\mathcal{G}}$. This is the structure already found for the particle--hole rung of the G1--G2 equation, Eq.~\eqref{eq:DSL_ph_final}.

The particle--particle term Eq.~\eqref{eq:DSLR_Gpp} has no m$GW$ counterpart; it is the TPPX term. Together, Eqs.~\eqref{eq:DSLR_Gpp} and \eqref{eq:DSLR_ZG} couple the RTDE to the equal-time correlator, so that $\rho$ and $\tilde{\mathcal{G}}$ obtained from the G1--G2 equations of Sec.~\ref{sec:FXC} are inputs to the RTDE.

\paragraph{Step R8. Particle--particle rung on $\tilde{\mathcal{F}}$.}
The particle--particle rung partitions of Eq.~\eqref{eq:DSLR_Ftilde_classes} are those in which the whole annihilating pair of the vertex, $\hat d_q\hat d_p$, sits in the probed block together with $\hat d^\dagger_{l}$, while the two vertex creators are contracted with $\hat d_a$ and $\hat d_b$. The vertex then scatters the pair $(a,b)$ as a pair, and the probed block is $\Phi^c_{ljpq}$. These terms are linear in $\tilde{\mathcal{F}}$: they are the memory term of the RTDE. Their G1--G2 counterpart is the rung $\mathfrak{h}^{pp}_{slef}\tilde{\mathcal{G}}_{efab}$ of Step 7, Eq.~\eqref{eq:DSL_pp2}, which has the same structure: the annihilating vertex pair inside the correlated block and the vertex creators contracted with the two annihilators of $\hat O$ ($\hat d_l,\hat d_s$ there, $\hat d_b,\hat d_a$ here). The other rung of Step 7, $\tilde{\mathcal{G}}\mathfrak{h}^{pp\dagger}$, has the creating vertex pair inside the correlation and has no counterpart here. We show that the partitions give the kernel $\mathfrak{h}^{pp}$ of the main text acting on $\tilde{\mathcal{F}}$, and, at the end of this step, why the RTDE has only this one particle--particle rung.

\textit{The starting form.} By Eqs.~\eqref{eq:DSLR_F_gen} and \eqref{eq:DSLR_Ftilde_classes}, with $\Phi^c = -2i\tilde{\mathcal{F}}$ and $\tfrac{i}{2}(-2i) = 1$, the particle--particle rung keeps its coefficient, multiplicity 2 times BF sign $+1$. The multiplicity counts which vertex creator is contracted with $\hat d_a$ ($\hat d^\dagger_m$ or $\hat d^\dagger_n$); exchanging the two changes the rearranging permutation by one transposition, a factor $\xi$, which the graded exchange $\mathcal{X}_{nmqp} = \xi\mathcal{X}_{mnqp}$ compensates after relabeling $m\leftrightarrow n$. The BF sign follows from the BF string $\hat d^\dagger_m\hat d^\dagger_n\hat d^\dagger_{l}\hat d_b\hat d_a\hat d_q\hat d_p$: moving $\hat d_a$ to the left past $\hat d_b$, $\hat d^\dagger_{l}$, $\hat d^\dagger_n$ (three transpositions) and $\hat d_b$ past $\hat d^\dagger_{l}$ (one) gives $(\hat d^\dagger_m\hat d_a)(\hat d^\dagger_n\hat d_b)(\hat d^\dagger_{l}\hat d_q\hat d_p)$, with the probed block in normal order and value $\Phi^c_{ljpq}$; four transpositions give $+1$. Hence
\begin{equation}
    \big[\partial_t\tilde{\mathcal{F}}_{ablj}\big]_{\mathcal{F},\rm pp} = 2\sum_P\varpi_{P,mnqp}\,\big(\rho^{\rm cr}_P\big)_{am}\big(\rho^{\rm cr}_P\big)_{bn}\,\tilde{\mathcal{F}}_{pqlj}.
    \label{eq:DSLR_pp_start}
\end{equation}

\textit{The blind slot.} Both operators of the annihilating slot $z_2$, $\hat d_q$ and $\hat d_p$, lie in the probed block, and by Step R2 a vertex operator in the probed block carries no branch information. The slot $z_2$ is therefore blind in the sense of Step 7, and the placement enters only through the two pairs of the creating slot, whose value $\rho^{\rm cr}_P$ is $\rho^>$ for a forward creating slot (FF, FB) and $\rho^<$ for a backward one (BB, BF), by the table of Step 4. Grouping the placements by $z_1$, with the weights in the form of the third column of the table of Step 1,
\begin{equation*}
\begin{aligned}
    \varpi_{\rm FF}+\varpi_{\rm FB} &= -\tfrac{i}{2}\big[\mathcal{X}^F+\mathcal{X}^B\big](t_-) = \tfrac12(\wedge-\vee),\\
    \varpi_{\rm BB}+\varpi_{\rm BF} &= +\tfrac{i}{2}\big[\mathcal{X}^F+\mathcal{X}^B\big](t_+) = -\tfrac12(\wedge-\vee),
\end{aligned}
\end{equation*}
by the branch independence $\mathcal{X}^F+\mathcal{X}^B = i(\wedge-\vee)$, Eq.~\eqref{main-eq:XFBsum} of the main text. The plain sum appears because the annihilating slot is blind: the coefficients that survive multiply a function of the creating slot, and these are the coefficients $\mathcal{X}^F$, $\mathcal{X}^B$ of the decomposition, Eq.~\eqref{main-eq:Xdecomp2}, as in the annihilating-pair case of Step 7. Inserting the grouped weights, the multiplicity 2 cancels the $\tfrac12$,
\begin{equation*}
    \big[\partial_t\tilde{\mathcal{F}}_{ablj}\big]_{\mathcal{F},\rm pp} = 2\cdot\tfrac12\,(\wedge-\vee)_{mnqp}\big[\rho^>_{am}\rho^>_{bn} - \rho^<_{am}\rho^<_{bn}\big]\tilde{\mathcal{F}}_{pqlj}.
\end{equation*}

\textit{The pair tensor and the kernel.} With $\mathfrak{L}^\gtrless_{slab} = \rho^\gtrless_{sb}\rho^\gtrless_{la}$ of the main text, $\rho^\gtrless_{am}\rho^\gtrless_{bn} = \mathfrak{L}^\gtrless_{abnm}$, and the bracket is directly $\mathfrak{L}^>_{abnm} - \mathfrak{L}^<_{abnm} = \mathfrak{L}_{abnm}$; unlike in the source of Step R6, no use of $\rho^> - \rho^< = \xi\mathds{1}$ is needed, because both contractions sit on the same slot and change component together. Hence
\begin{equation*}
    \big[\partial_t\tilde{\mathcal{F}}_{ablj}\big]_{\mathcal{F},\rm pp} = (\wedge-\vee)_{mnqp}\,\mathfrak{L}_{abnm}\,\tilde{\mathcal{F}}_{pqlj}.
\end{equation*}
To identify the kernel $\mathfrak{h}^{pp}_{slab} = \mathfrak{L}_{slki}[\wedge-\vee]_{kiab}$ of the main text, we rename the summation indices $(m,n,q,p)\to(i,k,f,e)$:
\begin{equation*}
    (\wedge-\vee)_{mnqp}\,\mathfrak{L}_{abnm}\,\tilde{\mathcal{F}}_{pqlj} = (\wedge-\vee)_{ikfe}\,\mathfrak{L}_{abki}\,\tilde{\mathcal{F}}_{eflj}.
\end{equation*}
Two single transpositions, one in each index pair of the vertex, bring the tensor into the order of $\mathfrak{h}^{pp}$,
\begin{equation*}
    (\wedge-\vee)_{ikfe} = \xi(\wedge-\vee)_{kife} = \xi^2(\wedge-\vee)_{kief} = (\wedge-\vee)_{kief},
\end{equation*}
so that $\mathfrak{L}_{abki}(\wedge-\vee)_{kief} = \mathfrak{h}^{pp}_{abef}$. Finally we rename the remaining dummies $(e,f)\to(c,d)$, as in Eq.~\eqref{eq:TPP_RTDE_FINALEOM}.

\textit{Result.} The particle--particle rung on $\tilde{\mathcal{F}}$ is
\begin{equation}
    \big[\partial_t\tilde{\mathcal{F}}_{ablj}\big]_{\mathcal{F},\rm pp} = \tilde{\mathcal{F}}_{cdlj}(t,t')\,\mathfrak{h}^{pp}_{abcd}(t).
    \label{eq:DSLR_pp}
\end{equation}
The rung reads $\mathfrak{h}^{pp}_{abcd}\tilde{\mathcal{F}}_{cdlj}$, the term $\mathcal{Z}^{pp,F}_{ablj} = \mathfrak{h}^{pp}_{abcd}\tilde{\mathcal{F}}^{pp}_{cdlj}$ of Eq.~\eqref{eq:TPP_RTDE_FINALEOM} index for index, with $\tilde{\mathcal{F}}^{pp}$ replaced by the DSL correlator $\tilde{\mathcal{F}}$. The kernel acts on the pair $(a,b)$, the two legs at time $t$ that the vertex scatters, and leaves $l$ and the probe $j$ untouched. It enters as $\mathfrak{h}^{pp}$ itself, not as its adjoint, like $\mathfrak{h}^{pp}_{slef}\tilde{\mathcal{G}}_{efab}$ of Eq.~\eqref{eq:DSL_pp2}: in both, the first index pair of $\mathfrak{h}^{pp}$ carries the external annihilator labels of $\hat O$ and the second pair contracts the annihilator pair of the correlator. The annihilator pair of the correlator is the first pair of $\tilde{\mathcal{F}}_{ablj}$, as of $\tilde{\mathcal{G}}_{slab}$, and $\mathfrak{h}^{pp}$ acts from the left in both, $\mathfrak{h}^{pp}\tilde{\mathcal{G}}$ and $\mathfrak{h}^{pp}\tilde{\mathcal{F}}$. The adjoint kernel $\mathfrak{h}^{pp\dagger}$ of Step 7 belongs to the other rung, in which the creating vertex pair is inside the correlation.

\textit{Only one particle--particle kernel.} The G1--G2 equation has two particle--particle rungs, $\mathfrak{h}^{pp}\tilde{\mathcal{G}}$ and $\tilde{\mathcal{G}}\mathfrak{h}^{pp\dagger}$ (Step 7): one vertex pair sits in $C_2$, either the annihilating pair or the creating pair, and the other pair is contracted with a pair of $\hat O$. In the RTDE the role of $C_2$ is taken by the probed block $\Phi^c$, which holds three operators, one creator and two annihilators. A whole vertex pair inside it must therefore be the annihilating pair, and its creator must be $\hat d^\dagger_{l}$, the only creator of $\hat O$; this is Eq.~\eqref{eq:DSLR_pp}. The creating pair $\hat d^\dagger_m\hat d^\dagger_n$ cannot fit into a block with a single creator. Placing it in a larger probed block would require five operators, $\Phi^c_5$, which the closure Eq.~\eqref{eq:DSLR_closure} removes; and the alternative of contracting the two vertex annihilators with creators of $\hat O$ fails, since $\hat O$ has only one. The RTDE therefore has a single particle--particle kernel, acting on the two annihilation legs of $\tilde{\mathcal{F}}$. The reason is that in the G1--G2 equation both pairs of legs, $(s,l)$ and $(a,b)$, are at time $t$, and a vertex at $t$ can scatter either. In the RTDE the legs at time $t$ are $l$, $a$ and $b$, while the second creation leg is the probe $\hat d^\dagger_{j}$ at $t'$, which enters only through $\Phi_{j}$; a vertex at $t$ can scatter the pair $(a,b)$, but there is no creation pair at time $t$ for the second rung to act on.

The m$GW$ RTDE has no counterpart of this term: Eq.~\eqref{eq:DSLR_pp} is the memory term of TPPX.

\paragraph{Step R9. Drift terms.}
The mean-field partitions of Eq.~\eqref{eq:DSLR_F_gen} (MF,$a$, MF,$b$, MF,$l$) and the quadratic one-leg partitions are the terms in which a single leg of $\hat O$ is propagated by one-body physics. In a mean-field partition, one vertex leg replaces a leg of $\hat O$ in the probed block, the vertex is closed on itself by one contraction (the loop), and its remaining leg is contracted with the replaced leg of $\hat O$; the closed vertex is the equal-time mean-field self-energy, and its loop gives the rates $\ell^{\gtrless,\rm MF}$ of Eq.~\eqref{main-eq:MFrates} of the main text. In a quadratic one-leg partition, an operator of the one-body term replaces a leg of $\hat O$ in the probed block and the other is contracted with that leg; this supplies the coherent part $h$. Together they assemble, leg by leg, into the drift with $h_o^{\rm MF} = h - i[\ell^{>,\rm MF} - \xi\ell^{<,\rm MF}]$, the $h_o^{\rm MF}$ of Eqs.~\eqref{eq:TPP_RTDE_FINALEOM} and \eqref{eq:DSLR_GRexact}, as in Step 8. The derivation is that of Step 8 for the three legs $a$, $b$, $l$ of $\tilde{\mathcal{F}}$ at time $t$: the vertex coefficient matrices are literally those of Step 8, and the quadratic part is derived afresh, since its strings differ.

\textit{Leg $a$: the vertex part.} By Eqs.~\eqref{eq:DSLR_F_gen} and \eqref{eq:DSLR_Ftilde_classes}, with $\tfrac{i}{2}(-2i) = 1$,
\begin{equation*}
    \big[\partial_t\tilde{\mathcal{F}}_{ablj}\big]_{{\rm MF},a} = \Big[4\sum_P\varpi_{P,mnqp}\,\big(\rho^{\rm cr}_P\big)_{am}\big(\rho^{\rm lp}_P\big)_{pn}\Big]\tilde{\mathcal{F}}_{qblj}.
\end{equation*}
One vertex creator is contracted with $\hat d_a$, the other with a vertex annihilator (the loop), and the remaining vertex annihilator $\hat d_q$ takes the place of $\hat d_a$ in the probed block. The multiplicity 4 counts the choices of the creator contracted with $\hat d_a$ and of the annihilator in the probed block, equal by $\mathcal{X}_{mnqp} = \xi\mathcal{X}_{nmqp} = \xi\mathcal{X}_{mnpq}$ (Step R4). The bracket is, with $s\to a$, the bracket of Eq.~\eqref{eq:DSL_MFs_start} of Step 8: the same multiplicity, weights and pair matrices. We evaluate it separately for the loss and gain terms. The loops are given by Eq.~\eqref{eq:DSL_rho_loops},
\begin{equation*}
    \vee_{mnqp}\rho^<_{pn} = \tfrac{\xi}{2}\,\ell^{>,\rm MF}_{mq},\qquad
    \wedge_{mnqp}\rho^>_{pn} = \tfrac12\,\ell^{<,\rm MF}_{mq},\qquad
    \wedge_{mnqp}\rho^<_{pn} = \tfrac12\,\ell^{<,\rm MF}_{mq} - \tfrac{\xi}{2}V_{mq},
\end{equation*}
with the one-body shift $V_{mq} = 2\wedge_{mjqj}$ defined there: the part of the normal-ordered gain loop that is not $\ell^{<,\rm MF}$. The placement weights $\varpi_P$ are those of Step 4, the last column of the table of Step 1: $-\tfrac12(\wedge+\vee)$ in FF and BB, $\wedge$ in FB and $\vee$ in BF. Term by term, the loss tensor $\vee$ appears with the coefficients $-\tfrac12$, $-\tfrac12$, $+1$ in FF, BB, BF, and the gain tensor $\wedge$ with $-\tfrac12$, $+1$, $-\tfrac12$ in FF, FB, BB. By the table of Step 4, the contraction with $\hat d_a$ is $\rho^{\rm cr}_P = \rho^>$ in FF, FB and $\rho^<$ in BB, BF, and the loop is $\rho^{\rm lp}_P = \rho^>$ in FB and $\rho^<$ otherwise. The loss terms give
\begin{equation*}
    4\Big[-\tfrac12\rho^>\cdot\tfrac{\xi}{2}\ell^{>,\rm MF} - \tfrac12\rho^<\cdot\tfrac{\xi}{2}\ell^{>,\rm MF} + \rho^<\cdot\tfrac{\xi}{2}\ell^{>,\rm MF}\Big]
    = -\xi(\rho^>-\rho^<)\,\ell^{>,\rm MF} = -\ell^{>,\rm MF},
\end{equation*}
in the order FF, BB, BF, with the coefficient $4\times\tfrac12\times\tfrac12 = 1$: the 4 counts the partitions, one $\tfrac12$ is the FF weight (the $\tfrac12$ of the action), and the other $\tfrac12$ is that of the loop ($\ell^{>,\rm MF} = 2\vee\rho$). The gain terms give, in the order FF, FB, BB,
\begin{equation*}
\begin{aligned}
    &4\Big[-\tfrac12\rho^>\big(\tfrac12\ell^{<,\rm MF} - \tfrac{\xi}{2}V\big) + \rho^>\,\tfrac12\ell^{<,\rm MF} - \tfrac12\rho^<\big(\tfrac12\ell^{<,\rm MF} - \tfrac{\xi}{2}V\big)\Big]\\
    &\qquad= (\rho^>-\rho^<)\,\ell^{<,\rm MF} + \xi(\rho^>+\rho^<)V = \xi\ell^{<,\rm MF} + V + 2\xi\rho V,
\end{aligned}
\end{equation*}
with $\rho^>+\rho^< = 2\rho + \xi\mathds{1}$ and the same count. Hence
\begin{equation*}
    \big[\partial_t\tilde{\mathcal{F}}_{ablj}\big]_{{\rm MF},a} = \big[-(\ell^{>,\rm MF} - \xi\ell^{<,\rm MF}) + V + 2\xi\rho V\big]_{aq}\,\tilde{\mathcal{F}}_{qblj}.
\end{equation*}

\textit{Leg $a$: the quadratic part.} The quadratic strings are the one-body part of the turning-point form Eq.~\eqref{eq:DSLR_TP}, listed with Eq.~\eqref{eq:DSLR_3pt_strings}: $(-ih-V)_{ur}\Phi_{j}[\hat d^\dagger_{l}\hat d_b\hat d_a\,\hat d^\dagger_u\hat d_r]$ and $(ih-V)_{ur}\Phi_{j}[\hat d^\dagger_u\hat d_r\,\hat d^\dagger_{l}\hat d_b\hat d_a]$. Their weights come from the one-body term $h_{mn} - is(z)V_{mn}$ of the open-system Hamiltonian at the turning point (Step 1): the commutator $i[h,\hat O]$ gives $-ih$ with the operator to the right of $\hat O$ and $+ih$ with it to the left, and the anticommutator $-\{\hat O,V\}$ gives $-V$ in both. On leg $a$, $\hat d^\dagger_u$ is contracted with $\hat d_a$ and $\hat d_r$ takes its place in the probed block $\{\hat d^\dagger_{l},\hat d_b,\hat d_r\}$, whose normal-ordered value is $\Phi^c_{ljrb}$. In the first string the pair $(\hat d_a\hat d^\dagger_u)$ is adjacent with its annihilator to the left, giving $\xi\rho^>_{au}$, and moving it to the front costs nothing, so the value is $\xi\rho^>_{au}\Phi^c_{ljrb}$. In the second string the pair has its creator to the left, giving $\rho^<_{au}$; moving $\hat d_a$ to the left past $\hat d_b$, $\hat d^\dagger_{l}$, $\hat d_r$ (three transpositions) and then $\hat d_r$ to the right past $\hat d^\dagger_{l}$, $\hat d_b$ (two) gives $(\hat d^\dagger_u\hat d_a)(\hat d^\dagger_{l}\hat d_b\hat d_r)$, so the value is $\xi\rho^<_{au}\Phi^c_{ljrb}$. With $\xi\rho^> = \xi\rho + \mathds{1}$ and $\rho^< = \rho$, the two strings give
\begin{equation*}
    \xi\big[\rho^>(-ih-V) + \rho^<(ih-V)\big]_{ar}\Phi^c_{ljrb} = \big[-ih - V - 2\xi\rho V\big]_{ar}\,\Phi^c_{ljrb},
\end{equation*}
the same combination as Eq.~\eqref{eq:DSL_MFs_quad}. Converted with the factor $\tfrac{i}{2}(-2i) = 1$, it is $[-ih-V-2\xi\rho V]_{ar}\tilde{\mathcal{F}}_{rblj}$. The $V$ terms cancel those of the vertex part, and the total on leg $a$ is
\begin{equation*}
    -i\big[h - i(\ell^{>,\rm MF} - \xi\ell^{<,\rm MF})\big]_{ax}\tilde{\mathcal{F}}_{xblj} = -ih^{\rm MF}_{o,ax}\,\tilde{\mathcal{F}}_{xblj}.
\end{equation*}
The sign $-i$ and the absence of a dagger come from the quadratic strings: on an annihilator of $\hat O$, the string with $\hat O$ to the left carries the weight $-ih$ and the contraction $\xi\rho^> = \xi\rho + \mathds{1}$, whose $\mathds{1}$ survives; the damping $-(\ell^{>,\rm MF}-\xi\ell^{<,\rm MF})$ then combines with $-ih$ into $-ih_o^{\rm MF}$, acting from the left on the leg index $a$.

\textit{Leg $b$.} Since $\hat d_b\hat d_a = \xi\hat d_a\hat d_b$, every partition that propagates leg $b$ is $\xi$ times the corresponding leg-$a$ partition of $\Phi_{j}[\hat d^\dagger_{l}\hat d_a\hat d_b]$, i.e.\ the leg-$a$ result with $a\leftrightarrow b$. With $\tilde{\mathcal{F}}_{xalj} = \xi\tilde{\mathcal{F}}_{axlj}$,
\begin{equation*}
    \big[\partial_t\tilde{\mathcal{F}}_{ablj}\big]_{b} = \xi\cdot\big(-ih^{\rm MF}_{o,bx}\tilde{\mathcal{F}}_{xalj}\big) = -ih^{\rm MF}_{o,bx}\,\tilde{\mathcal{F}}_{axlj}.
\end{equation*}
This agrees with the MF,$b$ form of Eq.~\eqref{eq:DSLR_F_gen}, whose BF sign $\xi$ is the same factor.

\textit{Leg $l$: the vertex part.} On the creation leg the roles of the two slots are exchanged. By Eqs.~\eqref{eq:DSLR_F_gen} and \eqref{eq:DSLR_Ftilde_classes},
\begin{equation*}
    \big[\partial_t\tilde{\mathcal{F}}_{ablj}\big]_{{\rm MF},l} = \tilde{\mathcal{F}}_{abmj}\Big[4\sum_P\varpi_{P,mnqp}\,\big(\rho^{\rm lp}_P\big)_{pn}\big(\rho^{\rm an}_P\big)_{ql}\Big]:
\end{equation*}
the vertex annihilator $\hat d_q$ is contracted with $\hat d^\dagger_{l}$, the vertex creator $\hat d^\dagger_m$ takes its place in the probed block, and $\hat d^\dagger_n$, $\hat d_p$ form the loop. The bracket is, with $b\to l$, the leg-$b$ matrix of Step 8, $\varpi_{P,mnqp}(\rho^{\rm lp}_P)_{pn}(\rho^{\rm an}_P)_{qb}$, with the same multiplicity, weights and pair matrices. By the table of Step 4 the contraction with the creator $\hat d^\dagger_{l}$ is $\rho^{\rm an}_P = \rho^<$ when the annihilating slot is forward (FF, BF) and $\rho^>$ when it is backward (BB, FB); the loops are as on leg $a$. The loss terms give, in the order FF, BB, BF,
\begin{equation*}
    4\Big[-\tfrac12\cdot\tfrac{\xi}{2}\ell^{>,\rm MF}\rho^< - \tfrac12\cdot\tfrac{\xi}{2}\ell^{>,\rm MF}\rho^> + \tfrac{\xi}{2}\ell^{>,\rm MF}\rho^<\Big]
    = -\xi\,\ell^{>,\rm MF}(\rho^>-\rho^<) = -\ell^{>,\rm MF},
\end{equation*}
now with the surviving $\rho^>-\rho^<$ from BB, where the annihilating slot is backward. The gain terms give, in the order FF, FB, BB,
\begin{equation*}
\begin{aligned}
    &4\Big[-\tfrac12\big(\tfrac12\ell^{<,\rm MF} - \tfrac{\xi}{2}V\big)\rho^< + \tfrac12\ell^{<,\rm MF}\rho^> - \tfrac12\big(\tfrac12\ell^{<,\rm MF} - \tfrac{\xi}{2}V\big)\rho^>\Big]\\
    &\qquad= \ell^{<,\rm MF}(\rho^>-\rho^<) + \xi V(\rho^<+\rho^>) = \xi\ell^{<,\rm MF} + V + 2\xi V\rho,
\end{aligned}
\end{equation*}
each with the count $4\times\tfrac12\times\tfrac12 = 1$. Hence
\begin{equation*}
    \big[\partial_t\tilde{\mathcal{F}}_{ablj}\big]_{{\rm MF},l} = \tilde{\mathcal{F}}_{abmj}\big[-(\ell^{>,\rm MF} - \xi\ell^{<,\rm MF}) + V + 2\xi V\rho\big]_{ml}.
\end{equation*}
The damping is the same as on the annihilation legs; the matrix acts from the right, on the creator index.

\textit{Leg $l$: the quadratic part.} Now $\hat d_r$ is contracted with $\hat d^\dagger_{l}$ and $\hat d^\dagger_u$ takes its place in the probed block $\{\hat d^\dagger_u,\hat d_b,\hat d_a\}$, with value $\Phi^c_{ujab}$. In the first string, $\hat d^\dagger_{l}\hat d_b\hat d_a\hat d^\dagger_u\hat d_r$, the pair has its creator to the left, giving $\rho^<_{rl}$; moving $\hat d_r$ to the left past $\hat d^\dagger_u$, $\hat d_a$, $\hat d_b$ (three) and then $\hat d^\dagger_u$ to the left past $\hat d_a$, $\hat d_b$ (two) gives $(\hat d^\dagger_{l}\hat d_r)(\hat d^\dagger_u\hat d_b\hat d_a)$, so the value is $\xi\rho^<_{rl}\Phi^c_{ujab}$. In the second string, $\hat d^\dagger_u\hat d_r\hat d^\dagger_{l}\hat d_b\hat d_a$, the pair has its annihilator to the left, giving $\xi\rho^>_{rl}$; moving $\hat d^\dagger_u$ to the right past $\hat d_r$, $\hat d^\dagger_{l}$ (two) gives $(\hat d_r\hat d^\dagger_{l})(\hat d^\dagger_u\hat d_b\hat d_a)$, so the value is $\xi\rho^>_{rl}\Phi^c_{ujab}$. The two strings give
\begin{equation*}
    \xi\,\Phi^c_{ujab}\big[(-ih-V)\rho^< + (ih-V)\rho^>\big]_{ul} = \Phi^c_{ujab}\big[ih - V - 2\xi V\rho\big]_{ul},
\end{equation*}
with $\xi\rho^> = \xi\rho + \mathds{1}$. Here the $\mathds{1}$ survives in the string with $\hat O$ to the right, whose weight is $+ih$: this is the origin of the opposite sign of the coherent part on a creation leg. Converted with the factor 1, the $V$ terms cancel those of the vertex part, and the total on leg $l$ is
\begin{equation*}
    \tilde{\mathcal{F}}_{abxj}\big[ih - (\ell^{>,\rm MF} - \xi\ell^{<,\rm MF})\big]_{xl} = i\,\tilde{\mathcal{F}}_{abxj}\,h^{{\rm MF}\dagger}_{o,xl},
\end{equation*}
since $h_o^{{\rm MF}\dagger} = h + i(\ell^{>,\rm MF} - \xi\ell^{<,\rm MF})$ for Hermitian $h$ and $\ell^{\gtrless,\rm MF}$. The coherent part has changed sign while the damping has not, which is exactly the passage from $-ih_o^{\rm MF}$ acting from the left to $+ih_o^{{\rm MF}\dagger}$ acting from the right.

\textit{The probe leg.} The probe $\hat d^\dagger_{j}$ acts at $t'$ and enters only through the regression operator $\hat\chi_{j}(t,t')$ of Eq.~\eqref{eq:DSLR_chi}. The turning-point form Eq.~\eqref{eq:DSLR_TP} differentiates the contour length at the time $t$ of $\hat O$, and no vertex or one-body operator at $t$ is ever contracted with the probe; the index $j$ is carried along unchanged. $\tilde{\mathcal{F}}$ therefore has three legs at time $t$, two annihilation legs and one creation leg, and receives three drifts, against four for $\tilde{\mathcal{G}}$, all of whose legs are at time $t$.

\textit{Result.} The mean-field and quadratic one-leg partitions give
\begin{equation}
    \big[\partial_t\tilde{\mathcal{F}}_{ablj}\big]_{\rm MF} = i\tilde{\mathcal{F}}_{abxj}(t,t')\,h^{{\rm MF}\dagger}_{o,xl}(t) - ih^{\rm MF}_{o,ax}(t)\,\tilde{\mathcal{F}}_{xblj}(t,t') - ih^{\rm MF}_{o,bx}(t)\,\tilde{\mathcal{F}}_{axlj}(t,t'),
    \label{eq:DSLR_MF}
\end{equation}
The drift reads $-ih^{\rm MF}_{o,ax}\tilde{\mathcal{F}}_{xblj} - ih^{\rm MF}_{o,bx}\tilde{\mathcal{F}}_{axlj} + i\tilde{\mathcal{F}}_{abxj}h^{{\rm MF}\dagger}_{o,xl}$, the drift line of Eq.~\eqref{eq:TPP_RTDE_FINALEOM} symbol for symbol. These are the TPPX drifts, obtained here without the GKBA: in the self-energy route they come from the GKBA derivatives of the mean-field propagators, while here, under the closure $\Phi^c_5 = 0$ and the quantum-regression propagation of $\hat\chi_{j}$, the damping comes from the vertex closed on itself and the coherent part from the quadratic strings.

\paragraph{Step R10. Particle--hole rung on $\tilde{\mathcal{F}}$ and the factor $(1+\xi \mathbb{P}_{ab})$.}
The particle--hole rung partitions are the second memory term of the RTDE, linear in $\tilde{\mathcal{F}}$, and the one that TPPX does not contain. In them the vertex enters the probed block with one creator and one annihilator, while its other creator is contracted with an annihilator of $\hat O$ ($\hat d_a$ or $\hat d_b$) and its other annihilator with the creator $\hat d^\dagger_{l}$ of $\hat O$, the leg that closes the particle--hole pair. The vertex thus scatters a particle and a hole, as in the particle--hole rung of Step 9, and we show that it acts on $\tilde{\mathcal{F}}$ with the m$GW$ kernel $\mathfrak{h}^W$, with its unit and its $\xi\mathbb{P}_{ab}$ part, which combine into $(1+\xi \mathbb{P}_{ab})$.

\textit{The starting forms.} By Eqs.~\eqref{eq:DSLR_F_gen} and \eqref{eq:DSLR_Ftilde_classes}, with the factor $\tfrac{i}{2}(-2i) = 1$ of the $\mathcal{F}$ partitions,
\begin{equation}
\begin{aligned}
    \big[\partial_t\tilde{\mathcal{F}}_{ablj}\big]_{\mathcal{F},{\rm ph},a} &= 4\sum_P\varpi_{P,mnqp}\,\big(\rho^{\rm an}_P\big)_{pl}\big(\rho^{\rm cr}_P\big)_{an}\,\tilde{\mathcal{F}}_{qbmj},\\
    \big[\partial_t\tilde{\mathcal{F}}_{ablj}\big]_{\mathcal{F},{\rm ph},b} &= 4\xi\sum_P\varpi_{P,mnqp}\,\big(\rho^{\rm an}_P\big)_{pl}\big(\rho^{\rm cr}_P\big)_{bn}\,\tilde{\mathcal{F}}_{qamj}.
\end{aligned}
\label{eq:DSLR_ph_start}
\end{equation}
In the first line $\hat d^\dagger_n$ is contracted with $\hat d_a$, $\hat d_p$ with $\hat d^\dagger_{l}$, and $\hat d^\dagger_m$, $\hat d_q$ sit in the probed block with $\hat d_b$. The BF sign is $+1$: in the BF string $\hat d^\dagger_m\hat d^\dagger_n\hat d^\dagger_{l}\hat d_b\hat d_a\hat d_q\hat d_p$, moving $\hat d^\dagger_n$ to the front (one transposition), $\hat d_a$ next to it (three), $\hat d^\dagger_{l}$ past $\hat d^\dagger_m$ (one) and $\hat d_p$ next to $\hat d^\dagger_{l}$ (three) gives $(\hat d^\dagger_n\hat d_a)(\hat d^\dagger_{l}\hat d_p)(\hat d^\dagger_m\hat d_b\hat d_q)$, with the probed block in normal order and value $\Phi^c_{mjqb}$; eight transpositions give $+1$. The multiplicity 4 counts which vertex creator is contracted with $\hat d_a$ and which vertex annihilator with $\hat d^\dagger_{l}$. Exchanging either pair changes the rearranging permutation by one transposition, a factor $\xi$, which the graded exchange $\mathcal{X}_{mnqp} = \xi\mathcal{X}_{nmqp} = \xi\mathcal{X}_{mnpq}$ compensates, so the four choices are equal. Diagrammatically they are the re-pairings of the single interaction line of the rung (Step 9).

\textit{No blind slot.} Each slot of the vertex has exactly one operator in an equal-time pair: the creating slot through $(\hat d_a,\hat d^\dagger_n)$ and the annihilating slot through $(\hat d_p,\hat d^\dagger_{l})$. Neither slot is blind, so no two placements merge, and all four survive with their own pair of components. By the table of Step 4, $\rho^{\rm cr}_P = \rho^>$ for a forward creating slot (FF, FB) and $\rho^<$ for a backward one (BB, BF), and $\rho^{\rm an}_P = \rho^<$ for a forward annihilating slot (FF, BF) and $\rho^>$ for a backward one (FB, BB). With the weights in the form of the third column of the table of Step 1, $\varpi_{\rm FF} = -\tfrac{i}{2}\mathcal{X}^F(t_-)$, $\varpi_{\rm FB} = -\tfrac{i}{2}\mathcal{X}^B(t_-)$, $\varpi_{\rm BB} = \tfrac{i}{2}\mathcal{X}^F(t_+)$, $\varpi_{\rm BF} = \tfrac{i}{2}\mathcal{X}^B(t_+)$, the first line of Eq.~\eqref{eq:DSLR_ph_start} reads, in the order FF, BB, FB, BF,
\begin{equation*}
\begin{aligned}
    \big[\partial_t\tilde{\mathcal{F}}_{ablj}\big]_{\mathcal{F},{\rm ph},a} = -2i\Big[&\mathcal{X}^F_{mnqp}(t_-)\,\rho^>_{an}\rho^<_{pl} - \mathcal{X}^F_{mnqp}(t_+)\,\rho^<_{an}\rho^>_{pl}\\
    &+ \mathcal{X}^B_{mnqp}(t_-)\,\rho^>_{an}\rho^>_{pl} - \mathcal{X}^B_{mnqp}(t_+)\,\rho^<_{an}\rho^<_{pl}\Big]\tilde{\mathcal{F}}_{qbmj}.
\end{aligned}
\end{equation*}
The prefactor is $4\times(\mp\tfrac{i}{2}) = \mp2i$: the 4 counts the re-pairings and the $\tfrac12$ is the $\tfrac12$ of the action contained in $\varpi_P$, so the rung carries $4\times\tfrac12 = 2$. This is the factor 2 per interaction line of the $2^n$ re-pairings counted in Eq.~\eqref{eq:mGWcount_def}, as in Step 9.

\textit{The kernel.} The four rows above have the structure of the four-row kernel Eq.~\eqref{eq:DSL_hWrows}, with the external annihilator leg in its first slot $s$ and the external creator leg in its last slot $b$. Under the map $(s,l,a,b,i,k)\to(a,m,q,l,n,p)$, Eq.~\eqref{eq:DSL_hWrows} reads, row by row in the order FF, BB, FB, BF,
\begin{equation*}
\begin{aligned}
    \mathfrak{h}^W_{amql} = -i\xi\Big[&\mathcal{X}^F_{nmqp}(t_-)\,\rho^>_{an}\rho^<_{pl} - \mathcal{X}^F_{nmqp}(t_+)\,\rho^<_{an}\rho^>_{pl}\\
    &+ \mathcal{X}^B_{nmqp}(t_-)\,\rho^>_{an}\rho^>_{pl} - \mathcal{X}^B_{nmqp}(t_+)\,\rho^<_{an}\rho^<_{pl}\Big].
\end{aligned}
\end{equation*}
The pair matrices agree row by row with the four placements above; only the order of the first index pair of $\mathcal{X}$ differs. The single transposition $\mathcal{X}_{nmqp} = \xi\mathcal{X}_{mnqp}$, applied to every row, turns $-i\xi$ into $-i\xi\cdot\xi = -i$, so the bracket of the placements is $i\mathfrak{h}^W_{amql}$, and
\begin{equation*}
    \big[\partial_t\tilde{\mathcal{F}}_{ablj}\big]_{\mathcal{F},{\rm ph},a} = -2i\cdot i\,\mathfrak{h}^W_{amql}\,\tilde{\mathcal{F}}_{qbmj} = 2\,\mathfrak{h}^W_{amql}\,\tilde{\mathcal{F}}_{qbmj}.
\end{equation*}
In this natural orientation the external annihilator $a$ is the first index of $\mathfrak{h}^W$ and the closing leg $l$, the external creator, is the last one, as $s$ and $b$ in $\mathfrak{h}^W_{scdb}\tilde{\mathcal{G}}_{dlac}$ of the G1--G2 equation. The m$GW$ kernel of Eq.~\eqref{eq:GWRTDE_final_J}, $2\mathfrak{h}^W_{acdl}\tilde{\mathcal{F}}^W_{dbjc}$, has this natural orientation, with the external annihilator $a$ first and the closing leg $l$ last, so no reversal is needed. Renaming $(m,q)\to(c,d)$,
\begin{equation*}
    \big[\partial_t\tilde{\mathcal{F}}_{ablj}\big]_{\mathcal{F},{\rm ph},a} = 2\,\mathfrak{h}^{W}_{acdl}\,\tilde{\mathcal{F}}_{dbcj}.
\end{equation*}

\textit{Direct and crossed attachments.} The second line of Eq.~\eqref{eq:DSLR_ph_start} contracts the vertex creator with $\hat d_b$ instead of $\hat d_a$. Since $\hat d_b\hat d_a = \xi\hat d_a\hat d_b$, it is $\xi \mathbb{P}_{ab}$ applied to the first line, with $\mathbb{P}_{ab}$ the exchange of $a$ and $b$:
\begin{equation*}
    \xi \mathbb{P}_{ab}\Big[4\sum_P\varpi_{P,mnqp}\big(\rho^{\rm an}_P\big)_{pl}\big(\rho^{\rm cr}_P\big)_{an}\tilde{\mathcal{F}}_{qbmj}\Big] = 4\xi\sum_P\varpi_{P,mnqp}\big(\rho^{\rm an}_P\big)_{pl}\big(\rho^{\rm cr}_P\big)_{bn}\tilde{\mathcal{F}}_{qamj}.
\end{equation*}
The attachment to $\hat d_a$ gives the unit part of $(1+\xi\mathbb{P}_{ab})$, and the attachment to $\hat d_b$ its $\xi\mathbb{P}_{ab}$ part (Step 9).

\textit{Result.} Together, the particle--hole rung on $\tilde{\mathcal{F}}$ is
\begin{equation}
    \big[\partial_t\tilde{\mathcal{F}}_{ablj}\big]_{\mathcal{F},{\rm ph},a} + \big[\partial_t\tilde{\mathcal{F}}_{ablj}\big]_{\mathcal{F},{\rm ph},b} = 2\,(1+\xi \mathbb{P}_{ab})\big[\mathfrak{h}^{W}_{acdl}(t)\,\tilde{\mathcal{F}}_{dbcj}(t,t')\big].
    \label{eq:DSLR_ZF}
\end{equation}

\textit{The $\rho$-explicit form.} With the $\delta$ form of the kernel, the third line of Eq.~\eqref{eq:GWG1G2_hW},
\begin{equation*}
    \mathfrak{h}^W_{amql} = \wedge_{imqk}\big[\rho^>_{ai}\delta_{kl} + \delta_{ai}\rho^>_{kl}\big] - \vee_{imqk}\big[\rho^<_{ai}\delta_{kl} + \delta_{ai}\rho^<_{kl}\big],
\end{equation*}
the direct attachment $2\mathfrak{h}^W_{amql}\tilde{\mathcal{F}}_{qbmj}$ splits into a term in which the density matrix sits on the closing leg $l$ and one in which it sits on the leg $a$,
\begin{equation*}
    2\mathfrak{h}^W_{amql}\tilde{\mathcal{F}}_{qbmj} = 2\big[\wedge_{amqk}\rho^>_{kl} - \vee_{amqk}\rho^<_{kl}\big]\tilde{\mathcal{F}}_{qbmj} + 2\big[\wedge_{imql}\rho^>_{ai} - \vee_{imql}\rho^<_{ai}\big]\tilde{\mathcal{F}}_{qbmj}.
\end{equation*}
Renaming $(m,q,k)\to(x,y,z)$ in the first term, it is $\xi \mathbb{P}_{ab}$ applied to $T^{(1)}_{ablj} \equiv -2\xi[\rho^<_{zl}\vee_{bxyz} - \rho^>_{zl}\wedge_{bxyz}]\tilde{\mathcal{F}}_{yaxj}$. Renaming $(i,m,q)\to(x,y,z)$ in the second and using $\tilde{\mathcal{F}}_{zbyj} = \xi\tilde{\mathcal{F}}_{bzyj}$, it is $T^{(2)}_{ablj} \equiv -2\xi[\vee_{xyzl}\rho^<_{ax} - \wedge_{xyzl}\rho^>_{ax}]\tilde{\mathcal{F}}_{bzyj}$. Since $(1+\xi \mathbb{P}_{ab})\xi \mathbb{P}_{ab} = 1+\xi \mathbb{P}_{ab}$,
\begin{equation*}
\begin{aligned}
    \big[\partial_t\tilde{\mathcal{F}}_{ablj}\big]_{\mathcal{F},{\rm ph},a} + \big[\partial_t\tilde{\mathcal{F}}_{ablj}\big]_{\mathcal{F},{\rm ph},b} &= (1+\xi \mathbb{P}_{ab})\big[T^{(2)} + \xi \mathbb{P}_{ab}T^{(1)}\big]_{ablj}\\
    &= -2\xi\,(1+\xi \mathbb{P}_{ab})\Big[\big(\rho^<_{zl}\vee_{bxyz} - \rho^>_{zl}\wedge_{bxyz}\big)\tilde{\mathcal{F}}_{yaxj}\\
    &\qquad\qquad + \big(\vee_{xyzl}\rho^<_{ax} - \wedge_{xyzl}\rho^>_{ax}\big)\tilde{\mathcal{F}}_{bzyj}\Big],
\end{aligned}
\end{equation*}
the form with the prefactor $-2\xi$ in which the vertex is attached to a single density matrix, the RTDE counterpart of $\mathcal{Y}$ in Eq.~\eqref{eq:DSL_Yform}.

\textit{Identification with m$GW$.} We match through the history integral, as in Steps R6 and R7. The correspondence is $\tilde{\mathcal{F}}_{ablj}\leftrightarrow\tfrac12(1+\xi \mathbb{P}_{ab})\,\xi[\mathcal{F}^W-\tfrac12\mathcal{F}^{W,2\rm nd}]_{abjl}$, with the $\xi$ the explicit factor $\xi$ of the m$GW$ two-time history integral, Eq.~\eqref{eq:GWRTDE_Ifinal_J}. Equation~\eqref{eq:GWRTDE_final_J} contains the kernel term $2\mathfrak{h}^W_{acdl}\tilde{\mathcal{F}}^W_{dbjc}$, inherited from Eq.~\eqref{eq:GWRTDE_epsintterm_J}. The counterterm equation Eq.~\eqref{eq:GWRTDE_final2nd_J} has no memory term. The correspondence $\tilde{\mathcal{F}}_{ablj}\leftrightarrow\xi\tilde{\mathcal{F}}^W_{abjl}$ exchanges the last two indices; with the dummies $(a,l)\to(d,c)$ it reads
\begin{equation*}
    \tilde{\mathcal{F}}_{dbcj}\ \leftrightarrow\ \xi\tilde{\mathcal{F}}^W_{dbjc},
\end{equation*}
The m$GW$ term in the equation for $\xi\tilde{\mathcal{F}}^W$ is $2\mathfrak{h}^W_{acdl}(\xi\tilde{\mathcal{F}}^W)_{dbjc}$, which is exactly the attachment of the unit part $2\mathfrak{h}^W_{acdl}\tilde{\mathcal{F}}_{dbcj}$, i.e.\ this attachment equals $\mathcal{Z}^{W,F}$ of Eq.~\eqref{eq:GWRTDE_final_J} under the substitution $\tilde{\mathcal{F}}^W_{abjl}\to\tilde{\mathcal{F}}_{ablj}$, $\tilde{\mathcal{G}}^W\to\xi\tilde{\mathcal{G}}$; the kernel acts on $(a,l)$ only. The term-by-term identification does not by itself make the two approximations agree beyond second order. In m$GW$ the counterterm correlators are driven by the source alone, without memory terms, in the G1--G2 equation (Eq.~\eqref{eq:GWG1G2_total2nd}) as in the RTDE (Eq.~\eqref{eq:GWRTDE_final2nd_J}). The m$GW$ kernel therefore acts on $\tilde{\mathcal{G}}^W$ and $\tilde{\mathcal{F}}^W$, which carry the doubled source, and not on the combinations $\tilde{\mathcal{G}}^W - \tfrac12\tilde{\mathcal{G}}^{W,2\rm nd}$ and $\tilde{\mathcal{F}}^W - \tfrac12\tilde{\mathcal{F}}^{W,2\rm nd}$ that enter the history integrals. In the G1--G2 equation this doubled source does the work of the $\xi\mathbb{P}_{ab}$ part whenever that part is the last rung, and beyond the chain diagrams of m$GW$ the particle--hole rungs of the DSL give, at fourth order, the contributions in which the $\xi\mathbb{P}_{ab}$ part is followed by another particle--hole rung (Step 9). The terms of the RTDE have the same structure; we have not repeated this diagram count for the two-time functions. As for the $\tilde{\mathcal{G}}$ term of Step R7, this term is not $\xi$-symmetric in $(a,b)$: the kernel acts on the slots $(l,a)$ only. The projection $\tfrac12(1+\xi \mathbb{P}_{ab})$ applied to it gives one half of Eq.~\eqref{eq:DSLR_ZF}, and the other half is its $\xi\mathbb{P}_{ab}$ part, as in Step 9. In the history integral the DSL $\tilde{\mathcal{F}}$-memory is therefore twice the projected m$GW$ one, the same structure as in Step R7 and in the particle--hole rung of Step 9, Eq.~\eqref{eq:DSL_ph_final}.

\paragraph{Step R11. Assembly.}
Steps R6--R10 evaluated the classes of Eq.~\eqref{eq:DSLR_Ftilde_classes} separately; added together, they close the equations for $G^{R/<}$ and $\tilde{\mathcal{F}}$ into a system that can be propagated in $t$ at fixed $t'$. We assemble that system here and record its structure, its relation to m$GW$, its (anti)symmetry and the case in which it is exact.

\textit{The DSL RTDE.} Adding the drift, Eq.~\eqref{eq:DSLR_MF}, the particle--particle rung, Eq.~\eqref{eq:DSLR_pp}, the source, Eq.~\eqref{eq:DSLR_S}, the particle--particle $\tilde{\mathcal{G}}$-coupling, Eq.~\eqref{eq:DSLR_Gpp}, and the two particle--hole terms, Eqs.~\eqref{eq:DSLR_ZF} and \eqref{eq:DSLR_ZG}, gives
\begin{equation}
\begin{aligned}
    \partial_t\tilde{\mathcal{F}}_{ablj}(t,t')\big|_{\rm DSL} ={}& -ih^{\rm MF}_{o,ax}\,\tilde{\mathcal{F}}_{xblj} - ih^{\rm MF}_{o,bx}\,\tilde{\mathcal{F}}_{axlj} + i\tilde{\mathcal{F}}_{abxj}\,h^{{\rm MF}\dagger}_{o,xl} + \mathfrak{h}^{pp}_{abcd}\,\tilde{\mathcal{F}}_{cdlj}\\
    &+ \Big\{\mathfrak{L}^<_{abdc}\vee_{dcli} - \mathfrak{L}^>_{abdc}\wedge_{dcli} + \xi\,\mathfrak{L}_{abdc}\big[\vee_{dcki}\rho^<_{kl} - \wedge_{dcki}\rho^>_{kl}\big]\\
    &\qquad\quad - i\,\tilde{\mathcal{G}}_{abef}[\wedge-\vee]_{efli}\Big\}G^{R/<}_{ij}\\
    &+ 2(1+\xi \mathbb{P}_{ab})\big[\mathfrak{h}^{W}_{acdl}\,\tilde{\mathcal{F}}_{dbcj}\big] + 2\xi(1+\xi \mathbb{P}_{ab})\big[i\,\tilde{\mathcal{G}}_{ayxl}[\vee-\wedge]_{xbzy}\big]G^{R/<}_{zj},\\
    I_{sj}(t,t') ={}& 2\big[\mathcal{X}^F+\bar{\mathcal{X}}^B\big]_{lsab}\,\tilde{\mathcal{F}}_{ablj},
\end{aligned}
\label{eq:DSLR_final}
\end{equation}
where $\tilde{\mathcal{F}}$ and $G^{R/<}$ carry $(t,t')$ and all other quantities are at time $t$. Here $h_o^{\rm MF} = h - i[\ell^{>,\rm MF} - \xi\ell^{<,\rm MF}]$, $\mathfrak{L}^\gtrless_{slab} = \rho^\gtrless_{sb}\rho^\gtrless_{la}$, $\mathfrak{L} = \mathfrak{L}^> - \mathfrak{L}^<$ and $\mathfrak{h}^{pp}_{slab} = \mathfrak{L}_{slki}[\wedge-\vee]_{kiab}$ and the pair-space adjoint are those of the main text, $\mathfrak{h}^W$ is the kernel of Eq.~\eqref{eq:DSL_hWrows}, and $\mathbb{P}_{ab}$ exchanges the labels $a$ and $b$. The first three lines of the $\tilde{\mathcal{F}}$ equation are, symbol for symbol, the right-hand side of Eq.~\eqref{eq:TPP_RTDE_FINALEOM}, including $\mathcal{Z}^{pp,F}$ and $\mathcal{Z}^{pp,G}$, with $\tilde{\mathcal{F}}^{pp}\to\tilde{\mathcal{F}}$ and $\tilde{\mathcal{G}}^{pp}\to\tilde{\mathcal{G}}$, and the fourth line is $(1+\xi\mathbb{P}_{ab})\big[\mathcal{Z}^{W,F} + \mathcal{Z}^{W,G}\big]_{abjl}$, with $\mathcal{Z}^{W,F}$ and $\mathcal{Z}^{W,G}$ the terms of Eq.~\eqref{eq:GWRTDE_final_J} under the substitution $\tilde{\mathcal{F}}^W_{abjl}\to\tilde{\mathcal{F}}_{ablj}$, $\tilde{\mathcal{G}}^W\to\xi\tilde{\mathcal{G}}$, in both attachments. The factor $\xi$ is the explicit factor $\xi$ of the m$GW$ two-time history integral, Eq.~\eqref{eq:GWRTDE_Ifinal_J}, which the DSL history integral, Eq.~\eqref{eq:DSLR_I}, does not carry. In short,
\begin{equation*}
    \partial_t\tilde{\mathcal{F}}_{ablj}\big|_{\rm DSL} = \underbrace{\partial_t\tilde{\mathcal{F}}_{ablj}\big|_{\rm TPPX}}_{\substack{\text{drift (R9), rung (R8),}\\ \text{source (R6), }\tilde{\mathcal{G}}\text{ (R7)}}} + \underbrace{(1+\xi\mathbb{P}_{ab})\big[\mathcal{Z}^{W,F} + \mathcal{Z}^{W,G}\big]_{abjl}}_{\text{R10, R7}},
\end{equation*}
with $\partial_t\tilde{\mathcal{F}}|_{\rm TPPX}$ the right-hand side of Eq.~\eqref{eq:TPP_RTDE_FINALEOM} with $\tilde{\mathcal{F}}^{pp}\to\tilde{\mathcal{F}}$, $\tilde{\mathcal{G}}^{pp}\to\tilde{\mathcal{G}}$; written out in DSL objects, the two particle--hole terms are Eqs.~\eqref{eq:DSLR_ZF} and \eqref{eq:DSLR_ZG}, and the first also has the $\rho$-explicit form derived in Step R10. The two-time correlator feeds back into $G^{R/<}$ through the exact equation Eq.~\eqref{eq:DSLR_GRexact}, which with Eqs.~\eqref{eq:DSLR_FPhi} and \eqref{eq:DSLR_I} reads
\begin{equation*}
    \partial_tG^{R/<}_{sj}(t,t') = -ih^{\rm MF}_{o,sx}(t)\,G^{R/<}_{xj}(t,t') - iI_{sj}(t,t'),\qquad
    I_{sj}(t,t') = 2\big[\mathcal{X}^F+\bar{\mathcal{X}}^B\big]_{lsab}(t)\,\tilde{\mathcal{F}}_{ablj}(t,t').
\end{equation*}
At fixed $t'$, $G^{R/<}$ and $\tilde{\mathcal{F}}$ are propagated in $t$ from the initial conditions, retarded (first line) and lesser (second line),
\begin{equation}
\begin{aligned}
G^R_{sj}(t'^+,t') &= -i\delta_{sj}, & \tilde{\mathcal{F}}(t',t') &= 0,\\
G^<_{sj}(t',t') &= -i\xi\rho_{sj}(t'), & \tilde{\mathcal{F}}_{ablj}(t',t') &= -\xi\tilde{\mathcal{G}}_{ablj}(t'),
\end{aligned}
\label{eq:DSLR_IC}
\end{equation}
(Sec.~\ref{sec:DSLRhier}). The equal-time quantities $\rho(t)$ and $\tilde{\mathcal{G}}(t)$ are inputs, taken from the G1--G2 equations of the DSL, Sec.~\ref{sec:FXC}.

\textit{Factors of two.} Every numerical factor in Eq.~\eqref{eq:DSLR_final} is a count of contraction patterns, with the conversion factors $\tfrac{i}{2}$ of $\tilde{\mathcal{F}} = \tfrac{i}{2}\Phi^c$, $2i\xi$ of $C_2$ and $i$ of $\Phi_{j}[\hat d] = iG^R$ (Step R5). The source carries $4\times\tfrac12\times\tfrac12 = 1$ and is counted once (Step R6). The particle--particle rung on $\tilde{\mathcal{F}}$ and the particle--particle $\tilde{\mathcal{G}}$-coupling carry $2\times\tfrac12 = 1$ (Steps R8 and R7). Each drift carries $4\times\tfrac12\times\tfrac12 = 1$ per leg, the $\tfrac12$ of the action and the $\tfrac12$ of the loop (Step R9). The particle--hole terms, Eqs.~\eqref{eq:DSLR_ZF} and \eqref{eq:DSLR_ZG}, carry $4\times\tfrac12 = 2$ per attachment, the factor 2 per interaction line of the re-pairings (Steps R10 and R7). In the history integral, the 2 of $I = 2[\mathcal{X}^F+\bar{\mathcal{X}}^B]\tilde{\mathcal{F}}$ is the 2 of $\Phi^c = -2i\mathcal{F}$, Eq.~\eqref{eq:DSLR_FPhi}.

\textit{Relation to m$GW$.} The comparison was made term by term in Steps R6, R7 and R10, through the history integral. The DSL source is one half of the m$GW$ source, the half removed in m$GW$ by the counterterm, and the projection acts trivially on it, since the m$GW$ source is already $\xi$-symmetric in $(a,b)$ (Step R6). The unit parts of Eqs.~\eqref{eq:DSLR_ZG} and \eqref{eq:DSLR_ZF} equal the m$GW$ terms $\mathcal{Z}^{W,G}$ and $\mathcal{Z}^{W,F}$ of Eq.~\eqref{eq:GWRTDE_final_J} under the substitution $\tilde{\mathcal{F}}^W_{abjl}\to\tilde{\mathcal{F}}_{ablj}$, $\tilde{\mathcal{G}}^W\to\xi\tilde{\mathcal{G}}$ (Steps R7 and R10); their $\xi\mathbb{P}_{ab}$ parts, the counterparts of that of Step 9, are not terms of the m$GW$ RTDE, so that in the history integral both particle--hole couplings of the DSL are twice the projected m$GW$ ones. The particle--particle terms are those of TPPX and have no m$GW$ counterpart. The m$GW$ counterterm has no memory term, so the m$GW$ kernels act on the doubled source. In the G1--G2 equation this reproduces the $\xi\mathbb{P}_{ab}$ part whenever it is the last rung (Step 9); for the RTDE this is the analogous statement, not a separate count (Step R10). The DSL RTDE is therefore the TPPX RTDE plus the m$GW$ particle--hole memory with its $\xi\mathbb{P}_{ab}$ part, acting on the same $\tilde{\mathcal{F}}$, with no counterterm, just as the DSL G1--G2 equation Eq.~\eqref{eq:DSL_decomp} is TPPX plus the m$GW$ particle--hole rung with its $\xi\mathbb{P}_{ab}$ part.
In terms of the correlators of Sec.~\ref{sec:GWRTDE}, $\tilde{\mathcal{F}}_{ablj}$ corresponds to $\tfrac12(1+\xi \mathbb{P}_{ab})\,\xi[\mathcal{F}^W - \tfrac12\mathcal{F}^{W,2\rm nd}]_{abjl}$; the DSL source is $\tfrac{\xi}{2}S^W_{abjl}$ (Step R6); the unit parts of Eqs.~\eqref{eq:DSLR_ZG} and \eqref{eq:DSLR_ZF} equal $\mathcal{Z}^{W,G}$ and $\mathcal{Z}^{W,F}$ of Eq.~\eqref{eq:GWRTDE_final_J} under the substitution $\tilde{\mathcal{F}}^W_{abjl}\to\tilde{\mathcal{F}}_{ablj}$, $\tilde{\mathcal{G}}^W\to\xi\tilde{\mathcal{G}}$; and the m$GW$ counterterm, $\tilde{\mathcal{F}}^W$ with $W\to W^{1\rm st}$, is the part the DSL does not subtract.

\textit{(Anti)symmetry.} The closure preserves $\tilde{\mathcal{F}}_{ablj} = \xi\tilde{\mathcal{F}}_{balj}$, since every term of Eq.~\eqref{eq:DSLR_final} has this (anti)symmetry when $\tilde{\mathcal{F}}$ has it. In the drifts, the two terms $-ih^{\rm MF}_{o,ax}\tilde{\mathcal{F}}_{xblj}$ and $-ih^{\rm MF}_{o,bx}\tilde{\mathcal{F}}_{axlj}$ are exchanged by $a\leftrightarrow b$ with the factor $\xi$ of $\tilde{\mathcal{F}}$, and the creation-leg drift inherits the (anti)symmetry of $\tilde{\mathcal{F}}_{abxj}$. In the rung, $\mathfrak{h}^{pp}_{bamn} = \xi\mathfrak{h}^{pp}_{abmn}$: with the double swap $\mathfrak{L}_{baci} = \mathfrak{L}_{abic}$, the relabeling $c\leftrightarrow i$ and one transposition of the vertex,
\begin{equation*}
    \mathfrak{h}^{pp}_{bamn} = \mathfrak{L}_{abic}[\wedge-\vee]_{cimn} = \mathfrak{L}_{abci}[\wedge-\vee]_{icmn} = \xi\,\mathfrak{h}^{pp}_{abmn}.
\end{equation*}
In the source the same steps give $\mathfrak{L}^{\gtrless}_{badc}\vee_{cdik} = \mathfrak{L}^{\gtrless}_{abcd}\vee_{cdik} = \xi\,\mathfrak{L}^{\gtrless}_{abdc}\vee_{cdik}$ after relabeling $c\leftrightarrow d$, and likewise for $\wedge$; the $\tilde{\mathcal{G}}$ term uses $\tilde{\mathcal{G}}_{baef} = \xi\tilde{\mathcal{G}}_{abef}$. The two particle--hole terms are (anti)symmetric by construction, since $\mathbb{P}_{ab}(1+\xi \mathbb{P}_{ab}) = \xi(1+\xi \mathbb{P}_{ab})$.

\textit{Exactness.} The only approximation of the RTDE is the closure $\Phi^c_5 = 0$, Eq.~\eqref{eq:DSLR_closure}, together with $C_3 = 0$ in the G1--G2 equations that supply $\rho$ and $\tilde{\mathcal{G}}$. Consider fermions on a single site with two spin-orbitals, $M = 2$. Both $\Phi^c_5$ (two creators and three annihilators) and $C_3$ (three creators and three annihilators) are antisymmetric in their three annihilator indices, and three indices that take only two values always contain a repeated pair, so both vanish identically. The closed system for $\rho$, $\tilde{\mathcal{G}}$, $G^{R/<}$ and $\tilde{\mathcal{F}}$ is then the exact hierarchy, and the DSL $G^{R/<}(t,t')$ is exact for all $t$ and $t'$; the argument does not depend on $t'$, and the lesser initial value $\tilde{\mathcal{F}}(t',t') = -\xi\tilde{\mathcal{G}}(t')$ is then exact as well. For bosons both cumulants are symmetric in these indices, need not vanish, and the DSL $G^{R/<}$ deviates from the exact one already on a single site.

\bibliographystyle{apsrev4-2}
\bibliography{mybib}